\documentclass[11pt,letterpaper]{article}
\usepackage[letterpaper,margin=1in,footskip=25pt,includefoot]{geometry}
\usepackage{lmodern}
\usepackage{amsmath,amssymb,amsthm,mathtools,booktabs,tabularx,enumitem}
\usepackage{tikz}
\definecolor{proofink}{RGB}{17,70,92}
\usepackage{microtype}
\usepackage[unicode,hidelinks,bookmarksnumbered=true,bookmarksopen=false,
            pdfdisplaydoctitle=true,pdfpagemode=UseNone]{hyperref}
\hypersetup{pdftitle={Graph Isomorphism in 2\string^\{o(log\string^2 n)\} Time via Common Extensions of Local Bijections},
            pdfauthor={Minyu Chen and Guoqiang Li},
            pdfsubject={Graph isomorphism and permutation groups}}
\setlist{topsep=4pt,itemsep=2pt,parsep=0pt,leftmargin=1.8em}
\setlist[enumerate,1]{label=\textup{(\roman*)}}
\allowdisplaybreaks[2]
\makeatletter
\newcommand{\lead}[1]{\par\smallskip\noindent\textit{#1\@addpunct{.}}\enspace\ignorespaces}
\makeatother
\newcommand{\reading}[1]{\par#1\par}
\newcounter{algorithm}
\newenvironment{algorithmoutline}[2]{%
  \par\medskip\noindent\begin{minipage}{\linewidth}
  \hrule height .65pt\smallskip
  \refstepcounter{algorithm}\label{#1}%
  \noindent\textbf{Algorithm \thealgorithm.\enspace #2}\par\smallskip
  \setlist[enumerate,1]{label=\arabic*.,leftmargin=1.7em,
    topsep=3pt,itemsep=2pt,parsep=0pt}%
  \setlength{\parindent}{0pt}\ignorespaces
}{%
  \par\smallskip\hrule height .65pt\end{minipage}\par\medskip
  \ignorespacesafterend}
\newcommand{\algref}[1]{Algorithm~\ref{#1}}
\makeatletter
\long\def\@makecaption#1#2{%
  \vskip\abovecaptionskip
  \noindent\textbf{#1.}\enspace #2\par
  \vskip\belowcaptionskip}
\newcommand{\ps@proofpages}{%
  \let\@oddhead\@empty\let\@evenhead\@empty
  \def\@oddfoot{\footnotesize
    \hyperref[argument:start]{Appendix \thepart.\enspace\proofpartname}%
    \hfil\normalsize\thepage}%
  \let\@evenfoot\@oddfoot}
\makeatother
\newcommand{\beginproofs}{%
  \renewcommand{\thepart}{\Alph{part}}%
  \renewcommand{\thesection}{\thepart.\arabic{section}}%
  \renewcommand{\theHsection}{appendix.\Alph{part}.\arabic{section}}}
\makeatletter
\newcommand{\ptitle}[3]{%
  \clearpage\def\proofpartname{#1}\pagestyle{proofpages}%
  \refstepcounter{part}\def\@currentlabelname{#1}\label{#2}%
  \addcontentsline{toc}{part}{\protect\numberline{\thepart}#1}%
  \setcounter{section}{0}%
  \noindent{\Large\bfseries Appendix \thepart.\enspace #1\par}%
  \nobreak\medskip\noindent #3\par}
\makeatother
\newcommand{\secref}[1]{Section~\ref{#1}}
\newcommand{\partref}[1]{Appendix~\ref{#1}}
\newcommand{\lemref}[1]{Lemma~\ref{#1}}
\newcommand{\thmref}[1]{Theorem~\ref{#1}}
\newcommand{\propref}[1]{Proposition~\ref{#1}}
\newcommand{\corref}[1]{Corollary~\ref{#1}}
\newcommand{\defref}[1]{Definition~\ref{#1}}

\numberwithin{equation}{section}
\newtheorem{theorem}{Theorem}[section]
\newtheorem{lemma}[theorem]{Lemma}
\newtheorem{corollary}[theorem]{Corollary}
\newtheorem{proposition}[theorem]{Proposition}

\theoremstyle{definition}
\newtheorem{definition}[theorem]{Definition}
\newtheorem{example}[theorem]{Example}

\DeclareMathOperator{\Sym}{Sym}
\DeclareMathOperator{\Alt}{Alt}
\DeclareMathOperator{\Aut}{Aut}
\DeclareMathOperator{\Out}{Out}
\DeclareMathOperator{\Inn}{Inn}
\DeclareMathOperator{\Iso}{Iso}
\DeclareMathOperator{\Stab}{Stab}
\DeclareMathOperator{\GL}{GL}
\DeclareMathOperator{\SL}{SL}

\DeclareMathOperator{\PSL}{PSL}
\DeclareMathOperator{\Sp}{Sp}
\DeclareMathOperator{\AGL}{AGL}

\DeclareMathOperator{\rk}{rk}
\DeclareMathOperator{\End}{End}
\DeclareMathOperator{\Hom}{Hom}
\DeclareMathOperator{\Soc}{Soc}

\DeclareMathOperator{\Mat}{Mat}
\DeclareMathOperator{\im}{im}
\DeclareMathOperator{\id}{id}
\DeclareMathOperator{\supp}{supp}
\DeclareMathOperator{\tr}{tr}
\DeclareMathOperator{\Tr}{Tr}
\DeclareMathOperator{\diag}{diag}
\DeclareMathOperator{\codim}{codim}
\DeclareMathOperator{\rad}{rad}
\DeclareMathOperator{\Span}{span}

\newcommand{\FF}{\mathbb F}
\newcommand{\ZZ}{\mathbb Z}
\newcommand{\CC}{\mathbb C}
\newcommand{\QQ}{\mathbb Q}

\newcommand{\ind}[1]{\mathbf{1}_{#1}}
\newcommand{\angles}[1]{\langle #1\rangle}
\newcommand{\ceil}[1]{\lceil #1\rceil}
\newcommand{\floor}[1]{\lfloor #1\rfloor}

\newcommand{\into}{\hookrightarrow}
\newcommand{\onto}{\twoheadrightarrow}

\newcommand{\abort}{\mathsf{incomplete}}
\newcommand{\none}{\mathsf{empty}}
\newcommand{\calW}{\mathcal W}
\newcommand{\calD}{\mathcal D}
\newcommand{\calP}{\mathcal P}
\newcommand{\calH}{\mathcal H}
\newcommand{\calA}{\mathcal A}
\newcommand{\calF}{\mathcal F}
\newcommand{\calB}{\mathcal B}
\newcommand{\calL}{\mathcal L}
\newcommand{\calT}{\mathcal T}
\newcommand{\calC}{\mathcal C}
\newcommand{\calS}{\mathcal S}
\newcommand{\calR}{\mathcal R}
\newcommand{\calU}{\mathcal U}

\newcommand{\calZ}{\mathcal Z}
\newcommand{\calM}{\mathcal M}
\newcommand{\calN}{\mathcal N}
\newcommand{\calG}{\mathcal G}
\newcommand{\calE}{\mathcal E}
\newcommand{\calI}{\mathcal I}
\newcommand{\calO}{\mathcal O}
\newcommand{\calV}{\mathcal V}

\newcommand{\ignore}[1]{}

\title{Graph Isomorphism in $2^{o(\log^2 n)}$ Time via Common Extensions of Local Bijections}
\author{Minyu Chen \and Guoqiang Li}
\date{}
\begin{document}
\begin{center}
  {\LARGE Graph Isomorphism in \scalebox{1.2}{\Large \(2^{o(\log^2 n)}\)} Time\par}
  \vspace{3pt}
  {\Large via Common Extensions of Local Bijections\par}
  \medskip
  \begin{minipage}[t]{.49\linewidth}
    \centering
    {\large\href{https://orcid.org/0009-0006-3406-7520}{Minyu Chen}\par}
    \smallskip
    School of Artificial Intelligence\\
    Shenzhen Technology University\\
    \href{mailto:minkow@sjtu.edu.cn}{\ttfamily chenminyu@sztu.edu.cn}
  \end{minipage}\hfill
  \begin{minipage}[t]{.49\linewidth}
    \centering
    {\large\href{https://orcid.org/0000-0001-9005-7112}{Guoqiang Li}\par}
    \smallskip
    School of Computer Science\\
    Shanghai Jiao Tong University\\
    \href{mailto:li.g@sjtu.edu.cn}{\ttfamily li.g@sjtu.edu.cn}
  \end{minipage}
\end{center}

\begin{abstract}
\normalsize
We give a single deterministic algorithm that decides isomorphism
of uncolored simple graphs on $n$ vertices in $2^{o(\log^2 n)}$
bit operations. On isomorphic inputs it returns an isomorphism
and generators of the target automorphism group.

Enumerating the images of a basis in one linear action and branching
repeatedly on smaller domains can each cost $2^{\Theta(\log^2 n)}$.
In a linear action we fix one target object and list its possible
preimages. All branches share the same target stabilizer. We bound
the logarithm of the list size by the decreases in a linear and a
quadratic measure of dimension. Across successive changes of domain,
the degrees of alternating sections give a telescoping bound on
the cost of branching.

To combine these bounds, we must lift a permutation of parts to
compatible bijections inside them. We compare the target with itself
at the identity matrix. On any one orbit of the matrix kernel,
our common extension theorem shows that the surviving local
symmetries induce exactly the same permutations as the elements
of the kernel preserving all target colors. This equality lets us
recover a global isomorphism from comparisons on overlapping sets
of parts.
\end{abstract}

\section{Introduction}\label{main:problem}

Fix a correspondence between the parts of two graphs.
Can we realize it by an isomorphism? We need a bijection
inside each pair of corresponding parts. Even if each bijection
can be chosen to preserve all incidences with any one other part,
the choices may be incompatible. Our algorithm for graph isomorphism
rests on a criterion for making these choices simultaneously.

Luks \cite{Luks} gave a polynomial-time algorithm for graphs of
bounded degree using permutation groups. Babai
\cite{Babai,BabaiFix} obtained a quasipolynomial-time algorithm for
general graphs. For strings of length $n$, Helfgott's analysis
\cite[Appendix~A]{HBD} gives a time bound of $2^{O(\log^3 n)}$,
hence the same asymptotic bound for graphs on $n$ vertices.
For maximum degree $d\ge2$, Grohe, Neuen and Schweitzer \cite{GNS}
obtained $n^{O((\log d)^c)}$ for an absolute $c$. A preprint
of Hajiaghayi and JafariRaviz \cite{HJ} claims $n^{O(\log d)}$,
hence $n^{O(\log n)}$ in general. We use no result of that preprint.

We prove the following theorem.

\begin{theorem}\label{thm:gi}
There is a deterministic multitape Turing machine that decides
isomorphism of two uncolored simple graphs given by adjacency
matrices in worst-case bit time
\[
                         2^{o((\log_2(n+2))^2)},
\]
where $n$ is the larger order. On isomorphic inputs it also returns
an isomorphism and generators of the automorphism group of the
target graph within the same bound.
\end{theorem}

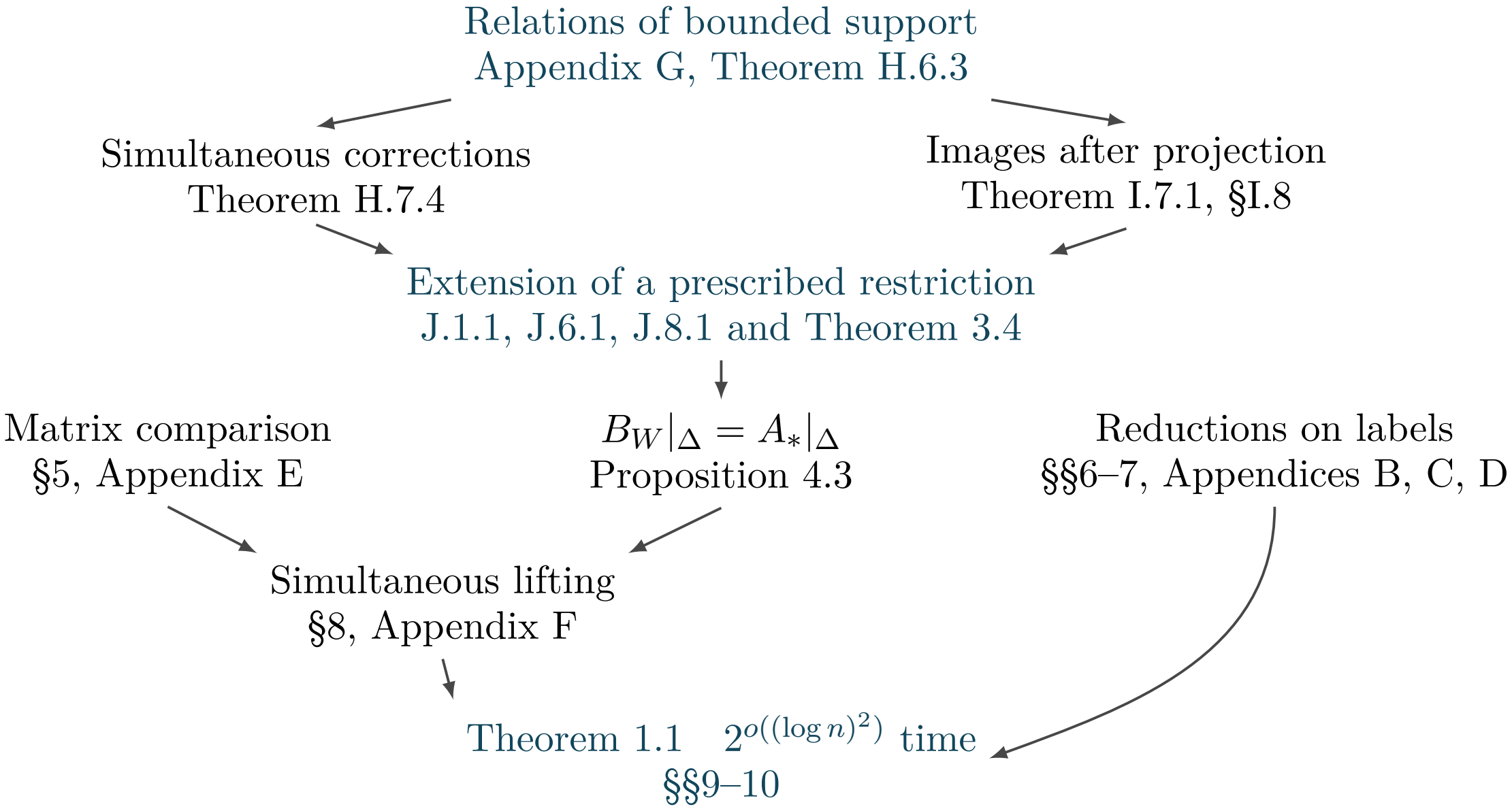
\begin{figure}[!htbp]
\centering
\pdfbookmark[3]{Figure 1. Main implications of the proof}{argument-figure}%
\phantomsection\label{argument:start}%
\begin{tikzpicture}[
    x=1pt,y=.81pt,>=latex,
    every node/.style={align=center,inner sep=2pt,outer sep=1.5pt},
    implication/.style={->,line width=.72pt,draw=black!72},
    result/.style={text=proofink}]
  \node[result] (rel) at (0,0)
    {Relations of bounded support\\[-1pt]
     \partref{part:support}, \thmref{thm:movingkernel}};
  \node (offset) at (-112,-44)
    {Simultaneous corrections\\[-1pt]\thmref{thm:alloffsets}};
  \node (image) at (112,-44)
    {Images after projection\\[-1pt]\thmref{thm:visible}, \S\ref{sec:transfer}};
  \node[result] (keep) at (0,-89)
    {Extension of a prescribed restriction\\[-1pt]
     \ref{thm:commonchoice}, \ref{thm:onechoice},
     \ref{lem:removefactor} and \thmref{thm:uniformextension}};
  \node (orbit) at (0,-139)
    {$B_W|_\Delta=A_*|_\Delta$\\[-1pt]\propref{prop:glue}};
  \node (matrix) at (-153,-139)
    {Matrix comparison\\[-1pt]\S\ref{sec:matrixmain}, \partref{part:linear}};
  \node (labels) at (153,-139)
    {Reductions on labels\\[-1pt]\S\S\ref{sec:state}--\ref{sec:round},
     Appendices \ref{part:primitive}, \ref{part:history}, \ref{part:relations}};
  \node (lift) at (-77,-191)
    {Simultaneous lifting\\[-1pt]\S\ref{sec:transition}, \partref{part:windows}};
  \node[result] (time) at (0,-243)
    {\thmref{thm:gi}\quad $2^{o((\log n)^2)}$ time\\[-1pt]
      \S\S\ref{sec:budget}--\ref{sec:uniform}};
  \draw[implication] (rel.south west) -- (offset.north);
  \draw[implication] (rel.south east) -- (image.north);
  \draw[implication] (offset.south) -- (keep.north west);
  \draw[implication] (image.south) -- (keep.north east);
  \draw[implication] (keep.south) -- (orbit.north);
  \draw[implication] (matrix.south) -- (lift.north west);
  \draw[implication] (orbit.south) -- (lift.north east);
  \draw[implication] (lift.south) -- (time.north west);
  \draw[implication] (labels.south) to[out=-90,in=20] (time.east);
\end{tikzpicture}
\caption{The two upper branches meet in the extension theorem.
Equality on each orbit lets us lift matrix comparisons to the
original points. The cost of changing label sets enters separately.
The coset operations throughout are those of \secref{sec:answers}
and \partref{part:search}.}
\label{fig:argument}
\end{figure}

All logarithms are binary. For each $\epsilon>0$ the same machine
must eventually use at most $2^{\epsilon\log^2(n+2)}$ steps. The
argument gives no fixed power saving in the exponent for graphs.
It makes no assumption on the input automorphism groups.
\hyperref[argument:start]{Figure~\ref*{fig:argument}} shows how the
two bounds on the cost of the search enter the proof.

\subsection{Two sources of quadratic logarithmic cost}

Consider an arbitrary coloring of the nonzero vectors of
$\FF_2^m$, where $m\ge3$. Deciding whether two such colorings are
linearly equivalent already occurs in uncolored graph isomorphism.
Make a vertex for each vector and an incidence vertex for each
distinct triple $\{x,y,x+y\}$ of nonzero vectors. Attach to each
vector as many leaves as its color, numbering colors in the two
inputs jointly by consecutive positive integers. For a fixed $x$,
the other vectors pair up as $y,x+y$. Thus a vector has degree
at least $2^{m-1}$, whereas incidence vertices and leaves have
degrees three and one. A graph isomorphism therefore preserves the
triples. Extending its vector map by $f(0)=0$ gives
$f(x+y)=f(x)+f(y)$ for all $x,y$. Conversely every color-preserving
linear bijection extends to a graph isomorphism.

The graph has $n=\Theta(2^{2m})$ vertices. Enumerating all possible
basis images entails
\[
       |\GL_m(2)|=\prod_{i=0}^{m-1}(2^m-2^i)
                  =2^{\Theta(m^2)}=2^{\Theta(\log^2 n)}
\]
possibilities. The affine variant uses all vectors and the four-sets
with sum zero. Each vector lies in $(2^m-1)(2^m-2)/6\ge7$ such
sets. Subtracting $f(0)$ reduces preservation of the four-sets
through zero to the same additivity test. Affine bijections preserve all
four-sets of sum zero and act linearly in homogeneous coordinates.

A second cost arises even if every individual enumeration has
polynomial size. Trying $q$ possibilities at each reduction from
$q$ to $q/2$, starting at $2^a$, gives $2^{a(a+1)/2}$ paths.
Here the expense comes from multiplying the costs of successive
choices, even when the point set changes at every step.

One can see the effect of such multiplication in the analysis of
Babai's algorithm. For a string of length $N$, the recurrences
in \cite[Appendix~A, (13)--(14)]{HBD} include both comparisons
of local certificates on $O(\log N)$ labels and a factor
$m^{O(\log N)}$ on further recursive calls, where $m\le N$ is
the number of labels. Allowing $O(\log N)$ decreases of the string
length or the height measure of the block tower gives the cubic
logarithm in that upper bound. The two examples above isolate costs
we must control even to go below a \emph{quadratic} logarithm.

\subsection{How the algorithm avoids the two enumerations}

\lead{One large action}
In the vector example we can compare the colorings without
guessing the images of $m$ independent vectors. We extract a
single object from the target, for instance a subspace, and
list possible preimages of that object. All the branches now
have the same target subgroup. If the object is a subspace of
dimension $a$, its stabilizer acts on that subspace and on the
quotient, of dimensions $a$ and $m-a$. The decrease
$m^2-a^2-(m-a)^2=2a(m-a)$ illustrates
what a quadratic potential can measure. Listing all $a$-dimensional
subspaces would still cost $2^{\Theta(a(m-a))}$ for $0<a<m$.
We need a much shorter list.

The gain in \secref{sec:matrixmain} comes from choosing the object
using the target table. Write $\Delta\Psi,\Delta\Phi$ for decreases
in a linear and a quadratic measure of dimension. For a list of
$b>0$ candidates, including unsuccessful choices, we obtain
\[
      \log b\le O(m^{63/64})\,\Delta\Psi+O(m^{-1/64})\,\Delta\Phi .
\]
Both measures refer to the same representation throughout.
Their initial values are $O(m)$ and $O(m^2)$, so even after
summing along a path the bound is $O(m^{127/64})$.

\lead{Many successive actions}
Follow a path that enters a new segment of the search on $t$
labels. Write $t'$ for the label degree at its next change of
segment, or $1$ if none follows. Our reduction bounds the degrees
of alternating sections in each new problem by $d$. The alternating
group at the next change must already occur as a section, so
$t'\le d$. The logarithm of the number of new problems is at most
\[
              \frac{\log t\,\log(t/d)}{g}
       \ \le\ \frac{\log t\,(\log t-\log t')}{g}.
\]
Here $g$ tends to infinity very slowly. Summing over changes costs
at most $\log^2 N/g$, where $N=n^2$. This estimate pays for
entering new segments. We must also pay for \emph{finding} the
relations that allow us to change domains.

To find the relations we use local tests on twelve labels.
Constant-size tests also appear in \cite[Section~4]{HJ}.
Within a round, follow any surviving position and its tree
of auxiliary actions. Each time the path enters a newly read
region, either the domain shrinks or a potential on this tree
drops. \partref{part:history} counts these steps at all scales
simultaneously.

\subsection{Why lifting is necessary}

These two savings would be of little use if we had to enumerate
all the ways of realizing a matrix on the original points. Suppose
the matrix action $\pi:G\onto H$ determines the permutation of
part names $\lambda$. Its kernel $K$ acts inside the parts
$Y_\lambda$. For example, take two points over each nonzero vector
and let $G$ consist of the maps
\[
     (x,z)\longmapsto (hx,z+\ell(x)),\qquad
     h\in\GL_m(2),\quad \ell\in(\FF_2^m)^* .
\]
Fix $h$ to be the identity. To match the coloring $z$ to $1+z$
one needs $\ell(x)=1$ at every part name. Any two distinct names admit a common choice
of $\ell$. Adding the third name $x+y$ forces
$\ell(x+y)=\ell(x)+\ell(y)=0$. The flips on two-name sets agree
on every overlap, yet no single lift works on the three names.

Our remedy is to ask how much of a local choice we can insist
on keeping. A \emph{window} is a collection of parts. Fix a matrix
and a bijection on one window. On every other window we ask for
a bijection that realizes the same matrix and agrees on the
entire overlap. We repeat the test on these new bijections.
Different branches of this tree may still disagree away from
their common ancestors.

Consider the comparison of the target with itself at the identity
matrix. Write $A_*$ for the subgroup of $K$ preserving the target
colors and $B_W$ for the group of bijections that survive on the
union $Y_W$ of the parts in a window $W$. We need to retain a
choice on just one $K$-orbit $\Delta\subseteq Y_W$ at a time.
Suppose every matrix has passed the common tests and the partition
of pairs has stabilized. For sufficiently large dimensions, window
width and test depth, under the action hypotheses of
\propref{prop:glue}, the extension theorem gives
\[
                    B_W|_\Delta=A_*|_\Delta .
\]
Thus each permutation of $\Delta$ induced by $B_W$ is realized by
a global symmetry. The symmetry may depend on $\Delta$. The equations in
\secref{sec:orbitglue} exploit this freedom to correct one generator
at a time while preserving every equation already solved.

\subsection{How the local choices fit together}\label{sec:ideas}

The hard step is to retain a prescribed restriction while choosing
the map elsewhere. Consider a stage at which we know the maps
only modulo a normal subgroup. A solution in the quotient may
lift in each window separately and still have no lift on their
union. For example, the horizontal axis and the diagonal in
$\FF_2^2$ both project onto the first coordinate, whereas their
intersection projects only to zero. We therefore intersect all
conditions inside a larger region \emph{before} projecting.
A solution of the resulting quotient problem comes
with one lift per region, common to all the windows it contains.

What lets us pass from these regional lifts to a global one?
At an abelian step the unknown corrections satisfy coset conditions.
If they were inconsistent, a character would certify the
inconsistency by a relation among the conditions.
The characters vanishing on a homogeneous subgroup form its
\emph{annihilator}. If these annihilators admit filtrations with
bounded supports, \partref{part:abelian} writes every relation as
a sum of relations supported in single regions. Each summand
vanishes on the prescribed offsets because one lift works
throughout its region. This contradicts the certificate.

Our homogeneous constraints arise by retaining only some of
the values of a group acting on a larger set. The discarded
coordinates can still constrain the visible ones. When the
visible groups are abelian, \partref{part:hidden} constructs the
required filtrations using tests on short lists in the original action.
\partref{part:extension} reduces the choice of the
bijection to a bounded sequence of such corrections, keeping
the prescribed restriction throughout. The resulting widths
and depths are independent of the number of windows.

% The arrows indicate logical dependence, never recursive calls.

\lead{Combining the bounds}
We combine several large block actions before lifting them.
Each restart then reduces the largest coordinate budget by a
factor of at least $2^{\delta L/2}$, where $L=\ceil{\log(n^2+2)}$.
For fixed rational $0<\delta<1$ there are $R=O(1/\delta)$
allowed restarts. A second rational $\eta>0$ controls both
the direct work and the number of requests in a comparison
on parts. For a suitable fixed table $\Lambda$ we obtain
\[
        \log T_\Lambda(L) \le C\bigl(\delta+(R+1)\eta\bigr)L^2+o_\Lambda(L^2)
\]
with an absolute $C$ (\thmref{thm:compose}). We choose $\delta$
first, then $\eta$, and finally the window widths and depths.
One machine runs all finite parameter tables, accepting only
completed answers. The saving is qualitative. In particular the
label reduction uses a threshold $t_*\le E_4(C_0\lambda)$, where
$E_0(x)=x$, $E_{i+1}(x)=2^{E_i(x)}$ and
$\lambda=100g(g^2+50)$. The slow growth of $g$ lets this
fourfold exponential fit below the large-label cutoff.

\section{Transporters and permutation actions}\label{sec:answers}

All groups are finite and act on the left. For a coloring $X$, let
$(aX)(z)=X(a^{-1}z)$. We also allow tuples of objects in different
actions of the same group $G$. Write
\[
 S=\Iso_G(X,X')=\{a\in G:aX=X'\},\qquad B=\Stab_G(X').
\]
If $r\in S$, then $S=Br$. A comparison returns $r$ and generators
of $B$, or $\none$ if $S=\varnothing$. A \emph{trial} is an execution
with specified numerical parameters. It may also return $\abort$,
which aborts the entire trial. We use explicit permutation groups
and the algorithms specified in \secref{sec:permutation}.

\subsection{Operations on transporter cosets}\label{sec:rules}

If $S\subseteq Ca$ for $C\le G$, it suffices to compare $aX$ with
$X'$ in $C$ and multiply the result on the right by $a$. Indeed
$Br\subseteq Ca$ implies $B\le C$. More generally, suppose we have
a cover of $S$ by cosets. Solve the original conditions in each.
If all answers are empty, so is $S$. Otherwise write the nonempty
answers as $B_i r_i$ and fix one representative $r$ among them. Then
\begin{equation}\label{eq:cover}
                   B=\langle B_i,\,r_i r^{-1}:i\rangle .
\end{equation}
The generators fix $X'$ and every $s r^{-1}$ with $s\in S$ lies in
the generated group. If the cover also uses left translates by a
known $F\le B$, the same proof applies on adjoining generators of $F$.

Let $\pi:G\onto H$ have kernel $K$. When the comparison factors
through $\pi$, we solve it in $H$ and take the full inverse image.
When only a necessary condition factors through $\pi$, we can
certify a nonempty answer by lifting generators and a representative
and recovering the kernel stabilizer.

\begin{lemma}\label{lem:projection}
Suppose $\pi S\subseteq Ca$ for $C\le H$ and let $D$ generate $C$.
If we obtain
\begin{equation}\label{eq:verify}
   x\in S,\quad \pi x=a,\qquad
   B\cap K,\qquad y_c\in B,\quad\pi y_c=c\quad(c\in D),
\end{equation}
then $S=\langle B\cap K,\, y_c:c\in D\rangle x$.
\end{lemma}
\begin{proof}
Since $S=Bx$, we have $\pi B\le C$. The displayed generators
map onto $C$ and contain the kernel of $\pi|_B$.
\end{proof}

Failure to lift a particular $c$ can mean that $C$ is too large.
Such a failure alone gives no evidence that $S$ is empty.

\subsection{Alternating sections}

For a finite group $F$ put
$a(F)=\max(\{2\}\cup\{t\ge5:\Alt(t)\text{ is a quotient of a subgroup of }F\})$.
For $A\triangleleft F$,
\begin{equation}\label{eq:asection}
                 a(F)=\max\{a(A),a(F/A)\}.
\end{equation}
Indeed, if $D\le F$ maps onto $\Alt(t)$ for $t\ge5$, the image of
$D\cap A$ is either the whole simple group or trivial. The converse
follows by taking preimages in $F$. Thus $a$ is nonincreasing on
subgroups and quotients and takes the maximum on direct products.
For $F\le\Sym(b)$ we have $a(F)\le\max(2,b)$ by order.

\section{Local bijections and common extensions}\label{sec:source}

Fix a matrix and the images it prescribes for the parts.
Can we tell from the restrictions of a given bijection whether
one lift of the matrix realizes it? Can we choose the bijection
itself when only local choices are known? \thmref{thm:uniformextension}
answers both questions and specifies which local values we can retain.

Let a finite group $G$ act by $l_Y$ on a finite set
$Y=\coprod_{\lambda\in\Lambda_Y}Y_\lambda$ of points, partitioned
into nonempty parts. Let $\pi:G\onto H$ be a surjective
homomorphism with kernel $K$, where $H$ acts on $\Lambda_Y$ and
$l_Y(a)Y_\lambda=Y_{(\pi a)\lambda}$. Each $K$-orbit is contained
in a part. When the action is used algorithmically, $H$ is given
by matrices and the joint action $(l_Y,\pi)$ is faithful.
Write $D_1=144$ for the arity bound in the graph algorithm.
We first describe a condition on $K$ that is preserved when
the algorithm changes the point set.

\subsection{Locality under projection}

Projection can hide points on which a local constraint was originally
imposed. We retain their existence in the following definition.
In the diagram of surjective homomorphisms
\[
 \widehat G\ \xrightarrow{\ \sigma\ }\ G\
       \xrightarrow{\ \pi\ }\ H\ \xrightarrow{\ \rho\ }\ Q
\]
the kernel of $\sigma$ acts trivially on $Y$. The kernel $K$
controls the choices at a fixed matrix. The kernel of $\rho$
is the nilpotent matrix group of \thmref{thm:structure} when
that theorem returns a quotient. No nilpotence is required of
the first two kernels.

\begin{definition}[Source of an action]\label{def:source}
At scale $m$, a source with bounds $C,C',h$ consists of a
finite surjection $\sigma:\widehat G\onto G$ and a finite
$\widehat G$-set $\widehat Y$ containing $Y$ with the indicated
action through $\sigma$. All point orbits have length at most
$2^{Cm}$. The total number of hidden points is unrestricted.

A test item can be a point. It can also be a \emph{whole slot},
asking for the images of its name $j\in\widehat Y$ and of
all the points of a nonempty $B_j\subseteq\widehat Y$. Slots
come in invariant families with $\hat g B_j=B_{\hat g j}$.
Two kinds are allowed.
\begin{enumerate}
\item Each slot has at most $m^{C'}$ points.
\item Each slot has at most $2^{Cm}$ points and carries a
faithful action of a nonabelian simple group $T_j$, called
its inner action. Transport intertwines these actions, and
the slot stabilizer's action on $B_j$ is determined by the
automorphism it induces on $T_j$. For each such family a
normal subgroup $I\triangleleft\widehat G$ in $\ker\sigma$
fixes the names individually and induces exactly the inner
action on each slot. These actions need not be independent.
\end{enumerate}
The defining requirement is the following implication for
every permutation $u$ of $\widehat Y$:
\begin{equation}\label{eq:shorttest}
 \begin{gathered}
  \text{on every list of at most $h$ items some element of
   $\sigma^{-1}(K)$ agrees with $u$}\\
  \Longrightarrow \quad
                u|_Y=l_Y(k)\quad\text{for a single }k\in K .
 \end{gathered}
\end{equation}
An item reads all the indicated point images simultaneously.
Different lists may use different lifts.
\end{definition}

For example, the diagonal action of $\Sym(V)$ on $V^2$ at the
graph input admits a source with $H=1$. Take the identity cover
on groups and adjoin a disjoint copy of $V$ to $V^2$. Testing
each pair together with its two entries forces the permutation
on pairs to be induced by the permutation on $V$. The cover and
hidden points are witnesses in the proof and need not be computed.

\subsection{Supports and windows}\label{sec:windowdata}

Suppose $H_*\le H$ and we have homomorphisms
\begin{equation}\label{eq:windowdata}
   \tau:H_*\onto T=\prod_{j=1}^l T_j,\qquad N_*=\ker\tau,
         \qquad \iota_j:S_j=\SL_{n_j}(k_j)\to T_j .
\end{equation}
Only $\tau$ is required to be surjective. The maps $\iota_j$
need not be injective. The fields belong to a fixed finite set and the dimensions
are between $\alpha m$ and $\beta m$ for fixed positive
constants. The number $l\ge1$ of factors is bounded.
Let $\Omega=N_*\backslash\Lambda_Y$
and $f:Y\to\Omega$ the orbit of a point's name. This is an
action of $T$ on $\Omega$. The factors commute there. We
make no commutation assumption on their lifts to $H_*$ or $G$.

For $S=\SL(V)$, a \emph{support} here means a pair
$P=(X,Y')$ of subspaces of $V,V^*$. Use componentwise
inclusion and let
\[
           S_P=\{g\in S: gx=x\ (x\in X),\
                                \varphi g=\varphi\ (\varphi\in Y')\}.
\]
A support is nondegenerate when the pairing of its two
subspaces is nondegenerate. Its width $|P|$ is then the common
dimension. The group $S_P$ is the special linear group on
the complementary coordinates. Every pair of subspaces is
contained in a nondegenerate pair of width at most the sum
of its dimensions. First add vectors separating all the
functionals, then extend the functionals to a dual basis
on the enlarged space. In particular several supports may
be combined by first taking the sum on each side.

Write $P=(P_j)_{j=1}^l$ for a list of nondegenerate supports,
one per factor. Define
\begin{equation}\label{eq:windowfixed}
 \calF(P)=\{\omega\in\Omega:
        \iota_j(S_{j,P_j})\text{ fixes }\omega\ \text{for every }j\},
                 \qquad Z(P)=f^{-1}\calF(P).
\end{equation}
For a finite $H$-set $\calW$, each $W\in\calW$ specifying
a union $Y_W$ of whole parts with $hY_W=Y_{hW}$, use the
following coverage condition at width $w_0$:
\begin{equation}\label{eq:windowcover}
  \forall P\quad\bigl(\max_j |P_j|\le w_0\
               \Longrightarrow\ \exists W\in\calW:\ Z(P)\subseteq Y_W\bigr).
\end{equation}
One window must cover this entire set, simultaneously in all
factors. To see the effect, return to the two points over each
nonzero vector in the introduction. Take
$H_*=H=T=\SL_m(2)$ and both maps in \eqref{eq:windowdata}
to be the identity. For $P=(X,Y')$ of width at most $m-2$,
the fixed vectors of $S_P$ are exactly $X$, since the special
linear group on the complement fixes no nonzero vector there.
For $m\ge4$ and distinct nonzero $x,y$, coverage at $w_0\ge2$
applied to a support with $X=\langle x,y\rangle$ gives a window
containing both points over each of $x,y,x+y$. It detects the
inconsistent translations that every two names alone admit.

For $w_0<\min_j n_j$ choose a standard list $P^*$ with each
width $w_0$. Regard each element of $\calF(P^*)$ as an actual
subset of names and form their ordered list $W_*$, in any
one order. Take the orbit $\calW=HW_*$. The domain of a
window consists of all points of all its listed parts.
The order of the list is retained under transport. To prove
\eqref{eq:windowcover}, enlarge each smaller nondegenerate
pair to width $w_0$. This can only enlarge the fixed set.
Match the standard pairs to the enlarged pairs by elements
of the $S_j$, adjusting determinants on the complements.
Their images have a simultaneous lift in $H_*$. This
supplies the required window.

For later use, each $\omega$ has a supporting pair of bounded
width in each factor. Indeed $|S_j\omega|\le|\Omega|\le
2^{O(m)}$ in the algorithm, so \thmref{thm:smallindex} for
$\SL_{n_j}(k_j)$ gives this conclusion for its stabilizer.
For a common single-name bound $t$, any original tuple of
at most $D_1$ names consequently fits in a window provided
\begin{equation}\label{eq:tuplewindow}
                            w_0\ge 2D_1t .
\end{equation}
This bound alone says nothing about extending arbitrary
choices from different windows. We will need an additional
theorem to do that.

\subsection{Local transporters}
\label{sec:pairtable}

We describe the conditions as finite sets first. The procedure
in \secref{sec:computeroots} computes them as cosets. The
two inputs, called endpoints below, have the same kinds
of tables with the same position sets. Either endpoint can
be used twice. For the structural theorem we allow tables
\[
               X:J\times Y^i\to\Sigma,\qquad 1\le i\le c_0 ,
\]
with any fixed arity bound $c_0\ge D_1$ and a possibly different
$H$-set $J$ for each table. In the algorithm $i\le D_1$.
The colors in $\Sigma$ are named. Thus an element $a\in G$
matches $X$ to $X'$ precisely when
$X(j,z_1,\ldots,z_i)=X'((\pi a)j,az_1,\ldots,az_i)$
at every position of every table. Extend a table on an invariant
domain by a fresh color off the domain. A coloring of the affine
lines in \eqref{eq:direction} is unary in this notation.

\lead{Root values}\label{sec:rootvalues}

Let $\calD$ be any finite family of subsets of $Y$, each
preserved by $K$. It may have repeated members with different
labels. For $D\in\calD$ and $h\in H$ the set $hD$ is
well defined via any lift, even if it is not in the family.
For two fixed endpoints $X,X'$ define $R_D(h)$ to be the
set of restrictions to $D$ of elements of $\pi^{-1}h$
which match every table on $J\times D^i$. In full notation
we write $R_D^{X,X'}(h)$. Define the \emph{root values}
of depth $u$ recursively by
\begin{equation}\label{eq:rootswindow}
 \begin{aligned}
 U_{\calD,D}^0(h)&=R_D(h),\\
 U_{\calD,D}^{u+1}(h)&=\{x\in R_D(h):
        \ \forall B\in\calD\ \exists y\in U_{\calD,B}^{u}(h),\
                          x|_{D\cap B}=y|_{D\cap B}\}.
 \end{aligned}
\end{equation}
The order of the quantifiers matters. The endpoints and $h$
stay fixed throughout the tree, and a root $x$ is chosen before
the child domain $B$. The witness $y$ and its lift may depend
on $B$. The root remembers a
bijection on \emph{all} of $D$, including points belonging
to no complete position within $D$. The edge condition uses
the whole actual intersection, regardless of which points
occur together in an input position. Truncating witnesses
gives nesting with depth. For a self-comparison the roots
at parameter one form a group by nodewise composition and
inversion.

With $\calD$ the window domains indexed by $\calW$, write
$M_W^{u;X,X'}(h)$ for \eqref{eq:rootswindow}. In this case
we can compose and invert all arrows, where an arrow from
$(X,W)$ to $(X',W')$ is a pair $(h,x)$ with $hW=W'$ and
$x\in M_W^{u;X,X'}(h)$. Indeed reindex the second witness
tree by the first matrix at every node, which is possible
because $\calW$ is an $H$-set. Thus the arrows form a
groupoid, and each nonempty set between two given objects
is a coset of the target group. Every global solution gives
arrows at every depth by using the same lift throughout.

Two consequences will be needed for the proof in
\partref{part:extension}. First, for $a,b\in G$ with
$h_a=\pi a,h_b=\pi b$, transport all the tables, including
any added ones. Then
\begin{equation}\label{eq:transportwindow}
  M_W^{u;aX,bX'}(h)
        = b\,M_{h_a^{-1}W}^{u;X,X'}(h_b^{-1}h h_a)\,a^{-1} .
\end{equation}
The outer maps are restricted to the appropriate domains.
This holds at depth zero by definition and then by the
same reindexing. Second, if each $D\in\calD$ is contained
in some window, then for every particular such containment
\begin{equation}\label{eq:coveredrestriction}
        M_W^{u}(h)|_D\subseteq U_{\calD,D}^{u}(h)
                              \qquad(D\subseteq Y_W).
\end{equation}
Induct on $u$. For each child $B$ use a window $V$ containing
it, since $D\cap B\subseteq Y_W\cap Y_V$. A subtree can be
copied for several children. The family $\calD$ need not
be invariant.

\subsection{A common matrix for all windows}
\label{sec:commonparameter}

At every computed depth $u$ find the common matrix set
\begin{equation}\label{eq:commonparameter}
         \{h\in H:M_W^{u;X,X'}(h)\ne\varnothing
                                      \text{ for every }W\}.
\end{equation}
Every true solution projects into this set. The arrows give
a direct way to compute it without listing $H$. For objects
$i=(X_i,W_i)$ and $j=(X_j,W_j)$ let $C_{ij}$ be the full
set of projected arrows between them. On disjoint copies
of $H$ use
\begin{equation}\label{eq:formalobjects}
              (a,i)\sim(b,j)
                   \quad\Longleftrightarrow\quad b^{-1}a\in C_{ij}.
\end{equation}
This is an equivalence relation by composition and inversion.
Left multiplication defines an action on the classes. Their
labels are $aW_i$, since $b^{-1}aW_i=W_j$ whenever the
pairs are equivalent. The transporter of $[1,i]$ to $[1,j]$
is exactly $C_{ij}$. Thus \eqref{eq:commonparameter} is a
comparison of sections as in \thmref{thm:matrix}(iii), using
one value $[1,(X,W)]$ per label $W$ at each endpoint. We
have the required single-value cosets, including within each
side. The algorithmic families satisfy \eqref{eq:axisbound}, so
$\log(2+|\calW|)=O(m)$ suffices for the batch bound. The
formal action is never constructed.

An empty common set rules out an isomorphism. A nonempty
proper coset gives a \emph{single} continuation on named parts,
even if its index in $H$ is large. We move the source by a lift
of the representative and continue on the original task in
the full preimage of the target subgroup, discarding the temporary
tables and windows. The line problem verifies lifts directly.

When all of $H$ survives, every parameter works locally for
every ordered pair of endpoints. Inverses give the reverse
comparison. Composing the two directions with parameter one on
one leg gives either self-comparison. We use this freedom to
compare pairs of points symmetrically on the two inputs.

\subsection{Equivariant refinement on pairs}\label{sec:pairequivalence}

Require the windows to cover $Y$, a condition checked before
refinement. Fix the kernel $K$ of this window computation.
Keep every original color. In addition use just one table on
ordered pairs in the same $K$-orbit:
\[
          Z=\coprod_{\Delta\in K\backslash Y}\Delta^2,\qquad
          p_Y=|Z|=\sum_{\Delta\in K\backslash Y}|\Delta|^2 .
\]
Initially the mark of $z\in\Delta^2$ is $\Delta$, the same
on both sides. The matrix action on these marks is well
defined by normality of $K$ and is respected by every actual
element. Generally for marks $\gamma_X:Z\to J$ with an
$H$-action on $J$, include the table
\begin{equation}\label{eq:addedmark}
        X_{\rm add}(j,z)=\ind{\{z\in Z,\ j=\gamma_X(z)\}}
                        \qquad(j\in J,\ z\in Y^2).
\end{equation}
Actual elements preserve membership in $Z$, so the requirement
is precisely transport of the marks by the common matrix.

For a chosen $d\ge0$ compute depths $0,\ldots,d+1$, applying
\eqref{eq:commonparameter} at each depth. Only if the answer
is always $H$ do we update. Use the disjoint union of the two
copies of $Z$ and allow equivalence only within the same
$\Delta^2$. There put
\begin{equation}\label{eq:pairclass}
 \begin{split}
 (X,z)\sim(X',z')\quad\Longleftrightarrow\quad
    &\text{for every } W\text{ with }\Delta\subseteq Y_W\\
    &\text{there exists }x_W\in M_W^{d;X,X'}(1)
                                      \text{ with }x_W z=z'.
 \end{split}
\end{equation}
Each window gives an equivalence relation by the groupoid
property. We take their common refinement. The new name
$[X,z]$ contains no selected window.

\begin{lemma}\label{lem:pairaction}
Choose any $W$ covering $\Delta$, either target endpoint $X'$
and any $y\in M_W^{d+1;X,X'}(h)$. Then
\begin{equation}\label{eq:pairaction}
                         h[X,z]=[X',yz]
\end{equation}
is a well-defined action of $H$. Every class has representatives
on both sides and the projection to old names is equivariant.
\end{lemma}
\begin{proof}
For each $V$ covering $\Delta$, \eqref{eq:rootswindow} gives
a depth-$d$ arrow $y_V$ at parameter $h$ agreeing with $y$
on \emph{all} of $\Delta$. After changing the choices,
including the representative of the source class, obtain
$y'_V$ similarly. Let $x_V$ match the source representatives
as in \eqref{eq:pairclass}. Then $y'_V x_V y_V^{-1}$ matches
the proposed images at depth $d$ and parameter one on $hV$.
The map $V\mapsto hV$ enumerates all
windows covering $h\Delta$. This proves independence of
the choices. Compose depth-$(d+1)$ arrows along
$W\to hW\to h'hW$ for the action law, with the identity
available at parameter one. Choosing the other endpoint
at parameter one shows that each class meets both copies.
Every witness of \eqref{eq:pairclass} preserves the old
mark and some window covers $\Delta$. Thus each class
has one old name. The arrow used in \eqref{eq:pairaction}
transports old names as required.
\end{proof}

Replace the marks by these classes. A true solution preserves
them, since it supplies the arrow in \eqref{eq:pairaction}.
The new marks imply the old ones on every domain. If the
partition of the two copies is unchanged, stop and freeze
the final tables. In this case the names before and after
the step are in equivariant bijection, so the same root
sets work for both. Otherwise the number of classes has
strictly increased. There are at most
\begin{equation}\label{eq:pairrounds}
                           p_Y-|K\backslash Y|
\end{equation}
strict updates, then one final test. The table uses at
most $|Y|^4$ entries since $|J|\le p_Y\le |Y|^2$.
Empty point sets are handled directly.

To compute the update take the orbits of each self-comparison
group at parameter one on each included $\Delta^2$, and
identify the two sides by any cross-comparison representative
at one. Refine jointly over the covering windows. For each
matrix generator and each $\Delta$ use one depth-$(d+1)$
lift from a covering window in \eqref{eq:pairaction}. This
computes the action without enumerating matrices.

\subsection{Stabilization and the extension theorem}
\label{sec:pairin}

For any family $\calD$
of $K$-invariant domains let $\calP_{\rm in}(\calD,u)$ mean
that for every ordered choice of the two endpoints, allowing
repetition, and every independent transport of them by
elements of $G$,
\begin{enumerate}
\item $U_{\calD,D}^u(h)$ is nonempty for all $D\in\calD$
and $h\in H$,
\item at each transported endpoint compared with itself,
for every $K$-orbit $\Delta\subseteq D\in\calD$,
\begin{equation}\label{eq:pairin}
                R_\Delta(1)z\subseteq U_{\calD,D}^u(1)z
                                     \qquad(z\in\Delta^2).
\end{equation}
\end{enumerate}
Here $R_\Delta(1)$ tests all the current tables on $\Delta$
alone. This group need not be transitive even though $K$
is transitive there. Restriction gives the reverse inclusion
in \eqref{eq:pairin}.

\begin{lemma}\label{lem:pairin}
At a stop with equal partitions, every family $\calD$ whose
members are each contained in a window has
$\calP_{\rm in}(\calD,d)$ for the frozen tables.
\end{lemma}
\begin{proof}
An element of $R_\Delta(1)$ preserves every old mark on
$\Delta^2$. Equality of partitions makes these equalities
instances of \eqref{eq:pairclass}, so
$R_\Delta(1)z\subseteq M_W^d(1)z$ in every covering window.
Under transport by $a$ in a self-comparison,
$R_\Delta^{aX,aX}(1)=aR_{h_a^{-1}\Delta}^{X,X}(1)a^{-1}$.
Use \eqref{eq:transportwindow} for the corresponding window
roots. This proves the same inclusion after transport.
Nonemptiness for independent transports also follows from
\eqref{eq:transportwindow} since all parameters passed the
common check. Restrict by \eqref{eq:coveredrestriction}.
The frozen tables are transported, never recomputed.
\end{proof}

\begin{theorem}[Uniform extension]\label{thm:uniformextension}
Fix the bounds on the fields, factor count and dimension
ratios in \eqref{eq:windowdata}, a bound $|Y|\le2^{Cm}$,
the source bounds in \defref{def:source}, an arity bound
$c_0$, and a desired retained width $r_0$. There exist
integers $u_*\ge r_0,d_*,m_0$ depending only on these bounds.
Let $m\ge m_0$. Suppose the action satisfies \eqref{eq:windowdata}
and admits a source on $Y$ with the specified bounds. For every
collection of tables as in \secref{sec:pairtable}, every finite
$H$-family of windows satisfying \eqref{eq:windowcover} at $u_*$,
and every integer $d\ge d_*$, the windows cover $Y$ and the
following assertions hold.
\begin{enumerate}
\item If the pair iteration reaches equal partitions after
passing all common parameter tests, every $h\in H$ and
every ordered pair of endpoints have a global solution
at parameter $h$. Moreover for $e=d,d+1$ and
$Z_0=b_0 Z(P)\subseteq Y_W$ with $b_0\in H$ and
$\max_j|P_j|\le r_0$,
\begin{equation}\label{eq:retained}
             M_W^{e;X,X'}(h)|_{Z_0}
                 =\{g|_{Z_0}:\pi g=h,\ gX=X'\}.
\end{equation}
Use the frozen tables on the left and the original endpoint
requirements on the right.
\item Independently of the pair iteration, suppose a permutation
$v$ of $Y$ sends each part to its prescribed image under $h$.
Then $v$ is realized by one element of $\pi^{-1}h$ exactly
when on each $Y_W$ it is realized by some element of
$\pi^{-1}h$. This is a membership statement without color
conditions.
\end{enumerate}
\end{theorem}

\begin{proof}
We reduce the assertion to the single-factor results of
\partref{part:extension}. The distinction between the order in
which the constants are chosen and the order in which maps are
extended is essential.

View $\iota_j$ as a map to $T$ with all other components trivial.
At step $j$ use $\Theta_j=H_*\times_T S_j$, with maps to $H$
and onto $S_j$. The second projection is surjective because
$\tau$ is. Starting from $\calD_0=\{Y\}$, let $\calD_j$ consist
of all sets
\[
       D\cap f^{-1}\!\left(\Omega^{\iota_j(S_{j,A})}\right),
          \qquad D\in\calD_{j-1},\quad |A|\le w_j ,
\]
with $A$ a nondegenerate support. The group $G\times_H\Theta_j$
preserves each parent $D$ since the earlier fixed sets are
preserved by the $j$th factor on $\Omega$. The map $f$ is
equivariant for this action. No choice of commuting lifts is
involved.

Set $r_*=\max(t,r_0)$, where $t$ is the uniform support bound
for one name, and put $d_0=0$. Given $d_{j-1}$,
\lemref{lem:removefactor} supplies $w_j,d_j$ so that
$\calP_{\rm in}(\calD_j,d_j)$ implies
$\calP_{\rm in}(\calD_{j-1},d_{j-1})$. Moreover, for
$|A|\le r_*$ it extends any root on the displayed subset
to a root on $D$, preserving its entire restriction
\eqref{eq:keepcoarse}. The constants and the extra widths for
(ii) are chosen in \secref{sec:scaling}. In particular $d_*\ge d_l$
and $u_*$ dominates all $w_j$ and $t$, so the windows cover $Y$.

The crucial point in the single-factor argument is the order
of choice. Write $D_A$ for the displayed subset of $D$. At positive
output depth, before choosing a bijection on $D$, one requires
each local candidate on $D_A$ to agree with a preceding-depth
root on each parent $B$ throughout $D_A\cap B$. An edge to $B_A$
supplies this condition by induction since $D_A\cap B_A=D_A\cap B$.
The widths in \eqref{eq:backwidths} are chosen in reverse order
to retain this restriction. Then \thmref{thm:onechoice} makes
one choice for all fibers and \eqref{eq:testintersection}
recovers agreement on the entire intersection $D\cap B$ for
each child separately.

For (i), every member of $\calD_l$ is contained in a window.
Apply \lemref{lem:pairin} to the frozen tables and truncate to
$d_l$. This preserves \eqref{eq:pairin} since truncation enlarges
the right side. Applying the implications in decreasing order
of $j$ gives $\calP_{\rm in}(\{Y\},0)$, hence a global solution
at every parameter. For the stronger assertion \eqref{eq:retained}
with $b_0=1$, restrict a given window root of depth $e$ to $Z(P)$
by \eqref{eq:coveredrestriction}, truncate it, and extend this
\emph{same} root along the chain of parents determined by $P$.
For arbitrary $b_0$ transport both endpoints by a lift of $b_0^{-1}$.
By \eqref{eq:transportwindow} the window becomes $b_0^{-1}W$
and the parameter $b_0^{-1}hb_0$. Conversely every global solution
preserves all added marks by \eqref{eq:pairaction} and gives a
witness at every depth.

For (ii), compose $v$ on the left with an inverse lift of $h$.
The resulting map preserves every part. The reverse induction
now tests membership of this specified map using
\thmref{thm:onemembership} at each step, as proved in
\secref{sec:factorcheck}.
\end{proof}

\section{Recovery of the global transporter}
\label{sec:orbitglue}

Once the matrix is fixed, reconstruction amounts to solving
equations between permutation images. The extension theorem
will let us solve them one kernel orbit at a time.

\begin{lemma}[Correcting the generators]\label{lem:repair}
Let $F$ be an explicit permutation group. For each $i$ let
$l_i,r_i:F\to\Sym(X_i)$ be homomorphisms given on generators
and $x_i\in\Sym(X_i)$. Put
\begin{equation}\label{eq:repairequation}
 S=\{f\in F:l_i(f)x_i r_i(f)^{-1}=1\ \forall i\},\qquad
 A=\{f\in F:l_i(f)=r_i(f)\ \forall i\}.
\end{equation}
In polynomial bit time we can return $S$ as a coset or
empty and generators for $A$, or report $\abort$. In any
order of the equations completion is guaranteed if
\begin{equation}\label{eq:fullright}
                           r_i(A)=r_i(F)\qquad\text{for all }i.
\end{equation}
\end{lemma}

Why do the individual images suffice? For the next equation
with maps $l,r$, let $D$ be the group satisfying the previous
homogeneous equations. We correct each generator $u$ of $D$
by finding $b\in D\cap\ker r$ with $l(b)=r(u)l(u)^{-1}$.
By \eqref{eq:fullright} there exists $a\in A$ with $r(a)=r(u)$,
so $au^{-1}$ is one such correction. \secref{sec:repairproof}
gives the full argument, including the inhomogeneous case.

Equality of tuple orbits would be insufficient here. For the two
projections from $F=\Alt(b)\times\Sym(b)$ and $x=1$, the groups
$r(A)$ and $r(F)$ agree on orbits of tuples of length at most $b-2$.
An odd right image still cannot be corrected by $\Alt(b)$.

\subsection{A system of equations at a fixed matrix}
\label{sec:fixedglue}

Suppose all common tests returned $H$ and the tables are frozen.
Fix $X,X'$, $h\in H$ and a lift $a\in G$ of $h$.
Index windows by their \emph{target} names and put
\begin{align}
 C_W(h)&=M_{h^{-1}W}^{d+1;X,X'}(h)=B_W x_W,\qquad
                 x_W:Y_{h^{-1}W}\longrightarrow Y_W,
                                                   \label{eq:gluecoset}\\
 B_W&=M_W^{d+1;X',X'}(1),\qquad
 A_{\rm loc}=\{k\in K:k|_{Y_W}\in B_W\text{ for every }W\}. \label{eq:gluegroup}
\end{align}
The common tests give nonemptiness and the groupoid law gives
the coset identity. We compute each fiber by lifting $h$ and
taking the matrix kernel in the target root group.

Take $F=K\times\prod_W B_W$ in the original faithful
representation of $K$ and separate copies of the window
domains. Write $e_W=x_W(a|_{Y_{h^{-1}W}})^{-1}$. It preserves
each $K$-orbit in the target window, as does $B_W$. For each
whole $K$-orbit $\Delta\subseteq Y_W$ impose one equation
of \eqref{eq:repairequation} using
\begin{equation}\label{eq:gluemaps}
 l_{W,\Delta}(k,(b_V)_V)=k|_\Delta,\quad
 r_{W,\Delta}(k,(b_V)_V)=b_W|_\Delta,\quad
 x_{W,\Delta}=e_W^{-1}|_\Delta .
\end{equation}
The equations say precisely $k|_{Y_W}=b_W e_W$, or equivalently
that $ka$ satisfies all the local cosets. The same $b_W$
is used for every orbit of a given window, and the same $k$
for all windows. Given $k$, the $b_W$ are unique. Projecting
the homogeneous group onto $K$ gives $A_{\rm loc}$. Condition
\eqref{eq:fullright} now reads
\begin{equation}\label{eq:glueexact}
                    A_{\rm loc}|_\Delta=B_W|_\Delta
                                   \qquad(\Delta\subseteq Y_W).
\end{equation}

\begin{example}[The whole window need not extend]
Let $K=C_2^3$ flip three two-point parts. Require equal bits in
windows $\{1,2\}$ and $\{2,3\}$, and allow both bits independently
in $\{1,3\}$. The global group consists of simultaneous flips.
It has full image on each part, as in \eqref{eq:glueexact}, yet
two choices on $\{1,3\}$ have no global extension.
\end{example}

\subsection{The permutation image on a kernel orbit}\label{sec:gluesuccess}

Let $A_*=\Stab_K(X')$ for the \emph{original} target tables.
Every true solution at any $h$ survives all added tests and
supplies witnesses at every node. In particular $A_*\le A_{\rm loc}$.

\begin{proposition}\label{prop:glue}
Assume the action and tables satisfy the hypotheses of
\thmref{thm:uniformextension} with $r_0\ge t$, where $t$ bounds
the support width of one name in each factor. Let $m\ge m_0$,
$d\ge d_*$ and let the window family satisfy \eqref{eq:windowcover}
at width $w_0\ge\max(u_*,2D_1t)$. Suppose the original tables
have arity at most $D_1$, all common matrix tests return $H$
and the pair partition stabilizes.
For every $W$ and every $K$-orbit $\Delta\subseteq Y_W$ we have
$B_W|_\Delta=A_*|_\Delta$. For each $h\in H$, the elements $ka$
obtained from solutions of \eqref{eq:repairequation} with data
\eqref{eq:gluemaps} are exactly the original transporters at $h$,
and $A_{\rm loc}=A_*$.
\end{proposition}
\begin{figure}[!htbp]
\centering
\pdfbookmark[3]{Figure 2. Retaining the permutation on one orbit}{orbit-figure}%
\phantomsection\label{orbit:start}%
\begin{tikzpicture}[x=1pt,y=1pt,>=latex,
     every node/.style={inner sep=1.5pt,outer sep=1pt},
     lift edge/.style={->,line width=.7pt,draw=black!72}]
  \fill[black!4] (60,0) ellipse (62 and 37);
  \draw[draw=proofink,line width=.8pt] (134,0) ellipse (68 and 37);
  \filldraw[fill=proofink!14,draw=proofink,line width=.7pt]
     (120,0) ellipse (40 and 21);
  \draw[draw=black!82,dashed,line width=.85pt] (60,0) ellipse (62 and 37);
  \fill[proofink] (98,0) ellipse (13 and 11);
  \node[text=white] at (98,0) {$\Delta$};
  \node at (32,0) {$Y_W$};
  \node at (180,0) {$Y_V$};
  \node at (140,0) {$Z(P)$};
  \node (local)  at (263,31)  {$x\in B_W$};
  \node (child)  at (263,0)   {$y\in M_V^{d;X',X'}(1)$};
  \node (global) at (263,-31) {$z\in A_*$};
  \draw[lift edge] (local.south) -- (child.north);
  \draw[lift edge] (child.south) -- (global.north);
  \node[anchor=west] at (287,19) {$x=y$ on $Y_W\cap Y_V$};
  \node[anchor=west] at (287,-18) {$y=z$ on $Z(P)$};
\end{tikzpicture}
\caption{Retaining one orbit in \propref{prop:glue}.
For every $x$ we can choose $y$ and then $z$ so that
$x|_\Delta=y|_\Delta=z|_\Delta$, even when $Z(P)$ extends
beyond $Y_W$.}
\label{fig:orbit}
\end{figure}
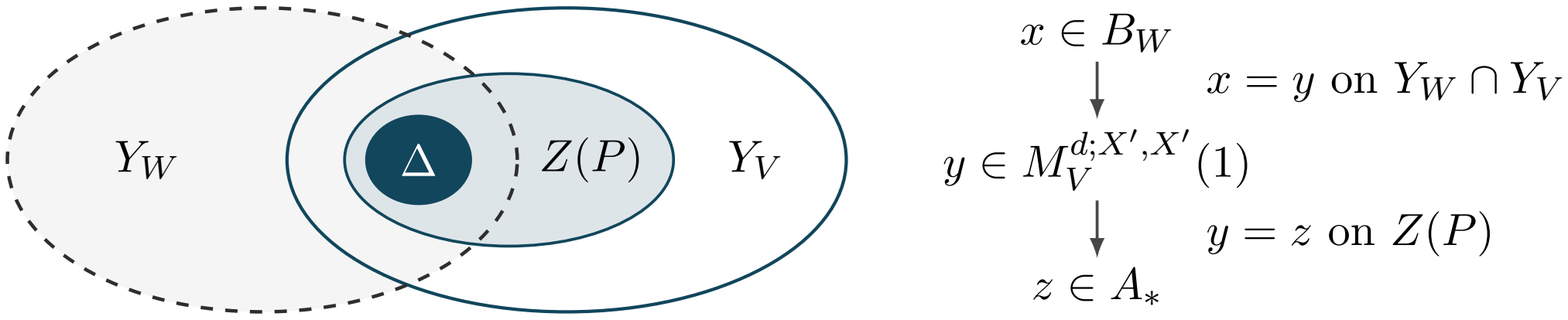

\begin{proof}
Fix $W$ and $\Delta\subseteq Y_W$. Since $f$ is constant
on $\Delta$, take supports $P$ for this one value of $f$
and find $V$ with
\[
                         \Delta\subseteq Z(P)\subseteq Y_V .
\]
As \hyperref[orbit:start]{Figure~\ref*{fig:orbit}} illustrates,
$Z(P)$ need not lie in $Y_W$. Each $x\in B_W$ has a child
$y\in M_V^{d;X',X'}(1)$ agreeing on the entire intersection
and hence on $\Delta$. By \eqref{eq:retained} on $V,Z(P)$ there
is $z\in A_*$ agreeing with $y$ on $Z(P)$. In particular
$x|_\Delta=y|_\Delta=z|_\Delta$. This gives
\begin{equation}\label{eq:wholeorbit}
 B_W|_\Delta\ \le\ A_*|_\Delta\ \le\ A_{\rm loc}|_\Delta\ \le\ B_W|_\Delta .
\end{equation}
This is the whole permutation image required in
\eqref{eq:glueexact}. The extra edge and the same-endpoint
assertion of \eqref{eq:retained} are both used here.

In fact $A_{\rm loc}=A_*$ for this choice. Every original position
has its actual points together in a window by \eqref{eq:tuplewindow}.
Its index is transported by the same matrix and the local
root tests every index layer. Thus every $k\in A_{\rm loc}$ preserves
each original entry. For a source tuple in window $U$ use
the target index $W=hU$ in \eqref{eq:gluecoset} to see that
every reconstructed $ka$ satisfies the comparison as well.
The reverse implications held throughout. Existence at
each required parameter follows separately from
\thmref{thm:uniformextension}(i).
\end{proof}

\lead{Verification for arbitrary trial parameters}
First compute $A_{\rm loc}$ for the target at matrix one and check
its generators on the original colors. Since $A_*\le A_{\rm loc}$,
success implies equality. Next compute a representative
across inputs at matrix one and a target lift for each
generator of $H$. Check the recovered elements on the
original colors and matrices. A missing coset, failed
\eqref{eq:repairtest} or failed lift or generator test gives
$\abort$. On success apply \lemref{lem:projection}. The kernel
test is essential even if all generators lift, as shown by
Example~\ref{ex:smallwindow}.

The degree used for $F$ adds only $\sum_W|Y_W|$ points
to the representation of $K$, with at most $|\calW||Y|$
equations. Use at most two plus the compressed generator
count of $H$ fixed-matrix computations. For the algorithmic
window families satisfying \eqref{eq:axisbound} this takes
$2^{O_\Lambda(m)}$ bit time on the compressed data and issues
no further requests.

\section{Matrix transporters}\label{sec:matrixmain}

The common matrix test \eqref{eq:commonparameter} may involve
objects whose orbits are too large to list. What we know for
each pair of objects is the coset carrying one to the other.
Part (iii) below accepts precisely this information. The proof
reduces it to comparisons of explicit colorings in part (i),
using part (ii) to impose several conditions at once.

\begin{theorem}[Matrix comparison]\label{thm:matrix}
Fix a finite set of primes $\calP$ and constants in the size
bounds below. Let $m\ge1$ and let paired generators specify
a jointly faithful matrix group
\[
               H\le\prod_{p\in\calP}\GL_{d_p}(p),\qquad
                                    \sum_p d_p\le C_H m .
\]
With input bit length $I$, the following problems admit deterministic
algorithms returning emptiness or a representative and generators
of the full target group in bit time
\begin{equation}\label{eq:matrixtime}
                   2^{O(m^{127/64})}(1+I)^{O(1)} .
\end{equation}
\begin{enumerate}
\item Compare named colors on an explicit $H$-set, each orbit
of size at most $2^{O(m^{5/3})}$.
\item Intersect two subgroup cosets in the same matrix environment.
Also, for homomorphisms $l,r:H\to\Sym(Y)$ specified on generators
and permutations $x,y$ of $Y$ with $\log(2+|Y|)=O(m^{5/3})$,
find all $g$ such that $l(g)x r(g)^{-1}=y$.
\item Compare sections over moving labels, or unordered multisets
of objects, with at most $N$ occurrences per input per batch
and $\log(2+N)=O(m^{3/2})$. For each pair of occurring objects
in a batch, within and across inputs, the actual one-object
transporter coset in $H$ is supplied. The possible object orbit
need not be listed. In a section the values belong to disjoint
fibers mapping equivariantly to the labels. A single-object
comparison includes this label condition, so the required
equations are $g x_i=y_{gi}$ for all labels $i$.
\end{enumerate}
Multiple batches are required simultaneously.
\end{theorem}

\begin{proof}
The necessary results on matrix algebras and the reductions of the
other input forms to one explicit comparison are proved in
\partref{part:linear}. If $\calP$ is empty we adjoin a trivial
factor over $\FF_2$.

First assume $\log(2+|\Omega|)=O(m^{5/3})$. Work throughout in
the padded representation \eqref{eq:fixedmatrix}, containing
each natural module, its dual and a trivial summand. Write $M$
for its total prime-field dimension, $A_0=\max_p\log p$,
$D=\floor{M^{1/64}}$, $C=\floor{M^{3/64}}$ and
$w=\floor{M^{55/64}}$. Thus $M=\Theta(m)$. For $L\le H$ let
$\Psi(L)\le M$ count the total dimension of the nontrivial
composition factors, with multiplicities. For each distinct
simple type, including the trivial one, let $M_i$ and $r_i$
be its dimensions over the prime field and its endomorphism
field. Then $\Phi(L)=\sum_i(M_i^2+r_i^2)\le2M^2$. Both quantities
are nonincreasing under restriction by \lemref{lem:dimensions}.

At a node $Lc$ compare the source translated by $c$ with the
original target in $L$. With $a=M/D$, \thmref{thm:structure}
either gives a proper subgroup $L'$ or a classical quotient
$\rho:L\onto Q$. In the former case branch over the right cosets
of $L'$ in $L$. In the latter, \thmref{thm:fibre} either solves
the comparison or gives $s\in L$ and two vector tables such that
every solution $g\in L$ carries the first table to the second
through $\rho(gs^{-1})$. The elementary subgroup $E\le Q$ of
\eqref{eq:classquot} does not preserve the target table. The
arity $O(m^{73/96})$ lies within the $\Theta(M^{51/64})$
threshold of \thmref{thm:vector} for sufficiently large $m$.

Except for a proved mismatch, the latter theorem gives a target
object $O$ and a list of possible preimages $O_s$. First fix
$L'=\rho^{-1}(\Stab_Q(O))$. For each nonempty transporter
from $O_s$ to $O$ in $Q$, lift one representative to $\tilde x$.
Recurse on $L'\tilde x s c$ with the original colors. These cosets
cover all solutions, so \eqref{eq:cover} recovers the answer.
The constructions and strict descent, including the case of
a single quadratic refinement, are proved in \secref{sec:directmatrix}.

For a subgroup restriction put $b=[L:L']$. Otherwise count all
listed preimages in $b$, including each empty transporter as a
terminal child. By \eqref{eq:smallcharge},
\eqref{eq:orbitcharge} and \eqref{eq:failedoption}, for $b>0$,
\[
 \log b\le
   \frac{A_0 M}{D}\big(\Psi(L)-\Psi(L')\big)
    +\frac{24A_0D^2}{C}\big(\Phi(L)-\Phi(L')\big).
\]
For a quadratic refinement $b=1$. For a color table the estimate
uses only the target subgroup, even when all transporters are empty.
In particular it requires no bound on the index of that subgroup
in terms of the list size. Along each path the sum is at most
\begin{equation}\label{eq:allmatrixcost}
                A_0M^2/D+48A_0M^2D^2/C=O(M^{127/64}).
\end{equation}
Dividing mass equally over listed children bounds the number of
leaves by two raised to this bound. The depth is at most
$1+\log|H|=O(1+M^2)$. Recomputing from the original data and
the compressed $L,c$ costs $2^{O(Mw)}(1+I)^{O(1)}$ per node and
per issued child, including the delay per coset. Since
$Mw\le M^{119/64}$ this proves \eqref{eq:matrixtime} in the
explicit case. The reductions in \secref{sec:othermatrix} use
this case with only a constant factor increase in dimension
and $O(m^{11/6})$ additional logarithmic branching cost.
The finite-input procedure is given in \secref{sec:finitechecks}.
\end{proof}

\section{The graph isomorphism algorithm}\label{sec:state}

We now construct the actions used in the preceding sections.
A \emph{round} keeps one representation of the group so that
successive restrictions can be compared. Several rounds can form a
\emph{segment}, which ends when we switch to a new label set and
discard the matrices.

After handling unequal orders and $n\le1$ directly, identify both
vertex sets with $V=[n]$. Compare the adjacency functions on
$\Omega=V^2$ under the diagonal action of $G=\Sym(V)$. This
action on $N=n^2$ positions is faithful, so its answer determines
the vertex maps uniquely.

An auxiliary mode compares strings on any explicit set of $N$
positions under a given permutation group, introducing no matrices.
Its time bound assumes a compressed group and jointly numbered
colors. For arbitrary inputs, reading, compression and output add
a polynomial in the input length. Both modes set $L=\ceil{\log(N+2)}$.

\lead{Positions and axes}
We compare colors on positions but find smaller group actions
by projecting onto individual coordinates. We call the image
of such an equivariant projection, with its action, an \emph{axis}.
In an ordinary comparison the positions of a fixed kind form an
invariant subset of
\begin{equation}\label{eq:indexed}
             J\times Y_1\times\cdots\times Y_e,\qquad
                      1\le e\le D_1=144 .
\end{equation}
Here $G\onto H$ is a given matrix action and $J$ an explicit $H$-set.
An element $a\in G$ sends $(j,z_1,\ldots,z_e)$ to
$(\pi(a)j,az_1,\ldots,az_e)$. The axes are the projections onto
the $Y_i$, restricted to the points used. They may have labeled
copies. There may be several kinds which never mix. At the root
one may take $\Omega$ itself as a single axis and $J$ a singleton.
We start with $H=1$.

Fixing a point can still exchange colors at two indices moved
by a matrix. We therefore use \emph{full positions}, including $j$,
for transitivity, colors, division of work by orbit size and records
of regions already read. Only axis sizes, axis partitions and tuples
of part names omit $j$. Each comparison for one tuple includes all
its index layers.

At entry to an ordinary round we take the common image on the
actual axes and the matrices. It acts on all positions because the
matrices determine the index action, although the action on positions
alone can have a kernel. All later subgroups and recorded actions
refer to this entry representation. A calculation on a smaller
image must restore the full kernel on return.

\lead{Towers}
On a transitive position domain each axis is transitive. Maintain
an invariant partition tower from one block to singletons. Each
strict interval has a relative degree $b_i\ge2$ and a bound
$2\le c_i\le b_i$ on $a$ of the action of a parent block stabilizer
on its children. Transitivity makes these data independent of the
parent. The product of the $b_i$ is the axis size. By
\eqref{eq:asection} the action on the axis has $a$ at most the
maximum of the $c_i$ and two. Indeed the kernel at each level embeds,
on the next level, in a product of the indicated block actions.
Initially there is one interval with $c_i=b_i$ on a nonsingleton
axis.

On passing to a subgroup orbit intersect the old blocks with the
new orbit, deleting repetitions. An element preserving a nonempty
slice of a block must preserve that block. Each new interval
therefore inherits its old bound, capped at the new relative degree.
An inserted level inherits the old bound on both sides, again capped
at the degrees, by the subgroup and quotient rules. Refine the top
interval until the action on its children is primitive. We call that
action the \emph{top action}.

\lead{Directions}
Some intermediate problems ask whether translations on many
parallel affine lines can be realized simultaneously. To keep the
common slope visible, a direction comparison begins on the entire set
\begin{equation}\label{eq:direction}
 \calD\times I_0\times\FF_s,\qquad
 (d,i,z)\longmapsto
       (ad,\pi(a)i,\alpha_{a,d}z+c_{a,d,i}),
 \qquad \alpha_{a,d}\in\FF_s^\times ,
\end{equation}
where $s$ is prime and $I_0$ is a nonempty $H$-set. The slope is
independent of $i$. There is no further index. Only $\calD$ carries
a tower. A restricted position set can meet a line in a proper
subset. The direction and index can still be read from every point.

In a direction round retain the joint image on the full entry
positions $\Omega_0=\calD\times I_0\times\FF_s$ and the matrices
throughout the round. Use the projection to $\calD$ only to
maintain the tower. Keep the scalar action on all subsequent
restrictions. For example, with one direction, one index and
$H=1$, a translation of $\FF_3$ can move a mark from zero to
one while acting trivially on both the direction and the matrix.

\subsection{Parameters and changes of domain}\label{sec:levels}

Some parameters are fixed at the root and others change when a
new action is encountered. \hyperref[scales:start]{Table~\ref*{tab:scales}}
summarizes their dependence. At the root set
\begin{equation}\label{eq:globals}
 \begin{gathered}
 E=160,\quad \zeta=10^{-4},\qquad
 a_0=1,\quad a_{i+1}=2^{a_i},\quad
 g=\max\{2,\min\{i:a_i\ge L\}\},\\
 k=g^2,\qquad T_1=2^{\ceil{L/g}},\qquad
 w=\begin{cases}
 \ceil{\delta L}&\text{in graph mode},\\
 2EL&\text{in auxiliary string mode}.
 \end{cases}
 \end{gathered}
\end{equation}
The trial supplies a rational $\delta\in(0,1)$. These numbers are
fixed throughout the search tree. Each auxiliary computation has
its own $L$ and tree. In the analysis $g$ denotes the integer in
\eqref{eq:globals}, though in group arguments it can denote a group element.

\begin{definition}[Segments and rounds]\label{def:segments}
A \emph{segment} starts with no matrices. Its scale $p$ is $N$
at the root and the number of labels at a subsequent change of
domain. It has at most $p^E$ initial positions. At entry either
\begin{enumerate}
\item there are at most $D_1$ actual coordinates, each on at most
$p$ points, with fixed kinds, or
\item $a(G)\le p^{1-\zeta}$, and the positions themselves form a
single axis.
\end{enumerate}
The root has the first specification. A segment issued on $t$ labels
will also have a bound $d$ on $a$ specified by the issuing call.

A \emph{round} begins with an ordinary comparison or a direction
comparison. Its budget $u$ is the largest initial axis size in the
ordinary case, and $s|\calD|$ in the direction case. Do not recompute
$u$ inside the round. A \emph{restart} enters another round within the
same segment. The matrices can persist, and the history of alternating
comparisons starts afresh. A change of domain instead starts a new
segment. A call on an independent smaller string in auxiliary mode
is charged as direct work, outside both counts.
\end{definition}

At the start of each round write $\Omega_0$ for its set of
positions and put
\begin{equation}\label{eq:roundnumbers}
 y=\max\{L,\ceil{\log(|\Omega_0|+2)}\},\qquad
 T=\ceil{y\sqrt{\ceil{\log(y+2)}}}.
\end{equation}
The registers, history and numbers $y,T,u$ belong to this round.
They are local to the current path. Sequential computations initiated
by the same parent use each other's \emph{answers} where required.
In counting paths they are siblings.

\lead{The trial table}
A graph trial contains $\delta$ and two lists indexed by the total
number $i$ of restarts so far, including zero. One list gives
$0<\kappa_i<1$ and a sequence of pairs (width, depth), the other
$0<\kappa_i^{\rm line}<1$ and a sequence of widths. The inner index
counts window edges within a single comparison of named parts, or
within a single comparison of lines. It begins at zero. Restricting
the matrices and continuing on the original comparison preserves
this index. A change of domain preserves the total restart count.
We encode a table by a finite sequence of length-delimited integers
with rational entries given by numerators and positive denominators.
An invalid or missing entry permits $\abort$. No estimates for hidden
groups, ranks, or thresholds are read from this table.

\section[Primitive and alternating actions]{Primitive actions and alternating sections}\label{sec:round}

The search has to decide when to use a primitive action and when
to save it for a simultaneous lift. Saving an action is called
\emph{registration}. It costs no branching, and the action remains
available even if subsequent restrictions make it intransitive.

\begin{algorithmoutline}{alg:round}{A comparison within one round}
\emph{Input.} A subgroup $\Gamma$ in the entry representation,
colors $X,X'$ on the current domain $\Omega$, the matrix map,
towers, registrations and history. Keep the entry budget $u$ fixed.
\begin{enumerate}
\item On the empty domain return $\Gamma$. Process distinct kinds
and orbits successively, carrying forward the coset obtained so far.
\item On each transitive domain finish an ordinary round with
singleton axes by comparing the indices in the matrix image.
Finish a direction round with just one direction by \algref{alg:line}.
\item Find the eligible axes. If none remain, use
\algref{alg:restart}. Otherwise refine their top actions and
apply the registration rule below.
\item After a registration, mark the ordinary axes just registered
and repeat step 3, or lift immediately in a direction round.
If none was registered, choose an eligible axis with the largest
interval bound and apply \secref{sec:reductions} to its top.
\end{enumerate}
\emph{Return.} Restore full inverse images and merge the exact
branches to obtain $\Iso_\Gamma(X,X')$, empty or a coset $Br$.
An incomplete subcall aborts the trial.
\end{algorithmoutline}

\subsection{Orbit decomposition and selection of an action}\label{sec:chooseaxis}

The invariant in step 1 is that the accumulated coset consists
of \emph{all} maps matching the pieces processed so far. On
receiving $Br$ for one piece we translate the source by $r$ on
the entire domain and continue in $B$. The remaining pieces may
split further but stay disjoint. Coset restriction therefore proves
the invariant by induction. We can now assume the domain is
nonempty and transitive.

If only indices move, \thmref{thm:matrix}(i) followed by the
full inverse image gives the answer. Otherwise eligibility in an
ordinary round depends on its entry budget.
\begin{itemize}
\item If $u\le2^{3w}$, take every nonsingleton axis. There is no
registration or restart in this case.
\item If $u>2^{3w}$, take every unmarked axis of current size
strictly greater than $u2^{-w}$. If there is none, go to
\secref{sec:restart}.
\end{itemize}
With more than one direction left, the direction axis is eligible
precisely while its size exceeds $2^{-w}$ times its entry size.

Refine each eligible top to a primitive action $P$ of degree $b$.
The following primitive group facts are proved in
\thmref{thm:tops}. We can recognize and exhibit the coordinates
\begin{equation}\label{eq:johnson}
  \binom{[t]}{j}^{\,v_0},\qquad
  \Alt(t)^{v_0}\le P\le\Sym(t)\wr\Sym(v_0),\qquad
  t>1024,\quad 1\le j<t/4 .
\end{equation}
The factors act on subsets and the top group permutes the slots.
Check the coordinate bijection and both inclusions. If recognized,
tighten the top bound $c_i$ to at most $\max(t,v_0)$ by
\eqref{eq:asection}. Otherwise put $z=\log b,\ x=\log|P|$ and
tighten to at most $2+\ceil{x}$, which follows from order. In this
case $x\le C_M z^2$ for an absolute constant $C_M$. Every tightening
takes the minimum with the old bound. For $v_0=1$ in
\eqref{eq:johnson}, the resulting bound is exactly $t$ since the
image actually contains $\Alt(t)$.

\lead{Registration}
In a large ordinary round ($u>2^{3w}$) or a direction round,
register \emph{every} eligible top outside \eqref{eq:johnson}
satisfying
\begin{equation}\label{eq:register}
                       \log b>w,\qquad \log |P|>w^2 .
\end{equation}
Store the current block action $\phi_j$ paired with the round
entry representation. Later restrictions narrow its domain
and keep its original codomain. Mark the ordinary axis itself
for the rest of this round on the current path. The mark
persists on smaller orbits even when the top changes, so there
are at most $D_1$ registrations on the path in this round.

\lead{Selection}
When no new action is registered, maximize $c_i$ over \emph{all
intervals} of eligible axes, breaking ties by a fixed rule.
We act on the \emph{top} of the winning axis, even if a lower
interval attained the maximum. The lower interval then limits
how much the top can cost in a short round (\secref{sec:short}).

\subsection{Four reductions at a selected top}\label{sec:reductions}

Each continuation in this round returns to step~1 of \algref{alg:round}.
Restrict the towers to the current orbit before selecting another axis.

\begin{enumerate}
\item \textbf{Small primitive image.}
Outside \eqref{eq:johnson} enumerate the full top image, translate the
source with one lift for each element, and work in the top kernel.
Each new orbit on positions projects into a single top block. Thus
the chosen axis shrinks by at least a factor $b$.

\item \textbf{Several slots.}
In \eqref{eq:johnson} with $v_0>1$, choose a source slot, try every
possible target slot and use the corresponding cosets of its target
stabilizer. Insert the partition by the value in that target slot.
It is strictly intermediate because all slot values occur in all
combinations. The number of branches is at most $v_0$.

\item \textbf{One slot with $t\le T$.}
Fix a set of $\floor{t/2}$ source labels and try each image, at most
$2^t$ choices. In the full symmetric label group the transporter
is obtained by matching the two halves. Intersect by sign with the
actual image and take preimages. In a successful target stabilizer
the top bound becomes at most $\ceil{t/2}$ by
\eqref{eq:asection}.

\item \textbf{One slot with $t>T$.}
Use the records below. This reduction either completes the present
request or yields further comparisons on smaller groups or domains.
\end{enumerate}

The use of arbitrary choices on one side does not require them to
be canonical. In (ii) and (iii) we cover every image of the choice.
In (i) we cover the entire quotient.

\subsection{Records on twelve labels}\label{sec:records}

Following the local certificate method of Babai \cite{Babai}, we ask
which permutations of a small set of labels can be realized by
automorphisms. For each input and each twelve-set keep a record of
disjoint regions and their colors, shared by all orderings of the set.
Start with empty records.
For every ordered pair of injections of twelve labels, and both
choices of source and target input, keep the coset of all group
elements matching the ordered labels and their records. Initially
these are found by prescribing point images in the label action.
The two spare labels needed to adjust parity exist since $t>1024$.

At every stage a true solution takes each record to the record of
its image set. Indeed the next region will be defined equivariantly
from the current record stabilizers. A transporter between orderings
need only respect the corresponding records. In particular it can
fail to be a solution of the original problem.

\lead{Reading a relation}
Existence of a transporter gives an equivalence relation on the
two copies of the ordered injections, by composition and inverse.
Number its classes together on the two inputs. The numbers give
a necessary table on labels. For any such table a mismatch of
multiplicities, or incompatible constants, proves emptiness.
A table nonconstant in one equality pattern is handed to
\secref{sec:relationexit}, retaining that pattern. Otherwise all
orderings are mutually reachable. For a particular twelve-set let
$B$ be its setwise record stabilizer acting evenly on the twelve
labels and let $U$ be the pointwise kernel in $B$. These groups are
computed from the ordered transporters by combining reorderings.
Surjectivity gives $B/U\simeq\Alt(12)$. We use $B$ to select
a region, not as the group in which the next coloring is solved.

\lead{A certificate of automorphisms}
Write $W$ for the read region of this record and $\Omega$ for the
current domain. If $B_{(\Omega\setminus W)}$ maps onto $\Alt(12)$,
the same holds at every twelve-set by conjugation. Here parentheses
indicate pointwise stabilizers. On the target, let $F$ be generated
by all these groups. Each of their elements preserves the colors
on $W$ and fixes all other positions. Thus $F$ preserves the target.
Its label image is transitive on ordered injections of length nine.
Indeed one can replace one entry while keeping the other eight, using
a twelve-set containing the old and new entries and two more labels
to adjust parity. Such replacements connect all injections, using
a spare label to break a cycle. By \lemref{lem:nine} the image
contains $\Alt(t)$.

For each allowed parity choose one label permutation in the actual
image and one lift. Continue in the kernel on \emph{all} labels.
Every genuine solution can be left multiplied by an element of $F$
to lie in one of these at most two cosets. Apply the version of
\eqref{eq:cover} with $F$. Each ensuing orbit lies over one block
of the chosen axis. In particular solving only the even branch
without a check on the other parity would be insufficient.

\lead{An increment}
Otherwise take the union $V'$ of the unread $B$-orbits $\Delta$
such that $B_{(\Delta)}\le U$. This union is nonempty. If it were
empty, each orbit kernel, normal in $B$, would have full image in
$B/U$. Their intersection would also have full image, since the
commutator of two such normal subgroups lies in their intersection
and has full image in the perfect quotient. This contradicts failure
of the certificate. Any record transporter conjugates the groups,
their kernels and these orbit tests to the corresponding ones at
the other end. This proves the promised equivariance of the new
regions.

Before reading $V'$, perform the history test of
\secref{sec:historycall} at every relevant orbit and point. In the
absence of an exit, compare the colors on the new regions for
every ordered pair of records, using the same old records for all
pairs. Starting from the old coset $Ur$,
translate the source by $r$, take one remaining target orbit
of the current subgroup at a time, and ask the current round to
compare its colors. Restore the full inverse image after each
comparison. For an answer $K'h$ in the current group replace that
group by $K'$ and the transport by $hr$. If the answer is empty
only this transporter set becomes empty. If successful, the final
coset matches the enlarged records exactly. Once all comparisons
finish, update every record simultaneously and repeat the relation test.

For a fixed pair of ordered injections with fixed input choices,
the target regions of these calls are disjoint, both within an
increment and over successive increments. Thus all calls of this
kind in the present record computation fall into at most
$4t^{24}$ families of disjoint target domains. The total number
of stages is at most $|\Omega|+1$. Recursive children issued while
forming the records are charged separately from the later exit.

\subsection{The history test}\label{sec:historycall}

Fix
\[
 \begin{aligned}
 c&=132,& C_s&=100\big((10^5(c+1)+3)c+2\big),\\
 r_0(t)&=\floor{\log(t/y)},&
 B_0(t)&=\floor{r_0(t)/(8c+16)},\\
 s_0(t)&=\ceil{C_s(1+y/r_0(t))}.&&
 \end{aligned}
\]
Require $r_0(t)>0$, $B_0(t)\ge1$ and $4s_0(t)+23\le t-2$.
For $t\ge T_1$ also require $4s_0(t)+23\le k$. An unmet
numerical guard gives $\abort$ in graph mode. The convention for
auxiliary mode is given below.

For each $\Delta$ selected above and each $x\in\Delta$, if
$|\Delta|<2^{-B_0(t)}|\Omega|$, record the shrinkage alone.
Otherwise apply \thmref{thm:hist} in \partref{part:history}.
The test can detect inconsistent necessary data, produce a nonconstant
necessary table of arity at most $4s_0(t)+23$, or admit the increment
and update a history. If a table is produced use
\secref{sec:relationexit}. Only commit a tentative history on a branch
entering the corresponding increment. Each sibling starts with the
old history. It is enough to store one history per possible surviving
target point.

Here are two reasons for keeping the full entry representation.
First, the history test may select an auxiliary action $Z$ using
earlier data at one end. Fix a reference ordered record $a$.
For every ordered record $v$ choose a transporter $t_v$ from $a$.
For $z$ in any tuple action of $Z$ give it, relative to $v$, the
name of the $U$-orbit of $t_v^{-1}z$, with $U$ taken at $a$.
This is well defined. For any genuine transporter $f$ of the original
inputs, $t_{fv}^{-1} f t_v\in U$ by preservation of the records.
The names are therefore common to both inputs. This argument uses
a single action of the common group on $Z$. A transporter between
two restrictions to a smaller domain must first be lifted with
its whole kernel.

Second, consider one path through the computation within the round.
A point surviving to the last nonempty domain also belongs to
each earlier target domain along the path. At each entered increment
there is a chain
\[
       G_{\rm current}\ \ge\ B\ \ge\ U\ \ge\ G_{\rm next}
\]
in the retained group. The kernel on $\Omega_0$ fixes the labels
and their records. Thus the indicated alternating quotient survives
projection to $\Omega_0$. For ordinary positions the labels are
determined from the point projections, which are themselves
determined by the full positions. For directions, the current
direction is determined by each position. In neither case can we
replace the full entry action by the latest active orbit and assume
that the same history is available.

By \thmref{thm:hist} the number of admitted changes with $B_0(t)\ge
\alpha$ is at most $2y/\alpha$ simultaneously for every $\alpha\ge1$.
Skipped changes with this property cost a factor $2^\alpha$ in
position size, hence number at most $y/\alpha$. Altogether
\begin{equation}\label{eq:incrementcount}
 \#\{\text{entered increments in this round with } B_0(t)\ge\alpha\}
       \ \le\ 3y/\alpha .
\end{equation}
The extra work of testing and forming the tables is
$2^{O(y+\log t(1+y/r_0(t)))}$ times a fixed polynomial in the
explicit input length. The test tables are temporary. A child
receives the retained action and the updated history it uses.

\subsection{A nonconstant relation on the labels}\label{sec:relationexit}

Choose an equality pattern on which the table is nonconstant.
Its positions are ordered injections of the distinct entries.
Every solution must match the table. The two size ranges below
differ in what we ask the recursive calls to solve. An intermediate
table can be matched in full. On a larger label set we solve
shorter relations and use the answers to cover the possible maps
on the original input.

\lead{Intermediate size, $T<t<T_1$}
Check
\begin{equation}\label{eq:smaller}
                E\ceil{L/g}+2\le\floor{L/2}.
\end{equation}
We compare the entire table in $\Sym(t)$ by \thmref{thm:mid}.
Fixing its coordinates in order gives a tower on injections
with relative degrees at most $t$. This allows the recursion of
\secref{sec:middle} to work within that tower and issue independent
string comparisons only on smaller inputs. For a table of size $s$,
\[
           \log(s+2)=O\bigl((1+y/r_0(t))\log t\bigr).
\]
Apart from a polynomial in the explicit length, the direct work
and the number of independent auxiliary string calls are bounded
by $2^{O(\log(s+2)\log(t+2))}$. Each such call is on at most
$t^E$ positions. Its logarithmic size is at most the left side of
\eqref{eq:smaller}.

Intersect a nonempty result with the actual label image by sign
and use the full preimage. The target stabilizer cannot contain
$\Alt(t)$ since the arity is at most $t-2$. Its order is less than
$t!/2$ since an index two subgroup of $\Sym(t)$ is $\Alt(t)$.
Tighten the top bound to at most $t-1$ and continue on the
original inputs.

\lead{Large size, $t\ge T_1$}
Apply \thmref{thm:labels} in \partref{part:relations}, using arity
bound $k=g^2$ and integer parameter $g$. Check its explicit
threshold $t\ge t_*$ and the arity conditions. Apart from an
early proof of emptiness without new segments, there are two
outcomes.
\begin{enumerate}
\item A necessary proper named partition or a system of nontrivial
equal-sized blocks. Use the full transporter of this structure,
intersect by sign, lift, and lower the top bound to at most $t-1$.
There is no change of domain. The bound follows because $\Alt(t)$
is primitive and transitive.
\item A bound $2\le d\le t2^{-g(k+1)}$ and a construction issuing
new comparisons, each starting a segment of scale $t$. Only these
calls change the domain within the search tree. They discard the
matrices while retaining $L$ and the total restart count. The calls
satisfy \defref{def:segments} and their groups have $a\le d$.
Using their exact answers the construction produces at most $t^k$
candidate cosets on the old labels. The number of new calls and
candidates together is at most
\begin{equation}\label{eq:labelcost}
                               t^{\log(t/d)/g}.
\end{equation}
They cost at most $t^{O(w_*)}(1+t^{\log(t/d)/g})$ in direct work,
even if every prefix fails and no candidates survive. In (i)
only the first factor is needed. The auxiliary numbers
$w_*,t_*$ are specified in \partref{part:relations}.
\end{enumerate}

In (ii) the union of the candidates covers every genuine solution
on the labels. Each candidate requires a prescribed prefix and the
\emph{full} comparison of a specified relation of arity at most
three. Intersect by sign and take preimages separately. Its group
on the chosen top has $a\le d$, so lower that interval's bound to
at most $d$. The group on the old positions may have a kernel on
the labels with arbitrarily large alternating sections. Continue
on the old input for \emph{each} candidate and merge only the true
answers. These continuations, unlike the calls that created the
list, stay in the current round.

\lead{Auxiliary string mode}
Here a missing necessary construction or a failed numerical guard
causes exhaustive search in the original group of this auxiliary
entry. The exhaustive search checks the actual input conditions.
We prove that for all sufficiently large $L$ the fallback is
unnecessary. Each independent string call within this mode is made
only after \eqref{eq:smaller}, so induction on $L$ applies. No new
trial table is used in this mode.

\section{Simultaneous lifting of primitive actions}\label{sec:transition}

At registration we postponed the choice of a permutation of the
blocks. We can now exploit the fact that every recorded action
comes from the same group. A simultaneous lift makes the kernel
orbits small on every active coordinate. The following theorem
compares colors on these orbits and specifies exactly what can be
passed to the next round. We use $m=L$ throughout. The source
condition is verified in \secref{sec:outersource}.

\subsection{The two comparisons on named parts}\label{sec:partinterface}
Suppose $G\onto H$ acts on a disjoint union of actual sets
$Y_\lambda$ and $H$ permutes their names. In an ordinary table a
point coordinate belongs to one part, so a position yields a tuple
of part names. The tuple omits the matrix index $j$. A direction
table uses parts $\calD_\lambda\times I_0\times\FF_s$ as in
\eqref{eq:direction}, with one name per part. Its directions include
the part name. Use the following size for a part, taking the maximum
with two:
\[
    |Y_\lambda|\quad\text{in an ordinary table},\qquad
    (s-1)|\calD_\lambda|\quad\text{in a direction table}.
\]
This convention allows us to work with nonzero differences on a
line without doubling the budget at every intersection.

\begin{theorem}[Comparison on named parts]\label{thm:internal}
Let $H\le\prod_{p\in\calP}\GL_{d_p}(p)$ as in
\thmref{thm:matrix}, with $\calP$ fixed and $\sum_p d_p\le C_Hm$.
The prime orders of explicit affine lines may vary with the input.
Fix $C_H$, the source parameters and bounds on the logarithms of the
explicit sizes and name orbit lengths divided by $m$. Suppose the action on
the full point set admits a source with these bounds and the point
and matrix actions are jointly faithful. Let $t_0$ bound the part sizes
just defined. Given any rational $\eta>0$, the following procedures
admit fixed choices of trial entries, working for all sufficiently
large $m$.
\begin{enumerate}
\item Compare all the colors in a task on named parts, allowing
calls out to ordinary or direction comparisons with one tuple of
names. Each call out has budget at most $2t_0$, at most $D_1$ actual
coordinates in an ordinary table, matrix group a subgroup of the
incoming one, and $a$ no greater than at entry. Its data have new
fixed bounds of the same kind, including a source.
\item For parts that are full lines of prime order, on which the
action between parts is by translations, compare nonconstant colorings
on all lines without calls out.
\end{enumerate}
The direct bit cost of either procedure and the number of calls
out in (i) are each at most
\begin{equation}\label{eq:internal}
                         2^{\eta m^2+O_\Lambda(m^{127/64})}.
\end{equation}
Direct cost excludes solving the requests issued to the outer
program. For any trial entries, each completed answer is exact
if the requests it uses return exact answers.
\end{theorem}

\begin{proof}
Split into orbits of tuples of part names, retaining all index
layers. A single tuple gives a request in (i). On a larger orbit
the reduction of \secref{sec:windowentry} either restricts the
matrix group, splits the orbit by a small block action, or
constructs the windows of \lemref{lem:axes}. In the last case
the root computation in \secref{sec:computeroots} gives the
cosets for \secref{sec:pairtable}. A proper common matrix
coset gives one continuation. At stabilization \propref{prop:glue}
and \lemref{lem:repair} provide the kernel and lifts in
\lemref{lem:projection}. For (ii), \secref{sec:lines} computes the
common parameter coset recursively. At a specified matrix the
translations are unique, so their simultaneous realization reduces
to membership in $l_Y(K)$ after removing a lift of that matrix.

Fix $M\le B_0m$ in \eqref{eq:fixedmatrix}. By
Theorems~\ref{thm:parts} and~\ref{thm:lines}, each procedure has
direct cost and request count bounded as in \eqref{eq:parttime}.
The term $A_0\kappa M^2$ in \eqref{eq:axescharge} is paid once
along a path, since every matrix restriction uses the same
representation. Taking $A_0B_0^2\kappa<\eta$ gives
\eqref{eq:internal}. The two theorems also give the stated
properties of the requests and correctness for arbitrary trial
entries. This argument assumes exact answers to requests and
places no time bound on solving them.
\end{proof}

\subsection{The last direction}\label{sec:oneline}

With just one direction, the slope in \eqref{eq:direction} is
common to all indices $i$. Fixing it leaves translations. A
nonconstant coloring of a prime line has no nonzero period, so
for a fixed matrix each required translation is unique if it
exists. It remains to decide whether they can all occur together.

\begin{algorithmoutline}{alg:line}{Finishing a direction round}
\emph{Input.} The current group and colors on the remaining
fibers of one direction, with the matrix action on their indices.
\begin{enumerate}
\item If every nonempty fiber is a singleton, compare the index
colors in the matrix image and return the full inverse image.
\item Otherwise branch over the image of the slope homomorphism.
Translate the source by a lift $a$ and work in the slope kernel.
\item Recompute $K=\ker\pi$. On its orbit names compare singleton
colors and full-line colorings up to translation as distinct kinds.
Pull back the matrix answer. Discard an empty answer. For a
pullback $Br$, translate the source by $r$ and continue in $B$.
\item Let $Y$ be the union of full-line $K$-orbits with nonconstant
target colors. If $Y$ is empty, set $C=B$ and $v=1$. Otherwise apply
\thmref{thm:internal}(ii) to the joint image of $B$ on $Y$ and
the matrices. On success take the full inverse image $Cv$ in $B$.
\end{enumerate}
\emph{Return.} Merge the cosets $Cvra$ of all successful branches
by \eqref{eq:cover}. No branch restarts.
\end{algorithmoutline}

To justify step 2, divide the image difference of two distinct
points in a fiber by their old difference. This reads the slope
even on a restricted domain. The regular action of $\FF_s^\times$
gives the kernel and at most $s-1$ cosets. In step 3 every
$K$-orbit is a singleton or a full line, since any nonzero
translation generates the additive group of the prime field.
Trying all $s$ shifts computes the color names. The comparison
solves all singletons and constant lines, leaving an invariant
union of nonconstant target lines with matching source types.
Projection in step 4 preserves the source by \lemref{lem:sourcerules}.
The last comparison therefore tests exactly the simultaneous
realizability still required.

\subsection{Lifting the registered actions together}\label{sec:restart}

At this point each ordinary axis is either small or has a
registered block action. In a direction round the number of
directions has fallen sufficiently or we have registered its top.
The new round must start with a smaller budget in either case.
We require $w\ge4$ for restarts.

Let $\Gamma$ be the current subgroup of the retained entry group.
For each registration $j$ there is a map to a primitive group
$P_j$ on $b_j$ blocks, now restricted to $\phi_j:\Gamma\to P_j$.
Write $z_j=\log b_j$. By \thmref{thm:tops}, outside
\eqref{eq:johnson} we can either establish
$\log|P_j|\le C z_j\log(z_j+2)$ or construct
\[
 N_j\triangleleft P_j,\qquad
 \widetilde N_j\le\GL_{\ell_j}(p_j),\qquad
 \rho_j:\widetilde N_j\onto N_j
\]
with abelian kernel, $\ell_j\log p_j\le C' z_j$, and
$\log[P_j:N_j]=O(z_j\log(z_j+2))$. Here $C,C'$ are absolute.
The small-order outcome at this step gives $\abort$. We will exclude
it for large inputs on a suitable trial. Verify every constructed
homomorphism and its image.

Set
\begin{equation}\label{eq:fiberlift}
 \begin{aligned}
 C_*&=\bigcap_j\phi_j^{-1}N_j,\\
 \Gamma^+&=\{(\gamma,(A_j))\in\Gamma\times\textstyle\prod_j\widetilde N_j:
                           \rho_j(A_j)=\phi_j(\gamma)\ \forall j\},\\
 \pi^+(\gamma,(A_j))&=(\pi\gamma,(A_j)).
 \end{aligned}
\end{equation}
With no registrations $C_*=\Gamma$ and no matrices are added.
Membership in each $N_j$ gives a test for $C_*$ and hence a coset
enumeration and generators. For each generator lift all its readings
together. Adjoining the independent kernels $\ker\rho_j$ then
generates $\Gamma^+$ by the fiber product argument of
\secref{sec:permutation}. In particular the first projection maps
onto $C_*$ and has abelian kernel. Thus
$a(\Gamma^+)=a(C_*)\le a(\Gamma)$. Use the actual image of $\pi^+$.
Its projection to an old factor can be proper.

\begin{algorithmoutline}{alg:restart}{A simultaneous lift at the end of a round}
\emph{Input.} The current $\Gamma$, positions and colors, the old
matrices and all registrations on this path in the current round.
\begin{enumerate}
\item In an ordinary round with no registrations, restart directly
on the joint image on current axes and matrices. Return the full
inverse image.
\item Otherwise form \eqref{eq:fiberlift}. For a direction round
use the current positions $(d,i,z)$ as one ordinary axis.
Let $q$ be the joint action of $\Gamma^+$ on the active axes and
all matrices.
\item For every coset $C_* r_\nu$ translate the source by $r_\nu$,
including its old indices. Compare on the parts given by orbits
of the new matrix kernel, using \thmref{thm:internal}(i).
Each outgoing request starts a new round in the same segment.
\end{enumerate}
\emph{Return.} For the answer $S_\nu$ in the joint image, take
$q^{-1}(S_\nu)$ before projecting to $\Gamma$. Restore $r_\nu$
on the right and merge the branches.
\end{algorithmoutline}

The old index action factors through forgetting the new matrices.
The first projection in \eqref{eq:fiberlift} identifies
\begin{equation}\label{eq:liftker}
            \ker\pi^+\ \simeq\
               \ker(\pi|_\Gamma)\cap\bigcap_j\ker\phi_j .
\end{equation}
Indeed all the $A_j$ must equal the identity. This identity
holds on the full representation, before any inactive points
are discarded.

\lead{Shrinking parts}
On a registered axis every orbit of the new matrix kernel lies in a single
old block, of size at most $u/b_j$, even if many old blocks have
left the active domain. Other ordinary axes have size at most
$u2^{-w}$. For a registered direction top, at most
$|\calD_{\rm in}|/b_j$ directions occur in a single orbit.
The kernel fixes $i$, so at most $s|\calD_{\rm in}|/b_j=u/b_j$
positions occur there. Without registration the number of directions
has already fallen by a factor at least $2^w$. This proves the
common bound $t_0=\max(2,u2^{-w})$. When this step is needed,
$u>2^w$.

Each request preserves the current matrix action on its new data.
One tuple of names in an ordinary table may still have many index
layers. Since a request has budget at most $2t_0$, both the direct
restart and every restart in step 3 satisfy
\begin{equation}\label{eq:restart}
           u_{\rm new}\le 4u2^{-w}\le u2^{-w/2}.
\end{equation}
The factor two between $s$ and $s-1$ was used only at the boundary
between an internal comparison and the next round.

\lead{Returning}
If the exact answer on the joint image in branch $\nu$ is $S_\nu$,
the original solution set is
\[
               \bigcup_\nu \operatorname{pr}_1(q^{-1}S_\nu)\,r_\nu .
\]
This follows because colors in $\Gamma^+$ depend only on the first
component and every element of $C_*$ has a lift. Taking the whole
inverse image first is essential. After solving all branches merge
as in \eqref{eq:cover}. The action recorded at a sibling is never
used in this formula.

\section{Analysis of the running time}\label{sec:budget}

We bound all branches of the search, including those issued by the
comparison on named parts. Throughout this section $T_\Lambda(L)$
denotes the worst bit cost of trial $\Lambda$ on equal-order graph
inputs of scale $L$, with value $1$ for an empty input class
and $+\infty$ if any such input lacks a complete answer.

\begin{theorem}[Composition]\label{thm:compose}
The auxiliary algorithm on compressed strings has deterministic
bit cost $2^{O(L^2)}$. There is an absolute constant $C$ such that
for every pair of rationals $0<\delta<1$ and $\eta>0$, there is a
finite trial table $\Lambda$ which succeeds on every sufficiently
large graph input, with
\begin{equation}\label{eq:composition}
 \log T_\Lambda(L)
   \le C\bigl(\delta+(R+1)\eta\bigr)L^2+o_\Lambda(L^2),
                  \qquad R=\ceil{2E/(\zeta\delta)} .
\end{equation}
The cost includes producing the full coset.
\end{theorem}

The proof occupies the remainder of this section. We first bound
the number of restarts on every path. This fixes the number of
parameter choices needed. We then bound the number of nodes by
distributing unit mass down the call tree and finally account for
the direct work at a node.

\subsection{The last label action of a segment}\label{sec:lastlabels}

Fix a path, possibly truncated. Earlier siblings used to specify
the chosen child are off this path. Count independent auxiliary
strings as direct work of the caller. An empty string is solved
immediately, so all segments considered below are nonempty.

For a segment of scale $p$, let $r$ be the label degree at the change
of domain actually taken on this path, or $1$ if the segment ends the
path. A continuation on a candidate at a label action does not count
as a change. Write $u_j$ for the entry budget of round $j$ within
the segment. Define
\[
               h_{\rm seg}=\log(p/r),\qquad s_j=\log(u_j/r).
\]
If $r>1$, the last top gives an $\Alt(r)$ section and $r\ge T_1$.
Every preceding retained group on this path in the segment has
$a\ge r$. Within a round we take subgroups and images, at
\eqref{eq:fiberlift} we also take an abelian extension, and the
requests of \thmref{thm:internal} do not increase $a$. The last
budget is at least $r$, since the last action is read on an axis
of degree at least $r$. For a direction round use the direction axis.
With $r=1$ the budget inequality is automatic.

For an entry of the first kind in \defref{def:segments}, $u_1\le p$
and hence $r\le p$. For the second kind $u_1\le p^E$ and
$r\le p^{1-\zeta}$, so $h_{\rm seg}\ge\zeta\log p$. Thus
\begin{equation}\label{eq:segments}
 \begin{gathered}
 s_j\ge0,\qquad s_j-s_{j+1}\ge w/2,\qquad
                s_1\le(E/\zeta) h_{\rm seg},\\
                  \sum_{\rm segments} h_{\rm seg}=\log N\le L .
 \end{gathered}
\end{equation}
The last equality follows from $p_{\rm next}=r$. The first change
can have $r=p$. It costs no restart in that segment.
In graph mode \eqref{eq:segments} bounds the total number of restarts
by $R$. In auxiliary mode $u_1\le 2^{EL}$, so there are no
registrations or restarts. Also
\begin{equation}\label{eq:truncatedlogs}
                  \sum_{\rm rounds}\min(w,s_j)\le3(E/\zeta)L .
\end{equation}
For each nonfinal round in a segment charge $w$ to
$2(s_j-s_{j+1})$. For the last use $s_j$ itself. Call a round
\emph{long} when $s_j\ge w/2$ and \emph{short} otherwise. There
are at most $6(E/\zeta)L/w$ long rounds. Each segment has at most
one short round, necessarily its last. In auxiliary mode all rounds
are short since $\log u_1\le E\log N<EL$.

If a change uses $t$ labels and bound $d$, the next change has label
degree $t'\le d$ by the same argument, with $t'=1$ if it is the last.
By \eqref{eq:labelcost} and its bound on $d$, the number $M_s$ of
segments and the logarithms paid for issuing the new calls satisfy
\begin{equation}\label{eq:changes}
 \begin{split}
 t'&\le d\le t\,2^{-g(k+1)},\\
 M_s&\le 2+L/(g(k+1)),\\
 \sum_{\rm changes}\frac{\log t\,\log(t/d)}g
       &\le L^2/g .
 \end{split}
\end{equation}
Indeed $t\le N$ and the successive differences
$\log t-\log t'$ telescope. These estimates run across all changes
of point set, even though the window parameters are selected within
one representation at a time.

\subsection{Uniform parameter bounds for a fixed trial}\label{sec:table}

For an internal comparison set $m=L$. We give entries for every
level $i=0,\ldots,R$, including the expense of producing all requests
made at level $R$. If a path attempts its $(R+1)$st restart, count
the edge \emph{and the entry budget it supplies} and stop before
executing its child. Use $r=1$ at this last segment. When describing
a prefix for the purpose of choosing bounds, substitute the exact
compressed answer for any earlier sibling whose computation would
pass the cutoff. This is a quantification over possible answers in
the issuing group. All size estimates hold for every representative
and every compressed generating set of the specified subgroup.
The algorithm itself computes these answers.

Before a new matrix action is required, the segment scales already
satisfy $p\le N$ by the relevant prefix of \eqref{eq:segments}.
Thus $\log u\le EL$ by \eqref{eq:restart}, and every registered
$z_j$ is at most $EL$. The small-order outcome in
\secref{sec:restart} would imply
\[
       w^2<\log|P_j|\le CEL\log(EL+2)<\delta^2 L^2\le w^2
\]
for large $L$, a contradiction. The refined bounds of
\thmref{thm:tops} give
\begin{equation}\label{eq:primcost}
 \log p_j\le 2(C'E/\delta)^2,\qquad
 \ell_j\log p_j\le C'EL,\qquad
 \log[\Gamma:C_*]\le\sum_j\log[P_j:N_j]\le D_1EL+O_\delta(1).
\end{equation}
There are at most $D_1$ registrations on a path in a round.
A new segment starts with no matrices. It follows that on the
truncated tree the matrix characteristics range over a fixed
finite set and total
matrix dimension is $O_\delta(L)$. The matrix group has log order
$O_\delta(L^2)$ and hence $a(H)<T_1$ for sufficiently large $L$
by order.

At level $i$ the graph root and every new segment have common data
and source bounds. Include the terminal requests of the previous
level and the direct restarts, which inherit bounds by restriction
and joint projection. Incorporate the new matrices of
\eqref{eq:primcost} before choosing the entries for the comparison
on named parts. Write $2^{C_i m}$ for a common bound on the sizes,
bit lengths and name orbit lengths. In \eqref{eq:structcharge} take
$A_0$ to bound the logarithms of the matrix characteristics and
$B_0$ to bound
$M/m$. These can be fixed using just the entry matrices.
Choose $\kappa_i\in(0,1)$ rational with
$A_0 B_0^2\kappa_i<\eta$. By \partref{part:windows}, on this
one representation there are at most
\[
                       1+\ceil{8C_i/\kappa_i}
\]
window edges on a path. Choose widths and depths for these edges
in order. Each choice uses only the current data bounds and
supplies the bounds for the next choice. A continuation on a
restricted matrix group retains the original input of the
comparison. Independently choose $\kappa_i^{\rm line}$ and the
corresponding widths on the incoming representations for the
last-direction case. This case has no requests to the next level.
Finally collect the bounds on all the actual requests to the
outer algorithm. They specify level $i+1$.

This process uses finitely many choices independent of $L$. We can
then require all dimension thresholds simultaneously. In particular
$L\le y\le C_\Lambda L$ in every round. Uniformly over these values,
\[
 T=\Theta_\Lambda(L\sqrt{\log L}),\quad
 B_0(T+1)\longrightarrow\infty,\quad T<T_1,\quad
 B_0(T_1)\ge L/(4(8c+16)g)
\]
for large $L$. In this display $B_0(t)$ is the history function
of \secref{sec:historycall}. For $t>T$ the arity bound is $o(t)$.
For $t\ge T_1$ it is $O_\Lambda(g)\le k$. The label thresholds
$t_*,w_*$ are bounded by four iterated exponentials of an absolute
constant times $g(g^2+50)$, hence both are at most $\sqrt L$
eventually. To see this, apply four successive logarithms to
$\sqrt L$ and use the tower definition of $g$ in
\eqref{eq:globals}. The resulting quantity dominates every fixed
power of $g$. All numerical guards thus succeed. The same argument
with absolute size bounds applies in auxiliary mode.

If the truncated edge were reached, \eqref{eq:segments} including its
new entry budget would give $(R+1)w/2\le (E/\zeta)L$. This contradicts
the definition of $R$. Therefore the table suffices for the whole
tree. Notice that we did not assign a width to the nonexistent
successor or use its running time to exclude the edge.

\subsection{The selected axis in a short round}
\label{sec:short}

Fix a short round with $s=\log(u/r)<w/2$ and $r>1$.
At every selection of an axis the selected tower has an interval
with $c_i\ge r$. To prove this, recall that the round is last in
its segment. No new lift \eqref{eq:fiberlift} occurs on the path
from selection to the change of domain. The group $F$ just before
the change is a subgroup of the retained current group $\Gamma$.
Its labels are read from a subset of the current positions $\Omega$.
An element of $F$ fixing $\Omega$ pointwise fixes these labels, so
the label action factors through $F^\Omega$. Thus
\[
                          a(\Gamma^\Omega)\ge r .
\]
It would be insufficient to know only $a(\Gamma)\ge r$, since
inactive points are still represented.

In the ordinary case $\Gamma^\Omega$ is a quotient of the common
image on the active axes and $H$. In the direction case the kernel
on all directions and matrices, in the joint action with positions,
acts through a product of subquotients of affine groups on lines.
It is solvable even on restricted lines. In both cases $a(H)<T_1\le r$
forces some actual axis to have $a\ge r$ by \eqref{eq:asection}.
Its tower has an interval with $c_i\ge r$.

For a registered ordinary axis the old top had
$c\le2+\ceil{C_M\log^2 b}<r$, and the other intervals had degrees
at most $u/b<r$ since $b>2^w$. Later restrictions and insertions do
not increase these bounds. An unregistered but ineligible ordinary
axis is either trivial or too small to have such an interval.
There is only one direction axis. Thus the maximum rule of
\secref{sec:chooseaxis} proves the assertion.

For each axis separately use the quantities
\begin{equation}\label{eq:towerbudget}
 \begin{aligned}
  \rho&=\sum_i(2\floor{\log b_i}-1),&
  Q&=\sum_i \log b_i\log c_i,\\
  \Pi&=\sum_i\log b_i\, f(\min(c_i,T)),&
  f(x)&=x/(1+\log x)\quad(x\ge2).
 \end{aligned}
\end{equation}
All three are nonincreasing. Indeed $f$ is increasing on this
interval, and a split preserves the product of degrees and caps both
new $c_i$ by the old one. Each strict insertion decreases $\rho$ by
at least one. We count costs as base-two logarithms of branching
factors.

\begin{lemma}\label{lem:roundcost}
Under the bounds of \secref{sec:table} for sufficiently large $L$,
fix a path and one axis in a short round, allowing $r=1$.
The logarithmic costs of enumerations outside \eqref{eq:johnson}, half splits,
slot choices together with certificates, and continuations on
candidate lists are bounded, respectively, by
\[
 C_Ms^2,\qquad 8s f(T),\qquad
 (2s+4)(1+\log(EL+2)),\qquad 2ELs/g+1+kEL.
\]
The bounds count steps realizing their indicated decrease. For
an intermediate increment we also have $\log t\le s$.
\end{lemma}

When $r>1$, an interval with $c_i\ge r$ remains available
at each selection. For example,
if the primitive top has bound less than $r$, an interval below
it has degree at least $r$. Enumerating that top consumes only
the excess over $\log r$. The analogous calculations for
$\rho,\Pi,Q$ are given in \secref{sec:towerproof}.

\subsection{Long rounds and total branching}\label{sec:mass}

For a long round we can spend the entire bound $\log u\le EL$
in \eqref{eq:towerbudget}, except for enumerations outside
\eqref{eq:johnson}. On an ordinary axis with $u\le2^{3w}$ the latter
cost at most $C_M(3w)^2$ by the decrease in axis size. For larger
ordinary rounds, or on a direction axis, selection requires current
size greater than the entry bound times $2^{-w}$. Use the entry
direction count for that axis. For enumerated tops with $\log b\le w$
the sum of $\log b$ before the last such step is at most $w$ and
the last adds at most $w$. Their cost is at most $2C_Mw^2$.
An enumerated top with $\log b>w$ has $\log|P|\le w^2$ by
\eqref{eq:register}. It occurs at most once on that axis since the
axis is too small afterwards. Registration itself causes no branching.

Thus, using at most $D_1$ axes in each round and
\eqref{eq:truncatedlogs}, the sum of log costs for all enumerations
outside \eqref{eq:johnson} is
\begin{equation}\label{eq:enumeration}
                        O(wL).
\end{equation}
The implicit constant depends only on $C_M,D_1,E,\zeta$. This
independence from the table is necessary for \eqref{eq:composition}.

On a long round the axis costs for halving, for slots and certificates,
and for continuing on candidates are, respectively, at most
$8EL f(T)$, $2EL(1+\log(EL+2))$, and $E^2L^2/g$. There are
$O_\delta(1)$ long rounds in graph mode and none in auxiliary mode.
For short rounds the sum of $s$ is $O(L)$ and there are at most
$M_s$ such rounds. Therefore the total halving cost is
$O_\Lambda(L\max f(T))=o_\Lambda(L^2)$, since $T=O_\Lambda(L\sqrt{\log L})$.
The slot and certificate cost is
$O_\Lambda((L+M_s)\log(L+2))=o_\Lambda(L^2)$. All continuations
on lists cost at most
\[
               O_\Lambda(L^2/g)+D_1(1+kEL)M_s=o_\Lambda(L^2)
\]
by \eqref{eq:changes}. In auxiliary mode \eqref{eq:enumeration}
is $O(L^2)$ and the other bounds use absolute constants.

\lead{Accounting for sequential calls}
A bound on branching at one node does not by itself pay for the
many recursive calls used to form a table. Give the root mass one.
Distribute at most each node's mass among its children according
to the following fractions. These fractions are used only for
counting and may be assigned after the calls return.

\begin{itemize}
\item For disjoint subdomains, including fixed kinds, use size
divided by parent size. If completed siblings change the group, the
subdomains entered are still disjoint. For enumerated choices divide
equally first.
\item In one record computation reserve $t^{-2}$ for all increment
calls. Divide this among at most $4t^{24}$ families, then use the
ratios of the target sizes to the current size in each family.
The remaining fraction is for the exit.
\item In case (ii) of \thmref{thm:labels}, let $F$ be the exit
fraction. Give each new segment $F/(2t^{\log(t/d)/g})$ and each
old-domain continuation $F/(2t^k)$. Discard unused shares even
when there is only one surviving candidate. The total is at most
$F$ by \eqref{eq:labelcost}. A certificate uses at most two equal
shares. In the intermediate case and in case (i), give the sole
continuation the full exit fraction. Independent smaller strings
are charged as direct work.
\item For a comparison on named parts divide equally over the entire
list of its outgoing requests across \emph{all} joint cosets. Use
the upper bound on the list size. A direct restart has one child.
\end{itemize}

Generation of a representative, translation, restoration and merging
for a branch are charged to that edge. Include a failed enumerated
choice as a leaf, if needed. If failure precedes the recorded decrease
in size or tower bound, only the last edge of a path can lack this
decrease. Its maximum extra cost is $O(w^2)$ for primitive enumeration,
$T$ for a half split, $1+\log(EL+2)$ for a slot or certificate, or
$1+kEL$ for a continuation. These fit \eqref{eq:enumeration} and the
lower order terms.

The preceding estimates cover the choices within steps. The following
are all remaining contributions to the logarithm of reciprocal mass.

\begin{enumerate}
\item Within a round the reciprocal position ratios multiply to at
most $|\Omega_0|$. At segment entries their total log cost is at most
$ELM_s=o(L^2)$. The other rounds number at most $R$ and each costs
$O_\Lambda(L)$. Changes of domain add at most $M_s+L^2/g$ by
\eqref{eq:changes}. By \eqref{eq:internal} and \eqref{eq:primcost},
the total list charge on crossing a restart is at most
$\eta L^2+O_\Lambda(L^{127/64})$. There are at most $R$ such
charges.

\item In addition to the position ratio, an increment costs at most
$30\log t$. For $t\ge T_1$, \eqref{eq:incrementcount} gives
$O_\Lambda(g)$ entered increments per round. As $\log t\le EL$
the sum is $O_\Lambda(gL(M_s+R))=o_\Lambda(L^2)$.
For $T<t<T_1$ there are at most $3y/B_0(T+1)$ per round.
Use $\log t\le s$ in short rounds and $\log t\le EL$ in long ones.
The sum over rounds of these latter bounds is $O_\Lambda(L)$.
Since $\max y=O_\Lambda(L)$ and $\min B_0(T+1)\to\infty$ the cost
is again $o_\Lambda(L^2)$.

\item An exit that is not an increment loses at most
$-\log(1-t^{-2})\le3/t^2$ from the reserved fraction. On any
continuation in the round it strictly lowers $c=t$ or removes the
interval. Keep interval identities under restriction, deleting
coincident levels, and give new identities on insertion. Each
interval therefore uses different values of $t>T$ and pays a total
$O(1/T)$. There are $O(D_1 EL)$ interval identities per round by
$\rho$. Even allowing a last exit the sum is
$O((M_s+R)D_1 EL/\min T)=o_\Lambda(L^2)$.
\end{enumerate}

Every path has depth $2^{O_\Lambda(L)}$ in this count. Within a
round, except for strict tower insertions and at most $D_1$
registrations, each proper step reduces the active domain or the
order of the retained group. An increment fixes the chosen ordered
labels pointwise in a group that could move them. A nonconstant
label exit strictly restricts the label action, or leaves the round.
The retained degree and log group order are $2^{O_\Lambda(L)}$.
Combine this with \eqref{eq:segments} and \eqref{eq:changes}.
At any depth the sum of masses is at most one. A bound $b$ on the
log reciprocal mass of each node therefore bounds the total number
of nodes by $2^{b+O_\Lambda(L)}$. This counts all the children of a
comparison even when one answer is needed to formulate the next.

\subsection{Direct work and smaller strings}\label{sec:directcost}

At each node the ordinary group operations, joint cosets,
representations and work per enumerated edge cost $2^{O_\Lambda(L)}$.
We retain the paired permutations for the history and resift
after each success, keeping only the first representative.
Counting both endpoints, injections of twelve labels, points and
update stages still gives $2^{O_\Lambda(L)}$.

\lead{Label tables}
For intermediate $t$ put $x=\log t$. The direct cost, including
the number of independent calls, has logarithm at most
\[
       O_\Lambda(L)+O\bigl(x(x+1)(1+y/r_0(t))\bigr)=o_\Lambda(L^2).
\]
Indeed $r_0(t)\ge x/3$ for $2\log y\le x\le L/g+1$, and
smaller $x$ costs $O_\Lambda(L\log^2(L+2))$ logarithmic units.
For large labels $w_*\le\sqrt L$ and $s_0(t)=O_\Lambda(g)$ give
$O(L^{3/2}+L^2/g)+O_\Lambda(L)$ including \eqref{eq:labelcost}.
Long tables stay local. Each call receives compressed group,
position and color data for its own action.

\lead{Independent strings}
Let $W(L)$ be one plus the worst auxiliary cost on compressed
inputs of logarithmic size at most $L$. The mass estimate covers
the current tree without matrices or restarts. Independent calls
have $L'\le E\ceil{L/g}+2\le\floor{L/2}$ by \eqref{eq:smaller},
so for large $L$ and absolute $C_2$,
\[
                \log W(L)\le C_2 L^2+\log W(\floor{L/2}).
\]
Exhaustive search covers bounded $L$. Summing the geometric
series gives $\log W(L)=O(L^2)$. Beyond the count above, the
largest independent call at a graph node adds only
$O((1+L/g)^2)=o(L^2)$ logarithmic units.

\lead{Matrices and parts}
Pure matrix leaves, singleton fibers and line types have explicit
length $2^{O_\Lambda(L)}$. By \thmref{thm:matrix}(i) the matrix tests
over all slopes together cost $2^{O_\Lambda(L^{127/64})}$. The direct work in
\thmref{thm:internal} adds at most $\eta L^2+o_\Lambda(L^2)$
logarithmic units including the joint cosets of \eqref{eq:primcost}.
The node count includes every outgoing request. Procedure (ii) issues none.

\lead{Total cost}
Two contributions can still be quadratic in $L$. Primitive
enumeration contributes $O(wL)$ by \eqref{eq:enumeration}.
The list of requests at a restart contributes $\eta L^2$ to
the logarithm of the node count, up to lower order terms.
There are at most $R$ such charges along a path. Multiplying
the node count by the largest direct cost of a node adds just
one more $\eta L^2$. Thus the logarithm of the total work is at most
\[
         O(wL)+(R+1)\eta L^2+o_\Lambda(L^2).
\]
Here $w=\ceil{\delta L}$ and the implicit constant in $O(wL)$ is
absolute. Each caller pays for copying compressed inputs and
restoring answers. All addressed records, including addresses and
the stack, have total length polynomial in the input length and
bits written. Simulating access by scans on a multitape machine
therefore raises the total cost to an absolute power \emph{once}.
This proves \thmref{thm:compose}.\hfill\qedsymbol

\section{Uniformity and correctness}\label{sec:uniform}

The table in \thmref{thm:compose} can depend on the desired
exponent. We do not need to compute it from that exponent, or
to recognize when the input is large enough for its guarantees.
It suffices to distinguish a completed computation from one
whose verification failed.

Only numerical parameters vary between trials. The verification
rules are fixed. We use integer comparisons for logarithmic
rounding, clear denominators for rational powers and square in
\eqref{eq:roundnumbers}. Increasing expressions can be capped at
the first value exceeding a test threshold, and the tower for $g$
at $L$. The masses, $a(G)$ and dimension thresholds used in the
asymptotic argument need never be computed.

\begin{lemma}[Soundness of a trial]\label{lem:trial}
For any choice of trial parameters, every completed answer is exact.
\end{lemma}
\begin{proof}
Induct on the finite call tree of a completed trial. The coset
rules of \secref{sec:rules} restore the full kernels. Solutions
preserve records by conjugation, history tests use actual
transporters in common actions, and label reductions cover all
preimages of the target data using full answers on short relations.
With exact child answers, \secref{sec:finitechecks} and
\thmref{thm:internal} justify the matrix and window steps. In
particular the window step verifies \eqref{eq:verify} on the
original data even when every matrix survives. A construction
failure triggers the prescribed exhaustive search or $\abort$.
Only a failed necessary condition or exhaustion of a complete
cover certifies emptiness.
\end{proof}

\begin{proof}[Proof of \thmref{thm:gi}]
Order binary strings by length, breaking ties lexicographically.
At stage $i\ge1$ run the first $i$ strings as trial tables from
scratch for $2^i$ steps each, including parsing. Give the same budget to enumerating
all vertex permutations and compressing the successes. This ensures
termination. Ignore timeouts and $\abort$, accepting the first
completed answer, which is exact by \lemref{lem:trial}.

If table $j$ gives a completed answer in $T_j$ steps, we finish by stage
$\max(1,j,\ceil{\log(1+T_j)})$. Including the input length $I$,
the cost of scheduling, copying and simulation is bounded by
\begin{equation}\label{eq:schedule}
                        2^{c j}(2+T_j+I)^c
\end{equation}
for an absolute $c$, since scheduling occurs only at the root
and costs polynomial time in $I$ and the stage budget. Unequal
orders are immediate. For the input class defining $T_\Lambda(L)$,
write $T_{\rm unif}(L)$ for the worst scheduled cost. We have
$\log(2+I)=O(L)$ and the table of \thmref{thm:compose} has a fixed
index for each $\delta,\eta$ before taking the limit. Hence
\[
   \limsup_{L\to\infty}\frac{\log T_{\rm unif}(L)}{L^2}
             \le cC\bigl(\delta+(R+1)\eta\bigr).
\]
Choose $\delta$ arbitrarily small and then $\eta$ arbitrarily small
for this $R$. The left side is independent of both, hence zero.
Since $L=\ceil{\log(n^2+2)}$, this gives the asserted bound.
The faithful root action of \secref{sec:state} recovers the
vertex permutation and generators of the full target group.
\end{proof}

\phantomsection\label{disc:scope}
\pdfbookmark[0]{Disclosure of generative AI use}{disclosure}
\section*{Disclosure of generative AI use}
We used our agent framework, which includes GPT-Astra and Gemini-Neon,
to help design the algorithm and develop and check the proofs.
This work included the common extension theorem, the comparison of
matrix actions and the analysis of the running time across changes
of domain. The agents also helped us search for counterexamples,
check references and write, revise and typeset the paper, including
the appendices.

\beginproofs
\ptitle{Permutation groups and locality}{part:search}{%
We specify the computational results used for permutation groups
and verify the source condition for the actions of
Sections~\ref{sec:state}--\ref{sec:transition}.}

\section{Computations in permutation representations}\label{sec:permutation}

All sets used by an algorithm are explicit unless an encoding is specified.
A permutation on $b$ points is a list of $b$ images. To handle several
actions use their disjoint union with the generator lists paired. A
matrix action on all vectors of its natural space is faithful and can
be used at the cost of its actual degree. We never list all elements
of a matrix group just to implement this representation.

We use the deterministic permutation group algorithms collected in
Luks and Miyazaki \cite[Theorem~3.1(i)--(x)]{LM}. They give orbits,
blocks, order, membership with a straight-line program, kernels and
inverse images for homomorphisms given on generators, and derived,
composition and chief series. The centralizer and intersection
operations for $G,N$ in part~(viii) require $G$ to normalize $N$.
An inverse image specified by generators in $P$ requires these to lie
in the actual image. Polynomial time throughout means polynomial in
all explicit degrees, the number of generators and the bit lengths of
their descriptions. Here are details of the uses that can affect the
cost or the result.

\lead{Compression and recovery of words}
Number the points from $1$ to $b$. Maintain a list of permutations.
At level $i$ the listed elements fixing $1,\ldots,i-1$ generate
a group $B_i$. Store the orbit of $i$ under $B_i$ and representatives
$r_x$ sending $i$ to $x$, obtained by breadth-first search, with
$r_i=1$. To sift an element fixing the earlier points, left multiply by
$r_x^{-1}$ if its image $x$ of $i$ is known. Otherwise add the
current remainder to the list and recompute the orbits. Each addition
strictly increases at least one orbit and decreases none. Thus at most
$b^2$ elements are added.

Sift all original generators and then, at each level, sift from level
$i+1$ the elements $r_{h x}^{-1}h r_x$ for generator edges at level
$i$, restarting the checks after an addition. A closed walk at $i$
is a product of these elements by inserting consecutive transports and
their inverses. Thus at termination $B_{i+1}=(B_i)_i$, the point
stabilizer. This gives exact membership and order. Traversing the
representatives level by level enumerates elements with polynomial
delay. Record inversions and products by pointers to existing nodes.
Evaluation of the same straight-line program in a paired representation
requires only one evaluation per node. After returning to a parent,
store the actual permutations there and compress. Expanding a
succession of straight-line programs into words would lose this bound.

\lead{Paired generators}
Given proposed images of generators, form the joint group. They
define a homomorphism if and only if the kernel on the source acts
trivially on the target. The kernel of a verified map is obtained by
fixing the target points. Lift a subgroup of the image by lifting each
of its generators and including that entire kernel. Lifting one further
representative handles a coset. In particular, for surjections
$q_i:G_i\onto P$, the group
\[
 G_1\times_P G_2=\{(a,b):q_1(a)=q_2(b)\}
\]
is generated by paired lifts of generators of $P$ and the two
independent kernels. This construction extends to a finite list and
does not require a homomorphic choice of representatives.

\lead{Indices and intersections}
With a membership test for $C\le G$, enumerate left cosets $gC$ by
breadth-first search, testing $g^{-1}h\in C$ to detect duplicates.
The new point stabilizer of $C$ is $C$ itself. Intersecting with any
later subgroup, or taking an inverse image in a group mapping to $G$,
now uses that point stabilizer. Inverting representatives gives right
cosets. This computation costs a polynomial in the actual index as
well as the original size. We will state separately when only the
cost per output representative can be afforded. Intersecting with a
group containing the alternating group on its entire label set uses
only the sign homomorphism. General permutation subgroup intersection
is not a primitive operation of the algorithm.

\lead{Blocks and normal subgroups}
Given a transitive action, for each pair of different points close the
pair under equivalence and generator images. If a proper invariant
partition exists, one of the closures is nontrivial and proper. Repeat
on the blocks until the top action is primitive. Every proper step
reduces the degree at least by half. For $1\ne R\triangleleft G$,
take the first nontrivial $R\cap G_i$ in an ascending chief series
of $G$. It injects onto $G_i/G_{i-1}$, since the intersection with
$G_{i-1}$ is trivial and its image is nontrivial and normal under $G$.
It is therefore minimal normal in $G$. For a minimal normal
subgroup $M=T^a$ of $P$ with $T$ nonabelian simple, the first
nontrivial term in a chief series of $M$ itself is an actual
simple factor. Its $P$-conjugates give all the factors by minimal
normality. All these intersections meet the
normalization requirement above.

\lead{External group theory}
We use the classification of finite simple groups, including
Schreier's theorem that the outer automorphism group of a finite
simple group is solvable \cite[Section~4.7]{DM}. Numerical bounds
and the constructive recognition input are given in
\partref{part:primitive}. The one use of a theorem on closures of
primitive groups is in \partref{part:windows}. The group and field
calculations below are exact. We charge for the elements and actions
we materialize, including any enlargement of the point set.

\section{Preservation of locality in the graph algorithm}\label{sec:outersource}

We describe explicitly what must be checked against the source
rules in \secref{sec:sourcerules}. At the graph root any permutation of
vertices is allowed. The two projections determine the action on
ordered pairs. Hence the source holds already there. Under restriction
it is enough that the new kernel, within the old kernel, be specified
by preservation of named relations of bounded arity on visible
points. Equivariantly determined new points can be added by their
defining relations. Use the maximum arity, since the same old element
has already been obtained on the entire visible set.

A block is determined by membership. In \eqref{eq:johnson} a slot is
determined by the equivalence of two whole values at that slot.
The equivalences differ since all combinations occur. Within each
slot the labels are determined by the distinct incidence columns of
the $j$-subsets. The corresponding defining relations can use the
slot values as intermediate points and have arity at most three.
All these point sets have size polynomial in the current degrees.
Orbit restrictions, the fixing of a top, a slot or a prefix,
and the two halves of a split use such relations or unary markings.
The even group at a record is used only to read. For an increment
the passed group fixes the indicated labels pointwise and preserves
the already read regions, their colors and the completed subproblems.
For a certificate it fixes all labels. Sign intersections merely
restrict a transporter to the original image. No local description
of an independently imposed parity condition is needed.

For the intermediate table with $t\le y^2$ keep the label set
visible as one whole block of polynomial size in $L$ (at most
$L^3$ eventually on a fixed trial). If $t>y^2$, then
$r_0(t)\ge(\log t)/3$ eventually. The table has $2^{O_\Lambda(L)}$
positions. Introduce the tuples by binary projections onto their
entries and add the colors. In the large-table reduction a
continuing branch prescribes points and requires the exact transporter
of an at most ternary table. The potentially longer working tables
do not define the group passed to a child. The new segments issued
by that reduction have independently verified sources, as shown
with their constructions in \partref{part:relations}.

In \eqref{eq:fiberlift} pull back the previous covering group,
keeping old block membership visible. By \eqref{eq:liftker} the
kernel on the old points is characterized simply by fixing all
registered blocks. In particular we never require the intermediate
group $C_*$ on the \emph{old} matrix action to have a source.
The old invisible normal subgroups can be paired with identity
matrices. Now take the joint image, hiding unused points. Orbit
names are determined by membership. In a direction problem, line
differences are determined by pairs of actual points. Slope one
can be imposed on the kernel by preservation of the differences
within each remaining fiber, since at least one fiber used to read
the slope has two points.

These checks persist after a completed comparison because its target
group is exactly the stabilizer of the specified visible data.
We re-establish the source from this description, not from a union
of branch groups. In auxiliary mode there are no uses of the source
property.

\section{Simultaneous equations on permutation images}\label{sec:repairproof}

\begin{proof}[Proof of \lemref{lem:repair}]
Let $D\ge A$ be the homogeneous group for a processed prefix,
initially $F$. At the next equation suppress $i$, and put
\[
        B=D\cap\ker r,\qquad J=l(B),\qquad
        D'=\{f\in D:l(f)=r(f)\}.
\]
For each generator $u$ of $D$ test
\begin{equation}\label{eq:repairtest}
                          r(u)l(u)^{-1}\in J.
\end{equation}
If the test fails report $\abort$. Otherwise take a preimage
$b_u\in B$ with this left image. The corrected generator
$b_u u$ belongs to $D'$ and has unchanged right image.
Under \eqref{eq:fullright} an $a\in A$ with $r(a)=r(u)$
exists, and $au^{-1}\in B$ supplies the required correction.
Even without \eqref{eq:fullright}, successful tests imply
$r(D')=r(D)$ and
\[
            D'=\angles{B\cap\ker l,\ b_u u\ (u\text{ generating }D)}
\]
since these elements generate on the image and contain the
whole kernel there.

Let $v$ be a representative for the processed prefix.
Write $x'=l(v)x_i r(v)^{-1}$ and test $x'^{-1}\in J$.
If true, replace $v$ by $bv$ with $b\in B$ mapping to
$x'^{-1}$ on the left. Otherwise there is no solution.
Indeed any successful correction $f\in D$ would satisfy
$l(f)x'=r(f)$. Since $r(D')=r(D)$, take $u'\in D'$ with
$r(u')=r(f)$. Then $(u')^{-1}f\in B$ has left image
$x'^{-1}$. Even after emptiness we may continue computing
the homogeneous group. Each step uses just kernels, images,
membership and preimages as in \secref{sec:permutation}.
Compress back to the original representation each time.
\end{proof}

\begin{example}[Incomplete coverage]\label{ex:smallwindow}
For $m\ge4$, let $H=\SL_m(2)$ act on the nonzero vectors. Give each
vector a two-point part, with independent flips forming $K$ and
$G=K\rtimes H$. The identity cover suffices for a source, since
testing individual points already forces a permutation in $K$.
Take identical inputs. A pair from different parts receives the
color indicating whether the two bits agree. Use a fresh color
within a part. Set $\tau=\iota_1=\id_H$. A standard width-one
window contains just one part, since the complementary special
linear group has no nonzero fixed vector on its natural module.
The pair iteration stabilizes, the generator corrections succeed
and all matrix generators lift without flips. Yet
$A_{\rm loc}=K$ in \eqref{eq:gluegroup}, whereas the original target
kernel permits only a common flip. The generator test of
\secref{sec:gluesuccess} detects the discrepancy.
\end{example}

\section{Tower estimates for short rounds}\label{sec:towerproof}
\begin{proof}[Proof of \lemref{lem:roundcost}]
Throughout we use the interval with $c_i\ge r$ from
\secref{sec:short} when $r>1$.
\lead{Small primitive images}
When enumerating outside \eqref{eq:johnson} the top has bound $<r$
if $r>1$. At that moment the axis has size $u'\ge br$ because
\emph{another} interval has degree at least $r$. Passing to a child
decreases $\max(0,\log(u'/r))$ by at least $\log b$. For $r=1$
use the axis size directly. The sum of the $\log b$ is at most
$s$, so all these enumerations on this axis cost at most $C_M s^2$.

\lead{Splitting the labels in half}
A split at $t\le T$ decreases $\Pi$ by at least $t/8$. Indeed
$b\ge t>1024$ and
$f(t)-f(\ceil{t/2})\ge t/(4(1+\log t))$ by substitution.
For $r>1$ we have $t<r$. Just after lowering the top bound and
before restricting to a new orbit, another interval still contributes
at least $\log r\,f(T)$. Stop the accounting at this point on the
last such split. For $r=1$ use zero as the residual bound. The cost
is at most $8s f(T)$.

\lead{Slots and certificates}
Inserting a slot level or removing the entire top in a certificate
decreases $\rho$ by at least one. Immediately before the last such
selection, $\rho\ge2\floor{\log r}-1$ for $r>1$.
There are at most $2s+4$ such steps, each costing at most
$1+\log(EL+2)$, since $v_0\le\log b$.

\lead{Continuing with a list of candidates}
Charge $1+k\log t$ for such a continuation. Lowering $c$ from $t$
to at most $d$ before any orbit restriction decreases $Q$ by at least
$g(k+1)\log t$. Up to the last step the available decrease is at most
\[
       (\log u)^2-(\log r)^2\le 2ELs,
\]
since before the last selection $Q\ge(\log r)^2$. Pay another
$1+kEL$ for the last step. When the exit is just a partition there is
only one continuation.

Finally, at an intermediate label increment, $t<T_1\le r$ if $r>1$.
A different interval then has degree at least $r$, so
$\log t\le\log b\le s$. This bound also holds for $r=1$ directly.
\end{proof}

\begin{table}[!htbp]
\centering
\pdfbookmark[2]{Table 1. Parameters of the search}{search-parameters}%
\phantomsection\label{scales:start}%
\begin{tabularx}{\linewidth}{@{}l l >{\raggedright\arraybackslash}X@{}}
\toprule
Scale & Parameters & Dependence in the graph algorithm\\
\midrule
Graph & $N,L,g,k,T_1$ &
  $N=n^2$ and $L=\ceil{\log(N+2)}$. The tower height $g$
  in \eqref{eq:globals} sets $k=g^2$ and $T_1=2^{\ceil{L/g}}$.\\[3pt]
Trial & $\delta,w,R,\eta$ &
  Fix $\delta$, giving $w=\ceil{\delta L}$ and at most
  $R=\ceil{2E/(\zeta\delta)}$ restarts. Then choose $\eta$
  in \eqref{eq:composition}.\\[3pt]
Segment & $p,t,d$ &
  Start with $p=N$. A change to $t$ labels sets $p=t$ and
  bounds the next label degree by $d$ as in \eqref{eq:changes}.\\[3pt]
Round & $\Omega_0,u,y,T$ &
  Fix the budget $u$ at entry. The initial position set
  $\Omega_0$ and $L$ determine $y,T$ in \eqref{eq:roundnumbers}.\\[3pt]
History & $B_0(t),s_0(t)$ &
  The label degree $t$ and $y$ determine the shrinkage threshold
  and the arity bound $4s_0(t)+23$ in \secref{sec:historycall}.\\[3pt]
Lifting & $m,i,\kappa_i$ &
  Use $m=L$. For restart count $i$, choose $\kappa_i$ from $\eta$
  and the size bounds, then widths and depths (\secref{sec:table}).\\[3pt]
Matrices & $M,\Psi,\Phi$ &
  Fix $M=\Theta(m)$. Count nontrivial dimensions with multiplicity
  in $\Psi$ and squares by distinct type in $\Phi$ (\secref{sec:fixedmatrix}).\\
\bottomrule
\end{tabularx}
\caption{Parameters of the search. A restart begins a new round.
A change of label set begins a new segment and preserves the
number of restarts already made.}
\label{tab:scales}
\end{table}

\ptitle{Primitive actions}{part:primitive}{%
The outer search needs a matrix description only after it has
excluded an alternating action on subsets. It suffices to cover a
normal subgroup. This avoids asking for simultaneous linear
realizations of the automorphisms that permute the simple factors.}

\section{Reading coordinates from permutations}\label{sec:primitive}

\begin{theorem}[Primitive top actions]\label{thm:tops}
Given generators for a primitive group $P$ of degree $b\ge2$, put
$z=\log b$ and $x=\log |P|$. In deterministic polynomial time one
can detect \eqref{eq:johnson} and recover the action on its coordinates
if present. Otherwise $x\le C_M z^2$ and one can either report
$x\le C z\log(z+2)$ or construct paired generators for
\begin{equation}\label{eq:normalcover}
 N\triangleleft P,\qquad
 \widetilde N\le\GL_\ell(p),\qquad
 \rho:\widetilde N\onto N,\qquad
 \ell\log p\le C'z ,
\end{equation}
where $\ker\rho$ is abelian and $\log[P:N]=O(z\log(z+2))$.
The constants are absolute. For fixed $0<\delta<1$ and $E$,
if $z\le EL$ and $x>\delta^2L^2$, outside \eqref{eq:johnson}
and for sufficiently large $L$ we obtain the cover with
\[
             \log p\le 2(C'E/\delta)^2,\qquad
             \log[P:N]\le z+O_{\delta,E}(1).
\]
The polynomial bound includes the explicit degree and input length.
\end{theorem}

\subsection{The shortest orbital}

Assume a presentation \eqref{eq:johnson} exists, with $u=v_0$
slots. The slot group is transitive, since agreement in a proper
orbit of slots would be a nontrivial block relation. The stabilizer
of a point still induces the full slot group. The independent
alternating actions can restore the point after a slot permutation.
In one slot, relative to a fixed $j$-set, the suborbit of sets
obtained by replacing $h$ members has size
$\binom jh\binom{t-j}h$. There are unused labels to adjust parity.
At $h=1$ the size is $B=j(t-j)$. For $2\le h\le j$ we have
$\binom{t-j}h\ge\binom{t-j}2>B$ by $j<t/4$.
A suborbit changing $s\ge2$ slots uses at least $u/s$ different
sets of slots, since all slots must be covered. It therefore has
size at least $(u/s)B^s>uB$.

The unique shortest nondiagonal orbital is consequently the
symmetric relation changing just one member of one slot. View it as
a graph. On its edges take the equivalence generated by edges of
a triangle and by opposite edges of an induced four-cycle. A triangle
uses one slot. A four-cycle using two slots must alternate between
them, since two successive changes of one slot would have to restore
its value and repeat a vertex. Thus these equivalences never join
different slots. Conversely, at a vertex the choices for an edge in
one slot are indexed by a deleted element and an added element.
Keeping either index fixed connects the edges by triangles. The
single-slot graph is connected by successive replacements. Edges can
be moved to copies at all other values of the other slots by induced
squares. Hence the equivalence classes are exactly the slots.

Delete the edges of one class. Components are the different values
of that slot. The deleted edges induce the graph of single
replacements on these values. In this graph the common neighbors of
adjacent $J,J'$ form two disjoint cliques. One contains $J\cap J'$
and adds a member outside $J\cup J'$, giving $t-j-1$ possibilities.
The other deletes a member of the intersection from the union, giving
$j-1$. There are no edges between the two cliques. Their total size
$t-2$ and the degree $j(t-j)$ determine $t,j$ in our range.

When $j=1$ the vertices already give the labels. Otherwise take the
larger clique together with the endpoints of each edge. The distinct
sets obtained are the stars of the $(j-1)$-subsets. Their intersection
graph is the corresponding graph of single replacements on those
subsets. Iterate down to singletons and recover the original sets
from incidence at consecutive levels. Each level has at most $b$
objects. Cap the numbers of levels, slots and objects at $b$ and
stop if any required pattern fails. Finally check all numerical
conditions, the product bijection, the induced slot and label actions
of each generator, and membership of independent three-cycles in each
slot. These tests certify both inclusions in \eqref{eq:johnson}.
Every step is polynomial. Coordinates are constructed once for the
common group and used on both inputs. Renaming them on only one side
could change the parity test.

\subsection{Three elementary group observations}\label{sec:subdirect}

We recall the short proofs since the distinction between a simple
factor and several copies of it will recur. A minimal nontrivial
normal subgroup of a finite group is characteristically simple.
A finite characteristically simple group is a direct product of
isomorphic simple groups. Indeed take a minimal normal subgroup
inside it and all its automorphic images. Distinct ones commute
and their product is characteristic and nontrivial. Keep successively
those not contained in the product so far. Each has trivial
intersection with that product by minimality, giving a direct product.
Each retained factor is then simple, since a normal subgroup of the
factor is normal in the product. In the abelian case this yields an
elementary abelian group.

\begin{lemma}[Subdirect products]\label{lem:subdirect}
A subgroup of a product of nonabelian finite simple groups that
surjects onto each coordinate is a product of diagonal groups,
one on each block of a partition of the factors, with possible
isomorphisms between the factors in a block.
\end{lemma}
\begin{proof}
Adjoin coordinates in order. The kernel on the old coordinates
projects to a normal subgroup in the new simple group. If full, it
gives an independent factor. Otherwise the new coordinate is a
surjective homomorphism from the old product. Its commuting normal
images in a nonabelian simple group force exactly one factor to map
onto it. This map is an isomorphism and joins that diagonal block.
\end{proof}

\begin{lemma}[A minimal normal subgroup]\label{lem:primitiveM}
Let $M\ne1$ be minimal normal in $P$, with $P$ primitive, and
fix a point $\omega$. Then $M$ is transitive. If abelian it is regular.
Otherwise $M=T^a$ for a nonabelian simple $T$. The point stabilizer
$P_\omega$ permutes the factors transitively. Either
\begin{enumerate}
\item $M_\omega$ is the product of its proper projections, all of
the same index $j$, and $b=j^a$, or
\item $M_\omega$ is a product of diagonals of length at least two,
and $b\ge |T|^{\ceil{a/2}}$.
\end{enumerate}
Also $C_P(M)$ is semiregular and
\begin{equation}\label{eq:outerorder}
 [P:M C_P(M)]\ \le\ |\Out T|^a a!
\end{equation}
in the nonabelian case.
\end{lemma}
\begin{proof}
The orbits of $M$ are a $P$-invariant partition. A permutation
centralizing a transitive group and fixing one point fixes them all.
This gives the abelian assertion and semiregularity. The factors in
the nonabelian case are exactly the minimal nontrivial normal
subgroups of their product. Their transitivity under $P$ follows
from minimality and under $P_\omega$ from $P=MP_\omega$.
If the projections of $M_\omega$ are proper, their product $D$ is
normalized by $P_\omega$ and $DP_\omega\cap M=D$. Maximality of
$P_\omega$ forces $DP_\omega=P_\omega$, proving (i).
Otherwise use \lemref{lem:subdirect}. A block of length one would
put a whole factor in $M_\omega$ and hence in every $M$-point
stabilizer by normality in $M$, an impossibility. This proves (ii).
Finally the factor permutation costs at most $a!$. Conjugation in
the kernel of that permutation gives an outer automorphism on
each factor. If all are inner they are realized simultaneously by
one element of $M$, leaving an element of $C_P(M)$.
\end{proof}

\begin{lemma}[From nine labels to all labels]\label{lem:nine}
A nine-transitive permutation group of degree $b\ge20$ contains
$\Alt(b)$.
\end{lemma}
\begin{proof}
First let $P$ be four-transitive of degree $b\ge10$. For every
transitive normal subgroup $D$ we show $P/D$ is solvable. Take $M$
as in \lemref{lem:primitiveM}. An abelian $M$ makes the action
affine on its additive group. Fixing two distinct points fixes
their midpoint in odd characteristic. In characteristic two fixing
three distinct points fixes their affine sum. Both contradict
four-transitivity.

In case (i) with at least two factors, the number of differing
coordinates of two points is preserved, contradicting
two-transitivity. In case (ii) the union of the factor orbits
of $\omega$ is $P_\omega$-invariant and contains another point.
It must cover the action. Consequently
\[
            |T|^{\ceil{a/2}}\le b\le 1+a(|T|-1).
\]
For $a\ge3$ this is impossible, as is seen first at $3,4$ and
then by increasing $a$ by two. If $a=2$, identify the stabilizer
diagonal with the usual diagonal by changing one factor coordinate.
The other points have representatives $(x,1)M_\omega$. The
stabilizer acts on $x$ by an automorphism and possibly inversion.
This preserves element orders and cannot be transitive on the
nonidentity elements, by Cauchy's theorem.

Thus $M$ is simple. The same element-order argument excludes a
regular nonabelian $M$. Its centralizer is trivial since otherwise
the centralizer is transitive and $M$ is semiregular. Hence
$D\cap M\ne1$, as otherwise $D$ centralizes $M$. It follows that
$M\le D$ and $P/D$ is solvable by Schreier's theorem.

Now stabilize a set of five points in the nine-transitive group.
The induced group on the five points is $\Sym(5)$. If the pointwise
kernel on the complement is nontrivial, its image on the five
points is normal and contains $\Alt(5)$. Conjugating the supported
three-cycles finishes the proof. Otherwise the set stabilizer acts
faithfully on the complement. The pointwise stabilizer of the five
points is still four-transitive there, yet the quotient is
$\Sym(5)$, contradicting the preceding paragraph.
\end{proof}

\section{Simple factors and a normal cover}\label{sec:normal}

Two facts about simple groups are needed for quite different reasons.
A bound on the number of outer automorphisms controls an index.
A constructive recognition theorem supplies matrices for the actual
permutations. An abstract identification of the group would not give
the second fact.

\subsection{A strict degree bound}\label{sec:outerbound}

\begin{lemma}\label{lem:outerdegree}
For a nonabelian finite simple group $T$ let $\mu(T)$ be the
minimum degree of a nontrivial permutation action. Then
$|\Out T|<\mu(T)$.
\end{lemma}
\begin{proof}
Write $\mu=\mu(T)$ and $o=|\Out T|$. We have $\mu\ge5$ since
the smaller symmetric groups are solvable. The alternating and
sporadic groups and the Tits group have $o\le4$. For groups of
Lie type write $q=p^e$ for the usual parameter, so the natural
field in the unitary case has order $q^2$. Put $\nu=v_p(|T|)$.
We use the order formulas of Byott \cite[Section~5, Tables~1--4]{Byott}
and the classical outer group descriptions in Lucchini, Marion and
Tracey \cite[Proposition~3.11 and Table~2]{LMT}. Here is the relevant
arithmetic.

For $\PSL_2(q)$ one has $\nu=e$ and $o=e\gcd(2,q-1)$.
For the linear and unitary families of dimension $d\ge3$ one has
$\nu=e d(d-1)/2$ and $o\le2e\gcd(d,q\mp1)$, respectively.
For symplectic groups of dimension $2a$ and odd orthogonal groups
of dimension $2a+1$ in the simple range, $\nu=e a^2$ and $o\le2e$.
For even orthogonal groups of dimension $2a$, $a\ge4$, one has
$\nu=e a(a-1)$ and $o\le8e$ except for plus type in dimension eight
over an odd field, where $o=24e$. In even characteristic in that
dimension the triality factor gives $6e$ for plus type.
For the exceptional families the powers of $q$ in the defining
characteristic and the outer factors give
\[
\begin{array}{c|cccccccccc}
 &{}^2B_2&{}^2G_2&{}^2F_4&G_2&F_4&E_6&{}^2E_6&{}^3D_4&E_7&E_8\\
 \hline
 \nu/e & 2&3&12&6&24&36&36&12&63&120\\
 \text{bound on }o/e&1&1&1&2&2&6&6&3&2&1
\end{array}
\]
Use the simple parameters. For the symplectic exception in
\cite[Tables~1--2]{Byott}, the excluded group is $\mathrm{PSp}_4(2)$,
with half-dimension two as in Table~1. We retain $\mathrm{PSp}_8(2)$.
For the nonsimple parents use
$G_2(2)'\simeq\mathrm{PSU}_3(3)$, $ {}^2G_2(3)'\simeq\PSL_2(8)$
and $\mathrm{PSp}_4(2)'\simeq\Alt(6)$
\cite[Section~5]{Burness}. Twisted field factors are counted just once.

These bounds imply $o\le2\nu$. Since a nontrivial action is faithful,
\[
              \nu\le v_p(\mu!)=\sum_{j\ge1}\floor{\mu/p^j}
                              <\mu/(p-1).
\]
This suffices for odd $p$. For $p=2$ we have $o\le\nu$ except
possibly for the dimension-three linear and unitary groups. Indeed
for $d=4$ the gcd with $q\pm1$ is one, and for $d\ge5$ one has
$2d\le d(d-1)/2$.

For dimension three and $q=2$ only the linear simple case occurs,
with $o=2$. For even $q\ge4$ both families contain a subgroup $U$
of order $q^3$ with center $Z\simeq(\FF_q,+)$, quotient
$U/Z\simeq(\FF_q^2,+)$, and commutator a nondegenerate alternating
form over $\FF_q$. For the linear case use upper unitriangular
matrices. For the unitary case take the antidiagonal Hermitian form
and the matrices
\[
           \begin{pmatrix}1&a&b\\0&1&\bar a\\0&0&1\end{pmatrix},
           \qquad \bar a=a^q,\qquad b+\bar b=a\bar a .
\]
Multiplication gives the stated isometries. Each $a\in\FF_{q^2}$
allows $q$ values of $b$, and the commutator with parameter $c$
is $a\bar c+c\bar a$. For $a\ne0$ put $c=at$ to see that all
central values occur. Both subgroups inject projectively.

In each $U$-orbit of the faithful action choose a point stabilizer
$J$ and put $s=\dim_{\FF_2}\bigl(Z/(J\cap Z)\bigr)$. Centrality makes
$J\cap Z$ the kernel on the orbit for the action of $Z$. The
intersection of these kernels is trivial, so $\sum s\ge e$.
If $s>0$, compose the commutator form with a nonzero binary
functional on $Z$ vanishing on $J\cap Z$. This gives a nondegenerate
alternating binary form on $U/Z$, since each nonzero vector pairs
onto $Z$. Now $JZ/Z$ is totally isotropic and has binary dimension
at most $e$. Thus this orbit has size at least $q2^s\ge2qs$.
Summing gives $\mu\ge 2qe>6e\ge o$.
\end{proof}

\subsection{Recognition on the given generators}\label{sec:recognition}

Suppose $T$ is nonabelian simple with a nontrivial explicit action
of degree at most $j$. Take a nonsingleton orbit and a nontrivial
primitive block quotient of degree $j'\le j$. The resulting action
$\beta$ is faithful by simplicity. Compress on this quotient to
at most $(j')^2$ generators $B$, retaining their lifts to the
original action. Only if $|T|>(j')^8$ apply the NC algorithm of
Kantor, Luks and Mark \cite[Theorem~6.2, page 166]{KLM}.
Their theorem allows equality. By their Section~2.2 a sequential
simulation of the polynomially many processors for polylogarithmic
time has bit cost $(j')^{O(1)}$ after compression.

The outcome is the action on a natural alternating set or an action
on \emph{all} one-dimensional subspaces of a vector space $k^r$.
In the latter case the field, space and applicable nonsingular
form are supplied. The image is the projective special linear group
or the projective image of the derived isometry group of a quadratic,
alternating or Hermitian form. Section~6.3 of \cite{KLM} allows
the vectors themselves to be listed. Thus, for an absolute $C_1$,
\begin{equation}\label{eq:recsize}
                              r\log|k|\le C_1\log j .
\end{equation}
Equivalently the projective list alone has size at least $|k|^{r-1}$
when $r\ge2$. Compression before recognition makes this bound
independent of redundancy in the original input.

The action obtained in the construction of \cite[pages 167--169]{KLM}
specifies the permutations $\alpha(b)$ for $b\in B$. Convert right
actions to left actions by $g\cdot x=x^{g^{-1}}$ on both
the input and the output. For an original
generator $s$, sift $\beta(s)$ to a straight-line program in $B$
and evaluate it in $\alpha(B)$. In the reverse direction sift on
the new domain and evaluate on the retained original generators.
The group on the disjoint union must have order $|T|$, which checks
that projection to the old group has trivial kernel. Verify equality
of the new image with the indicated natural group by membership in
both directions. This is a check on an already constructed pairing.
It cannot produce a pairing from the orders alone.

For a nonsingular odd-dimensional quadratic space in characteristic
two normalize a generator $e$ of the polar radical by $Q(e)=1$.
Every isometry fixes $e$. On a complement $W$ the polar form is
symplectic. For $h\in\Sp(W)$ the quadratic form $Q(hw)+Q(w)$
has zero polar form, so is the square of a unique linear functional
$\ell$ on $W$ by perfection of the field. The map
$w\mapsto hw+\ell(w)e$, fixing $e$, is the unique isometric lift.
This identifies the two isometry groups and their derived groups.
There is no nonidentity isometric scalar. On projective points the
action on a quotient line is obtained by lifting it to any line
other than the radical and projecting its image. Use the quotient
dimension for $r$.

In large dimensions let $E_0$ be the elementary group described
in \secref{sec:geometry}. That section proves it is perfect with
abelian quotient in the full group, hence is the derived group.
Its projective image is $T$, with kernel
$Z=E_0\cap k^\times I$. We may require dimension above $2002$
in the linear case and more than $1000$ hyperbolic pairs in the
form cases. These fixed cutoffs may be increased. In the linear
case list the transvections $1+v\lambda$ with $\lambda(v)=0$.
In the form cases list shears on two orthogonal hyperbolic pairs,
acting by the inverse adjoint on the partners. They are enumerated
by a constant number of vectors at a time. Pair the vector and
projective permutations, and compute the kernel by fixing all
projective points. A projective word lifted using the vector
permutations supplies one lift. All lifts are obtained by including
$Z$. Each of these operations costs $|k|^{O(r)}$ times a polynomial
in the input. In bounded dimension all matrices can alternatively
be tested against the form and the derived group computed directly
within the same bound. This recognition input is applied to a
single simple group, never to its central extension or to the group
permuting its factors.

\subsection{Excluding a hidden alternating action}\label{sec:five}

\begin{lemma}[Disjoint five-sets]\label{lem:five}
Let $J\le\Alt(t)$. Form components by joining the three entries of
each three-cycle of $J$. If no component has size greater than $t/2$,
then
\[
                         [\Alt(t):J]\ge 2^{\floor{t/5}}.
\]
In particular the conclusion holds for a transitive proper subgroup.
\end{lemma}
\begin{proof}
Each component supports its whole alternating group. Indeed the
claim holds on one triple. Adding a triple meeting the old set in
two points gives every cycle on a new point and two old ones by
conjugation and inversion. If it meets in one point, replace that
point by another old point using an old permutation. The product
of one new cycle and the inverse of the other gives the two-point
intersection case. This proves the claim by adjoining triples.

Place the components consecutively in a line. Pair the first
$\floor{t/5}$ points with points $\floor{t/2}$ places later. Each
pair crosses components. Complete each pair to a five-set with
three distinct unused points, disjointly. Intersect $J$ with the
product of the $\Alt(5)$ on these sets. It contains none of the
individual factors. A subgroup of $s$ copies of $\Alt(5)$ with
this property has index at least $2^s$. If a projection is proper
it costs a factor of at least two, and the kernel on that coordinate
satisfies the same hypothesis in the rest. If all are full, use
\lemref{lem:subdirect}, with each diagonal of length at least two,
to get index at least $60^{s/2}$. This proves the bound. For a
transitive proper subgroup all components have equal size and
there is more than one.
\end{proof}

\begin{corollary}\label{cor:altsmall}
If $t>1024$ and $J<\Alt(t)$ has index $j$ with $\log j<t/20$,
then it has a unique orbit larger than $3t/4$, with a nonempty
complement. In particular the index-$t$ subgroups are exactly the
point stabilizers.
\end{corollary}
\begin{proof}
The lemma excludes transitivity. If every orbit has size at most
$3t/4$, an orbit union has size in $[t/4,3t/4]$. Take one such
orbit or accumulate orbits smaller than $t/4$ until first reaching
$t/4$. Stabilizing this union costs index at least $2^{t/4}$ by the
binomial coefficient bound. This is a contradiction. For index $t$
the complement has size one since otherwise its orbit as a subset
has size greater than $t$. Equality of orders finishes the proof.
\end{proof}

\subsection{Building the cover}\label{sec:buildcover}

\begin{proof}[Proof of \thmref{thm:tops}]
Apply the detection algorithm of \secref{sec:primitive}. Suppose
it has failed. Take a minimal normal subgroup $M$ of $P$ and a
point $\omega$. If $M$ is abelian it is regular elementary abelian
of order $p^d=b$. Enumerate its elements and identify them with
points using $\omega$. Choose a basis successively outside the
current span and tabulate additive coordinates. Since $P$
normalizes $M$, the image of the origin and those of the basis
determine each generator's affine action. Homogeneous coordinates
give an injective representation of $N=P$ in $\GL_{d+1}(p)$.
Here $(d+1)\log p\le2z$ and the index is one.

Otherwise put $M=T^a$ as in \lemref{lem:primitiveM}. If
$|M|\le b^2$, use \eqref{eq:outerorder}, semiregularity and
\lemref{lem:outerdegree} to get
\[
             x\le z+2\log|M|+\log(a!)=O(z\log(z+2)).
\]
If $|M|>b^2$, the centralizer is trivial. Indeed a nontrivial
normal centralizer would be transitive, forcing $M$ to be
semiregular. The diagonal case of \lemref{lem:primitiveM} is
also impossible. Write $j$ for the common projection index in
its product case. Since $T$ has a nontrivial action on $j$ points,
\begin{equation}\label{eq:topindex}
      b=j^a,\qquad a\le z,\qquad
           [P:M]\le |\Out T|^a a!\le b\,a! .
\end{equation}

For a sufficiently large absolute $C$, if $x>Cz\log(z+2)$ then
\[
               \log|T|\ge x/(2a)>
                      (C/2)\log j\log(z+2)>8\log j .
\]
Use \secref{sec:recognition} on the first simple factor in its
orbit of $\omega$, of size $j$. Suppose it gives $\Alt(t)$.
Then $t>1024$ and $\log j<t/20$. Indeed the lower bound first
excludes bounded $t$. For $t>20z$ the second assertion follows
from $\log j\le z$. For $t\le20z$ use
$\log|T|\le t\log(20z)$ and enlarge $C$.

By \corref{cor:altsmall}, the index-$t$ subgroups recover the
natural set under all isomorphisms of the factors. The projection
of the point stabilizer in each factor has a nonempty small
complement to its unique large orbit in that set. The complement
has the same size $j_0<t/4$ in every factor, by conjugation.
Send a point to this tuple of complements. This is a $P$-equivariant
map. Its image is the entire product of the $j_0$-subset sets
since $M$ acts independently and transitively there. It is
nonconstant, hence injective by primitivity. On the product $P$
permutes factors and the underlying natural labels, and $M$
supplies all independent alternating permutations. This gives
\eqref{eq:johnson}, a contradiction.

The remaining outcome is classical over $k=\FF_{p^f}$. By
\eqref{eq:recsize} and the order bound for a matrix group,
\[
          r\log |k|\le C_1\log j,\qquad
          x/(2a)\le\log|T|\le r^2\log |k|,\qquad
          r\ge x/(2C_1z).
\]
Increasing $C$ makes $r$ large enough for the elementary generators
in \secref{sec:recognition}. Take $N=M$. For each such generator
$v\in E_0$ write its projective image as a straight-line program
in the recognized generators of $T$. Evaluate back on the original
action. This gives $\eta_1:E_0\onto T$, the projective quotient
followed by the inverse of the paired isomorphism, with kernel
$Z$. Find by conjugation search elements $g_i\in P$ carrying the
first factor to factor $i$ and set
$\eta_i(v)=g_i\eta_1(v)g_i^{-1}$. The independently acting matrix
groups on the direct sum define
\[
       \widetilde N=E_0^a,\qquad
       \rho((v_i))=\prod_i\eta_i(v_i),\qquad
       \ker\rho=Z^a,\qquad \ell=arf .
\]
The products commute in $M$ and the factors are independent.
Restriction of scalars gives $\ell\log p\le C_1z$. These are actual
paired generators of a cover of $N$. No action on the vector spaces
of an element permuting the factors is required.

The algorithm need not know $C$. A small $M$, a failed eighth-power
test, an alternating outcome after failed detection, or insufficient
classical dimension implies the small-order exit by the preceding
contrapositive. The other cases construct the cover. All explicit
degrees and all factor orbits used above are polynomial in $b$.
Together with $\log|P|\le\log[P:N]+\ell^2\log p$ this proves the
absolute $C_M z^2$ bound.

Finally fix $\delta,E$ and suppose $x>\delta^2 L^2$, $z\le EL$.
The small-order exit and any index exceeding $2^{x/2}$ in the
cover are excluded for sufficiently large $L$. Thus
\[
 x/2\le \log|\widetilde N|\le \ell^2\log p
                    \le (C'EL)^2/\log p .
\]
In the nonabelian case,
$x/2\le a\log|T|\le C_1^2 z^2/a$.
Consequently $a\le 2(C_1 E/\delta)^2$, which gives the refined
index bound from \eqref{eq:topindex}. The affine case already
has index one.
\end{proof}

\ptitle{Alternating quotients along a path}{part:history}{%
An increment may retain almost the entire current orbit. The proof
of \eqref{eq:incrementcount} follows one point through successive
increments and constructs smaller actions through which an alternating
quotient still factors. Only the equivariant tables derived from
these actions constrain the solution set. For intermediate label
degrees, \secref{sec:middle} gives a separate recursion to compare
such a table.}

\section{Increments containing a fixed point}\label{sec:history}

Fix the set $\Omega_0$ at the start of a round and
$|\Omega_0|\le 2^y$. Consider a point $w$ of the last nonempty
target domain of a path. At the successive increments that contain
$w$ we have
\begin{equation}\label{eq:hchain}
 G\ge H\ge U\ge G_{\rm next},\qquad
 \varphi:H\onto S=\Alt(12),\qquad U=\ker\varphi .
\end{equation}
Here $H$ denotes the group called $B$ in \secref{sec:records}.
The current action on positions is transitive on $Gw$ and the
increment uses
\[
                  \Delta=Hw,\qquad H_{(\Delta)}\le U .
\]
The next group may act on a smaller set than $\Delta$. Take all
inverse images as in \secref{sec:historycall}, and work in the
image on $\Omega_0$. No quotient in \eqref{eq:hchain} is lost.

There are $t$ labels at this step. Use $r=r_0(t)$, $B=B_0(t)$,
$s=s_0(t)$ and $c=132$ of \secref{sec:historycall}, and write
\[
 A_0=10^5(c+1),\qquad A=A_0+3,\qquad
 B=\floor{r/(8c+16)},\qquad
 s=\ceil{100(Ac+2)(1+y/r)} .
\]
The parameters may change at every step except for $y,c,A_0,A$.
In the following bound $t\le 2^{O(y)}$ and $t/y$ tends uniformly to
infinity. We use the bound for sufficiently large $y$.

\begin{theorem}[Remembering large increments]\label{thm:hist}
Suppose that all ordered record transporters of
\secref{sec:records} exist and that every genuine solution transports
every record to its image record, also in a comparison within one
input. When $|\Delta|\ge 2^{-B}|Gw|$, a deterministic test can
\begin{enumerate}
\item prove a mismatch of necessary data,
\item exhibit a nonconstant necessary table on at most $4s+23$ labels,
or
\item admit the change and supply the history for a child entering it.
\end{enumerate}
The bit cost is $2^{O(y)}t^{O(s)}$ times a fixed polynomial in
the input length. On every path, simultaneously for all real
$\alpha\ge1$,
\begin{equation}\label{eq:historybound}
          \#\{\text{admissions with }B\ge\alpha\}\le 2y/\alpha .
\end{equation}
\end{theorem}

A small $\Delta$ costs a factor greater than $2^B$ in the number
of positions, as used in \eqref{eq:incrementcount}. In contrast the
test for large $\Delta$ will work with a tree of actions for $w$.
At a leaf of size $x$ it will either expose a table or convert the
leaf into ones of sizes summing to at most $x$. Each new size will
be at most $x-B$, with an exception for conversion of a permutation
action to a linear one.

Here is the proof in three steps. A simple quotient of a group
of permutations can be seen by fixing a short tuple. If the tables
are all constant, a rank bound shows that it is very rare for
a stabilizer in a suitably small action to see the quotient.
Finally we transfer that conclusion to actions of subgroups.
It rules out each case in which the tree would make too little
progress.

\subsection{Actions carrying a quotient}

Say that an action of $D$ \emph{carries} $\pi:D\onto T$ if
its kernel is contained in $\ker\pi$. Equivalently the quotient
map factors through the action. A tuple $v$ \emph{retains} the
quotient if $\pi(D_v)=T$, or equivalently
$D v=(\ker\pi)v$. Tuple stabilizers fix all entries individually.
A tuple may have repetitions. The following elementary observation
will let us pass among actions.

\begin{lemma}[Passing to a component]\label{lem:carry}
Suppose $T$ is nonabelian simple. If the intersection of a finite
nonempty collection of normal subgroups of $D$ has solvable image
under $\pi$, then one of them has trivial image. If they are
conjugate by a group normalizing $D$ and $\ker\pi$, they all do.

Suppose $D$ permutes components and $D_0$ is the kernel on their
names. If $\pi(D_0)=T$ and the action of $D_0$ on component $i$
carries the restricted quotient, then the same is true of the
component stabilizer $D_i$.
\end{lemma}
\begin{proof}
If each normal subgroup maps onto $T$, their iterated commutator
does too by perfectness, and lies in their intersection. This
proves the first assertion. For the second, the commutator of
the kernel in $D_i$ with $D_0$ lies in the kernel in $D_0$.
Its image is trivial. Hence the image of the first kernel centralizes
$T$ and is trivial.
\end{proof}

\section{A decomposition of semilinear actions}\label{sec:semilin}

We give the linear ingredient of both the short tuple argument and
the maintenance of the tree. In this section $k$ denotes a field of
size $q$, $V=k^d$, and lines are one-dimensional subspaces.
Let $P\le\Gamma\mathrm L(V)$ preserve no nonzero proper $k$-subspace.
Suppose $\pi:P\onto T$ is given, with $T$ nonabelian simple.
Write $Z=k^\times I$. We may adjoin $Z$ and put
$\widehat\pi(gz)=\pi(g)$ for $g\in P,z\in Z$. Indeed $P\cap Z$
is abelian normal in $P$. Put
\[
 \widehat P=PZ,\qquad P_0=\widehat P\cap\GL(V),\qquad
 M_0=P_0\cap\ker\widehat\pi .
\]

\begin{lemma}[Decomposition relative to a quotient]\label{lem:semilin}
In time polynomial in $q^d$ and the input length one can obtain
one of the following outcomes.
\begin{enumerate}
\item A larger field of scalars. The number of vectors stays the
same, the dimension decreases, and old lines map equivariantly
onto new lines.
\item A direct sum of equal-dimensional components or a tensor
product of equal-dimensional factors, permuted by $P$, with at
least two components. Tensor factors have dimension at least two.
\item A tensor product of two separately preserved factors, both
of dimension at least two.
\item Either $\ker\widehat\pi/Z$ is cyclic and
$|\widehat P/Z|\le |T|\log q$, or
\begin{equation}\label{eq:linebound}
 |\widehat P/Z|\le d^{8\log d}\log q .
\end{equation}
In the latter case, for $d\ge128$, every nonidentity element of
$\widehat P/Z$ fixes at most a $q^{-d/8}$ fraction of the lines.
\end{enumerate}
In (ii) and (iii) the kernel of the action on component names
and on all their respective projective points is solvable.
\end{lemma}

\begin{proof}
If $M_0=Z$ the kernel modulo $Z$ embeds in the cyclic field
automorphism group. Otherwise take a minimal nontrivial normal
subgroup of $\widehat P/Z$ inside $M_0/Z$ and let $F$ be its
inverse image. Thus $F/Z$ is elementary abelian or a direct
product of isomorphic nonabelian simple groups.

\lead{The algebra generated by $F$}
Take a simple $kF$-submodule. Its $\widehat P$-translates are
simple submodules and span $V$ by irreducibility. Adjoin them one
by one, skipping those already in the sum. Each new intersection
is zero by simplicity. Thus the restriction is semisimple.
Isomorphic simple modules remain isomorphic after the same
semilinear translation, by conjugating an intertwiner.
The isotypic components are therefore permuted transitively.
More than one gives (ii).

For one simple type $U$ of multiplicity $m$, the image of $k[F]$
is $\End_{k'}(U)$ acting identically on the $m$ copies, with
$k'=\End_{kF}(U)$ a field. We give the elementary algebra proof,
over any finite ground field, in \secref{sec:algebra}. If $k'\ne k$,
the center $k'$ of the image is normalized by $P$. Thus $P$ acts
semilinearly over $k'$ and remains irreducible. The map on lines
is $kv\mapsto k'v$. In using this change of field start again
with the original $P$ and $\pi$ and adjoin the new scalars $Z'$.
The extra projective kernel $(P\cap Z')/(P\cap Z)$ is abelian.
Dimension one over the new field is impossible since the
semilinear group would be solvable.

If $k'=k$ and $m>1$, write $V=U\otimes k^m$.
The image algebra is $\End_k(U)\otimes I$. Here $\dim U>1$
since $F$ is nonscalar. After removing the field automorphism,
each normalizer induces an automorphism of the full matrix
algebra on $U$. This is inner. Indeed the images of the matrix
units act as standard units on the basis obtained by applying
the images of the first column to a nonzero vector in the
image of the first diagonal idempotent. Removing this action
leaves a map commuting with all matrix units, hence of the form
$I\otimes b$. This gives (iii), with the same field automorphism
on both factors. The two linear maps are unique up to inverse
scalars.

\lead{A full matrix algebra}
It remains that $k[F]=\End_k(V)$, so the linear centralizer is
$Z$. If $F/Z$ is a single nonabelian simple group, then $P_0/Z$
embeds by conjugation in $\Aut(F/Z)$. In fact a linear element
centralizing $F$ modulo $Z$ has scalar commutators with $F$,
giving a homomorphism $F/Z\to Z$, necessarily trivial.
Now $P_0/F$ is solvable by Schreier's theorem, and so is
$\widehat P/P_0$. This contradicts $F\le\ker\widehat\pi$.

Next let $F/Z$ have $a\ge2$ nonabelian simple factors, and $F_i$
be their inverse images. Distinct $F_i$ commute by the same
scalar commutator argument. The restriction to $F_i$ is semisimple
by the translate argument inside $F$, which acts irreducibly.
The center of $k[F_i]$ centralizes all of $F$, so is $k$.
The algebra description of \secref{sec:algebra} gives
$k[F_i]\simeq\Mat_{e_i}(k)$, $e_i\ge2$. Multiplication gives a
surjection
\[
                \bigotimes_i k[F_i]\longrightarrow \End_k V .
\]
It is injective since a tensor product of these matrix algebras
is a full matrix algebra. Transitive permutation of the factors
gives $e_i=e$ and $d=e^a$. Use products of matrix units to put
$V$ in this tensor basis. After removing the factor permutation
and the common field automorphism, remove the inner actions on
the individual algebras. Only a scalar remains. This proves (ii).
In all decomposition cases, fixing the components and their
lines leaves, after removal of the cyclic field action, at most
component scalars. This proves solvability of the asserted kernel.

\lead{An elementary abelian quotient}
Suppose finally that $F/Z$ is elementary abelian of prime
exponent $\ell$. Each nonscalar element of $F$ is conjugate
under $F$ to a different scalar multiple of itself, since it
does not centralize $F$. Coset representatives are eigenvectors
for conjugation by $F$, with pairwise distinct characters, as
one sees by applying this statement to their quotients. They
are independent. A shortest dependence would give a shorter one
by applying an element distinguishing two characters and subtracting
a multiple of the dependence. Thus $|F/Z|\le d^2$.

Choose at most $2\log d$ representatives of a basis of $F/Z$.
Under conjugation by $P_0$, each has at most $d^2$ possible images
modulo $Z$. Its $\ell$th power is a fixed scalar, so each image
has at most $\ell\le d^2$ possible lifts. Here we deliberately
count linear conjugations first. Agreement on the representatives
leaves only scalars. Including the field action gives
\eqref{eq:linebound}.

For a nonscalar linear $g\in P_0$ choose $a\in F$ with
$gag^{-1}a^{-1}\ne I$. This commutator belongs to $F$ and differs
from $I$ by rank at least $d/2$. For a nonidentity scalar this
is immediate. For a nonscalar, conjugacy to a different scalar
multiple gives two distinct eigenspaces of the same dimension
whenever a nonzero eigenvalue occurs. If an eigenspace of $g$
has codimension $h$, it intersects its $a$-translate in dimension
at least $d-2h$. There $g$ and $aga^{-1}$ agree, so
$2h\ge d/2$. The fraction of fixed lines is at most
$2d q^{-d/4}$.

For a nonidentity field action $\sigma$, use vectors on a maximal
independent set of fixed lines as a basis of their span. Normalize
the first nonzero coordinate of any fixed line to one. Each later
coordinate solves an equation $z^\sigma=cz$ with $c\ne0$, with
at most $\sqrt q$ solutions by the fixed field bound. There are
at most $d q^{(d-1)/2}$ such lines among at least $q^{d-1}$.
Both estimates imply the assertion for $d\ge128$.

\lead{Implementation}
For $d\ge2$ a semilinear map fixing every line is scalar. The
coordinate lines and their pairwise sums force the diagonal entries
to agree, and the line on $e_1+\alpha e_2$ for a field generator
$\alpha$ forces the field action to vanish. To lift a known
projective permutation, try the field actions and solve
$A\sigma(v)\in g(kv)$ for all lines. Any nonzero solution followed
by the inverse of a true lift preserves each line in the sense
of inclusion. The same argument, allowing zero coefficients first,
shows it is a nonzero scalar. One lift per generator and all
scalars give the full inverse image. For a one-dimensional component
the projective action is trivial and the full inverse image includes
the field automorphisms.

Find $F/Z$ by the chief series operation in \secref{sec:permutation}
and the factors by a chief series of $F/Z$ itself followed by
conjugation. To find simple submodules, span the orbit of each
nonzero vector. The minimal nonzero spaces so obtained are exactly
the simple ones. Intertwining equations give the types and
endomorphism fields. List the center field and change basis.
Matrix units can first be chosen on a simple summand and then
transported by intertwiners. For a tensor map with field and
factor permutations removed, rearrange the entries with indices
$((i,\alpha),(j,\beta))$ into a matrix with indices
$((i,j),(\alpha,\beta))$. It has rank one. A nonzero entry
suffices to recover the factors, and the procedure iterates.
All lists have length polynomial in $q^d$ and the input.
Successive field changes leave the vector count fixed and
at least halve the dimension. Recompress the paired generators
at each stage.
\end{proof}

\section{A short tuple detecting a simple quotient}\label{sec:witness}

\begin{theorem}\label{thm:witness}
Let a finite group $D$ act on $\Omega$ and let the action carry
$\pi:D\onto T$, where $T$ is nonabelian simple. Some nonempty
tuple of length at most $c=132$ fails to retain the quotient.
\end{theorem}
\begin{corollary}\label{cor:solvable}
If $K\triangleleft D\le\Sym(\Omega)$ and $K,D$ have the same
orbits on tuples of length at most $c$, then $D/K$ is solvable.
\end{corollary}
\begin{proof}
Otherwise take consecutive preimages $K\le B\triangleleft A\le D$
in a composition series of $D/K$ with $A/B$ nonabelian simple.
Every such tuple has $Bv=Av$, contrary to the theorem for $A$.
\end{proof}

\begin{proof}[Proof of \thmref{thm:witness}]
Induct on $b=|\Omega|$ and take the faithful image. Assume every
tuple of length at most $c$ retains the quotient. Certainly $b>c$.
With several orbits at least one carries the quotient, by
\lemref{lem:carry}. With a nontrivial block system either the
block action carries it, or the kernel on blocks maps onto $T$,
in which case a block stabilizer carries it on its block by the
same lemma. For a tuple of blocks select a point in each. A
nonempty tuple inside a block forces the block to be preserved.
Thus all these smaller actions contradict induction.

We are left with a primitive action. Retention by every point
makes $N=\ker\pi$ transitive. Choose a minimal nontrivial normal
subgroup $R$ of $D$ contained in $N$ and a point $x$.

\lead{Nonabelian minimal normal subgroup}
Let $R=R_1\times\cdots\times R_u$ and $C=C_D(R)$. If $C\ne1$,
it is transitive. Then $R,C$ are regular and each is the other's
full symmetric-group centralizer, as seen in the left and right
regular representations. If $C\not\le N$, the proper subgroup
$C\cap N$ of a regular group is intransitive and normal in $D$,
hence trivial. Thus $N$ centralizes $C$ and $N=R$. But retention
by pairs would imply that for $g\in D_x$ and every $y$,
$gy\in N_x y=\{y\}$. This would give $D=N$. Consequently
$RC\le N$. The kernel on the factor names modulo $RC$ embeds
in $\prod_i\Out R_i$ and is solvable. So the action on the
factor names carries $\pi$.

Write $\Omega=R/R_x$ with left cosets. In case (i) of
\lemref{lem:primitiveM} we have a product of coordinate sets of
size at least two, and $b\ge2^u>u$. To mark up to $c$ distinct
coordinates choose $c$ product points whose columns on the marked
coordinates have distinct equality patterns with exactly two
classes. Use constant columns elsewhere. This is possible since
$2^{c-1}-1\ge c$. Fixing the points fixes the marked coordinates
individually. Thus even on the smaller set of factor names all
short tuples retain the quotient, a contradiction.

In case (ii) the diagonal blocks have common length $d\ge2$ by
transitivity on the factors and $b\ge |R_1|^{\ceil{u/2}}>u$.
Identify the factors in each block so the diagonal is the usual
one. Given $aR_x,a'R_x$, read the equality pattern of the entries
of $a^{-1}a'$ in each block. Changing representatives multiplies
all entries of the block by common elements on the left and
right. The stabilizer $D_x$ takes a block to a block by a common
isomorphism and a permutation of its entries since it preserves
the diagonal. Left multiplication by $R$ cancels. Hence these
patterns are equivariant under $D$.

If $d\le3$, the action on the diagonal blocks still carries
$\pi$, since the remaining permutations within blocks form a
solvable group. There must be at least three blocks. To mark at
most $c$ blocks, padding to three if necessary, choose one point
per marked block represented by a tuple with a single nonidentity
entry in that block. The nonconstant patterns of a pair of points
identify the two corresponding blocks. Intersections of these
pairs identify all marked blocks individually. This contradicts
induction on the number of blocks.

For $d\ge4$ mark factor names themselves, again padding to three.
Use one point per name with a common element of order greater
than two at the designated entry. Such an element exists since
a group of exponent two is abelian. Two points in one block give
two distinct inverse entries and at least two identities. Thus
the two singleton classes identify the pair of names. In
different blocks each gives a unique singleton class. Again
pairwise intersections recover the marked names and give the
smaller-degree contradiction.

\lead{The affine case}
The remaining $R$ is elementary abelian and regular. Taking $x$
as origin, $D=R\rtimes P$ with $P=D_x$ linear over a prime field,
still mapping onto $T$. After fixing the origin, fixing at most
$c-1$ lines individually still retains the quotient, since we
can fix one nonzero vector per line.

To finish, still within the induction on $b$, prove that this
last property is impossible for \emph{any} semilinear group
$P\le\Gamma\mathrm L_d(q)$ with $q^d\le b$ mapping onto $T$.
Induct on $d$, allowing all these fields simultaneously.
Dimension one is solvable. If a proper nonzero invariant subspace
exists, the common kernel on the lines of the subspace and the
quotient is solvable. Removing the cyclic field action leaves
block scalars and a unipotent off-diagonal part. One of the
two actions carries the quotient. Quotient lines can be lifted
to lines, so induction applies.

For an irreducible action use \lemref{lem:semilin}. Adjoining
scalars preserves the assumed retention. A field enlargement
reduces dimension and every new line has an old line above it.
If the kernel modulo scalars is cyclic, its image on each of
its orbits of lines is regular. Retention by single lines makes
these also the full group orbits. Retention by pairs then makes
each point stabilizer fix its entire orbit pointwise. On each
orbit the group image is precisely the regular cyclic image.
The projective group thus embeds in a product of cyclic groups,
an impossibility.

In the other case of (iv), if $d<128$, take the $d$ basis lines,
the line of the sum of the basis vectors and the line of
$e_1+\alpha e_2$ for a field generator $\alpha$. Their common
stabilizer consists of scalars and at most 129 lines are used.
If $d\ge128$, \eqref{eq:linebound} and $(\log d)^2\le d/2$
give $|\widehat P/Z|\le q^{5d}$. The fraction of $(c-1)$-tuples
of lines fixed by some nonidentity projective element is at most
\[
                         q^{5d}q^{-(c-1)d/8}<1 .
\]
In either case we have a contradiction.

\lead{Recovering the one position spent on the origin}
Suppose a direct sum or tensor decomposition remains. If the
component names carry the quotient there are at most $d<b$ of
them. We must mark up to $c$ names with only $c-1$ lines.
In a direct sum put distinct nonzero binary columns of length
$c-1$ on the marked components, indicating presence of a nonzero
vector there, and zero elsewhere. Use one all-ones column to
make every row a line. For a tensor product use pure tensor lines
with distinct two-class equality patterns on the marked components
and constant sequences elsewhere. There are $2^{c-2}-1\ge c$
such patterns. A pure tensor line determines all its factor
lines, by contracting the other factors with linear functionals.
These constructions force each marked name to be fixed. The
outer induction on degree gives the contradiction.

Otherwise the kernel on names surjects and a component stabilizer
carries the quotient on its projective points by \lemref{lem:carry}.
In a direct sum we can take a tuple of lines in that component.
For tensors use constant lines in all other factors and a
nonconstant sequence in the chosen one to identify it. If the
prescribed tuple is constant it suffices to test its one line
together with a different line. The chosen dimension is at least
two since the action carries the quotient. Thus every tuple of at
most $c-1$ lines of this component retains it. Passing to the full
semilinear inverse image adds only a scalar kernel. This violates
the inner induction on dimension and completes the proof.
\end{proof}

With explicit paired actions the short tuple can be found by
stabilizer computations in fixed polynomial time. We do not need
the choices in its existence proof to be canonical.

\section{The effect of a single label on rank}\label{sec:ranktest}

We want a test on a small number of labels that controls all the
points in an auxiliary action. The matrix used in this test is
generally rectangular. More importantly, different substitutions
of labels will produce operators that need not commute.

\begin{lemma}[Products on distinct indices]\label{lem:distinct}
Let $A_1,\ldots,A_m$ be endomorphisms of a $d$-dimensional
space over any field. If every product of length $s\ge1$ on
distinct indices vanishes, in every order, then
\[
                    \sum_i\dim\ker(A_i-I)\le(s-1)d .
\]
\end{lemma}
\begin{proof}
Let $V_j$ be the sum of images of length-$j$ products on distinct
indices. Deleting the rightmost factor gives
$V=V_0\supseteq V_1\supseteq\cdots\supseteq V_s=0$.
For each $V_j/V_{j+1}$ choose basis vectors lifted from individual
product images and tag each by the indices of that product. Together
these lifts form a basis of $V$.

For fixed $i$ zero the columns of $A_i$ whose tags contain $i$,
obtaining $A'_i$. The new operator takes $V_j$ into $V_{j+1}$,
because left multiplication on an unchanged column adds a fresh
index. Thus $A'_i$ is nilpotent. In particular $A_i-A'_i$ is
injective on $\ker(A_i-I)$. Its rank is at most the number of
columns zeroed. Summing gives the stronger bound
$\sum_{j=0}^{s-1}j\dim(V_j/V_{j+1})=\sum_{j=1}^{s-1}\dim V_j$.
The original $A_i$ need not preserve the filtration.
\end{proof}

\begin{lemma}[A test on short tuples]\label{lem:shorttable}
Fix an ordered background of $h$ distinct labels. For each of
$Q$ remaining labels $x$ let $F_x$ be a rational $a$-by-$b$
matrix. The row and column sets may depend on the background.
Every genuine solution moving the background must transport all
these matrices by a common pair of row and column permutations.
Put $m=\floor{Q/2}$ and suppose
\begin{equation}\label{eq:binomial}
                          \binom ms>(a+b)^2 .
\end{equation}
There is a necessary table of arity at most $h+4s$ such that
constancy within every coordinate equality pattern implies
\begin{equation}\label{eq:diffrank}
                \rk(F_x-F_y)\le(s-1)(a+b)/m
                    \qquad (x\ne y).
\end{equation}
The table costs $Q^{O(s)}(1+a+b+I)^{O(1)}$ bits of work per
background for matrix input length $I$.
\end{lemma}

\begin{proof}
Include dimensions and difference ranks as separate entries.
For $D=F_x-F_y$ use the inverse
$D^\dagger$ of $D:(\ker D)^\perp\to\im D$, set to zero on
$(\im D)^\perp$, with the ordinary rational inner product. Form
\[
          A_{xy}=\begin{pmatrix}0&D\\D^\dagger&0\end{pmatrix}.
\]
It is conjugated by the sum of the two permutations and changes
sign when $x,y$ are exchanged. Its fixed space is
$\{(Dv,v):v\in(\ker D)^\perp\}$ of dimension $\rk D$.

For a list $J=((x_1,y_1),\ldots,(x_s,y_s))$ of $2s$ distinct
labels put $M_J=A_{x_1y_1}\cdots A_{x_sy_s}$. Record
$\tr(M_J^{\mathsf T}M_{J'})$ for two such lists, allowing arbitrary
overlap between them. By the diagonal entries, either all products
are zero or none is zero. In the second case pair $2m$ labels
arbitrarily into $m$ oriented pairs, in a fixed order. For each
$s$-subset take its list in this order. For different subsets
exchange both entries of a pair used just by the first. This
preserves the joint equality pattern and negates the inner
product. Thus the $\binom ms$ nonzero matrices are orthogonal,
contradicting \eqref{eq:binomial}. We have proved vanishing in
every order. Apply \lemref{lem:distinct} to the $m$ oriented pairs
and use constancy of the difference rank.

Column bases for $\im D$ and $\im D^{\mathsf T}$, complements
and inverse maps require a fixed number of layers of rational
linear systems. Clearing denominators and bounding minors gives
a single denominator and integer entries of polynomial bit length
for each matrix. In a product the denominator lengths add and the
maximum numerator lengths add with $O(\log(a+b))$ extra bits per
step. A reduced inner product has bit length
$(1+s)(1+a+b+I)^{O(1)}$. There are at most $Q^{4s}$ pairs
of lists and $s\le Q$.
\end{proof}

Two special cases explain the choice of rank. For the diagonal
matrix of an integer-valued function on $b$ points the rank of a
difference is the number of changed values. For the same-class
matrix of a partition with class sizes at most $D_0$, a difference
has at most $2D_0$ nonzeros per column. Every nonzero row meets
a basis column. The number of changed rows is therefore at most
$2D_0$ times the rank. A row changes exactly when the \emph{whole
class} containing its index changes as a subset. The two fractions
are bounded, respectively, by
\begin{equation}\label{eq:changed}
                     2(s-1)/m,\qquad 4D_0(s-1)/m .
\end{equation}

\section{Using a test chosen at one input}\label{sec:oneend}

Keep \eqref{eq:hchain}. A table will be called \emph{constant}
when each of its separate entries is constant on every equality
pattern of its label arguments. Compare the constants across the
two inputs. If they disagree we have a mismatch, and if some entry
is nonconstant we have the second exit of \thmref{thm:hist}. In
the estimates below assume neither exit has occurred.

\subsection{Common names and small classes}

Choose a nonempty $G$-set $Z$ of size $b\le 2^{Ay}$, possibly
using the history and the record at the target. Use the ordering
$a$ defining $H,U$ as reference. For each ordering $v$ on either
input choose a record transporter $t_v$ from $a$ to $v$.
For $z\in Z^j$, $j=1,c$, give $z$ the integer name
\begin{equation}\label{eq:orbitname}
                 f_v(z)=\text{number of the }U\text{-orbit of }t_v^{-1}z.
\end{equation}
Number the orbits only once. Any two choices of $t_v$ differ on
the right by an element of $U$. Every solution $g$ satisfies
$t_{gv}^{-1}gt_v\in U$, hence $f_{gv}(gz)=f_v(z)$. If supplied
with an $H$-invariant partition $P_a$ of $Z$ with classes of size
at most $D$, also put $P_v=t_vP_a$. The same calculation shows
$gP_v=P_{gv}$. The freedom to choose $Z$ after inspecting one
record comes from using one representation of $G$ on both inputs.

\begin{example}[Why record preservation is a hypothesis]
Let $\Sym(t)\times\Sym(12)$ act on $[t]\times[12]$ with constant
colors. For each twelve-set $T$ artificially declare the graph of
its increasing numbering $\pi_T:T\to[12]$ to be the read region.
Every prescribed correspondence between orderings extends to
a record transporter, by choosing the second permutation. But
a transposition in the second factor alone is a genuine solution
which does not preserve the records.

Indeed $H$ acts diagonally on $T$ and the second coordinate.
The orbit $([t]\setminus T)\times[12]$ satisfies the pointwise
kernel condition and can occupy almost the entire set.
On the second coordinate set $U$ is trivial. In
$(1,\ldots,11,12)$ replace the last entry $12$ by $13$. The two
name functions agree. In $(1,\ldots,10,12,11)$ replace the last
entry $11$ by $13$. The name functions differ by a transposition.
Yet swapping $11$ and $12$ in the first factor takes the first
change to the second and preserves the original colors. A
difference rank test here could reject a genuine correspondence.
The equivariant rule for reading a region in \secref{sec:records}
prevents this problem.
\end{example}

\begin{lemma}[Pointwise stabilizers of small classes]\label{lem:smallclass}
With the preceding data, necessary tables of arity at most $4s+23$
give, unless there is an exit, the estimates
\begin{align}
 \Pr_{z\in Z}[\varphi(H_z)\ne S]&\le C_1s/t,\label{eq:badpoint}\\
 \Pr_{z\in Z}[\varphi(H_{(P_a(z))})\ne S]&\le C_1D^c s/t .
                                                     \label{eq:badclass}
\end{align}
Here $P_a(z)$ is the entire class of $z$, probabilities are uniform,
and $C_1$ is absolute. The second estimate applies when the
partition is supplied.
\end{lemma}
\begin{proof}
There are at most 23 background labels. Indeed, to substitute
one entry of $v$, keep its eleven other entries, and in one test
a disjoint ordered twelve-set $v_0$ as well. Since
$s/t=O(2^{-r})$ and $\log(\floor{(t-24)/2}/s)\ge r/2$ eventually,
\[
 \binom{\floor{(t-24)/2}}s\ \ge\ 2^{sr/2}>4b^{2c} .
\]
Thus \lemref{lem:shorttable} applies to the following three
matrices. The row and column permutations in each use are common
to all replacements for the given background by \eqref{eq:orbitname}.
\begin{enumerate}
\item Use the same-class matrix of $P_v$. By \eqref{eq:changed}
one substitution changes the entire class for at most a fraction
$O(Ds/t)$ of the points. For disjoint $a,v_0$, substitute the
entries of $v_0$ in $a$ one at a time to compare $P_a,P_{v_0}$.
No forbidden twelve-set is kept in this test.
\item Use the diagonal of $f_v$ on $Z$. One substitution changes
a fraction $O(s/t)$ of the values.
\item Keep $v_0$ in the background. In $Z^c$ take the set $R_{v_0}$
of tuples contained in a single $P_{v_0}$-class. Use the diagonal
of $f_v$ restricted to this set. The names are assigned on
\emph{all} of $Z^c$ before restriction. The set has size at most
$bD^{c-1}$ and at most $b^c$. One substitution changes a fraction
$O(s/t)$ of its values.
\end{enumerate}

For $\tau\in S$, equality $f_a(z)=f_{a\tau}(z)$ says exactly
that an element of $H$ realizes the reordering $\tau$ and fixes
$z$. Here $a\tau$ sends index $i$ to $a(\tau i)$.
Indeed $t_{a\tau}^{-1}z=u t_a^{-1}z$ gives the element
$t_{a\tau}u t_a^{-1}$, and conversely. This element need not
preserve $R_{v_0}$. Go from $a$ to $a\tau$ by at most eleven
transpositions, each realized by three substitutions through a
spare label, avoiding $v_0$ when required. All ordered transporters
are available at the intermediate steps. Only the final reordering
has to be even. Sum the bounds along each path and then over
the constant number of $\tau$. This gives \eqref{eq:badpoint}
and at most $O(bD^{c-1}s/t)$ tuples failing retention in $R_{v_0}$.

Consider a class common to $P_a$ and $P_{v_0}$ whose pointwise
stabilizer does not map onto $S$. If its set stabilizer already
fails to surject, any point in the class repeated $c$ times
witnesses failure, since $P_a$ is invariant under $H$.
Otherwise the image of the pointwise stabilizer is proper and
normal in $S$, hence trivial. The action of the set stabilizer
on the class carries the quotient. By \thmref{thm:witness} there
is a failing tuple in it, padded to length $c$. Each such class
therefore costs at most $D$ points per failing tuple. Add the
changed classes from (i) to obtain \eqref{eq:badclass}.

There are at most $t^{23}$ backgrounds per test. Construction
of the tuples and the bit bound in \lemref{lem:shorttable} give
the stated cost in \thmref{thm:hist}.
\end{proof}

\subsection{From a subgroup action to a common action}

A saved coordinate usually belongs to a subgroup $C\le G$, while
\lemref{lem:smallclass} needs a $G$-set. Inducing the entire
action independently over $G/C$ would give too many points.
We use only the cosets incident to one point at a time.

\begin{lemma}[Induction over a point]\label{lem:pointinduce}
Let $J=C\cap H$ and $X$ be a nonempty explicit $C$-set. Suppose
\begin{equation}\label{eq:slotlimit}
          e=[G_w:G_w\cap C],\qquad e(1+\log|X|)\le A_0 y .
\end{equation}
If $|\Delta|\ge 2^{-B}|Gw|$, the tests above give, unless there
is an exit,
\begin{equation}\label{eq:rare}
 \Pr_{x\in X}[\varphi(J_x)\ne S]<2^{-4Bc},\qquad
 \Pr_{x\in X}[\varphi(J_{([x])})\ne S]<2^{-4Bc}.
\end{equation}
The second test takes a $J$-invariant partition with classes
$[x]$ of size at most $2^B$.
\end{lemma}
\begin{proof}
At each point $v\in Gw$ place a slot for each distinct coset $gC$
with $gw=v$ for some representative $g$. There are $e$ slots at
$v$. The same coset may appear at more than one point. A slot
$(v,gC)$ has as its possible values the fiber at $gC$ of
$G\times_C X$, where $(gh,x)\sim(g,hx)$ for $h\in C$.
An element of $Z$ consists of one point $v$, a choice of value
in every slot there, and a marking of exactly $j$ of those slots.
This is a $G$-set with
\[
             |Z|=|Gw|\binom ej |X|^e\le 2^{(1+A_0)y}.
\]

At $w$ take the slot orbit $O=H_w C/C$, of size $d$, and set
$j=\max(1,\floor{e/(2d)})$. Uniform markings meet $O$ exactly
once with probability at least $1/8$. For $j=1$ the fraction
$d/e$ exceeds $1/4$. Otherwise $jd/e\ge1/4$. Conditional on a
particular marked draw hitting $O$, the expected number of other
hits is $(j-1)(d-1)/(e-1)\le1/2$. Sum the probabilities of the
disjoint events specifying the unique hit.

Transport $O$ by $H$ over $\Delta$. At a unique hit the stabilizer
must fix the distinguished slot. Move the point and slot by $H$
to $w,C$. The stabilizer then lies in $J$ and fixes its value
$x\in X$. For the class test form a class in $Z$ by allowing only
this value to vary in $[x]$. Two choices of the transport differ
by an element of $H_w\cap C\le J$. This makes the partition
well defined and $H$-invariant, using singleton classes elsewhere.
The pointwise stabilizer of this class maps into a conjugate of
$J_{([x])}$.

At a unique hit the transported value is uniform. A failed bound
in \eqref{eq:rare} thus gives a fraction at least
$2^{-(4c+1)B}/8$ of bad points in $Z$. But
\lemref{lem:smallclass} bounds it by $O(2^{Bc-r})$.
This is impossible for large $r$ since $r\ge(8c+16)B$.
\end{proof}

\lead{Two applications}
Taking $X$ to be a singleton gives $\varphi(J)=S$.
Replacing $C$ by $C\cap G_w$ leaves $e$ unchanged and gives
$\varphi(J_w)=S$. We also need to prevent the quotient from
acting only on the names of many small components.

\begin{lemma}\label{lem:names}
Suppose $C$ permutes $u\ge1$ components, $eu\le4y$, and
$\varphi(J)=S$. Unless there is a table exit, the permutation
action of $J$ on the component names cannot carry this quotient.
\end{lemma}
\begin{proof}
Use $X=\{0,1\}^{[c]\times[u]}$, which satisfies
\eqref{eq:slotlimit}. Otherwise, by \thmref{thm:witness}, some
tuple $z$ of $c$ component names has a stabilizer missing
$\tau\in S$. Consider the real multilinear polynomial
\[
 \sum_{\substack{g\in J\\\varphi(g)=1}}\prod_{i=1}^c x_{i,gz_i}
 -
 \sum_{\substack{g\in J\\\varphi(g)=\tau}}\prod_{i=1}^c x_{i,gz_i}.
\]
The two sets of tuples are disjoint, so the polynomial is
nonzero. Fix the variables outside one monomial of highest degree.
Its coefficient persists. Multilinear interpolation on the
remaining Boolean cube gives at least one nonzero evaluation.
Thus the polynomial is nonzero on a fraction at least $2^{-c}$
of $X$. If a stabilizer of such a table realized $\tau$, left
multiplication would pair the sums. This contradicts
\eqref{eq:rare}. The algorithm tests $X$ and never evaluates the
sum over the group.
\end{proof}

\section{A tree of actions for one point}\label{sec:treeofactions}

We now prove \thmref{thm:hist}. The tree records actions and
decompositions available to any later subgroup. Each visit starts
at the root, finds one relevant leaf, and replaces that leaf.
We use \lemref{lem:pointinduce} only with a coordinate already
defined for a subgroup $C$ of the current $G$. A decomposition
computed inside $J=C\cap H$ becomes available for future use
only after the descent to $U$.

\subsection{What is stored}

A permutation leaf consists of a $C$-action on $b$ points and a
point $v$ fixed by $C\cap G_w$. On visiting it we require the
action of $J$ on $Jv$ to carry $\varphi|_J$. A linear leaf holds
a projective semilinear action of $C$, with $b$ the number of
vectors, and requires the action on all lines to carry the quotient
on a visit. We always first require $\varphi(J_w)=S$, as allowed
by \lemref{lem:pointinduce}. The sizes satisfy
\begin{equation}\label{eq:leafbudget}
                          x=\log b,\qquad ex\le y .
\end{equation}
We omit trivial factors of size zero. The initial leaf is the
action on $\Omega_0$ with $v=w,C=G$. It has the required property
by $H_{(\Delta)}\le U$.

After admission first pass to $C\cap U$. If a new coordinate
requires the stabilizer of a block containing $v$ or of a component
$i$, take it inside that group. For a later $G'\le U$ we have
\[
               G'\cap(C\cap U)_i=(G'\cap C)_i ,
\]
and likewise for the block. Restrict every old coordinate subgroup
by intersection with the new ambient group. Its relative point
index $e$ can only decrease, since the new coset action is
restricted to a subgroup orbit. This also explains why the
decomposition need not be invariant under the original group.

\subsection{Finding a leaf in the old tree}\label{sec:findleaf}

\lead{Blocks}
In a permutation action look at the blocks meeting $Jv$. If the
kernel on those blocks is killed by $\varphi$, descend to the
block action. Otherwise it maps onto $S$. Its kernels on the
nonempty intersections of blocks with $Jv$ are conjugate under
$J$ and their intersection is killed. By \lemref{lem:carry}
the block stabilizer on the intersection containing $v$ carries
the quotient. This intersection is the orbit of $v$ in that
stabilizer. The point index $e$ is unchanged since fixing $v$
preserves the block. Iterate for a tower of blocks. For a saved
restriction to an invariant subset retain the one containing $v$.

\lead{Products}
With $u$ equal factors on a Cartesian product,
\lemref{lem:names} forces the kernel $J_0$ on names to map onto
$S$. Its pointwise kernels on the individual $J_0$-orbits in
$Jv$ are conjugate, and so are killed separately. In particular
the kernel on $J_0v$ is killed. It is the intersection of the
kernels on its coordinate projections $J_0v_i$. Select a killed
one. The kernel in $J_i$ on $J_i v_i$ has commutator with $J_0$
inside the selected kernel. Thus $J_i$ carries the quotient on
that orbit. Use $C_i$ and $v_i$. The index $e$ grows by at most
$u$ and $x$ is divided by $u$.

\lead{Linear actions}
For an invariant flag the common kernel on all projective factors
is solvable in the acting image. Removing the field automorphism
leaves block scalars and the strictly upper block unipotent part.
Select a factor by \lemref{lem:carry}. A saved enlargement of the
field costs only another abelian kernel. For a direct sum or a
tensor product use \lemref{lem:names} when necessary and then
\lemref{lem:carry}. Two separately preserved factors cost no
increase of $e$. For $u$ equal permuted components, $e$ increases
by at most $u$ and each size is at most $x/u$. For tensors use
$d_0^u\ge u d_0$ for $u,d_0\ge2$. Thus \eqref{eq:leafbudget}
persists. Every use so far of \lemref{lem:names} has $eu\le y$.
Solvability of a common kernel is required only in the image that
already carries the quotient. The kernel mapping to that image
need only be killed by $\varphi$.

\subsection{Replacing a leaf}\label{sec:replaceleaf}

If $x\le4B$, take $Y$ to be all points or all lines of the old
leaf and test $X=Y^c$. By \thmref{thm:witness}, at least one
tuple fails retention, a fraction at least $2^{-4Bc}$.
We have $e(1+cx)\le(c+1)y$ since $x\ge1$. This contradicts
\eqref{eq:rare}. Hence $x>4B$.

\lead{A permutation leaf}
Take a maximal invariant tower for $J$ on $Jv$. The logarithms
of its relative degrees sum to at most $x$. Save every nontrivial
interval. If all have size at most $x-B$ this is sufficient.
Otherwise there is a unique interval of size greater than $x-B$,
called the large interval. There are at most $2^B$ blocks above
it and its lower blocks have at most $2^B$ points. We claim that
the quotient passes to the large interval.
\begin{enumerate}
\item If it passes above, a tuple of at most $c$ upper blocks sees
it by \thmref{thm:witness}. Each block contains at least a
$2^{-2B}$ fraction of the old points, since $|Jv|>2^{x-B}$ and
the blocks in $Jv$ have equal sizes. Testing the $c$th power of
the old point set contradicts \eqref{eq:rare}.
\item If it passes below, the pointwise stabilizer of the lower
block containing $v$ is killed, and the same holds in its
translates. Use these lower blocks and singleton classes outside
$Jv$ in the old point set. The fraction failing the class test
exceeds $2^{-B}$, again a contradiction.
\end{enumerate}
Here the upper block action, the action between upper and lower
blocks, and the inside of a lower block can be considered in
three steps by \secref{sec:findleaf}.

Let $E'$ denote the upper block containing $v$ and $D'$ the
corresponding lower block. Write $P$ for the primitive image of
$J_{E'}$ on the lower blocks it contains. We have
$\varphi|_{J_{E'}}=\psi\pi$ for the projection $\pi:J_{E'}\onto P$.
Since $J_w\le J_{D'}\le J_{E'}$ surjects onto $S$, the subgroup
$P_{D'}$ does too. Thus $P=(\ker\psi)P_{D'}$ and $\ker\psi$
is transitive. Choose a minimal nontrivial normal $M$ of $P$
and let $b'$ be the degree of $P$.
\begin{itemize}
\item An abelian $M$ gives a regular affine action. Replace this
interval by the corresponding linear leaf. Passing through the
linear part to the projective action loses only a solvable kernel.
\item For $M=T^u$ nonabelian of order greater than $(b')^2$,
\lemref{lem:primitiveM} gives equal Cartesian factors. Here
$u=1$ is impossible. In that case $M$ is nonregular simple with
trivial centralizer and $P/M$ solvable. So $M$ maps onto $S$
and intersects the transitive kernel trivially. It would
centralize that kernel, making it semiregular. Use the product
decomposition with $u\ge2$.
\item For $M=T^u$ of order at most $(b')^2$, make the interval
terminal, as explained below.
\end{itemize}
The other intervals remain stored in all three cases.

\lead{A terminal permutation action}
We justify why a later quotient cannot reach this action without
a table exit. Store the simple factors of $M$, and also those of
$C_P(M)$ if this is nontrivial. In the latter case both groups
are regular. In the regular coordinates for $M$, enumerate right
translations and test membership in $P$. A nontrivial intersection
is transitive by primitivity, hence contains all right translations.
Its factors are recovered from those of $M$. The common centralizer
of the stored factors in $P$ is trivial, since when both sides
occur their intersection is the center of $M$. With one side the
assertion is precisely $C_P(M)=1$.

On a later visit there are at most $2u$ names, with
$2eu\le4y$ by $u\log |T|\le2\log b'$. By \lemref{lem:names} and
\lemref{lem:carry} pass to the action by automorphisms of one
factor. Its actual $C_i$-image acts on itself by left translation.
Every point in this action fails retention. Yet the new index
$e'\le2ue$ satisfies
\[
 e'(1+\log|\Aut T|)\le e'(1+2\log|T|)\le12y
\]
by \lemref{lem:outerdegree} and \eqref{eq:leafbudget}. Thus
\lemref{lem:pointinduce} gives an exit. This uses the image
of the entire current coordinate subgroup $C_i$, not just the
image of $J_i$, which may not be a $C_i$-set under translation.

\lead{A linear leaf}
Take a maximal $J$-invariant flag in the given space $V$. Use
the full semilinear inverse image when the action is projective.
Invariant subspaces and maximal flags can be found by taking
spans of orbits of individual nonzero vectors and iterating on
quotients. The sizes of the successive factors, measured by
logarithms of the vector counts, sum to $x$. Save them all.
Again only a factor $V_2/V_1$ of size greater than $x-B$ needs
further treatment.

If the quotient passes to the lines of $V/V_2$, a tuple of at
most $c$ such lines detects it. A uniform old line projects onto
a given quotient line with probability at least $2^{-B}$.
Indeed each nonzero quotient vector has equally many lifts and
the quotient has at most $2^B$ vectors. For a quotient carried
on $V_1$, use the dual projective action and restriction of
linear functionals to $V_1$. The projective kernels on a space
and its dual coincide. In either case the $c$th power of the old
line set or its dual contradicts \eqref{eq:rare}. The common
kernel on the three projective factors is solvable, so the large
factor carries the quotient.

Apply \lemref{lem:semilin} relative to this quotient. Keep
enlarging the field until there is an actual decomposition or
case (iv). Decomposition gives size sum at most the size of the
large factor and individual sizes at most half of it. In case
(iv) the action is terminal. Indeed its projective order is at
most $|S|\log q_0$, or has logarithm at most $40(1+x)$ by
\eqref{eq:linebound}, with $q_0$ the final field size.
For the second estimate use $(\log d)^2\le 2d$ for $d\ge2$
and $d\log q_0\le x$. The regular set of the entire current
coordinate image, or of the stored terminal group containing it,
satisfies \eqref{eq:slotlimit}. Every point would fail retention
on a later visit. Again \eqref{eq:rare} rules this out.

\subsection{Charging all thresholds at once}\label{sec:thresholds}

For every $\alpha\ge1$ use the quantity
\[
 \Phi_\alpha=
     2\sum_{\text{permutation leaves}}(x-\alpha)_+
      +\sum_{\text{linear leaves}}(x-\alpha)_+ ,
       \qquad (z)_+=\max(z,0),
\]
omitting terminal actions. None increases because the sum of
sizes does not increase and a linear leaf never becomes a
permutation leaf. For $B\ge\alpha$ the leaf being changed has
$x>4B$. When all new sizes are at most $x-B$, if at most one
exceeds $\alpha$ the largest size bound gives a drop of at least
$\alpha$. If at least two exceed $\alpha$, use the bound on their
sum instead. This includes termination of a large factor and
its decomposition into factors of at most half its size. In the
remaining case a permutation interval of size greater than $x-B$
becomes linear. The change of coefficient alone saves more than
$\alpha$. Initially $\Phi_\alpha\le2y$, proving
\eqref{eq:historybound}. The updates did not depend on $\alpha$.

\lead{Cost of retaining the actions}
Use the saved left coset action for every later intersection
with $C$. At creation $[G:C]\le |Gw|e$ by incidence at $w$.
During the test only old actions are needed in $G$. New
decompositions are computed within $J$ or the indicated stabilizer.
After descent to $U$, a new coordinate $C_i^+=(C\cap U)_i$ has
\[
             [U:C_i^+]\le[U:C\cap U]\,u\le |Uw|eu .
\]
For an upper block containing $v$ omit $u$, since $C\cap U_w$
already preserves it. If the child starts in a subgroup of $U$,
restrict to its orbit. We never enumerate $[G:U]$ cosets for this
purpose.

All stored terminal sets and regular actions used in tests are
explicit within the stated bounds. Whether a kernel is killed
is decided on twelve labels. The number of nontrivial factors
at any time is at most $y$ by the size sum, and the number of
admissions including changes with one child is bounded by
\eqref{eq:historybound} at $\alpha=1$. Use paired generator
compression as in \secref{sec:permutation}. Trying each possible
surviving point, ordered injection, and step of descent multiplies
the table cost by only $2^{O(y)}t^{O(1)}$ and a polynomial in
the input length. Only admissions on the chosen branch take
effect. A finite trial stops as incomplete if a required construction
fails, for example if a terminal action is reached without a table
exit. All table exits use actual necessary
conditions independently of the estimates.
This completes the proof of \thmref{thm:hist}.

\section{Comparing an intermediate table}\label{sec:middle}

In the intermediate case $T<t<T_1$ of \secref{sec:relationexit},
the positions of the table are ordered injections into $[t]$.
There can be many more positions than labels. Yet fixing the
entries of an injection successively gives a tower of relative
degrees at most $t$, whatever the arity. We use this distinction
to bound the size and number of independent string comparisons
without assuming a bound on their running time.

\begin{theorem}[Intermediate tables]\label{thm:mid}
Let a group on $s$ explicit positions be given by generators,
with an invariant tower from each initial orbit to singletons.
Every relative degree is at most $d\ge2$. Put $d'=\min(s,d)$.
The exact transporter of two named colorings in this group can
be computed deterministically with at most
\begin{equation}\label{eq:midcost}
                       2^{O(\log(s+2)\log(d'+2))}
\end{equation}
general string comparisons and the same direct bit cost times a
fixed polynomial in the input length. Each comparison has at most
$(d')^{160}$ positions. An instance with $N'>0$ positions, including
its answer, uses $O((N')^3\log(N'+2))$ bits. Empty domains are
handled directly.
\end{theorem}

In this application the input group is $\Sym(t)$ acting on the
injections and $d=t$. Thus \eqref{eq:smaller} bounds the logarithmic
size of each independent comparison. The caller takes the full
table transporter, intersects it by sign with its actual label
image and lifts the intersection as a necessary condition on the
original inputs. Within the table comparison a coarser count of
increments suffices, so we can dispense with the history test.

\subsection{Marks on a chain of subgroups}

Let $P$ act on a point $z$ and its orbit. In a descending subgroup
chain starting at $P$ mark an adjacent step $H\ge U$ when
\begin{equation}\label{eq:mark}
       \varphi:H\onto S,\qquad U=\ker\varphi,\qquad
       Hz=Uz=\Delta,\qquad H_{(\Delta)}\le U ,
\end{equation}
where $S=\Alt(12)$. Thus $\varphi(H_z)=S$. One may insert
$H,U$ into an adjacent step $G\ge K$ if $G\ge H\ge U\ge K$.
The containment of the endpoints alone does not allow insertion
across intervening steps. Let $\sigma(P,z)$ be the maximum number
of marks. It is unchanged under passage to the faithful action
on $Pz$. In the forward direction the lost kernel on each $H$
fixes $\Delta$ pointwise. Conversely take inverse images of the
entire chain.

\begin{lemma}\label{lem:marks}
For $m=|Pz|\ge2$ we have $\sigma(P,z)\le10\log m-1$.
For $m=1$ the value is zero.
\end{lemma}

\begin{proof}
If $A\triangleleft H$ maps onto $S$ in \eqref{eq:mark}, its
kernels on the $A$-orbits in $\Delta$ are conjugate under $H$
and their intersection is killed by $\varphi$. By
\lemref{lem:carry} each orbit carries the restricted quotient.

\lead{A block system}
Let $B$ be the block of $z$. Take $A$ to be the kernel in $H$
on the blocks meeting $\Delta$. If $A\le U$, project the whole
chain to the block action. The step is still marked there.
Otherwise $A$ maps onto $S$. Its kernels on the nonempty block
intersections with $\Delta$ are conjugate and hence killed.
The commutator argument of \lemref{lem:carry} applies to $H_B$
on $\Delta\cap B$. Also $H_Bz=U_Bz=\Delta\cap B$, so this step
can be marked on the chain obtained by intersecting with $P_B$
and projecting inside the block. Thus the two smaller actions
together account for all marks.

\lead{A product action}
If $Pz=D^u$ with coordinate permutations and bijections inside
coordinates, let $P_i$ stabilize coordinate $i$ and $z_i$ be
its value. We claim
\begin{equation}\label{eq:productmarks}
           \sigma(P,z)\le u-1+\sum_{i=1}^u\sigma(P_i,z_i),
\end{equation}
with the right side computed on the respective coordinates.
For a marked step take $A$ to be the kernel in $H$ on the
coordinate names. If $A_z\le U$, take point stabilizers of the
whole chain and project to the names. The index at the marked
step is divisible by three, since $H_z/U_z\simeq S$ and the
projection kernel there is $A_z\le U_z$. There are at most
$v_3(u!)\le u-1$ such steps, where $v_l$ is the $l$-adic valuation.

Otherwise $A_z\triangleleft H_z$ still surjects. Hence so does
$A$, and the action on $Az$ carries the quotient. Its kernel
is the intersection of the kernels on $Az_i$. Choose a killed
kernel. The kernel in $H_i=H\cap P_i$ on $H_i z_i$ has commutator
with $A$ inside this killed kernel, and is therefore killed too.
Since $A_z\le(H_i)_{z_i}$ we have surjectivity and the same orbit
as $U\cap P_i$. Mark this step in the chain for that coordinate.
This proves \eqref{eq:productmarks}.

\lead{Induction}
Induct on $(m,|P|)$ in lexicographic order, using the faithful
image. A singleton cannot carry the quotient. In the imprimitive
case the two degrees in the block argument are smaller with
product $m$. Suppose now $P$ is primitive, and take a minimal
nontrivial normal subgroup $M$.

If $M$ is elementary abelian then $m=p^e$ and $P\le\AGL_e(p)$.
Take $l\in\{3,5\}$ different from $p$. Each mark consumes at least
one factor of $l$. Write $f$ for the order of $p$ modulo $l$
and $a=\floor{e/f}$. Only factors $p^{if}-1$, $1\le i\le a$,
contribute to the valuation. For $l\mid x$, taking $(1+x)$
to the $l$th power increases the valuation of its difference
from one by exactly one, and taking a power prime to $l$ leaves
it unchanged, by binomial expansion for odd $l$. Thus the
total is at most $a v_l(p^f-1)+v_l(a!)\le2e\log p$.

If $M=T^u$ is nonabelian of order at most $m^2$, put
$F=M C_P(M)$ and let $A$ be the kernel on its $u$ simple factor
names of $M$. Then $|F|\le m^3$, and $A/F$ embeds in
$\Out(T)^u$, hence is solvable. When $H\cap F$ surjects,
intersecting the chain with $F$ costs at least one factor of
three. Otherwise $H\cap F$ is killed and the normal image of
$H\cap A$ is solvable, hence trivial. Projecting the chain to
the names costs at least one factor of three. Together there
are at most $3\log m+v_3(u!)\le5\log m$ marks.

If $|M|>m^2$ use \lemref{lem:primitiveM}. The diagonal case is
impossible. For $u\ge2$ the product action gives the bound
\[
             u-1+u(10\log(m^{1/u})-1)=10\log m-1
\]
by \eqref{eq:productmarks} and induction. The coordinate actions
are transitive since $M$ acts transitively. For $u=1$, $M$ is
nonregular simple with trivial centralizer and solvable outer
quotient. A mark with $H=P$ would force $M$ to surject, intersect
the transitive $U$ trivially and therefore centralize it.
This is impossible. The first mark must occur in a proper subgroup,
where induction applies.
\end{proof}

\subsection{The algorithm and its calls}

Use the positions themselves as a single axis. On passing to an
orbit intersect the tower with it, discard degree-one intervals
and cap the inherited bounds $c_i$ on alternating sections by the
new degrees $b_i$ as in \secref{sec:state}. Initially $c_i=b_i$. In
\algref{alg:middle}, $t$ denotes the label degree of the current
top and can change on descent.

\begin{algorithmoutline}{alg:middle}{Comparison along a partition tower}
\emph{Input.} A group $G$, two colorings $X,X'$ of its positions
and the towers of \thmref{thm:mid}. In a branch $Ba$, translate
the source by $a$ and recurse in $B$.
\begin{enumerate}
\item Compare directly on at most one position. Process orbits
successively, carrying forward the current coset. On a transitive
domain refine the tower to a primitive top of degree $b\le d'$.
\item Outside \eqref{eq:johnson}, or with one slot and $t<t_*(12,2)$,
enumerate the top image. Use one lift of each element to branch
over the cosets of the top kernel.
\item With $u\ge2$ slots try each image of a fixed source slot.
In the target slot stabilizer insert the partition by the value
in that slot and recurse.
\item With one slot and $t\ge t_*(12,2)$ use the twelve-label
rule of \secref{sec:records} without the history test. Read each
increment recursively on the inherited tower. For a certificate
recurse in the label kernel for each allowed parity.
\item If step 4 produces a nonconstant table, apply
\thmref{thm:labels} with $k=12,A=2$. Only the new strings issued
by this reduction are independent comparisons. Intersect each
candidate by sign with the actual label image. For each nonempty
intersection take its full inverse image as a branch on $X,X'$,
even if only one candidate survives.
\end{enumerate}
\emph{Return.} Restore full kernels, compose with the chosen
representatives and merge the exact branch answers by
\eqref{eq:cover}. In the certificate case adjoin the known target
automorphisms. This gives $\Iso_G(X,X')$.
\end{algorithmoutline}

In step 2 the logarithm of the number of choices is $O(\log^2 b)$
outside \eqref{eq:johnson} by \thmref{thm:tops}, and bounded by
an absolute constant below the fixed threshold $t_*(12,2)$ of
\partref{part:relations}. Each element costs polynomial work.
Each kernel orbit has at most $1/b$ of the old size. In step 3
there are at most $u$ images. All independent alternating actions
on the slots remain before taking orbits, and the inserted
partition is strictly intermediate since all combinations occur.

In step 4 each stage enlarges the read region or exits. A
certificate gives at most two branches. In step 5 the one-slot
bound $c_i$ has already been tightened to $t$ by \eqref{eq:johnson}.
A proper named partition or nontrivial block system gives one
candidate with bound at most $t-1$. Otherwise, after merging the
internal choices of \thmref{thm:labels}, at most $t^{12}$ candidates
remain with common bound at most $t2^{-26}$. Preservation of
records and coverage in that theorem ensure that every solution
is included. Solving the current comparison in each lifted coset
therefore gives the exact answer by \secref{sec:rules}.

\lead{Counting entrances to increments}
For a fixed pair of ordered injections and choices of inputs the
actual domains used to read the regions are disjoint, as proved
in \secref{sec:records}. Each lies in an unread $H$-orbit $\Delta$
with $H_{(\Delta)}\le U$. There are at most $4t^{24}$ families.
At any truncation of a path take a point $z$ of its last nonempty
domain. Along that path the target domains are nested, also for
same-input comparisons, since translations change the source
colors. If $U$ is intransitive on $\Delta$, its orbits there
have equal size by normality. Thus the new domain is at most
half the old one. Otherwise $Hz=Uz=\Delta$ and we obtain a mark.

To see the adjacency required by \eqref{eq:mark}, at the parent
we have $G\ge H\ge U\ge K$, where $K$ is the actual remaining
group when the child orbit is chosen. Lift all four through the
ancestor projections to the parent action. Their projection
kernel fixes the whole parent domain, in particular $\Delta$,
and an element fixing $\Delta$ projects to one fixing it.
Now lift the child chain \emph{inside} the lifted $K$.
The newly restored kernel lies in the lifted $U$ and may move
points of $\Delta$ outside the child domain. This order puts
the mark before that child chain. By \lemref{lem:marks} at most
$11\log s$ entrances to increments occur on any path.

\subsection{The total direct cost}

Give the root mass one. For an orbit split distribute by actual
size. For enumeration first divide equally among choices, then
by size. At a record computation reserve $t^{-2}$ for all
increments, divide equally among the $4t^{24}$ possible families,
and allocate to each actual domain its size divided by the
current size times this share. Use the remainder for the other
exit, dividing equally over candidates or parities. Unused
shares may be discarded. External calls are counted at their
issuing node. There is no need to know the answers to distribute
an upper bound in this way.

Along a path take the logarithm of reciprocal mass. All size
ratios together cost at most $\log s$. At top enumerations
$\sum\log b\le\log s$, so those choices cost
$O(\log s\log(d'+2))$. Maintain
\[
       \rho=\sum_i(2\floor{\log b_i}-1),\qquad
       Q=\sum_i \log b_i\log c_i
\]
over nontrivial intervals. They start at most $2\log s$ and
$\log s\log d'$ and do not increase on restriction, tightening
or insertion. A proper insertion reduces $\rho$ by at least
one, since the relative degrees multiply. Thus there are at most
$2\log s$ multislot steps, each costing at most $\log d'$.
Each of the at most $11\log s$ entrances to increments costs
at most $30\log t\le30\log d'$ extra. Certificates remove the
top and are charged to $\rho$. A multiple-candidate exit lowers
$Q$ by at least
$26\log b\ge26\log t$ before orbit restriction, enough for the
$12\log t$ cost.

The remaining cost per other exit is
$-\log(1-t^{-2})\le3/t^2$. Whenever the path continues, the
interval disappears or its bound falls from $t$ to less than $t$.
Keep the identity of each surviving interval under restriction.
The values of $t$ at these exits cannot repeat during its lifetime.
There are at most $\log s$ initial intervals and at most two
born per insertion. The convergent sum of the reservation costs
is therefore $O(\log s)$. This proves the required path bound.

Amalgamate steps without change into their current node. Every
recursive edge reduces the domain size, strictly reduces the group
order, or inserts a genuine layer. In particular the labels are
read from the actual positions. An increment preserves the
intersection size of the top $j$-set with the prescribed twelve-set.
This takes at least two values on the full top, so the increment
domain shrinks strictly. Other single-slot exits restrict the
top. The initial order is at most $s!$, so the depth is polynomial
in $s$. Mass at any depth sums to at most one, giving
\eqref{eq:midcost} nodes.

The label reduction at these fixed parameters and the enumerations
cost at most a further $2^{O(\log^2(d'+2))}$ per node times
polynomial work, including the number of external tasks. This
fits \eqref{eq:midcost}. For each external call number the colors
jointly with at most twice the number of positions and compress
generators at issue and on return to at most $(N')^2$. Keep all
ancestor pairing data locally for lifting. This gives the bit
length claimed in \thmref{thm:mid} and completes its proof.

\ptitle{Reduction of relations on labels}{part:relations}{%
We reduce a nonconstant table to a relation on pairs or triples.
Correlations among rows restricted to a suitable set of columns
then determine the remaining points. The main issue is the choice
of these columns. When small cells do not suffice, we use a finite
geometry or a group of row differences.}

\section{Reducing a nonconstant table}\label{sec:reltable}

An auxiliary comparison in this part is a call for a \emph{full}
string transporter. Its input starts a fresh segment in
\secref{sec:relationexit}, or is an external call of
\thmref{thm:mid}. The table we compare initially is only a
necessary condition for the parent problem. We will specify
exactly which smaller tables are solved completely.

\begin{theorem}[Reduction on the labels]\label{thm:labels}
Let a named table of arity at most $k\ge2$ on $t$ labels be
nonconstant on some equality pattern. Let $A\ge2$ be integral
and $t\ge t_*(k,A)$ as defined below. There is a deterministic
reduction with the following outcomes.
\begin{enumerate}
\item An early proof of emptiness, or one necessary coset for a
proper named partition or a nontrivial system of equal-sized
blocks. This outcome uses no auxiliary comparisons.
\item A bound $2\le d\le t2^{-A(k+1)}$ and at most $t^k$ cosets
covering all table isomorphisms. Each fixes a correspondence of
ordered prefixes and gives the full isomorphism coset of a
specified at most ternary table on the remaining labels.
The groups of the cosets and of the auxiliary comparisons have
$a(G)\le d$. The number of comparisons and output cosets together
is at most
\begin{equation}\label{eq:relcost}
                                t^{\log(t/d)/A}.
\end{equation}
All these bounds, with the same choice of $d$, apply also
when all candidates fail and the output list is empty.
\end{enumerate}
Every call has at most $t^{160}$ positions and satisfies one
of the two specifications of \defref{def:segments} at scale $t$,
with the source property of \defref{def:source}. The direct
bit cost after numbering the colors is $t^{O(w_*)}$ times one
plus \eqref{eq:relcost}, with only $t^{O(w_*)}$ needed in (i).
Constants in the exponents are absolute.
\end{theorem}

\lead{Parameters}
We give all thresholds, since in the main algorithm $k,A$ grow
with the input. Use $\lambda$ to avoid confusion with the
alternating section measure $a(G)$. Throughout this part set
$\theta=1/1000$ and
\begin{equation}\label{eq:relconstants}
\begin{aligned}
 \lambda&=100 A(k+50),       & b&=4096(\lambda+1),& m_0&=2^{4b},\\
 s_0&=10^4(m_0+2)^4,        & s_{i+1}&=10^6 b s_i,& W&=10^4s_{m_0},\\
 \rho_i&=2^{-b(i+1)},        & L_i&=\rho_i^{-4}, & D&=(2L_W)^{W+1},\\
 H_0&=D^{10^6(W+1)^4},      & w_*&=10W+k+12, &t_*&=2\cdot 2^{H_0^{100}} .
\end{aligned}
\end{equation}
These parameters are local to this part. In particular $s_0$
is unrelated to the function in \secref{sec:historycall}.
Let $E_0(z)=z$ and $E_{i+1}(z)=2^{E_i(z)}$. Then
\[
                    w_*\le E_2(C\lambda),\qquad
                    t_*\le E_4(C\lambda)
\]
for an absolute $C$. Indeed $\log W=2^{O(\lambda)}$,
$\log D=O(bW^2)$ and $\log(H_0^{100})=O(bW^6)$.

\subsection{Isolating a short table}\label{sec:shortrelation}

Keep one equality pattern witnessing nonconstancy and use the
ordered injections of its distinct entries. A stable type of
width $w$ is obtained as follows. On tuples of all lengths up
to $w$, retain the given colors and equality pattern. At each
step append the previous types of subtuples and reorderings and,
where the width permits, the number of one-element extensions
of each previous type. Compress names jointly and stop when
there is no further split. We can include the empty tuple.
With $w=w_*$ this costs $t^{O(w_*)}$ since at most the number
of tuples many refinements are strict, and each has at most
$(w_*+1)^{O(w_*)}$ subtuple and order choices per tuple.
Every isomorphism preserves all the types. Compare multiplicities
on both inputs at each stage.

Distinct unary types give a proper named partition. Otherwise
look for a nontrivial equivalence given by a union of pair colors.
For each off-diagonal color take the components of the graph
joining pairs of that color in either order. Connectivity is a
union of colors. Indeed the number of intermediate points of
any pair of specified colors is determined by the endpoint type,
so powers of the adjacency matrix are constant on pair colors.
Any nontrivial equivalence of the stated kind would be detected
by a color inside one of its nonsingleton classes. The component
sizes are equal by unary homogeneity. These two exits give (i)
without calling a string comparison.

Let $j$ be the first length with a nonconstant type on injections.
Then $2\le j\le k$. Put $e=\max(0,j-3)$, choose a target prefix
of length $e$, and try its at most $t^e$ ordered preimages.
Every realized $j$-type can follow every $(j-1)$-injection since
the latter have one type. Thus a nonconstant relation remains.
For each prefix use the table of types on extensions by one,
two and three entries among the $q=t-e$ remaining labels, where
\[
                            q\ge 2^{H_0^{100}} .
\]
We call this the \emph{short table}. From now on stabilize it
independently to width $10W$ using just its own data. With a
prescribed target use its names and test the source for the
same records and counts. This makes all target choices independent
of the order of the source trials.

The longer original types with prefix determine every step of
this new stabilization. Projections and reorderings keep the
prefix, and equality patterns allow the prefix entries to be
excluded from extension counts. When $j\ge3$ we have $e+2<j$,
so all distinct pairs still have the same type. For $j=2$ the
prefix is empty. If the new types gave a nontrivial block
system then so would the original ones. In either case all
points have one type. Write $Q$ for the $q$-point set,
$\calC$ for the new unary, binary and ternary tables including
the old short colors, and \emph{ordinary types} for the stable
types up to width $10W$. Isomorphisms of $\calC$ and of the
short table on the whole of $Q$ coincide.

\reading{We must compute all isomorphisms of this independent
short table for the fixed prefix. A restriction supplied by a
higher-arity condition from the original problem could remove
some of them. In particular we cannot use such a restriction
in bounding the group after merging choices.}

\subsection{Two ways to begin}\label{sec:relstart}

For an ordered parameter tuple $p$ of length $i\le W$ a
\emph{cell over $p$} consists of the points $x$ of one ordinary
type of $(p,x)$. A cell is small if its size is less than
$\rho_i q$. We shall prove the following alternatives.

\begin{proposition}[Recovering rows]\label{prop:recover}
There is a choice using only the target short table that either
has the following comparison procedure, or gives the cell
bounds below. The procedure chooses $0\le h\le W$ and
\begin{equation}\label{eq:reldirect}
        d_0=\ceil{2\rho_h q},\qquad 2^{\lambda(4h+40)}d_0\le q.
\end{equation}
Using at most $q^{4h+40}$ calls and candidate cosets together,
it obtains cosets whose union is precisely all isomorphisms of
the short table. All call and candidate groups have $a(G)\le d_0$.

In the other outcome, for every $p$ of length $i\le W$, small
cells together contain fewer than $L_i$ points. No union of
cells has size in $[q^{1-\theta},\rho_i q]$.
\end{proposition}

\begin{proposition}[Naming points by vectors]\label{prop:vectorstart}
In the second outcome of \propref{prop:recover} one can obtain
the same comparison guarantee with
\begin{equation}\label{eq:relvector}
         h=W,\qquad d_0=\ceil{q^{2/3}},\qquad
                          2^{\lambda(4W+40)}d_0\le q .
\end{equation}
\end{proposition}

In both propositions the calls satisfy the degree, source and
position specifications of \thmref{thm:labels} with $q$ in place
of $t$. Work outside the calls costs $q^{O(W)}$. A discrepancy
of necessary types or counts can of course reject the current
prefix.

\begin{proof}[Proof of \thmref{thm:labels} from the propositions]
Fix the target plan and $d_0$ once for all source prefixes.
Put $\gamma=\log(q/d_0)$, so $40\lambda\le\gamma\le\log t$.
For each prefix there are at most $q^{\gamma/\lambda}$ calls
and candidate cosets. Merge all successful candidates within
that prefix by \eqref{eq:cover}. The bound on $a$ does not
automatically survive this merge.

Suppose a complete coset of $B$ is covered by $R\ge1$ cosets
of groups with $a\le d_0$. A largest intersection contains at
least $|B|/R$ elements. Translating it to the identity gives
$C\le B$ with $[B:C]\le R$ and $a(C)\le d_0$. For any
$D'\le B$ and $\pi:D'\onto\Alt(l)$, put $J=\pi(D'\cap C)$.
Then $[\Alt(l):J]\le[D':D'\cap C]\le R$ and $a(J)\le d_0$.
For $l>2d_0$ and $l\ge9$, every component
formed by its three-cycles has size at most $l/2$ by the first
paragraph of the proof of \lemref{lem:five}. Hence
$R\ge2^{\floor{l/5}}$. This proves
\[
                     a(B)\le\max(2d_0,8,5\floor{\log R}+4).
\]
No algorithm for general subgroup intersection is used here.

We have $\log R\le\log^2 t$. Take
\[
                     d=\max(2d_0,\ceil{\log(t+2)}^4).
\]
Then $\log(t/d)\ge\gamma/2$. When the first term dominates
use $\gamma-1$, otherwise use $\tfrac12\log t$. This gives
$d\le t2^{-A(k+1)}$ and
\[
       3t^k q^{\gamma/\lambda}
             \le t^{k+2+\gamma/\lambda}\le t^{\log(t/d)/A}.
\]
Each successful prefix now gives one coset on all labels. Its
group fixes the target prefix pointwise and acts by the full
short-table automorphism group on the complement. Every true
original solution has been covered. Intersection with the actual
single-slot group will use just sign. Work for the calls and
for merging on the explicit actions gives the direct bound of
the theorem.
\end{proof}

\section{Starting with a graph or a cell}\label{sec:startinggraph}

\subsection{Growing rooted balls}\label{sec:rootballs}

We will repeatedly need all isomorphisms among components of
vertex-colored graphs on at most $2q$ points per input, with
maximum degree at most $\Delta$, where $2\le\Delta\le q^{1-\theta/2}$.
Compare components of the same
size, also within an input. Fix a target root and enumerate
the source root. Starting with one point, maintain the exact
rooted transporter of the induced ball of each radius.

Give each point in the last layer $\Delta$ distinct slots.
Place each edge to the next layer in one slot at that point in
an arbitrary order. Extend the known old transporter by all
bijections of slots over corresponding points. On ordered slot
pairs compare occupancy, endpoint colors, equality of endpoints
and adjacency of endpoints of occupied slots. Solve this string
on the slot-pair action, then restore the full inverse image on
the old ball and slots. Some permutations of the old ball may
fix every slot. The occupied equality classes are exactly the
new points. Incidence with the last layer is recorded by slot
ownership. There are no edges to earlier layers. Conversely any
rooted isomorphism of the larger ball preserves the layers and
lifts by matching endpoints and completing empty-slot bijections.
Projecting to the old points and these classes gives exactly the
required answer for the new ball.

Before each comparison the kernel over the old ball is a product
of symmetric groups on at most $\Delta$ points. By
\eqref{eq:asection} all these call groups and rooted answer groups
have $a\le\Delta$. The number of positions is at most $q^6$.
For $m_l$ components of order $l$ in the two inputs combined
there are at most $\sum_l m_l^2 l^2\le16q^2$ calls over the
root choices and layers. Isolated points require no call.

\begin{lemma}[Removing the root]\label{lem:freeroot}
The full group of each component has
\begin{equation}\label{eq:freebound}
                       a\le 2\max(4,\Delta,\sqrt{2q})+1 .
\end{equation}
\end{lemma}
\begin{proof}
For any subgroup mapping onto $\Alt(l)$ let $J$ be the image of
a point stabilizer. It has $a(J)\le\Delta$ and index at most
$2q$. If $f=\floor{l/2}>\max(4,\Delta)$ take the product of
alternating groups on two disjoint $f$-sets. Its intersection
with $J$ projects properly to each factor by the bound on $a(J)$.
A proper subgroup of $\Alt(f)$ has index at least $f$ by simplicity
and comparison with the order of $\Sym(f-1)$. Thus $f^2\le2q$.
\end{proof}

Merge root choices by \eqref{eq:cover}, obtaining common component
types, internal groups and maps between isomorphic components.
When the components may move independently among their copies
of the same type we must include the number of components in the
maximum for $a$. Later we will permit only those component
movements determined by earlier columns.

\subsection{Locating enough starting points}\label{sec:getcolumns}

If the off-diagonal pair colors of $\calC$ are nonconstant, group
each color with its transpose. Each resulting undirected graph
is connected by the connectivity test of \secref{sec:shortrelation}.
If its degree is at most $q^{1-\theta}$, use the preceding
algorithm on the whole graph and compare $\calC$ in its full
transporter. This gives \eqref{eq:reldirect} with $h=0$.
Assume henceforth every such undirected degree is larger.

Check for a single cell of size precisely $\rho_i q$, and check
the total size of the small cells, at each length $i\le W$.
The margins in \eqref{eq:relconstants} give
\[
                  q^{\theta/4}>D^{100},\qquad D\ge\rho_W^{-4}.
\]
If there is no equality and the small-cell bound holds,
there is no union of intermediate size. Indeed all small cells
together are below the lower threshold and any other cell is
above the upper one. An equality gives a starting set $C$ with
its symmetric group and $h=i$.

If the total size bound fails, take the first failing length $i$.
By unary homogeneity $i\ge1$. Write the parameters as $(p,u)$.
Take a single small cell of size at least $L_i$ if available,
and otherwise accumulate small cells in name order until first
reaching $L_i$. This gives a list defining $R_u$ with
$L_i\le |R_u|<\rho_i q$, since in the accumulation case its
size is below $2L_i$. If $|R_u|\ge q^{1-\theta}$ use $C=R_u$
and its symmetric group with $h=i$.

Otherwise the earlier large cells over $p$ number at most
$1/\rho_{i-1}$ and the earlier small cells contain fewer than
$L_{i-1}$ points. Some large cell $C$ over $p$ has
\[
      c=|C\cap R_u|\ge (L_i-L_{i-1})\rho_{i-1}>2/\rho_i .
\]
Let $B'$ be the old cell containing $u$. In disjoint named copies
of $B',C$ join $x$ to $y$ when $y\in C\cap R_x$, using the
same type list on $(p,x)$. Stable counts give constant row
degree $c$ and constant positive column degree. If $B'$ were
small, there would be fewer than
$L_{i-1}q^{1-\theta}<\rho_{i-1}q\le |C|$ edges, impossible.
Thus both cells are large. Each degree is at most
$q^{1-\theta}/\rho_{i-1}<q^{1-\theta/2}$ and each component has
at least $c$ right vertices. Compare the graphs with all
same-type component permutations allowed. By \eqref{eq:freebound}
and the bound $q/c$ on the number of components the group has
$a<\rho_i q$. We use $h=i$ but only $p$ needs to be prescribed.
The additional point $u$ was used to discover the list. These
bounds hold throughout the ordinary type of $p$, even if the
graph isomorphism types differ.

Thus a start gives a set $C$ of size at least $q^{1-\theta}$
and a named set or a named bipartite graph. For several pair
colors we use one start. For one pair color we will choose two
of the same parameter type. The choice will be justified in
\secref{sec:rowfinish}.

\lead{Overlapping sets}
Let $R$ be the union of the actual points used in the starts.
Work first on disjoint named copies, even if two sides of a
graph overlap. In the independent product of the exact transporters
compare equality of actual points across the copies and the pullback
of $\calC|_R$. Group the tuples by the fixed sequence of copy
names, giving at most $4+4^2+4^3$ tables. Every coordinate has
at most $q$ values. Solve successively, restoring the whole kernel
and updating the representative each time. Project to equality
classes. A map of $R$ preserving the named sets, the initial
bipartite relations and the induced table lifts uniquely to
the copies. Thus we have exactly the group of these conditions
on $R$. Projecting a single graph just to its right side could
have lost a condition on its left side.

\section{Rows that can be recovered from a few columns}\label{sec:rows}

We show how to recover the remaining points from a start. The
pair-color and triple-color cases use different numerical rows.
In both cases we need equal row lengths, weak correlation between
different rows, and enough squared length on the known columns.
All rows are computed from the original full table. Restriction
to columns never involves recomputing the stable types on a
smaller universe.

\subsection{Rational rows from pair colors}\label{sec:rationalrows}

Suppose there are several colors of distinct ordered pairs.
Let $\calA$ be the real span of their matrices and $I$. It
is closed under transpose and multiplication by reordering
and counting the intermediate point over two fixed endpoints.
Each color has constant out- and indegrees, which agree by the
total count. Call the union of a color and its transpose a
class and write $d$ for the least undirected degree. We are
in the case $d>q^{1-\theta}$ after \secref{sec:getcolumns}.

\begin{lemma}[Rational rows and cuts]\label{lem:cut}
In deterministic polynomial time we can choose from the named
data a rational matrix $V\in\calA$ with rows $v_x$ such that
\begin{equation}\label{eq:rowangles}
 \|v_x\|^2=\nu>0,\qquad
          |\langle v_x,v_y\rangle|/\nu\le q^{-0.24}\quad(x\ne y).
\end{equation}
The squared weights $P_{xy}=V_{xy}^2/\nu$ are symmetric with
zero diagonal. For every nonempty proper $R\subset Q$,
\begin{equation}\label{eq:cut}
 \sum_{x\notin R,\ y\in R} P_{xy}
             \ \ge\ \frac{d}{3q}\frac{|R|(q-|R|)}q .
\end{equation}
\end{lemma}
\begin{proof}
If there is one undirected class, the two different pair colors
are transposes of each other. Take the difference of their
matrices in name order. It has zero row sum and squared row
length $q-1$. Since $VV^{\mathsf T}$ is symmetric and constant
on colors, every off-diagonal entry is $-1$.

For more than one class we construct a symmetric $V$. For each
class adjacency matrix $A$ take $\xi=q^{-6}$ and
$K=\ceil{\sqrt q/100}$. Try multiples $z$ of $\xi$ in
$[-2q,2q]$ and successive doublings $s$ from $\xi$ up to and
including the first value at least $2q$. In the order of common
names and numerical parameters use the first successful test
\begin{equation}\label{eq:filter}
 \begin{gathered}
 B=s^2\big((A-zI)^2+s^2I\big)^{-1},\qquad
 V=B-q^{-1}\tr(B)I,\\
                        \tr(V^2)\ge 2^{-16}\sqrt q .
 \end{gathered}
\end{equation}
The inverse belongs to $\calA$ by the characteristic polynomial
identity. Thus $V$ has zero diagonal. Its operator norm is at
most one since the eigenvalues of $B$ lie in $[0,1]$. We have
\[
  \nu=(V^2)_{xx}\ge 2^{-16}q^{-1/2},\qquad
  \sum_y(V^2)_{xy}^2=(V^4)_{xx}\le\nu .
\]
Each off-diagonal value occurs in at least $d$ places in its row.
Dividing its bound $\sqrt{\nu/d}$ by $\nu$ gives
$256q^{1/4}/\sqrt d\le q^{-0.24}$, proving \eqref{eq:rowangles}.

\lead{Why a test succeeds}
Suppose every test fails for one $A$. Take a shortest closed
interval containing at least $r=\ceil{q/16}$ eigenvalues with
multiplicities. Write $\ell$ for its length. The spectrum is in
$[-q,q]$. Choose $z$ nearest the midpoint and the first $s$
at least $\max(\ell,\xi)$. At least $r$ values are within $s$
of $z$, giving eigenvalues at least $1/2$ in $B$. Those farther
than $2s$ give values at most $1/5$. If at least $K$ were this far
away, the formula for variance by pairwise differences would give
\[
                  \tr(V^2)\ge rK(1/2-1/5)^2/q>2^{-16}\sqrt q .
\]
Thus more than $q-K$ eigenvalues lie in an interval of length
$4s$. If $\ell>\xi$, divide it into nine equal pieces. Each is
shorter than $\ell$ and together they contain at most $9(r-1)<q-K$
values. Consequently $\ell\le\xi$ and $s=\xi$.

We next convert concentration around $z$ to an exact small-rank
statement at an integral shift. Write $A-zI=J+T$, taking $J$
on the spectral directions farther than $2\xi$ from $z$.
Then $\rk J<K$ and $\|T\|_{\rm op}\le2\xi$. For entrywise
multiplication $\circ$, the zero diagonal and binary entries give
\begin{align*}
 (z^2+z)I&=(A-zI)^{\circ2}-(A-zI),\\
 \|(z^2+z)I-(J^{\circ2}-J)\|_{\rm F}
    &=\|T\circ(A-zI+J)-T\|_{\rm F}\\
    &\le(4q+3)2\sqrt q\,\xi < q^{-4}.
\end{align*}
Here $\|\cdot\|_{\rm F}$ is the Frobenius norm. Expanding into
rank-one terms gives $\rk(J^{\circ2}-J)\le K^2+K<q$.
Apply the estimate to a unit vector in the kernel. Then
$|z^2+z|<q^{-4}$. One of $|z|,|z+1|$ is at least $1/2$, so
$|z-\lambda_A|<2q^{-4}$ for some $\lambda_A\in\{0,-1\}$.
At most $K$ eigenvalues of $A-\lambda_A I$ have absolute value
above $3q^{-4}$, and these are bounded by $q+1$. If the rank
were at least $2K$, the product of all nonzero eigenvalues would
have absolute value at most $((q+1)3q^{-4})^K<1$. Up to sign
it is the lowest nonvanishing coefficient of an integral monic
characteristic polynomial. Hence the rank is less than $2K$.

If all classes failed, take $E=\bigcap_A\ker(A-\lambda_A I)$.
There are at most $(q-1)/d<q^\theta$ classes, so
$\dim E>q-2Kq^\theta>1$. On $E$ the sum
$\sum_A A=\mathbf1\mathbf1^{\mathsf T}-I$ is scalar. It must act
as $-I$, so $E\perp\mathbf1$ and just one class $A_0$ has
$\lambda_{A_0}=-1$. The orthogonal projection onto $E^\perp$
is a polynomial in $\sum_A(A-\lambda_A I)^2$ obtained by assigning
zero at zero and one at each distinct positive eigenvalue.
It lies in $\calA$. By symmetry it is $cI+\sum_A c_A A$.
On $E$ this gives $c=c_{A_0}$. The squared distance of two
projection columns adjacent in $A_0$ is $2(c-c_{A_0})=0$.
Connectivity forces rank one, so $E=\mathbf1^\perp$.
An adjacency matrix of any other class annihilates $E$ and hence
has constant rows. This contradicts its having no loops and
at least one edge. Thus \eqref{eq:filter} succeeds.

\lead{Every cut has weight}
$P$ is a convex combination of the normalized adjacency matrices
$A/d_A$ of the classes, with $d_A$ their degrees. For one class
the diameter $D_A$ is at most $3q/d_A$, since closed neighborhoods
at every third point on a shortest path are disjoint. Choose two
independent uniform endpoints and a uniform shortest path between
them. Define $C_j$ to have entry $1/(A^j)_{xy}$ on pairs at
distance $j$ and zero elsewhere. It belongs to $\calA$ since the
powers are constant on colors. The expected number of traversals
of a directed edge $(u,v)$ is
\[
       q^{-2}\sum_{j=1}^{D_A}\sum_{i=1}^j (A^{i-1}C_j A^{j-i})_{uv}.
\]
Indeed we have fixed the length and the step traversing the edge.
The total length forces both partial walks to be shortest. The
sum is symmetric and belongs to $\calA$, hence is constant on
the directed edges of the class. It is at most $D_A/(qd_A)$
by summing traversals. Endpoints outside and inside $R$, in
that order, force at least one entrance. Divide their probability
$|R|(q-|R|)/q^2$ by this per-edge bound and by $d_A$. Taking
the convex combination gives \eqref{eq:cut}. The argument does
not use an edge-transitive automorphism group.

\lead{Exact computation}
There are $O(q^8\log q)$ rational tests. Clearing denominators
before inversion gives $O(\log q)$-bit entries and minors of
$O(q\log q)$ bits. Elimination uses ratios of minors. Use the
determinant and $q$ as factors in the common denominator and
square to compare with the threshold. Spectral projections and
random paths are used only in the proof.
\end{proof}

\subsection{Letting one column permutation move all components}
\label{sec:samerows}

Suppose we have the complete transporter of the old points $R$
with their marks, initial relations and induced $\calC$. Its
target group is $K$. Allow additional named sets of auxiliary
points with relations, keeping the full transporter including
those points. The column domain $\Gamma$ is a named subset of
$R$ or a product of two named subsets. A new batch $U$ is to
be added. On both inputs the full rows $v_x$ satisfy
\eqref{eq:rowangles}, and for $x\in U$ the restrictions $w_x$
to $\Gamma$ satisfy
\[
                            \|w_x\|^2\ge q^{-6\theta}\nu .
\]
Assume that every map preserving the desired enlarged data, including
the old marks, $R,U$ and $\calC|_{R\cup U}$, must transport
these restricted rows entry by entry. We need the full coset of
such maps. In particular we cannot freely permute the components
of a graph on $U$ just because they look alike.

Join two distinct points of $U$ in a graph $F$ if the absolute
inner product of their unit restricted rows exceeds
$\tau=q^{-1/10}$. A row with $j>0$ neighbors, normalized after
restriction and padded with zeros, has sum of squared inner
products with the neighboring \emph{full} unit rows greater
than $j\tau^2q^{-6\theta}$. The latter sum is bounded by the
largest eigenvalue of their Gram matrix, at most
$1+(j-1)q^{-0.24}$ by the absolute row sum. It follows that
$j\le2q^{1/5+6\theta}<q^{1/4}$. Compute all the component
types, internal groups and inter-component maps by
\secref{sec:rootballs}, postponing any choice of a permutation
of the components.

For a component $D'$ and a graph isomorphism type $\iota$ put
\begin{equation}\label{eq:momrows}
    u_{D'}=\sum_{x\in D'} \frac{w_x^{\otimes 16}}{\|w_x\|^{16}},
          \qquad
    M_\iota=\sum_{D'\text{ of type }\iota}u_{D'}^{\otimes3}.
\end{equation}

\begin{lemma}[Recognizing a collection of component vectors]
\label{lem:momrows}
A bijection of the old columns transports the tensors $M_\iota$
if and only if it matches the individual $u_{D'}$ within types.
The resulting component correspondence is unique.
\end{lemma}
\begin{proof}
The vectors are linearly independent on each input.
Even powers give $\|u_{D'}\|^2\ge |D'|$, and two different
components have inner product between zero and
$|D'||D''|\tau^{16}$. For $\sum c_{D'}^2=1$ the off-diagonal
part of the Gram form of $u_{D'}/\sqrt{|D'|}$ has absolute value
at most
\[
 \tau^{16}\left(\sum_{D'} |c_{D'}|\sqrt{|D'|}\right)^2
                                 \le q\tau^{16}=q^{-0.6}<1 .
\]
Align columns by the proposed bijection and fix one type. Contract
the first factor of the tensor with every linear functional.
By independence the image is exactly the span of $u_{D'}\otimes
u_{D'}$ over that type. The rank-one lines in this space are
precisely the displayed generating lines. In fact for the matrix
$B$ of columns $u_{D'}$, the rank of $B\diag(c)B^{\mathsf T}$
is the number of nonzero coefficients, by a left inverse of $B$.
Thus equality matches the vector lines, including detection of
an empty collection. Contract three times with a dual basis
functional on each line. The real scale factor has cube one,
so is one. The converse is immediate from \eqref{eq:momrows}.
\end{proof}

On $\Gamma^{48}$ compare the list of values of all $M_\iota$ as
a named color. Use the old action on columns and take back the
whole inverse image on the old domain, including auxiliary
points. Each old representative and each target generator now
determines a unique component movement, respecting composition.
Lift it by any of the known graph maps on each component and
include all the internal graph groups.

This describes exactly the transporter of the old conditions
together with $R,U$, the graph $F$ and the table
\begin{equation}\label{eq:rowcondition}
      (x,\mathbf y)\longmapsto u_{D'(x)}(\mathbf y),
                  \qquad (x,\mathbf y)\in U\times\Gamma^{16},
\end{equation}
where $D'(x)$ is the component containing $x$. Every lift
respects these conditions. Conversely a map respecting them
transports components by type and their vectors individually,
so its old restriction passed \eqref{eq:momrows}. The only
remaining kernel over the whole old domain consists of the
independent internal graph groups. Thus by \lemref{lem:freeroot}
the bound on $a$ becomes at most $\max(a(K),\ceil{q^{2/3}})$.

Compare the required induced table within this exact coset.
A desired solution matches the restricted rows and therefore
is present. Afterward the graph, \eqref{eq:momrows} and
\eqref{eq:rowcondition} can be dropped since the new induced
table and batch marks imply them. Keep any auxiliary points
and relations in the old description throughout.

\subsection{From a start to the full relation}\label{sec:rowfinish}

\begin{proof}[Proof of \propref{prop:recover}]
With several pair colors use \lemref{lem:cut}. Verify across the
inputs the rational assigned to each color and the squared row
length. All choices of the test are preserved by a color-preserving
bijection, so a mismatch suffices for rejection. If $R\ne Q$,
use $\Gamma=R$ and take all points outside it retaining a fraction
at least $q^{-6\theta}$ of their squared length. By \eqref{eq:cut}
the average retained fraction outside $R$ is at least
$q^{-2\theta}/3$, since $|R|\ge q^{1-\theta}$. The batch is
nonempty. Each entry is a common function of a named pair color.
Use \secref{sec:samerows} and repeat at most $q$ times.

\lead{When all distinct pairs have one color}
Take a nonempty proper color $T$ of distinct triples. There are
$d_3$ extensions to this color for any prescribed two distinct
entries in any prescribed two places. Constancy follows from
the pair type and agreement among places from counting all
triples. On distinct triples use
\[
                    v_x(y,z)=\ind{T}(x,y,z)-d_3/(q-2)
\]
and elsewhere use zero. Row lengths are equal and positive,
and column sums vanish. The inner product of two different
rows is constant by counting $y,z$ over the pair of row labels,
so its normalization is $-1/(q-1)$. This gives
\eqref{eq:rowangles}. The normalized squared weights of each
row give each single value of either coordinate weight at most $1/(q-1)$,
by constancy off the row label.

Choose independently and uniformly two starts with replacement
from the realizations of the same parameter type in the target.
For a bipartite start use $p$ and its right cell $C$ for this
choice, keeping the entire graph as data. In general $C$ is
defined by the specified type list. With $\beta=|C|/q$ a point
is in $C$ with probability $\beta$, and two distinct points are
both in $C$ with probability
\[
                     \frac{|C|(|C|-1)}{q(q-1)}\le\beta^2 .
\]
Indeed fix the two points first and count the parameters by
extension counts, using at most $W+2$ entries. The pair type
is constant. Now use $\Gamma=C_1\times C_2$. The mean retained
fraction in each row is $\beta^2\ge q^{-2\theta}$ and its variance
is at most $2/(q-1)$. To see this, sample two columns independently
from the squared weights of that row. If they differ in both
coordinates the covariance of their retention indicators is
nonpositive. Agreement in either coordinate has total probability
at most $2/(q-1)$.

The gap from the mean to $q^{-6\theta}$ is at least
$q^{-2\theta}/2$. By the second moment bound and summing over
the rows, a pair of starts exists for which at most $32q^{4\theta}$
rows fall below the threshold. Find it by deterministic enumeration
of the two parameter lists in the target. Apply
\secref{sec:samerows} once to the passing rows outside $R$ if
any. For the remaining exceptions use an independent symmetric
group and compare the full table in the product. The extra
bound on $a$ is at most $\max(2,32q^{4\theta})$.

\lead{Coverage, descriptions and cost}
Choose all marks, starts and batches on the target before any
auxiliary call. Try each preimage of the parameters on the
source, using the same type lists and thresholds. Check the
sizes, counts and inequalities at each trial. Any true
isomorphism supplies a successful trial by its parameter
preimages, preserving each intermediate condition. Conversely
every retained coset preserves $\calC$ on the whole of $Q$.
A member need not realize the trial parameters pointwise.

There are at most $q^{2h}$ trials. Each uses at most two start
graphs, at most $q$ batches of at most $16q^2$ graph calls plus
the moment and induced table calls, and the copy and exception
comparisons. Including candidates this is less than $q^{4h+40}$.
The graph case with no parameters fits the same estimate.
Since $d_0\le3\rho_h q$ and $b=4096(\lambda+1)$,
\eqref{eq:reldirect} holds. The value of $d_0$ absorbs
\eqref{eq:freebound} at all the degrees used above, the number
of interchangeable start components, and the $q^{2/3}$ bound.

For the source requirement in \secref{sec:source}, the rooted
ball group is exactly the group of the graph with vertex colors
and marked root. Its slot extension is defined by the fiber
relation with the boundary. Restore all kernels on return and use
the actual larger rooted ball for the next step. The graph calls
have $a\le q^{1-\theta/2}$. All other calls can use separate
coordinate kinds of size at most $q$. The comparison
\eqref{eq:momrows} needs at most 96 point coordinates and
\eqref{eq:rowcondition} at most 33. The latter table together
with the graph is the complete description before adding the
induced colors. Afterward the induced table and marks give
the complete description again. Projections can retain omitted
points as hidden points. Thus all actions arise from full groups
on fixed-arity relations or the operations justified in
\secref{sec:sourcerules}. Each call uses at most $q^{160}$ positions.

Use integer powers for threshold comparisons and even powers of
norms in \eqref{eq:momrows}. A common denominator has bit length
bounded by the sum of the individual lengths. Every batch uses
the original rows restricted to the current columns. No tensor
is taken of the preceding batch's tensor. With compression on
actual point sets, the direct cost is $q^{O(W)}$.
\end{proof}

\section{The structure left when cells give no start}\label{sec:cells}

Assume the second outcome of \propref{prop:recover}. We seek a
large set of points whose possible movements are controlled by
a linear action. In this section we define independence by
counting tuples. We then refine types by the equivalences with
few classes that the types can express. This refinement gives
a mixing estimate and an absolute bound on the number of large
classes a new point can distinguish. The cases of one class and
several classes will have different geometric interpretations.

For this part write
\[
 \rho=\rho_W,\qquad \Delta=L_W,\qquad
                       \epsilon=q^{-1/(8D^3)} .
\]
The following slack in \eqref{eq:relconstants} will be used to
keep all arguments finite:
\begin{equation}\label{eq:cellmargin}
 \begin{gathered}
 D\ge(2/\rho)^{W+1},\qquad L_i=m_0^{\,i+1},\qquad m_0^W\le D,\\
 2^{D^{4W+2}}<1/\epsilon,\qquad
 D^{10^5(W+1)^4}<1/\epsilon,\qquad \epsilon^{-8D^3}=q .
 \end{gathered}
\end{equation}
These follow by taking logarithms and using
$\log q\ge D^{10^8(W+1)^4}$. We call the elements of $Q$ points
to distinguish them from auxiliary names. A relation on points
determined by ordinary types stays so under Boolean combinations,
and under counting new variables when the combined tuple fits
the stable width. Sum over extension types one variable at a
time. No assertion about arbitrary lengths is needed.

\subsection{Independence from extension counts}\label{sec:cellrank}

For a tuple $p$ of length $i\le W$ put
\begin{equation}\label{eq:cellcl}
       \operatorname{cl}(p)=\bigcup_{\text{small cells over }p} C,
             \qquad |\operatorname{cl}(p)|<L_i .
\end{equation}
The empty tuple has empty closure. A singleton closes only itself,
since any other small cell would give an off-diagonal color of
undirected degree at most $2L_1<q^{1-\theta}$, already taken in
\secref{sec:getcolumns}.

At an extension there are fewer than $2\Delta$ cells, counting
at most $1/\rho_i$ large ones and fewer than $L_i$ small ones.
Thus there are at most $D$ ordinary types in total up to length
$W$. In an extension type of a tuple over $p$, count the steps
adding an element of a large cell, with previous entries included
as parameters. Call this number the \emph{rank over $p$}.
Multiplying extension counts gives the following bounds for the
number of realizations with $p$ fixed, when the rank is $j$:
\begin{equation}\label{eq:cellnumber}
                              [q^j/D,\ Dq^j].
\end{equation}
The intervals for distinct $j$ are disjoint. Reordering does
not change rank, since it gives a bijection of the realizations.
Rank adds along a concatenation when the second tuple is taken
over the first as well as $p$. Adding parameters cannot increase
relative rank. A small cell can only be refined and
$\Delta<\rho q$.

A tuple is independent when its rank equals its length. A point
has relative rank zero precisely when it is in the closure.
Adding a rank-zero tuple as parameters does not change other
ranks, by additivity in both orders. Two points each of rank one
but jointly of rank one lie in each other's closure over the
parameters. These are the exchange and substitution rules used
below, always within total length $W$. For example, a minimal
tuple putting another point in the closure is independent,
since any dependent entry could first be removed. One can
choose successive points in a large cell outside the closure of
those already chosen whenever the lengths are available.

\subsection{Equivalences with few classes}\label{sec:strong}

\begin{definition}[Strong types]\label{def:strong}
For $|p|+3r\le W$, within each ordinary $r$-tuple type over $p$
intersect all equivalences given by unions of ordinary
$(p,x,x')$-types and having at most $\sqrt q$ classes. Take
their disjoint union over the ordinary types. Denote the
resulting equivalence by $S_p^r$ and its classes by strong
types. For $r=1$ call them strong cells. A large strong cell
has rank one.
\end{definition}

The rule is the same for parameters of the same ordinary type.
Testing the equivalence axioms uses at most three copies of a
tuple and counts give the class numbers. This does not assign
an invariant order to the classes.

\begin{lemma}[Size and restriction]\label{lem:strong}
Within one ordinary type, $S_p^r$ itself has at most $D^2$
classes. Each class still satisfies \eqref{eq:cellnumber}
with the same rank. There are at most $D^3$ classes in all.
A large strong cell has size at least $\rho q$.
Reordering and projection take a strong type into a strong type.
Adding parameters refines strong types, and if $a$ has rank
zero over $p$ then
\begin{equation}\label{eq:strongzero}
                             S_{p,a}^r=S_p^r .
\end{equation}
For the assertions involving $a$ use $|p|+3(|a|+r)\le W$.
\end{lemma}
\begin{proof}
In an ordinary type of rank $j$, every candidate equivalence
has equal class sizes by counting from a fixed tuple. Each
class has at least $q^{j-1/2}/D$ elements. With a representative
fixed it is a union of at most $D$ ordinary extension types.
If all had smaller rank than $j$, it would have at most
$D^2q^{j-1}$ elements. No rank can increase, so there is a
rank-$j$ extension. This proves the lower bound of
\eqref{eq:cellnumber}, the upper bound following from containment.
Hence there are at most $D^2$ classes. Intersecting two such
equivalences gives at most $D^4<\sqrt q$ classes, so the argument
applies again. Iterate. For a large strong cell fix a representative
and decompose into ordinary cells. The lower bound $q/D>\Delta$
forces at least one large cell.

For projection and reordering pull back the equivalences. For
extra parameters restrict the old ones to the new ordinary types.
These operations use at most $D^3<\sqrt q$ classes within
a given ordinary type. Likewise with $a$ fixed the fiber of an
$(a,x)$ strong type is a union of strong types over $p,a$.
If $a$ has rank zero, take the intersection of $S_{p,a'}^r$
over the at most $D$ tuples $a'$ of its ordinary type over $p$.
This equivalence is defined by ordinary types over $p$, by
quantifying $a'$, and has at most $(D^3)^D<\sqrt q$ classes.
It contains $S_p^r$, proving \eqref{eq:strongzero}.
\end{proof}

Over the empty tuple the sole strong cell is $Q$. Indeed an
ordinary pair-color equivalence with few classes is trivial,
since the equality relation has $q$ classes and a nontrivial
system of blocks would have given an earlier exit.

\begin{lemma}[Counting with named classes]\label{lem:classnames}
Let a tuple $d$ represent a list of names defined by an ordinary
type domain and an equality-of-names relation given by ordinary
types over $p$. Suppose at most $D^{4W}$ lists of names occur
over $p$. If $S_p^r(x,x')$, then for every representative $d$
there is a $d'$ for the same names with
\begin{equation}\label{eq:classnames}
         (p,x,d)\text{ and }(p,x',d')\text{ of the same ordinary type}.
\end{equation}
Use $|p|+2r+2|d|\le W$ and $|p|+3r\le W$.
Moreover projection of a strong type onto a subtuple fills
the entire corresponding strong type under just $|p|+3r\le W$.
\end{lemma}
\begin{proof}
For $x$ record, for each name list, the set of ordinary types
of $(p,x,d)$ realized by all representatives. Equality of two
records is tested by ordinary types of $(p,x,x')$. Indeed require
for each $d$ a same-name witness $d'$ of the required type and
conversely. There are at most $2^{D^{4W+1}}<\sqrt q$ records.
Thus strong equivalence implies equality of records.

For the projection assertion, record for each subtuple the set
of full strong types to which it extends. At most $2^{D^3}$
records occur. Equality requires checking, in both directions,
that each extension has a matching one of the same strong type.
The subtuples are already among the entries, so only $|p|+2r$
places are needed for this relation. Thus strongly equivalent
subtuples have identical extension sets.
\end{proof}

In particular a count determined by ordinary types and names,
\emph{independent of the representatives}, is constant on a
strong type. Up to $W$ already specified strong class names fit
the name bound. They can still be used after adding parameters.
A name defined using a variable point $x$ may have too many
possibilities over $p$ alone. In that case we count representatives
together with $x$ and do not treat the name as fixed over $p$.

\subsection{Mixing inside a large strong cell}\label{sec:mixing}

Let $|p|\le W/5$ and $X$ be a large strong cell. Color $X^2$
by the classes of $S_p^2$. Projection takes each class into
a product of fixed strong cells. Transpose gives a class and
the diagonal is a single class, by pulling its equivalence
back to single points. By \lemref{lem:classnames} the row and
column degrees are constant for each color, and the number of
intermediate points of two given colors is constant on each
endpoint color. Here the colors being counted are named by
their representatives. Thus the complex span of the color
matrices contains the identity and is closed under products
and adjoints.

With a row index and a color representative fixed, the set in
the row of that color is a union of ordinary cells. Its size is
at most $\Delta$ or at least $\rho q$. Call a color in the
latter case dense. Their number $r_X$ satisfies
$1\le r_X\le D^3$ since $|X|\ge q/D>D^3\Delta$.

\begin{lemma}\label{lem:denseconnected}
Each dense color of $X^2$ gives a connected graph after adjoining
its transpose.
\end{lemma}
\begin{proof}
The color need not itself be an ordinary type. Consider all
dense colors inside all large strong cells over $p$. For each,
take the component equivalence within its cell and one class
outside. Represent the color by a pair $d$ and the cell by the
first entry of $d$. Membership, density and adjacency are
determined by ordinary types with $d$ present. For reachability,
start from equality and adjacency, then take repeated composition
and union. Each step uses one intermediate variable and can
reuse the same finite ordinary type table. Intersect the
equivalences by quantifying over $d$. The result is defined by
ordinary types over $p$. Each graph has at most $1/\rho$
components in its cell and there are at most $D^3$ colors.
The intersection has at most $(1+D)^{D^3}<\sqrt q$ classes,
so it must identify every pair in each strong cell. This
proves connectivity.
\end{proof}

\begin{lemma}[Mixing estimate]\label{lem:mix}
Give finite sets their uniform probability inner products.
Let $Y$ be nonempty, and let $F:X\times Y\to\CC$ have modulus
at most one and mean zero on $X$ in each column. If
$\mathbb E_y F(x,y)\overline{F(x',y)}$ is determined by the
strong pair color on $X$, then the operator averaging over $Y$
satisfies
\begin{equation}\label{eq:mix}
 \|F:L^2(Y)\to L^2(X)\|\le D^{10}q^{-1/(2r_X)} .
\end{equation}
For nonempty $X'\subseteq X$, $Y'\subseteq Y$,
\begin{equation}\label{eq:mixrect}
 |\mathbb E_{X'\times Y'}F|\le
       D^{10}q^{-1/(2r_X)}
                \sqrt{\frac{|X||Y|}{|X'||Y'|}} .
\end{equation}
\end{lemma}
\begin{proof}
Take a nonzero orthogonal projection $P$ in the color algebra
with $P\mathbf1=0$. Its value on each dense color differs from
the diagonal value, since equality would give identical columns
at neighboring points and \lemref{lem:denseconnected} would
force the projection to vanish. Apply entrywise a polynomial of
degree at most $r_X$ taking value zero at every dense color
value and one on the diagonal. The resulting matrix has ones
on the diagonal and at most $D^4$ nonzeros in each row and
column. Greedily choose rows of disjoint support, deleting at
most $D^8$ rows at each step. This and expansion of entrywise
products into rank-one terms give
\[
            (1+r_X)(\rk P)^{r_X}\ge |X|/D^8\ge q/D^9 .
\]
Each nonzero spectral projection of $FF^*$ annihilates constants
and lies in the color algebra by polynomial interpolation.
The trace of $FF^*$ is at most one in the probability convention.
The rank bound gives \eqref{eq:mix}. Applying the operator to
indicators gives \eqref{eq:mixrect}. It also bounds the root
mean square over $Y$ of the column means on $X'$ by
$D^{10}q^{-1/(2r_X)}\sqrt{|X|/|X'|}$.
\end{proof}

\lead{When a column estimate is legitimate}
A bound on a rectangle alone need not hold for one of its columns.
In the applications the tables and their domains are given by
representative-independent counts with allowed class names.
After adjoining parameters and naming a new large row cell $X'$,
\lemref{lem:classnames} makes the column mean on $X'$ constant
through each new strong column type $Y'$. If $Y$ and $Y'$ are
strong types with the same rank, then $|Y|/|Y'|\le D^2$ by
\eqref{eq:cellnumber}. We also have $|X|/|X'|\le D$.
Thus the right hand side of \eqref{eq:mixrect} is at most
$D^{12}\epsilon^4<\epsilon^3$. Both requirements matter.
For example a singleton $X'$ can lose a factor $\sqrt{|X|}$.
And a permutation of columns preserves the row kernel while
allowing an exceptional column to be moved into a large type
if the type condition is omitted.

\subsection{Cell splits induced by an additional parameter}
\label{sec:splitnumber}

Let $m(p,X,u)$ count the large strong cells over $p,u$ inside
a large strong cell $X$ over $p$. For $|p|\le W/10$ there is at
least one by \eqref{eq:cellcl}.

\begin{lemma}\label{lem:splitnumber}
For these parameters $m(p,X,u)\le m_0=2^{4b}$.
\end{lemma}
\begin{proof}
Otherwise take a representative $z$ of a smallest new large
strong cell, of fraction $\alpha$ in $X$, where
$\rho\le\alpha<2^{-4b}$. Vary $(y,z')$ over the strong type
of $(u,z)$ over $p$. The cell of $z'$ over $p,y$ is still in
$X$ by projection and has the same size by ordinary type counts.
Use its indicator minus $\alpha$ as the column indexed by
$(y,z')$. The row kernel satisfies \lemref{lem:mix} by
\lemref{lem:classnames}, naming the class of $(u,z)$ and counting
pairs inside it.

Write $l=|p|$ and take $h=l+4$ columns successively, each retaining
between $\alpha/2$ and $2\alpha$ of the previous intersection.
Indeed the previous fraction is at least $(\rho/2)^h$, and the
root mean square estimate gives error at most
\[
                    D^{10}\epsilon^4(2/\rho)^{h/2}<\alpha/2
\]
for some choice. Specify the intersection by $p$, one representative
of $X$ and the column parameters, a total of $i=l+1+2h\le W$
entries. It is a union of ordinary cells of size in total at least
$\rho q(\rho/2)^h>\Delta$ but at most
$(2\alpha)^h q<\rho_i q$, since
$(4b-1)(l+4)>b(3l+10)$. These must all be small cells, contrary
to \eqref{eq:cellcl}.
\end{proof}

The $m_0+1$ successive maxima over $|p|\le s_j$ take nondecreasing
integer values in $[1,m_0]$. Choose adjacent equal ones and put
\begin{equation}\label{eq:twolevels}
 s=s_j,\quad S=s_{j+1}=10^6bs,\quad
 M=\max_{|p|\le s,X,u}m(p,X,u)=\max_{|p|\le S,X,u}m(p,X,u).
\end{equation}
For $|p|\le S$ each dense pair color contributes at least one
large new strong cell after fixing a row. The row color is
constant on each new strong cell by restriction of the strong
pair equivalence, and the small cells cannot fill a dense row.
Hence $r_X\le M$.

\begin{corollary}[Independent tuples]\label{cor:tuplecount}
Given $t$ prescribed large strong cells over $p$, independent
tuples choosing one point from each have at most
\begin{equation}\label{eq:tuplecount}
                                 M^{\binom t2}
\end{equation}
strong types, if $|p|+t\le S$ and $|p|+4t\le W$.
\end{corollary}
\begin{proof}
Fix one representative of each strong prefix. Every nonempty
strong extension is realized after that representative by
\lemref{lem:classnames}. For position $i$ there are at most
$M^{i-1}$ possible large strong cells after adjoining the
preceding points successively. A small cell cannot give a large
one. With the prefix fixed the new cell determines the strong
type of the extended tuple by restriction. Multiply these
bounds.
\end{proof}

The ordinary types and equality of names can all be tested
on explicit tuples. Only after obtaining \eqref{eq:cellcl}
do we try subsets of lists of ordinary types, at most $2^D<q$
choices per list. Testing equivalences, intersecting them,
computing ranks and finding \eqref{eq:twolevels} cost $q^{O(W)}$
bits of work. We use equality tests, counts and actual
representatives for the strong classes. Their local integer
numbers never have to be preserved independently by an isomorphism.

\section{A three-point dependence after a split}\label{sec:triangle}

Suppose $M>1$ in \eqref{eq:twolevels}. We construct a rectangular
array on two large strong cells. Independence forces almost
product frequencies for its letter patterns. Our first use of
this fact will be to find three points of rank two, every two
of rank two, on one side of the array. Call such a triple a
\emph{triangle} over the current parameters.

\subsection{Obtaining all letters on both sides}

Choose $p_0$ of length at most $s$, a large strong cell $X_0$
and a point $u$ attaining $M$. By \eqref{eq:strongzero},
$u\notin\operatorname{cl}(p_0)$. Choose representatives
$r_1,\ldots,r_M$ from the new large strong cells inside $X_0$,
independent over $p_0,u$, by avoiding the successive closures.
Put $p=(p_0,r_1,\ldots,r_M)$. Let $Y$ be the strong cell of
$u$ over $p$, large by reordering. Let $X$ be any large strong
cell over $p$ inside $X_0$. On $X\times Y$ put
\begin{equation}\label{eq:letter}
 c(x,y)=j\quad\text{if }S_{p_0,y}^1(x,r_j),\qquad
 c(x,y)=1\quad\text{if there is no match}.
\end{equation}
For $y\in Y$ the ordinary type of $(p,y)$ is that of $(p,u)$.
Thus the representatives mark distinct large strong cells, all
in $X_0$, itself the strong cell of $r_1$ over $p_0$. These
exhaust the large ones by maximality of $M$. Each column has
at most $\Delta$ unmatched points. We keep these points in
letter one throughout. The two sides need not be disjoint.

\begin{lemma}[Frequencies in the rectangle]\label{lem:letters}
The fraction $\alpha_j$ of letter $j$ is the same in every
row and in every column, and $\alpha_j\ge\rho/2$. For any
extension $p'$ of $p$ with $|p'|\le S$, any large strong cell
$X'\subseteq X$ over $p'$ and $y\in Y$ of rank one over $p'$,
\begin{equation}\label{eq:letterfrequency}
             |\Pr_{x\in X'}[c(x,y)=j]-\alpha_j|\le\epsilon^3 .
\end{equation}
Each letter gives exactly one large strong cell over $p',y$
inside $X'$, and the remaining points lie in the new closure.
All assertions hold with the two sides exchanged.
\end{lemma}
\begin{proof}
Constancy follows from \lemref{lem:classnames} naming $X,Y$
and double counting. For the lower bound use a larger matrix
on $X_0\times Q^2$. Its column $(y,z)$ is the indicator of
$S_{p_0,y}^1(x,z)$ centered by its mean on $X_0$. Its row
kernel meets \lemref{lem:mix} by counting over the two variables
and using just $p_0$ and the name $X_0$. Select the columns
with $y\in Y$ and $z$ in the \emph{whole} strong cell of
$r_j$ over $p_0,y$. There are at least $q^2/D^2$ such columns.
Their uncentered means on $X_0$ are at least $\rho$. If
$\alpha_j<\rho/2$, the centered means on $X$ would all be
less than $-\rho/2$. This holds also for $j=1$, which only
gains unmatched points. But \eqref{eq:mixrect} gives absolute
mean at most $D^{12}\epsilon^4<\rho/2$ on this rectangle.
Using just $r_j$ as though it were a fixed class name over
$p_0$ would not justify this application.

Now center the indicator of letter $j$ on $X\times Y$.
Its row kernel is determined by strong pair type, again by
\lemref{lem:classnames}. After naming $X'$, the column mean on
$X'$ is constant on the new large strong cell of $y$.
The estimate following \lemref{lem:mix} gives
\eqref{eq:letterfrequency}. Each letter occupies more than
$\Delta$ points in $X'$ and is a union of strong cells over
$p',y$ by \eqref{eq:letter} and restriction. Thus it contains
a large one. There are $M$ letters and at most $M$ new large
cells. All other points are in the closure. After the uniform
lower bound for the whole rectangle, the proof works for the
transpose as well.
\end{proof}

In particular, for $x_1,\ldots,x_h\in X$ independent over $p'$,
$|p'|+h\le S$, and a uniform $y$ in any large strong cell within
$Y$ over $p'$,
\begin{equation}\label{eq:letterpattern}
 \left|\Pr[c(x_i,y)=j_i\ (1\le i\le h)]-\prod_i\alpha_{j_i}\right|
                       \le h(\epsilon^3+\Delta D/q)\le\epsilon^2 .
\end{equation}
Indeed the previous pattern is a union of new strong cells.
Apply \eqref{eq:letterfrequency} on the large cells. The absolute
probability of being in small ones is at most $\Delta D/q$.
Each pattern gives one final large strong cell up to points
of the final closure. Since $(\rho/2)^h\ge1/D$, each pattern
occurs at least $q/(2D^2)$ times. This applies in either direction.

\subsection{Consequences of having no triangle}

\begin{theorem}\label{thm:triangle}
Some extension $p_*$ of $p$ of length at most $S/2$ admits a
triangle entirely in $X$ or entirely in $Y$. We can find it
on the target by deterministic search in $q^{O(W)}$ bit time.
\end{theorem}

\begin{proof}
Suppose there is no such triangle. We first exclude mixed triangles
over extensions $p'$ of length at most $S/2-1$. If
$x\in X,y,z\in Y$ form one, choose $y_0$ of the strong type of
$y$ over $p',x$ outside $\operatorname{cl}(p',x,y,z)$.
Such a choice exists by pairwise independence. Naming $Y$,
\lemref{lem:classnames} transfers the test for existence of
$z_0\in Y$ forming a triangle with $x,y_0$ from $y$ to $y_0$.
Over $p',y_0$ the ranks of the old triangle and all its parts
are unchanged, and $x,z_0$ are in each other's closure. Thus
$z_0,y,z$ form a triangle in $Y$. The other mixed case is
symmetric.

It follows that for $T\subseteq X\cup Y$ with
$|p|+|T|\le S/2-1$,
\begin{equation}\label{eq:noline}
 \operatorname{cl}(p,T)\cap(X\cup Y)
                      \subseteq\bigcup_{v\in T}\operatorname{cl}(p,v).
\end{equation}
A point in the left side outside the right side is not in
$\operatorname{cl}(p)$. Take a shortest subtuple putting it in
the closure. This tuple is independent and has length at least
two. After fixing all but its last two entries those two and
the point give a triangle.

Use the following numbers locally:
\[
 t=2M+2,\qquad J=1+M^{\binom t2},\qquad h=100bs,\qquad
 d=L_{|p|+1}.
\]
Then $2^h>d\max(t,J)$. Indeed $\log d=4b(|p|+2)\le5bs$
and $\log J\le 1+(2M+2)^2\log M$, while
$s\ge10^4(m_0+2)^4$. Adjoin $h$ points of each of $X,Y$ to
$p$, all jointly independent over $p$, to give $p'$ with
$|p'|+4t+10<S/2-1$. On each side the $h$ opposite points create
at least $2^h$ letter patterns by \eqref{eq:letterpattern}.
Each has more than $\Delta$ points and is a union of strong
cells over $p'$. Thus each side has at least $2^h$ large ones.

If there is a dependent pair over $p'$ across two of the new
large cells on one side, each point of the first cell has such
a partner in the second, by naming the second cell in
\lemref{lem:classnames}. The pair was already dependent over
$p$. Indeed apply \eqref{eq:noline} to the added parameters
and the first point. The second point is in none of the closures
of individual added parameters. Thus one fixed point of the
first cell witnesses all its related cells, including itself,
within its old one-point closure of size at most $d$.
Greedily choose
\[
                   X_1,\ldots,X_t\subseteq X,\qquad
                   Y_1,\ldots,Y_J\subseteq Y
\]
large strong cells over $p'$ with no dependent pair across
distinct selected cells on the same side. By \eqref{eq:noline}
any choice of one point in each $X_i$ is jointly independent
over $p'$. The number $J$ can exceed the available width.
We use at most two of these column class names at a time.

\lead{An upper bound from the number of types}
Set $a_y(x)=\ind{\{c(x,y)=1\}}$. For $y\in Y_j$ put
$\beta_{ij}=\mathbb E_{X_i}a_y$, independent of $y$ by
\lemref{lem:classnames}. By \eqref{eq:letterfrequency},
$|\beta_{ij}-\alpha_1|\le\epsilon^3$. Define
\begin{align*}
 f_{ij}(x,y)&=a_y(x)-\beta_{ij},\\
 K_j(\mathbf x)&=\mathbb E_{y\in Y_j}\prod_{i=1}^t f_{ij}(x_i,y),
                                      &&\mathbf x\in\prod_i X_i,\\
 H_i(y,z)&=\mathbb E_{x\in X_i} f_{ij}(x,y)f_{ik}(x,z),
                                      &&(y,z)\in Y_j\times Y_k .
\end{align*}
Each $K_j$ is constant on strong types over $p'$. For this
assertion name $X_1,\ldots,X_t,Y_j$ separately for each $j$,
using $|p'|+4t+2\le W$. All the functions use the \emph{same}
partition $S_{p'}^t$ of the tuple space. By independence and
\corref{cor:tuplecount} their linear rank is at most $J-1$.

\lead{A lower bound from the Gram matrix}
Expand the uniform inner product to get
\[
                 \langle K_j,K_k\rangle
                           =\mathbb E_{Y_j\times Y_k}\prod_i H_i(y,z).
\]
The root mean square of $H_i$ is at most
$D^{10}q^{-1/(2M)}$. It is the kernel of $f_{ij}^* f_{ik}$.
Use \eqref{eq:mix} and $r_{X_i}\le M$ on the first factor,
and Hilbert--Schmidt norm at most one on the second. For an
independent pair $y,z$ over $p'$ the strong type has at least
$q^2/D$ realizations, all in this product of column cells.
It has probability at least $1/D$ and $H_i$ is constant there
by \lemref{lem:classnames}. Thus its pointwise absolute value
is at most $D^{11}q^{-1/(2M)}$. The absolute contribution of
independent pairs to each inner product is at most
\begin{equation}\label{eq:trsmall}
                             D^{11t}q^{-1-1/M}.
\end{equation}
For $j\ne k$ this accounts for all pairs.

For $j=k$, the diagonal $y=z$ gives
$H_i=\beta_{ij}(1-\beta_{ij})\ge D^{-4}$ because a second
letter is present. Its contribution is at least $D^{-4t}/q$.
There are also dependent pairs off the diagonal. They have
fraction at most $\Delta D/q$ and are already dependent over
$p$ by \eqref{eq:noline}. Use their old strong pair type as
the column set and center $a_y a_z$ on $X$. The pair has rank
one at both parameter sets. Thus \eqref{eq:mixrect} and the
individual-column argument following it, together with the
errors in $\beta_{ij}$, give
\[
 \left|H_i(y,z)-\big(\mathbb E_{x\in X}a_y(x)a_z(x)-\alpha_1^2\big)\right|
                                                       \le4\epsilon^3 .
\]
The expression in parentheses is independent of $i$. Since $t$
is even, its $t$th power is nonnegative. All factors have modulus
at most one, so telescoping the changes bounds the possible
negative contribution by $4t\epsilon^3\Delta D/q$.

Finally $M\le m_0$, $J\le D^{1+t^2}$ and $t<W$ give by
\eqref{eq:cellmargin}
\[
                     JD^{11t}q^{-1/M}+4t\epsilon^3\Delta D<D^{-4t}.
\]
Together with \eqref{eq:trsmall} this makes the Gram matrix
strictly diagonally dominant, of rank $J$. This contradicts
the upper bound. Search the target tuples of length up to $S/2$
and the three points. If necessary transpose \eqref{eq:letter}
and exchange the sides. Both frequency estimates survive and
there is room to add $10^3(M+1)$ more entries within $S$.
\end{proof}

\section{From letters to a vector space}\label{sec:wordimage}

The rectangle might have different behavior in different parts
of its column set. We use just one large strong cell of columns.
We will first obtain a group operation on the letters and then
a group of differences of rows, of order roughly $q$. A count
of fibers of one two-variable map forces both groups to be
vector spaces.

\begin{theorem}[Vector names from a split]\label{thm:rowvectors}
For $M>1$ the target can specify an ordered tuple $\tau$ of
length at most $S/2+4$, the lengths of its portions and an
orientation. For every realization of this ordinary type the
following objects can be constructed in $q^{O(W)}$ bit time:
\begin{equation}\label{eq:vectornames}
 \begin{gathered}
     A_\tau\subseteq Q,\qquad |A_\tau|\ge q/D,\qquad
                    f_\tau:A_\tau\longrightarrow V_\tau,\\
        |V_\tau|\le2Dq,\qquad |f_\tau^{-1}(v)|\le\Delta .
 \end{gathered}
\end{equation}
Here $V_\tau$ is a prime-field vector space, with the same
prime and dimension across realizations. Membership of $x$
in $A_\tau$ is determined by the ordinary type of $(\tau,x)$.
Every short-table isomorphism $\phi$ gives a linear isomorphism
$g$ with $g f_\tau(x)=f'_{\phi\tau}(\phi x)$.
\end{theorem}

\subsection{One column cell and one Latin square}

Use \thmref{thm:triangle}, transposing the rectangle if needed.
Choose a triangle $(a_*,b_*,d_*)$ in $X$ over $p_*$ and a point
$w_0$ in $Y$ of rank one over $p_*$. Put
\begin{align*}
 \tau&=(p_*,a_*,b_*,d_*,w_0),\qquad
 R=S_{p_*}^3[(a_*,b_*,d_*)],\\
 (A,B,C,Z)&=(S_{p_*}^1[a_*],S_{p_*}^1[b_*],
                   S_{p_*}^1[d_*],S_{p_*}^1[w_0]).
\end{align*}
Square brackets here denote a class. The letters $A,B,C$ in
this proof are point sets. The first three strong cells are
in $X$, the last in $Y$, and all four are large. Work over
$p_*$ for rank, independence and closure. Use the rows
$s_x(w)=c(x,w)$ on $w\in Z$. By \eqref{eq:letterpattern} every
letter pattern on at most five independent rows occurs at least
\begin{equation}\label{eq:fivepatterns}
                                 q/(2D^2)
\end{equation}
times on $Z$. Even after transposition each entry is determined
by the ordinary type with the original parameters $p$.

For $(u,v,z)\in R$ and $w\in Z\setminus\operatorname{cl}(u,v,z)$,
we claim that
\begin{equation}\label{eq:latin}
                         s_z(w)=m\big(s_u(w),s_v(w)\big)
\end{equation}
for one Latin square $m$ on $[M]$. Indeed, after adjoining
$u,v$, each letter pair gives exactly one large strong cell
in $Z$ by \lemref{lem:letters}. Adding $z$ does not change these
cells by \eqref{eq:strongzero}, since $z$ has rank zero over
$u,v$. Thus $s_z$ is constant on each. The value is determined
by majority among all occurrences of the pair since
\eqref{eq:fivepatterns} exceeds $2\Delta$. Naming $Z$ in
\lemref{lem:classnames} gives the same counts throughout $R$.
The same argument in each order determines any entry from the
other two. Each pair occurs more often than the sum of the
three exceptional set sizes, so the three rules invert one
another. Write $\ell_i$ for the permutation $j\mapsto m(i,j)$.

\subsection{Four triangles give an operation on the letters}

\begin{lemma}\label{lem:fourtriangles}
For any independent $u,u'\in A$ there are at least $q/D^7$
distinct $r\in A$ with witnesses satisfying
\begin{equation}\label{eq:fourtriangles}
 \begin{gathered}
 R(u,v,z),\qquad R(u',v',z),\qquad R(r,v,d),\qquad R(r',v',d),\\
                         u,u',v,r\text{ independent}.
 \end{gathered}
\end{equation}
\end{lemma}
\begin{proof}
Put $C_a^{(1)}=\{z:\exists v\ R(a,v,z)\}$ and
$C_v^{(2)}=\{z:\exists a\ R(a,v,z)\}$. We show that
\[
                         |C_u^{(1)}\cap C_{u'}^{(1)}|\ge q/D^5 .
\]
The projection on $C\times A$ is a full strong type by
\lemref{lem:classnames}, of rank two. Its density is at least
$1/D$ by \eqref{eq:cellnumber}, and is the same in every column.
Use the class names $R,A,C$ and count intermediate points.
For the centered incidence matrix, the row kernel on $C$ and
column kernel on $A$ are each constant on strong pair types.
By \lemref{lem:mix} and Hilbert--Schmidt norm at most one, the
root mean square of the column inner products is at most
$D^{10}q^{-1/(2M)}$. The pair $u,u'$ has a strong type of
probability at least $1/D$, so the absolute inner product there
is at most $D^{11}q^{-1/(2M)}$. Restore the squared density and
use $|C|\ge q/D$. This proves the displayed bound. The second
projection has the same bound for independent pairs in $B$.

Choose $z$ in the first intersection outside
$\operatorname{cl}(u,u')$ and take witnesses $v,v'$. As $z,v$
are in each other's closure over $u$, the triple $u,u',v$ is
independent. Also $v,v'$ are independent. Otherwise
\[
 u'\in\operatorname{cl}(v',z)\subseteq\operatorname{cl}(v,z)
                                   =\operatorname{cl}(u,z),
\]
a contradiction. Choose $d$ in the second intersection outside
the closure of all points chosen so far, and take witnesses
$r,r'$. Interchangeability of $d,r$ over $v$ gives the required
independence. At least $q/D^5-\Delta$ choices of $d$ are
available and for fixed $r,v$ at most $\Delta$ of them occur,
giving the claim.
\end{proof}

Write $E=\operatorname{cl}(u,u',v,v',z,r,r',d)$ for this
configuration. Outside $E$ all four equalities
\eqref{eq:latin} hold at once. Suppressing the column, they give
\[
      \ell_{s_{u'}}^{-1}\ell_{s_u}(s_v)
                 =s_{v'}=\ell_{s_{r'}}^{-1}\ell_{s_r}(s_v).
\]
If $u,u',r,r'$ were independent, \eqref{eq:fivepatterns} would
allow $s_u=s_{u'}$ and $s_r\ne s_{r'}$ outside $E$, contrary
to the Latin square property. Thus
$r'\in\operatorname{cl}(u,u',r)$. In $Z$ take the unique large
strong cell for a fixed three-letter pattern of $u,u',r$.
The value of $s_{r'}$ there is fixed by \eqref{eq:strongzero}.
By the four-row version of \eqref{eq:fivepatterns}, each value
of $s_v$ occurs with this pattern outside $E$ and hence inside
that cell. The two permutations in the display are consequently
equal. We have proved
\[
                   \ell_{s_{r'}}=\ell_{s_r}\ell_{s_u}^{-1}\ell_{s_{u'}}
\]
except at most $\Delta$ columns in $Z$.

All three-letter patterns occur. Therefore
$\calL=\{\ell_i:i\in[M]\}$ satisfies
$\calL\calL^{-1}\calL\subseteq\calL$, and $\calL\ell_1^{-1}$
is a group. Transport its operation by $i\mapsto\ell_i\ell_1^{-1}$
to the alphabet $[M]$, obtaining the group $F$. Now write $g_x$
for $s_x$ with values in $F$. For each of the choices in
\eqref{eq:fourtriangles} we have, in Hamming distance on $Z$,
\begin{equation}\label{eq:diffapprox}
                \operatorname{dist}(g_r^{-1}g_{r'},g_u^{-1}g_{u'})
                                                    \le\Delta .
\end{equation}

\subsection{The group of differences of rows}\label{sec:differences}

Temporarily consider only words of length at most sixteen in
$g_x^{\pm1}$ for $x\in A$, including the empty word, evaluated
column by column. Two words have distance at most $\Delta$
or at least $\rho q$. Indeed with their row indices and
representatives of $A,Z$ fixed, the difference set is a union
of ordinary cells. The operation of $F$ is now a fixed table
on the letters. Declare words equivalent at distance at most
$\sqrt q$. This is transitive by $2\Delta<\sqrt q$, and terms
can be replaced, inverted or cancelled within the length limit,
since common left or right multiplication and inversion preserve
distance. We have yet to show that the required products have
short representatives.

A single-row class has at most $\Delta$ representatives. Two
independent rows cannot be equivalent by \eqref{eq:fivepatterns},
so all representatives lie in the closure of one of them. Put
\begin{align*}
        \gamma_{x,y}&=[g_x^{-1}g_y],&
 U_h&=\{x\in A:\exists y\in A,\ \gamma_{x,y}=h\},\\
 P&=\{h=\gamma_{x,y}:|U_h|>\sqrt q\},&
 H&=PP^{-1}.
\end{align*}
Here brackets refer to the short-word equivalence, and $H$
initially consists only of four-row word classes.

\begin{lemma}\label{lem:rowgroup}
$H$ is a group, contains all $\gamma_{x,y}$, and satisfies
\begin{equation}\label{eq:rowgroupsize}
                               q/D^4\le |H|\le 2Dq .
\end{equation}
\end{lemma}
\begin{proof}
Equation \eqref{eq:diffapprox} and \lemref{lem:fourtriangles}
put every independent pair difference in $P$. For a fixed
representative of $h$ the set $U_h$ is a union of ordinary cells.
Its condition counts columns of difference and quantifies a
point $y$. Thus $h\in P$ gives $|U_h|\ge\rho q$ and between
$\rho q$ and $q\Delta$ ordered representations. Reversing
the pair leaves at least $\rho q/\Delta>\sqrt q$ first entries,
so $P=P^{-1}$ and the identity belongs to $P$. There are at
most $q\Delta$ dependent pairs and $|A|\ge q/D$. Counting
representations gives
\[
                              q/D^4\le |P|\le Dq .
\]

\lead{Loss under a single translation}
For every $h\in P$ we claim
\begin{equation}\label{eq:translationloss}
                            |hP\setminus P|\le\epsilon^6q .
\end{equation}
Take $V_0=U_{h^{-1}}$. On $A\times A^2$ center
$\ind{\{x\in U_{\gamma_{u,u'}}\}}$ by its column mean.
The row kernel is determined by strong pair type over $p_*$
by \lemref{lem:classnames} with just the names $A,Z$.
The variables $u,u'$ are counted together. The representative
of $h$ has not been added to the parameters. Thus the column
means on $V_0$ have root mean square at most
$D^{10}\epsilon^4\sqrt{|A|/|V_0|}\le D^{11}\epsilon^4$.
At most $4D^{24}\epsilon^8q^2$ ordered pairs give absolute value
above $\rho/2$. All representations of $t\in P$ give the same
column, with at least $q/D$ representations. Except for at most
$4D^{25}\epsilon^8q<\epsilon^6 q$ choices of $t$, this yields
$|V_0\cap U_t|\ge\rho^2q/2$. Each $x$ in the intersection gives
$y,z$ with $g_x h^{-1}=g_y$ and $g_xt=g_z$ in the short-word
sense. Thus $g_y ht=g_z$. Each $y$ accounts for at most
$\Delta$ choices of $x$, giving more than $\sqrt q$ first
entries. Hence $ht\in P$, proving \eqref{eq:translationloss}.

\lead{Returning a product to four rows}
For $s,t\in H$ expand $st$ as four factors in $P$. Multiply
these from right to left onto $b\in P$. Distinct starting
values still in $P$ give distinct intermediate values by left
cancellation. By \eqref{eq:translationloss} at most $4\epsilon^6q
<|P|$ starting values can leave $P$ on the way. Thus $stb=c$
for some $b,c\in P$. The expansion uses ten letters and after
right multiplication by $b^{-1}$ at most twelve. Consequently
$st=cb^{-1}\in H$. Replacement inside a product proves
well-definedness and the expansion of three four-row words uses
only twelve letters, proving associativity. The identity and
inverses already belong to $H$.

Likewise $|sP\cap P|\ge|P|-2\epsilon^6q$ for every $s\in H$.
Summing over $s$ gives exactly $|P|^2$, so $|H|\le2|P|$.
All $\gamma_{x,y}$ belong by factoring through a third point
outside the closures of both $x$ and $y$. This proves the lemma.
\end{proof}

\subsection{A word evaluated on two rows}\label{sec:wordtest}

Take independent $x_0,x_1\in A$ and put
\[
                  h_x=\gamma_{x_0,x},\qquad
                  d_x(w)=g_{x_0}(w)^{-1}g_x(w).
\]
The second is a two-row representative of the first.
There are two different length bounds to respect. Equivalence
was defined only on words of length at most sixteen. A product
in $H$ can have arbitrarily many factors.

\lead{Error for longer products}
For $j\ge1$, take $j$ two-row words representing elements of
$H$, such as the $d_x^{\pm1}$. Their pointwise product differs
from a four-row representative of the group product on at most
$j\Delta$ columns. Replace the first
by a four-row representative, then at each step multiply the
current four-row word by one two-row word and replace by four
rows again. Each comparison is of length at most sixteen. Each
subsequent common multiplication preserves distance. For two
products with the same value use the same final representative,
so their errors add. We have
\[
                          2(M+5)\Delta<q/(2D^2).
\]

\begin{lemma}[Images of words with a constant]\label{lem:wordtest}
Let $P_0(X,C)$ be a group word of length at most $M+4$ in the
two variables and their inverses. For every $a\in F$ the map
$z\mapsto P_0(z,a)$ on $F$ is constant or bijective.
\end{lemma}
\begin{proof}
Suppose $\psi(z)=P_0(z,a)$ is nonconstant and not onto.
For ordered pairs $(x,y)$ with $x_0,x_1,x,y$ independent,
consider the one group value
\[
                      \Phi(x,y)=P_0(h_x,h_{x_1})h_y\in H .
\]
There are at least $(|A|-\Delta)^2$ inputs. Fix one such
$(x,y)$ and consider another $(x',y')$ with the same value.

If $y'\notin\operatorname{cl}(x_0,x_1,x,y)$ the five indicated
rows are independent. Choose $b\in F$ with
$\psi(1)b^{-1}\notin\psi(F)$, possible by nonsurjectivity.
By \eqref{eq:fivepatterns} there are more columns than the
sum of the two errors with
\[
   g_{x_0}=1,\qquad g_{x_1}=a,\qquad
                  g_x=1,\qquad g_y=1,\qquad g_{y'}=b .
\]
In one such column the equality of the actual products gives
$\psi(1)=P_0(d_{x'},a)b$, a contradiction. No value was specified
for $g_{x'}$. Thus at most $\Delta$ choices of $y'$ occur.

Fix $y'$ and cancel $h_{y'}$ in $H$. For any two remaining
first entries $z,z'$ we have
$P_0(h_z,h_{x_1})=P_0(h_{z'},h_{x_1})$. If $x_0,x_1,z,z'$
are independent, use the first two letters $1,a$ and assign
the last two distinct arguments where $\psi$ differs. The
pattern count and error bound again contradict equality.
For fixed $z$, $x_0,x_1,z$ are independent by the input
condition, so all $z'$ are in their closure. Each fiber of
$\Phi$ thus has size at most $\Delta^2$. It follows that
\[
                  |H|\ge(q/D-\Delta)^2/\Delta^2>2Dq ,
\]
contrary to \eqref{eq:rowgroupsize}.
\end{proof}

If $F$ were nonabelian, a noncentral $a$ and the word
$X^{-1}C^{-1}XC$ would give a nonconstant map sending both
$1,a$ to the identity. Thus $F$ is abelian. Choose a prime
$\ell$ dividing the order of a nonidentity element and take
a power of it of order $\ell$. Since $\ell\le M$, the word
$X^\ell$ is allowed. It is not injective and so it is identically
one. Hence $F$ is a vector space over $\FF_\ell$. The group
$H$ is abelian by coordinatewise commutation of four-row words.
Each such word has pointwise $\ell$th power one. Successively
multiplying four-row words and replacing by four-row representatives
leaves a final error at most $\ell\Delta<\sqrt q$ from the
empty word. Thus $H$ also has exponent dividing $\ell$.

\begin{proof}[Completion of the proof of \thmref{thm:rowvectors}]
Take $A_\tau=A$, $V_\tau=H$, $x_0=a_*$ and
$f_\tau(x)=\gamma_{x_0,x}$. The point $x_1$ was needed only
in the proof. The bound on single-row representatives gives
the fiber bound by cancellation. The set $A$ is specified by
the representative $a_*$ over $p_*$. The alphabet operation
is obtained using the triangle and the one representative
of $Z$.

We verify that $\tau$ supplies enough information for all
realizations of its ordinary type. The entries in \eqref{eq:letter}
use only $p_0,r_1,\ldots,r_M$. Before transposition $a_*,w_0$
represent the original $X,Y$ over $p$ in that order, and after
transposition they do so in the opposite order. The original
$Y$ representative $y_0$ has $(p,y_0)$ of the same ordinary
type as $(p,u)$. It can replace $u$ in certifying independence
of the $r_j$, large cell sizes and distinct names over $p_0,y_0$.
The cell $X_0$ is named by $r_1$. Thus all realizations preserve
these hypotheses, both large sides, the triangle and the rank
of the chosen column. They give the same letter table for the
Latin square by the ordinary extension counts. This is why $\tau$
need not include the initial $u$.

Even $|H|$ is a function of the ordinary type of $\tau$.
Sum over valid four-point representations, giving each weight the
reciprocal of the number of equivalent such representations.
All the tests count rows, columns, representatives and at most
two further four-row words at a time. Fewer than 100 additional
point variables suffice, well within the width. There are at
most $q^4$ summands and each denominator is at most $q^4$,
so direct common-denominator arithmetic uses $O(q^4\log q)$
bits. One may simply count equivalence classes in the algorithm.
The prime is determined by $M>1$ and the dimension by $|H|$.

A short-table isomorphism preserves the class equalities,
frequencies, four-point descriptions and multiplication. Hence
it induces a group isomorphism of the two $H$ and thus a
prime-field linear map taking the indicated names to one another.
Enumerating the tuples, bounded-length words and their classes,
forming the multiplication table and successively extending a
basis cost $q^{O(W)}$. The longer words of \lemref{lem:wordtest}
need not be tried.
\end{proof}

\section{From lines to a vector space}\label{sec:planes}

It remains to find vector names in the case $M=1$. There is
a sharp change of representation in this case. We first use
short types to construct an incidence structure. After that,
all spans of many points will be computed with lines in that
finite structure. The stable type tables are used only for
short tuples.

\begin{theorem}[Vector names without a split]\label{thm:planevectors}
For $M=1$, choose on the target at most $2m_0^3$ point parameters
and, in an incidence structure constructed from them, a hyperplane
and an affine origin. We obtain a prime-field vector space $V$
of size at most $q$ and a family covering $Q$,
\begin{equation}\label{eq:planenames}
  (E_j)_{j\in J},\qquad
 J=(\{0\}\times V)\ \dot\cup\
       (\{1\}\times(V\setminus\{0\}))\ \dot\cup\ \{*\},
               \qquad |E_j|\le\Delta .
\end{equation}
Every short-table isomorphism matching the specified data induces
a linear isomorphism transporting the sets by its common action
on the two vector kinds and fixing $*$. At most $q^{2m_0^3+2}$
source choices suffice. Once the parameters and ordinary type
records are available, the incidence and vector computations
have polynomial bit cost with absolute exponent.
\end{theorem}

\subsection{Two equal successive line lengths}

\begin{proof}
The strong cell over no parameters is $Q$. By
\corref{cor:tuplecount} there is just one strong type of
independent tuples of each length up to $2m_0^3+8$, since
these lengths are below $s_0$ and their quadruples fit in $W$.
Let $c_j$ be the closure size of $j$ independent points and
$d_j=c_{j+1}-c_j$. The sizes are well defined by ordinary
extension counts, and
\[
            c_j<m_0^{j+1},\qquad c_0=0,\qquad c_1=1,\qquad c_2>2 .
\]
For the last inequality, all distinct pairs are independent.
If $c_2=2$, all distinct triples are independent as well.
Tuples with repetitions are determined by the types of their
distinct entries, since requiring the next point to equal one
specified earlier gives exactly one extension, and reordering
is recorded. Thus the short table would be constant within every
equality pattern.

Fix an independent tuple $p$ of length $i$. Delete
$\operatorname{cl}(p)$ and identify two remaining points
$x,y$ when $y\in\operatorname{cl}(p,x)$. Exchange and
substitution make this an equivalence, with classes of size
$d_i$. Let $P_i$ be the set of classes. For two distinct
classes take the closure over $p$ of their representatives,
remove the old closure and project to the classes to obtain a
line. Any two distinct points on it determine that same line.
Likewise three noncollinear points determine a plane. Any three
noncollinear points in a plane generate it and the line through
two of its points is contained in it. These assertions use
at most eight further places after $p$, by the rank rules in
\secref{sec:cellrank}.

By subtracting $c_i$ from the corresponding closure sizes and
dividing by $d_i$, line and plane sizes are respectively
\[
       1+\sigma_i,\qquad 1+\sigma_i+\sigma_i\sigma_{i+1},
                                  \qquad \sigma_i=d_{i+1}/d_i .
\]
Thus $\sigma_i$ is integral and in a plane there are
$1+\sigma_{i+1}$ lines through a point. Joining a point off
a line to all points of the line gives $1+\sigma_i$ distinct
lines. Therefore $2\le\sigma_0\le\sigma_1\le\cdots$.
For $j=2m_0^3$, strict increase of the first $j$ numbers would
give
\[
    d_j=\prod_{i<j}\sigma_i\ge(j+1)!>(j/2)^{j/2}
                        =m_0^{3j/2}>m_0^{j+2},
\]
contrary to $d_j\le c_{j+1}$. Choose $i$ with
$\sigma_i=\sigma_{i+1}=\sigma$ there. The joins from a point
off a line exhaust all the lines through that point in the
plane. Thus any two lines in a plane meet. Since
$|P_i|\ge(q-\Delta)/\Delta$ and $2\le\sigma\le\Delta$, every
plane has points outside it.

\lead{Subspaces from the incidence table}
Call a line-closed subset a subspace, allowing the empty set.
For a nonempty subspace $U$ and an outside point $x$, the
subspace generated by $U,x$ is the union of the lines $xy$,
$y\in U$. Indeed, points on two different such lines have
their join in the plane of $x$ and the two feet in $U$. The
plane is covered by the joins from $x$ to the line through the
feet because lines in a plane meet. This proves closure of the
union. Its size is $1+\sigma |U|$, also valid for adding a point
to the empty subspace. Hence the possible sizes are
$b_r=1+\sigma+\cdots+\sigma^{r-1}$ with $b_0=0$.
Call $r$ the incidence rank. Adjoining an outside point increases
it by one.

A hyperplane, of rank one below the full rank, meets every line.
Indeed adjoining one outside point of the line generates the
whole space, and the other point is on a join to the hyperplane.
Any subspace not contained in the hyperplane meets it in rank
one less, by joining an outside point in the subspace to the
intersection. Enumerate hyperplanes along an arbitrary increasing
chain. In rank $r+1$, apart from the old rank-$r$ space itself,
each is generated by an old hyperplane and an outside point.
For a fixed intersection the outside points are partitioned
according to the resulting hyperplane, in sets of size
$\sigma^{r-1}$ out of $\sigma^r$. The counts obey
$h_1=1$, $h_{r+1}=1+\sigma h_r$, so there are $b_{r+1}$
hyperplanes. Enumerating old hyperplanes and outside points
and removing duplicates at each step takes polynomial time.

\subsection{Constructing translations by incidence}

Choose a hyperplane $\Pi$ and set $V=P_i\setminus\Pi$.
The full rank $r$ is at least four and
$|V|=\sigma^{r-1}>\max(\sigma^2,4\sigma)$ by the lower bound
on $|P_i|$. Call elements of $V$ affine points and elements of
$\Pi$ directions. A line not contained in $\Pi$ has a unique
direction. Through each affine point there is exactly one line
of each direction. Lines of the same direction are parallel.
A plane with affine points meets $\Pi$ in its direction line.

For a direction $D'$ let $U_{D'}$ be the group of permutations
of $V$ preserving every direction and sending every $x$ to
the line $D'x$. Preserving directions means that the join
of any two distinct points before and after the movement is
parallel. We prove that $U_{D'}$ acts regularly on each affine
line of direction $D'$.

Take two distinct affine points $a,b$ on such a line $\ell$.
For $x$ outside $\ell$, define $x'$ as the intersection of
$D'x$ with the parallel through $b$ to $ax$. These lines lie
in a plane and have different directions. Their intersection
is affine, outside $\ell$, and different from $x$ since otherwise
$ax$ would contain $b$. Swapping $a,b$ gives the inverse, so
this is a bijection off $\ell$.

We check $xy\parallel x'y'$ for outside points $x,y$. This
holds at once if $D',x,y$ are collinear. If $D',a,x,y$ are
not coplanar, the planes $axy$ and $bx'y'$ have the same
direction line because the two corresponding pairs of joins
give different common directions. The plane $D'xy$ contains
$x',y'$ and has a different direction line from $axy$,
since a direction line and $x$ determine a plane. These two
direction lines have the direction of $xy$ in common and
cannot have a second common point. Thus $x'y'$ has that
direction too. In the coplanar case with $D',x,y$ noncollinear,
take an affine $t$ outside the plane. The preceding case gives
$tx\parallel t'x'$ and $ty\parallel t'y'$. Hence the rule
starting from $t,t'$ gives the same $x',y'$. Now $D',t,x,y$
are not coplanar and the result follows.

Choose an auxiliary affine point $u$ outside $\ell$. Use the
rule from $u,u'$ off $D'u$ to fill the values on $\ell$.
Off $\ell\cup D'u$ the two rules agree by the parallelism
just proved. For another auxiliary point $v$ they agree off
$\ell\cup D'u\cup D'v$. For $x\in\ell$ take a reference $y$
in that common region. Both proposed images lie on $\ell$ and
on the parallel to $xy$ through the same $y'$. This has direction
different from $D'$, proving equality. The image at $a$ is $b$
by the same test. For any pair of points an auxiliary point
can avoid $\ell$ and both of their $D'$-lines. Thus on the
whole space the rule preserves directions and distinctness.
All choices were forced, first off $\ell$ by intersections
and then on $\ell$ by reference points. If $a=b$ the same
intersections force the identity. This proves regularity.

\subsection{Why the translation group is elementary abelian}

The groups $U_{D'}$ have order $\sigma$, intersect pairwise
in the identity and have no nonidentity element with a fixed
point. Nonidentity $S,T$ of different directions commute.
For each $x$, both products send $x$ to the intersection of
the parallel to $x\,Tx$ through $Sx$ and the parallel to
$x\,Sx$ through $Tx$. That point is off both original lines.

This product is itself a translation in a single direction.
Indeed $ST$ commutes with every translation in every other
direction. The latter translations generate a transitive
group. To move $x$ to $y$, take an intermediate point avoiding
the at most four lines of the two forbidden directions at
$x,y$ and move in two steps. For any $g$ in this transitive
group, $(gx,STgx)=(gx,gSTx)$. Since $g$ preserves each
direction, the displacement of $ST$ has the same direction
everywhere, different from the original two.

For nonidentity $S,T$ of the same direction take a nonidentity
$R$ of another. Both $SR$ and $R^{-1}$ commute with $T$, so
$S$ does too. The union $U$ of all $U_{D'}$ is therefore an
abelian group. It is regular on $V$ since distinct affine
points determine one direction and a unique translation in it.

If two primes divided $\sigma$, take elements of those respective
prime orders in different directions by Cauchy's theorem. The
cyclic group of their product would contain both, yet would be
contained in one direction group. Thus there is only one prime
$p_1$. If $S$ has order at least $p_1^2$, take $T$ of order
$p_1$ in another direction. Then $(ST)^{p_1}=S^{p_1}\ne1$,
forcing $ST$ and $S$ into the same direction group, again
impossible. Thus $U$ is elementary abelian.

Choose an affine origin $o$. Identify $U$ with $V$ by
$u\mapsto u(o)$, giving a prime-field vector space. An isomorphism
of the marked incidence data acts on translations by conjugation,
hence acts linearly on the affine points. For $(0,v)$ take the
original point class of $v$. For $(1,v)$ take the class of
the direction of $ov$. For $*$ take $\operatorname{cl}(p)$.
Every direction occurs, possibly with repeated use of the
same class for different vectors. Each set has at most $\Delta$
points. The same linear isomorphism transports both kinds of
sets. We have not required arbitrary linear maps to preserve
the direction classes.

There are at most $q$ hyperplanes and $q$ choices of origin.
The chain used for listing need not be preserved. Intersections
starting from a given point and each of its images list all
translations and give the multiplication table. Read the prime
from any nonidentity translation and construct a basis by
successively extending the span. All operations after taking
the incidence table are polynomial in the number of points.
This proves \thmref{thm:planevectors}.
\end{proof}

\section{Using the vector names}\label{sec:attach}

\begin{proof}[Proof of \propref{prop:vectorstart}]
The names may cover just a fraction of the points and the
fibers of different names may overlap. Also, even a correct
linear correspondence of names need not transport the short
table. We handle both issues by keeping the vector and point
actions together through the last row comparison.

\lead{Choosing parameters}
If $M=1$, use \thmref{thm:planevectors} with one space and
the three kinds of \eqref{eq:planenames}. Their sets cover $Q$.
If $M>1$, take \eqref{eq:vectornames} with name set $V_\tau$,
$E_v=f_\tau^{-1}(v)$ and union $A_\tau$ of size at least
$q/D>q^{1-\theta}$. With several pair colors use one such space.
Otherwise use two named spaces of the same prime and dimension
with independent linear actions.

In the last case choose two realizations of the same ordinary
parameter type, with replacement, giving columns
$\Gamma=A_{\tau_1}\times A_{\tau_2}$. The calculation in
\secref{sec:rowfinish} applies without conditioning on any
further properties of these realizations. Membership in
$A_\tau$ is given by a strong class equality with a representative
already in $\tau$. Counting parameters over two fixed points
uses $|\tau|+2\le S/2+6$ places. The inclusion probabilities
are $|A_\tau|/q$ for one point and
$|A_\tau|(|A_\tau|-1)/(q(q-1))$ for a distinct pair. Thus we
can find on the target a pair with at most $32q^{4\theta}$
exceptional rows, by the same deterministic search.

Enumerate all source choices matching the ordered portions,
orientation and parameter types of the target data. For the
incidence construction also try the hyperplane and origin.
Check the relevant letter operation, prime and dimension,
size bounds, thresholds and counts independent of a proposed
linear map. A failed check rejects only this choice. Use
arbitrary bases to align the spaces initially, leaving all
linear changes of basis available. In particular unequal
fiber sizes at two identically numbered names in these arbitrary
bases do not justify rejection.

\lead{One slot set per name}
Write $V_i$ for the spaces and $J$ for the disjoint union of
all the name sets. Let $R=\bigcup_{j\in J} E_j$ and set
\begin{equation}\label{eq:attachslots}
   G_0=\prod_i\GL(V_i),\qquad
   Y=J\times[\Delta],\qquad
   \calW=\Sym(\Delta)^J\rtimes G_0 .
\end{equation}
The two vector kinds in \eqref{eq:planenames} project to
the same vector space. Keep its actual vectors as points in
the joint action. Put each $E_j$ injectively into the slots
of $j$ in any order, retaining also the empty slots.

Compare a string on $Y^3$, using repeated coordinates to encode
lower arities. Record occupancy, equality of the underlying
points of occupied positions including across kinds or spaces,
and the pullbacks of all unary, binary and ternary colors
$\calC|_R$ on occupied tuples. Use separate special values where
the needed positions are unoccupied. Take back the exact answer
on the joint slot and vector action. Project to the equality
classes of occupied positions and to all vector points.
The resulting transporter on $R\sqcup\bigsqcup_i V_i$ is
exactly that of the following data:
\begin{equation}\label{eq:attached}
 \begin{gathered}
 R,\quad\text{the kinds and addition graphs of the }V_i,\qquad
                         \calC|_R,\\
               \{(v,x):x\in E_v\}\quad\text{for each vector kind}.
 \end{gathered}
\end{equation}
Use both kinds separately in \eqref{eq:planenames}, with a unary
mark for the set at $*$. In the forward direction occupancy and
equality identify every occurrence of each real point. Conversely
an isomorphism of \eqref{eq:attached} gives a linear map on each
prime-field space by its addition graph. The incidences specify
the match of occupied slots uniquely within each name. Complete
the empty slots arbitrarily. This proves the description in
both directions.

\lead{Recovering the other rows}
If $R=Q$ project to the real points. Otherwise only $M>1$
remains. Keep all of \eqref{eq:attached} and all the batch
marks. Each $A_{\tau_i}$ is the point projection of the
corresponding incidence relation. Use the rows on $R$ in the
binary case and on $\Gamma$ above in the ternary case. In
\eqref{eq:momrows} project the old transporter to the columns
and after comparison lift to the entire old action including
the vectors. By \lemref{lem:momrows} the movement of components
is determined uniquely by the columns. The new transporter
before comparing the induced table is exactly the old data
plus the batch marks, the graph $F$ and \eqref{eq:rowcondition}.
Indeed every lift preserves these, and conversely the graph
and that relation certify the moment comparison. After fixing
all old points and vectors the remaining kernel is exactly
the product of internal component graph groups. Any extra
kernel on the columns was restored earlier.

After each exact induced-table comparison keep all earlier
incidences and additions and replace the induced table by
the one on the enlarged point set. This and the marks imply
the earlier restricted rows, graphs and moment conditions
since the color-to-row rules were checked in common. Treat
the exceptional points in the ternary case by the independent
symmetric group as before. Drop the vector action only when
all points have been recovered. The projection of each success
then preserves the full short table. Conversely a short-table
isomorphism gives a source choice and a linear correspondence
by \thmref{thm:rowvectors} or \thmref{thm:planevectors}. It lifts
to the slots, and survives each later comparison by preservation
of all full-domain colors and marks. This proves exact coverage.

\lead{Bounds and sources}
We have $|V_i|\le2Dq$, $|J|\le8Dq+1$ and
$|Y|\le(8Dq+1)\Delta<q^2$. Thus the initial call has at most
$q^6$ positions. For $|V_i|=p^r$,
$\log|\GL_r(p)|\le r^2\log p\le\log^2|V_i|$. Hence
\[
 a(\calW)\le\max\bigl(\Delta,\,2+\ceil{4\log^2 q}\bigr)
                                                \le d_0=\ceil{q^{2/3}} .
\]
Use elementary row additions, exchanges and nonzero scalings
to generate the linear groups, by elimination. Listing the
scalars costs at most $|V_i|$ attempts. Generate the symmetric
groups by adjacent transpositions. The only component graphs
needed here are the correlation graphs of degree below $q^{1/4}$.
Their rooted and full internal groups satisfy the bound by
\lemref{lem:freeroot}. Movements between components are already
controlled by the columns. The exceptional set size is also
absorbed by $d_0$.

Thus all calls use the small alternating section specification
$a(G)\le q^{1-10^{-4}}$, even when a vector space has more
than $q$ elements. Here $\GL(V_i)$ acts as an explicit
permutation group on the vectors. Each new segment starts with
$H=1$, so the primes of these spaces need not belong to the
fixed set of primes in \thmref{thm:matrix}. The calls have the source of
\secref{sec:source}. Addition, occupancy, equality, incidences
and induced color tables require arity at most three. The slots
allow all bijections over the vector names before restriction.
Use the exact descriptions above after each projection and
lifting, including the 33-point table \eqref{eq:rowcondition}
before the new induced comparison. The moment call uses at
most 96 original point coordinates and every position set has
size at most $q^{160}$. We have kept the actual vector actions,
so each stage can start with its complete relational description.

There are at most $q^{2W}$ source choices. Each needs at most
one initial comparison, at most $q$ batches with at most
$16q^2+2$ comparisons each, and one exception comparison.
Including the candidates there are fewer than $q^{4W+40}$.
By \eqref{eq:cellmargin}, $q^{1/3}\ge2^{\lambda(4W+40)+1}$,
proving \eqref{eq:relvector}. With compression on the explicit
actions after each call the direct bit cost is $q^{O(W)}$.
\end{proof}

This finishes the reduction on the labels. In particular each
auxiliary comparison can start again with trivial matrix data,
whereas the candidate returned on a prefix is used in the
\emph{original} problem with all its previous restrictions.
The number of further changes of domain was charged in
\secref{sec:lastlabels}.

\ptitle{The matrix comparison theorem}{part:linear}{%
We test whether the elementary groups on the simple layers
preserve the orbits of the given group on short tuples of
vectors. These orbits and the input colors lead to different
branching rules. The same calculation of algebra dimensions
bounds the cost of both.}

\section{The matrix comparison algorithm}\label{sec:matrix}

We first prove \thmref{thm:matrix} for
one explicit comparison with $\log(2+|\Omega|)=O(m^{5/3})$,
and reduce the other cases to this one in \secref{sec:othermatrix}.

\subsection{A representation kept for the entire search}
\label{sec:fixedmatrix}

We may add a zero-dimensional factor over $\FF_2$ if necessary
to have $\calP\ne\varnothing$. Set
\begin{equation}\label{eq:fixedmatrix}
 \begin{gathered}
 A_0=\max_{p\in\calP}\log p,\qquad
 V_p=\FF_p^{d_p}\oplus\FF_p^m,\qquad
 Z_p=\FF_p\oplus V_p\oplus V_p^*,\\
 M=\sum_p\dim_{\FF_p} Z_p=\Theta(m),\qquad
 D=\floor{M^{1/64}},\quad C=\floor{M^{3/64}},\quad
 w=\floor{M^{55/64}} .
 \end{gathered}
\end{equation}
The padding is fixed pointwise and the dual uses the inverse
transpose. These parameters are local to this part and its
matrix calls. The adjoint $\#$ on $Z_p$ is given by the ordinary
pairing on the first summand and the symmetric hyperbolic pairing
between $V_p$ and its dual. Thus $g^\#=g^{-1}$ for the represented
group elements. For $L\le H$ with projection $L_p$ use the
unital algebras
\[
                  \calH_p(L)=\Span_{\FF_p} L_p\subseteq\End_{\FF_p}Z_p
\]
in these representations. They are closed under $\#$ and read
one scalar $\epsilon_p(a)$ on the first summand, unchanged by
$\#$. Group elements have $\epsilon_p(g)=1$.

Take the simple types in a composition series of $Z_p$ for
this algebra. For a representative $X_i$ denote its endomorphism
field by $K_i$ of degree $f_i$ over $\FF_p$, and write $r_i$
for its dimension over $K_i$ and $M_i=f_i r_i$.
Use the two quantities
\begin{align}
 \Psi(L)&=\sum_{\text{nontrivial layers, with multiplicity}} M_i,
                   &\Psi(L)&\le M, \label{eq:psi}\\
 \Phi(L)&=\sum_{\text{distinct types, including }\epsilon_p}(M_i^2+r_i^2),
                   &\Phi(L)&\le 2M^2 . \label{eq:phi}
\end{align}
Count types separately in distinct characteristics. Nontrivial
means different from $\epsilon_p$. We will prove in
\secref{sec:algebra} that both quantities are nonincreasing
under every subgroup restriction in this \emph{same} representation.

\lead{The classical factors}
A natural factor below is a general linear group, a symplectic
group, a unitary group, or the isometry group of a nondegenerate
quadratic form, in each case over a field of characteristic in
$\calP$. Use the types and elementary groups of
\secref{sec:geometry}. Write $P_0=\prod_i P_i$ for the product
of the full groups and $E=\prod_i E_i$ for their elementary
groups. Call each of the relevant simple type spaces a
\emph{direction} in this part. There are two distinct directions,
natural and dual, for a general linear factor, with one common
linear action and its inverse dual. A self-paired factor uses
one direction. The sum of their prime-field dimensions is at
most $M$. The meaning of direction here is local to the matrix
calculation.

\subsection{Three subroutines and a common target}\label{sec:three}

At each node \thmref{thm:structure} either finds a subgroup
whose cosets we can afford to enumerate or gives a quotient
containing $E$. The input colors need not descend to this
quotient. \thmref{thm:fibre} accounts for the kernel and either
solves the comparison or produces a vector table on each side.
The key property of the target table is that $E$ moves it.
This lets \thmref{thm:vector} detect a mismatch or choose a
single target object before we try any preimages.

All asymptotic statements here use fixed size bounds and
sufficiently large $m$. An empty product is allowed.

\begin{theorem}[Finding a quotient or a restriction]\label{thm:structure}
Let $M/D\le a<M$, supplied by its integer part. On a subgroup
$L\le H$, one can either give a proper subgroup $L_1<L$ and
its index, or give paired generators for
\begin{equation}\label{eq:classquot}
          \rho:L\onto Q,\qquad E\le Q\le P_0,\qquad U=\ker\rho .
\end{equation}
The factors come from the simple layers, $r_i>a$,
$\log[P_0:E]=O_{\calP}(\sum_i f_i)$, and the component of
$\rho$ in characteristic $p$ factors through $L_p$. Its kernel
in $L_p$ is a $p$-group. In particular $U$ is nilpotent.

For the restriction outcome one of the following inequalities
holds, in the second case with some integer $h\ge1$:
\begin{align}
 \log[L:L_1]&\le A_0 a\big(\Psi(L)-\Psi(L_1)\big),
                                                      \label{eq:smallcharge}\\
 \log[L:L_1]&\le12A_0DMh/C,\qquad
                    \Phi(L)-\Phi(L_1)\ge Mh/(2D).       \label{eq:orbitcharge}
\end{align}
Along any descending chain with these calls and arbitrary other
subgroup restrictions interposed, the sum over calls issuing
restrictions, followed by descent into the indicated subgroup
or one of its subgroups, satisfies
\begin{equation}\label{eq:structcharge}
          \sum\log[L:L_1]\le A_0Ma+48A_0 M^2D^2/C .
\end{equation}
The bit cost per call is $2^{O_{\calP}(Mw)}(1+I)^{O(1)}$
excluding enumeration of all cosets. Enumeration is possible
with this bound per representative after the same setup cost.
\end{theorem}

For a fixed $0<\kappa<1$ we may use \eqref{eq:structcharge}
with $a=\kappa M$ once $M$ is large enough. The chain can
have many different color tables.
Changing to an unrelated representation of an abstractly
isomorphic group would invalidate the statement.

\begin{theorem}[Reducing the colors]\label{thm:fibre}
In \eqref{eq:classquot} with $r_i>M/D$, suppose the kernel is
a product of its Sylow subgroups for primes in $\calP$ and
$\log(2+\log |U|)=O(m^{1/16})$. Assume joint faithfulness on
the explicit actions. For two named colorings of $\Omega$,
$\log(2+|\Omega|)=O(m^{5/3})$, we can either solve the
comparison exactly, or find an actual element $s\in L$ and
named vector tables $W_s,W_t$ with
\begin{equation}\label{eq:colourimplication}
   g\text{ solves the comparison}\ \Longrightarrow\
           \rho(gs^{-1})W_s=W_t,\qquad
                 E\not\le\Stab(W_t).
\end{equation}
The tables use tuples of $O(m^{73/96})$ vectors from named
directions. In the exact nonempty outcome the image of the
target group contains $E$. The bit cost is
$2^{O(Mw)}(1+I)^{O(1)}$.
\end{theorem}

A vector table can comprise several named tables, with coordinates
in different characteristics. A tuple needed in just part of
a product can be marked by its domain, extending by a fresh color
outside. Set
\[
                 t_0=\floor{w/(100DC)} .
\]

\begin{theorem}[One target before enumeration]\label{thm:vector}
Use the large directions of \eqref{eq:classquot} with their
pairings, field actions and forms, and the algebra of
\secref{sec:fixedmatrix}. In fact it suffices that the
nontrivial simple types give these directions, each of
$r_i>M/D$, with full joint algebra on the distinct types.
It is not necessary here that $Q$ contain $E$.
Suppose two named vector tables have arity at most $t_0/10$
and $E$ fails to preserve the target. In bit cost
$2^{O_{\calP}(Mw)}(1+I)^{O(1)}$ we can prove a necessary
mismatch or obtain one of the following.
\begin{enumerate}
\item A necessary correspondence of quadratic refinements of
an as yet unrefined symplectic direction in characteristic two.
\item Using the target data alone choose one $h$,
$1\le h\le\floor{M/(3D)}$, and one object $O$. Then list
possible preimages $O_s$ with
\begin{equation}\label{eq:commonplan}
 \log\max(1,\#\text{options})\le12A_0DMh/C,\qquad
                 \Phi(\calH)-\Phi(\calH[O])\ge Mh/(2D).
\end{equation}
Each solution $g$ in $P_0$ has $O_s=g^{-1}O$ on this list.
The object is an ordered list of independent vectors, a
prime-field subspace, or the graph of a prime-field linear
map between spaces in the same characteristic. A direction
may occur twice with the same action. The list of options can
include objects with no transporter.
\end{enumerate}
In (ii) $\calH[O]$ imposes $aO\subseteq O,\ a^\#O\subseteq O$
for a subspace or graph. For each vector $v$ of an ordered list
it imposes $av=a^\#v=\epsilon_p(a)v$. Other characteristics
are unchanged. The quantity $\Phi$ is computed on the fixed
$Z_p$, also for these restricted algebras.
\end{theorem}

We prove \thmref{thm:vector} first, in \secref{sec:vector},
as it has two uses in the algorithm. In \secref{sec:smallrank}
every element of the current image $Q$ preserves the table
of $Q$-orbits, so the list in (ii) covers the entire orbit
$QO$. For the tables obtained in \secref{sec:kernelcorrection},
the list bounds only the number of preimages we must try.
Here \corref{cor:lineartransport} computes the transporters
in both (i) and (ii).

\subsection{Recursing on the original colors}\label{sec:directmatrix}

We prove the explicit single-comparison case of \thmref{thm:matrix}
using the preceding results. At each node store $L\le H$ and
$c\in H$, representing $Lc$. With original colors $v_s,v_t$
the local problem in $L$ is
\begin{equation}\label{eq:matrixnode}
                       g(c v_s)=v_t .
\end{equation}
For a child coset $L'd\subseteq L$ continue with $L',dc$ and
multiply its answer on the right by $d$ on return. Candidate
cosets may overlap. We solve the original colors in every child
and merge by \eqref{eq:cover}. No necessary table is passed
as a replacement for the original comparison.

Apply \thmref{thm:structure} with $a=M/D$. If a restriction is
returned, use all its right cosets in $L$ as children. Otherwise
we have \eqref{eq:classquot}. Here $\log |U|\le\log|H|\le A_0M^2$,
so \thmref{thm:fibre} applies. Accept an exact result. This is
the only possible outcome for an empty product of factors.
In the remaining case take $s$ from \eqref{eq:colourimplication}
for the source already translated by $c$. The element $s$
includes all the translations used in reducing the colors.
The reduction may have worked in a smaller subgroup, but its
projection was the restriction of the same $\rho$. Hence we
can use its implication back in $Q$.

Since $73/96<51/64$ and $t_0=\Theta(M^{51/64})$,
\thmref{thm:vector} applies to these tables. In (i) there is
one proposed pair of refinements $O_s,O$. In (ii) the same
$O,h$ are used for every option. The tuple that identified an
option is needed only in forming the list. The algorithm does
not demand that tuple be transported together with the object.
Define, before considering any source option,
\begin{equation}\label{eq:targetsubgroup}
                  Q_O=\Stab_Q(O),\qquad L'=\rho^{-1}(Q_O).
\end{equation}
For each option compute by \corref{cor:lineartransport}
\[
                      \{x\in Q:xO_s=O\}.
\]
If empty discard that option. Otherwise the answer is $Q_O x$
for a representative $x$. Lift it to $\tilde x\in L$ and take
the child
\begin{equation}\label{eq:matrixchild}
                     L'd,\qquad d=\tilde x\,s .
\end{equation}
The full preimage includes $U$. These cosets contain every
solution of \eqref{eq:matrixnode} by \eqref{eq:colourimplication}.
Their elements need still be checked on the colors.

\lead{Why progress is unconditional}
For a refinement the elementary factor contains the full
symplectic group. In dimension at least four the refining
quadratic form has both a nonzero singular and a nonsingular
vector. The symplectic group is transitive on nonzero vectors,
so $L'<L$. This step has one option. We need no strict decrease
of $\Phi$ here.

In (ii) every $L'$-element and its inverse preserve $O$.
The target conditions on $a,a^\#$ are linear, so
\[
                 \calH(L')\subseteq \calH(L)[O]\subseteq\calH(L).
\]
Use \eqref{eq:commonplan} and monotonicity under the first
inclusion. This gives
\begin{equation}\label{eq:failedoption}
 \Phi(L)-\Phi(L')\ge Mh/(2D),\qquad
 \log\max(1,\#\text{options})
         \le (24A_0D^2/C)\big(\Phi(L)-\Phi(L')\big).
\end{equation}
Both hold even when every transporter is empty. In that case
use the target-defined subgroup \eqref{eq:targetsubgroup} for
the last step of the count. The algorithm need not output that
stabilizer on an empty comparison. With no listed option the
node is simply a leaf. In general we have no upper bound on
$[Q:Q_O]$ from the number of color-table options.

\subsection{Cosets, multiple orbits and implicit objects}
\label{sec:othermatrix}

For the two-sided condition in \thmref{thm:matrix}(ii) act on
$Y\times Y$ by $(l,r)$ and match the characteristic functions
of the graphs $\{(xv,v):v\in Y\}$ and $\{(yv,v):v\in Y\}$.
For two cosets $Ba,Jb$ in the same matrix environment, take
$B\times J$ with its two projections. Use $x=ab^{-1},y=1$
in the two-sided condition. This asks for all pairs
$(h,j)$ satisfying $ha=jb$. Project a representative to the
first component and multiply by $a$ on the right. Target
generators just project to the first component. A faithful
$Y$ is the disjoint union of the prime-field vector sets with
$\log(2+|Y|)=O_{\calP}(1+m)$. The matrix dimension at most
doubles. Give the \emph{whole} graph on $Y^2$ to the preceding
single-comparison algorithm. Thus there is no circular appeal
to coset intersection. For many orbits in (i), solve independently
on each orbit in the original group and intersect the solutions
by (ii). Compress back to the original representation each time.

For (iii) let
$C(u,v)=\{g\in H:gu=v\}$ be the supplied single-object cosets.
At a candidate $Br$ translate the source by $r$. For every pair
whose endpoints have been moved by $a,b\in\{1,r\}$ respectively,
recompute the single-object transporter as
\[
                             B\cap bC(u,v)a^{-1}.
\]
Use (ii) for all pairs, including the two same-input families
and individual stabilizers.

Put $t=\ceil{m^{5/3}}$. If an occurring object on either side
has $B$-orbit longer than $2^t$, try every possible matching
occurrence on the other side. Keep the original requirement
in each branch. For a chosen target object a nonempty match
restricts to its stabilizer in $B$. For a chosen source the
new group is conjugate to that object's stabilizer. Either
way a successful match lowers $\log|B|$ by more than $t$.
Including failed choices the logarithm of the product of
branching factors is
\[
                    O\big((1+m^2/t)\log(2+N)\big)=O(m^{11/6}) .
\]
Otherwise classify the occurrences by their actual orbits using
the recomputed cosets. For one representative $u$ of an orbit
use the left cosets of $B_u$ as its point set. An occurring $v$
in it is $gB_u$ for any $g$ taking $u$ to $v$. This is
independent of the choice. Thus at most $2N2^t$ positions
suffice. Use indicators for sections and multiplicities for
multisets, including all zero multiplicities. The label is part
of the moving point. Coloring it by a fixed name would forbid,
for example, a permutation exchanging two fibers carrying the
two values of a section in reversed order. Compare this one
explicit table by the preceding algorithm.

Intersect the independent batch answers using (ii). Reconstruct
each step from the original single-object cosets and the
compressed $B,r$. The nesting depth of distinct explicit
reductions is bounded by an absolute constant. In particular
no next node inherits the doubled matrix degree of the
intersection subroutine. This proves the cost and recovery claims
of \thmref{thm:matrix} given its subroutines.

\subsection{Finite inputs and verification}\label{sec:finitechecks}

For small inputs the matrix procedure has a direct fallback.
Whenever a required construction or explicit check fails, it
may enumerate the original matrix group for the comparison
in question and check the colors. The fixed-parameter proofs
below show that the fallback is unnecessary for sufficiently
large $m$. This makes one algorithm applicable even to prime
sets and constants coming from unsuccessful outer trials.

Check the actual paired action, geometry, inclusions of the
elementary generators, and the orders of the characteristic
kernels in \eqref{eq:classquot}. Require a proper subgroup
for every descent and all right cosets for a restriction.
If $D=1$ the large-type procedure need not be used. For the
short-tuple test in \secref{sec:smallrank} require its explicit
dimension and arity conditions. When using the large classical
groups or a residual large block we can require at least 512
hyperbolic pairs, or dimension at least 512 in the general
linear case. These tests do not apply to small supported
generators or to auxiliary three-index groups.

When using a frame in \secref{sec:frames}, verify the actual
subgroup inclusions, normality and abelian quotient needed there.
For the functional test of \secref{sec:kernelcorrection} take
the whole orbit of the chosen functional. The vector calculation
uses actual common records. On a comparison of a table with
itself every group element preserving the data is a solution.
A reported mismatch in this case means the proposed construction
failed. On input colors only a discrepancy of necessary readings
or exhaustion of a complete cover can prove emptiness.

For a proposed quadratic refinement require a unique intersection
on each side, the prescribed polar form, and, in a comparison
of an orbit table with itself, agreement and preservation by
the current image. For a proposed list of preimages, use all
compatible records. A failure to produce the prescribed exit
does not prove emptiness. Compute exact transporters, including
the kernel in every lifting step. These checks use the actual
sets that the algorithm produces. No asymptotic inequality for
an unknown orbit size is used as a rejection test.

\section{Classical groups on a large residual space}\label{sec:geometry}

Here $k$ is a field of $p^f$ elements and $r$ is the dimension
over $k$. We give the geometric facts used in the quotient
test, the reduction of colors, and later the construction of
windows. A small-index subgroup of an elementary classical
group will contain the elementary group on a large complement.
In even characteristic for a symplectic space, that complement
can require a quadratic refinement.

\subsection{Extending a map on a small subspace}\label{sec:extendform}

Use a general linear space with its dual, or a nondegenerate
alternating or Hermitian form, or a quadratic form with
nondegenerate polar form. The odd-dimensional orthogonal case
in even characteristic has already been converted to a symplectic
action in \secref{sec:recognition}. Write $B$ for the pairing,
linear in the second variable, with
$B(y,x)=\varepsilon\overline{B(x,y)}$. Conjugation is nontrivial
only in the Hermitian case and $\varepsilon=-1$ for alternating
forms and $1$ otherwise. For a quadratic form $Q$ use its polar
form for $B$. Call a vector singular if it is arbitrary in the
alternating case, has $B(x,x)=0$ in the Hermitian case, or
has $Q(x)=0$ in the quadratic case. A hyperbolic pair consists
of singular $e,f_0$ with $B(e,f_0)=1$.

\lead{Decomposition}
A space with form splits into hyperbolic pairs and a remaining
space of dimension at most two. Given a nonzero singular vector,
find a partner with pairing one and add a multiple of the
first vector to make the partner singular. For a Hermitian
form use surjectivity of trace. An alternating space splits
directly. For a Hermitian form diagonalize first. If all
self-pairings vanished, evaluating on $x+ay$ for all $a$ and
using the trace pairing would force the form to vanish.
Split off a nondegenerate line at each step. Norm surjectivity
normalizes every diagonal entry to one and gives a singular
vector already on two entries. These trace and norm facts follow
from the nonzero trace on a quadratic finite field extension
and cyclicity of the multiplicative group.

In a quadratic space of dimension at least three sum
$1-Q(x)^{|k|-1}$ over all vectors, in $k$. Every expanded
monomial has a variable of degree less than $|k|-1$. The sum
over that variable is zero, also for degree zero. Thus zero
cannot be the only zero of the form.

\lead{Cancellation}
The isometry class of a nondegenerate orthogonal complement is
determined by the entire space and the summand removed. For
alternating and Hermitian spaces use dimension. In odd
characteristic use dimension and determinant square class for
quadratic forms. Indeed after diagonalization and scaling it
suffices to replace a pair of equal nonsquare entries by two
ones. Every field element is the sum of two squares, since the
square set and its translated reflection each have size
$(|k|+1)/2$. Find a vector of value one and use the determinant
for its complement.

In characteristic two, an anisotropic residual plane, if
present, is unique up to isometry. Normalize $Q(e)=1$ and
$B(e,f_0)=1$. Adding $ce$ to $f_0$ changes $Q(f_0)$ by
$c^2+c$. Anisotropy requires the outside coset of this additive
image of index two. The two types of a given positive even
dimension are distinguished by their numbers of zeros. Writing
$Z(V)$ for this number,
\[
                  Z(V\perp\mathbb H)=|k|Z(V)+(|k|-1)|V|
\]
since a hyperbolic plane has $2|k|-1$ preimages of zero and
$|k|-1$ of each nonzero value. Thus $Z(V)-|V|/|k|$ is
nonzero, with opposite signs for the two types. Nonzero values
have equal multiplicity by surjectivity of squaring, so
\[
 Z(V\perp W)=Z(V)Z(W)+
                    (|V|-Z(V))(|W|-Z(W))/(|k|-1).
\]
Given the total and $V$, this determines $Z(W)$ and proves
cancellation. All the stated constructions can use linear
equations and scans through the vectors of single spaces.

\begin{lemma}[Extending short tuples]\label{lem:shortextend}
For tuples of total length $t=o(r)$, agreement of the linear
relations, pairings and required form values suffices for a
map in the full group. In the general linear case the data
include both primal and dual tuples, separately labeled.
\end{lemma}
\begin{proof}
In the general linear case put the matrix of pairings in the
form of an identity block and zeros. Supply partners to the
unpaired basis elements, then complete to dual bases. The
paired subspaces used have dimension at most the sum of the
two specified dimensions on each side of the pairing.

A subspace of dimension $t$ in a space with form lies inside
a nondegenerate space of dimension at most $2t$. Separate the
radical of its restricted pairing from a nondegenerate complement
and supply dual vectors to the radical in the perpendicular
of that complement. In characteristic two the quadratic form
need not vanish on the radical. To match two such subspaces
choose radical partners with the prescribed cross pairings,
perpendicular to the nondegenerate part, mutually orthogonal
and singular. First solve the cross equations inside the
nondegenerate enclosure. Use fresh hyperbolic pairs in its
orthogonal complement to correct all internal form values of
the partners. Indeed on $t$ pairs one can realize arbitrary
permitted values on $t$ vectors by adding linear combinations
of second vectors to the first ones. Fill off-diagonal entries
triangularly, Hermitian diagonal entries by trace, and quadratic
values directly. The resulting enclosures are nondegenerate
and matched by an isometry. Use cancellation on their complements.
For this extension alone $r>20(t+1)$ suffices.
\end{proof}

\subsection{Elementary generators and the remaining quotient}
\label{sec:roots}

For a general linear factor put $E=\SL_r(k)$, generated by
elementary shears. Elimination of diagonal entries follows by
taking the quotient of two choices in the identity
\[
 (1+tE_{12})(1-t^{-1}E_{21})(1+tE_{12})
                        =\begin{pmatrix}0&t\\-t^{-1}&0\end{pmatrix}
                     \qquad(t\ne0)
\]
on the indicated two coordinates. For a form use an elementary
shear on the first half of any hyperbolic basis, its inverse
adjoint on the second half, and identity elsewhere. Call these
generators short roots and write $E$ for the group generated
over all such bases. We also use the term for the general
linear generators over all bases. The full group $P_0$ normalizes
$E$. Each generator is a commutator by using a third index in
the special linear group on that half. Thus $E$ is perfect.

Here and below take the dimensions in the large-space assertions
sufficiently large with an absolute threshold. The calculations
specify how many extra pairs are needed.

\begin{lemma}[Elementary actions]\label{lem:roots}
The natural space and its dual are irreducible over the prime
field for $E$. The quotient $P_0/E$ is abelian of order
$p^{O(f)}$, and \lemref{lem:shortextend} holds with $E$ in
place of the full group. For a symplectic space in characteristic
two, $E=P_0$.
\end{lemma}
\begin{proof}
For a hyperbolic pair $e,f_0$ and $z$ in its orthogonal
complement put
\begin{equation}\label{eq:root}
 U_e(z,a)w=w+B(e,w)z+
               \big(aB(e,w)-\varepsilon B(z,w)\big)e .
\end{equation}
In the alternating case $a$ is arbitrary, in the Hermitian
case $a+\bar a=-B(z,z)$ and in the quadratic case $a=-Q(z)$.
The map fixes $e$, takes $f_0$ to $f_0+z+ae$, and adds
$-\varepsilon B(z,w)e$ to $w$ in the complement. Substitution
shows it preserves the pairing and the quadratic form when
required. Multiplication in the given order gives the parameters
\[
                        z+z',\qquad a+a'-\varepsilon B(z,z').
\]
When $z$ is nonzero singular and $a=0$ this is a short root.
Complete $e,z$ in a first half, then interchange the two members
of the pair of $z$ and normalize. The formula on the two pairs
is an elementary shear and its inverse adjoint. Conversely
every short root has this form in an appropriate basis.

The singular vectors span the complement. For a residual vector
use another hyperbolic pair to cancel its form value and then
subtract the added singular components. Hence for each $z$
at least one allowed $a$ is obtained in $E$. For singular
$z,z',z+z'$ the product
\[
                U_e(z,0)U_e(z',0)U_e(-z-z',0)=U_e(0,c),
               \qquad c=-\varepsilon B(z,z')
\]
gives all possible central adjustments. Use multiples of the
two vectors of another pair to obtain every $c$ in the
alternating case and every trace-zero $c$ in the Hermitian
case. The quadratic case needs none. Thus all of \eqref{eq:root}
belongs to $E$.

These transformations act transitively on singular partners
of $e$. Two independent nonzero singular $x,y$ can be partners
of the same singular $t$. Solve $B(t,x)=B(t,y)=1$ first,
then use a pair outside a nondegenerate enclosure to cancel
the form value. For proportional vectors pass through a third
one. This proves transitivity on nonzero singular vectors.
After matching an ordered hyperbolic pair work in its complement.
Continue until only twenty pairs and the anisotropic remainder
are left.

To prove irreducibility take any nonzero $v$ and a singular $e$
with $B(e,v)\ne0$. Choose a singular $z$ independent of $e$
and perpendicular to $e,v$, and a singular partner of $e$
perpendicular to $z$. Then
$(U_e(z,0)-1)v=B(e,v)z\ne0$. A prime-field invariant subspace
containing $v$ contains a nonzero singular vector and thus all
of them. In the general linear case use transitivity directly.
For the prime-field dual take annihilators, identifying the
field dual by the field trace.

Every coset of $E$ in the full isometry group has a representative
supported in the same nondegenerate space of dimension at most
42 by the ordered-pair argument. Thus the quotient order is
$p^{O(f)}$. A bounded nondegenerate space can be enclosed in
boundedly many hyperbolic pairs by adjoining an orthogonal copy
of its negative. Realize the copy on fresh pairs as in
\lemref{lem:shortextend}. Their diagonal is totally singular
of half the dimension, so the sum splits into hyperbolic pairs
by successively supplying partners. By conjugation in $E$
two representatives can be moved onto disjoint orthogonal
supports. Their cosets commute. For a general linear group
use the determinant. In particular $E$ is the derived group
of $P_0$. We may also represent any coset away from a prescribed
short target tuple. After a full group match, multiply on the
left by such a representative of the inverse coset to make
the match elementary. Two bounded enclosures and the twenty
spare pairs suffice in addition to the short data.

Finally for an alternating space in characteristic two, the
central adjustments include $w\mapsto w+cB(e,w)e$ for every
nonzero $e$. Two vectors with nonzero pairing can be mapped
one to the other along their difference by one such map.
For the other pairs of nonzero vectors pass through a third
one, since the union of two proper hyperplanes is not the
whole space. After fixing the first vector the difference of
two partners is perpendicular to it. If the partners pair to
zero, first add the first vector to one partner. This matches
partners while fixing the first vector. Proceed in successive
orthogonal complements to match the whole basis.
\end{proof}

\begin{lemma}[Roots in one fixed hyperbolic basis]\label{lem:coordinate}
On a fully hyperbolic space use just the roots
$U_e(z,0)$ for multiples of coordinate vectors $e,z$ of
different pair indices. They generate $E$ in the form cases,
with one exception. In characteristic two for a symplectic
form they generate the elementary orthogonal group of the
quadratic form with the given polar form and this entire
basis singular.
\end{lemma}
\begin{proof}
In the exceptional case these generators preserve the specified
quadratic refinement, so apply the quadratic case. Fix $e$ a
coordinate vector. For $z,z'$ from the two members of another
pair, commutators give central parameter
$-\varepsilon(B(z,z')-B(z',z))$. Thus in odd characteristic
for alternating forms we have every adjustment, and in the
Hermitian case every trace-zero adjustment. In the quadratic
case the parameter is forced. Adding coordinates and adjusting
the center gives all admissible $U_e(z,a)$ for this $e$.

For a nonzero singular $v$ choose a coordinate $c$ with
$B(c,v)\ne0$. The vector $v/B(c,v)$ is a singular partner of
$c$, so $v$ can be transported to a multiple of a coordinate.
The first and second halves each have a special linear action.
For $i\ne j$, $e_i+f_j$ can be sent to either $e_i$ or $f_j$
by such partner changes, giving transitivity between halves.
After fixing $e_1$ use the same transitivity on its perpendicular
quotient via the remaining pairs. Then adjust the $e_1$-component
of a second perpendicular singular vector by \eqref{eq:root},
choosing $z$ with the required pairing. This transports every
ordered perpendicular independent singular pair to a coordinate
pair. Consequently all short roots are obtained by conjugation.
\end{proof}

\subsection{A three-block calculation}\label{sec:threeblocks}

\begin{lemma}[A zero rectangle]\label{lem:zerorectangle}
Let $\calM$ be an additive subgroup of rectangular matrices over
$k$, of maximum $k$-rank $b$. There are two $k$-subspaces,
one of the input space and one of the dual output space,
each of codimension at most $2b$, on whose product every
matrix in $\calM$ pairs to zero.
\end{lemma}
\begin{proof}
Put a rank-$b$ member $B_0$ in the form with first block $I_b$
and other blocks zero. For a second matrix $N$ let its bottom
right block have rank $d$. Use row and column changes within
the remaining rows and columns to isolate an $I_d$ there.
Use those pivot rows and columns to clear the other entries
of their columns and rows. This preserves $B_0$. Both $N$
and $N+B_0$ split off $I_d$ and the remaining matrices differ
by rank $b$. Thus $2b\ge 2d+b$. Repeat on the additive group
projected to the bottom right. The losses on each side sum
to at most $b+b/2+\cdots$. Field linearity of the group was
not used.
\end{proof}

\begin{theorem}[A large elementary group in a small-index subgroup]
\label{thm:smallindex}
Let $H'\le E$ and $\ell=\log_p[E:H']=o(fr^2)$.
There is a geometric decomposition removing $O(1+\ell/(fr))$
dimensions such that $H'$ contains the elementary group on
the remaining block, acting identically on the removed part.
In the general linear case use dual decompositions. With a
form the remaining block is fully hyperbolic. For a symplectic
group in characteristic two use there the elementary orthogonal
group of a hyperbolic quadratic refinement. The constants are
uniform in the field.
\end{theorem}
\begin{proof}
For $E=\SL_r(k)$ split into three blocks $X,Y,Z$ as equally
as possible and put
\[
 A=\{a\in\Hom_k(Y,X):1+a\in H'\},\qquad
 B=\{b\in\Hom_k(Z,Y):1+b\in H'\}.
\]
Maps are placed in the indicated single matrix rectangle.
Each is a prime-field subspace of codimension at most $\ell$,
by the index of the intersection with its additive root group.
Commutators give $1+ab\in H'$. Hence $1+C\le H'$ for the
additive span $C$ of all products $ab$.

Pair opposite rectangles by the matrix trace followed by
the field trace to $\FF_p$, a nondegenerate pairing over
$\FF_p$. For $u\in C^\perp\subseteq\Hom_k(X,Z)$ we have
$uA\subseteq B^\perp$. On all of $\Hom_k(Y,X)$ left multiplication
by $u$ has prime-field image dimension
$f(\dim_kY)\rk_k u$. Restriction to $A$ loses at most $\ell$,
so
\begin{equation}\label{eq:rectrank}
                      f(\dim_kY)\rk_k u\le2\ell .
\end{equation}
By \lemref{lem:zerorectangle} applied to $C^\perp$, take
$X_0\le X$, $F_Z\le Z^*$ each of codimension at most
$16\ell/(fr)$ such that $x\phi\in C$ for all $x\in X_0$,
$\phi\in F_Z$. Indeed the vanishing of $\phi(ux)$ gives this
annihilation and also allows every field multiple.

Use all six orders of the three blocks. In each block intersect
the two obtained primal subspaces and the two dual subspaces
separately, losing at most $32\ell/(fr)$ per side. Retain a
maximal nonsingular pairing minor on the two sides. The loss
on either side is at most the sum of their codimensions.
Take the common kernel of the retained dual vectors as the
complement. We have all elementary shears between retained
indices in different blocks, with all field multiples.
Commuting through a retained index in another block gives the
within-block shears too. The total dimension removed is at most
$192\ell/(fr)$. Each block has enough indices since
$\ell=o(fr^2)$.

\lead{Two choices of the first half}
For the form cases let $s\ge r/3$ be the number of hyperbolic
pairs and split the indices nearly equally into $I,J$. Use
the special linear group on each of the following two first
halves, with inverse adjoint on its partners and identity
on the anisotropic remainder:
\[
                         (e_I,e_J),\qquad(e_I,f_J).
\]
Normalize partner signs as necessary. Both groups are contained
in $E$ and meet $H'$ with index at most $p^\ell$. In each
application of the linear argument retain paired spaces of
codimension at most $192\ell/(fs)$ in the chosen half and
its dual. Read the dual back in the other half, using conjugate
semilinear identification for the Hermitian case. Pull both
requirements back to the four original spaces on
$e_I,f_I,e_J,f_J$, interchanging sides in $J$ for the second
application. Intersecting with a segment loses at most the
old codimension. After the two requirements the loss is at most
$384\ell/(fs)$ per side. Taking full-rank paired parts within
each segment raises this to at most $768\ell/(fs)$ on each side.
Complete hyperbolic bases adapted to them within the segments.

For indices in different segments we now have the four possible
choices of first and second members for the two roots' vectors.
The first special linear group gives opposite members and the
second gives members on the same side. Interchanging their roles
uses the appropriate adjoint and parameter. Within one segment
we have opposite members from the first group. For the same
side use a determinant-one signed permutation of the first half
to send a pair of indices from different segments to the desired
ones, absorbing signs in the parameter. The pairing minor and
the annihilator complement ensure these roots act identically
off the common retained block. By \lemref{lem:coordinate} they
give the elementary group asserted in the theorem. In the
even-characteristic symplectic case declare the retained basis
singular for the refinement and extend by any refinement on
the deleted part. The total deleted dimension is at most
\begin{equation}\label{eq:dimdeleted}
                  2+4\cdot768\ell/(fs)\le 2+9216\ell/(fr).
\end{equation}
Both segments have enough indices under the hypothesis.
\end{proof}

For later use, in an action with orbit length $2^{O(n)}$ of
$\SL_n(k)$ for fixed $k$, the deleted primal and dual spaces
have bounded dimension. In a product of factors one applies
the theorem separately to $E_i\cap P_x$, using the orbit
length to bound each index. The resulting groups commute and
their product still fixes $x$.

\subsection{Frames and colorings on short orbits}\label{sec:frames}

\lead{One standard block for many actions}
With a common upper bound $\sup_{H'}\log_p[E:H']=o(fr^2)$,
each $H'$ contains some $E$-conjugate of the same standard
residual elementary group. Use the largest deletion allowance
and, if needed, remove further $o(r)$ dimensions, whole pairs
in the form cases. The new short roots are still old short
roots. For the general linear case use standard primal and
dual frames. With a form, the isometry class of the deleted
block follows from the full space and the number of retained
hyperbolic pairs. By \lemref{lem:roots} match its frame in $E$.
The elementary group of the complement is then determined.
In the characteristic-two symplectic case match the entire
hyperbolic basis on the retained part and suitable symplectic
bases on the rest using $E=P_0$. Only the retained refinement
has to be hyperbolic. This argument gives a conjugate for each
subgroup separately.

For a point $x$ of a $P$-set, $E\le P\le P_0$, take the group
$R\le E\cap P_x$ on the remaining block as above. Let $h$ be
the number of deleted dimensions. Use the ordered deleted
frame, including the dual frame for the general linear case.
In the even-characteristic symplectic case also retain the
whole refinement. Let $H_1$ be the stabilizer of these data in
$P$. Its action on the complement belongs to the full group
of the indicated type and it contains $R$. Hence
\begin{equation}\label{eq:framedata}
 \begin{gathered}
 R\triangleleft H_1,\qquad H_1/R\text{ abelian},\qquad
            |H_1/R|\le p^{O(f)},\qquad [P:R]\le p^{O(fr(1+h))}.
 \end{gathered}
\end{equation}
For the last bound count frames. Two refinements with fixed
polar form differ by the square of a linear functional, so
there are at most $p^{fr}$ possibilities. For a product of
factors use the product of the bounds and the simultaneous
frame stabilizer in the given intermediate group. Only $R$
is required to fix the point $x$.

\begin{lemma}[Reading a color on vectors]\label{lem:frameread}
Let $E\le P\le P_0$ for a product of large factors, with
$\min_i r_i\to\infty$ and
$\log_{p_i}|Px|=o(f_i r_i^2)$ uniformly for the orbit in use.
If a target coloring on $Px$ is not preserved by $E$, then
from the two colorings one can produce ordinary named vector
tables matched by every original solution and with target still
not preserved by $E$. The vector arguments consist of the
deleted frames, at most one vector per required refinement
and at most four further vectors. With $h_i$ the deleted
dimensions, the bit cost is at most
\begin{equation}\label{eq:framecost}
      2^{O(\sum_i f_i r_i(1+h_i)\log p_i)}(1+I)^{O(1)}
\end{equation}
with polynomial cost in any additional explicitly padded table
size.
\end{lemma}
\begin{proof}
Use the same reference $x$ and choices on both inputs. Put
$B=P/H_1$, $B'=P/R$ as left coset sets and $A=H_1/R$.
Each fiber of $B'\to B$ has a regular right $A$-action commuting
with the left $P$-action. Pull back a coloring to $F'$ on $B'$
by the map to $Px$, which is well defined since $R\le P_x$.
For $b\in B$ and any single-factor short root $u$ record
\begin{equation}\label{eq:framedifference}
               \left[\big(F'(da),F'(uda)\big)_{a\in A}\right],
                   \qquad d\text{ over }b .
\end{equation}
Take the list up to one common translation of its indices.
This makes it independent of $d$. The roots move by conjugation,
so the table is necessary for a $P$-match.

Suppose $E$ preserves the target table. Write $A$ additively
in indices, and let $C_b$ be the period subgroup of
$a\mapsto F'(da)$. Comparing the first entries for $(b,u)$
and $(tb,tut^{-1})$, $t\in E$, gives
\[
 F'(tda)=F'\big(d(a+\delta_t(b))\big),\qquad
          C_{tb}=C_b,\qquad \delta_t(b)\in A/C_b .
\]
The shift is unique in the quotient and independent of $d$
by commutativity. The second entries give
$\delta_t(ub)=\delta_t(b)$ since $C_{ub}=C_b$. Short roots
generate $E$, so this shift is constant on each $E$-orbit of
$B$. Acting successively by two elements now makes the shift
a homomorphism from $E$ to an abelian group on each orbit.
Perfectness forces it to vanish. Then $E$ preserves $F'$ and
hence the original target, a contradiction.

Take the indicator of one target color class of
\eqref{eq:framedifference} not preserved by $E$, with the
same name on the source. Represent $b$ by the frame and the
necessary refinements. The orbit of the frame data is exactly
$B$ because the stabilizer is $H_1$. Short roots admit descriptions
by at most four vectors and field parameters, from two hyperbolic
pairs or a vector and a functional. Use every legal description,
put zero on illegal ones and keep a factor and fixed field
parameters witnessing noninvariance. The descriptions use the
given group action, so transport of the full table is preserved.

For a refinement variable $Q$ use the change of basis
\[
                  \big((-1)^{\Tr(Q(v))}\big)_{Q,v}
\]
to replace it by one vector $v$, where $\Tr$ is the absolute
trace to $\FF_2$. There are as many rows as vectors. For distinct
rows their product is the sign of the trace of the square of
a nonzero linear functional. Trace is invariant under squaring
and the signs sum to zero. Hence the matrix is invertible over
the rationals and commutes with the respective actions. Applying
these transforms gives integer vector tables that retain
noninvariance and the necessary matching property.

To find the frames, search each factor in order of increasing
deletion and test whether the residual short roots fix $x$.
Use linear equations for the complement. A bounded residual
block for generating full isometry groups can also be enumerated.
Use the frame orbit for $B$ and representatives. Traverse
$A$ with generators of $H_1$ and membership in $R$. All these
actions, the common shifts, the vector tables and the integer
transforms have the cost in \eqref{eq:framecost} by
\eqref{eq:framedata}. A simultaneous frame of a product is
formed only from already checked factor choices.
\end{proof}

\section{Algebras along a chain of subgroups}\label{sec:algebra}

We record the algebra facts needed for the matrix calculation.
They have two uses. First, the endomorphism field of a simple
module can change under restriction. We must charge for the
new dimension over that field as well as over the prime field.
Second, to transport subspaces we have to solve an isometry
equation in an algebra that can have a large radical.

Let $B$ be a unital subalgebra of $\End_k Z$ for a finite field
$k$ and $\dim_k Z=n$. Use a composition series of $Z$ as a
$B$-module. Its simple layers have a well-defined multiset of
types. To compare two series with different first simple
submodules, start two auxiliary series with their direct sum
in the two possible orders and apply induction to the quotients.
Take one representative $X_i$ per type and set $K_i=\End_B X_i$.

\begin{lemma}[Simultaneous action on the simple types]\label{lem:algebra}
Each $K_i$ is a finite field. With
$J=\bigcap_i\ker(B\to\End_k X_i)$ we have
\begin{equation}\label{eq:algebra}
   S=B/J=\prod_i\End_{K_i}X_i,\qquad J^n=0,\qquad
                 \sum_i [K_i:k]\dim_{K_i} X_i\le n .
\end{equation}
The ideal $J=\rad B$ is the largest nilpotent ideal, is preserved
by anti-automorphisms, and every lift of a unit modulo $J$ is
a unit in $B$.
\end{lemma}
\begin{proof}
A nonzero endomorphism of a simple module is invertible.
For completeness, in a finite division ring of dimension $a>1$
over its center of order $q$, each noncentral element has a
division ring centralizer of dimension a proper divisor $b$ of
$a$ over that center, by taking bases over the subring.
The class equation of the multiplicative group is
\[
                   q^a-1=q-1+\sum\frac{q^a-1}{q^b-1}.
\]
The $a$th cyclotomic polynomial at $q$ divides the left side
and every summand in the sum, by factoring $X^a-1$ according
to orders of roots. These factors have integral coefficients
by successive monic division. Its absolute value is greater
than $q-1$ since $|q-\xi|>q-1$ for every primitive $a$th root
$\xi$, a contradiction. Thus the division ring is a field.

For surjectivity choose a $K_i$-basis in each $X_i$ and
prescribe their images successively. Assuming all earlier images
are arbitrary, the possible changes at the last vector while
fixing the earlier images form a submodule. If zero, the last
image is a $B$-module homomorphism of the preceding images.
It can involve only isomorphic simple modules and is a linear
combination over their common endomorphism field. Substituting
the identity contradicts independence of the basis. The changes
therefore fill the simple module.

Every element of $J$ lowers the composition flag, whence $J^n=0$.
A nilpotent ideal kills every simple module, since its image
would otherwise be the entire module and stay so under powers.
This proves maximality and invariance. Lifting a two-sided
inverse modulo $J$ and using the finite geometric series for
$1+J$ proves the unit assertion. The dimension bound counts
each distinct type just once.
\end{proof}

\begin{lemma}[Two dimensions under restriction]\label{lem:dimensions}
For $B'\subseteq B$ with the same identity, fix a simple type
$X$ for $B$. Write $K=\End_B X$, $f=[K:k]$, $r=\dim_K X$,
$m_X=fr$, with the analogous notation for new types $Y$.
Counting each new type in $X|_{B'}$ once,
\begin{equation}\label{eq:dimensions}
                        \sum_Y m_Y\le m_X,\qquad \sum_Y r_Y\le r .
\end{equation}
A type $Y$ of multiplicity one in this restriction has an
embedding $K\into K_Y$.
\end{lemma}
\begin{proof}
The first inequality follows from any composition series.
For the second keep $K$ and take a series for the algebra
generated by $B'$ and $K$ on $X$. Each layer $W$ restricts
to a direct sum of copies of one $B'$-simple module $Y$.
Indeed take a simple $B'$-submodule and all its $K^\times$
translates. They are isomorphic, span $W$, and can be added
one at a time whenever not already contained in the previous
sum. If the multiplicity is $t$, then
\[
                 K\into\End_{B'} W\simeq\Mat_t(K_Y).
\]
The column space $K_Y^t$ is a $K$-space, so $tf_Y/f$ is a
positive integer. It follows that
$\dim_K W=tf_Yr_Y/f\ge r_Y$. These layers account for all
new types, proving the second inequality. For multiplicity
one we have $t=1$ in the corresponding layer.
\end{proof}

Refine the old composition series layer by layer when passing
to $B'$. A layer on which the algebra acts by $\epsilon_p$
remains such a layer. Thus $\Psi$ in \eqref{eq:psi} cannot
increase. Apply $\sum a_i^2\le(\sum a_i)^2$ separately to each
inequality in \eqref{eq:dimensions}. Repeated new types arising
from different old ones only lower the sum when counted once.
This proves the required monotonicity of $\Phi$ in
\eqref{eq:phi}, for arbitrary intermediate unital subalgebras.

\lead{Computing these data}
In the current subquotient enumerate the nonzero vectors and
take a generated submodule of minimum dimension. It must be
simple since a proper nonzero submodule would contain a vector
generating a smaller one. Iterate on the quotient. In the
three-block representation we can work in each block.
Intertwining linear systems give the types and the endomorphism
fields since any nonzero homomorphism between simple modules is
an isomorphism. Each simple space and its endomorphism field
have at most $|k|^n$ elements. Find bases by independence tests,
and field isomorphisms by trying images of a generator. The
multiplicative group of a finite field is cyclic since a finite
abelian group has an element of order its exponent, and a
polynomial bounds the number of roots. Compute the quotient
maps, lifts of matrix units and powers of $J$ by linear systems.
The total cost is $|k|^{O(n)}(1+I)^{O(1)}$.

\subsection{What an involution does on the quotient}
\label{sec:involutions}

Suppose now $k=\FF_p$ and $B$ has an involutive anti-automorphism
$*$. It induces one on $S$ by \lemref{lem:algebra}, permuting
its minimal central idempotents by an involution. On a pair
of interchanged factors, identify their fields by the map
on centers. Composing the anti-isomorphism with transpose gives
a field-linear matrix algebra isomorphism. It is change of
basis by the matrix unit argument in \lemref{lem:semilin}.
In suitable dual bases the involution interchanges the factors
and transposes. The isometry group on this pair is one general
linear group with its inverse dual.

On a fixed factor write
\[
           a^*=D^{-1}\bar a^{\mathsf T}D,\qquad
                    \bar D^{\mathsf T}=cD,\qquad c\bar c=1,
\]
where the field action has order at most two. The last two
equalities follow by applying the involution twice. If the
field action is nontrivial scale $D$ to make it Hermitian.
The elements $z/\bar z$ exhaust the norm-one elements by
cyclicity. Otherwise we obtain a symmetric or, in odd
characteristic, a skew-symmetric matrix.

Given a self-adjoint unit $b$, solving $a^*a=b$ in $S$ is
now explicit. On an interchanged pair one component can be
the identity and the other is forced. Self-adjointness gives
consistency. On a fixed factor solve
\[
                            \bar a^{\mathsf T}D a=Db .
\]
This asks whether two nondegenerate forms of the indicated
symmetry are isometric. Use \secref{sec:extendform}. In even
characteristic for symmetric forms check whether both are
alternating or both nonalternating. A nonalternating form
is equivalent to the identity matrix. Split off and normalize
lines of nonzero self-pairing. Any remaining alternating plane
can be combined with one unit line into three unit lines,
since in the three-dimensional identity form the perpendicular
of $(1,1,1)$ is an alternating plane.

\lead{Generators in arbitrary dimension}
For a general linear group use elementary row operations.
For alternating, Hermitian and odd-characteristic symmetric
forms, fix one ordered hyperbolic pair and list all its possible
images. Decomposition and cancellation give a transporter for
each. Its pointwise stabilizer is the full group of the orthogonal
complement. Recurse on just one fixed complement. Enumerate
isometries directly on an anisotropic remainder of dimension
at most two. These representatives and stabilizer generators
generate the full group by the orbit formula.

For the nonalternating symmetric identity form $B_0$ in
characteristic two, put
$\lambda(x)=\sqrt{B_0(x,x)}=B_0(v,x)$ for $v=(1,\ldots,1)$.
Every isometry fixes $v$. In odd dimension $v^\perp$ is
nondegenerate alternating and every symplectic transformation
there extends. In even dimension
\[
                       A(x,y)=B_0(x,y)+\lambda(x)\lambda(y)
\]
is nondegenerate alternating. In fact $\lambda(v)=0$,
$A(v,x)=\lambda(x)$, so a radical vector has $\lambda=0$ and
then vanishes by nondegeneracy of $B_0$. The full isometry
group of $B_0$ is exactly the stabilizer of $v$ in this
symplectic group, since fixing $v$ preserves $\lambda$.
Use a point stabilizer on the vector set. All these steps
require $p^{O(n)}(1+I)^{O(1)}$ bits of work by
\eqref{eq:algebra}.

\section{Lifting exact isometries, including characteristic two}
\label{sec:formlifting}

The quotient calculation permits an arbitrary lift of each
unit. Such a lift need not preserve an exact pairing. We now
solve the equation in the original algebra. At a square-zero
step first factor out the errors that can be corrected directly.
The apparent quadratic dependence on the remaining choice then
becomes additive. This is what lets us use spaces of dimension
at most $n$ instead of listing an entire $n^2$-dimensional layer.

\begin{theorem}[Exact isometries in an algebra]\label{thm:isometry}
Let $B\subseteq\End_{\FF_p}Z$ be a unital algebra given by
a linear basis, with $\dim Z=n\ge1$, $*$ an involutive
anti-automorphism, and $b=b^*\in B^\times$. One can find
\begin{equation}\label{eq:isometry}
                       \{u\in B^\times:u^*u=b\}
\end{equation}
as empty or a representative and generators of the homogeneous
group, deterministically in $p^{O(n)}(1+I)^{O(1)}$ bit time,
with absolute constants.
\end{theorem}
\begin{proof}
Only for this calculation use the right action $c\cdot u=u^*cu$
on self-adjoint elements. Write a nonempty solution set as
$u_*P$ with $P$ the right stabilizer of $b$, or equivalently
$(u_* P u_*^{-1})u_*$ with left group the right stabilizer
of $1$. With $J,S$ as in \eqref{eq:algebra}, put
\begin{align*}
 P_j&=\{v\in B^\times:v^*bv\equiv b\bmod J^j\},\\
 \calU_j&=\{u\in B^\times:u^*u\equiv b\bmod J^j\}.
\end{align*}
If the solution modulo $J$ is empty, stop. Otherwise
\secref{sec:involutions} gives $\calU_1=u_1P_1$ by lifting the
representative and generators and including $1+J$. Generate
this last group by adding one to lifts of additive bases of
all $J^k/J^{k+1}$, since adjacent multiplication is addition.

\lead{The space of errors}
For $1\le j<n$ work modulo $J^{j+1}$ and put
$I_j=J^j/J^{j+1}$. Thus $I_j^2=JI_j=I_jJ=0$. Define
\[
 \calS_j=\{x\in I_j:x^*=x\},\qquad
 \Tr_*(I_j)=\{y+y^*:y\in I_j\},\qquad D_j=\calS_j/\Tr_*(I_j) .
\]
For $[x]\in D_j$ and $\bar a=a\bmod J$ define
\begin{equation}\label{eq:errormodule}
                              [x]\bar a=[a^*xa].
\end{equation}
This is a unital right $S$-module. Dependence only on $\bar a$
follows from annihilation on both sides by $J$. Changing the lift
of $[x]$ adds a trace $a^*ya+(a^*ya)^*$. The cross term for
$a+a'$ is
$a^*xa'+(a^*xa')^*\in\Tr_*(I_j)$, proving additivity in
$\bar a$. The remaining identities follow by multiplication.
In odd characteristic $D_j=0$. In characteristic two a scalar
in an extension field may act by squaring. The right module
action just defined already accounts for this.

By linear algebra construct an $S$-module filtration
\[
           D_j=D^0\supset D^1\supset\cdots\supset D^l=0,
                \qquad \dim_{\FF_p} D^{i-1}/D^i\le n .
\]
Project to each central idempotent. In a matrix factor
$\Mat_r(K)$ take a $K$-basis of $D_j E_{11}$ for the scalar
action in \eqref{eq:errormodule}. Each basis vector $z$ gives
a right submodule spanned over $K$ by $zE_{1t}$ for $1\le t\le r$.
Multiplication by $E_{t1}$ reads back its coefficients, and
$\sum_t E_{t1}E_{1t}$ is the identity on this component.
Thus these are independent summands spanning the space, of
prime-field dimensions $r[K:\FF_p]\le n$. Delete the summands
in any order. We have not enumerated $D_j$.

\lead{An affine stabilizer is needed}
$P_j$ acts on $D_j$ on the right by
\begin{equation}\label{eq:erroraffine}
              z\cdot v=[v^*bv-b]+z\bar v .
\end{equation}
Indeed the constant for $vv'$ equals the constant for $v'$ plus
the constant for $v$ acted on by $\bar v'$. For
$z_j=[u_j^*u_j-b]$ the error of $u_jv$ in this layer is
$z_j\cdot v$. Find all $v$ taking this to zero, beginning
modulo $D^0$ with no condition. Given $v_i$ with
$z_j\cdot v_i\in D^i$, keep the stabilizer of zero modulo
$D^i$. It preserves $D^i$ affinely and its linear part
preserves $D^{i+1}$. Thus it acts on $D^i/D^{i+1}$.
Transport the current error there to zero and take the full
zero stabilizer. Multiply the representative on the right
of $v_i$. Every solution at the next stage satisfies the
previous conditions, so this gives the entire coset. For
left-action algorithms use $v:z\mapsto z\cdot v^{-1}$ and
invert the resulting representative. At most $n^2$ such
steps of degree at most $p^n$ give emptiness or
\begin{equation}\label{eq:zeroaffine}
 \{v\in P_j:z_j\cdot v=0\}=v_*P_j^0,\qquad
                       P_j^0=\{v\in P_j:0\cdot v=0\}.
\end{equation}
If empty there is no solution at level $j+1$.

\lead{Lifting both the representative and the group}
Put $u'=u_jv_*$. Then $(u')^*u'=b+e$ modulo $J^{j+1}$ with
$e\in\Tr_*(I_j)$. For $y\in I_j$,
\begin{equation}\label{eq:errorfix}
                 (1+y)^*(b+e)(1+y)=b+e+by+(by)^* .
\end{equation}
Since $bI_j=I_j$, a linear equation gives $y$ making this
equal to $b$. Lift $y$ to $\tilde y\in J^j$ and take
$u_{j+1}=u'(1+\tilde y)$.

Apply \eqref{eq:errorfix} also to $v^*bv$ for each generator
$v$ of $P_j^0$, obtaining $v(1+\tilde y_v)\in P_{j+1}$.
Include the kernel
\begin{equation}\label{eq:isometrykernel}
 P_{j+1}\cap(1+J^j)=
       \{1+y':y'\in J^j,\quad by'+(by')^*\in J^{j+1}\}.
\end{equation}
Use an additive basis of allowed $y'$ modulo $J^{j+1}$ lifted
and added to one, together with generators of $1+J^{j+1}$.
These two groups of generators give exactly $P_{j+1}$.
Indeed $P_{j+1}\le P_j^0$ and the corrected generators have
the entire image of $P_j^0$ modulo $J^j$. The remaining kernel
is precisely \eqref{eq:isometrykernel}. No homomorphic choice
of corrections is required.

We now have $\calU_{j+1}=u_{j+1}P_{j+1}$. At $j+1=n$ the
solution is exact, and if $J=0$ the quotient step already suffices.
Keep the actual matrices on $Z$ throughout, using its $p^n$
vectors as a faithful action for each affine preimage computation.
After each step compress back to the matrices, rebuilding
\eqref{eq:erroraffine} as needed. The logarithm of group order
is at most $n^2\log p$, so membership tests can prune the
generators to polynomially many matrices. Linear algebra on
the ideals and the spaces of errors uses polynomially many
matrix coordinates. There are at most $n$ layers, proving the
bit bound.
\end{proof}

\subsection{Transporters of points, spaces and graphs}
\label{sec:lineartransport}

\begin{corollary}\label{cor:lineartransport}
Let $E\le Q\le P_0$ have the large factors above, or assume
$\log[P_0:Q]=O_{\calP}(M)$ directly. Give pairs of named
points, prime-field subspaces or graphs of prime-field linear
maps in sums of directions of one characteristic per condition.
A direction can occur repeatedly with the same action. Also
allow pairs of quadratic refinements on individual symplectic
or orthogonal directions in characteristic two, each with the
same prescribed nondegenerate alternating polar form on that
direction. The simultaneous transporter in $Q$ can be computed
exactly in $2^{O_{\calP}(M)}(1+I)^{O(1)}$ deterministic bit
operations when $M$ bounds the dimension sum including one
scalar per characteristic.
\end{corollary}
\begin{proof}
View a graph as a subspace, allowing its domain to be a
subspace. Check dimensions first. Keep the polar forms but
temporarily omit quadratic refinements in characteristic two.
For each $p$ separately use
\[
                A=\FF_p\times\prod_{i:\,p_i=p}\End_{K_i}(X_i)
\]
over the directions, with $\epsilon$ reading the first coordinate.
Use the identity involution there, transpose and interchange on
dual pairs in dual bases, and the given adjoint on self-paired
directions. This involution $*$ is prime-field linear. The
algebra acts faithfully on the sum of one line and the listed
spaces. Its elements with $T^*T=1$ and $\epsilon(T)=1$ give
the product of the polar-form groups in this characteristic.
Repeated directions are repeated in equations only.

Form two linear spaces in $A$. For $B$ require $a,a^*$ each
to send every target subspace into itself and each target point
$x_t$ to $\epsilon(a)x_t$. For $X$ require $a$ to send source
spaces into target spaces and $a^*$ to send target spaces into
source spaces. For points require
\[
                     ax_s=\epsilon(a)x_t,\qquad
                     a^*x_t=\epsilon(a)x_s .
\]
The space $B$ is a unital $*$-closed algebra and $BX\subseteq X$.
If a genuine transporter $T$ exists, write $a=cT$.
Then $a^*=T^{-1}c^*$ and the forward and reverse equations give
\begin{equation}\label{eq:crossregular}
                                   X=BT .
\end{equation}
Conversely a member $T$ of $X$ satisfying the two unit
conditions is such a transporter, by equality of dimensions
and invertibility.

Put $J=\rad B$. Under \eqref{eq:crossregular} the quotient
$X/JX$ is the left regular module of $B/J$. In each factor
$\Mat_{r_i}(K_i)$ of this new quotient the image of $E_{11}$
must have field dimension $r_i$. Take a basis $b_{it}$ there.
Lift $\sum_{i,t} E_{t1} b_{it}$ to $r_0\in X$. It generates
modulo $JX$ since $E_{1t}$ reads back $b_{it}$ in the indicated
factor. Under \eqref{eq:crossregular} this is $c_0 T$ for
$c_0$ generating the left regular module modulo $J$, hence
invertible. Check all dimensions, invertibility of $r_0$,
$X=B r_0$, and $r_0r_0^*\in B$. Failure is inconsistent with
a genuine transporter. Inverses of invertible matrices in a
finite unital subalgebra belong to it by finite multiplicative
order.

Apply \thmref{thm:isometry} in $B$ to
\[
                              u^*u=(r_0r_0^*)^{-1}.
\]
Exactly the isometries in $X$ have the form $T=u r_0$ with this
equation. For the solution $u_*P$ use
$(u_*P u_*^{-1})u_*r_0$. Impose $\epsilon(T)=1$ by transporting
one point on $\FF_p^\times$ under the scalar action. This gives
the full target stabilizer, since multiplying by any such
stabilizer preserves a match, and the quotient of two matches
is one. Take the products over characteristics.

In characteristic two the difference of two refinements with
the same polar form is the square of a field-linear functional,
as can be verified by taking square roots in a basis. The
number of refinements equals the number of vectors. Impose the
requested matches one by one, including the refinements already
in $P_0$, by point transporters and stabilizers under
$g\cdot F=F\circ g^{-1}$. Move the source by the accumulated
representative each time. In odd characteristic the polar
form has already determined the quadratic form.

Given the resulting $A_t x\subseteq P_0$, find $a\in A_t$
with $axQ=Q$ by the $A_t$-orbit of $xQ$ using $Q$ membership.
If reachable take its target stabilizer and return
$(A_t\cap Q)ax$. This orbit has size at most $[P_0:Q]$.
We use this bound, not a general intersection algorithm.
Each of the successive actions is within the claimed cost
and is compressed back to the natural matrices. The orbit
sizes add over the steps. Repeated direction occurrences
cost only a polynomial in the input length. For an empty
product compare directly.
\end{proof}

\section{A subspace specified by a whole color cell}\label{sec:addition}

In \secref{sec:middlecell} we will reduce a color cell of
intermediate size to a set $A$ with small difference set.
Each possible source cell should contribute at most one candidate
subspace to the list in \thmref{thm:vector}. We therefore
choose the subspace equivariantly, as the common kernel of all
sufficiently biased functionals on a set of approximate periods.
The samples below serve only to estimate its size.

\begin{theorem}[An equivariant choice of subspace]\label{thm:addition}
For fixed prime $p$, let $A$ be a nonempty subset of
$G=\FF_p^d$ given by its indicator, and let $s$ be the least
nonnegative integer with $|A-A|\le p^s |A|$. In deterministic
$p^{O_p(d+1)}$ bit time one can assign a subspace $V(A)$
with
\begin{equation}\label{eq:addsubspace}
 \begin{gathered}
  V(TA+b)=TV(A),\qquad V(A)\subseteq 2A-2A,\\
       \log_p|A|-O_p((1+s)^4)\le\dim V(A)\le\log_p|A|+2s
 \end{gathered}
\end{equation}
for every linear isomorphism $T$ and translation $b$.
\end{theorem}

\subsection{The common kernel of biased directions}

For a nonempty $B\subseteq G$ let $\xi$ be uniform on $B$,
let $u_p$ be uniform on $\FF_p$ and $q_\lambda$ the distribution
of $\lambda(\xi)$. Put
\[
 \Sigma=\{\lambda\in G^*:\|q_\lambda-u_p\|_2^2\ge1/(4p)\},
              \qquad W=\bigcap_{\lambda\in\Sigma}\ker\lambda ,
\]
with the Euclidean norm of a probability vector.

\begin{lemma}\label{lem:biased}
With natural logarithms,
\begin{equation}\label{eq:biased}
                   \ln|W|\ge\ln|B|-O_p\big(\ln(|B+B|/|B|)\big).
\end{equation}
\end{lemma}
\begin{proof}
Write $H(\mu)=-\sum\mu_i\ln\mu_i$ for entropy with zero terms
omitted. We first show that for independent $\FF_p$-variables
$X,Y$ with distributions $\mu,\nu$, there is $c_p>0$ with
\begin{equation}\label{eq:entropy}
 H(X+Y)-\tfrac12 H(X)-\tfrac12 H(Y)
                \ge c_p\|\mu-u_p\|_2^2 H(Y).
\end{equation}
The entropy of the sum is at least either entropy by concavity
applied to the mixture of translates. This suffices when
$H(X)\ge2H(Y)$. Otherwise translate modes to zero and write
$a=\Pr[X\ne0]$, $b=\Pr[Y\ne0]$, $S=H(X)+H(Y)$.

For small $S$ both $a,b$ are small since $H(X)\ge-\ln(1-a)\ge a$
and likewise for $Y$. Given the sum, record first whether both
variables are nonzero. When both are nonzero or the sum is
nonzero there are at most $p$ possibilities for the pair.
In all other cases there is only one. Thus, writing $h$ for
binary entropy with natural logarithms,
\[
 H(X,Y\mid X+Y)\le h(ab)+(a+b)\ln p=o_p(S).
\]
Indeed $S\ge a\ln(1/a)+b\ln(1/b)$ and
$h(ab)\le ab+\max(a,b)S$, with endpoints taken by continuity.
The left side of \eqref{eq:entropy} is
$S/2-H(X,Y\mid X+Y)$, at least $S/4$ for sufficiently small $S$.

In the remaining range $H(Y)>S/3$ has a positive lower bound,
and so does $b$ since $H(Y)\le h(b)+b\ln p$. Write
$\tau_y\mu$ for translation. Convexity of $z\ln z-z^2/2$ on
$[0,1]$ applied coordinatewise gives
\[
 H(X+Y)-H(X)\ge\tfrac14\sum_{y,z}\nu(y)\nu(z)
                              \|\tau_y\mu-\tau_z\mu\|_2^2 .
\]
If $y\ne z$ the translation by $y-z$ generates the prime
field, so averaging its first $p$ powers on $\mu$ gives $u_p$.
The triangle inequality bounds the corresponding distance
below by $\|\mu-u_p\|_2/p$. The weight of unequal pairs is
at least $b$. Together with $H(Y)\le\ln p$ and
$H(X+Y)\ge H(Y)$ this proves \eqref{eq:entropy}. The average
of the two original entropies is useful here. For fixed positive
nonuniform $\mu$ and $\Pr[Y=1]=\delta$, $\Pr[Y=0]=1-\delta$,
the one-sided gain over $H(X)$ is only $O_\mu(\delta)$ whereas
$H(Y)\ge\delta\ln(1/\delta)$.

Choose a maximal independent list $\lambda_1,\ldots,\lambda_k$
from $\Sigma$ and complete it to a basis of $G^*$. Take an
independent copy $\xi'$ of $\xi$ and put
$X_i=\lambda_i(\xi),Y_i=\lambda_i(\xi')$. Let $\mu_i,\nu_i$
be the respective conditional distributions given their own
earlier coordinates. As random distributions they are independent.
Conditioning on both prefixes is stronger than conditioning
just on their sum. Apply the entropy chain rule to the sum
and subtract the average of the two original entropies. Using
\eqref{eq:entropy} conditional on both prefixes gives
\begin{align*}
 H(\xi+\xi')-H(\xi)
  &\ge c_p\sum_i\mathbb E\|\mu_i-u_p\|_2^2\,\mathbb E H(\nu_i)\\
  &\ge (c_p/(4p)) H(Y_1,\ldots,Y_k).
\end{align*}
The second line uses convexity of squared norm and the marginal
biases. The chain rule follows by factoring joint probabilities,
and monotonicity under conditioning by concavity. With these $k$
values fixed, $\xi'$ lies in a coset of $W$, so its remaining
conditional entropy is at most $\ln |W|$. Now
$H(\xi)=H(\xi')=\ln |B|$ and $H(\xi+\xi')\le\ln |B+B|$,
proving \eqref{eq:biased}.
\end{proof}

\subsection{Approximate periods and a correlation}

\begin{proof}[Proof of \thmref{thm:addition}]
Put $K=p^s$, $t=(1+s)\ceil{\log_2 p}$,
$r=8t$, $l=4t+4$ and $k_0=2^{16}rl^2$. Use
\begin{align*}
 F(x)&=\mathbb E_{a\in A}\ind{A-A}(x-a),&
 H_0(v)&=\mathbb E_{x\in A}F(x+v),\\
 \|f\|_{r,A}^r&=|A|^{-1}\sum_{x\in G}|f(x)|^r,&
 B&=\{h:\|F(\cdot+h)-F\|_{r,A}\le1/(16l)\}.
\end{align*}
The sum in the norm ranges over the entire group, so translation
is isometric. The two functions take values in $[0,1]$, $F=1$
on $A$, and
\begin{equation}\label{eq:correlationsum}
 H_0(0)=1,\qquad \sum_v H_0(v)=\sum_x F(x)=|A-A|\le K|A|.
\end{equation}
For any sum $h$ of at most $l$ elements of $B$ the norm of the
change in $F$ is at most $1/16$ by the triangle inequality.
Averaging on $A+v$ gives $|H_0(v+h)-H_0(v)|\le1/16$. In
particular $|B+B|\le2K|A|$ by \eqref{eq:correlationsum}.

\lead{The number of approximate periods}
Independently sample $a_1,\ldots,a_{k_0}$ uniformly in $A$
and let $F_{\mathbf a}$ be the empirical average for $F$.
For fixed $x$ take a second independent sample $a'_i$ and set
$Z_i=\ind{A-A}(x-a_i)-\ind{A-A}(x-a'_i)$. Then
\begin{equation}\label{eq:moment}
 \mathbb E|F_{\mathbf a}(x)-F(x)|^r
     \le k_0^{-r}\mathbb E\Big(\sum_i Z_i\Big)^r
     \le 2F(x)(r/k_0)^{r/2}.
\end{equation}
The first step uses convexity after averaging over the second
sample. In the expansion the $Z_i$ are symmetric and independent,
so all surviving index multiplicities are even. Each term has
expectation at most $2F(x)$ since the variables are bounded
by one and some specified one must be nonzero. Pair the $r$
locations and assign an index to each pair. This covers all
such terms with at most $(rk_0)^{r/2}$ choices. Indices of
different pairs need not be distinct.

Sum \eqref{eq:moment} over $G$ and use \eqref{eq:correlationsum}.
The probability of norm error greater than $1/(32l)$ is at most
$2K(32l)^r(r/k_0)^{r/2}\le2K\,8^{-r}<1/2$. Classify the good
samples by $a_2-a_1,\ldots,a_{k_0}-a_1$. There are at most
$(K|A|)^{k_0-1}$ classes, so one class has at least
$|A|/(2K^{k_0-1})$ samples. Fix one of them. Each other one
is a common translate by a different $h$, and
$F_{\mathbf a+h}(x+h)=F_{\mathbf a}(x)$. The two approximation
errors put all these shifts, including zero, in $B$. Therefore
\[
            |B|\ge |A|/(2K^{k_0-1}).
\]

\lead{The same kernel has both required bounds}
Define $V(A)=W$ by \lemref{lem:biased} for this $B$.
Since $k_0=O_p((1+s)^3)$, that lemma and the two size estimates
give
\[
        \dim W\ge\log_p|B|-O_p(\log_p(|B+B|/|B|))
                        \ge\log_p |A|-O_p((1+s)^4).
\]
For the upper bound, with independent uniform $h_i\in B$, set
$H_*(v)=\mathbb E H_0(v+h_1+\cdots+h_l)$.
Then $|H_*(v)-H_0(v)|\le1/16$.

Use the characters $\chi_\lambda(x)=\exp(2\pi i\lambda(x)/p)$.
They are orthonormal for uniform probability on $G$, since a
nonzero functional has character sum zero, and their number
is $|G|$. If $\lambda\notin\Sigma$, then
\[
             |\mathbb E_{h\in B}\chi_\lambda(h)|
                          \le\sqrt p\,\|q_\lambda-u_p\|_2<1/2 .
\]
The Fourier coefficients for $H_*$ are obtained from those
of $F$ by multiplying by the character average over $A$ and
the $l$th power of that over $B$. For $v\in W$ the terms of
$\Sigma$ cancel in $H_*(v)-H_*(0)$. Put $\alpha=|A|/|G|$.
By Cauchy--Schwarz, Parseval and \eqref{eq:correlationsum},
using the uniform probability norm for both factors,
\[
              |H_*(v)-H_*(0)|
       \le2^{1-l}\|F\|_2\|\alpha^{-1}\ind A\|_2
       \le2^{1-l}\sqrt K<1/8 .
\]
Hence $H_0(v)>1/2$. There are $x,a\in A$ with
$x+v-a\in A-A$, so $W\subseteq2A-2A$. Also $|W|\le2K|A|$
by \eqref{eq:correlationsum}. For $s\ge1$ we have $2K\le p^{2s}$.
When $s=0$ each $A-a$ equals $A-A$, making $A$ a coset of a
subspace and $|2A-2A|=|A|$.

\lead{The rule used by the algorithm}
For $A'=TA+b$ the parameters are unchanged and
$F'(Tx+b)=F(x)$, so $B'=TB$. Functional histograms correspond
by pullback, giving $V(A')=TV(A)$. Set $C_x=|A|F(x)$ and
$n_z=|\{h\in B:\lambda(h)=z\}|$. Enumerate all shifts and
all functionals using the two integer tests respectively
\[
 (16l)^r\sum_{x\in G}|C_{x+h}-C_x|^r\le |A|^{r+1},\qquad
                      4p\sum_{z\in\FF_p} n_z^2\ge5|B|^2 .
\]
Take the common kernel by elimination. Since $0\le s\le d$,
the integers have $O_p((d+1)^2)$ bits. Each enumeration has
$|G|$ terms and the whole computation costs $p^{O_p(d+1)}$.
No samples are selected by the algorithm.
\end{proof}

\section{The span of small cells}\label{sec:vector}

To prove \thmref{thm:vector}, we study the span of all vectors
that a short tuple $b$ determines or confines to a small color
cell. Three questions guide the proof.
\begin{enumerate}
\item Does the span grow fast enough to pay for naming many
of its vectors? If so we can already choose the target.
\item If its growth is slow, can one description of the span
work for \emph{every} short tuple? We recover such a description
from linear maps, using the entire family of tuples at once.
\item If the description is ordinary linear span, how much
variation in color can remain outside it? A cell of intermediate
size determines a subspace by \thmref{thm:addition}. For the
large cells a correlation calculation will finish the proof.
\end{enumerate}
In particular, we will never branch on the choices of a
sequence of tuples found during this proof.

\subsection{Scales and a refinement rule}\label{sec:vectorclosure}

Use the directions $X_i$ and parameters of \secref{sec:fixedmatrix}.
Write $p_i$ for the characteristic of $K_i$. Each direction has
a paired direction realizing its full prime-field dual via
trace. A self-paired direction serves as its own dual.
There are at most $D$ directions and each $f_i\le D$. In
addition to $D,C,w,t_0$ set
\[
 j=\floor{M/(100C)},\quad J=\floor{j/1000},\quad
 t_*=t_0+4DC,\qquad u=\floor{M^{27/128}}.
\]
Here $j$ controls what is small, $J$ what is large and $u$
how quickly an intermediate cell will shrink. For sufficiently
large $M$,
\begin{equation}\label{eq:scalesvector}
\begin{gathered}
 D^2 Cw=o(j),\qquad D^2 C=o(w),\qquad j=o(M/D),\\
 (2DC+1)t_*\le w/8,\qquad DC(t_*+1)\le w/50,\\
 u^4=o(w),\qquad M/u=o(t_0).
\end{gathered}
\end{equation}

Refine the colors of all ordered tuples of up to $w$ vectors,
including the empty tuple. Initially record directions, equalities,
all linear dependencies within each direction, pairing values,
specified form values and the named input colors where applicable.
At each round retain the old colors, colors of subtuples and
reorderings, and counts of one-vector extensions by direction
and old color for lengths below $w$. For such a tuple $b$, call
the classes of $x$ under the old colors of $(b,x)$ the
\emph{cells over $b$}. Set
\begin{equation}\label{eq:closure}
 S_b^i=\Span_{K_i}\!\bigcup_{\substack{A\ \text{cell in }X_i
                        \text{ over }b\\ |A|\le p_i^j}} A,
 \qquad S_b=\bigoplus_i S_b^i,\qquad
 \nu(S_b)=\sum_i \dim_{K_i} S_b^i .
\end{equation}
Use direct sums as additive groups, and $\nu$ only on
directionwise subspaces and their quotients. Record the separate
dimensions at $b$ and membership of $x$ at $(b,x)$.

Further marks will be specified as we need them. They all
read the same old records within a round. We say explicitly
when to leave a mark blank in an intermediate round. A round
ends by compressing the new records together with the old
colors. Use matching names on the two sides, keeping counts
as lists of nonzero counts indexed by color. An absent entry
means zero. Each side reads only its own data. Consequently
by induction the partition induced on the target is the
one obtained by refining it alone. Once stable on that side
it can change only by renaming colors, since the marks are
recomputed equivariantly from the partition and the original
data. Run to joint stability. A true transporter matches all
these records. A discrepancy in the numbers of occurrences
of a joint color proves emptiness. When we have a choice of
witnesses on the target, use a fixed order of its coordinates,
independent of cross-input color names and source counts.

At stability, adding parameters only refines old cells, by the
subtuple and reordering records. Thus $S_b$ increases under
extension, contains all entries of $b$ and is unaffected by
reordering. We first check the following test before any use
of the extra marks.
\begin{equation}\label{eq:slowspan}
             \dim_{K_i}S_b^i\le C|b|
                    \qquad (|b|\le w-10,\ \text{every }i).
\end{equation}
If it fails on the target, fix a witness of dimension $d$ and
choose $d'=\min(d,Cw)>C|b|$ independent vectors from the
generating cells in \eqref{eq:closure}. Use their ordered list
as $O$. For each source tuple with the same stable color as
$b$, try independent lists with corresponding individual cell
names. Every solution is covered, since its inverse transports
the tuple and the list together. The logarithm of the number
of choices is at most
\[
                  A_0(M|b|+jd')\le2 A_0 M d'/C .
\]
Set $h=\min(d',\floor{M/(3D)})$. Then $d'\le4Dh$, as
$d'\le M$, giving the count in \eqref{eq:commonplan}. We
verify all algebra decreases in \secref{sec:vectordrop}.
A violation only on the source proves emptiness. From now
on assume \eqref{eq:slowspan} on both sides.

\subsection{The cost of growing one span}\label{sec:spanincrement}

\begin{lemma}\label{lem:spanprob}
Suppose $|b|+1\le w-10$. If $v\notin S_b^a$ and $x$ is uniform
in any nonempty union of cells over $b$ in a single direction,
then
\begin{equation}\label{eq:spanprob}
              \Pr[v\in S_{b,x}^a]\le p_a^{f_a C(|b|+1)-j}.
\end{equation}
If $x\in S_b^i$ then $S_{b,x}=S_b$.
\end{lemma}

\begin{proof}
Fix one cell for $x$. The number of $x$ witnessing membership
is the same for every member of the cell of $v$ over $b$.
This follows by reading the membership bit on $(b,x,v)$,
reordering and using the extension counts at $(b,v)$. The
cell of $v$ has more than $p_a^j$ members. For each $x$ its
new span in direction $a$ has size at most $p_a^{f_a C(|b|+1)}$.
Double counting proves the bound, and averaging proves it for
unions. The characteristics can differ.

For the second assertion the entire old cell of $x$ lies in
$S_b^i$. For $y\in S_{b,x}^a$ every point of the old cell of
$y$ has some witness from that cell of $x$. Hence the size
of the cell of $y$ is bounded by the product of the two span
size bounds, at most $2^{O_{\calP}(D^2 Cw)}<p_a^j$. Thus
$y\in S_b^a$. The opposite inclusion follows from monotonicity.
\end{proof}

In particular $S_\varnothing=0$. Within these length bounds we
can exchange a list for another giving the same directionwise
linear spans by adjoining the new entries and deleting the old
ones, whenever the intermediate lengths fit. Set
\[
              D_{b,x}=S_{b,x}/S_b,\qquad
              D_{b,x}^a=S_{b,x}^a/S_b^a.
\]

\begin{lemma}\label{lem:spanconstant}
For $s=|b|\le w/8$ we have $\nu(D_{b,x})\le2DC$.
\end{lemma}

\begin{proof}
Choose $s+1$ vectors in the cell of $x$ successively so that
the individual increments over $b$ form a direct sum. For the
next vector avoid every intersection outside $S_b$ with the
span over $b$ and all previously selected vectors. By
\eqref{eq:spanprob} summed over the vectors in its individual
directions the probability of failure is at most
$2^{-j+O_{\calP}(D^2 Cw)}<1$. The separate increments have
equal dimensions by the records. The combined span has
$\nu$ at most $DC(2s+1)$ by \eqref{eq:slowspan}. Divide by
$s+1$.
\end{proof}

\subsection{Local maps with a common representative}\label{sec:median}

Fix input and output directions $i,a$ with $p_i=p_a=p$.
We take ranks, codimensions of domains and distances between
graphs over $\FF_p$. All maps in this subsection are
$\FF_p$-linear. We will recover the small space of maps
\[
 \calE_{ia}=\{F:X_i\to X_a : Fx\in S_x^a\ \text{for every }x\}
\]
from the following much larger set:
\begin{equation}\label{eq:localmaps}
 \begin{split}
 \calL_{ia}=\{T:X_i\to X_a :\ &\text{there are }b,\ U\le X_i,\ 
          |b|\le t_*,\ \codim U\le w,\\
        & Tx\in S_{b,x}^a\ \text{for every }x\in U\}.
 \end{split}
\end{equation}
Parameters in $b$ can have any characteristic. The set allows
\emph{all} extensions from $U$, including arbitrary values on
complementary basis vectors. For different characteristics
define just $\calE_{ia}=0$.

\begin{lemma}[Lifting a local map]\label{lem:liftlocal}
The space $\calE_{ia}$ has at most $p^{2D^2 C}$ elements.
For any $b,U$ of the indicated lengths and codimension, a
linear map $f:U\to X_a/S_b^a$ with $f(x)\in D_{b,x}^a$
for all $x\in U$ is induced by exactly one $F\in\calE_{ia}$.
The refinement records mark the union of the graphs of these
global maps for each $i,a$.
\end{lemma}

\begin{proof}
\lead{A gap in the ranks}
Take $k\le2DC+1$ witnesses in \eqref{eq:localmaps}. Concatenate
their tuples into $B$ and intersect their domains to get $W$.
For every $K_a$-linear combination $T$ of their maps,
$Tx\in S_{B,x}^a$ for $x\in W$. We claim
\begin{equation}\label{eq:rankgap}
 \rk T\le j/2\ \Longrightarrow\
          T(W)\le S_B^a,\qquad \rk T\le kw+f_a C|B|.
\end{equation}
Otherwise take $v\in T(W)\setminus S_B^a$. For uniform $x$ in
the \emph{whole} $X_i$ the probability of $x\in W,\ Tx=v$ is
at least $p^{-kw-j/2}$, exceeding \eqref{eq:spanprob} by
\eqref{eq:scalesvector}. The rank bound follows by adding
the codimension of $W$. We need no cell condition on $W$.
Thus rank distance at most $j/2$ between two listed maps
implies distance at most $2w+2DCt_*<3w$. By the triangle
inequality this defines an equivalence relation on $\calL_{ia}$.

Greedily select an element at rank distance greater than $j/2$
from every element of the $K_a$-span of those already selected.
If we select $k=2DC+1$ elements, every nonzero coefficient
vector yields a map of rank greater than $j/2$ by its last
nonzero position. Even on $W$ modulo $S_B^a$ the rank exceeds
$j/2-kw-f_a C|B|>f_a k$. Thus on uniform $x\in W$ each such
combination vanishes in the quotient with probability less
than $p^{-f_a k}$. Some $x$ makes the $k$ images independent,
contradicting \lemref{lem:spanconstant}. A maximal list has
at most $2DC$ elements. Each map is within $j/2$ of some
span element and hence by \eqref{eq:rankgap} within
$(2DC+1)w+DCw/8=o(j)$. Two maps assigned to the same span
element are equivalent. This bounds the number of classes by
$p^{2D^2 C}$ even though the span element might itself have
no single witness.

\lead{A subspace median}
For a class $\calB$ write $[T]$ for the graph of $T$. Among
subspaces minimizing the objective below take the greatest
one under inclusion, denoted $P_{\calB}$:
\[
           \sum_{T\in\calB}d(P,[T]),\qquad
           d(P,R)=\dim P+\dim R-2\dim(P\cap R).
\]
For fixed $R$, $\dim(P\cap R)$ is supermodular, since
$(P_1\cap R)+(P_2\cap R)\le(P_1+P_2)\cap R$. Thus minimizers
are closed under sums and intersections and a unique greatest
one exists. The metric satisfies the triangle inequality by
intersecting $P\cap R$ and $R\cap S$ in $R$. Graph distance
is twice rank distance, so the diameter is at most $6w$.
The optimum average distance is at most $6w$ by testing any
member. Hence $P_{\calB}$ is within $12w$ of \emph{every}
member. This is an equivariant choice without a splitting
assumption on the representation.

\lead{Forcing the median to be a graph}
The intersection $P_{\calB}\cap[T]$ projects injectively on
the first coordinate and has codimension at most $12w$ in
each of the two spaces. Consequently the vertical kernel of
$P_{\calB}$ has dimension at most $12w$, and its projected
domain has codimension at most $12w$. For the fixed ordered
pair of directions record three membership bits:
\begin{enumerate}
\item in $X_a$, the union of the vertical kernels,
\item in the paired direction of $X_i$, the union of the
annihilators of the domains,
\item on $X_i\times X_a$, the union of the medians which are
already graphs of everywhere defined linear maps.
\end{enumerate}
Each unary union has size at most $p^{2D^2 C+12w}<p^j$.
At stability both lie in $S_\varnothing=0$. Thus all medians
are full graphs. Here it was important to have the full
prime-field dual available. Each forward fiber of the binary
union has size at most $p^{2D^2 C}$. It follows that every
median map $F$ belongs to $\calE_{ia}$, and its distance puts
it in its original class. Conversely $\calE_{ia}\subseteq
\calL_{ia}$. Two equivalent elements of $\calE_{ia}$ coincide
by \eqref{eq:rankgap} with empty tuples and full domains.
This proves the size and graph statements.

To lift $f$, choose any linear lift to $X_a$ and extend to
$X_i$. Its witness is $b,U$. Apply \eqref{eq:rankgap} to
its difference from the global map in its class, using the
empty witness for the latter. They agree modulo $S_b^a$ on
$U$. Two global lifts would have rank distance at most
$w+f_a C|b|<j/2$, proving uniqueness.

\lead{Implementing the marks}
Leave these marks blank while \eqref{eq:slowspan} fails.
Otherwise list $b$ and common kernels $U$ of up to $w$
functionals. For each $U$ use one basis and extend it.
Each vector of the basis of $U$ has at most $p^{DC(t_*+1)}$
possible images. Allow arbitrary values on the complement,
test the condition on every $x\in U$ and deduplicate full
matrices. This gives the same set regardless of the bases.
In intermediate rounds leave the marks blank if the equivalence,
class count or diameter checks fail. These checks succeed at
stability by the preceding rank argument, which used only
spans and counts.

For each class start from any graph in it. Enumerate subspaces
of the graph of codimension at most $12w$ by functionals,
then adjoin up to $12w$ ambient vectors. This covers every
minimizer by the distance bound. Compute the objective and
take the greatest minimizer. All these operations take
$2^{O_{\calP}(Mw)}(1+I)^{O(1)}$ bit time, using
\eqref{eq:scalesvector} in listing the maps.
\end{proof}

\subsection{From maximal growth to every short tuple}\label{sec:largestgrowth}

To recover the entire span from the global maps in
\lemref{lem:liftlocal}, we first show that any nonzero such map
is invertible unless its kernel or image gives a target subspace.

\lead{Kernels and images}
For each $i,a$ in the same characteristic find $\calE_{ia}$ by
linear equations. Over its nonzero members mark the two unions
\[
  \bigcup_{\dim\ker F\le w}\ker F,\qquad
  \bigcup_{\dim(\im F)^\perp\le w}(\im F)^\perp .
\]
Use the paired direction for the second union and prime-field
dimensions for both. Leave these marks blank if the space of
maps has dimension greater than $2D^2 C$. At stability
\lemref{lem:liftlocal} ensures the marks are made. The unions
have size at most $p^{w+2D^2 C}<p^j$, so contain at most the
zero vector. Also $\rk F>j/2$ for $F\ne0$ by \eqref{eq:rankgap}.

Suppose a kernel or image has dimension and codimension both
at least $w$. Fix one such target map and the corresponding
subspace $O$, and set $h=w$. Try the corresponding subspaces
of all source maps of the same rank. Indeed every solution
$g$ has $g_a^{-1}Fg_i$ on the source list by the definition
using $S_x^a$, where $g_i,g_a$ are its two actions. Its kernel,
image and graph are the preimages of the corresponding objects.

If this case does not arise, all nonzero global maps are
isomorphisms. A positive kernel dimension or image codimension
at most $w$ was excluded by the unary marks, and a larger
one would have given the preceding case. These structural
tests can be checked on both sides, with incompatible results
certifying emptiness. For nonzero $y$ the reverse fiber at
$y$ of the binary mark in \lemref{lem:liftlocal} has size at
most $p^{2D^2 C}$. Thus $F^{-1}y\in S_y^i$ for every nonzero
$F$, and this holds also at zero. Global maps are closed
under inversion when defined and under composition by
\lemref{lem:spanprob}. Each $\calE_{ii}$ is a finite division
ring containing $K_i$, hence a field by the argument of
\secref{sec:algebra}. A nonzero map between two directions
identifies these fields by conjugation.

\lead{A plateau in maximal growth}
For fixed input direction $i$ put
\[
        m_i(t)=\max_{|b|\le t,\ x\in X_i}\nu(D_{b,x}).
\]
For $t\le t_*$ this nondecreasing integer lies between one
and $2DC$, by $S_\varnothing=0$ and \lemref{lem:spanconstant}.
Thus $m_i(t)=m_i(t+1)=r$ for some $t_0\le t<t_*$.
Fix $b$ of length at most $t$ attaining the maximum and put
\[
       S=S_b,\qquad D_x=D_{b,x},\qquad
       A=\{x\in X_i:\nu(D_x)=r\}.
\]
This nonempty union of cells is disjoint from $S^i$,
has size greater than $p_i^j$ and is closed under translation
by $S^i$ and multiplication by nonzero $K_i$-scalars.
For $x,y\in A$ with $D_x\cap D_y=0$ we have
\begin{equation}\label{eq:sumspan}
 S_{b,x,y}/S=D_x\oplus D_y,\qquad x+y\in A,\qquad
                         D_{x+y}\le D_x\oplus D_y .
\end{equation}
Indeed the two successive increments have total dimension at
most $2r$, already attained by the direct sum. Replacing $x,y$
by $x+y,x$ preserves the span, so both increments in this order
must also attain $r$. Both added points are in $X_i$ even if
the increments have several directions.

Let $\delta_0=2^{-j/2}$. For each fixed $x\in A$ a uniform
$y\in A$ violates the disjointness condition with probability
at most $\delta_0$ by \eqref{eq:spanprob} summed over the
vectors in each direction of $S_{b,x}$ outside $S$. For three
independent points of $A$ the direct sum fails with probability
at most $2\delta_0$, using the combined span of the first two
for the final choice. Thus $|A\cap(A+x)|\ge(1-\delta_0)|A|$
for every $x\in A$. By the triangle inequality for symmetric
difference, every $v\in U=A-A$ has overlap at least
$(1-2\delta_0)|A|$, and the sum of any two such shifts still
has positive overlap. Consequently $U$ is an additive subgroup,
stable under $K_i$-scalars, containing $A$ and $S^i$. Summing
the overlaps gives
\begin{equation}\label{eq:denseplateau}
              |A|\ge(1-2\delta_0)|U|,\qquad
              \dim_{\FF_{p_i}}U>j .
\end{equation}

If the prime-field codimension of $U$ exceeds $w$, take
$O=U,\ h=w$. Enumerate source tuples with the stable color
of $b$ and use the same $i,r$ to form their sets of points
with increment $r$. Keep difference sets which are subspaces
of the required dimension. A solution transports the entire
construction, whether or not the algorithm would have chosen
that maximizing tuple on the source. We can now assume
$\codim U\le w$.

\begin{lemma}[One point of full evaluation]\label{lem:evaluate}
There exists $z\in A$ for which, simultaneously in every
direction $a$,
\begin{equation}\label{eq:fullpoint}
                   D_z^a=\{Fz+S^a:F\in\calE_{ia}\}.
\end{equation}
\end{lemma}

\begin{proof}
Take $z,x,y$ independently and uniformly in $U$. Ask that
\[
                   z,\ x,\ y,\ z+x,\ z+y,\ x+y,\ z+x+y
\]
all belong to $A$, that their increments be pairwise disjoint,
and that $D_z,D_x,D_y$ be a direct sum. Every two of these
linear forms are independent, including in characteristic two.
The pair and triple bounds just proved and \eqref{eq:denseplateau}
give probability of success at least $1-O(\delta_0)$ by a
union bound. Fix $z\in A$ giving conditional probability at
least $1-\eta$ with $\eta=1/1000$. This choice precedes both
$a$ and the desired value in $D_z^a$.

Fix $u_0\in D_z^a$. For a good triple $z,x,z+x$ in $A$ with
pairwise disjoint increments, define $g(x)$ by
\begin{equation}\label{eq:addgraph}
               g(x)\in D_x^a,\qquad u_0+g(x)\in D_{z+x}^a .
\end{equation}
Set $g(x)=0$ elsewhere. By \eqref{eq:sumspan} the two projections
of $D_{z+x}$ into $D_z,D_x$ are injective in each direction.
Equality of their total dimensions $\nu$ implies that they
are isomorphisms in each direction. Hence \eqref{eq:addgraph}
has exactly one solution. On a successful seven-point test,
$u_0+g(x+y)$ belongs to all three spaces
\[
              D_{z+x}+D_y,\qquad D_{z+y}+D_x,\qquad
              D_z+D_{x+y}.
\]
In $D_z\oplus D_x\oplus D_y$ its $D_z$ component is $u_0$.
The first two spaces therefore force its $D_x,D_y$ components
to be $g(x),g(y)$ respectively. This proves
$g(x+y)=g(x)+g(y)$ with probability at least $1-\eta$.

For each $v\in U$ let $f(v)$ be the strict majority value of
$g(x+v)-g(x)$ for uniform $x\in U$. To see that it exists,
compare the additivity tests at $(x+v,y)$ and $(x,y+v)$.
The differences at independent $x,y$ agree with probability
at least $1-2\eta$. The most likely value has probability at
least this collision probability. Compare the two steps
$v,v'$ with the single step $v+v'$. All three differences
simultaneously attain their majority values with positive
probability, so $f$ is additive. Moreover $f(v)\ne g(v)$
for at most a fraction $\eta/(1-2\eta)<2\eta$ of $v$, since
at such a $v$ the test with uniform $x$ fails with probability
at least $1-2\eta$.

For \emph{every} fixed $v$ at least a fraction $1-4\eta$
of $x\in U$ now give
\[
      f(v)=g(x+v)-g(x)\in S_{b,v,x}^a/S^a .
\]
Here $x+v$ already lies in the enlarged span. If a representative
of $f(v)$ lay outside $S_{b,v}^a$, it would still have a fraction
at least $1-4\eta/(1-2\delta_0)$ of witnesses on $A$. This
contradicts \eqref{eq:spanprob}, since $A$ is a union of cells
over $b,v$. Thus $f(v)\in D_v^a$ everywhere. Choose a good
$x$ for $z$ with $f(x)=g(x)$. By additivity and
\eqref{eq:addgraph}, $f(z)-u_0\in D_z^a\cap D_{z+x}^a=0$.

When the characteristics differ, $p_i f(v)=0$ gives $u_0=0$.
In equal characteristic $f$ is prime-field linear, so
\lemref{lem:liftlocal} applies. The reverse inclusion follows
from monotonicity of the spans. All random choices in the
argument are for existence only.
\end{proof}

\lead{Using this one point everywhere}
Each $\calE_{ia}$ is linear over the output field $K_a$.
For any $|b'|\le t_*$ and $x\notin S_{b'}^i$, evaluation
modulo $S_{b'}^a$ maps $\calE_{ia}$ injectively into
$D_{b',x}^a$. Indeed if $Fx\in S_{b'}^a$ with $F\ne0$,
apply its inverse and \lemref{lem:spanprob} to put
$x\in S_{b'}^i$. Evaluating at $b,z$ in \eqref{eq:fullpoint}
therefore gives
\[
                         \sum_a\dim_{K_a}\calE_{ia}=r .
\]
For $|b'|\le t_0$ the total increment is at most $m_i(t)=r$.
All the injections are then surjective. Inside $S_{b'}^i$
both the increment and the evaluations in the quotient are
zero. Apply the argument to each input direction. Induction
from the empty tuple gives
\begin{equation}\label{eq:span-global}
                 S_b^a=\sum_{x\in b}\calE_{i(x),a}x
                         \qquad(|b|\le t_0),
\end{equation}
where $i(x)$ denotes the named direction of the entry.
This dimension comparison is what rules out growth in another
characteristic at \emph{arbitrary} short tuples.

If there is a nonzero $F$ between different directions, or an
$F\in\calE_{ii}\setminus K_i$, choose its graph as $O$ with
$h=w$. List the graphs of source maps of the same rank as
before. For the second case use two copies of the very same
action. We check the resulting algebra restriction in
\secref{sec:vectordrop}. Both the map-list choices and the
tuple choices for $U$ satisfy the count because
\[
                  A_0(2D^2 C+Mt_*)\le12 A_0 DMw/C .
\]
Only one target is used. If no case has applied we have proved
\begin{equation}\label{eq:ordinaryspan}
 S_b^a=\Span_{K_a}\{x\in b:i(x)=a\}\qquad(|b|\le t_0).
\end{equation}

\subsection{A cell between the two size thresholds}\label{sec:middlecell}

Fix $i$, write $p=p_i,\ K=K_i,\ N=p^{M_i}$ in this and the
next two subsections. We call a cell outside $S_b^i$ an
outside cell. Each is either entirely outside or entirely
inside by the membership bit. Suppose an outside cell $A$
over some $|b|\le t_0/2$ has size less than $Np^{-J}$.
It still has more than $p^j$ points.

Call a difference $v=x-y$ useful if some such representation
has $x,y\in A$ independent over $K$ modulo $S_b^i$.
If a useful $v$ has
\[
                        |A\cap(A+v)|<p^{-u}|A|,
\]
adjoin $v$ to the tuple and replace $A$ by the new cell of
$x$. The point $x$ remains outside by \eqref{eq:ordinaryspan}.
The new cell determines the old cell of $x-v$ through the
linear relation and one-point extension counts. Hence the new
cell lies in the intersection. There can be at most $M/u=o(t_0)$
successive shrinkages, so \eqref{eq:ordinaryspan} continues
to apply.

At termination the set $B$ of useful differences has size
at most $p^u|A|$ by counting representations. Fix one
representation $x-y$ for each difference in $A-A$. At least
$|A|/2$ points $z\in A$ make both $x-z$ and $y-z$ useful,
since at most $p^{D(t_0+1)}$ points are dependent modulo the
span with any one outside point. The pairs $(x-z,y-z)\in B^2$
are distinct for different $z$, and recover the original
difference. Consequently
\begin{equation}\label{eq:endcell}
                p^j<|A|<Np^{-J},\qquad |A-A|\le2p^{2u}|A|.
\end{equation}
Apply \thmref{thm:addition}. Its least exponent $s$ satisfies
$s\le 2u+1$ and $u^4=o(j)$. By \eqref{eq:addsubspace} both
the dimension and codimension of $V(A)$ are at least $J/2$.

Fix the terminal cell $A$ and its final tuple on the target,
and set $O=V(A)$ and $h=\floor{J/2}$. For each source tuple
of the same stable color, the extension counts give a cell
$A'$ with the required name. List $V(A')$ if its dimension
agrees with that of $O$. For any solution $g$, applying $g^{-1}$
to the final tuple gives a source tuple with $A'=g^{-1}A$,
so $V(A')=g^{-1}O$ by \thmref{thm:addition}.
There is no need to reproduce the shrinkages or prove
\eqref{eq:endcell} on every candidate. The logarithm of the
count is at most $A_0 Mt_0=o(A_0 DMh/C)$.

We may consequently assume, in the absence of a target choice,
\begin{equation}\label{eq:largecells}
             |A|\ge Np^{-J}\qquad
        (|b|\le t_0/2,\ A\text{ any outside cell over }b).
\end{equation}

\subsection{A possible quadratic refinement}\label{sec:quadraticmark}

For $|b|\le t_0/5$ and each cell $A$ over $b$ include two
additional kinds of marks. We specify them in terms of the
old cells in every round, regardless of whether they yet
satisfy \eqref{eq:largecells}.

\lead{Linear characters}
Represent each prime-field functional $\ell$ on $X_i$ by
the vector $\ell^\sharp$ in its paired direction. Put
$n_z=|\{x\in A:\ell(x)=z\}|$. On $(b,\ell^\sharp)$
mark, separately for the old name of $A$, the test
\begin{equation}\label{eq:linearphase}
                    p\sum_z n_z^2-|A|^2\ge p^{-200J}N^2 .
\end{equation}
With $\zeta=\exp(2\pi i/p)$, summing
$|\sum n_z\zeta^{cz}|^2$ over $c\ne0$ gives exactly the
left side. After division by $N^2$ this sums the squared
moduli of the normalized Fourier coefficients of $\ind A$
at $c\ell$, counting with multiplicity also when $\ell=0$.
In particular the mark includes every coefficient of modulus
at least $p^{-100J}$. Parseval bounds the number of marked
positions by $(p-1)p^{200J}<p^j$. Thus at stability they
all lie in the span in the paired direction.

\lead{Quadratic phases}
In a symplectic direction in characteristic two without a
specified quadratic refinement, write $B$ for its alternating
form and $\psi(c)=(-1)^{\Tr_{K/\FF_2}c}$. For each $b,A$
and $0\ne\lambda\in K$ consider those $K$-valued quadratic
forms $Q$ with polar form $B$ for which
\begin{equation}\label{eq:quadraticphase}
          \left|\mathbb E_{x\in X_i}\ind A(x)\psi(\lambda Q(x))\right|
                                                  \ge 2^{-100J}.
\end{equation}
They are points in an affine space. For two refinements
$Q,Q'$ the function $\sqrt{Q-Q'}$ is linear, since their
polar forms agree and squaring is a field automorphism.
Thus there is a unique $v\in X_i$ with
$Q(x)-Q'(x)=B(v,x)^2$ for all $x$. For any origin $Q_0$
the coordinates $Q_0+B(v,-)^2$ satisfy
$g(Q_0+B(v,-)^2)=gQ_0+B(gv,-)^2$ under symplectic
transport. Thus differences transform linearly even
when the chosen origin moves. For fixed $\lambda$
the identity
$\Tr(\lambda L(x)^2)=\Tr(\sqrt\lambda L(x))$ shows that varying
the refinement runs through all linear characters multiplying
any one such phase. Parseval gives at most $2^{200J}$ qualifying
refinements per test.

Mark existence at $b$. Moreover for \emph{any two}
tests over $b,b'$ in the same direction, including a test
paired with itself, mark $(b,b',v)$ by whether $v$ belongs
to the set of vector differences of their qualifying
refinements. Use the ordered split of the prefix, the two
old cell names and the two multipliers. Parameters and
multipliers can differ. There are at most $2^{400J}<2^j$
differences per pair, so at stability they lie in the span
over the concatenation.

\begin{lemma}\label{lem:quadraticpoint}
If any test \eqref{eq:quadraticphase} succeeds, its named
direction admits a necessary correspondence of individual
quadratic refinements, or the comparison is empty.
\end{lemma}

\begin{proof}
By \eqref{eq:ordinaryspan}, at any tuple with a successful test
all qualifying refinements there lie in one uniquely determined
affine coset with direction $S_b^i$. The cosets at two such
tuples meet, since their differences lie in the sum of the
two directions.

We can realize a successful tuple's stable color with its
direction disjoint from any prescribed space of dimension
at most $5t_0$. Choose the entries consecutively by extension
counts. An entry in the span of the preceding entries in this
direction is prescribed by its linear relation. An independent
one has at least $2^{M_i-J}$ choices by \eqref{eq:largecells},
and can avoid the sum of the current span and the prescribed
space, of size at most $2^{O(Dt_0)}$. At other directions use
any valid extension. Every prefix with the required color
admits the next color by stability.

Take three such tuples whose directions form a direct sum.
The three pairwise intersection points coincide, since their
successive differences are in the three directions and sum
to zero. For any fourth coset take two auxiliary realizations
with directions independent of each other and of the sum of
the first four. Apply the three-coset argument to the first
two cosets and each auxiliary coset. Then apply it to the
two auxiliaries and the fourth. This proves that all cosets
have one common point, unique since the first two directions
are disjoint. It covers zero directions as well.

Check the necessary records and span and size properties on
the source, rejecting any contradiction with a solution.
In this one named direction compute the intersection on each
side by linear equations. Any solution transports these unique
points. The common point need not itself pass the phase test.
A failed consistency check in this case cannot justify
continuing as if all phase tests had failed.
\end{proof}

\subsection{Squaring a relative density}\label{sec:densitysquare}

It remains to analyze the case where \emph{no} test
\eqref{eq:quadraticphase} succeeds. We show that the colors
then carry only the given geometry, a contradiction.

For a new point in $X_i$ let $\calG$ be the set realizing
specified pairings with the tuple $b$ and the specified
quadratic value or Hermitian norm when present. For a general
linear factor use only pairings with the dual direction.
Include the points inside $S_b^i$ in $\calG$ for now. Suppose
that for $|b|\le t_0/10$ two outside cells lie in one $\calG$.
Let $A$ be the smaller one. In successive steps allow $A$ to
be any nonempty union of outside cells in $\calG$. Write
\[
         \delta=|A|/|\calG|,\qquad F=\ind A-\delta\ind{\calG},
                   \qquad p^{-J}\le\delta\le1/2 .
\]

A character in the paired span is constant on $\calG$, so
the corresponding Fourier coefficient of $F$ is zero.
Every other coefficient has modulus at most $p^{-90J}$ by
\eqref{eq:linearphase}. Indeed there are at most $p^J$
outside cells by \eqref{eq:largecells}, and the total mass
inside the span is at most $p^{Dt_0-M_i}$. On an unrefined
symplectic direction in characteristic two the same bound
holds for \emph{all} coefficients of $F$ multiplied by any
phase $\psi(\lambda Q)$ with $\lambda\ne0$, by failure of
\eqref{eq:quadraticphase} and the character correspondence.

For a shift $a$ require $x,x+a\in\calG$ and, if self-paired,
also $B(a,x)=v$. Call the resulting set $\calG_{a,v}$. When
nonempty it is exactly a geometry class over $b,a$, since
the pairings and form value of $x+a$ are determined by these
readings. For a general linear direction omit $v$. Our aim
is to compare the fraction of the whole space given by the
same conditions on $A$ with $\delta^2|\calG_{a,v}|/N$.

Expand the difference using
\[
 \ind A(x)\ind A(x+a)-\delta^2\ind{\calG}(x)\ind{\calG}(x+a)
      = F(x)\ind A(x+a)+\delta\ind{\calG}(x)F(x+a).
\]
Character expansion of the additional pairing condition
leads to sums of the following form, with $L_1,L_2$ the two
functions in either product and trace to $\FF_p$:
\begin{equation}\label{eq:twisted}
 T_\lambda(a)=\mathbb E_x L_1(x)L_2(x+a)\zeta^{C_\lambda(a,x)},
 \qquad C_\lambda(a,x)=\Tr(\lambda B(a,x)).
\end{equation}
Use only $C_\lambda=0$ in the general linear case.

\begin{lemma}[The correlation estimate]\label{lem:twisted}
At each step with $|b|\le t_0/5$ the root mean square of
$T_\lambda(a)$ over shifts is at most $p^{-80J}$.
\end{lemma}

\begin{proof}
Write $C'=C_\lambda$. If $C'$ is the polar form of a
prime-field valued quadratic function $q$, put
$\phi(x)=\zeta^{q(x)}$. The twist is
$\phi(x+a)/(\phi(x)\phi(a))$. After multiplying by $\phi(a)$
we have an ordinary correlation. Its Fourier coefficients
are products of those of $\phi^{-1}L_1$ and $\phi L_2$ at
opposite frequencies. Parseval bounds the root mean square
by the largest Fourier modulus of $\phi^{\pm1}F$, since
the other factor has norm at most one.

For zero twist take $q=0$. For a specified quadratic form
take $q=\Tr(\lambda Q)$. In the Hermitian case when $\lambda$
is in the fixed field $K_0$ take
$q(x)=\Tr_{K_0/\FF_p}(\lambda B(x,x))$. These phases are
constant on $\calG$. In the unrefined symplectic case in
characteristic two use the bound from the failed quadratic
tests. This handles the symmetric twists that occur here.

In each remaining case $C'-(C')^{\mathsf T}$ is nondegenerate.
In odd characteristic with an alternating form this follows
from $2\lambda\ne0$, and in the Hermitian case from
$\lambda-\bar\lambda\ne0$, using the nondegenerate trace
pairing in both. Consider the complex matrix
\[
                  R_{a,x}=N^{-1}L_2(x+a)\zeta^{C'(a,x)} .
\]
It has Hilbert--Schmidt norm at most one. Substitution shows
that it intertwines the two unitary translations
\[
  (U_t f)(x)=\zeta^{-C'(t,x)}f(x+t),\qquad
  (V_t g)(a)=\zeta^{-C'(a-t,t)}g(a-t).
\]
Indeed $RU_t=V_tR$ by replacing $x$ with $x-t$ in the sum.
Therefore $R^*R$ commutes with every $U_t$. On its top
eigenspace $W$ the $N$ restrictions of $U_s$ are invertible
and transform under conjugation according to
\[
        U_t U_s U_t^{-1}
                 =\zeta^{C'(t,s)-C'(s,t)}U_s .
\]
These characters are distinct by nondegeneracy. Orthogonality
of characters gives $N$ linearly independent operators on $W$.
Thus $\dim W\ge\sqrt N$, and $\|R\|\le N^{-1/4}$ since
$\tr(R^*R)\le1$. The operator norm is unchanged if input
and output both use uniform probability. Applying $R$ to
$L_1$ proves the estimate since $M_i/4>80J$.
\end{proof}

\lead{Choosing the next cell union}
The mean over $a$ of $|\calG\cap(\calG-a)|/N$ is
$(|\calG|/N)^2\ge p^{-2J}$. At least a fraction $p^{-2J}/2$
of shifts have intersection fraction at least $p^{-2J}/2$.
Discard shifts in the span and any shift with
$|T_\lambda(a)|>p^{-10J}$ for either term and any multiplier.
By \lemref{lem:twisted} the discarded fraction is at most
\[
                 2p^{D-140J}+p^{Dt_0-M_i}=o(p^{-2J}).
\]
For a remaining shift choose a largest slice, so
$|\calG_{a,v}|/N\ge p^{-2J-D}/2$. The character expansion
is an average over the multipliers. After deleting the new
span from the intersection for $A$, the absolute error as a
fraction of the whole space is at most
\[
              2p^{-10J}+p^{Dt_0-M_i}
                          <0.1\delta^2 p^{-2J-D}/2 .
\]
The remaining set $A'$ is a union of new outside cells, since
the old cell of $x+a$ is determined by the linear relation
and extension counts. Relative to the entire new geometry
class its density satisfies
\[
                         0.9\delta^2\le\delta'\le1.1\delta^2 .
\]
In particular $A'$ is nonempty and $1.1\delta$ is replaced
by at most its square. The initial value is at most $0.55$.
After $O_{\calP}(\log M)$ steps this violates
\eqref{eq:largecells}, still within length $t_0/5$. The
unions are used only in the proof. We never list all unions
of cells.

We have proved uniqueness of the outside extension color for
each geometry class at an original short tuple. A point inside
the span is determined by linear relations. Two equally colored
prefixes have equal counts for their extension colors, each of
which records the geometry and the linear relations. Induction
on length therefore gives equal color for tuples of the same
geometry and linear relations up to the input arity. This
would make the target invariant under $E$, contrary to the
hypothesis of \thmref{thm:vector}.

\subsection{What one target costs}\label{sec:vectordrop}

\begin{proof}[Conclusion of the proof of \thmref{thm:vector}]
We have bounded the number of candidate preimages in each
case of \eqref{eq:commonplan}. To prove the corresponding
decrease in $\Phi$, consider the unital subalgebra defined
by the target object alone. It is closed under $\#$.
For a list, the action on each entry is prescribed through
$\epsilon_p$, which is multiplicative and fixed by $\#$.
For subspaces and graphs the two containment conditions are
closed under multiplication, reversing the order for $\#$.

Consider the following three properties in the affected
characteristic after restriction.
\begin{enumerate}
\item Each old direction $X_i$ still has a simple layer of
prime-field dimension greater than $M_i-h$.
\item Each such large layer has endomorphism field of the
old size.
\item Large layers from distinct directions are nonisomorphic.
\end{enumerate}
Any large layer in (i) is unique, with multiplicity one.
A subspace chosen above has dimension and codimension both
at least $h$, so the subspace and its quotient disprove
(i) in that direction. A chosen list has at least $h$
prime-field independent entries. Their span has only scalar
one-dimensional layers, and the quotient has dimension at
most $M_i-h$. Again (i) fails.

For a graph, its preservation gives the equation
$a_{\rm out}F=Fa_{\rm in}$ on every algebra element.
Between different directions $F$ is invertible, so (i)
would imply failure of (iii). Within a direction the field
$K_i[F]$ is strictly larger than $K_i$ and commutes with the
restricted algebra. Apply the multiplicity argument in
\lemref{lem:dimensions} with this commuting field. Explicitly,
the sum $R$ of all submodules lacking the large simple type
still lacks it, since sums are quotients of direct sums.
Every nonzero submodule of $X_i/R$ contains that type.
Thus the quotient has a unique simple submodule, of the
large type, by multiplicity one. The units of $K_i[F]$
preserve $R$ and this simple submodule, giving an embedding
of the field into its endomorphism field. Hence (ii) must
fail if (i) holds. No semisimple restriction is used.

By \eqref{eq:dimensions} both dimension sums for distinct
new types are bounded by their respective old dimensions.
If (i) fails for $X_i$, the sum of squared prime-field
dimensions under it is at most $(M_i-h)M_i$, losing at least
$M_i h$. If only (ii) is the first failure, the old field
embeds in the large layer's field by multiplicity one. The
degree has at least doubled, so the new dimension over this
field is at most $r_i/2$. Other layers have dimensions less
than $h<r_i/3$. The sum of squares of the new field dimensions
is at most $(r_i/2)r_i$. Finally a failure of (iii) subtracts
a repeated type of prime-field dimension greater than
$2M/(3D)$. Since $r_i>M/D$ and $h\le M/(3D)$, in all cases
\[
                 \Phi(\calH)-\Phi(\calH[O])\ge Mh/(2D) .
\]
This decrease holds even if every proposed preimage fails.
It remains valid in any further unital subalgebra.

There are at most $(1+D2^{A_0M})^{O(w)}$ tuples and at most
as many strict refinement rounds up to a constant factor.
Even projections with repetitions cost a factor $w^{O(w)}$.
The linear systems, finite fields, all pairs of spectral tests,
affine intersections and checks on the subspaces cost a fixed
power of this \emph{upper bound} and of $1+I$. The spectral
tests are integer comparisons. The ordered lists may exceed
a fixed power of the actual tuple count, but $jd'\le jCw\le
Mw/100$ in their enumeration. The median search has already
been charged in \lemref{lem:liftlocal}. This proves the bit
bound and completes the theorem.
\end{proof}

\section{Detecting a product by one orbit table}\label{sec:smallrank}

To prove \thmref{thm:structure} we need a single orbit table
whose invariance under $E$ implies $E\le Q$. If invariance
fails we can apply \thmref{thm:vector} to the table itself.
Orbit tables confined to single factors would allow two factors
to act diagonally. We record a low-rank element on \emph{all}
components in one tuple. The first step is to lift such an
element from a quotient acting on a short frame.

\subsection{A low-rank lift}\label{sec:liftcycle}

\begin{lemma}\label{lem:liftcycle}
Let $k,k_j$ be finite fields and $V_j$ spaces over $k_j$
with $\sum_j\dim_{k_j} V_j\le r$. Take an odd prime $\ell$
different from all the field characteristics. Put
\[
             r\ge 2^{20},\qquad s=\ceil{\sqrt r},\qquad
                       b=\ell+3,\qquad t=bs.
\]
If $A\le\prod_j\GL(V_j)$ maps onto $\SL_t(k)$, there is
$g\in A$ inducing a single nontrivial $\ell$-cycle in this
quotient with
\begin{equation}\label{eq:smallrank}
                    \sum_j\rk_{k_j}(g|_{V_j}-1)\le r/s .
\end{equation}
\end{lemma}

\begin{proof}
Choose a minimal subgroup $D_0$ still mapping onto $\SL_t(k)$
under the given map $\pi$ and put $N_0=\ker(\pi|_{D_0})$.
Three consequences of minimality will be useful.
\begin{enumerate}
\item $D_0$ is perfect. Its derived group still surjects since
elementary shears are commutators and generate $\SL_t(k)$.
\item $N_0$ is nilpotent. For any Sylow subgroup $P$ of
$N_0$, each $D_0$-conjugate is an $N_0$-conjugate, so
$D_0=N_0 N_{D_0}(P)$. Minimality gives $N_{D_0}(P)=D_0$.
\item Every permutation action of $D_0$ on at most $r^2$
points is trivial. A proper subgroup maps to a proper subgroup
of $\SL_t(k)$. The latter has index at least $|k|^{t-1}-1$.
Indeed the subgroup of shears in the first row, isomorphic
to $k^{t-1}$, cannot act trivially on a nontrivial coset
space, as its conjugates generate. Hence a nontrivial character
of this additive group appears in the complex permutation
module. The special linear group on the last $t-1$ coordinates
is transitive on the nontrivial characters, by the trace
pairing. The whole orbit must occur, proving the index bound.
Now $2^{t-1}-1>r^2$ since $t\ge6\sqrt r$.
\end{enumerate}

\lead{Why the kernel is scalar on each irreducible layer}
Extend each field to its algebraic closure and take a
$D_0$-composition series in each extended space. Let
$\sigma$ denote the action on one layer $X$, of dimension
$d\le r$. An abelian normal subgroup of $\sigma(D_0)$ has
a common eigenvector by successive restriction to eigenspaces
of commuting matrices, even in defining characteristic.
Its simultaneous eigenspaces have invariant sum and distinct
characters give a direct sum. They therefore span $X$ and
$D_0$ permutes at most $d$ of them. By (iii) each is fixed.
Irreducibility gives a single character and scalar action.

If $\sigma(N_0)$ were nonscalar, take $F=\gamma_j(N_0)$
in the lower central series with $j$ maximal such that
$\sigma(F)$ is nonscalar. Thus $F$ is normal in $D_0$,
$[F,F]\le\gamma_{j+1}(N_0)$ and $\sigma([F,F])$
is scalar. Each $\sigma(x)$ for $x\in F$ is an eigenvector
for conjugation by $F$ on $\End(X)$. There are at most $d^2$
different characters, so again they are individually fixed
by $D_0$. For $a\in D_0$ it follows that
\[
      \sigma(axa^{-1})\sigma(x)^{-1}\in Z(\sigma(F)),
\]
since the two factors before taking the inverse have the
same conjugation character. This center is abelian normal
in $\sigma(D_0)$, hence scalar. For fixed $x$ the displayed
scalar is a homomorphism in $a$, trivial by perfectness.
Then $\sigma(x)$ commutes with $\sigma(D_0)$, so is scalar
by irreducibility over an algebraically closed field. This
is a contradiction.

\lead{Independent inversions without scalar errors}
Split the $t$ indices in the quotient into $s$ blocks of $b$.
On the first $\ell$ positions in block $i$ take a cycle $a_i$.
On that block take an even involution $b_i$ inverting $a_i$,
by negation modulo $\ell$ and, if necessary, an extra swap
of the next two positions. Label all blocks in the same way.
All block permutations are even since $b$ is even. Thus these
permutation matrices are in $\SL_t(k)$.

Take any lifts $d_i,e_i\in D_0$ of $a_i,b_i$ and form
\[
              c_i=[d_i,e_i]=d_i e_i d_i^{-1} e_i^{-1},
                    \qquad \pi(c_i)=a_i^2 .
\]
On the layer $X$ write $A_i=\sigma(d_i), B_i=\sigma(e_i)$
and $C_i=\sigma(c_i)$. Lifts differ only by scalars here,
which cancel in the commutator. We obtain the exact relations
\begin{equation}\label{eq:blockrelations}
 C_i^\ell=1,\qquad C_i C_j=C_j C_i,\qquad
 B_j C_i B_j^{-1}=
 \begin{cases}C_i & i\ne j,\\ C_i^{-1}&i=j.\end{cases}
\end{equation}
Indeed $A_i^\ell$ is scalar and
$B_i A_i B_i^{-1}=\lambda_i A_i^{-1}$. Hence
$C_i=\lambda_i^{-1}A_i^2$ and $\lambda_i^\ell=A_i^{2\ell}$
as scalar matrices. This gives order dividing $\ell$ and
inversion by $B_i$. Any quotient element centralizing both
$a_i,b_i$ has lifts conjugating $A_i,B_i$ each up to scalar,
so fixes $C_i$ exactly. This proves the other relations.
Likewise lifts of block permutations permute the $C_i$ exactly.

Since $\ell$ is different from the characteristic, these
commuting $C_i$ have joint eigenspaces. A character with
$h$ nonidentity coordinates forces at least
$2^h\binom{s}{h}$ characters by the block permutations and
separate inversions, since $\ell$ is odd. For
$2\le h\le s-2$ this is at least $2s(s-1)>r$, and for
$s-1\le h\le s$ it is at least $2^{s-1}>r$. It follows that
each character has at most one nonidentity coordinate, giving
\begin{equation}\label{eq:sumranks}
                        \sum_i\rk(C_i-1)\le\dim X .
\end{equation}

\lead{Returning from the layers}
Take an integer $m_*$ coprime to $\ell$ divisible by the
prime-to-$\ell$ part of the order of each $c_i$. Then
$g_i=c_i^{m_*}$ has $\ell$-power order, acts semisimply on
each $V_j$, and induces the $\ell$-cycle $a_i^{2m_*}$.
This power preserves the ranks in \eqref{eq:sumranks}.
Semisimplicity of the individual element makes the dimension
of the fixed space equal to the multiplicity of eigenvalue
one, which adds along a composition series. Extension of
scalars preserves rank. Thus, counting all layers with
multiplicity,
\[
           \sum_i\sum_j\rk_{k_j}(g_i|_{V_j}-1)
               =\sum_X\sum_i\rk(C_i-1)\le r .
\]
At least one $g_i$ satisfies \eqref{eq:smallrank}. Passing
to this power is essential to account for the blocks between
successive layers.
\end{proof}

\subsection{Recording conjugation in a single tuple}\label{sec:mixorbit}

Let $Q\le P_0=\prod_i P_i$ with natural spaces $V_i$ over $k_i$,
and $E=\prod_i E_i$ as in \secref{sec:geometry}. Take $r=M$
and $\ell,s,b,t$ as in \lemref{lem:liftcycle}, with $\ell$
outside $\calP$. Assume the large-dimension conditions there
and in \secref{sec:geometry}, and that all natural dimensions
are at least $2t+2$. We use $\sum_i\dim_{k_i}V_i\le M$,
which follows from the total prime-field dimension bound.
Give each $Q$-orbit on ordered tuples of
at most $t$ vectors its own color, including direction names.
Allow repetitions, zeros, mixed directions and the dual
directions of general linear factors. Denote this table by
$\calT_*(Q)$.

\begin{theorem}\label{thm:mixorbit}
\[
             E\text{ preserves }\calT_*(Q)
                              \quad\Longleftrightarrow\quad E\le Q .
\]
\end{theorem}
\begin{proof}
Assume the table is preserved. We first claim that for any
$g\in Q$ satisfying \eqref{eq:smallrank} on the natural
components,
\begin{equation}\label{eq:conjugates}
                    xgx^{-1}\in Q\qquad(x\in E).
\end{equation}
Write $g_j-1=\sum_{\nu=1}^{h_j}v_{j\nu}\lambda_{j\nu}$ using
a basis of its image and the corresponding coefficient
functionals, where $h_j=\rk_{k_j}(g_j-1)$. For general linear
components record each image vector and dual vector. For
a form record the unique $w_{j\nu}$ representing the functional
by $B_j(w_{j\nu},-)$ together with the image vector. Even
when the first argument is conjugate-linear, an isometry
sends this vector exactly according to the inverse dual
on functionals. Put \emph{all} these entries in one tuple.
Its length is at most $2M/s\le t$. Thus some $q\in Q$ agrees
with $x$ on the whole tuple. The expansions give
$xgx^{-1}=qgq^{-1}$, proving \eqref{eq:conjugates}.

Fix $i$. In $V_i$ take the span $W$ of $t$ basis vectors,
using first halves of hyperbolic pairs for a form. The
setwise stabilizer of $W$ in $E_i$ induces at least $\SL(W)$
by the shears. Preservation of the orbit of this ordered
basis implies that the stabilizer in $Q$ also realizes every
one of these maps. Take the subgroup inducing determinant one
on $W$ and apply \lemref{lem:liftcycle} to this whole subgroup
with its map onto $\SL(W)$, including all other components
in the rank sum. We obtain $g\in Q$ satisfying \eqref{eq:smallrank}
whose restriction to $W$ is an $\ell$-cycle.

For $x\in E_i$ supported just on this factor,
$[x,g]\in Q\cap E_i$ by \eqref{eq:conjugates} and normality
in $P_i$. These commutators generate a normal subgroup
$L_0$ of $E_i$ since
\[
                    y[x,g]y^{-1}=[yx,g][y,g]^{-1}.
\]
Take a shear on $W$ sending $e$ outside the cycle to $e+u$
with $u$ in the cycle, fixing the other basis vectors. Its
extension $x$ gives $[x,g]e=e+u-g_i u$. This moves a line,
singular in the case of a form.

For completeness the action of $E_i$ on lines, or on singular
lines for a form, is primitive. In the general linear case it
is transitive on ordered pairs of different lines. In the
form case there are two relations on distinct lines according
to perpendicularity, by \lemref{lem:roots} after normalizing
nonzero pairings. Both graphs are connected. Two lines admit
a third singular line perpendicular to both, by taking a
vector in a large totally singular space satisfying two
linear conditions. For perpendicular independent singular
representatives, complete them to two hyperbolic pairs.
The sum of their partners gives a singular line perpendicular
to neither. Thus any invariant equivalence relation containing
one pair of different lines contains a connected graph.
The normal subgroup $L_0$ moves a line, so is transitive.

For a line $a$ in this action let $U_a$ be the subgroup of
$E_i$ that preserves and acts trivially on the successive
quotients of the flag $0<a<V_i$ or $0<a<a^\perp<V_i$,
respectively. These groups are unitriangular in adapted
bases and hence solvable. They are conjugate under transport
of the lines, and together contain every short root, by
\eqref{eq:root} and the ordinary shears. In $E_i/L_0$
their images are all equal by transitivity of $L_0$.
Consequently the quotient is solvable and perfect, hence
trivial. We have proved $E_i=L_0\le Q$ independently for
every $i$. The converse follows from the definition of
the orbit colors.
\end{proof}

\subsection{Finding the subgroup restriction}\label{sec:orbdescent}

\begin{proof}[Proof of \thmref{thm:structure}]
Construct $\calH_p(L)$ in \eqref{eq:fixedmatrix} by closing
the span of the identity under generator multiplication. Find
the types, fields and involution as in \secref{sec:algebra}.
If a nontrivial type has $r_i\le a$, take $L_1$ to be the
kernel of its action. It is proper since otherwise the entire
algebra would act through $\epsilon_p$ there. The image acts
over $K_i$, so
\[
              \log[L:L_1]\le(\log p)f_i r_i^2\le A_0 a M_i,
                \qquad \Psi(L)-\Psi(L_1)\ge M_i .
\]
Use the action on the vectors of this layer to compute the
kernel. No enumeration of the whole image is needed.

In the remaining case every nontrivial type is large.
Read the action on these types modulo the radical as in
\secref{sec:involutions}. A self-paired type in characteristic
two cannot have a nonalternating symmetric form, since the
square root of self-pairing would be a nonzero linear functional
represented by a unique nonzero fixed vector. That contradicts
simplicity in this dimension. A pair of interchanged types
gives a general linear group and its dual. Thus we have
$\rho:L\onto Q\le P_0$. Keep both directions of a dual pair
for the vector theorem. The fixed representation counts them
both in $M$.

The local kernel in $L_p$ acts trivially on every simple layer
of $Z_p$. The only omitted layers were trivial or determined
by the inverse dual. Thus this kernel embeds in a unitriangular
group and is a $p$-group. The total kernel embeds in a product
of groups of distinct prime-power orders and is nilpotent.
For example one can extract the individual primary components
of each element by powers. There is no requirement of independent
lifts of elements of the projected groups.

Choose a fixed odd prime $\ell\notin\calP$, for instance a
prime divisor of $P!+1$ for $P=\max(\{2\}\cup\calP)$.
For large $M$ we have $t=(\ell+3)\ceil{\sqrt M}\le t_0/10$
and $r_i>M/D\ge2t+2$. Form $\calT_*(Q)$ as above and test
its invariance on elementary generators. In the invariant
case \thmref{thm:mixorbit} gives \eqref{eq:classquot} with
the index bound of \lemref{lem:roots}. Otherwise apply
\thmref{thm:vector} with this table on \emph{both} sides.
Every $q\in Q$ is a solution since it preserves both the
table and the current geometry. Thus a quadratic correspondence
must have identical endpoints, preserved by $Q$. Replace this
symplectic full group by the indicated orthogonal group and
repeat the elementary test with the new $E$. This changes
each direction at most once and never restricts $L$.

When a target $O,h$ is returned, use just the object, keeping
no auxiliary tuple. For $L_1=\rho^{-1}(\Stab_Q(O))$ we have
\[
       \log[L:L_1]=\log|QO|\le12 A_0 DMh/C,\qquad
       \calH(L_1)\subseteq\calH(L)[O]\subseteq\calH(L).
\]
Indeed all $q^{-1}O$ occur as possible preimages. The algebra
inclusion uses both the element and its inverse. Thus
\eqref{eq:commonplan} and \lemref{lem:dimensions} give
$\Phi(L)-\Phi(L_1)\ge Mh/(2D)$, so $L_1<L$. Use all right
cosets of this subgroup when branching. Summing the two
kinds of index bound against $\Psi\le M$ and $\Phi\le2M^2$
gives \eqref{eq:structcharge}, using the ratio $24A_0 D^2/C$
in the second case. Any other subgroup restrictions in the
chain can only decrease both quantities.

\lead{Size of the tables and the actual orbits}
The algebra operations and single-direction actions take
$2^{O_{\calP}(M)}(1+I)^{O(1)}$ bit time. The mixed table has
at most $(1+D2^{A_0M})^t$ entries, costing
$2^{O_{\calP}(M^{3/2})}(1+I)^{O(1)}$ including orbit and
invariance tests. The lifts of \lemref{lem:liftcycle} are
used only in its proof.

For computing the stabilizer by an orbit search we need
the finer list bounds of \thmref{thm:vector}. The uniform
upper bound in terms of $h$ alone could be too large. For
a list of vectors the logarithm is bounded by
$A_0(M|b|+jd')$ with $|b|\le w$, $d'\le Cw$. For a map
list it is at most $2A_0D^2 C$, and for the other subspaces
we enumerate parameters of length at most $t_*$. Thus
$|QO|\le2^{O_{\calP}(Mw)}$ in every case. Use ordered
coordinates or reduced row echelon forms for equality and
\secref{sec:permutation} to compute the stabilizer. There
are at most $M$ quadratic updates. This proves the stated
cost per call.

In the orbit case invert orbit representatives to get right
cosets. In the small-type case traverse stabilizer-chain
coordinates in the image, using paired lifts of the orbit
representatives in each row. Each product can be issued
within $2^{O_{\calP}(M)}(1+I)^{O(1)}$ bit time after setup
at the same cost. The total number issued here can exceed
this per-representative bound.
\end{proof}

\section{Removing a nilpotent kernel from a color comparison}
\label{sec:kernelcorrection}

We now prove \thmref{thm:fibre} for a quotient of the form
given by \thmref{thm:structure}. Write $\Gamma\onto P$ for the
current surjection in \eqref{eq:classquot}, with $E\le P\le P_0$
and kernel $N$, updating all three groups after each exact restriction.
While $N$ moves positions, we pass to smaller kernel orbits
and record translations within fibers as phases. Once $N$
fixes the positions, its remaining corrections form a linear
space. Modulo this space the target cocycle either vanishes
on $E$, allowing an exact comparison, or yields a short orbit
carrying a coloring that $E$ fails to preserve. In the latter
case \lemref{lem:frameread} gives the required vector tables.
Even when the field of a table changes, we solve all conditions
in the same group.

\subsection{The problem on a fiber}\label{sec:corrected}

We allow values in $\FF_s$ for $s\in\calP$ and the more
general action
\begin{equation}\label{eq:corrected}
 (\gamma\cdot v)(\gamma x)=v(x)+c_\gamma(x),\qquad
 c_{\gamma\beta}(x)=c_\beta(x)+c_\gamma(\beta x).
\end{equation}
The problem is to match $v_s$ to $v_t$ under this action,
with $s,t$ in subscripts indicating source and target.
For ordinary names give both sides the same numbering and
compare its bits in any one of these fields with zero
correction. For each table work one current orbit at a time.
After an exact nonempty comparison translate all remaining
source data by the returned representative and restrict to
the exact target stabilizer. Thus if the old candidates are
$\Gamma r$ and the local comparison gives $\Gamma' r'$,
the new candidates are $\Gamma' r'r$, with the actual
projection of $\Gamma'$ and kernel $N\cap\Gamma'$. A subgroup
or quotient of a direct product of Sylow groups has the same
property, by extracting primary components by powers. An
empty answer ends the comparison. If we find a necessary
table, return immediately with the accumulated source
translation from the original call. Each successful exact
comparison will leave the image containing $E$.

Now $\Omega$ denotes one current orbit. If $N$ fixes it
pointwise, go to \secref{sec:readcocycle}. Otherwise, in the
\emph{permutation image} of $N$ on $\Omega$ choose a nontrivial
Sylow $q$-subgroup and a nontrivial characteristic elementary
abelian subgroup $A$ central in the image. To do this take
the last nontrivial term of the lower central series of the
Sylow subgroup and take successive $q$th powers until the
last nontrivial power subgroup. The Sylow subgroup itself is
characteristic, generated by the corresponding primary parts
of generators. Series terms can be computed by taking generator
commutators and closing under conjugation, then powers in
the abelian last term. The number of strict steps is bounded
by the logarithm of the order. The kernel $N$ in the comparison
remains the actual kernel, with its action on every attached
set.

The orbits $\Delta$ of $A$ all have the same length $q^d>1$
by normality and transitivity. Each is a torsor for the
vector space $U_\Delta=A/A_x$ with $x\in\Delta$. Choose bases
and origins, the same on both sides. Maps of fibers have the
form $x\mapsto Lx+t$. On each fiber all translations are
realized by members of the Sylow $q$-subgroup of $N$ preserving
it, by projection to the image. A kernel element preserving
it acts only by translation since it commutes there with $A$.
Even between two fibers the linear part of a kernel element
is the natural identification of the same quotient of $A$.

Our recursive positions will have the form $(\Delta,\mathbf a,u)$,
where $\mathbf a$ is a tuple in $U_\Delta$ and $u$ a linear
functional, either possibly omitted. The action sends these
to $(\gamma\Delta,L\mathbf a,L^{-\mathsf T}u)$. If $N'\le N$
is a later kernel, then
\begin{equation}\label{eq:fibreshrink}
       |N'(\Delta,\mathbf a,u)|=|N'\Delta|
                \le |N\Delta|=|Nx|/q^d .
\end{equation}
Indeed $N'_\Delta$ fixes all the attached data. The last
equality uses the kernel \emph{at the time of construction}
of the fiber. Subsequent kernels need not realize all translations.

\subsection{Normalizing the corrections}\label{sec:normalcorrection}

Adding the same function $B$ to both tables replaces the
correction by $c_\gamma(x)+B(\gamma x)-B(x)$, a change of
coordinates. Choose $B$ separately on each fiber. For the
whole comparison fix
\begin{equation}\label{eq:fibreparameters}
  H=\max(1,\ceil{\log |N_{\rm entry}|}),\qquad
  b=\max_{q\in\calP}\big((q-1)\ceil{\log_q(H+1)}+q+1\big).
\end{equation}

\lead{Different characteristics}
Suppose $q\ne s$ and let $Q$ be the Sylow $q$-subgroup of
$N$, normal in $\Gamma$. On the pointwise stabilizer of
$\Delta$ in $Q$ the correction is an additive homomorphism
to $\FF_s^\Delta$, hence zero. Therefore the correction
$c_a$ of a translation $a$ is independent of the lift in
$Q_\Delta$. Put
\[
                 B(x)=q^{-d}\sum_{a\in U_\Delta}c_a(x).
\]
From $c_{a+t}(x)=c_t(x)+c_a(x+t)$ we get
$B(x+t)-B(x)=-c_t(x)$. Thus the adjusted corrections on
$Q_\Delta$ vanish there. Comparing
$\gamma\tau=(\gamma\tau\gamma^{-1})\gamma$ for
$\tau\in Q_\Delta$ now shows that every adjusted correction
is constant on each fiber, since the conjugate is in
$Q_{\gamma\Delta}$. An orbit traversal supplies the lifts.

\lead{Equal characteristics}
Suppose $q=s$. Represent functions on $U_\Delta$ by their
unique polynomials of individual degrees below $q$, by
interpolation. Degree means total degree. Invertible affine
substitution preserves degree, by reduction using $X^q=X$
and then the inverse substitution. Write
$\partial_a F(x)=F(x+a)-F(x)$. In the basis
$\prod_i\binom{x_i}{\alpha_i}$, $\partial_{e_i}$ reduces
the $i$th index by one and kills terms with index zero.
The polynomial identity is valid at wraparound as well.
Consequently all $j$-fold differences vanish exactly when
the degree is below $j$. Directions may repeat. For the
converse use the basis differences of a highest-degree term.

The corrections of elements of $N$ fixing $\Delta$ pointwise
form an additive space of dimension at most $H$, since the
map is a homomorphism on that subgroup. The space is invariant
under all translations by conjugation in \eqref{eq:corrected}.
For a nonzero function in it let $\alpha$ be the lexicographically
greatest index among terms of largest degree. For
$0\le\beta\le\alpha$ coordinatewise, the corresponding basis
differences have distinct leading terms $\alpha-\beta$, so
are independent. Concavity of the logarithm gives
\[
       H\ge\prod_i(1+\alpha_i)\ge q^{|\alpha|/(q-1)},\qquad
       |\alpha|\le d_0=(q-1)\ceil{\log_q(H+1)} .
\]
Choose a lift in $N$ for each basis translation and denote
its correction by $z_i$. Its $q$th power and the two orders
of multiplication of two lifts give
\begin{equation}\label{eq:curl}
   \deg\partial_{e_i}^{q-1}z_i\le d_0,\qquad
   \deg(\partial_{e_i}z_j-\partial_{e_j}z_i)\le d_0 .
\end{equation}
For the first identity use $1+T+\cdots+T^{q-1}=(T-1)^{q-1}$
in this characteristic. For the second, the two products
induce the same permutation on the fiber, so the correction
difference comes from a pointwise stabilizer.

Write $[F]_\alpha$ for the binomial basis coefficient.
By the first bound in \eqref{eq:curl}, every term of $z_i$
of degree at least $d_0+q$ has $i$th index at most $q-2$.
For each legal multi-index with $|\alpha|\ge d_0+q+1$ put
\[
                  [B]_\alpha=-[z_i]_{\alpha-e_i}
                             \quad\text{for any }\alpha_i>0 .
\]
The second bound at $\alpha-e_i-e_j$ gives independence of
the choice. Set all other coefficients to zero. The adjusted
basis corrections then have degree at most $d_0+q-1$.
Products of basis lifts and pointwise stabilizers yield the
same bound for every kernel translation. Compare a kernel
translation before $\gamma$ with its conjugate after $\gamma$.
Every directional difference of $c_\gamma$ has this degree
bound, so $\deg c_\gamma\le d_0+q<b$ on every fiber.

\subsection{Comparing all phases in the same group}\label{sec:phases}

In both cases we use a Fourier transform on each fiber.
A translation then acts on each coefficient by a phase factor
while fixing its frequency. For each prime $h$ put
$R_h=\QQ[X]/(1+X+\cdots+X^{h-1})$, $\xi_h=[X]$. For
$a\ne0\bmod h$ the element $1-\xi_h^a$ is invertible by
absence of common complex roots. When $s=q$ use $R_q$ with
one generator and put $j_0=b$. Otherwise use
$R_s\otimes_\QQ R_q$ with the two generators in the respective
factors and put $j_0=0$. Write $D_{\mathbf a}$ for the
$j_0$-fold difference, the identity at order zero. For
$u\in U_\Delta^*$ form
\[
 H_v(\Delta,\mathbf a,u)=\sum_{x\in U_\Delta}
                     \xi_s^{D_{\mathbf a}v(x)}\xi_q^{u(x)} .
\]
The correction $D_{\mathbf a}c_\gamma$ on the fiber is
constant, say $C_\gamma$, zero in equal characteristic.
Changing variables by $Lx+t$, with $u'=L^{-\mathsf T}u$,
gives
\begin{equation}\label{eq:phasechange}
 H_{\gamma\cdot v}(\gamma\Delta,L\mathbf a,u')
    =\xi_s^{C_\gamma}\xi_q^{u'(t)}H_v(\Delta,\mathbf a,u).
\end{equation}
Both exponents satisfy the correction law of \eqref{eq:corrected}
on these positions, by the original law and affine composition.

The phase group acts freely on nonzero coefficients. For
equal characteristics combine the exponents and use invertibility
of $1-\xi_q^a$ for $a\ne0$. Otherwise a multiplier fixing
a nonzero coefficient still fixes it on taking the $q$th
power, forcing its first exponent to vanish. Taking the
$s$th power handles the second. This argument works directly
in the tensor product.

In each phase orbit choose the least coefficient in lexicographic
order on the integer coordinates of the power bases. Compare
its bits with common encoding lengths as ordinary named data.
Only after successfully matching these names is the nonzero
support a matched set stable under the remaining target group.
On that support compare the unique phase exponents relative
to the chosen representative, one at a time, with the
corrections in \eqref{eq:phasechange}. Each comparison uses
\eqref{eq:fibreshrink}, with the same actual group restricted
and source translated after each success.

Multiplying by $\xi_q^{-u(y)}$ and summing over $u$ gives
$q^d\xi_s^{D_{\mathbf a}v(y)}$, since functionals take each
value equally often on any nonzero vector. Thus the entire
set of differences is recovered. If the characteristics
differ this solves the problem exactly.

\lead{Recovering lower degrees in equal characteristic}
After translating the source by the answer so far, keep
the adjusted coordinates and put
\[
 h(x)=v_s(x)-v_t(x),\qquad
 c'_\gamma(x)=v_t(x)+c_\gamma(x)-v_t(\gamma x).
\]
All $b$-fold differences have been matched, and the remaining
group preserves the target transform. Thus both $h$ and every
$c'_\gamma$ have degree at most $b-1$ on each fiber.
The desired condition is $h+c'_\gamma=0$.

For $j=b-1,\ldots,0$, while degrees are at most $j$, take
the $j$-fold differences as constants at the positions
$(\Delta,\mathbf a)$ with $j$ directions. Use the difference
of $h$ as source, zero as target, and the difference of
$c'_\gamma$ as correction. These readings are independent
of origins and obey \eqref{eq:corrected}. On recursive
success translate the source by the returned $\rho$ with
its current correction, including the common coordinate
change by $B$. Then for all direction choices and every
$\eta$ in the returned stabilizer,
\[
   h_{\rm new}(\rho x)=h(x)+c'_\rho(x),\qquad
   D^j(h+c'_\rho)=0,\qquad D^jc'_\eta=0 .
\]
Thus both degrees decrease to at most $j-1$. The step $j=0$
leaves only zero functions. Every successive comparison
was necessary and the final conditions suffice.

\subsection{When the kernel fixes the positions}\label{sec:readcocycle}

Let $B_0=\FF_s^\Omega$ with its ordinary linear permutation
action. Write $z_t(\gamma)=\gamma\cdot v_t-v_t$ as a
difference of functions, where the dot includes the correction.
Then
\[
              z_t(\gamma\beta)=z_t(\gamma)+\gamma z_t(\beta)
\]
with the linear action on the right. The kernel fixes the
positions, so $W=z_t(N)$ is the image of an additive
homomorphism on $N$, independent of $v_t$, of dimension at
most $H$. Conjugation shows that $W$ is $P$-invariant.
Reduction modulo $W$ gives two well-defined cocycles
$z,z':P\to B_0/W$ from the target and source respectively.
Choose any lift to evaluate them. An actual solution projecting
to $t\in P$ must satisfy
\begin{equation}\label{eq:cocyclematch}
                  z(tat^{-1})=t z'(a)\qquad(a\in P),
\end{equation}
since the affine action transports differences by its linear
part.

\lead{An exact answer}
First suppose $z(E)=0$. Then $z$ is constant on the cosets
of $E$, and its values are fixed by $E$, since
$z(ae)=z(a)$ and $e z(a)=z(ea)$ with $E\triangleleft P$.
Put $\bar h=v_s-v_t\bmod W$. We must solve
\[
                           z(t)+t\bar h=0 .
\]
Check first that $E$ fixes $\bar h$, a necessary condition
by normality. It now suffices to enumerate $P/E$, of order
bounded by \lemref{lem:roots}. For a solution modulo $W$,
lift arbitrarily. Its error lies in $W$ and can be canceled
by multiplying on the left by an element of $N$, since $N$
fixes positions. Find an additive basis from images of kernel
generators and solve linear equations for the error. Products
of the corresponding kernel elements realize the correction.
Compute the kernel of this additive homomorphism by the
induced permutation action on $\Omega\times\FF_s$.

For the target against itself, take one corrected lift in
each successful quotient coset and one for each generator
of $E$. Together with the last kernel they generate the
entire target group, with image containing $E$. This covers
the empty product of factors as well.

\lead{A necessary table}
Now let $z(E)\ne0$. Form
\[
                        Z=\Span_{\FF_s} Pz(E)
\]
by closing the values on elementary generators linearly under
$P$. The cocycle law suffices for this construction. The
analogous source space must be identical by
\eqref{eq:cocyclematch} and $P$-invariance. Otherwise reject.
In \secref{sec:shortfunctional} we will find a nonzero
$\lambda\in Z^*$ with controlled orbit. For every short root
$u$ of a single factor and every $\mu\in P\lambda$ record
the target and source entries respectively
\begin{equation}\label{eq:functionalread}
                        \mu(z(u)),\qquad\mu(z'(u)).
\end{equation}
The positions move by conjugation and the dual action.
Equation~\eqref{eq:cocyclematch} gives necessity.

Suppose $E$ preserved the target. Comparing $(u,\mu)$ and
$(tut^{-1},t\mu)$, use
\[
                 z(tut^{-1})=t z(u)+(1-tut^{-1})z(t)
\]
to obtain $\mu((1-u)t^{-1}z(t))=0$ for $t\in E$.
As $t^{-1}z(t)=-z(t^{-1})$, we have
$\mu((u-1)z(t))=0$ for all $t\in E$. Expanding $u-1$
along a word of short roots only changes the test functional
within its listed orbit, so this holds for every $u\in E$.
Then $\mu\circ z|_E$ is an additive homomorphism. It vanishes
by perfectness. Since this applies to the whole orbit of
$\lambda$, it forces $\lambda$ to annihilate $Z$, a contradiction.
Choose a position orbit on which the target is noninvariant
and apply \lemref{lem:frameread}, with sizes verified below.

\begin{example}[Why the original comparison must be retained]
Take $E=P=\SL_r(2)$ with $r\ge3$, kernel trivial, on nonzero
vectors with no corrections. Compare the indicator of a single
point with its bitwise complement. The cocycles are the same
and nonzero, so the identity matches \eqref{eq:functionalread}.
The original colors have different weights.
\end{example}

\subsection{A small orbit in the dual of the cocycle space}
\label{sec:shortfunctional}

\begin{lemma}\label{lem:commutingperfect}
Suppose $B_1,\ldots,B_l$ are perfect groups whose actions on a
space $W$ commute pairwise over an arbitrary field. If
$\dim W<2^l$, then
\begin{equation}\label{eq:commutingperfect}
                 (b_1-1)\cdots(b_l-1)W=0\qquad(b_i\in B_i).
\end{equation}
\end{lemma}
\begin{proof}
Use the group algebra of the abstract direct product. For each
factor its augmentation ideal $I_i$ satisfies $I_i=I_i^2$,
since $x\mapsto x-1$ modulo $I_i^2$ is an additive homomorphism
and these differences span the ideal. Hence the product of
the extended ideals is an idempotent two-sided ideal. Extend
scalars to an algebraic closure. If it annihilates every
simple layer, a power of it annihilates the whole module
by lowering a composition series, and so does the ideal itself.

Otherwise some simple layer has all groups acting nontrivially.
Take a simple submodule for the first group. Its translates
by the others span the layer by simplicity and are isomorphic
to it, so the layer is a direct sum of copies. Evaluation
identifies it with the tensor product of that simple submodule
and its multiplicity space of homomorphisms, since its
endomorphisms are scalar. The remaining factors act simply
on the multiplicity space, by simplicity of the entire layer.
Repeating, each perfect group contributes dimension at least
two since a one-dimensional action is trivial. This contradicts
the dimension bound. The argument allows common images of
different factors on $W$.
\end{proof}

Put $l=\ceil{\log(H+1)}$, so $2^l>\dim W$. Use blocks with
three natural and three dual coordinates in a general linear
factor, or three hyperbolic pairs for a form. Each block
carries $\SL_3$ on its first half and the required inverse
dual or adjoint action, fixing the specified complement.
Allow all adapted bases. Blocks are disjoint if in different
factors or each in the specified complement of the other.
Their groups then commute, each is perfect, and every short
root belongs to such a block.

Enumerate up to $l$ mutually disjoint blocks with one element
$b_i$ of each block group. Write $T=\prod_i(b_i-1)$.
For length $l$, \lemref{lem:commutingperfect} makes
\[
                \bar T:B_0/W\to B_0,\qquad [v]\longmapsto Tv
\]
well defined. If any $\bar T$ is nonzero on $Z$, take a
nonzero coordinate of its restriction as $\lambda\in Z^*$.
Its translates are determined by images of that position
and conjugation of the chosen blocks and elements.

Otherwise project back to $B_0/W$. Every length-$l$ product
of this kind acts as zero on $Z$, hence also on $Z^*$ by
taking inverses, reversing order and transposing. Choose a
longest such product acting nontrivially on $Z^*$, allowing
length zero. Its length is less than $l$. Take any nonzero
$\lambda$ in its image. Every group on a block disjoint from
the chosen ones fixes $\lambda$, by maximality. Each remaining
space loses only $O(l)=o(M/D)$ dimensions. All short roots
there are still realized on three-index blocks, so the product
of residual elementary groups fixes $\lambda$.

Counting the frames used and, in the second case, the orders
of the residual full groups modulo their elementary groups
by \lemref{lem:roots}, both cases give
\begin{equation}\label{eq:shortfunctional}
          \log |P\lambda|\le\log(2+|\Omega|)
                                +O_{\calP}(M(l+1)).
\end{equation}
Retain the chosen adapted frames when testing disjointness.
Selecting one arbitrary supporting frame per element could
lose a disjoint combination. The complement is determined by
the dual coordinates or orthogonal complement, and a block
with its element needs only a bounded number of vectors and
field parameters. In particular include short roots from
all bases in the characteristic-two symplectic case. The
search and orbit traversal take $2^{O_{\calP}(M(l+1))}$
times a fixed power of the input and current table lengths.
The entire orbit is used in \eqref{eq:functionalread}.
Neither equivariance of the choice of $\lambda$ nor a small
orbit for an extension to the full dual of $B_0/W$ is needed.

\subsection{Bounding the whole tree of corrections}\label{sec:fibrecost}

\begin{proof}[Conclusion of the proof of \thmref{thm:fibre}]
For each original bit comparison we bound the growth in the
number of positions by the decrease in kernel orbit lengths.
With $H,b$ as in \eqref{eq:fibreparameters}, set for all
internal calls
\[
     T=1+\ceil{\log(2+|\Omega_{\rm entry}|)},\qquad
     a=b+1+\ceil{C_1\log(2+T+b)} .
\]
Give each current position $x$ weight $|Nx|^a$ using the
current kernel. Each descent in \eqref{eq:fibreshrink}
reduces the logarithm of the orbit length by at least one.
In particular the depth and every $d$ are at most $T$.

Each phase coefficient is stored in power bases of degrees
below the respective cyclotomic polynomial degrees. Each
summand contributes bounded integers after reduction, since
the primes are fixed. There are $q^d$ summands, so even
after phase multiplication the integers need $O_{\calP}(1+d)$
bits. A fiber issues at most $C_2(1+T+b)$ tables counting
the bits, phase exponents and all orders of differences.
Each has at most $q^{(b+1)d}$ positions from this fiber.
For sufficiently large fixed $C_1$, their total weight is
at most
\begin{equation}\label{eq:weightfibres}
 C_2(1+T+b)q^{(b+1)d}(|Nx|/q^d)^a\le q^d |Nx|^a .
\end{equation}
The right side is the weight of the parent fiber. Subsequent
splittings into current orbits concern only the unprocessed
positions. Restrictions of the group cannot increase their
weights. Thus at each depth both the number of positions and
the number of nonempty calls are bounded by the entry weight
$2^{O(T(a+1))}$.

Represent \eqref{eq:corrected} on the pairs $(x,z)$ by
$(\gamma x,z+c_\gamma(x))$. Maintain the original actions
and the explicit paired actions along the current path.
Sift away redundant generators, leaving at most
$\log|\Gamma_{\rm entry}|$ generators increasing the subgroup.
Evaluate a representative or a returned generator by a shared
product record on all the current actions, releasing temporary
records after use. Thus direct work at a node is polynomial
in the preceding global point bound and the original bit
length, in addition to the cocycle and short-orbit work.
Solving consecutive orbits does not repeatedly raise the
previous temporary storage bound to a power.

Here $b,l=O(m^{1/16})$ and $T=O(m^{5/3})$. From
\eqref{eq:functionalread}, \eqref{eq:shortfunctional} and
the bounded-vector descriptions of short roots, the logarithm
of a position orbit of a noninvariant table is at most
\[
        O(T(a+1)+M(l+1))=O(m^{5/3+1/16})=o(f_i r_i^2)
\]
uniformly in the factors, since $r_i>M/D$. Apply
\thmref{thm:smallindex} and \lemref{lem:frameread}. The loss
per factor is $O(1+D m^{2/3+1/16})$ dimensions. With at most
$D$ factors the total vector arity, including root and
refinement arguments and any dual frames, is
\begin{equation}\label{eq:fibrearity}
       O(D+D^2m^{2/3+1/16})=O(m^{73/96})=o(t_0).
\end{equation}
In the matrix call both directions of a general linear pair
were counted in $M$. The frame cost \eqref{eq:framecost},
the padded tables and the total work of this tree are within
$2^{O(Mw)}(1+I)^{O(1)}$. Multiple original bits contribute
only a polynomial factor in $1+I$.

For bounded parameters one can enumerate $\Gamma$ since the
kernel order and all factor orders are then bounded under
the fixed size assumptions. If the target group has image
$S$ excluding some element of $E$ and a solution exists,
take that solution as the source translation. For an ordered
list $\beta$ of the combined natural bases, use the same
indicator of $S\beta$ on both sides. Its stabilizer in $P$
is $S$ since $\beta$ has trivial stabilizer. This supplies
the necessary table without a claim on the finite arity
threshold. The main matrix algorithm may instead use
\secref{sec:finitechecks}. This completes the three subroutines
and the proof of \thmref{thm:matrix}.
\end{proof}

\ptitle{Transporters on named parts}{part:windows}{%
We prove \thmref{thm:internal}. The proof uses the local
transporters in \eqref{eq:rootswindow}, the reconstruction
in \secref{sec:orbitglue} and the matrix algorithm of
\thmref{thm:matrix}. The choice of supports must work
simultaneously for all part names in a comparison.}

\section{Preservation of the source condition}\label{sec:sourcerules}

\begin{lemma}[Preservation of sources]\label{lem:sourcerules}
Subject to the orbit and slot bounds in \defref{def:source},
the source property is preserved under the following operations.
One may pass to a subgroup whose kernel is defined within the old
kernel by visible relations, or adjoin points whose images are
uniquely determined by earlier visible points through relations
equivariant under the group before restriction. For relations
of arity at most $h'$ use $\max(1,h,h')$ items per test. One may project
to a quotient through which both the matrix map and the retained
point action factor. For products on disjoint copies, including
products over a common matrix image, use $\max(1,h_1,h_2)$ items per test.
\end{lemma}
\begin{proof}
\lead{Restrictions}
Take $G'\le G$ and its full preimage in $\widehat G$.
Suppose that within $K$ the new kernel $K'=G'\cap K$
is characterized by preserving named relations of arity
at most $h'$ on visible points. Use $\max(1,h,h')$ items.
First \eqref{eq:shorttest} gives $k\in K$ agreeing on all
visible points. Now test each tuple in each relation. The
same $k$ must preserve them all, so belongs to $K'$.
For the full inverse image of a matrix subgroup $K'=K$.
A condition on the entire action on a slot of type (i)
may be tested as one item if both its name and all its
points are still visible or their images have already been
determined by visible points. In a comparison the added
stabilizer conditions are on the target. The representative
acts on the source coloring.

\lead{Adding determined points}
Add points in successive batches whose images are determined
uniquely by equivariant relations of arity at most $h'$
with earlier actual points. A permutation passing the tests
must respect these relations, so the same old $k$ determines
the new images, successively. The same bound $\max(1,h,h')$
suffices independently of the number of batches.
Then one can restrict by conditions on the new points. A
relation equivariant only under the proposed new group would
require a separate argument that a realization by the old
kernel already yields the required images.

\lead{Taking images}
For a surjection $q:G\onto G'$ with $\pi=\pi' q$, suppose
the retained action factors through $q$. Compose $\sigma$
with $q$ and hide the other points. The preimage of the
matrix kernel is unchanged. This also allows invariant
subsets and previously determined projections. Solutions
computed on an image must be pulled back with the entire
kernel of that image.

\lead{Pairing actions}
Use separate covers for an independent product. Single-point
tests force preservation of the two disjoint copies. For equality
of matrix parameters restrict first to the common matrix
image by full inverse images, then take the fiber product.
At matrix one the kernel is the independent product of the
two kernels. To impose equality on common visible points
add the graph of the identity and use the restriction rule.
For a full lift to fibers, allow every permitted bijection
within a matched fiber. Base action and membership then
describe the full lift, with any internal relations requiring
a proof that they describe exactly the permitted bijections.
In these constructions an old invisible normal group, paired
with identities elsewhere, continues to supply the old inner
actions. When a group permutes copies use their invariant
product.

\lead{Returning from a comparison}
After complete success the target stabilizer at the original
entry consists exactly of the elements preserving that
visible domain and its colors. Reapply the restriction rule
to this description. A union of witness groups from different
branches need not itself give a source.
\end{proof}

\begin{example}[A hidden parity condition]\label{ex:signsource}
Take $\widehat G=G=K=\Sym(n)$ on the visible natural set.
Add a hidden slot with fixed name and two points exchanged
according to the sign. The source condition holds since
every visible permutation is allowed. Now fix that slot
pointwise, keeping the old cover restricted to the new group
$\Alt(n)$. An odd visible permutation extended by the
identity on the hidden points passes every bounded list
for large $n$: a transposition on two unread visible points
corrects parity. Its visible part is still odd. Abstract
determination of the slot by a whole group element did not
ensure that the tested permutation agrees there with the
element obtained on the visible set.
\end{example}

All applications also track the orbit lengths. Restriction
only decreases them. Hidden old layers are kept separately,
without allowing arbitrary extra permutations of the layers.
For copies on which a group acts, we count the number of
possible images of the copy as well as those of its points.

In \secref{sec:outersource} the graph root uses the projection
relations of ordered pairs. The actions in \partref{part:relations}
were obtained from the full groups of explicit relational
structures, adding the indicated determined points and full
fiber lifts. In a transitive task of \eqref{eq:indexed}
the projections to the actual axes are onto, and the tuple
of projections together with the index determines the position.
A kernel element fixes each index. Equivalently one may
use the binary projection graphs and mark indices individually
in a kernel test. This makes the same rules applicable after
transitive restriction. In \eqref{eq:direction} the difference
of two scalar entries on the same line is a determined point
with its induced action. Later comparisons on windows will
give their own orbit bounds.

\section{Selecting the windows}\label{sec:selectwindows}

Throughout this part the actual points are $Y=\coprod_\lambda
Y_\lambda$ as in \secref{sec:partinterface}. The parts move
by their names under $H$. Keep the joint image on points and
matrices. We use the two forms of task in \eqref{eq:indexed}
and \eqref{eq:direction}. In the latter the direction determines
the name, the name tuple has just one entry, and the entire
part consists of full lines. Let $t^\flat$ be the maximum
of two and the part sizes according to \secref{sec:partinterface}.
The problem of \secref{sec:oneline} also uses a single name
per line after its preliminary comparisons.

\begin{theorem}[Tasks on named parts]\label{thm:parts}
Under the fixed bounds in \thmref{thm:internal}, the procedure
of this part achieves (i) of that theorem. More precisely, for
a fixed rational $0<\kappa<1$ and $M\le B_0m$ from
\eqref{eq:fixedmatrix}, a suitable fixed choice of widths
and depths gives a bound on both direct bit cost and number
of requests of
\begin{equation}\label{eq:parttime}
                 2^{A_0B_0^2\kappa m^2+O_\Lambda(m^{127/64})}
\end{equation}
for sufficiently large $m$. A request uses one tuple of names,
budget at most $2t^\flat_{\rm entry}$, at most $D_1$ actual
coordinates, no increase of $a(G)$, and a subgroup of the
original matrix group. The compressed lengths are $2^{O_\Lambda(m)}$
and the sources have fixed new bounds. On any trial every
completed answer is exact given exact answers to the requests.
\end{theorem}

\begin{theorem}[Nonconstant lines]\label{thm:lines}
Under the same input bounds suppose each $Y_\lambda$ is an
entire line of prime order $s$ and the action is
\[
         g(\lambda,z)=((\pi g)\lambda,z+c_{g,\lambda}).
\]
If both colorings are nonconstant on every line, the procedure
in \secref{sec:lines} achieves \eqref{eq:parttime} with no
requests. Only widths and a separate $\kappa$ need be chosen.
No independence of the translations is assumed.
\end{theorem}

For either theorem choose $A_0B_0^2\kappa<\eta$ to obtain
\eqref{eq:internal}. As in \partref{part:search}, the cost
is for compressed paired data. An arbitrary input encoding
of bit length $I$ can contribute a further $(1+I)^{O(1)}$
for reading, compression and final recovery.

\subsection{A common kernel for the actions on names}
\label{sec:axisquot}

Apply \thmref{thm:structure} once to the current matrix
group $H$, in the fixed entry representation, with
$a=\kappa M$. Suppose for now we have the quotient outcome
\[
 \rho:H\onto Q,\qquad E=\prod_{j=1}^l E_j\le Q\le\prod_j P_j,
          \qquad H^\circ=\rho^{-1}E,\qquad U=\ker\rho .
\]
At this point the product can be empty. The kernel $U$ is
nilpotent and
\begin{equation}\label{eq:axeslarge}
     r_j>\kappa M,\qquad \sum_j f_j\le1/\kappa,\qquad
                    [H:H^\circ]=[Q:E]\le c_\kappa
\end{equation}
for a constant depending also on the prime set. Recall that
$M\ge m$. The natural fields therefore belong to a fixed
finite set.

Let $\calB$ be a transitive batch of $q>1$ tuples of names,
of length at most $D_1$. The projection onto each coordinate
is a transitive name set $\Lambda_i$. On each nonsingleton
projection find a system of blocks with primitive action
on the block set $\Delta_i$, allowing singleton blocks.
Write
\[
 b_i=|\Delta_i|,\quad B_i=H^{\Delta_i},\quad
 B_i^\circ=(H^\circ)^{\Delta_i},\quad A_i=U^{\Delta_i},\qquad
                 b=\max_i|\Lambda_i|,\quad \gamma=\kappa/8.
\]
Superscripts here denote permutation images. Only the
parts used by this batch are active. We may use separately
named copies for distinct coordinates.

\begin{lemma}[Selecting one list for the entire batch]\label{lem:axes}
For sufficiently large $m$, if $B_i^\circ=A_i$ for some
nonsingleton projection then
\begin{equation}\label{eq:smallaxis}
                            |B_i|\le c_\kappa b_i .
\end{equation}
Otherwise $l\ge1$ and we can construct \eqref{eq:windowdata}
with $T_j=E_j$,
\begin{equation}\label{eq:axeskernel}
 \begin{gathered}
  H_*\le H^\circ,\quad \tau=\rho|_{H_*},\quad
  [H:H_*]\le c_\kappa q,\quad
  N_*=U\cap\bigcap_i\ker(H\to B_i),\\
  b_i\ge2^{\gamma m},\qquad
       |N_*\lambda|\le 2^{-\gamma m}|\Lambda_i|
                  \quad(\lambda\in\Lambda_i,\ |\Lambda_i|>1).
 \end{gathered}
\end{equation}
For each fixed $w_0$ the ordered windows in
\secref{sec:windowdata} satisfy \eqref{eq:windowcover} and
\begin{equation}\label{eq:axisbound}
      |\calW|\le2^{O_{\kappa,w_0}(m)},\qquad
      |H_W\lambda|\le\max(1,b2^{-\gamma m})
                    \quad(Y_\lambda\subseteq Y_W).
\end{equation}
The construction after obtaining $\rho$ costs
$2^{O_{\kappa,w_0}(m)}$ times a polynomial in the explicit
length. Constants can depend on the fixed entry bounds.
\end{lemma}

\begin{proof}
\lead{A small image or a large degree}
A nontrivial $A_i$ is a nilpotent normal subgroup of a
primitive group. Its nontrivial center is normal in $B_i$
and hence transitive. A transitive abelian permutation
group is regular and is its own centralizer in the symmetric
group, since a commuting permutation is determined by the
image of one point. Thus $A_i=Z(A_i)$ is regular. In fact
a nontrivial subgroup of elements killed by a prime is
characteristic and must be transitive, so $A_i$ is elementary
abelian. If $B_i^\circ=A_i$, \eqref{eq:axeslarge} gives
\eqref{eq:smallaxis} even when $A_i=1$.

Otherwise $E$ maps onto the nontrivial $B_i^\circ/A_i$.
This quotient has a faithful action on $b_i$ points. If
$A_i=1$ this is immediate. In the regular case the stabilizer
of any point in $B_i^\circ$ maps isomorphically onto the
quotient. Some factor $E_j$ therefore acts nontrivially on
$b_i$ points. A short root acts nontrivially, since these
generate. In a suitable basis place it in the first-row
shear group of $\SL_s(k)$ on the full space or on the
first half of the hyperbolic pairs, with $s\ge r_j/3$.
As in \lemref{lem:liftcycle}, every nontrivial character
of that row must occur in the complex permutation module.
Thus
\[
                   b_i\ge |k|^{s-1}-1\ge2^{\gamma m}.
\]
No identification of the quotient as an abstract simple
group is required.

\lead{Removing the translations simultaneously}
Fix one point $z_i$ in each block set. Start with $D=\varnothing$
and use
\[
                  U_D=U\cap\bigcap_{i\in D}\ker(H\to B_i).
\]
Whenever $U_D$ acts nontrivially on some $\Delta_i$, add
that $i$ to $D$. Its image before the addition is transitive
by normality in $H$ and lies in the regular $A_i$, so it
is all of $A_i$. Thus $U$ is transitive on the product of
the selected block sets at every step. Match the previously
selected points, then use $U_D$ to match the new point.
Regularity makes $U_D$ exactly the stabilizer of the selected
tuple in $U$. At termination it is the intersection for
\emph{all} coordinates in \eqref{eq:axeskernel}.

Let $H_*=(H^\circ)_{z_D}$. Transitivity gives
$U H_*=H^\circ$, hence $\rho(H_*)=E$, and
\[
          [H^\circ:H_*]=[U:U_D]=\prod_{i\in D}b_i\le q .
\]
Indeed the projection of $\calB$ to this product is nonempty
and $U$-invariant, hence surjective. For empty $D$ the product
is one. Every $N_*$-orbit is in one block, proving
\eqref{eq:axeskernel} by equal block sizes.

It matters which coordinates are selected. In two copies of
the same affine action, fixing zero in one and a nonzero
vector in the other can lose linear parts that move the
vector. The construction selects just one of these coordinates.

\lead{The length of the linear action}
For $\iota_j$ take the special linear group over the prime
field on \emph{all} indices in a general linear factor, or
on all first-half hyperbolic indices for a form, with the
inverse adjoint on the second half. Its image is in $E_j$
by the shears. Thus $\kappa m/3\le n_j\le M$. Use the
standard paired supports in those indices.

We must bound the orbit of a potentially long ordered list.
In each factor take the group on the complementary indices
over the entire natural field $k$, fixing the deleted frame
and any residual anisotropic space. Use the special linear
group in the general linear case and the elementary group
on the hyperbolic complement for forms. In the symplectic
case in characteristic two use the \emph{orthogonal} elementary
group for the refinement with the standard basis singular.
It contains the indicated special linear action. The full
symplectic group need not fix this refinement. The index
of this subgroup in $E_j$ is $2^{O_{\kappa,w_0}(m)}$ by
counting frames, refinements and the elementary index as in
\eqref{eq:framedata}.

Fix a listed $\omega$. In this remaining group its stabilizer
has index at most $|\Omega|\le 2^{O(m)}$ and contains the
prime-field special linear group on all the remaining indices
or their first half. We claim that it contains the entire
chosen remaining group. Split the remaining indices into
two nearly equal sets $A,B$. Take rectangular shears from
$B$ to $A$, with the inverse adjoint on partners when required.
For a form also take the two off-diagonal families joining
first halves to second halves and conversely. In each case
one arbitrary $A$-by-$B$ matrix over $k$ specifies a member
of an additive group. The other rectangle, when present,
is determined by the form. These groups are obtained by
multiplying the corresponding coordinate roots with indices
in opposite sets. The source and range indices in each
rectangle are disjoint from those needed for nonzero products
of the off-identity terms.

The intersection with the stabilizer is a prime-field subspace
invariant under left and right special linear actions on the
two sets, possibly inverse-transposed. Differences with the
identity give off-diagonal matrix units, and products give
all units. In particular one can isolate a single entry and
move it to any position. Hence the intersection consists of
all rectangles with entries in a common prime-field subspace
$D'\le k$. If $D'\ne k$, its index is at least
$p^{|A||B|}=p^{\Omega_\kappa(m^2)}$, impossible. Thus all the
rectangles are present. Signed determinant-one permutations
over the prime field give all pairs of different indices.
By \lemref{lem:coordinate} or ordinary elementary generation,
the claim follows.

The remaining group is the same for every $\omega$. Multiply
the factor indices and $[H:H_*]$ only once to bound the
orbit of $W_*$. Since $H_W$ stabilizes the ordered list
entry by entry, its orbit on a name lies in that name's
listed subset. The same size bound applies after transporting
the list by any element of $H$, even outside $H_*$. This
gives \eqref{eq:axisbound}, including singleton coordinates.

Compute $H^\circ$ by the bounded quotient in \eqref{eq:axeslarge}.
All other kernels, block systems and point stabilizers are
obtained by \secref{sec:permutation}. A lift under $\tau$ of
each required generator suffices to read the action on
$\Omega$. Enumerate the ordered-list orbit by the generators
of $H$, storing transporters. None of this requires enumeration
of $E$. This proves the construction bound.
\end{proof}

\subsection{Entering a window computation}\label{sec:windowentry}

Process fixed table kinds separately. Remove unused parts
and split by orbits of the actual tuples of names under the
current matrix group. On each successful comparison use the
full target stabilizer and translate the remaining source
by an actual representative. Within one tuple of names keep
all the index layers. Missing positions can be padded by one
new symbol outside the current invariant domain. We never
require an arbitrary subbatch to be invariant under a group
that might still move it elsewhere.

An empty task is finished. With just one tuple of names,
issue the task to the outer program. In an ordinary task
retain the current action on $J$ and project onto each actual
coordinate. In a direction task the new budget
$s|\calD_\lambda|$ is at most $2t^\flat$. In the separate
nonconstant-line problem one line is solved directly.
For a transitive batch with $q>1$, use \thmref{thm:structure}
once as above. There are three possibilities.
\begin{enumerate}
\item If a proper restriction $H_1<H$ is returned, try
every right coset $H_1c$, translating by an actual lift of
$c$ and passing to the full inverse image of $H_1$. Retain
the original names. Split again by orbits as needed.
\item In \eqref{eq:smallaxis} choose one such coordinate.
For every element of $B_i$ use a lift to translate the
source, then pass to the kernel of that top action and
process by the now fixed top blocks. There are $q/b_i$
tuples in each batch before any further splitting, by
transitivity before this step.
\item In \eqref{eq:axisbound} construct the windows and
check coverage of all active points. Work in the original
$H$. The subgroup $H_*$ serves to construct the list. We
do not branch on $H/H_*$.
\end{enumerate}
Cases (i) and (ii) merge complete comparisons by
\eqref{eq:cover}. Restricting to a matrix preimage preserves
$K$, and the completed batches impose only their original
visible relations in $K$, one condition at a time. The
unprocessed parts can be hidden when passing to a smaller
image. Failure to meet a required dimension condition or
to obtain the indicated quotient, coverage or progress gives
$\abort$ on an arbitrary trial. If desired one can explicitly
check each consecutive decrease in an orbit or group order.
Case (iii) uses \secref{sec:lines} for nonconstant lines and
Sections~\ref{sec:pairtable}--\ref{sec:orbitglue} for the other
tables, with the root computations of \secref{sec:computeroots}.
\secref{sec:partcost} bounds the cost of all three cases.

\section{When nonconstant colors determine the translations}
\label{sec:lines}

For \thmref{thm:lines}, once $h$ is specified the required
translation on each line is unique if it exists. Indeed the
difference of two shifts matching the same nonconstant
coloring would be a nonzero period in a prime cyclic group.
Find the shift by testing the $s$ possibilities. This argument
uses full lines. On a three-point line with colors $(A,A,B)$,
testing only the first position against the same coloring
would admit shifts zero and one.

For fixed $h$ the shifts specify a permutation $v$ on $Y$.
With a lift $g_h$, test $v(l_Y(g_h))^{-1}$ for membership
in $l_Y(K)$, taking a preimage on success. The target kernel
is $K\cap\ker l_Y$ since any translation preserving a
nonconstant target line is zero. Thus the problem reduces
to computing a candidate coset of parameters on which the
verification of \eqref{eq:verify} can succeed.

\lead{Only depth zero is needed}
Use \secref{sec:windowentry}, with separate choices for
this problem. One line can be solved by specifying the
required images of all its points. At a window step require
\begin{equation}\label{eq:linecoset}
         C_{01}=\{h:R_{Y_W}^{01}(h)\ne\varnothing
                                      \text{ for all }W\}.
\end{equation}
Here $0,1$ indicate the two endpoints. The condition is
necessary. For sufficiently large $m$ at a suitable fixed
width it is also sufficient. Indeed the windows cover all
lines. The required shifts in all the windows therefore
give the same global permutation $v$ by uniqueness on each
line. It is realized at parameter $h$ on every window.
Apply \thmref{thm:uniformextension}(ii) to realize it
globally. Its colors match on every line.

Compute projected arrows between every ordered pair of
endpoint-window objects. For $W\to W'$ take a lift of
$h_0$ with $h_0W=W'$ to translate the source. In
$\pi^{-1}H_{W'}$ compare the line task on $Y_{W'}$
recursively, take the full preimage after any projection,
project to matrices and multiply on the right by $h_0$.
An empty window needs only the matching of its name.
Use \eqref{eq:formalobjects} on these depth-zero arrows to
obtain \eqref{eq:linecoset}. There are at most $4|\calW|^2$
window calls. Restrictions to previously solved batches
impose just visible unary conditions in the kernel, and
unused lines can be hidden.

An empty parameter set proves emptiness on any trial.
For a coset $H_1h_1$, possibly all of $H$, verify a lift at
$h_1$ between inputs and lifts of generators of $H_1$
on the target. Use the entire target kernel above. Failure
means $\abort$, and success gives \eqref{eq:verify}.
This step has no continuation at the old scale. The cost
is included in \secref{sec:partcost}.

\begin{example}[Coverage by single lines does not suffice]\label{ex:singlelines}
Let $m\ge3$. Over each nonzero vector $\lambda$ of $V=\FF_2^m$
put a line $Y_\lambda=\{\lambda\}\times\FF_2$. Take the group of maps
\[
                  (\lambda,z)\mapsto(h\lambda,z+\ell(\lambda)),
                \qquad h\in\SL_m(2),\quad \ell\in V^* .
\]
The identity cover gives a source with tests on at most three
points. Indeed, a permutation passing the one-point kernel tests
translates each $Y_\lambda$ by a bit $a_\lambda$. Testing the
zeros on the lines named by distinct $\lambda,\mu$ and their sum
forces $a_{\lambda+\mu}=a_\lambda+a_\mu$. With $a_0=0$ this
defines a linear functional.

Take $H_*=H=T=\SL_m(2)$ with both maps in \eqref{eq:windowdata}
equal to the identity. For a width-one support $P=(X,Y')$,
$S_P$ acts as $\SL_{m-1}(2)$ on the complement of $X$ annihilated
by $Y'$. Since $m-1\ge2$, it fixes no nonzero vector there.
Thus the unique nonzero vector in $X$ is the only fixed name,
and each standard window of width one consists of a single line.

Compare $X_0(\lambda,z)=z$ with $X_1(\lambda,z)=z+1$. For any
fixed $h$, matching on $Y_\lambda$ requires only $\ell(\lambda)=1$.
Such a functional exists for each $\lambda$ separately. These
local maps survive \eqref{eq:rootswindow} at every depth since
we can reuse the same map on a repeated line and distinct lines
are disjoint. Yet for distinct names $\lambda,\mu$, the two
required flips force $\ell(\lambda+\mu)=1+1=0$, contradicting
the required flip on the third line. Thus no global lift exists.

The dimension restriction matters. For $m=2$ the group
$S_P=\SL_1(2)$ is trivial, so one window contains all three
lines and detects the contradiction at depth zero. For $m=1$
the flip on the sole line has a global lift.
\end{example}

\section{Computing the root cosets}\label{sec:computeroots}

The remaining algorithmic problem is to impose all the
existential conditions in \eqref{eq:rootswindow} at once.
Different children may have different witnesses, but their
intersections must agree with one common root. We first
give the interface that performs this operation.

\subsection{One comparison for each pair of values}
\label{sec:sampleinterface}

Let $\pi:G\onto H$, $K=\ker\pi$, and suppose the whole
set $Y$ and the matrices are jointly faithful as before.
Let $I$ be an $H$-set with $\log(2+|I|)=O(m)$. Two sections
$x,y$ assign to each $i\in I$ a value $x_i,y_i$ in a set
$X_i$ with the label included. Elements of $G$ transport
these sets by their matrix action on $I$. We call the
occurring values samples. The value sets need not be
explicit. For every ordered pair, including on the same side,
we are given the exact coset or emptiness
\begin{equation}\label{eq:singlemovements}
 C(u_i,v_j)=\{g\in G:(\pi g)i=j,\ gu_i=v_j\},
                    \qquad u,v\in\{x,y\},\quad i,j\in I .
\end{equation}
Assume in addition that
\begin{equation}\label{eq:singlesources}
       G,\qquad G_{x_i},\qquad G_{y_i}\quad(i\in I)
\end{equation}
have sources on the \emph{entire} $Y$ with respect to their
own matrix images, with common fixed bounds. This is stronger
than a condition on the points read by each individual sample.

\begin{theorem}[Combining implicit samples]\label{thm:sample}
Under the bounds of \thmref{thm:parts}, with
\eqref{eq:singlemovements} and \eqref{eq:singlesources},
find all $g$ with $gx_i=y_{(\pi g)i}$ for every $i$.
This reduces deterministically to at most $2^{O(m)}$ ordinary
or direction comparisons on named parts, with direct bit
cost $2^{O(m^{127/64})}(1+I_{\rm bit})^{O(1)}$ for explicit
input bit length $I_{\rm bit}$. Each ordinary comparison uses
at most $142$ actual coordinates, with an explicit moving
matrix index as in \eqref{eq:indexed}. Each direction
comparison uses whole parts as in \eqref{eq:direction}.
All have fixed new data and source bounds, a subgroup of the
incoming matrix group, and no increase in $a(G)$, maximum
active name orbit or $t^\flat$.
\end{theorem}

The theorem is a reduction, proved in
\secref{sec:samples}--\secref{sec:samplecost}. Its outgoing
comparisons are made \emph{inside} a selected window, which
will justify the recursion in \secref{sec:partcost}. We
now describe the root computations using it.

\subsection{The first depth-zero computation}\label{sec:zerochild}

For each ordered pair of endpoint-window objects require
$hW=W'$ on the actual matrix action. If possible take one
lift to move the source onto the target window. Use the
joint image on $Y_{W'}$ and the matrices of the full
preimage of $H_{W'}$. This is the main group for the
calculation. Separate a fixed table kind into samples by
tuples of part names. In a direction table use labels
$(\lambda,i)$ for each slice of a part at $i\in I_0$.
In the ordinary case the value is the \emph{whole} table
under the name tuple, with all index layers together.
Pad outside the invariant domain if necessary. The initial
mark of \eqref{eq:addedmark} is automatic for actual maps.

For each single comparison first specify the correspondence
of the labels under the matrix, including the slice index
in a direction task. Translate by a lift of one admissible
element. Each corresponding part or slice is now fixed
setwise. In an ordinary task each part has size at most
$t^\flat$. A slice has size $s|\calD_\lambda|\le2t^\flat$.
Issue one ordinary request to the outer program. Keep every
ordinary $j$-layer, translating it by the matrix as well.
The direction slice uses an ordinary request without an
extra index. Take the full preimage in the main group,
restoring the representative. If there were no positions
to test, keep every admissible element.

This gives \eqref{eq:singlemovements} without losing the
action elsewhere in the main window. At matrix one a
single-value stabilizer needs just preservation of the
original table on the given parts, at each fixed index.
These are visible relations of arity at most $D_1$, so
\lemref{lem:sourcerules} supplies \eqref{eq:singlesources}
with the same bound for arbitrarily many layers. Apply
\thmref{thm:sample}, undo the initial transport and obtain
all roots at depth zero. Keep the joint image even if the
domain contains no complete position.

\subsection{Adding a level}\label{sec:deepchild}

For a main depth-zero arrow $x$ from $i=(X_i,W_i)$ to
$j=(X_j,W_j)$, use every outside window $V$ as a sample label.
For a single comparison of this label to $V'$, require a
root $y$ of the preceding depth from $(X_i,V)$ to $(X_j,V')$
with the same matrix $h$ and
\begin{equation}\label{eq:actualintersection}
       hW_i=W_j,\quad hV=V',\quad
             x|_{Y_{W_i}\cap Y_V}=y|_{Y_{W_i}\cap Y_V}.
\end{equation}
Start in the original coordinates. Intersect the matrix
cosets by \thmref{thm:matrix}(ii). Take the full paired
preimage with equal matrices and one paired representative,
using \secref{sec:permutation}. If the matrix intersection
is empty this single comparison is empty. If the point
intersection is empty, the parameter conditions suffice.

For common ordinary parts compare the graph of equality
between their two copies by an ordinary two-coordinate table.
As usual translate the source relation by the paired
representative. Use the full preimage after solving in the
joint image. For common direction parts we have two steps.
\begin{enumerate}
\item Match the two actions on $\calD_\lambda\times\FF_s^\times$.
These are exactly the actions on nonzero differences of
points of the same line, recording the direction and slope.
The comparison is an ordinary equality test, on sets of
size $(s-1)|\calD_\lambda|$.
\item After equality of these actions, the common direction
and slope induce an action on the actual difference of the
two scalar entries, \emph{including zero}. It is
\[
 (d,i,z)\longmapsto
       (gd,(\pi g)i,\alpha_{g,d}z+c^{(1)}_{g,d,i}-c^{(2)}_{g,d,i}).
\]
Compare the zero sections by a direction task on full parts.
Use the composite paired representative from the original
source through step (i) to transport the source zero section.
It may now be nonzero. A representative matching only the
matrices need not even act on the differences. Matching the
transported section is exactly the remaining equality of
translations.
\end{enumerate}
Both differences have defining ternary graphs. The second
one is introduced only after the first condition has been
imposed. This order makes the defining relation equivariant
for the group to which we apply the source rule. The size
$t^\flat$ does not increase.

Project the comparison to the main group. We need the
single-value hypotheses for this group even when the previous
root came from a projected witness tree. We verify both
the interpretation of the values and the sources.

\lead{Why these are single-value transporters}
The projected sets form a groupoid on the pairs of main
object and outside window. Identities and inverses follow
from those for the two roots. For composition, an intermediate
main arrow transports the entire intersection onto the
intermediate one, so its two outside witnesses compose
there. Within a connected component of main depth-zero
objects choose depth-zero identifications $a_i$ into one
main target. Empty main arrows need no further work.
Move outside labels by the matrices of the identifications.
The single-comparison sets $C_{ij}$ in original coordinates
become $a_j C_{ij}a_i^{-1}$, with the outside labels
understood. Apply the construction \eqref{eq:formalobjects}
with the common actual main group in place of $H$ and
outside windows as labels. It realizes exactly these cosets
as single-value transporters, because the label of a class
is determined by the matrix of its representative. This
argument does not require the $a_i$ to have outside witnesses.
Using the stabilizer of the chosen main target to filter
$V,V'$ before changing coordinates could have discarded
valid original comparisons.

\lead{Why the sources hold on the whole main set}
For a same-endpoint tree take one independent copy of the
original cover at each node, with a common matrix permuting
nodes according to their window names. More explicitly, a
node is specified by its path of window labels. At each
path take a lift with the prescribed matrix, multiplying
components along the induced permutation of paths. The
kernel at matrix one before imposing relations is the
product of the old matrix kernels. Require all original
colors on the respective node domains, the current pair
table and equality along each edge on its full intersection.
At matrix one the paths and every table index are fixed.
These are relations on visible copies of arity at most
$D_1$ or two. Project to the root and matrix, hiding the
unused points. This yields exactly the root group because
each root value has a witness on the whole finite tree.
Old invisible normal groups can be taken in product over
the copies. A point orbit increases by a factor at most
$(1+|\calW|)^{d+2}$ from the possible paths. At every pair
update rebuild this description from the original cover
and the current table. The factor is incurred only once.

For the single stabilizer in \eqref{eq:actualintersection}
take the fiber product with common matrix, then impose
equality of the copies on the visible intersection and
project onto the main copy and the matrix. The matrix-one
kernel was an independent product before equality, and the
equality is binary. By \lemref{lem:sourcerules} this proves
\eqref{eq:singlesources}. Transporting the identifications
also transports the sources. Now \thmref{thm:sample} gives
precisely the required next depth of \eqref{eq:rootswindow}
when we undo those identifications.

\subsection{Updating depth zero without a new index task}
\label{sec:renewroot}

After each completed depth perform \eqref{eq:commonparameter}.
If all depths through $d+1$ pass and \eqref{eq:pairclass}
refines strictly, the next depth-zero arrow sets can be
recovered using the old deep roots. For $i=(X,W),j=(X',W')$
write $\calM_{ij}^{d+1}$ for the full old arrow set with
matrices retained and $\calR^+_{ij}$ for the new depth-zero
arrow set. Let $N_j^+$ be the matrix-one kernel of the
new target group at $j$. Then
\begin{equation}\label{eq:renewroot}
                         \calR^+_{ij}=N_j^+\,\calM_{ij}^{d+1}.
\end{equation}
Every old deep arrow preserves the new marks on its domain,
since we can use that very arrow and window in
\eqref{eq:pairaction}. Conversely for $x\in\calR^+_{ij}$
with matrix $h$, take an old deep arrow $y$ with matrix
$h$ between these objects. It exists by the common checks.
Then $xy^{-1}\in N_j^+$. If the window names cannot be
matched both sides are empty.

Compute $N_j^+$ in the old depth-zero group at matrix one
by preserving the new marks on each contained $\Delta^2$
successively. This is enough because old names follow from
the new. Each $\Delta$ lies inside a part, and in the
direction case also inside one slice, because $K$ fixes
the index. Issue a binary ordinary request to the outer
program with fixed names and size at most $2t^\flat$,
then take the full preimage. At each stage the remaining
group is the image of the original kernel preserving the
visible conditions processed so far. Thus it has the
required source. There are at most
$2|\calW||K\backslash Y|$ such requests per update.

Use the generators of $N_j^+$ and $\calM_{jj}^{d+1}$ for
the new target group and any old deep representative for
a nonempty comparison, as in \eqref{eq:renewroot}. Both
sets must be for the very same object with the matrices
retained. This recovers only depth zero. Recompute the
other depths with the new table.

\lead{Direct work and calls at a window}
In a fixed trial $\calW$, the original positions, the
explicit actions and all the updated tables have size
$2^{O_\Lambda(m)}$ by \eqref{eq:axisbound} and
\eqref{eq:pairrounds}. There are at most that many
recomputations, levels, ordered pairs and single-value
comparisons in total. A previous tree root used in a new
calculation is an already compressed answer. Its earlier
calls are not made again for each use. With \thmref{thm:sample}
and \thmref{thm:matrix} this costs $2^{O_\Lambda(m^{127/64})}$
direct bit operations and issues $2^{O_\Lambda(m)}$ calls.
The original-color and kernel pair requests just described
are terminal for this internal computation. The other
calls on parts use the current main window, with its already
reduced maximum orbit in \eqref{eq:axisbound}. Outside window
labels and sample indices do not become active part names.
Groups used in the comparisons so far are subgroups, images
or subgroups of products of previous groups, so \eqref{eq:asection}
bounds their alternating sections. The proof of
\thmref{thm:sample} checks the same properties for its
remaining constructions.

\section{Combining samples without listing their possible values}
\label{sec:samples}

Here we prove \thmref{thm:sample}. We will make a single chain
of sample problems. Each link either passes to a quotient
or imposes a necessary table that strictly reduces the
kernel. The child comparisons of named colors will be counted
separately. In the nonabelian step we need a short witness
against a subgroup which need not be normal. This is the
only use of a theorem on six-closures.

\subsection{Detecting a product of simple groups}\label{sec:142}

For $P\le\Sym(Y)$ let
\[
            P^{[b]}=\{g\in\Sym(Y):gz\in Pz\quad(z\in Y^b)\}.
\]
This is the group preserving every $P$-invariant subset of
$Y^b$ separately. Use ordered tuples, allowing repetitions.

\begin{lemma}\label{lem:142}
Let $S=\prod_j T_j\triangleleft M\le\Sym(Y)$ be a product
of nonabelian finite simple groups. For $P\le M$,
\[
                   Sz\subseteq Pz\quad(z\in Y^{\le142})
                          \quad\Longrightarrow\quad S\le P .
\]
\end{lemma}
\begin{proof}
Write $M_j$ for the normalizer of $T_j$ in $M$, and
$\lambda_j:M_j\to\Aut T_j$ for conjugation. Identify $T_j$
with its inner group.

\lead{Four positions identifying a factor}
In a nontrivial $T_j$-orbit $\Omega$ take
\[
                     d=(u,au,bu,abu),\qquad abu\ne bau,
                              \quad a,b\in T_j .
\]
Such a tuple exists by faithfulness of this orbit action
and noncommutativity. Another factor cannot give the same
marker via $c,e$, since then $bau=bcu=cbu=ceu=abu$.
Thus the marker determines the factor and $M_d\le M_j$.
Moreover $\lambda_j(M_d)$ cannot contain all inner
automorphisms. If $(T_j)_u\ne1$, its normalizer does not
contain all inners by simplicity. If $(T_j)_u=1$ the action
on this orbit is regular and fixing $u,au$ forces the
induced automorphism to fix $a\ne1$.

\lead{Six positions on a primitive quotient}
Suppose $Q\le M$ can simulate each element of $T_j$ on
$d$ together with any ordered six-tuple from $\Omega$.
We claim $\lambda_j(Q\cap M_j)\ge T_j$. Put
\[
             Q_0=Q\cap M_j\cap M_{\{\Omega\}},\qquad B=T_j Q_0 ,
\]
where the braces denote setwise stabilization. A simulator
$q$ for $t\in T_j$ has $t^{-1}q\in M_d$, so normalizes
the factor, and sends $u$ into $\Omega$. Hence $q\in Q_0$.
For every $y\in\Omega^6$ we have $T_j y\subseteq Q_0 y$,
thus $By=Q_0y$ since $Q_0$ normalizes $T_j$.

Take a nontrivial primitive block quotient $\Delta$ of
this transitive $B$-action and write $\varpi$ for the image
map. Lift a tuple of blocks by choosing one point in each
entry, apply the orbit assertion, and project. Then
$\varpi(Q_0)$ and $\varpi(B)$ have equal six-tuple orbits.
In particular they have equal orbits on ordered pairs by
repetition. Transitivity and invariant equivalence relations
are determined by these pair orbits, so both images are
primitive on the same set.

Praeger and Saxl \cite[Theorem~1]{PS} give
$\Soc(D^{[6]})=\Soc(D)$ for a finite primitive permutation
group $D$. Apply this to the two \emph{images on $\Delta$}.
They have identical six-closures, hence identical socles
inside $\Sym(\Delta)$. The simple group $T_j$ is transitive
on the nontrivial $\Delta$, so $\ker\varpi\cap T_j=1$ and
$\varpi(T_j)$ is a minimal nontrivial normal subgroup of
$\varpi(B)$. Consequently
\[
  \varpi(T_j)\le\Soc(\varpi(B))=\Soc(\varpi(Q_0))\le\varpi(Q_0).
\]
For each $t\in T_j$ choose $q\in Q_0$ with $\varpi(q)=\varpi(t)$.
Then $[t^{-1}q,T_j]\le\ker\varpi\cap T_j=1$. Thus the
conjugation by $q$ on the original factor is the required
inner automorphism. This proves the claim.

\lead{The remaining 132 positions}
For any tuple $z$ of length at most 132 take the subgroup
\[
                         Q=\{a\in P\cap M_j:az\in Sz\}.
\]
It is a subgroup because $P$ normalizes $S$. Simulating on
$z,d$ and a six-tuple uses at most 142 positions. The simulator
normalizes the marked factor and belongs to $Q$. The claim
therefore gives $\lambda_j(Q)\ge T_j$ for each $z$.
For the empty tuple it follows that $\lambda_j(P\cap S)$
is normal in $T_j$. If it were trivial, we would have a
well-defined homomorphism
\[
           \psi:S(P\cap M_j)\to\Aut T_j,\qquad
                                  sa\longmapsto\lambda_j(a).
\]
For every $z$ as above and every desired inner action take
$a\in Q$ giving that action and $s\in S$ with $az=sz$.
Then $s^{-1}a$ fixes $z$ and has the required image under
$\psi$. Restricting to the preimage of the inner group
would give a faithful permutation group mapping onto $T_j$
in which the stabilizer of every such tuple still maps onto
$T_j$, contradicting \thmref{thm:witness}. Hence
$P\cap S$ projects onto every factor.

\lead{Separating two linked factors}
By \lemref{lem:subdirect}, if $P\cap S$ is proper, two
factors $j,h$ project together onto the graph of an isomorphism
$\tau:T_j\to T_h$. Thus on $P\cap M_j\cap M_h$ we have
$\lambda_h=\tau\lambda_j\tau^{-1}$ by conjugation of this
graph. Use the marker $d$ for $j$ and put
$D_j=\lambda_j(M_d)$, which does not contain $T_j$.
Take also a marker for $h$ and any corresponding six-tuple.
When we simulate $t\in T_h$ on the combined tuple by $a\in P$,
$t^{-1}a\in M_d$. Since $t$ centralizes $T_j$ this implies
$\lambda_j(a)\in D_j$, even though $t$ need not fix $d$.
Apply the six-position claim to $h$ in the subgroup
$\{a\in P\cap M_j:\lambda_j(a)\in D_j\}$. Its normalizer
of $T_h$ realizes all the inner actions of $T_h$, contrary
to the graph equation. Thus $S\le P$.
\end{proof}

\subsection{Keeping just one quotient problem}\label{sec:onequotient}

If $I=\varnothing$ every element works. If $K=1$, project
\eqref{eq:singlemovements} to $H$, compare the two sections
by \thmref{thm:matrix}(iii) and lift back. Otherwise we will
use a new point action $\bar Y$ with
\[
       q(g)=(g^{\bar Y},\pi g),\qquad
                     \bar G=q(G),\qquad P=\ker q .
\]
Replace each value by its $P$-orbit $\bar u_i=P u_i$.
Then
\begin{align}
 \bar C(\bar u_i,\bar v_j)&=q C(u_i,v_j),                    \label{eq:projectsample}\\
 q^{-1}\Iso_{\bar G}(\bar x,\bar y)
               &=\{g:gx_i\in P y_{(\pi g)i}\ \forall i\}.  \label{eq:sampleleft}
\end{align}
Indeed an element matching one orbit can be corrected by
left multiplication by one member of $P$ for that item.
The second equality still allows \emph{different} corrections
for different items. Each projected single stabilizer is
the image of the corresponding old stabilizer. Composing
the cover with the projection preserves the full preimage
of the matrix kernel. For each construction we verify the
source on the new points before hiding old ones.

\lead{Starting with directions}
Use $\bar Y_\lambda=\calD_\lambda\times\FF_s^\times$ for a
part of \eqref{eq:direction}. These points record the
direction and slope, determined by the ternary graph of
nonzero differences of two points with the same $d,i$.
Every new point occurs. The kernel $P$ acts by translation
on every line $\Delta=(d,i)$ and can be trivial. Pass once
to this ordinary sample problem by \eqref{eq:projectsample}.
We describe the return below.

\lead{Starting with ordinary points}
Start with $S=1$. While $C_K(S)\ne1$, take a minimal
nontrivial $G$-normal subgroup in it, as in
\secref{sec:permutation}. If elementary abelian, use the
next paragraph. Otherwise it is a direct product of nonabelian
simple groups centralizing $S$ and intersecting it trivially,
since $S$ is centerless. Adjoin it to $S$. Find factors
by minimal normal subgroups of the product itself and
conjugation. The intersections and centralizers here all
satisfy the normalization requirement. If no elementary
abelian subgroup is found we have
\begin{equation}\label{eq:selfcentralizing}
              1\ne S=\prod_j T_j\triangleleft G,\qquad
                            S\le K,\qquad C_K(S)=1 .
\end{equation}

For $1\ne A\le K$ elementary abelian, normal in $G$, let
$\Delta$ run over its orbits within each part, including
singletons. Each $\Delta$ is a torsor for the regular
translation group $E_\Delta=A^\Delta$ over some $\FF_r$.
Take the orbit name and all its nonzero differences. This
uses $1+|E_\Delta|-1=|\Delta|$ points. Membership and the
ternary difference graph determine their actions. The new
ordinary action specifies the orbit transport and linear
part $L_{g,\Delta}$. Here $P$ contains $A$ and acts by
translation on each $\Delta$. Choose a basis from independent
translation images. In the preceding direction case set
$E_\Delta=\FF_s$, with the given scalar slope as the linear
part.

In both translation cases we have an equivariant injective
group homomorphism
\begin{equation}\label{eq:transread}
 \begin{gathered}
      P\into\bigoplus_\Delta E_\Delta,\qquad
                b\mapsto(\rho_\Delta(b))_\Delta,\\
      \rho_{g\Delta}(g b g^{-1})=L_{g,\Delta}\rho_\Delta(b).
 \end{gathered}
\end{equation}
Indeed translations add under composition and conjugate by
the linear part, and joint faithfulness with the matrices
gives injectivity. The determining relations apply equally
to the groups in \eqref{eq:singlesources}. We use just one
child sample problem, then \secref{sec:translationreturn}
to recover the translations.

\subsection{When every sample is fixed by the simple factors}
\label{sec:outerclasses}

In \eqref{eq:selfcentralizing} first test whether $S$ fixes
all target values, using \eqref{eq:singlemovements}. If so
but some source value moves, normality proves emptiness.
If both sides are fixed, we give a quotient with $P=S$.
The case of a moving target value is handled in
\secref{sec:movingvalue}.

The kernel of the point action of $G$ has trivial intersection
with $S$ by joint faithfulness and $S\le K$. These two normal
subgroups centralize each other. Thus the point action already
determines transport of the factors and the conjugation
isomorphisms between them. In each orbit of factors choose
one $j_0$. At $j$ take the set $O_j$ of isomorphisms
$T_{j_0}\to T_j$ induced by $G$, modulo postcomposition by
inner automorphisms of $T_j$. Transport by postcomposition
is well defined. Under each part name put one copy of $O_j$
for each factor acting nontrivially on that part. Omit a name
if it receives no points. The surviving names are invariant
as a set, and we retain the entire matrix coordinate. If $k\in K$
fixes these points, it fixes each factor name and acts by
an inner automorphism on each factor. A single element of
$S$ realizes these independent inner actions. The difference
lies in $C_K(S)=1$, hence $k\in S$. Conversely $S$ fixes
all these classes. Therefore $P=S$. In \eqref{eq:sampleleft}
the values are already fixed by $P$, so pull the entire
answer back without any further correction.

\lead{The new parts fit}
For any $S$-invariant set $X$ we have
\begin{equation}\label{eq:outerclasscount}
 |O_j|\le|\Out T_j|<\mu(T_j),\qquad
          \sum_{j:T_j\text{ acts nontrivially on }X}\mu(T_j)\le |X|.
\end{equation}
The first inequality uses \lemref{lem:outerdegree}. For
the second work on one orbit, omitting factors acting
trivially. Its stabilizer $B$ contains no whole remaining
factor. Divide the factors into those with proper and full
projections of $B$, denoted by $U,V$ respectively. The
index of the projection to $U$ is at least the product of
the corresponding minimum degrees. The projection to $V$
is a product of diagonals by \lemref{lem:subdirect}.
The intersection of $B$ with the full product on $V$ is
normal in that projection, hence retains some whole diagonal
blocks. The order of $B$ is its projection order on $U$
times the order of this intersection. Each retained block
has length $e\ge2$ and contributes index
$|T|^{e-1}\ge e\mu(T)$ since $|T|\ge2\mu(T)$ by using a
nontrivial proper subgroup. Each omitted factor contributes
$|T|$. Multiplying these bounds dominates the sum of the
minimum degrees, since all nonempty contributions are at
least two. Sum over orbits. This proves \eqref{eq:outerclasscount}
also on each separate part.

\lead{Constructing the points and their source}
The four-point markers from \lemref{lem:142} determine factor
names by relations of arity at most five. To find markers
one may test by pair orbits that some $a$ sends $(u,bu)$
to $(au,abu)$ and some $b$ sends $(u,au)$ to $(bu,bau)$,
requiring $abu\ne bau$ and allowing the last point as an
auxiliary choice during the search. For a factor $T_j$
having nontrivial proper point stabilizers, take as $F_j$
the set of all distinct such stabilizers. A stabilizer
is determined by a factor name and a point. The action
by conjugation is faithful because a nontrivial proper
stabilizer is not normal in a simple group. Otherwise all
nontrivial orbits are regular. Take $F_j=T_j$, with
elements determined by their permutation graphs together
with the factor name. Again conjugation is faithful.
Both constructions have size at most $|Y|$.

The action on $F_j$ intertwines the inner actions. Thus a
transport of this entire set determines the corresponding
isomorphism of factors, since the target inner action is
faithful. To build the $O_j$ by the generators of $G$,
test whether the difference of two transports on the
target $F_j$ lies in the inner action by permutation
membership. This lists only the classes in
\eqref{eq:outerclasscount}.

For each $Q$ in \eqref{eq:singlesources}, $S\le Q$.
In its original cover adjoin these $F_j$ as whole slots
of type (ii), with the old visible points now hidden.
The full preimage of $S$ is normal, fixes the factor
names, gives the full inner actions and becomes invisible
after the quotient. The old short tests still force one
element of $K\cap Q$ on all the old points. They then
determine the factor names and the images on each $F_j$
by the stated relations. Test an outer class point with
its whole slot. The induced factor isomorphism is now
fixed, so its postcomposition on the class is fixed as
well. The part name of the copy follows from membership.
This proves \eqref{eq:shorttest} for the new points, even
if $Q$ realizes fewer isomorphisms than the original $G$.
All groups use the same points constructed in $G$.

\subsection{A table for a sample moved by a simple factor}
\label{sec:movingvalue}

Assume $S$ moves a target sample in \eqref{eq:selfcentralizing}.
The next comparison will impose a necessary condition on
the original sample problem. We compute the condition
\emph{exactly}, then return to the original values in a
strictly smaller kernel.

First keep the labels and replace each value $u_i$ by
$K u_i$. Transport of these orbits factors through $H$.
The exact matrix coset matching $K u_i$ to $K v_j$, including
the labels, is $\pi C(u_i,v_j)$. This is
\eqref{eq:projectsample} with the entire kernel removed.
Use \thmref{thm:matrix}(iii). If empty, reject. Otherwise
write the answer as $H_0 h_*$, choose a lift $g_*$ of $h_*$
and set
\[
              G_0=\pi^{-1}H_0,\qquad
              x'_i=g_*x_{h_*^{-1}i}\in K y_i.
\]
The kernel has not changed. Each $h\in H_0$ sends $K y_i$
to $K y_{hi}$, and all solutions belong to $G_0g_*$.

Put $b=142$, $Z=Y^b$ with repetitions, and take
\begin{equation}\label{eq:orbitindex}
            A_i=K_{y_i},\qquad
            J=\coprod_{i\in I}\{i\}\times(A_i\backslash Z).
\end{equation}
Choose $k_i\in K$ with $k_i y_i=x'_i$ and, for a matrix
$h\in H_0$, choose $c_{h,i}$ with
$\pi c_{h,i}=h,\ c_{h,i} y_i=y_{hi}$. To find $k_i$,
prescribe matrix one in $g_* C(y_i,x_{h_*^{-1}i})$.
For $c_{h,i}$ prescribe $h$ in $C(y_i,y_{hi})$.
Obtain $A_i$ as the matrix kernel of $G_{y_i}$.

There is a well-defined $H_0$-action on $J$ by
\begin{equation}\label{eq:orbitindexaction}
                     h(i,A_i w)=(hi,A_{hi} c_{h,i} w).
\end{equation}
Indeed $c_{h,i} A_i c_{h,i}^{-1}=A_{hi}$ and two choices
differ by left multiplication by a member of $A_{hi}$.
A composite lift is valid for the product matrix and we
can use the identity at one. Only generator images are
listed. Lifts for different $i$ at the same $h$ need not
be realized by any one group element.

Now give the target and translated source the following
Boolean tables on $J\times Z$:
\begin{equation}\label{eq:orbitindicator}
 \begin{aligned}
            B_1((i,O),w)&=\ind{\{O=A_i w\}},\\
            B_0((i,O),w)&=\ind{\{O=A_i k_i^{-1}w\}}.
 \end{aligned}
\end{equation}
Changing $k_i$ by a right factor in $A_i$ does not change
the second table. The size bounds are
$|J|\le |I|\,|Y|^b$ and $|J\times Z|\le |I|\,|Y|^{2b}$.
The index $(i,A_iw)$ describes the joint orbit $K(w,y_i)$
with its label, since two tuples over $y_i$ give the
same joint orbit exactly when they are in the same
$A_i$-orbit. For $x'_i$ first act by $k_i^{-1}$ on both
entries.

\lead{The quantifiers in the table}
Compare \eqref{eq:orbitindicator} by one ordinary indexed
comparison in $G_0$. For $u\in G_0$, $h=\pi u$, each $i,w$
has exactly one index with entry one. Thus the condition is
\[
                  A_{hi}u w=A_{hi}c_{h,i}k_i^{-1}w
                                    \qquad(i\in I,\ w\in Z).
\]
Any solution $u g_*$ of the original problem has $uk_i$ as
a valid $c_{h,i}$. The true target stabilizer preserves
$B_1$. More precisely, on undoing the initial translation,
the computed set consists exactly of $g$ satisfying
\begin{equation}\label{eq:samplequantifiers}
  \forall i,w\quad\exists e\in G:\quad
           \pi e=\pi g,\qquad e x_i=y_{(\pi g)i},\qquad ew=gw .
\end{equation}
Indeed these conditions first imply the orbit match because
$Z$ is nonempty here. Translate the source labels and tuples
by $g_*$, a reversible change of variables in the universal
quantifier. The possible $e$ in the new coordinates with
the given single-value and matrix conditions form
$A_{hi}c_{h,i}k_i^{-1}$, proving the equivalence. In particular
the set after undoing the translation is independent of all
lifts. Transporting the endpoints by $g_0,g_1$ replaces
$g,e$ by $g_1 g g_0^{-1},g_1 e g_0^{-1}$ and $w$ by
$g_0w$, transporting the labels as well. On the target
indices the identification is
$(i,A_iw)\mapsto((\pi g_1)i,(g_1 A_i g_1^{-1})g_1w)$,
which intertwines the conjugated matrix action.

If the table has no solution reject. Otherwise write its
answer in $G_0$ as $Uu_0$, and $a_0=u_0g_*$. Then
\begin{equation}\label{eq:strictsample}
 \begin{gathered}
      \Iso_G(x,y)\subseteq U a_0,\qquad \Stab_G(y)\le U ,\\
      K'=K\cap U=\Stab_K(B_1)
                      =K\cap\bigcap_{i\in I} A_i^{[b]}<K.
 \end{gathered}
\end{equation}
The equality holds because $K$ fixes all indices. If
$S\le K'$, we have $Sw\subseteq A_i w$ for every $i$
and every tuple of length at most 142, by padding with
repetitions. The kernel acts faithfully on $Y$, so
\lemref{lem:142} with $M=K$ gives $S\le A_i$ for every $i$.
This contradicts the moving target assumption. No closure
group has to be constructed.

\begin{example}[An existential variable which cannot be shared]
Take $G=K=S=\Alt(5)^e$ acting on $e>142$ separate five-point
blocks with trivial matrix. Choose a double transposition in
each block, forming $B=C_2^e$, and let $A$ be the subgroup
of even total flip parity. For $b'\in B\setminus A$ take
two labeled copies of $K/A$ and compare $x=(A,A)$ with
$y=(A,b'A)$. A solution would belong to $A\cap b'A$.
Yet the identity satisfies \eqref{eq:samplequantifiers}.
For the second value flip a block missed by $w$.

These actions admit sources with test length seven. For
the main group test the five points of a block. For the
single stabilizers $A$ use hidden pairs numbered $0,\ldots,e$
on which the preceding partial parity acts, with the first
and last pairs fixed. Testing a block and one point of
each adjacent pair forces that block's flip to be the
difference of consecutive partial parities. Summing gives
even total parity. Thus even the source guarantee does
not justify choosing one $e$ for all $i,w$ in
\eqref{eq:samplequantifiers}.
\end{example}

\lead{Rebuilding the single-value cosets}
Set $b_x=a_0,\ b_y=1$ and $u_i^{\rm new}=b_u u_{(\pi b_u)^{-1}i}$.
For each pair first form its old-group coset
\[
             D=b_v C(u_{(\pi b_u)^{-1}i},
                     v_{(\pi b_v)^{-1}j}) b_u^{-1}.
\]
We need $D\cap U$. Ignore empty $D$ and write the rest
as $D=Qd$. Intersect $\pi D$ with $H_0$ by
\thmref{thm:matrix}(ii). If nonempty lift one element of
this intersection from $D$ to obtain $z\in D\cap G_0$.
Then
\[
             D\cap G_0=Q_0z,\qquad Q_0=Q\cap\pi^{-1}H_0 ,
\]
where $Q_0$ is a full preimage in $Q$ after the matrix
intersection $\pi Q\cap H_0$. In $Q_0$ use the restricted
index action \eqref{eq:orbitindexaction} to compare
$z B_1$ to $B_1$. Multiply its answer on the right by $z$.
This gives exactly $D\cap U$ since $U=\Stab_{G_0}(B_1)$.
The transport by $z$ is defined since $z\in G_0$.
Thus the reconstruction uses the same indexed table and
does not invoke general permutation group intersection.

The source for $U$ follows by imposing the target relations
in \eqref{eq:strictsample} within the old kernel. For $Q$
transport its old single-value source, including the
identification of hidden points with the visible action.
Passing to $Q_0$ leaves its matrix kernel unchanged and
\[
        K\cap Q\cap U=(K\cap Q)\cap\Stab_K(B_1).
\]
Within the kernel each index is a fixed relation name and
requires at most $142$ visible points. In the full group
the indices still move by \eqref{eq:orbitindexaction}.
The new main and single stabilizers have sources on all
of $Y$ by \lemref{lem:sourcerules}, using the maximum of
the old bound and 142. Issue just one new sample problem
in $U$ with these values and cosets. Multiply its answer
on the right by $a_0$. This is exact by
\eqref{eq:strictsample}.

\subsection{Recovering every translation by one comparison}
\label{sec:translationreturn}

For the two cases of \eqref{eq:transread}, reject if the
quotient answer is empty. Otherwise let its full preimage
be $Ra$ with
\[
       R=\{g:g y_i\in P y_{(\pi g)i}\ \forall i\},\qquad
               a x_{(\pi a)^{-1}i}=b_i y_i,\quad b_i\in P .
\]
For $P=1$ we are done. In general we have no source guarantee
for $R$ on the old points. Instead use the following group,
writing $gi$ for $(\pi g)i$:
\begin{equation}\label{eq:samplecopies}
 \begin{aligned}
 \calC&=\{(g,(g_i)):g,g_i\in G,\ q(g_i)=q(g),\
                                    g_i y_i=y_{gi}\ \forall i\},\\
 (u,(u_i))(g,(g_i))&=(ug,(u_{gi}g_i)_i),\\
 ((g,(g_i))c)_{gi}&=g c_i g_i^{-1}\qquad(c\in P^I).
 \end{aligned}
\end{equation}
Multiplication is composition on the main set and on copies
indexed by $I$. It preserves the stated constraints. On
$P^I$ the displayed action is well defined by equality of
the $q$ images and composes by direct substitution.
The first projection has image $R$ since each individual
value can be corrected by an element of $P$. Its kernel
is $\prod_i(P\cap G_{y_i})$. Generate it and lift each
generator of $R$ by prescribing its $q$-image in the given
single-value cosets. Likewise find $b_i$ by prescribing
quotient identity in $a C(y_i,x_{(\pi a)^{-1}i})$. All
prescriptions use the paired quotient points and the
natural matrix points.

To send $(b_i)_i$ to the all-identity tuple is to require
$g_i=g b_i$ for each $i$. Then
$g a x_{(\pi a)^{-1}i}=y_{gi}$. Conversely any such $g$
has this choice of $g_i$ in \eqref{eq:samplecopies}.
Project onto the first coordinate and multiply on the right
by $a$ to recover the original answer.

\lead{A source for the action on copies}
Take the main copy of the original points and one further
copy per $i$. The matrix is $\pi g$. Use the original
main cover. In each $\pi R$-orbit on $I$ take a base $i_0$
and choose $u_i$ with $u_i y_{i_0}=y_i$, available by
surjectivity onto $R$. For the action from copy $i$ to
copy $gi$ lift
\[
                           u_{gi}^{-1}g_i u_i
\]
in the cover for $G_{y_{i_0}}$, identifying the copies by
the $u_i$. Taking all such lifts gives a group surjecting
onto $\calC$, since the middle identifications cancel in
multiplication. For each old slot family take the product
of its invisible groups over that orbit of copies. Add to
each copy its quotient points by the original defining
relations.

A permutation passing the kernel tests preserves each copy,
since matrix one fixes the indices. The original sources
give $g\in K$ and $g_i\in K_{y_i}$ realizing the tested
permutations in the respective copies. The local witnesses
are allowed in these larger original groups. The determined
quotient points therefore also have their images prescribed
by these same elements. Test the corresponding quotient
point of the main and $i$th copies together. This forces
equality of their quotient actions at every point. The
matrix is already one in each, giving $q(g_i)=q(g)$.
Thus these elements together realize the permutation by
\eqref{eq:samplecopies}. This establishes the source without
assuming that an arbitrary subgroup of the old group
inherits one.

\lead{Return after an ordinary quotient}
For each nonzero $E_\Delta$ choose a nonzero functional
$\lambda_d$ per line $d$ of $E_\Delta^*$, including $\Delta$
in the direction name. When the inverse dual sends the
line to $d'$, write
$\lambda_{d'}L_{g,\Delta}=\alpha_{g,d}\lambda_d$.
On the following scalar points use the action
\begin{equation}\label{eq:scalarcopies}
     (d,i,z)\longmapsto
       (d',gi,\alpha_{g,d}z+
                      \lambda_{d'}\rho_{g\Delta}(g g_i^{-1})).
\end{equation}
Mark $z=\lambda_d\rho_\Delta(b_i)$ on the source and zero
on the target. By \eqref{eq:transread} and
$g c_i g_i^{-1}=(g c_i g^{-1})(g g_i^{-1})$ these are exactly
the readings of the action in \eqref{eq:samplecopies}.
All the functionals together separate translations, so
one comparison suffices. Under each original part name
we have
\[
   (r-1)|\calD_\lambda|=
       \sum_{\Delta\subseteq Y_\lambda}(|E_\Delta|-1)
                                                     \le |Y_\lambda|.
\]
Omit the names with $\calD_\lambda=\varnothing$ from this
direction comparison, keeping the entire matrix coordinate.
This is equivariant since the action transports dual lines.
If there are no directions there is nothing left to test.

To check the source, take $p$ in the main copy of $\Delta$
and $q_0$ in the $i$th copy. Their image difference is
\[
     gp-g_i q_0=L_{g,\Delta}(p-q_0)+\rho_{g\Delta}(g g_i^{-1}).
\]
For fixed $d,i,z,q_0$ let $p$ run over
$\lambda_d(p-q_0)=z$. Test these two points together
with the scalar point. Once the copies have been realized,
the candidate image of the scalar point represents an
affine hyperplane containing the whole hyperplane given by
\eqref{eq:scalarcopies}. The orbit and copy index are
determined and the dimensions agree, so the hyperplanes
are equal. The kernel of a nonzero functional determines
its dual line and the chosen representative then determines
the scalar. Hence the scalar point image is forced. Take
the joint image on these points and the matrix, retaining
the cover.

\lead{Return after a direction quotient}
Keep direction $d$ and use new indices $(j,i)\in I_0\times I$.
Take the difference of the two copies of each $(d,j)$
scalar. The action on its value is
\[
                  z\longmapsto\alpha_{g,d}z+c_{g,d,j}-c_{g_i,d,j}.
\]
The slopes agree by equality of the quotient images.
This is again the scalar reading of \eqref{eq:samplecopies},
with the source marking the translation of $b_i$ and the
target marking zero. The direction and slope are independent
of both indices. The graph of the difference gives the
source and $t^\flat$ is unchanged. In either return take
the full inverse image of the comparison before projecting
to the first component.

\subsection{The length and cost of the chain}\label{sec:samplecost}

\begin{proof}[Conclusion of the proof of \thmref{thm:sample}]
A direction problem becomes an ordinary one at most once
in the chain. In an ordinary quotient the kernel loses a
nontrivial normal subgroup. In \eqref{eq:strictsample} the
kernel strictly decreases as well. Thus the number of
sample nodes is at most
\begin{equation}\label{eq:samplechain}
           2+\floor{\log |K_{\rm entry}|}
             \le2+\log(|Y_{\rm entry}|!)=2^{O(m)},
\end{equation}
since $K_{\rm entry}$ acts faithfully on the entry points.
Each link issues just one further sample problem. Color
comparisons return full answers and do not branch the sample
chain by number of solutions.

Along the chain the number of actual points is nonincreasing.
Keep the current points, matrices, the $4|I|^2$ cells of
\eqref{eq:singlemovements} and the paired data for adjacent
maps. In particular we never append $J$ from \eqref{eq:orbitindex}
to $Y$ before the next powering. After compression these
data, the tuple orbits, the Boolean tables and the matrix
point actions have bit length $2^{O(m)}$. Each strict
restriction uses one matrix section comparison, one ordinary
indexed comparison, and at most $4|I|^2$ reconstructions,
each with a matrix intersection and at most one more indexed
comparison. All matrix requests use logarithmic sizes
$O(m)$ in \thmref{thm:matrix}.

The temporary group \eqref{eq:samplecopies} has at most
$(1+|I|)|Y|$ original points, and the scalar actions use
at most $2|I|\,|Y|$ points. Their moving indices introduce
no new active part names. The first projection has kernel
the indicated product of subgroups of $G$ and image a
subgroup of $G$. Thus $a$ cannot increase by
\eqref{eq:asection}, and neither can the maximum name orbit
or $t^\flat$. All matrices come from subgroups of the entry
group. On the descending chain bounded-arity relations
force the new point images, with one additional test for
an outer class. Test its point together with the entire
determined slot of type (ii). This costs two entries,
even when the slot has unbounded size. Old layers are
kept separately as hidden points. Individual orbits remain
bounded by $2^{O(m)}$ and the test length uses the maximum
of the old bound and 142. Only the temporary return comparison
replicates hidden orbits by a factor up to $|I|$, and this
replication is used once per such comparison, never multiplied
along \eqref{eq:samplechain}. Thus the claimed fixed new
bounds apply. Summing the direct costs and number of issued
comparisons over \eqref{eq:samplechain} proves the theorem.
\end{proof}

\section{Total cost of the window computations}\label{sec:partcost}

\begin{proof}[Proof of Theorems~\ref{thm:parts} and~\ref{thm:lines}]
It remains to bound the internal calls through all changes
of table. A node is a task on named parts or on nonconstant
lines. A request to the outer algorithm is a terminal
child for this count. Calls to \thmref{thm:matrix} are
charged as direct work, with their internal temporary
representations never passed on. Every invocation of
\thmref{thm:structure} for selecting windows uses the
\emph{same entry representation} \eqref{eq:fixedmatrix},
even across the comparisons issued by \thmref{thm:sample}.

\lead{Why the calls are well founded}
After each restriction to a matrix subgroup we use its
full preimage and translate by an actual lift. After any
completed batch the matrices of the exact target stabilizer
again form a subgroup. Even in the product comparisons
the matrices have already been matched. More explicitly,
the root calculation uses the common matrix in
\eqref{eq:actualintersection}, the sample quotient retains
the entire matrix, \eqref{eq:strictsample} restricts its
image and \eqref{eq:samplecopies} retains just the main
matrix. Every internal child therefore uses a subgroup in
the same representation. Sibling calls may use different
groups, and each cost path enters just one of them.

Call an edge into a comparison inside a selected window a
window edge, including any such comparison issued on the
sample chain. Every such child still uses the main window's
parts or images under the restricted action, with any fixed
copies kept distinct. It has maximum active name orbit
at most $\max(1,b2^{-\gamma m})$ by \eqref{eq:axisbound}
and \thmref{thm:sample}. A request with fixed name tuple
ends the path. A nonempty proper parameter answer in
\eqref{eq:commonparameter} gives one continuation on the
old task, with a strictly smaller matrix group. Other edges
cannot increase the maximum orbit. Thus for entry orbit
bound $2^{Cm}$ there are at most
\begin{equation}\label{eq:numberwindows}
                         J_0=1+\ceil{8C/\kappa}
\end{equation}
window edges on a path. Once all names are fixed, each batch
has just one tuple. Between window edges a nontrivial
splitting reduces the number of active name tuples, and
each restriction or continuation strictly reduces the matrix
order. This proves termination and a depth bound
$2^{O_\Lambda(m)}$ since $\log|H_{\rm entry}|=O_\Lambda(m^2)$.
Operations completed in sequence with previously compressed
answers count as separate children. A call is charged for
its direct work and the sum of the costs of the children
it actually issues.

\lead{Choosing a fixed table}
Choose $\kappa$ before the widths and depths, so that
\eqref{eq:numberwindows} is already fixed. For each possible
number of previous window edges use the bounds at the start
of that stage. The ranks in \eqref{eq:axeskernel} give
$n_j\ge\kappa m/3$ and bounded field sizes. Obtain the
single-name bound $t$, then take $r_0\ge t$ in
\thmref{thm:uniformextension} and choose
$w_0\ge\max(u_*,2D_1t)$ and $d\ge d_*$. Use the bounds
from \secref{sec:computeroots} and \thmref{thm:sample}
for the next stage. On the line problem use its own
$\kappa$ and only the widths needed in \secref{sec:lines}.
The continuation retains the original task, so it does
not cause another increase in the data bounds. The entry
constant $C$ in \eqref{eq:numberwindows} concerns actual
name orbit lengths, which never increase even when other
data constants do. A finite maximum now suffices for the
dimension thresholds. This justifies the order of choices
in \secref{sec:table}.

\lead{Restrictions on the matrix group}
Divide mass equally among all cosets at a restriction of
\thmref{thm:structure}. The logarithm of the reciprocal
mass factor from \emph{all such edges on the path} is
at most
\begin{equation}\label{eq:axescharge}
        \sum_{\rm restrictions}\log[H:H_1]
         \le A_0\kappa M^2+48A_0 M^2D^2/C_{\rm alg}.
\end{equation}
Here $D=\floor{M^{1/64}}$ and $C_{\rm alg}=\floor{M^{3/64}}$
as in \eqref{eq:fixedmatrix}. This is \eqref{eq:structcharge}
with $a=\kappa M$, allowing the intervening subgroup
restrictions. In particular the leading term is incurred
once, including on a path through many windows.

\lead{Splittings between successive window edges}
Include the initial and final stretches. At the beginning
of each stretch divide equally among the nonempty kinds
and initial orbit batches, at a logarithmic cost $O_\Lambda(m)$.
Only \emph{after} this split start tracking $q$, the number
of name tuples in the current subbatch. Then
\[
                   q\le b^{D_1}\le 2^{D_1 Cm},
\]
since each coordinate of a transitive batch lies in one
name orbit. Matrix indices are absent from $q$. It cannot
increase within this stretch. For later orbit splitting
give mass in proportion to the subbatch sizes $q_i/q$.
In case \eqref{eq:smallaxis} divide among at most $|B_i|b_i$
children, one per image and top block, with cost
\[
                   \log(|B_i|b_i)\le2\log b_i+\log c_\kappa.
\]
Their batches have size at most $q/b_i$. Thus the sum of
these $\log b_i$ is at most $D_1 Cm$ and so is the number
of those steps. The product of the reciprocal orbit split
fractions is at most $2^{D_1 Cm}$ by monotonicity of $q$.
All stretches together cost $O_\Lambda(m)$ by
\eqref{eq:numberwindows}. On lines the same proof uses
one coordinate.

\lead{Continued tasks and work at the nodes}
At a window computation in the task on parts, allocate a
fraction $(m+2)^{-4}$, divided equally among its at most
$2^{O_\Lambda(m)}$ window children. Give the remaining
fraction to the possible single continuation. Unused mass
can be discarded. There are $O_\Lambda(m^2)$ continuations
on a path by strict order decrease, so their logarithmic
cost is $O_\Lambda(1)$. The logarithmic cost for window
edges is $O_\Lambda(m+\log(m+2))$. On lines simply divide
among the window children, with no continuation. A node
that ends without children retains its incoming mass.

At each depth the total mass is at most one. Thus the path
bounds give a bound on the number of nodes there. The
quotient computations themselves cost
$2^{O_\Lambda(m^{119/64})}$ per node on the compressed
data. Listing \emph{all} cosets of a small simple type
may exceed this cost. Charge each representative, its lift,
the recovery of a solution and generator compression to
its own child using the delay bound of \thmref{thm:structure}.
An unsuccessful listed option can be counted as an empty
leaf. All other direct work, including the matrix and
sample calculations, costs $2^{O_\Lambda(m^{127/64})}$ per
node. Compress answers to one representative and generators
in the entry action. Multiplying by the depth bound and
using $M\le B_0 m$ in \eqref{eq:axescharge} proves
\eqref{eq:parttime} both for direct work and for the total
number of requests.

The fixed-name requests from original tables, pair updates
and single comparisons have the asserted joint actions
and sources. Their actual coordinate counts are bounded by
$\max(D_1,142,2)=D_1$. A direction slice incurs the factor
$s/(s-1)\le2$ only upon making the final request. Thus
the budget is at most $2t^\flat_{\rm entry}$ throughout.
The alternating-section bound follows from \eqref{eq:asection}
and the verified subgroups, images and products. The line
problem issues no outer requests.

For arbitrary trial entries the algorithm tests coverage,
the required progress and the actual computations of
cosets. An unavailable construction gives $\abort$. A
rejection uses a necessary condition or exhaustion of a
cover. At equal partitions or in the line verification a
positive answer and its target group must pass
\eqref{eq:verify}. The extension theorem ensures completion
with the stated fixed choices. It is never used as a
finite-input rejection test. This proves both theorems. The
single-factor results used in \thmref{thm:uniformextension}
are proved in \partref{part:extension} using
Appendices~\ref{part:support}--\ref{part:hidden}.
\end{proof}

\ptitle{Supports in a linear quotient}{part:support}{%
We start the proof of \thmref{thm:uniformextension} with
a single special linear group. We will often want to fix
a small set of coordinates in the quotient and recover
information about the points upstairs. There can be many
ways of lifting even the identity. We need one lift
construction that behaves well under intersection, and
another that forces common fixed points.}

The arguments in this part are existential. The algorithm
never searches for elements of the hidden groups. In
particular we place no uniform bound on their orders, the
total number of hidden points or the ratio of the number
of hidden points to the number of visible ones.

\section{Two kinds of lifts}\label{sec:lifts}

All groups and sets are finite. We use left actions, with
$ {}^g x=gxg^{-1}$ and $[g,x]=gxg^{-1}x^{-1}$. Given
$\pi:G\onto B$ with kernel $K$ and $B$ perfect, put
\begin{equation}\label{eq:leastnormal}
 D^\pi(G)=\bigcap_{\substack{J\triangleleft G\\\pi J=B}}J.
\end{equation}
Call this the \emph{least normal lift}. A \emph{minimal
lift} is any subgroup $F$ minimal under inclusion subject
to $\pi F=B$. Only the first construction is unique.

\begin{lemma}\label{lem:leastnormal}
Both lifts are perfect and project onto $B$. A surjective
homomorphism over $B$ carries each kind of lift to one of
the same kind. The group $D=D^\pi(G)$ has no proper normal
subgroup projecting onto $B$.
\end{lemma}
\begin{proof}
The commutator of two normal lifts still projects onto
$B$ and lies in their intersection. Now take derived
subgroups for perfectness. The image and inverse image
operations on normal subgroups prove the assertion on $D$
for a surjection. For a minimal lift take the inverse image
of a putative smaller lift inside it. Finally, if a normal
subgroup of $D$ projects onto $B$, so do all its $G$-conjugates.
These are normal in $D$, hence their intersection also
projects onto $B$. It is normal in $G$ and must contain $D$.
\end{proof}

We record three consequences that will be used with
different ambient groups.

\begin{enumerate}
\item If perfect subgroups $B_i$ generate $B$ and
$G_i=\pi^{-1}B_i$, then, restricting the codomain in
$\pi_i:G_i\onto B_i$, we have
\begin{equation}\label{eq:normalgenerators}
                D=\angles{D^{\pi_i}(G_i):i}.
\end{equation}
Indeed $G_i\cap D$ is a normal lift in $G_i$. Conversely
the right side projects onto $B$ and is normalized by $K$,
so is normal in $G$.

\item Let $K_D=K\cap D$. If $\pi L$ normally generates $B$,
then every homomorphism $u:DL\to C$ satisfies
\begin{equation}\label{eq:killnormal}
             u(L)\le u(K_D)\quad\Longrightarrow\quad u(DL)=1 .
\end{equation}
For each $l\in L$ choose $k\in K_D$ with $kl\in\ker u$.
The projection of $D\cap\ker u$ contains $[B,\pi L]$.
In the quotient by this normal projection the image of $\pi L$
is central and normally generates. The quotient is abelian
and perfect. Thus $D\cap\ker u=D$ by \lemref{lem:leastnormal},
and the hypothesis gives the result also on $L$. Here $L$
can extend outside $D$.

\item For \emph{any} finite surjection the kernel inside
a minimal lift is nilpotent. Indeed the normalizer in the
lift of each Sylow subgroup of that kernel still projects
onto the quotient, by Sylow conjugacy in the kernel. By
minimality every such Sylow subgroup is normal.
\end{enumerate}

\subsection{A lift adapted to the kernel}

Choose a $G$-chief series inside $K$, say
$1=K_0<\cdots<K_e=K$. Each nonabelian chief factor is
a direct product of isomorphic nonabelian simple groups.
A subgroup $F$ of $G$ acts on its simple factors.

\begin{definition}\label{def:compatiblelift}
A subgroup is \emph{strongly compatible} with this series
if the stabilizer of each simple factor in each nonabelian
layer induces a solvable group of automorphisms on it.
It is \emph{weakly compatible} if it fixes pointwise each
such factor that it preserves setwise.
\end{definition}
The strong condition passes to subgroups. For a perfect
subgroup it implies the weak condition.

\begin{lemma}\label{lem:compatiblelift}
There is a strongly compatible minimal lift of $B$. Inside
this lift one can take a minimal lift of any $B_0\le B$
that is still strongly compatible with the same series in $K$.
\end{lemma}
\begin{proof}
Identify the simple factors at a given nonabelian layer
with one group $T$. Take a minimal lift $U$ for
$\Aut T\onto\Out T$. Its kernel is nilpotent and the quotient
is solvable by Schreier's theorem, so $U$ is solvable.
Require each map from a simple factor to its image to
belong to $U$ under the chosen identifications. This is a
subgroup condition since the middle identification cancels
in a product.

Starting at the top layer, correct any $g\in G$ one layer
at a time. At $K_i/K_{i-1}$ we may postcompose each map
with an inner automorphism of its target to meet the
condition, since $U$ projects onto $\Out T$. These independent
inner automorphisms are realized by a single element of
the direct product. Lift it to $K_i$ and multiply the
current representative on the left. This leaves its image
in $B$ and its action on all higher layers unchanged.
Consequently the intersection of all the conditions still
projects onto $B$. Take a minimal lift there, intersect
with $\pi^{-1}B_0$ and take a minimal lift once more.
\end{proof}

The proof specifies no Sylow subgroup in advance. We will
justify changes of chief series and restrictions to point
stabilizers separately.

\section{Supports on the two sides of a pairing}
\label{sec:twosides}

For this part write $k=\FF_q$, $q=p^f$, $V=k^n$ and
$S=\SL(V)$. Here $n$ is the local linear dimension.
All bounds called constant are fixed before taking $n$
sufficiently large. In particular both dimensions of every
support and of each of the sums used together are bounded.
We always have at least four unused directions in the
arguments below.

For a support $P=(X,Y)$ as in \secref{sec:windowdata},
put
\begin{align*}
   d_+(P)&=\dim X,& d_-(P)&=\dim Y,\\
   c(P)&=\dim Y^\perp-\dim(X\cap Y^\perp),&
   S_P&=\{g\in S:g|_X=1,\ \phi g=\phi\text{ for }\phi\in Y\}.
\end{align*}
In a nondegenerate support the two dimensions coincide.
It is essential to allow them to change independently.
Take a basis in which $X$ is spanned by coordinates $I$
and $Y$ by dual coordinates $J$. To construct one, split
off the nonsingular part of the pairing, extend a basis of
$X\cap Y^\perp$ in $Y^\perp$ and supply dual vectors for
the remaining functionals. Suppress the fixed direct summand
on $I\cap J$. Ordering the remaining coordinates as
$I\setminus J$, unused, $J\setminus I$ gives spaces $A,W,B_1$
with
\begin{equation}\label{eq:supportmatrix}
       S_P=\begin{pmatrix} 1&*&*\\0&\SL(W)&*\\0&0&1\end{pmatrix},
                 \qquad \dim W=c(P).
\end{equation}
For $c(P)\ge3$ this group is perfect and the middle block
normally generates it. Express allowed elementary shears as
commutators through another middle coordinate, first in the
adjacent blocks and then in the corner. The fixed vectors
and fixed functionals are precisely $X$ and $Y$.

\begin{lemma}[Index of a stabilizer]\label{lem:supportindex}
If $F$ is a minimal lift of $S_P$, every proper subgroup of
$F$ has index at least $q^{c(P)-1}-1$.
\end{lemma}
\begin{proof}
The image is proper, so it suffices to consider the coset
action on the quotient side. The middle special linear group
acts nontrivially. Its first-row shears normally generate it,
so a nontrivial additive character of these shears occurs
in the complex permutation module. The special linear
group on the other coordinates is transitive on all
nontrivial characters by the field trace pairing. The
dimension of the module is at least their number.
\end{proof}

In particular a minimal lift has trivial image in any
group of bounded order for large enough $n$.

\begin{lemma}[Releasing one coordinate]\label{lem:release}
For bounded supports
\begin{equation}\label{eq:supportgen}
                        S_{P\cap Q}=\angles{S_P,S_Q}.
\end{equation}
If $P\subseteq Q$, the subgroup $S_Q$ normally generates
$S_P$.
\end{lemma}
\begin{proof}
Write $Q=(X',Y')$. For $u\in X\setminus X'$ choose
$X=X_1\oplus ku$ with $X\cap X'\subseteq X_1$. Set
$T=(X_1,Y)$ and consider the graph on
\begin{equation}\label{eq:releasevertices}
        \Omega=\{v\notin X_1:v-u\in Y^\perp\}
\end{equation}
in which two vectors are adjacent if independent modulo
$X_1$. The graph is complete multipartite and connected.
The projections of its vertices span at least $c(T)$
dimensions.

The group $S_T$ is transitive on ordered lists of one,
two or three vertices independent modulo $X_1$. Indeed
the prescribed map fixing $X_1$ preserves projection into
$V/Y^\perp$. Extend its restriction on the intersection
with $Y^\perp$ to an automorphism of $Y^\perp$, then lift
a complementary basis of the quotient. Adjust the
determinant in a spare direction.

Choose $z\in(Y+Y')^\perp\setminus(X+X')$ and a functional
$\lambda$ equal to zero on $X_1+X'+kz$ and to one on $u$.
The shear $1+z\lambda\in S_T\cap S_Q$ moves $u$ to a neighbor.
The stabilizer of $u$ in $S_T$ is exactly $S_P$, transitive
on its neighbors. Thus the subgroup generated by this
stabilizer and the shear is transitive on the connected
graph and contains a full stabilizer. It equals $S_T$.
Release the remaining vectors in turn and then apply the
dual argument to functionals. This proves
\eqref{eq:supportgen}.

For the normal generation assertion use
\eqref{eq:supportmatrix} for $P$. Enclose the projections
of $Q$ to the middle block and its dual in a bounded
nondegenerate support. The complementary special linear
group in that block lies in $S_Q$ and normally generates
the middle group by conjugating elementary shears.
\end{proof}

The dimension condition cannot simply be dropped. For
two complementary nondegenerate coordinate pairs the two
pointwise stabilizers generate only a block diagonal group.

\subsection{Combining two choices over one matrix}
\label{sec:twokernels}

Fix $\pi:G\onto S_U$ with kernel $K$. For supports $P,Q$
containing $U$, write $G_P=\pi^{-1}S_P$,
$D_P=D^\pi(G_P)$ and $N_P=K\cap D_P$, always restricting
the codomain. The first equality below follows at once
from \eqref{eq:normalgenerators} and \eqref{eq:supportgen}.
The second needs a splitting argument.

\begin{proposition}\label{prop:twokernels}
For bounded supports in this one extension,
\begin{equation}\label{eq:twokernels}
        D_{P\cap Q}=\angles{D_P,D_Q},\qquad
        N_{P\cap Q}=N_PN_Q .
\end{equation}
\end{proposition}
\begin{proof}
First suppose $T\subseteq P$. We claim that a central
extension $E\onto S_T$ with kernel $Z$ that splits over
$S_P$ splits over $S_T$. It suffices to release one vector
or, dually, one functional. Use the graph
\eqref{eq:releasevertices}. Each vertex stabilizer has
a section by conjugacy. Each stabilizer of a vertex or
of both ends of an edge is perfect by
\eqref{eq:supportmatrix}. Two sections on the same perfect
group differ by a homomorphism to $Z$, so the sections are
unique and agree on edge stabilizers.

Let $\widetilde S_P$ be the image of the section at $u$.
In the map $E/\widetilde S_P\to\Omega$, $Z$ acts regularly
on each fibre. The section at a vertex fixes its fibre
pointwise. Choose a $Z$-equivariant bijection $b_{xy}$
between the fibres of one directed edge and carry it to
all directed edges by $E$. This is well defined since any
lift of the edge stabilizer translates the two fibres by
the same element of $Z$.

For ordered triples independent modulo $X_1$ we have
$b_{yz}b_{xy}=z_0 b_{xz}$ with the same $z_0\in Z$ by
transitivity. Multiply every edge bijection by $z_0^{-1}$
so that these triangles compose exactly. An independent
third point now shows that reverse edges give inverse
maps. Any remaining triangle or chordless quadrilateral
spans at most two dimensions modulo $X_1$. A vertex
outside that span completes each of its edges to an
independent triangle, so the composite around the cycle
is the identity. A complete multipartite graph has no
longer chordless cycle. We may therefore identify all
fibres consistently along paths.

In these identifications each element of $E$ translates
by the same amount on every fibre, since it preserves
the edge bijections. This gives a retraction $E\to Z$.
Its kernel supplies the section, proving the claim.

Now put $J=N_PN_Q$. Both factors are normal in $K$.
Since $[D_P,K]\le N_P$ and $[D_Q,K]\le N_Q$, each of
$D_P,D_Q$ normalizes $J$ and acts trivially on $K/J$.
Consequently $D_{P\cap Q}/J\to S_{P\cap Q}$ is a central
extension. The image of $D_P$ gives a section over $S_P$.
The claim extends the section. A split central extension
with perfect total group has trivial kernel, as desired.
\end{proof}

Suppose two prospective lifts $x,y$ of the \emph{same}
matrix $g\in S_U$ specify the cosets $xN_P$ and $yN_Q$.
Agreement modulo $N_{P\cap Q}$ now suffices for a common
representative. Write $x^{-1}y=n_P n_Q$ and take
$xn_P=yn_Q^{-1}$. We may retain its class modulo $N_{P+Q}$.

\begin{example}[Why pairs are insufficient]\label{ex:threevalues}
Take the natural affine group $V\rtimes S$ and
$P_i=(0,k\phi_i)$, where $\phi_1,\phi_2$ are independent
and $\phi_3=\phi_1+\phi_2$. Here $N_{P_i}=\ker\phi_i$.
Indeed differences under the shears in
\eqref{eq:supportmatrix} generate this subspace of
translations, and modulo it translations commute with
the linear group. Any two translation values
$\phi_i(v)$ can be prescribed. For three of them the
third must be the sum of the first two.
\end{example}

\subsection{An affine origin even for degenerate supports}
\label{sec:affineorigin}

The following fact will let us count fixed points in
successive fibres. It matters which subquotients occur.

\begin{lemma}\label{lem:affineorigin}
Let $M$ be any finite direct sum of natural, dual and
trivial modules for $S_T$, regarded over the prime field.
For every quotient $Q$ of $M$ and every $b:S_T\to Q$
satisfying $b(gh)=b(g)+g b(h)$, there is a $v\in Q$ with
\begin{equation}\label{eq:principal}
                            b(g)=(g-1)v .
\end{equation}
\end{lemma}
\begin{proof}
Filter $Q$ by images of partial sums. The factors are
quotients of single summands. If the assertion holds on
a submodule and on the quotient by it, first subtract a
principal cocycle lifting the one on the quotient, then
work in the submodule. It suffices to treat one summand.

On the middle group $S_0=\SL(W)$ first consider a cocycle
in $W$. Write $u_{ij}(x)=1+xE_{ij}$. For $s\ne i$ take
$r\notin\{i,j,s\}$. Compare the two orders of the
commuting elements $u_{ij}(x)$ and $u_{rs}(1)$.
The differences lie on distinct coordinate lines, so
the $s$-coordinate of $b(u_{ij}(x))$ vanishes. Write the
value as $f_{ij}(x)e_i$. The elementary relation on three
distinct indices gives
\[
                   f_{il}(xy)=x f_{jl}(y).
\]
Setting $y=1$ gives $f_{il}(x)=xv_l$ with $v_l$
independent of $i$. These shears generate $S_0$.
The inverse transpose gives the dual result. Perfectness
handles trivial modules.

The natural and dual $S_0$-modules are simple over
$\FF_p$, with endomorphism ring $k$. Differences of
shears and their products give all matrix units and
their field multiples. The modules are inequivalent
since a nonzero vector stabilizer has no nonzero fixed
functional.

Remove trivial direct summands from the natural module
in \eqref{eq:supportmatrix} by the filtration argument.
In $A\oplus W\oplus B_1$ a submodule with nonzero
$B_1$ projection contains $W$ by the differences of all
shears $B_1\to W$. A nonzero $W$ projection has the same
consequence by $S_0$-differences. Such a submodule contains
$A$ as well, leaving a trivial quotient. We need only
consider the quotient by $A_0\le_{\FF_p}A$.

Make the cocycle zero on $S_0$ by subtracting a principal
one. Its restrictions to shears $X:W\to A$ and
$Y_1:B_1\to W$ are now $S_0$-equivariant. Projection to
$B_1$ gives zero additive homomorphisms. For $X$ the
projection to $W$ also vanishes since the source is a
sum of dual modules. The remaining component in $A/A_0$
must vanish as well. For $Y_1$ the map into
$A/A_0\oplus W$ is additive and therefore has the form
$Y_1\mapsto Y_1b_0$ with $b_0\in B_1$, by the
endomorphism ring calculation. Subtracting the principal
cocycle of $b_0$ leaves zero on both kinds of shears and
on $S_0$. These generate the group. Interchanging the
two sides treats the entire dual summand.
\end{proof}

\begin{corollary}\label{cor:affineorigin}
Suppose a minimal lift $F$ of $S_T$ acts affinely with
direction $M$ as above and linear part given by the stated
quotient action. There is a fixed point. If the natural
and dual multiplicities are $u_+,u_-$, the fixed fraction is
\begin{equation}\label{eq:affinefraction}
               q^{-\sum_{\epsilon=\pm}(n-d_\epsilon(T))u_\epsilon}.
\end{equation}
\end{corollary}
\begin{proof}
Pass to the quotient by the translation image of the
kernel in $F$. By \lemref{lem:affineorigin} the affine
action has a fixed class. For any one representative,
each lift can be corrected by a kernel translation to
fix it. Its stabilizer thus projects onto $S_T$ and
equals $F$ by minimality. Now count the fixed directions
in \eqref{eq:supportmatrix}.
\end{proof}

This argument uses quotients of the stated direct sums.
It asserts no such vanishing theorem for arbitrary
submodules. The bound on unused directions matters even
for trivial coefficients. If $X$ is a hyperplane and
$Y=0$, $S_{(X,Y)}$ is a nontrivial elementary abelian
shear group with nonzero homomorphisms to trivial modules.

\section{Recognizing a primitive layer from its fixed fraction}
\label{sec:primitivelayer}

Keep $S=\SL_n(k)$ and now let $\pi:G\onto S$ with
$K=\ker\pi$ and $D=D^\pi(G)$. Take a nondegenerate
support $P$ of width at most $t$ and an arbitrary minimal
lift $L$ of $S_P$. We do not impose compatibility on $L$.
Fix $C,t,k$ and take $n$ sufficiently large. Put
\[
                        B=q^{n-|P|-1}-1.
\]
By \lemref{lem:supportindex} every nontrivial orbit of
$L$ has at least $B$ members.

\begin{theorem}[Primitive layers]\label{thm:primitivelayer}
Let $O$ be a nonempty primitive $G$-set on which $K$ is
transitive. If
\begin{equation}\label{eq:fixedratio}
                         |O^L|/|O|\ge 2^{-Cn},
\end{equation}
exactly one of the following alternatives holds.
\begin{enumerate}
\item $D$ fixes $O$ pointwise. Equivalently, $K$ and $G$
induce the same permutation group.
\item $O$ is an affine space with direction $U^u$, where
$U=V$ or $V^*$ and $1\le u\le 2C/\log q$. The image
of $K$ contains all translations. With any $L$-fixed
point as origin, the action has the form
\begin{equation}\label{eq:primitivelayer}
           x\longmapsto t_g+c(g)r(\pi g)x ,
\end{equation}
where $r$ is the specified natural or dual action and the
homomorphism $c:G\to\GL_u(k)$ acts on the multiplicities,
with $c(D)=c(L)=1$.
\end{enumerate}
\end{theorem}

There is no upper bound on $|O|$ in this result. For
$|O|\le 2^{Cn}$ one can always arrange the hypothesis
with $P$ empty. Since $K$ is transitive, a point
stabilizer projects onto $S$. Take a minimal lift in it.
Later we will have to use a lift chosen in advance and
an orbit much larger than this.

We first handle irreducible modules, then show why the
only primitive layer with nontrivial $D$ is affine.
We recall one elementary fact used in both steps. For
dimension at least three, the projective special linear
group $T=\PSL_n(k)$ is simple. Its faithful action on
projective points is doubly transitive by adjusting
the determinant in a third direction. A nontrivial
normal subgroup is transitive, so a point stabilizer
maps onto the quotient. The shears fixing that line
pointwise with differences in the line are abelian
and normal in the stabilizer. Their conjugates generate
the group and have the same image in the quotient.
The quotient is abelian and perfect. Thus every proper
normal subgroup of $S$ is central, using perfectness
again for a subgroup surjecting to $T$.

\subsection{Removing the kernel from the large matrices}
\label{sec:largeirreducible}

Let $M$ be an irreducible $\FF_\ell G$-module over a
prime field. Suppose $s=\codim M^L$ satisfies
$s\log\ell\le Cn$.

\begin{lemma}\label{lem:kernelonmodule}
If $D$ acts nontrivially on $M$, then
\begin{equation}\label{eq:kernelonmodule}
         [D,K]\text{ acts trivially on }M,\qquad
                       \dim_{\FF_\ell}M\le4s.
\end{equation}
\end{lemma}
\begin{proof}
Put $K_D=K\cap D$. Over an algebraic closure consider any
simple constituent $W$ for $DL$. Denote the images of
$DL,D,K_D$ there by $J,J_D,R$ and put $e=\dim W$.
The group $J$ is perfect and $R\triangleleft J$.
On $W$ the fixed codimension for $L$ is still at most
$s$. Extending scalars preserves the rank of the fixed
equations. Restricting to a submodule cannot increase
codimension, and in a quotient the image of the fixed
space remains fixed.

\lead{Abelian normal subgroups of $J$ are scalar}
Their $\ell$-parts are trivial since a normal $\ell$-group
has a nonzero common fixed space, which is invariant.
The remaining elements are simultaneously diagonalizable.
If $L$ moves one weight space, at least $B$ of them lie
in its orbit. Fixed components there are determined by
one component, costing codimension at least $B-1>s$.
So $L$ fixes the weights. Apply \eqref{eq:killnormal}
to the permutation action on weights, since $S_P$ normally
generates $S$ by \lemref{lem:release}. Now $D$ fixes them
as well. Irreducibility leaves a single weight.

Let $Z$ be the scalar subgroup of $R$. If $R>Z$, choose
a minimal nontrivial $J$-normal subgroup $A/Z$ inside
$R/Z$. We exclude both possibilities.

\lead{A product of nonabelian simple groups}
Write $A/Z=\prod_i T_i$. If $L$ preserves each factor,
it acts by inner automorphisms by perfectness and
Schreier's theorem. All these simultaneous inner actions
are realized by $A\le R$. Apply \eqref{eq:killnormal}
to conjugation on $A/Z$. Then $J_D$ centralizes the
product, impossible since $A\le J_D$. Hence there is
an orbit of $h\ge B$ factors.

Let $A_i$ be the last term of the derived series of the
preimage in $A$ of $T_i$. It is perfect and projects onto
$T_i$ with scalar kernel. Distinct $A_i$ commute since
their commutators are central and give homomorphisms
in each variable. Their product is normal in $J$.
Restriction to this product is completely reducible,
as translates of any simple submodule span $W$.
The isotypic components are individually preserved by
$L$, again by the codimension bound.

Choose an $i$ in the long orbit and a component $W_0$
where $A_i$ acts nontrivially. All the factors in its
orbit act nontrivially on $W_0$. Pull back to the direct
product to write
\[
                  W_0=\left(\bigotimes_i U_i\right)\otimes U_0
\]
with $U_i$ simple and $U_0$ a multiplicity space.
Indeed for each factor the others commute with it and
preserve its isotypic spaces. On a simple product module
there is just one such space. Evaluation on a simple
submodule and its homomorphism space gives the tensor
decomposition one factor at a time over the algebraic
closure. We have $\dim U_i\ge2$ throughout the orbit.

Take $g\in L$ moving $i$ and $x\in A_i$ nonscalar on
$U_i$. Write $T_g,X$ for their matrices on $W_0$. Then
\begin{equation}\label{eq:tensorfixed}
 2^{h-1}\le\frac{\dim W_0}{\dim U_i}
 \le\rk(X-T_gXT_g^{-1})\le2\rk(T_g-1)\le2s.
\end{equation}
For the middle lower bound choose $v,X_i v$ independent
in $U_i$ and a functional taking values $0,1$ there.
Fix the input in position $i$ at $v$ and apply this
functional at the output. The first summand gives the
identity on the other factors, while the conjugated
operator leaves $v$ in place. The upper bound follows
by expanding $XT_g-T_gX$. This contradicts $h\ge B$.

\lead{An elementary abelian section}
Now $Z(A)=Z$ by the scalar conclusion for abelian
normal subgroups. The group $A$ is nilpotent and its
characteristic $\ell$-part is trivial. Consider conjugation
by $A/Z$ on $\End W$. Each $x\in A$ is itself an
invertible weight vector of weight
$y\mapsto yxy^{-1}x^{-1}$. Different $xZ$ give different
weights, so every character occurs. Left multiplication
by these invertible vectors shows that all weight spaces
have the same dimension.

If $g\in L$ moves any weight it moves at least half,
since the fixed characters form a proper subgroup. On
each nontrivial cycle the fixed components are determined
by one of them. Consequently
\[
             e^2/4\ \le\ \rk(\operatorname{Ad}g-1)
                              \ \le\ 2es ,
\]
where the upper bound expands left and right multiplication.
Thus $e\le8s$ and the weight set has size at most
$e^2\le64s^2<B$, contradicting \lemref{lem:supportindex}.
So $L$ fixes the weights and \eqref{eq:killnormal} gives
the same for $D$. All of $J$ acts trivially on $A/Z$.
For each fixed element of $A$ its commutator with $J$
is a homomorphism to the scalar group. Perfectness and
irreducibility force $A$ to be scalar, again impossible.

\lead{Returning to the original module}
We have shown $R=Z$ on every absolute constituent.
Hence $[D,K_D]$ acts trivially on the factors of a
composition series for $DL$. Its image is a finite
unipotent group, an $\ell$-group, normal in the image
of $G$. It acts trivially on the original irreducible
module. Since $[D,K]\le K_D$, the image of $[D,K]$ is
central in the image of $D$. Fixing an element of $K$
gives a commutator homomorphism on $D$, so perfectness
proves the first assertion.

Choose $g\in D$ projecting to a noncentral element of
$S_P$. The group $\angles{[g,l]:l\in L}$ projects onto
$S_P$. The projection is normal there by
$[u,xy]=[u,x]\,{}^x[u,y]$, and nontrivial modulo the
center. Use projective simplicity and perfectness.
This group fixes $M^L\cap gM^L$. Conjugate it inside
$D$ to one over a support disjoint from $P$ on both
sides, using disjoint coordinate sets. For empty $P$
the first group already projects onto $S$.
By \eqref{eq:supportgen} the two groups together project
onto $S$. They generate the full image of $D$ on $M$
since the image of $K_D$ is central and $D$ is perfect.
Now $M^D=0$ by normality and the nontrivial action.
Two subspaces of codimension at most $2s$ thus intersect
in zero, proving the dimension bound.
\end{proof}

\subsection{Identifying the action relative to the given projection}
\label{sec:recoverroots}

We must identify the representation of the \emph{specified}
quotient. An abstract isomorphism of the matrix image to a
classical group would leave open how its coordinates relate
to those already used by the windows.

\begin{lemma}\label{lem:specifiedprojection}
Under the hypotheses of \lemref{lem:kernelonmodule}, with
$D$ acting nontrivially, $\ell=p$ and the action on $M$
is the linear part of \eqref{eq:primitivelayer}, with the
same bounds and the same assertions on $c$.
\end{lemma}
\begin{proof}
Write $J_0$ for the image of $D$. The kernel on $D$ is
proper and normal in $D$, so it cannot project onto $S$
by \lemref{lem:leastnormal}. Its projection is central.
This gives a surjection $J_0\onto T$ via $\pi$. The
kernel is the center. Indeed elements over scalars
commute with $D$ modulo $K_D$, whose image is central
by \eqref{eq:kernelonmodule}. Apply perfectness again.
The other inclusion follows from $Z(T)=1$.

\lead{Dimension and characteristic}
Put $d=\dim_{\FF_\ell}M$. A rectangular shear subgroup
of $T$ has order $q^{\floor{n^2/4}}$. Thus
\[
          d^2\log\ell\ge\floor{n^2/4}\log q,\qquad
          d\log\ell\le4Cn .
\]
It follows that $d=\Theta(n)$ and $\ell$ is bounded.
For $\ell\ne p$, the product formula for $|\GL_d(\ell)|$
gives $v_p(|\GL_d(\ell)|)=O_{p,\ell}(d)$, a contradiction.
In detail, for odd $p$ only multiples of the order $b$
of $\ell$ modulo $p$ contribute. Binomial expansion in
successive powers gives
$v_p(\ell^j-1)=v_p(\ell^b-1)+v_p(j/b)$ for these $j$.
For $p=2$, odd $j$ contribute a constant and even $j$
use the same calculation starting at $\ell^2\equiv1\bmod4$.
Now $\sum_{j\le d}v_p(j)\le d/(p-1)$.

Thus $\ell=p$. Restriction to $D$ is completely reducible
by normality, again using translates of a simple submodule.
Every summand is nontrivial and its image surjects onto
$T$ by the previous argument. For a summand of prime-field
dimension $d_i$ and endomorphism field of order $p^{e_i}$
the image has order at most $p^{d_i^2/e_i}$. See
\lemref{lem:algebra} for the field assertion. Hence
$d_i=\Omega(n)$, $e_i=O(1)$, and there are boundedly many
summands. The center of $J_0$ embeds in the product of
these multiplicative groups. Its order is bounded and
prime to $p$.

\lead{Lifting elementary matrices}
For each $u_{ij}(a)=1+aE_{ij}$ let $t_{ij}(a)$ be the
unique $p$-element of $J_0$ over its projective class.
The preimage of a $p$-group is the direct product of
the central kernel and a Sylow $p$-subgroup by orders
and centrality. This lifts every relation in a common
reordering of the unitriangular group. The lifts generate
$J_0$ by surjectivity and perfectness.

Choose an odd prime $\lambda>\max(3,p)$ larger than the
uniform bound on $|Z(J_0)|$. In each of
$h=\floor{(n-1)/\lambda}$ disjoint coordinate blocks take
a $\lambda$-cycle. Their images generate an elementary
abelian group of rank $h$ with a unique $\lambda$-group
lift. The spare coordinate excludes nonidentity scalars
and allows determinant adjustment. The normalizer can
permute blocks and raise each cycle independently to any
nonzero power. Over an algebraic closure, a weight
nontrivial on $b\ge2$ blocks would therefore give at least
\[
                          \binom hb(\lambda-1)^b
\]
different weights. For $2\le b\le h-2$ this is at least
$\binom h2$, and the last two cases grow exponentially.
Both contradict $d=O(n)$. Thus lifts $u,v$ of cycles on
distinct blocks satisfy $(u-1)(v-1)=0$.

The special linear group on each block embeds in $T$.
Its preimage is generated by its derived group and the
central kernel. Distinct block preimages commute, since
commutators are central and thus homomorphisms in each
variable. We may conjugate the zero product independently
in both blocks. Conjugates of the cycle project to
generators of the entire block group by projective
simplicity and perfectness. The subgroup generated by
the conjugated lifts contains every $t_{ij}(a)$ in that
block, by taking the $p$-part of any lift in the subgroup.
Use $xy-1=(x-1)y+(y-1)$ and commutation across blocks.
Since the coordinate blocks can be chosen afresh, we
have proved
\[
         B_{ij}(a)B_{rs}(b)=0\qquad
         (i,j,r,s\text{ all distinct}),\qquad
         B_{ij}(a)=t_{ij}(a)-1.
\]

Conjugate this zero product by $t_{ir}(1)$. The first
root is unchanged and the second becomes
$t_{rs}(b)t_{is}(b)$, giving the same-row zero product
on expansion. The inverse-transpose substitution on the
root symbols $u_{ij}(a)\mapsto u_{ji}(-a)$ gives the
same-column identity. Conjugating $B_{ij}(a)B_{is}(b)=0$
by $t_{sj}(-1)$ gives the same-root identity. In particular
$B_{ij}$ is additive in the field parameter. Expanding
$t_{ij}(a)t_{jl}(b)=t_{il}(ab)t_{jl}(b)t_{ij}(a)$ yields
the second of the following rules:
\begin{equation}\label{eq:rootproduct}
\begin{aligned}
 B_{ij}(a)B_{rs}(b)&=0 &&(j\ne r,\ i\ne s),\\
 B_{ij}(a)B_{jl}(b)-B_{jl}(b)B_{ij}(a)&=B_{il}(ab)
                                   &&(i,j,l\text{ distinct}).
\end{aligned}
\end{equation}
The substitution above and all uses of it below are
substitutions in identities valid for the relabeled
roots. They require no specified automorphism of $J_0$.

\lead{Recovering the two possible directions}
Let $P_i$ be the common kernel of root differences with
column index different from $i$, and $N_i$ the common
kernel for row indices different from $i$. For distinct
$i,j,l$ we have
\begin{equation}\label{eq:rootimages}
     \im B_{ij}(a)B_{jl}(b)\le P_i,\qquad
     \im B_{jl}(b)B_{ij}(a)\le N_l .
\end{equation}
For the first, multiply on the left by $B_{rs}(c)$
with $s\ne i$. Only $r=j$ needs attention by
\eqref{eq:rootproduct}. Interchange the first two terms:
\[
 B_{js}(c)B_{ij}(a)B_{jl}(b)
 =B_{ij}(a)B_{js}(c)B_{jl}(b)-B_{is}(ac)B_{jl}(b)=0.
\]
Even for $s=l$ the first product vanishes by the
same-root identity. The second uses $i\ne l$ and $s\ne j$.
The substitution gives the other assertion. The condition
$i\ne l$ is essential. On the dual module $P_i=0$ but
$B_{ij}(1)B_{ji}(1)=E_{jj}$.

Put $P_+=\sum_i P_i$ and $P_-=\sum_i N_i$.
Equations \eqref{eq:rootproduct} and \eqref{eq:rootimages}
place every root difference image in $P_++P_-$.
These images span $M$ since the quotient by their sum
is trivial and $M$ is semisimple over $D$ without a
trivial constituent. We also have $B_{ji}(a)P_i\le P_j$.
Indeed on multiplying on the left by $B_{rs}(c)$ with
$s\ne j$, only $r=i$ remains. Interchanging the terms
leaves rightmost operators of column $s\ne i$ and hence
zero on $P_i$. The other columns already kill $P_i$.

Thus $P_+$ is invariant. Its sum is direct, since on
a zero sum $B_{ji}(a)$ reads only the $i$th term.
Varying $j,a$ forces that term to be fixed by all roots.
The same argument applies to $P_-$. Moreover $P_i\cap N_j=0$.
At most one root family could act nontrivially on such
vectors, and each of its elements is a commutator from
two other families. Now $B_{ij}(a)$ maps $P_+\cap P_-$
into $P_i\cap N_j=0$. We obtain $M=P_+\oplus P_-$.

\lead{Recovering the field and the projection}
On $P_+$ put $F_{ij}(a)=B_{ij}(a)|_{P_j}$ and
$A_{ij}=F_{ij}(1)$. For three distinct indices,
\[
                F_{ij}(a)F_{jl}(b)=F_{il}(ab)
\]
by \eqref{eq:rootproduct}. Hence for $r\ne i,j$,
$F_{ri}(a)A_{ij}A_{ji}=F_{ri}(a)$. For $x\in P_i$
the difference $x-A_{ij}A_{ji}x$ can only be moved by
roots of row $j$ and column $i$. Using a third index
as before forces the difference to vanish. Thus $A_{ij}$
and $A_{ji}$ are inverses, giving consistent identifications
of the $P_i$. Taking $a$ or $b$ equal to one shows that
all $F_{ij}(a)$ represent a common $F(a)$. It preserves
one, products and sums. Unless $P_+=0$, use $F(a)$ as
scalar multiplication on $P_1$, then choose a basis over
$k$. Even if the previous coordinates used different
Frobenius twists, the parameter is now the same $a$
on every copy. This gives natural copies.

On $P_-$ repeat the argument with
$\widehat F_{ij}(a)=B_{ji}(-a)|_{N_j}$, identifying
coordinates by $\widehat F_{ij}(1)$. The original roots
are $1-aE_{ji}$, giving dual copies. An invertible map
commuting with all roots preserves the $P_i,N_i$ and
commutes with the identifications and scalar actions.
Thus the centralizer consists of the $k$-linear changes
of basis on the two multiplicity spaces.

These explicit copies define $r:S\to\GL(M)$ taking
$u_{ij}(a)$ to $t_{ij}(a)$. Its image is $J_0$ and the
composite to $T$ is the original projective map. On $D$
the ratio between $r\pi$ and the given action is a
central homomorphism and is trivial by perfectness.
Since $G=KD$, \eqref{eq:kernelonmodule} now shows that
multiplying the action of $g$ by $r(\pi g)^{-1}$ gives
a homomorphism $c$ into the multiplicity group, trivial
on $D$. It preserves the two directions. Irreducibility
over $G$ leaves just one direction. By
\eqref{eq:kernelonmodule} its multiplicity is at most
$4C/\log q$. The multiplicity group has bounded order
so $c(L)=1$ by \lemref{lem:supportindex}. Finally
$s\log p=(n-|P|)u\log q$ gives $u\le2C/\log q$.
\end{proof}

\subsection{Excluding nonaffine layers}

\begin{proof}[Proof of \thmref{thm:primitivelayer}]
Let $\theta$ be the action on $O$ and use bars for
images. If $\pi\ker\theta=S$, then $\bar D=1$ and
$\bar G=\bar K$. Conversely either conclusion implies
$\pi\ker\theta=S$. Otherwise $\bar D\ne1$ and
$\bar g\mapsto\pi(g)\bmod Z(S)$ defines a surjection
$\bar G\onto T$, since $\pi\ker\theta$ is central.

\lead{A regular normal subgroup cannot surject onto $T$}
Take $x\in O^L$. Identify $O$ with any such regular
normal subgroup by its action at $x$. Now $L$ acts by
conjugation and fixed points must map into the centralizer
of the projective image of $S_P$. Commuting projectively
implies commuting before projectivizing, since the scalar
discrepancy gives a homomorphism on the perfect group
$S_P$. A centralizing matrix is scalar on the complementary
block and has both cross blocks zero. Since
$|T|\ge q^{\floor{n^2/4}}$, the fixed fraction is at most
$q^{t^2+1-\floor{n^2/4}}$, contradicting \eqref{eq:fixedratio}.

Let $A$ be a minimal nontrivial normal subgroup of $\bar G$.
It is transitive. If $A\cap\bar K=1$ then $A$ centralizes
the transitive group $\bar K$, so is regular. Unless it
surjects onto $T$, it embeds in
$\ker(\bar G\to T)/\bar K$, a quotient of $Z(S)$. It
would then be abelian and its centralizer $\bar K$ would
be contained in $A$, impossible. Thus $A\le\bar K$.
If $A\cap\bar D=1$, the nontrivial normal subgroup
$\bar D$ is transitive and centralizes $A$. It would be
regular and surject onto $T$, also excluded. Hence
$A\le\bar D$.

\lead{A nonabelian minimal normal subgroup is impossible}
Suppose $A=\prod_{i\in I}T_i$ with the factors nonabelian
simple. Then
\[
                      A=A'\le[\bar D,\bar K]\le\theta(K_D).
\]
If $L$ preserves every factor, Schreier's theorem and
\eqref{eq:killnormal} give the same contradiction as in
\lemref{lem:kernelonmodule}. Thus $L$ has an orbit of
$h\ge B$ factors. Minimal normality implies that $\bar G$
permutes the factors transitively. Since
$\bar G=A\bar G_x$ and $A$ acts trivially on the factor
indices, $\bar G_x$ is transitive there. The projections
of $A_x$ are either all proper or all full.

If all are proper, $A/A_x$ maps with equal fibers onto
the product of coset spaces modulo those projections.
On the long orbit a fixed tuple is determined by one
coordinate, so the fixed fraction is at most $2^{1-h}$.

If all are full, $A_x$ is a product of diagonal groups
on blocks of factors. To see this, add one factor at a
time. The kernel over the preceding product projects
normally into the new simple factor. If full it gives
an independent factor. Otherwise the projection to the
new factor is a surjection from the preceding product,
and only one simple factor can map nontrivially, since
their images commute and are normal. There is no singleton
block, for its factor would act trivially on $O$.
Two indices share a block precisely when their joint
projection is proper. Thus $L$ acts on the blocks. If
it moves any block, the product of block coset spaces
again gives fixed fraction at most $2^{1-B}$.

Otherwise consider a block of size $b$ containing the
long orbit. It has $u_0\le b-h+1$ index orbits. Identify
its coset space with $T_0^b/\diag T_0$ using the diagonal
identifications. At most $qn^2$ elements generate $L$,
by lifting all elementary generators of $S_P$ and using
minimality. Every representative $z$ of a fixed coset
satisfies $ {}^g z=z\diag(t_g)$ for each generator $g$.
Giving the values $t_g$ and one coordinate of $z$ in
each index orbit determines all remaining coordinates
by the generator actions, even when these actions include
automorphisms of the factors. Thus the fraction of
representatives of fixed cosets is at most
\[
            |T_0|^{u_0+qn^2-b}\le 2^{1+qn^2-B}.
\]
Every coset has $|T_0|$ representatives. In all cases
we contradict \eqref{eq:fixedratio}.

\lead{The affine case}
Now $A$ is elementary abelian and regular. Take $x$ as
origin. The normalizer of the translation action acts
affinely and the linear part is irreducible, since any
proper nonzero submodule would give an intermediate
partition. The linear action of $D$ is nontrivial, as
the perfect group $D$ cannot have a nontrivial image
inside the translation group. Since $L$ fixes the origin,
\eqref{eq:fixedratio} is exactly the fixed codimension
bound used in \lemref{lem:specifiedprojection}. Applying
that lemma and recalling $A\le\bar K$ completes the proof.
\end{proof}

\section{Two ranks measured by fixed points}\label{sec:tworanks}

A single primitive layer contributes either no cost, one
or more natural copies, or one or more dual copies. We
want these contributions to add even on a chain of
unbounded length. The danger is that a lift may act
nontrivially on a layer where $G$ and $K$ have the same
image. The compatibility condition in
\defref{def:compatiblelift} prevents precisely this problem
along a path of fixed points.

\subsection{What passes to a stabilizer}\label{sec:nonabelianrecords}

Suppose $F$ acts on a group $A$ by automorphisms. In a
maximal chain of $F$-invariant subgroups normal in $A$,
each nonabelian layer is a direct product of isomorphic
nonabelian simple groups. Indeed a chief layer has no
proper nontrivial characteristic subgroup. The automorphic
images of a minimal normal subgroup generate it. Add an
image each time it is outside the existing product. Its
intersection with that product is trivial, so they commute,
and the resulting direct factors must be simple.

For each $F$-orbit on the simple factors record their
product with the $F$-action up to equivariant isomorphism.
Omit products fixed pointwise. Write $\calN_F(A)$ for
the resulting multiset. The strong condition in
\defref{def:compatiblelift} is read off from the stabilizer
actions in these records. The weak one excludes any
record consisting of a single simple factor.

\begin{lemma}\label{lem:nonabelianrecords}
The multiset is independent of the chain. For an
$F$-invariant normal subgroup $R$ of $A$,
\begin{equation}\label{eq:records}
               \calN_F(A)=\calN_F(R)\uplus\calN_F(A/R).
\end{equation}
If $F$ is perfect and weakly compatible with $A$, then
for every homomorphism $j:A\rtimes F\to C$,
\begin{equation}\label{eq:weakvanish}
                    j(F)\le j(A)\quad\Longrightarrow\quad j(F)=1 .
\end{equation}
\end{lemma}
\begin{proof}
One may use any chain with abelian layers or direct
products of nonabelian simple groups. For two chains
$A_i,B_j$ use the refinements $A_{i-1}(A_i\cap B_j)$
and their counterparts with the chains interchanged.
The corresponding factors are both $F$-equivariantly
isomorphic to
\[
            (A_i\cap B_j)/
            ((A_{i-1}\cap B_j)(A_i\cap B_{j-1})).
\]
A normal subgroup of a direct product of nonabelian
simple groups consists of whole factors, as taking
commutators with each factor recovers any factor with
nontrivial projection. Refinement only distributes whole
orbits. Use a chain through $R$ for \eqref{eq:records}.
In particular, a chief series inside the kernel from
\secref{sec:lifts} gives these same records.

The weak condition passes to $j(A)$. Starting at the
top of a chain there, suppose $j(F)$ lies in the current
term. On the next factor its image is trivial if the
factor is abelian, by perfectness. In a nonabelian layer
conjugation by this image is inner and preserves each
simple factor individually. The weak condition makes
its action trivial. The layer is centerless, so again
$j(F)$ lies one step lower. This proves
\eqref{eq:weakvanish}.
\end{proof}

When $F$ normalizes $A$ in a common ambient group, apply
the lemma using the multiplication map on the semidirect
product. This allows $F\cap A\ne1$.

Here is the stabilizer calculation. Let $F$ normalize $K$.
In a chain of $K$-invariant partitions let $Y$ be a parent
cell preserved by $F$ and $Y'$ a child also preserved by
$F$. Assume $F$ permutes the children of $Y$. Write
$\theta$ for the action there. If
\[
                [F,\theta K_Y]\le U
\]
for an $F$-invariant solvable normal subgroup $U$ of
$\theta K_Y$, then for every $F$-invariant $A\le K$,
\begin{equation}\label{eq:steprecords}
                       \calN_F(A_Y)=\calN_F(A_{Y'}).
\end{equation}
Both stabilizers have the common normal subgroup
$A_Y\cap\ker\theta$. In each quotient the action is
trivial modulo the intersection with $U$, leaving no
records. Apply \eqref{eq:records}. This calculation can
be repeated with the stabilizer just obtained as the
next $A$. Mere inclusion $A\le K$ would give no such
compatibility assertion.

\subsection{A density witness on a chain of arbitrary length}

Again let $\pi:G\onto S$ have kernel $K$ transitive on
a nonempty $G$-set $O$. A \emph{compatible lift} in the
rest of the proof always means a minimal lift satisfying
the indicated strong or weak condition on the stated
kernel.

\begin{theorem}[Fixed fractions]\label{thm:ranks}
Suppose there exist a bounded nondegenerate support $P$
and a minimal lift $L$ of $S_P$ satisfying
\eqref{eq:fixedratio}. Then there are nonnegative integers
$r_+,r_-$ with $r_++r_-\le 2C/\log q$ such that for every
bounded support $T$ and every weakly compatible lift $F$
of $S_T$,
\begin{equation}\label{eq:rankformula}
      \frac{|O^F|}{|O|}=q^{-(n-d_+(T))r_+-(n-d_-(T))r_-}.
\end{equation}
The integers are independent of the partition chain.
For each $F$-fixed node $Y$ on a maximal $G$-invariant
partition chain and each $F$-invariant $A\le K$,
\begin{equation}\label{eq:pathrecords}
                         \calN_F(A_Y)=\calN_F(A).
\end{equation}
\end{theorem}

\begin{proof}
Take a maximal $G$-invariant partition chain down to
singletons. At each parent $Y$, $K_Y$ is transitive on
the children and $G_Y$ projects onto $S$. The child
action is primitive, since any intermediate partition
could be transported to all parents at that level.

At an $L$-fixed parent with fixed leaf fraction at least
$2^{-Cn}$ the fixed child fraction is at least as large
as this threshold by equal child sizes. At least one
fixed child has the same lower bound on its internal
fixed leaf fraction. Following such children supplies
a path where \thmref{thm:primitivelayer} applies at
every step. Transporting by $K$ gives the same description
at all parents at that level. Either $G_Y$ and $K_Y$
have the same image on the children, or the layer is
affine as in \eqref{eq:primitivelayer}. Write $u_+,u_-$
for the multiplicities at an affine layer, one of them
zero. Transport by $K$ keeps the quotient projection
unchanged.

Any minimal lift of $S_T$ preserving an affine parent
has trivial multiplicity action. Indeed the multiplicity
group has bounded order by \thmref{thm:primitivelayer},
whereas the index bound in \lemref{lem:supportindex}
grows without bound. By \corref{cor:affineorigin} the
fixed child fraction is
$q^{-\sum_\epsilon(n-d_\epsilon(T))u_\epsilon}$.
The linear part of $K_Y$ commutes with the quotient
action, so we can use the translations for $U$ in
\eqref{eq:steprecords}. This applies to the original
witness $L$ too. Summing the two multiplicities separately
over the chain gives $r_+,r_-$. Using only the upper
bound one on all other layers gives
\[
          2^{-Cn}\le |O^L|/|O|\le q^{-(n-|P|)(r_++r_-)}.
\]
This bounds the sum of the ranks.

Now follow any $F$-fixed path. Initially the weak
condition holds on $K$. If it still holds on $K_Y$ at
a layer of equal images, the image of $F$ lies in that
of $K_Y$. By \eqref{eq:weakvanish} all children are
fixed, so use $U=1$ in \eqref{eq:steprecords}. At an
affine layer we have already proved the required commutator
condition. This propagates the weak condition to every
fixed child and proves \eqref{eq:pathrecords} for all
the stated $A$. Multiplying the child fractions proves
\eqref{eq:rankformula}. Take strongly compatible lifts
for the empty support and for a single nonzero vector
by \lemref{lem:compatiblelift}. These two evaluations
determine the sum of the ranks and $r_+$, proving
independence of the chain.
\end{proof}

For $|O|\le2^{Cn}$ the density witness exists by taking
a minimal lift in a point stabilizer. Conversely, from
a chain with the two stated kinds of layers and the rank
bound alone, the same proof gives \eqref{eq:rankformula}.
The empty support then gives a witness of density at
least $2^{-2Cn}$. One cannot retain $C$ in this converse.
With $q=4,C=1$, the natural action of $V\rtimes S$ on
$V$ is primitive with translation kernel and multiplicity
one, yet a lift of $S$ having a fixed point has fixed
fraction $4^{-n}$. Minimality is also essential. The
whole affine group meets the weak condition on the
translation kernel but has no common fixed point.

\subsection{Prescribed points and invariant suborbits}
\label{sec:suborbits}

For nondegenerate supports we get two further conclusions.

\begin{lemma}\label{lem:suborbit}
Under the hypotheses of \thmref{thm:ranks}, suppose $T$
is nondegenerate. For a weakly compatible lift $F$ of
$S_T$ and any $F$-invariant $A\le K$ whose orbit $Ax$
is $F$-invariant,
\begin{equation}\label{eq:suborbit}
                   \frac{|(Ax)^F|}{|Ax|}\ge q^{-n(r_++r_-)}.
\end{equation}
Inside a \emph{strongly} compatible lift we can fix any
prescribed leaf by enlarging $T$ to a nondegenerate
support of width at most $|T|+r_++r_-$ and taking a
strongly compatible lift there.
\end{lemma}
\begin{proof}
At a fixed parent $Y$ meeting $Ax$, the children met are
one $A_Y$-orbit with equal fiber sizes. At an equal-image
layer all children are fixed. At an affine layer take
an $F$-fixed origin. The pure translation subgroup $Z$
of the image of $A_Y$ has at most the order of the
multiplicity group many orbits on this child orbit.
Each is preserved by $F$ by \lemref{lem:supportindex}.
The direction restricted to the complementary block
of a nondegenerate support is a sum of natural, dual
and trivial modules, hence semisimple. Take an $F$-invariant
complement to the additive submodule $Z$. Each preserved
coset meets this complement in a unique point, which
is fixed. Bound the denominator by the size of the
whole layer and multiply over levels to obtain
\eqref{eq:suborbit}.

For the second assertion follow the prescribed leaf.
At an equal-image layer nothing is required. At an
affine layer read the at most $u_+$ vectors and $u_-$
functionals of its child relative to a fixed origin.
Enclose their components on the complementary block
in an enlarged nondegenerate support. Take a minimal
lift inside the previous lift. It remains strongly
compatible and fixes the child. The width increments
sum to at most $r_++r_-$. This argument also works
for a specified family of weakly compatible lifts closed
under the required choices of sublifts.
\end{proof}

\begin{example}[Where nondegeneracy is used]\label{ex:degenerate}
Consider $V\rtimes S$ on $V$, with the standard lift for
the empty support as density witness and $C=\log q$.
Now take $T=(0,k\phi)$, $\phi(x)=1$, the standard lift
$F=S_T$ and the translation subgroup $A=\ker\phi$.
The invariant orbit $x+\ker\phi$ misses $V^{S_T}=0$.
The cocycle $g\mapsto gx-x$ in $\ker\phi$ cannot equal
$gv-v$ for any $v\in\ker\phi$, since then $x-v$ would
be a fixed point on this orbit. This is also why
\lemref{lem:affineorigin} was stated for quotients.
\end{example}

\section{What a small support tells us about a tuple}
\label{sec:admissible}

A point in the argument may be an original vertex, a list
of points, an orbit name or a subgroup with some coordinates
attached. The useful size measure will be the cost of
fixing its orbit, even when the orbit is huge.

\begin{definition}\label{def:admissible}
For $x$ in a finite $G$-set we say $P$ \emph{supports
the orbit} of $x$ if $S_P\le\pi G_x$. Equivalently
$G_P=\pi^{-1}S_P$ preserves $Kx$. In the case of a tuple
this always refers to its \emph{joint} $K$-orbit.
Call $x$ \emph{admissible} if there are a bounded
nondegenerate support $P$ for its orbit and a minimal
lift $L$ of $S_P$ such that
\begin{equation}\label{eq:admissible}
                      |(Kx)^L|/|Kx|\ge2^{-Cn}.
\end{equation}
The width and $C$ are uniform over the family of points
under discussion.
\end{definition}

Whenever we construct a new family, its bounds may
depend on the old bounds and the fixed parameters of
the construction. They are always chosen before the
threshold for $n$.

\begin{proposition}\label{prop:admissible}
To every admissible point are associated two $G$-invariant
nonnegative integral ranks $r_\epsilon(x)$, $\epsilon=\pm$,
of sum at most $4C/\log q$. For any bounded nondegenerate
support $P$ for its orbit, any bounded $T\supseteq P$
and any weakly compatible lift $F_T$ of $S_T$,
\begin{equation}\label{eq:rankpoint}
           \frac{|(Kx)^{F_T}|}{|Kx|}
               =q^{-\sum_{\epsilon=\pm}
                         (n-d_\epsilon(T))r_\epsilon(x)}.
\end{equation}
An equivariant image of an admissible point is admissible.
The map on $F_T$-fixed points in the two kernel orbits
is surjective with equal fiber sizes.
\end{proposition}
\begin{proof}
For a witnessing $P$ apply \thmref{thm:ranks} to $G_P$
on $Kx$ in dimension $a=n-|P|\ge n/2$ with constant
$2C$. Since $T$ is the sum of $P$ and a support on the
complement this gives \eqref{eq:rankpoint}. Given another
nondegenerate support $Q$ for the orbit, enclose both
in a nondegenerate $R$. A strongly compatible lift there
has fixed fraction at least $2^{-4C(n-|Q|)}$ by the formula
for $P$. This witnesses the density needed for the action
of $G_Q$. Compare the two formulas at $R$ and with one
more vector outside $R$ to identify both ranks. Conjugation
proves invariance.

For a projection, the kernel orbits map with equal
fibers so the fixed fraction cannot decrease. Take a
maximal partition chain for the original orbit through
the partition by projection. At each level every fixed
parent has the same positive fraction of fixed children.
Counting back up from the leaves gives surjectivity on
fixed points and equal fiber sizes.
\end{proof}

\subsection{Combining points and changing the acting group}
\label{sec:admissibleclosure}

\begin{lemma}\label{lem:admissibleclosure}
The following rules concern admissible points. For a list of
unbounded length, (ii) asserts only that a fixed prefix extends.
\begin{enumerate}
\item A tuple of at most $l$ uniformly admissible points
is admissible for fixed $l$. We can use $4lC$ as density
constant and allow $4lC/\log q$ extra width after enclosing
the individual supports.
\item For a list of arbitrary finite length of uniformly
admissible points, suppose a bounded nondegenerate $P$
already supports the \emph{joint} orbit. Under a weakly
compatible lift of $S_P$ any fixed prefix occurring in
the orbit extends to a fixed representative of the list
in the orbit.
\item If $|Gx|\le2^{Cn}$ then $x$ is admissible. More
generally, for an equivariant map $z\mapsto x$ with $x$
admissible and $|G_x z|\le2^{C'n}$, $z$ is admissible
with density constant $4C+C'$.
\item Passing through a surjective homomorphism over
the same quotient, when the action factors through it,
preserves admissibility in both directions and preserves
the ranks.
\item Suppose $M\le G_Q$ projects onto $S_Q$, where
$Q$ is bounded and nondegenerate. If $M$ contains a
strongly compatible lift with respect to the original
kernel over some bounded nondegenerate support containing
$Q$, an admissible point remains admissible for $M$
on the complementary block.
\end{enumerate}
\end{lemma}
\begin{proof}
For (i) enclose the individual supports, take a strongly
compatible lift and successively enlarge the support
and shrink the lift by \lemref{lem:suborbit} to fix the
prescribed points. The final support $R$ then supports
the joint orbit. Above any fixed prefix the possible
next values constitute one orbit of the prefix stabilizer
in $K$. That orbit and stabilizer are preserved by the
lift. Apply \eqref{eq:suborbit} in the action on the
individual coordinate. The fraction at each step is at
least $2^{-4Cn}$. Multiply using equal fiber sizes.
For (ii) the given support already permits this argument
at each step. Use only positivity, as there is no uniform
density estimate for a list of unbounded length.

For (iii), apply \thmref{thm:smallindex} on the names of
$K$-orbits to find a support for $Kx$, and take a minimal
lift in the point stabilizer. For the more general case
choose $P$ supporting $Kx$. Apply the same theorem in
$G_P\cap G_x$ to the name of $K_x z$. Obtain $Q\supseteq P$
supporting $Kz$. Take a strongly compatible lift $F_Q$
of $S_Q$. For every $x'\in(Kx)^{F_Q}$ this lift is
strongly compatible with $K_{x'}$ by
\eqref{eq:pathrecords} on $Kx$. The group $K_{x'}F_Q$
projects onto $S_Q$ with kernel $K_{x'}$ and acts on
the fiber in $Kz$ over $x'$, of size at most $2^{C'n}$.
Use \thmref{thm:ranks} there with the small-orbit witness.
The fiber has a fixed extension, hence contributes a
fraction at least $2^{-C'n}$. Multiply by the lower
bound $2^{-4Cn}$ from \eqref{eq:rankpoint}.

For (iv) the kernel maps onto the kernel and minimal
lifts map to minimal lifts. Conversely take a minimal
lift in the full preimage of one downstairs. This proves
the density equivalence. Compare \eqref{eq:rankpoint}
on a nondegenerate support and after adding one vector.
Strong compatibility passes to the image by
\eqref{eq:records}, so both ranks agree.

For (v) inside the available lift take a minimal lift
over a common enlargement with the original support of
the point. Enlarge further to fix that point. The orbit
$(M\cap K)x$ is preserved by this lift, so
\eqref{eq:suborbit} for the original action witnesses
density there. No compatibility with $M\cap K$ was
assumed.
\end{proof}

\begin{example}[Arbitrary restriction can lose density]
Let $Z=V^n$. Project $(Z\rtimes S)\times S$ to its last
factor and act on $Z$ through the first group. The last
factor fixes every point. After restriction to
$Z\rtimes\diag S$ the kernel is still transitive, but
a minimal lift over a nondegenerate support of width $t$
with a fixed point has fixed fraction $q^{-n(n-t)}$,
by using that point as origin. This violates any uniform
bound of the form \eqref{eq:admissible}.
\end{example}

\subsection{Conditional ranks}\label{sec:conditionalranks}

Put $r=r_++r_-$ and
$r_\epsilon(y\mid x)=r_\epsilon(x,y)-r_\epsilon(x)$.
We use these expressions for bounded lists of admissible
points, or for sublists of a jointly admissible tuple.
The next calculation is the reason for keeping the two
ranks separate.

Take a nondegenerate $P$ supporting the joint orbit of
$(x,y)$ and a strongly compatible lift $F$ of $S_P$
fixing both entries. Such a lift exists by
\eqref{eq:rankpoint} and conjugation by $K$. On $Ky$
take a maximal partition chain for $G_P$. For each
affine parent $Y$ on the path to $y$, use the child
containing $y$ as origin and write $U_Y$ for the direction.
Write $C_+,C_-$ for the natural and dual modules of the
complementary block, and $A=K_x$. Put
\[
       b:v\longmapsto t_b+c_b v\quad(b\in A_Y),\qquad
                        T_Y(A)=\{t_b:b\in A_Y\}.
\]

\begin{lemma}\label{lem:conditionalrank}
Each $T_Y(A)$ is an $S_P$-submodule and
\begin{equation}\label{eq:conditionalrank}
          r_\epsilon(y\mid x)=\sum_{Y\ {\rm affine}}
                                   [T_Y(A):C_\epsilon],
\end{equation}
where brackets denote simple multiplicities. Consequently
each rank is monotone and submodular, vanishes on the
empty tuple and ignores repetitions.
\end{lemma}
\begin{proof}
For $l\in F$, the commutator $[l,b]\in A_Y$ acts as
the pure translation $(r_Y(\pi l)-1)t_b$, where $r_Y$
denotes the linear action on this layer. These differences
generate a submodule of actual pure translations by
normalization. In the quotient each $t_b$ is fixed.
There are no trivial constituents of $U_Y$ as an
$S_P$-module. Thus the submodule is all of $T_Y(A)$.

For bounded $T\supseteq P$ take a minimal lift $F_T$
inside $F$. At any $F_T$-fixed parent $bY$ meeting $Ay$,
with $b\in A$, transport back by $b^{-1}$. The lift
$b^{-1}F_T b$ is still strongly compatible with the original
kernel and has the same projection. An equal-image layer
has all children fixed. At an affine layer the children
met are exactly $T_Y(A)$. The transported action has the
specified linear part. Use \corref{cor:affineorigin}
to take an origin and count fixed children on this
subspace. Here $T_Y(A)$ is a sum of full natural or dual
modules for $S_P$ \emph{before} restriction to $S_T$.
We make no semisimplicity claim for arbitrary $S_T$-submodules.

All children met by $Ay$ have equal numbers of leaves
in that orbit, so multiplying the fractions gives the
fixed fraction on $Ay$. By the equal fibers of
\propref{prop:admissible} it also equals the ratio of
\eqref{eq:rankpoint} for the pair to that for $x$.
Take $T=P$ and then add a single vector, giving
\eqref{eq:conditionalrank}. For $(x,y,z)$ choose a common
support and lift fixing all three. In the same chain
compare $K_{x,z}\le K_x$ to get
\[
        0\le r_\epsilon(y\mid x,z)\le r_\epsilon(y\mid x).
\]
This gives monotonicity and submodularity. The other
assertions follow directly by equivariant bijections.
\end{proof}

We will later use the following way of computing all the
ranks on a finite list by counting intersections of
events. Let $w$ be jointly admissible. Choose $P,F$ as
above fixing $w$. For each side $\epsilon$ take $F_\epsilon$
\emph{inside} $F$ minimal over the stabilizer after adding
one vector or one functional on that side. Choose uniformly
in $(Kw)^{F_\epsilon}$ and let $E_z^\epsilon$ denote the
event that the current value of the sublist $z$ is fixed
by $F$. Equal fibers and \eqref{eq:rankpoint} give
\begin{equation}\label{eq:rankevents}
          \Pr(E_z^\epsilon)=q^{-r_\epsilon(z)},\qquad
          E_z^\epsilon\cap E_y^\epsilon=E_{z\cup y}^\epsilon .
\end{equation}
Use independent copies for the two sides to read the
sum $r$. These are equalities of finite cardinalities.

\subsection{Fixing an arbitrary number of entries}
\label{sec:fixedlist}

Let $w$ be a finite list of uniformly admissible entries.
The length may be unbounded. Suppose a bounded
nondegenerate $P$ supports its joint orbit. Write
\[
       B=K_{(w)},\qquad H=G_P\cap G_{(w)},\qquad
        D(P,w)=D^\pi(H),\qquad N_0=K\cap D(P,w).
\]
Take a weakly compatible lift $F$ of $S_P$ fixing $w$.
By \lemref{lem:admissibleclosure}(ii) and conjugation
we can even take a strongly compatible one.

\begin{lemma}\label{lem:listnormal}
We have
\begin{equation}\label{eq:listnormal}
\begin{aligned}
 \calN_F(A\cap B)&=\calN_F(A)
                            &&(A\le K,\ {}^F A=A),\\
 F&\le D(P,w),\\
 \calN_F(A)&=\calN_F(N_0)=\calN_F(K)
                            &&(N_0\le A\le K,\ {}^F A=A).
\end{aligned}
\end{equation}
If $M\ge D(P,w)$ with perfect image and $D_M=D^\pi(M)$,
then
\begin{equation}\label{eq:listlarger}
                              D(P,w)\le D_M .
\end{equation}
If $\pi M=S_T$ for a bounded $T$, each of $F$ and $D(P,w)$
normally generates $D_M$ inside $M$.
\end{lemma}
\begin{proof}
For the first line of \eqref{eq:listnormal}, apply
\eqref{eq:pathrecords} to one entry at a time on its
own chain for $G_P$, always replacing $A$ by the
stabilizer already obtained. This retains each individual
density bound. In particular $B$ inherits the weak condition.
Since $H=BF$ and $D(P,w)$ projects onto $S_P$, the image
of $H$ modulo $D(P,w)$ is supplied by $B$. Apply
\eqref{eq:weakvanish} to get $F\le D(P,w)$. Now
$[F,B]\le N_0\triangleleft B$. For the last line we have
$N_0\le A\cap B$ and $F$ acts trivially on
$(A\cap B)/N_0$. Use \eqref{eq:records} and the first
line. For strongly compatible $F$ the same equalities
give the strong condition on $B,N_0$ and each $A$ in
the last line.

For \eqref{eq:listlarger} use $A=M\cap K$, containing
$N_0$. The last line gives weak compatibility. Apply
\eqref{eq:weakvanish} to $AF\to M/D_M$ to put $F$ in
$D_M$. The intersection $D(P,w)\cap D_M$ is normal
in $D(P,w)$ and projects onto $S_P$, hence equals
$D(P,w)$. If $\pi M=S_T$ then $T\subseteq P$ by the
fixed spaces in \eqref{eq:supportmatrix}. Now use
normal generation in \lemref{lem:release} and minimality
of the normal lift.
\end{proof}

In particular if $P$ is enlarged to a bounded nondegenerate
$Q$, then $D(Q,w)\le D(P,w)$. Indeed $D(P,w)\cap G_Q$
is normal in $G_Q\cap G_{(w)}$ and projects onto $S_Q$.

\begin{proposition}[Zero conditional rank]\label{prop:zerorank}
For an admissible $x$ and a nondegenerate support $P$
for $Kx$, the group $D(P,x)$ fixes an arbitrary point $y$
if and only if $(x,y)$ is admissible, $P$ supports the
joint orbit and $r(y\mid x)=0$.
\end{proposition}
\begin{proof}
Choose $F$ strongly compatible over $S_P$ fixing $x$.
For $k_0\in K$, if $k_0x$ is fixed by $F$ then
$k_0^{-1}Fk_0\le D(P,x)$ by \eqref{eq:listnormal} for
the conjugated lift. In fact
\begin{equation}\label{eq:fixedcomm}
 k_0x\in(Kx)^F\quad\Longleftrightarrow\quad
 k_0^{-1}f k_0 f^{-1}\in K\cap D(P,x)\quad(f\in F).
\end{equation}
The converse uses $D(P,x)\le G_x$. If $D(P,x)$ fixes
$y$, the events of fixing $(k_0x,k_0y)$ and $k_0x$ are
the same. Hence the pair has the required support and
density and equality of the fractions gives zero total
conditional rank.

Conversely, under the three conditions on the pair,
\eqref{eq:rankpoint} at $P$ gives equal fractions.
Every point of $K_xy$ is therefore fixed by $F$.
The kernel of the action of $G_P\cap G_x=K_xF$ on
this fiber contains $F$, so is a normal subgroup
projecting onto $S_P$. It contains $D(P,x)$.
\end{proof}

\subsection{The entire fixed set above one support}
\label{sec:fixedsets}

Let $Z$ be a finite $G$-set of uniformly admissible
points. It can contain any number of orbits. A
\emph{fixed set over $P$} is the entire set $Z^F$ for a
weakly compatible lift of $S_P$, where $P$ is bounded
and nondegenerate. It is different from a frame, which
just lists basis vectors and functionals.

\begin{lemma}\label{lem:fixedsets}
All fixed sets over $P$ are conjugate by $K$ and are
also obtained using strongly compatible lifts. If
$P\subseteq Q$ and $X\subseteq Y$ are corresponding
fixed sets, every intermediate nondegenerate support
$R$ has a fixed set between $X$ and $Y$.
\end{lemma}
\begin{proof}
List the points fixed by any minimal lift at $P$.
Their joint kernel orbit is supported by $P$. By
\lemref{lem:admissibleclosure}(ii), one element of $K$
carries them simultaneously into any specified fixed set
there. Apply this inclusion both ways between compatible
lifts, and include a strongly compatible lift. This proves
the first claim without assuming conjugacy of the lifts.

Inside a strongly compatible lift giving $X$, take nested
lifts for $R,Q$ to get $X\subseteq X_R\subseteq X_Q$.
List $X_Q$ with $X$ first. The same fixed-prefix argument
with the lift giving $Y$ finds an element of $K_{(X)}$
carrying $X_Q$ into $Y$. Equality of sizes makes the
image exactly $Y$. The image of $X_R$ does the job.
\end{proof}

A $K$-invariant ambient set is needed in this argument.
If one keeps only the origin of the natural affine
action, the standard linear complement and a conjugate
by a nonzero translation have different fixed counts
on that singleton.

\lead{Restriction to the stabilizer or the normal lift}
Let $w$ list $X$ and let $H'$ be $G_P\cap G_{(w)}$ or
$D(P,w)$. Both contain a strongly compatible original
lift fixing $w$, still strongly compatible for the new
kernel by \eqref{eq:listnormal}. Thus
\lemref{lem:admissibleclosure}(v) applies. Throughout this
argument $Q\supseteq P$ is bounded and nondegenerate.
Then
every fixed set over $Q$ containing $X$ is obtained by an
original strongly compatible lift fixing $X$. It lies
in $D(Q,w)\le D(P,w)$ and is strongly compatible with
both new kernels, since they contain $K\cap D(Q,w)$
and are normalized by the lift.

If $Q$ supports the $(H'\cap K)$-orbit of an additional
admissible short tuple $z$, then
\begin{equation}\label{eq:restrictnormal}
             D^\pi(H'\cap G_Q\cap G_z)\le D(Q,z).
\end{equation}
Indeed take an original strongly compatible lift at $Q$
inside $H'$ as above. After restriction, use
\eqref{eq:rankpoint} and conjugation by $H'\cap K$ to
make it fix $z$. It remains strongly compatible with the
original kernel and therefore lies in $D(Q,z)$. So the
intersection of the latter group with the ambient group
on the left is normal there and projects onto $S_Q$.
The same reasoning gives $D(P,w)\le D(P,z)$ if every
entry of $z$ is in $X$.

\lead{Restrictions of records}
For $F_1\le F$ restrict each record of $\calN_F(A)$
to $F_1$, separate the new factor orbits and omit
pointwise trivial records. This gives $\calN_{F_1}(A)$
by the same chain, now possibly nonmaximal. In particular
equalities of records remain equalities. Thus a sublift
in the preceding construction, even over a degenerate
support, is weakly compatible with the two new kernels
if it is weakly compatible with the original one. One
can work with strongly compatible lifts throughout,
or with a conjugation-invariant family of weakly
compatible lifts nonempty at the empty support and
closed under the required sublift choices. It gives
the same fixed sets over nondegenerate supports by
\lemref{lem:fixedsets}. For \eqref{eq:rankevents}
the two one-sided sublifts must still lie inside
the given lift.

\begin{example}[A single weakly compatible lift need not suffice]
Take $V=\FF_2^n$, $\Omega=V\setminus\{0\}$ and
\[
         G=S^V\rtimes(V\rtimes S),\qquad
         K=S^V\rtimes V,\qquad O=V\times\Omega .
\]
The affine group permutes the fibers and the base group
acts naturally in each fiber independently. The standard
lift is strongly compatible. It fixes the zero fiber
pointwise, and on adding a nonzero vector $v$ it fixes
both the zero and $v$ fibers. Thus $r_+=1,r_-=0$.
Instead use the section
\[
                s\mapsto(a_s,0,s),\qquad a_s(0)=1,\qquad
                    a_s(u)=s\quad(u\ne0).
\]
It is a section since the linear group preserves zero
and its complement. Its image $F$ is weakly compatible.
Only the simple factor at zero is preserved by all of
$F$, and there it acts trivially. For $T=(kv,0)$ the
unique sublift $F_T$ inside $F$ acts by nontrivial inner
automorphisms on the factor at $v$. In that fiber only
the second coordinate $v$ is fixed, by
\eqref{eq:supportmatrix}. Thus
\[
     |O^F|=2^n-1,\qquad |O^{F_T}|=2^n,\qquad
            |O^F|/|O^{F_T}|=1-2^{-n}\ne2^{-r_+}.
\]
This shows exactly where compatibility of the chosen
sublift enters \eqref{eq:rankevents}.
\end{example}

\section{Supports that remember the action upstairs}
\label{sec:actualsupports}

Knowing the subspaces fixed by a matrix need not tell us
which points above them are fixed. We will attach a
subgroup of the extension to the support. The main result
of this section, \thmref{thm:countsupports}, bounds the
number of different such groups above a given one. The
bound is independent of the size of the extension and
of the number of hidden points.

\subsection{The group of a support}

For $M\le G$ with perfect image continue to write
$D_M=D^\pi(M)$, using $\pi M$ as codomain.

\begin{definition}\label{def:actualsupport}
Call $J\le G$ a \emph{support group} if
\begin{equation}\label{eq:supportgroup}
               J=D_J,\qquad \pi J=S_T,\qquad J\ge D(P,x)
\end{equation}
for an admissible point $x$ and a bounded nondegenerate
$P$ supporting $Kx$. We call $(P,x)$ a witness. The
empty tuple is allowed. The support $T$, possibly
degenerate, is determined by the fixed spaces in
\eqref{eq:supportmatrix}. Write $T(J)=T$. We have
$T(J)\subseteq P$.
\end{definition}

Bounds on all witnesses are uniform. If $M\ge J$ and
$\pi M$ is the pointwise stabilizer of a bounded support,
then $D_M\ge J$. Indeed by \lemref{lem:listnormal} the
normal closures of the witness group in $J$ and $M$ are
$J$ and $D_M$, respectively. Hence $D_M$ is the largest
support group in $M$ in this situation. The group generated
by two support groups is a support group, using
\eqref{eq:supportgen} and this maximality for both.
The witness requirement matters. For $S\times S$ projected
to the first factor, $D_G=S\times1$ despite perfectness
of $G$. The diagonal equals its own least normal lift but
has no witness in this extension.

For an admissible point $x$ put
\begin{equation}\label{eq:groupsupportpoint}
      T(x)=\min\{T:S_T\le\pi G_x\},\qquad
      J_x=D_{G_{T(x)}\cap G_x}.
\end{equation}
The minimum is taken among bounded supports. Intersect
inside one nondegenerate support for the orbit, then
intersect with any competing support. Formula
\eqref{eq:supportgen} proves minimality. When $S_T\le\pi G_x$
put $D(T,x)=D_{G_T\cap G_x}$ also for degenerate $T$.
For nondegenerate $P\supseteq T$, the group
$D(T,x)\cap G_P$ is normal in $G_P\cap G_x$ and
projects onto $S_P$. Thus $D(T,x)\ge D(P,x)$ and
$D(T,x),J_x$ are support groups.

\begin{lemma}\label{lem:fixsupportgroup}
Whenever $S_T\le\pi G_x$, and for any support group $J$,
\begin{equation}\label{eq:fixsupportgroup}
       D(T,x)=D_{J_x\cap G_T},\qquad
       J\text{ fixes }x\quad\Longleftrightarrow\quad J\le J_x .
\end{equation}
In particular $J_{x,y}\le J_x,J_y$.
\end{lemma}
\begin{proof}
The subgroup $J_x\cap G_T$ is a normal lift in
$G_T\cap G_x$. Its least normal lift is invariant under
conjugation by that ambient group. Conversely $D(T,x)$
is normal inside $J_x\cap G_T$ and projects onto $S_T$.
This gives equality. If $J$ fixes $x$, then
$T(x)\subseteq T(J)$ and $J$ lies in $G_{T(x)}\cap G_x$.
Use the largest support group there. The converse follows
from the definition.
\end{proof}

For ordered bases $a_T$ of the two subspaces of $T$ put
$c_J=(a_{T(J)},J)$, acting by conjugation on the second
entry. The witness $D(P,x)$ fixes it, so it is admissible
by \propref{prop:zerorank} and projection. Its stabilizer
is $G_{T(J)}\cap N_G(J)$ with image $S_{T(J)}$. In that
stabilizer $J$ is a normal lift and $J=D_J$. Hence
\begin{equation}\label{eq:supportname}
                     T(c_J)=T(J),\qquad J_{c_J}=J .
\end{equation}
The identity coset in $G/J$ is admissible by the same
witness. We may forget the bases in $c_J$ on any one
chosen kernel orbit. This gives a $K$-equivariant
bijection, since $K$ fixes all bases. It is also
$G_P$-equivariant on a nondegenerate enlargement
$P\supseteq T(J)$, so both ranks are unchanged.
The bases can be chosen separately for each group.

If a support group $I$ preserves $J$ by conjugation, its
projection preserves both subspaces of $T(J)$. The action
there is trivial by \lemref{lem:supportindex} applied
to $S_{T(I)}$ itself, since the dimensions are bounded.
Thus $I$ fixes $c_J$ and $I\le J$. If just a weakly
compatible lift $F$ over a nondegenerate $P$ preserves
$J$, it also fixes the bases, so
$F\le D(P,c_J)\le J$ by \eqref{eq:listnormal}.
The converse implications follow by conjugation in $J$.

\subsection{When two choices have a common subgroup}
\label{sec:commonliftgroup}

Put
\[
        h_\epsilon(x)=d_\epsilon(T(x))+r_\epsilon(x),\qquad
                          h=h_++h_- .
\]
All summands are monotone on appending entries by
\eqref{eq:groupsupportpoint} and \lemref{lem:conditionalrank}.

\begin{lemma}\label{lem:equalheight}
For jointly admissible $x,y$,
\begin{equation}\label{eq:equalheight}
   h(x,y)=h(x)\quad\Longleftrightarrow\quad J_x=J_{x,y}
                    \quad\Longleftrightarrow\quad J_x\text{ fixes }y.
\end{equation}
More generally, for a bounded support $T$,
\begin{equation}\label{eq:commonliftgroup}
   r(y\mid x)=0,\quad S_T\le\pi G_{x,y}
          \quad\Longrightarrow\quad D(T,x)=D(T,(x,y)).
\end{equation}
\end{lemma}
\begin{proof}
The second equivalence in \eqref{eq:equalheight} follows
from \eqref{eq:fixsupportgroup}. If the two groups are
equal, the supports are equal. Use the first formula
of \eqref{eq:fixsupportgroup} on a common nondegenerate
enlargement $P$ to recover the same group $D(P,x)$
and $D(P,(x,y))$. Then \propref{prop:zerorank} gives
zero conditional rank.

To prove \eqref{eq:commonliftgroup} enclose $T$ in a
nondegenerate $P$. By \propref{prop:zerorank} $D(P,x)$
fixes $y$, hence equals $D(P,(x,y))$. Indeed it is a
normal lift in the smaller stabilizer and has no proper
normal lift in itself. Put $H=G_T\cap G_x$ and
$H'=G_T\cap G_{x,y}$. We have $H=H'(K\cap H)$ and
$K\cap H$ normalizes $D(P,x)$. Thus the conjugates of
the common group in $H$ and $H'$ are the same. By
\lemref{lem:listnormal} the respective normal closures
are $D(T,x)$ and $D(T,(x,y))$. This proves the implication
even for degenerate $T$. Finally equality of heights gives
$T(x)=T(x,y)$ and $r(y\mid x)=0$ by monotonicity. Use
\eqref{eq:commonliftgroup} with this $T$.
\end{proof}

In particular $r(x)=0$ implies $J_x=D_{G_{T(x)}}$,
normalized by $K$, by taking the empty tuple as condition.
If $r(x\mid y)=r(y\mid x)=0$ and $T$ supports each orbit
separately, we have the useful test
\begin{equation}\label{eq:twopointtest}
            S_T\le\pi G_{x,y}
                \quad\Longleftrightarrow\quad D(T,x)=D(T,y).
\end{equation}
Use \eqref{eq:commonliftgroup} in both directions for
necessity and surjectivity of the common lift for sufficiency.

\subsection{Counting the underlying coordinates as ranks}
\label{sec:shearranks}

Fix a jointly admissible tuple $w$ and a nondegenerate
$P$ supporting its orbit. Put $a=n-|P|$ and
$C_+=P_-^\perp,\ C_-=P_+^\perp$ on the two sides.
Let $A_+$ be the shears $1+b$ where $b:P_+\to C_+$
is extended by zero on $C_+$. Use the dual construction
for $A_-$. For $\epsilon=\pm$ form the projection
\begin{equation}\label{eq:shearprojection}
       H^\epsilon=\pi^{-1}(A_\epsilon\rtimes S_P)
                   \onto S_P,\qquad
                       N^\epsilon=\pi^{-1}A_\epsilon .
\end{equation}

\begin{lemma}\label{lem:shearranks}
Every sublist $x$ of $w$ is admissible for this projection,
and the two ranks in dimension $a$ satisfy
\begin{equation}\label{eq:shearranks}
    r_\epsilon^{H^\epsilon}(x)=h_\epsilon(x),\qquad
    r_{-\epsilon}^{H^\epsilon}(x)=r_{-\epsilon}(x).
\end{equation}
In particular each $h_\epsilon$ is submodular.
\end{lemma}
\begin{proof}
Choose a strongly compatible lift $F\le G_P$ of $S_P$
fixing $w$. It and its sublifts remain strongly compatible
with the new kernel. The original chief series inside
$K$ has terms normal in $N^\epsilon$ and only an abelian
layer is added at the top. Apply \eqref{eq:records}.

For each $x$ the set of $K$-orbits in $N^\epsilon x$
is $A_\epsilon/A_\epsilon(x)$, where
\begin{equation}\label{eq:shearstabilizer}
        A_\epsilon(x)=A_\epsilon\cap \pi G_x
                  =\{1+b:b|_{T_\epsilon(x)}=0\}.
\end{equation}
For the positive side the intersection is an additive
subgroup invariant under $S_P$, since $S_P\le\pi G_x$.
Differences of middle-block shears and their products
yield all matrix units with all field multiples. Thus
each row of $b$ can be chosen independently from the
same row space. Let $U\le P_+$ be its common kernel.
These shears and $S_P$ generate $S_{(U,P_-)}$ by
\eqref{eq:supportmatrix}, so $T_+(x)\subseteq U$.
Conversely $S_{T(x)}\le\pi G_x$ and a shear killing
$T_+(x)$ already fixes $P_-$ pointwise. The negative
case is dual.

Put $d=d_\epsilon(T(x))$. The block set consists of
$d$ copies of the complementary module of sign $\epsilon$.
Only the original block is fixed by $F$ and the fixed
fraction there is $q^{-ar(x)}$ by \eqref{eq:rankpoint}.
Thus the total fraction is $q^{-a(d+r(x))}$. Taking
$x=w$ proves admissibility over the new kernel, with
the empty support on the complementary block.

Inside $F$ take a minimal lift $F_\epsilon$ for the
stabilizer after adding one coordinate on the same side.
It fixes $q^d$ blocks. Each has a shear representative
$1+b$ fixed by this stabilizer, since a map from
$T_\epsilon(x)$ to the fixed line extends to $P_\epsilon$
with the same target. Transport a block back by any
lift of such a shear. The conjugated lift still lies
in $G_P$, is strongly compatible with the original
kernel and has the same projection. Its fixed fraction
within that block is $q^{-ar(x)+r_\epsilon(x)}$ by
\eqref{eq:rankpoint}. The ratio of the two total
fractions is $q^{d+r_\epsilon(x)}$. Comparing with
\eqref{eq:rankpoint} in dimension $a$ gives
\eqref{eq:shearranks}. Use \lemref{lem:conditionalrank}
in the new action for submodularity.
\end{proof}

\subsection{One probability space for all overgroups}
\label{sec:countsupports}

\begin{lemma}\label{lem:eventcount}
In a finite probability space with positive point weights
let a family of events contain the entire space and a
least event, and be closed under intersections. Suppose
$d$ is a nonnegative integer, every event has probability
$q^{-j}$ for some $j\in\{0,\ldots,d\}$, and the least
event has probability $q^{-d}$. The number of distinct events is at most
\begin{equation}\label{eq:eventcount}
          G_q(d)=\sum_{i=0}^d \genfrac{[}{]}{0pt}{}{d}{i}_q,\qquad
                 \genfrac{[}{]}{0pt}{}{d}{i}_q=\prod_{j=0}^{i-1}
                                    \frac{q^d-q^j}{q^i-q^j}.
\end{equation}
\end{lemma}
\begin{proof}
Multiply masses by $q^d$. Start with the least event of
mass one. Choose a point outside the current event
proportionally to its weight and move to the smallest
event containing the current one and this point. If
the current mass is $q^j$ and the event lies inside a
specified event of mass $q^i$, $j<i$, the chance of
remaining inside it is $(q^i-q^j)/(q^d-q^j)$. Skipping
levels omits factors at most one. Backward induction
on $j$ gives probability at least $\genfrac{[}{]}{0pt}{}{d}{i}_q^{-1}$
of reaching the specified event. Two distinct events of
that mass cannot both be reached. Sum the resulting
bounds over $i$.
\end{proof}

This is a counting argument on a finite set. It introduces
no random choices into the algorithm.

\begin{theorem}[Number of support groups]\label{thm:countsupports}
Let $P$ be a bounded nondegenerate support for the orbit
of an admissible $z$. The number of distinct support
groups containing $D_0=D(P,z)$ is at most
\begin{equation}\label{eq:countsupports}
                             G_q(2|P|+r(z)).
\end{equation}
Under inclusion, $r_\epsilon$ and $h_\epsilon$ of their
names $c_J$ are nonincreasing, and $h$ strictly decreases
under strict inclusion. A strict chain with the same
projection has at most $r(z)$ steps.
\end{theorem}
\begin{proof}
Make one tuple $w$ containing the two bases $a_P$, $z$
and all the $c_J$ in question. Since $D_0$ fixes all
the added data at once, apply \propref{prop:zerorank}
with those data treated as \emph{one} point. Thus $w$
is jointly admissible with orbit supported by $P$ and
$r_\epsilon(w)=r_\epsilon(z)$. The bases force $T(w)=P$.
All sublists are uniformly admissible by projection.
In particular no bound on the length of $w$ was used.

If $J\le B$ then $J$ fixes $c_B$, giving
$h(c_J,c_B)=h(c_J)$ by \eqref{eq:equalheight}.
Monotonicity of the summands gives $h_\epsilon(B)\le
h_\epsilon(J)$ and $r_\epsilon(B)\le r_\epsilon(J)$.
Equality of $h$ would also give $B\le J$. If the
projections are equal, all strict decrease is in $r$
and each rank is bounded by the corresponding rank of $w$.

Now use the two projections \eqref{eq:shearprojection}
on this same tuple. Apply \eqref{eq:rankevents} on the
positive side of the positive projection and the negative
side of the negative projection. Take independent copies
of the two spaces. By \eqref{eq:shearranks} each sublist
$x$ yields an event of probability $q^{-h(x)}$, with
intersection corresponding to concatenation. The empty
and full lists give the greatest and least events. Equal
events for $c_J,c_B$ would imply $J=B$ by
\eqref{eq:equalheight}, since each would have the
probability of the intersection. Use \lemref{lem:eventcount}
with $d=h(w)=2|P|+r(z)$.
\end{proof}

\subsection{Classes defined by the kernel ranks}
\label{sec:rankclasses}

Take a finite $G$-set of uniformly admissible points.
Write $y\preceq x$ if $r(y\mid x)=0$. This relation is
transitive by submodularity. Write $x\sim y$ when both
directions hold and put $X=[x]$. This is an equivariant
quotient, so $X$ is admissible. Enlarging the point set
does not affect stabilizers or ranks on old class orbits.
Intersect a new class with the old points to recover the
old class, and use any old representative to recover the
new class.

For any admissible $v$ there are at most $G_q(r(v))$
classes with $y\preceq v$. Otherwise take a list with
one more representative than this bound and append $v$.
Its length is bounded before $n$ is chosen. Use the
product of both spaces in \eqref{eq:rankevents}. All
sublist events contain the event of $v$ by submodularity.
Representatives have equal events exactly when they are
in the same class. This contradicts \lemref{lem:eventcount}.

\begin{lemma}[Rank of a class]\label{lem:rankclass}
For uniformly admissible $x,z$,
\begin{equation}\label{eq:rankclass}
                   r(x\mid X,z)=0\quad\Longleftrightarrow\quad
                          r(x\mid z)=0 .
\end{equation}
In particular $r(X)<r(x)$ if $r(x)>0$.
\end{lemma}
\begin{proof}
The implication from right to left is submodularity.
Suppose $r(x\mid z)>0$. Choose a nondegenerate $P$
supporting the joint orbit and a strongly compatible lift
$F$ of $S_P$ fixing $x,z$. In \eqref{eq:conditionalrank}
on $Kx$ take the last parent $Y$ with positive contribution.
Put $A=K_z$, $U=A_Y$ and $A_*=K_{x,z}$.

We claim $y=bx\preceq(x,z)$ for every $b\in U$.
Choose $Q\supseteq P$ supporting the orbit of $(x,z,y)$
and a strongly compatible lift of $S_Q$ fixing all three.
Consider $A_*y$ on the original chain. Until $Y$ it
meets only the path of $x$. At $Y$, $A_*$ fixes the
child of $x$. Taking it as origin leaves only the bounded
multiplicity action on the other children. Thus the
set of children met is fixed pointwise by the lift, by
\lemref{lem:supportindex}. Farther down, equal-image
layers have every child fixed at each fixed parent as
in \thmref{thm:ranks}. At any later affine parent $Y'$
on the original path, $A_{Y'}$ fixes the child of $x$
by the choice of $Y$ and \eqref{eq:conditionalrank}.
Every parent met at that level is $abY'$ for $a\in A_*$
with $ab\in A$. Its stabilizer in $A$ therefore fixes the
corresponding child. Only one child can meet $A_*y$ there
and it is preserved by the lift. All of $A_*y$ is thus
fixed pointwise. Equal fixed fibers and
\eqref{eq:rankpoint} give the claim.

By the preceding class count,
$[U:U\cap K_X]\le G_q(r(x,z))$. Return to $P,F$.
Since $X$ is an equivariant image of $x$, the lift already
fixes $(x,z,X)$ and $P$ supports its orbit. At the same
$Y$, the additive index of
$T_Y(K_{z,X})\le T_Y(K_z)$ is at most this group index,
by comparing child orbit sizes. Proper inclusion would
give at least one entire natural or dual complementary
module in the quotient, with index at least $q^{n-|P|}$,
a contradiction. Indeed if each point uses density
constant $C$, then $D=\ceil{8C/\log q}$ bounds $r(x,z)$.
The counting contradiction required only lists of length
at most $G_q(D)+3$, and $q^{n-|P|}>G_q(D)$ can be
imposed in advance. The positive contribution survives
conditioning on $X$. This proves \eqref{eq:rankclass}.
Take $z$ empty and use $r(x,X)=r(x)$ for the last assertion.
\end{proof}

\section{One kernel for an entire class}\label{sec:classkernel}

Consider a finite $G$-invariant family of support groups
with uniform witness bounds. A position $i$ here is the
group $J_i$ itself, acted on by conjugation, with no
extra labels or bases. There is exactly one position
per group. Let $X$ be a nonempty rank class of these
positions and set
\begin{equation}\label{eq:classkernel}
      Z=K_X,\qquad Z_i=Z\cap G_i,\qquad
      N=\bigcap_{i\in X}Z_i,\qquad \bar Z=Z/N .
\end{equation}
Here $K_X$ is the setwise stabilizer and $N$ is the
pointwise stabilizer. Both are normal in $G_X$. The
action of $Z$ on $X$ need not be transitive.

\begin{theorem}\label{thm:classkernel}
For fixed field and witness bounds, there are constants
$b,C$ such that for all sufficiently large $n$,
\begin{equation}\label{eq:classestimates}
              [Z_i:N]\le b\quad(i\in X),\qquad
                         |\bar Z|\le q^{Cn}.
\end{equation}
For each $i\in X$ there exists a list in $X$ of uniformly
bounded length starting with $i$ whose pointwise
stabilizer in $Z$ is $N$. If $L\le G_X$
is a strongly compatible lift of $S_P$ fixing $i$ for a
bounded nondegenerate support $P$, then
\begin{equation}\label{eq:classcentralizer}
             |C_{\bar Z}(L)|\le b\,G_q(2|P|+r(i)).
\end{equation}
For the last bound take $n$ sufficiently large also for
the prescribed width bound.
\end{theorem}

\begin{lemma}\label{lem:smallsuborbits}
Let $Z\triangleleft H$ act on a nonempty finite $X$,
with the action extending to $H$, and suppose
\[
                       |Z_x y|\le m\qquad(x,y\in X)
\]
for a positive integer $m$. There is $N_0\le Z$ normal
in $H$ with all orbits of size at most $m^2$, containing
the pointwise stabilizer in $Z$ of a nonempty list of
length at most $(m^2)^{m-1}$.
\end{lemma}
\begin{proof}
Let $a(t)$ be the smallest maximum orbit length of a
pointwise stabilizer of a list of length between one
and $t$. It is nonincreasing between $m$ and one. For
some $t=(m^2)^j$ with $0\le j\le m-1$ we therefore have
$a(t)=a(m^2t)=a$. Take a stabilizer $B$ attaining $a(t)$
and let $N_0$ be generated by all its $H$-conjugates.

For any $1\le l\le m^2$ such conjugates $B_1,\ldots,B_l$,
their intersection stabilizes a list of length at most
$m^2t$ pointwise and is its full stabilizer in $Z$.
Thus at some $y$ the intersection has orbit length $a$,
and each $B_j y$ is that same orbit. Their generated
group $D$ preserves the common set, so $[D:D_y]=a$.
For every $x$,
\[
                  |Dx|\le[D:D_y]\,|Z_y x|\le m^2 .
\]
If $|N_0x|>m^2$, start with a singleton orbit and
successively add a conjugate increasing the orbit.
While the whole orbit has not been reached such a
conjugate exists, since otherwise every generator would
preserve the current set. After at most $m^2$ additions
we contradict the bound just proved.
\end{proof}

\begin{proof}[Proof of \thmref{thm:classkernel}]
For $i,j\in X$ choose a bounded nondegenerate $Q$
supporting their joint orbit. By \eqref{eq:twopointtest}
we have $D(Q,i)=D(Q,j)$. This group is normalized by
$Z_i$ and contained in $J_j$. Thus every group named
in $Z_i j$ contains it. By \thmref{thm:countsupports}
we have $|Z_i j|\le m$ with $m=G_q(2p_0+r_0)$, where
$p_0$ bounds the widths needed for pairs and $r_0$
bounds single ranks.

There is an extra input peculiar to group names. For
$j\in X$, $J_j\le G_X$, and by \eqref{eq:fixsupportgroup}
and the discussion after \eqref{eq:supportname},
\begin{equation}\label{eq:groupnameseparate}
             J_j\text{ fixes }y\in X\quad\Longrightarrow\quad J_j\le J_y .
\end{equation}
If $y\in Zj$, equal orders force equality, hence $y=j$.

Apply \lemref{lem:smallsuborbits} to $H=G_X$. The orbit
$N_0j$ is preserved by $J_j$. By the witness and
\lemref{lem:listnormal}, $J_j$ is normally generated
inside itself by a minimal lift over a nondegenerate
support of bounded width. By \lemref{lem:supportindex}
that lift acts trivially on the at most $m^2$ points,
and so does $J_j$. Equation \eqref{eq:groupnameseparate}
forces $N_0j=\{j\}$ for all $j$. Thus $N_0\le N$.
The subgroup $B$ in the lemma contains $N$, so
$B=N_0=N$. Prepending any desired point to the list
does not change its pointwise stabilizer. Fixing the
original $l$ entries successively in $Z_i$ yields
\[
               [Z_i:N]\le m^l\le m^{(m^2)^{m-1}}=:b.
\]

For $j\in Zi$ there is $Q$ of width at most $p_0$ with
$J_j\ge D(Q,i)$. There are at most $(p_0+1)q^{2p_0n}$
such supports by counting bases on both sides, and at
most $m$ different $j$ for each $Q$. This gives
$|\bar Z|\le(p_0+1)q^{2p_0n}mb$. For $\bar z\in C_{\bar Z}(L)$
the point $j=\bar z i$ is fixed by $L$. Thus $P$ supports
the orbit of $(i,j)$ and $J_j\ge D(P,i)$ by
\eqref{eq:twopointtest}. There are at most $b$ preimages
of each such $j$ in $\bar Z$. Apply \thmref{thm:countsupports}
once more.
\end{proof}

If a larger family also contains other kinds of points,
restrict to the group names and their translates. For a
class meeting these names, the original class and its
intersection determine each other equivariantly. The
setwise stabilizer is unchanged. An arbitrary admissible
$x$ may be supplied with the additional name $j(x)=J_x$.
It lies in the same rank class since $x$ determines the
name and $J_{j(x)}=J_x$ fixes $x$, by
\eqref{eq:equalheight}. Forgetting the attached bases
preserves the kernel stabilizers and ranks by
\eqref{eq:supportname}.

The order bound concerns only the action on group names.
For example take $G=K\times S$ projected to $S$ and
include a regular $K$-set on which $S$ acts trivially.
Its points have rank zero, as does the group name
$1\times S$. The kernel acts faithfully on the points
and trivially on that name.

\section{The action supplied by a small kernel}\label{sec:smallkernel}

To choose bijections simultaneously we need more than a
bound on the number of permutations of a class. We will
find a normal subgroup acting by translations on each
orbit. First we prove a statement about a group with
one local section.

\subsection{An extension split on one large block}
\label{sec:localsection}

In this subsection use $V=k^a$ and $S=\SL(V)$.
Suppose $\pi:D\onto S$ has kernel $R$ and
\begin{equation}\label{eq:smallkernel}
 D=D^\pi(D),\qquad |R|\le q^{Ca},\qquad
 \pi\text{ splits on a standard }\SL_{a-t}(k).
\end{equation}
A change of basis is allowed. The field and bounds on
$C,t$ are fixed.

\begin{lemma}\label{lem:smallkernel}
For sufficiently large $a$,
\begin{equation}\label{eq:smallkernelstructure}
 \begin{aligned}
    R&=[D,R],& R'&\le Z(D),\\
    R/R'&\simeq V^u\oplus(V^*)^v,& u+v&\le C
 \end{aligned}
\end{equation}
as abelian groups with $S$-action in the second line.
Here $R$ is a $p$-group of class at most two and $R'$
is elementary abelian. For $A\triangleleft D$ inside
$R$ with $C_A(D)=1$, the quotient map embeds $A$ into
the displayed sum and $[R,A]=1$.
\end{lemma}
\begin{proof}
Modulo $[D,R]$ we have a central extension with a section
over the given block. The splitting argument in
\propref{prop:twokernels} releases the support and gives
a section over $S$. The total group is perfect since
$D=D^\pi(D)$, so the central kernel is trivial.
Also every nontrivial image of $D$ has order at least
$|\PSL_a(k)|\ge q^{\floor{a^2/4}}$. Indeed the kernel
of such an image projects into the center of $S$.

\lead{Chief factors}
Take a $D$-chief series inside $R$. A nonabelian chief
factor $T^e$ would have $e\le Ca\log q$, so
$e!<|\PSL_a(k)|$. Then $D$ preserves each factor.
By Schreier's theorem and perfectness it induces only
inner automorphisms there. Their order is also below
the lower bound for a nontrivial image of $D$. Thus
$D$ acts trivially on this chief factor, contradicting
the conjugation action of the factor on itself.

Each abelian chief factor is an irreducible prime-field
$D$-module. For any minimal lift at the empty support
the fixed codimension times the logarithm of the prime
is at most $Ca\log q$. Apply \lemref{lem:specifiedprojection}
with constant $C\log q$ and ambient group $D$. For a
nontrivial action the multiplicity map is trivial since
$D=D^\pi(D)$, so the module is a single natural or
dual copy. In all cases $R$ acts trivially. Thus the
chief series is a central series for $R$ and $R$ is
nilpotent.

\lead{An identity on abelian sections}
Let $M$ be a $D$-invariant abelian section of $R$ on
which the action factors through $S$. Its simple factors
are natural, dual or trivial of prime order by the same
size argument. Take disjoint coordinate blocks $I,J$,
each of dimension at least three, in any basis. Let
$\mathfrak a_I,\mathfrak a_J$ be the integral augmentation
ideals of their special linear groups, acting on $M$.
Then
\begin{equation}\label{eq:disjointaugmentation}
                          \mathfrak a_I\mathfrak a_J M=0.
\end{equation}
The two operator ideals commute and each equals its
square. Indeed $g\mapsto g-1\bmod\mathfrak a^2$ is a
homomorphism from a perfect group to an abelian group
whose image generates $\mathfrak a/\mathfrak a^2$.
The product kills every simple layer, so a sufficiently
high power kills $M$. Idempotence gives the identity.

\lead{The abelianization}
Put $B=R/R'$. We have $B=[S,B]$. On $B$ write
$B_{ij}(x)=u_{ij}(x)-1$. Formula
\eqref{eq:disjointaugmentation} gives zero products on
four distinct indices. The shear conjugations in
\secref{sec:recoverroots} give the same-row, same-column
and same-root identities and then \eqref{eq:rootproduct}.
These calculations hold in the endomorphism ring of
an abelian group. Since $B_{ij}(x)^2=0$ and
$u_{ij}(x)^p=1$, we have $pB_{ij}(x)=0$. Root differences
generate $B$, so $pB=0$.

Also $B^S=0$. If $0\ne z\in B^S$, choose a prime-field
functional taking value one at $z$. Its action differences
give a cocycle in the annihilator of $z$. On every simple
factor of this submodule all such cocycles are principal,
by \lemref{lem:affineorigin}, perfectness and the field
trace pairing. Subtract first in a quotient and then in
the submodule, along a composition series. This produces
an $S$-invariant functional still taking value one on $z$,
contradicting $B=[S,B]$.

We can now repeat the argument from \eqref{eq:rootimages}
through field recovery. The two uses of complete reducibility
there were that root difference images generate the whole
module and that the fixed space is zero. We just proved
both directly. This gives the natural and dual summands
of \eqref{eq:smallkernelstructure}, with the multiplicity
bound from the order.

\lead{Commutators}
Write $\gamma_1=R$ and $\gamma_{j+1}=[R,\gamma_j]$.
Modulo $\gamma_3$ the commutator gives an $S$-equivariant
biadditive map with generating image
\[
                B\times B\longrightarrow M=\gamma_2/\gamma_3 .
\]
It vanishes on inputs supported on disjoint coordinate
blocks. Each input is a sum of differences from its
own block group and the other block group fixes it.
Thus the value lies in \eqref{eq:disjointaugmentation}.
Two independent inputs in natural copies can be put in
disjoint blocks. For dependent nonzero inputs, split
one into two vectors each independent of the other.
The same holds for dual copies. Thus same-sign pairings
vanish.

For opposite signs a pairing vanishes when $f(x)=0$ by
the same block argument. For fixed nonzero $x$ it therefore
factors additively through $f(x)$. For independent $x,y$
take $f(y)=0$ and prescribe $f(x)$ arbitrarily. Comparing
$x+y$ to $x$ identifies the two additive maps. Interchange
$x,y$ and use an intermediate independent vector for
dependent pairs. Hence the pairing on natural copy $i$
and dual copy $j$ is $\alpha_{ij}(f(x))$ for an additive
map $\alpha_{ij}:k\to M$. It follows that $S$ fixes $M$
pointwise.

In $R/\gamma_4$ the subgroup $\gamma_3/\gamma_4$ is
central. Fix $z$ in any one natural or dual copy of $B$.
For each generating value just described, rechoose $x,f$
in the original two copies keeping $f(x)$ unchanged. If
$z$ is natural choose nonzero $f$ vanishing on $z$ and
then solve for $x$. If $z$ is dual choose nonzero $x$
in its kernel and solve for $f$. A lift of $z$ now has
central commutators with the lifts of both $x,f$, so
centralizes their commutator. Any other lift of the
generating value differs by a central element. Hence
these lifts of $z$ centralize the image of $\gamma_2$.
They generate $R$ together with $\gamma_2$. The latter
is itself abelian modulo $\gamma_4$, since commutation
with any one of its elements gives a homomorphism to
the center and thus kills $R'$. We get $\gamma_3=\gamma_4$,
hence $\gamma_3=1$ by nilpotence.

Now $R'=M$ is elementary abelian and central in $D$.
Both $R'$ and $B$ are killed by $p$, so $R$ is a
$p$-group, possibly with elements of order four when
$p=2$. Finally $A\cap R'=1$ and $[R,A]\le A\cap R'$,
proving the last assertions.
\end{proof}

\subsection{Including the unipotent blocks in the kernel}
\label{sec:classaction}

Return to $G\onto S=\SL_n(k)$ and the rank class $X$
of group names in \secref{sec:classkernel}. With $Z,N$
as in \eqref{eq:classkernel}, put
\begin{equation}\label{eq:classaction}
 \begin{gathered}
       T=T(X),\qquad W=T_-^\perp/(T_+\cap T_-^\perp),\\
       D=J_X N/N\le G_X/N,\qquad
       A=D\cap\bar Z,\qquad B_X^0=K\cap J_X .
 \end{gathered}
\end{equation}

\begin{theorem}\label{thm:classaction}
We have $B_X^0\triangleleft G_X$, and for every support
group $M\le G_X$,
\begin{equation}\label{eq:classinclusions}
                  M\cap K\le B_X^0,\qquad [M,Z]\le B_X^0 .
\end{equation}
The image of $B_X^0$ on $X$ is $A$, an elementary abelian
$p$-group. As a $D$-module it embeds in $W^u\oplus(W^*)^v$
with uniformly bounded multiplicities, via the projection
$D\to S_T\to\SL(W)$. The induced group on each $Zi$ is
semiregular. An element of $A$ fixing one point there acts
as the identity throughout $Zi$. Also $\log|\bar Z|=O(n)$.
\end{theorem}
\begin{proof}
By \eqref{eq:fixsupportgroup}, $J_X$ is the largest
support group fixing $X$ and is normalized by $G_X$.
This proves \eqref{eq:classinclusions}, since $M\le J_X$
and $Z\le G_X$. In particular $J_i\le J_X$ for every
$i\in X$. By definition the image of $B_X^0$ is $A$.
We claim
\begin{equation}\label{eq:classcentral}
       \bar Z_i=C_{\bar Z}(J_iN/N),\qquad C_{\bar Z}(D)=1 .
\end{equation}
The group $J_i$ normalizes $\bar Z_i$, of order at most
$b$ by \thmref{thm:classkernel}. For the uniform witness
width $p_0$ take $q^{n-p_0-1}-1>b$. By
\lemref{lem:supportindex} a witness lift of $J_i$ fixes
each element of $\bar Z_i$, and it normally generates
$J_i$ there in the sense of \lemref{lem:listnormal}.
Conversely, if $\bar z$ centralizes $J_iN/N$, then $J_i$
fixes $\bar z i$, so $\bar z i=i$ by
\eqref{eq:groupnameseparate}. Intersect over $i$ to get
the second assertion.

For \lemref{lem:smallkernel} we must take the entire
middle block in \eqref{eq:supportmatrix}. Use
\[
    D\onto S_T\onto\SL(W),\qquad
    R=\ker(D\to\SL(W)),\qquad a=\dim W=n-O(1).
\]
For the first surjection $D$ has no proper normal lift
by \lemref{lem:leastnormal} and $J_X=D_{J_X}$. Any
normal lift for the composite has normal image in $S_T$
with quotient a homomorphic image of the unipotent group.
This quotient is solvable and perfect, hence trivial.
So $D$ is its own least normal lift also for the
composite. If the two outside blocks in
\eqref{eq:supportmatrix} have dimensions $a_1,a_2$, then
\[
                 |R|=|A|q^{(a_1+a_2)a+a_1a_2}\le q^{O(a)}
\]
by \eqref{eq:classestimates}. Dropping either outside
block from this calculation could change the quotient.

Take a bounded nonempty list in $X$ whose pointwise
stabilizer in $Z$ is $N$, by \thmref{thm:classkernel}.
Choose an adapted basis for \eqref{eq:supportmatrix}.
Enlarge a nondegenerate support for the joint orbit of
the list to a bounded nondegenerate $P$ containing all
coordinates outside the middle block and their duals.
A strongly compatible lift of $S_P$ fixes a representative
of the joint orbit by \eqref{eq:rankpoint}. Conjugate
by $K$ to obtain $L$ fixing the specified list. It fixes
$X$ and lies in $J_X$ by \eqref{eq:listnormal} and
\eqref{eq:fixsupportgroup}. Since the list is nonempty,
$L\cap K\le Z$, and hence $L\cap K\le N$. Thus $LN/N$
maps isomorphically to $S_P$. If $E$ denotes the span
of the coordinates outside the middle block, $P$ splits
as $(E,E^*)$ in the adapted coordinates plus a nondegenerate
support in the middle block. So $S_P$ acts faithfully
on $W$ as a standard block of codimension $|P|-\dim E$.
This gives the local section required by
\eqref{eq:smallkernel}.

By \eqref{eq:classcentral}, $C_A(D)=1$. Apply
\lemref{lem:smallkernel} to embed $A$ equivariantly
into $R/R'$ and obtain $[R,A]=1$. As $D,\bar Z$ are
normal in $G_X/N$, their commutator lies in the abelian
group $A$. Hence their conjugation actions on $A$
commute. By \eqref{eq:classcentral}, $A_i=C_A(J_iN/N)$
is preserved by $\bar Z$. All points in $Zi$ have the
same stabilizer in $A$. This proves semiregularity of
the induced action, and the order bound is already in
\eqref{eq:classestimates}.
\end{proof}

\begin{corollary}\label{cor:classmodules}
Let $L$ be a strongly compatible lift of $S_P$ for a
bounded nondegenerate $P$, preserving $X$. Every
$L$-invariant section of $A$ is a direct sum of copies
of $C_P=P_-^\perp$, its dual and a trivial prime-field
space. Each subquotient of the sum of the nontrivial
terms has no trivial simple factor.
\end{corollary}
\begin{proof}
As above $L\le J_X$, so $T\subseteq P$. As an $S_P$-module
\[
 W=C_P\oplus
       \big((T_-^\perp\cap P_+)/(T_+\cap T_-^\perp)\big).
\]
The second summand is trivial. Use the dual decomposition
as well. Both nontrivial modules are simple over the
prime field. In a finite direct sum of simples a submodule
has a complement, by taking a maximal collection of the
original summands in direct sum with it. Now apply
\thmref{thm:classaction}.
\end{proof}

The order of choices is important. First use the field
and the individual witness bounds to choose the pair
width, orbit bound and list length in
\thmref{thm:classkernel}. This fixes $C,t$ in
\eqref{eq:smallkernel}. Then take $n$ large enough for
$a\ge n/2$, \eqref{eq:classcentral} and
\lemref{lem:smallkernel}. A later working width $|P|$
can affect the trivial multiplicity in
\corref{cor:classmodules} and the final dimension threshold.
It does not affect the order bound just obtained. No
index bound on $[Z:B_X^0]$ is asserted. In $K\times S$
with the sole name $1\times S$ that index is $|K|$.

\section{One element with several prescribed identities}
\label{sec:units}

We end this part with an application of the two ranks
to simultaneous lifting. Let $U\triangleleft G$, $U\le K$.
A position $i$ names a support group $J_i$ and may also
list the ordered bases of its underlying support. Write
\begin{equation}\label{eq:unitdata}
 \begin{aligned}
       U_i&=N_U(J_i),& W_i&=U\cap J_i,&
                        \psi_i&:U_i\to U_i/W_i,\\
       T_i&=U_i\cap\bigcap_{J>J_i}J,& R(i)&=\psi_i(T_i).
 \end{aligned}
\end{equation}
The intersection runs over all support groups strictly
containing $J_i$. Each has the same available witness
as $J_i$, so their number is bounded by
\thmref{thm:countsupports}. For an empty intersection
take $T_i=U_i$. We have $W_i\triangleleft U_i$. A
position is \emph{static} if $U_i=U$ and is necessarily
static when $r(i)=0$, by \eqref{eq:commonliftgroup}
with empty condition. Use $A^{(0)}=A$ and
$A^{(e+1)}=[A^{(e)},A^{(e)}]$ for the derived series.

\begin{theorem}[Simultaneous identity values]\label{thm:units}
Fix the field, the uniform witness bounds and an integral
bound $R$ on the individual ranks. For all sufficiently
large $n$, take $i,j_1,\ldots,j_s$ with
$J_{j_l}\not\le J_i$ for every $l$. For $s\ge1$ we have
\begin{equation}\label{eq:units}
    R(i)^{(e)}\le
        \psi_i\left(U_i\cap\bigcap_{l=1}^s W_{j_l}\right),
       \qquad e=2+2R+(4R+1)\ceil{\log s}.
\end{equation}
For one other position $j$ we may take $e=2+r(i,j)$.
For an empty list take $e=0$. The coarser bound
$2+2R+s+s^2(1+R)$ also works.
\end{theorem}

The conclusion concerns a \emph{single} element of
$U$ realizing a prescribed deep value at $i$ and the
identity at all the listed positions. The group $R(i)$
itself could be perfect. No bound on its derived length
is required.

\subsection{Groups generated by action differences}
\label{sec:actiondifferences}

Let $H$ be a support group and let $A\le K$ be
normalized by $H$.

\begin{lemma}\label{lem:commcriterion}
We have
\begin{equation}\label{eq:commcriterion}
      AH=D_{AH},\quad A=(A\cap H)A'
                       \quad\Longrightarrow\quad A\le H .
\end{equation}
\end{lemma}
\begin{proof}
Set $M=AH$, let $i$ be the group name $H$ and put
$Y=Ai$. If $Y$ is a singleton, $H\triangleleft M$
projects onto $\pi M$, which gives the result. Suppose
$|Y|>1$.

Use \eqref{eq:supportmatrix} for $\pi H=S_T$, with
middle block $\SL_a(k)$ and $a=n-O(1)$. Take $P$
to be the nondegenerate support of all outside coordinates
and their duals. Then $S_P$ maps isomorphically to the
middle block. For the composite $\rho:M\to S_T\to\SL_a(k)$
we still have $D^\rho(M)=M$. As in the proof of
\thmref{thm:classaction}, a normal lift for the new
projection has image in $S_T$ with solvable perfect
quotient.

The support $P$ supports the orbit of $i$. Take a strongly
compatible lift $F$ of $S_P$ fixing $i$. By the discussion
following \eqref{eq:supportname}, $F\le H$. It is still
minimal for $\rho$. The orbit $Y$ is preserved by $F$,
so \lemref{lem:suborbit} in the original action of $G_P$
gives $|Y^F|/|Y|\ge2^{-O(a)}$.

Use a coarsest $M$-invariant partition of $Y$ into more
than one block, allowing singletons. Blocks have equal
size and the fixed block fraction has the same lower
bound. The new kernel contains $A$ and is transitive on
blocks. Apply \thmref{thm:primitivelayer} to this action
with projection $\rho$. The equal-image case is excluded
since $M=D^\rho(M)$ acts transitively on a nonsingleton
set. In the affine case the entire linear part factors
through $\rho$, again by $M=D^\rho(M)$. Thus $A$ acts
by translations and $A'$ fixes all blocks. But $A\cap H$
fixes the block of $i$, so the hypothesis $A=(A\cap H)A'$
would make $A$ fix that block, a contradiction. The
argument did not need compatibility of $F$ with the
new kernel.
\end{proof}

Without the two premises of \eqref{eq:commcriterion}
we still have
\begin{equation}\label{eq:commnormal}
             D_{AH}=H[H,A],\qquad [H,[H,A]]=[H,A].
\end{equation}
Indeed $C=[H,A]\triangleleft AH$, using
$[h,ab]=[h,a]\,{}^a[h,b]$. The group $HC$ is the
normal closure of $H$ in $AH$, equal to $D_{AH}$ by
\lemref{lem:listnormal} applied to a witness. It is a
support group. Applying the first equality again gives
$HC=D_{HC}=H[H,C]$. Put $C_*=[H,C]\triangleleft HC$.
Then $C=(C\cap H)C_*$ and $H$ acts trivially on $C/C_*$,
so this quotient is abelian. For each fixed $a\in A$,
the identity $[h_1h_2,a]={}^{h_1}[h_2,a]\,[h_1,a]$
makes $h\mapsto[h,a]C_*$ a homomorphism to that abelian
group. Perfectness gives the second equality.

\begin{lemma}\label{lem:commheight}
Suppose $L\le H$ and $\pi L$ normally generates $\pi H$.
If $(P_0,x_0)$ witnesses $H$, then
\begin{equation}\label{eq:commheight}
                [H,A]^{(b)}\le[L,A](H\cap A),\qquad b=r(x_0).
\end{equation}
\end{lemma}
\begin{proof}
Put $A_0=[H,A]$, $A_{j+1}=[H,A_j']$, $H_j=HA_j$.
By \eqref{eq:commnormal}, $[H,A_j]=A_j$ and
$H_j=D_{H_j}$. This is a descending chain of support
groups with the same projection and witness. If
$H_j=H_{j+1}$ then $A_j=(H\cap A_j)A_j'$, and
\lemref{lem:commcriterion} gives $A_j\le H$.
Otherwise the chain bound of \thmref{thm:countsupports}
still forces $A_b\le H$, since one could append $H$
at the end.

Set $C_j=[L,A_j]\triangleleft A_j$. All its $H$-conjugates
together generate $A_j$. Indeed modulo their product
$L$ and its conjugates act trivially, $L$ normally
generates $H$ since $H=D_H$, and $[H,A_j]=A_j$.
Thus $A_j'$ is generated by
$[{}^h C_j,A_j]\le{}^h(C_j\cap A_j')$. Work first
in $A_j'/A_{j+1}$, where $H$ acts trivially. This gives
\[
                       A_j'\le [L,A_j]A_{j+1}.
\]
Now work in $A/[L,A]$. Taking successive derived groups
shows that the image of $A_0^{(j)}$ lies in that of $A_j$.
Use $j=b$. This avoids assuming $H\cap A$ normal in $A$.
\end{proof}

\subsection{One other position}

Take $I=J_i$, $J=J_j\not\le I$ and $X=[i]$. Choose
a bounded nondegenerate $Q$ supporting the joint orbit
of $(i,j)$, containing both underlying supports. Use
a strongly compatible lift $L$ of $S_Q$ fixing the pair.
By \eqref{eq:listnormal} and \eqref{eq:fixsupportgroup},
\[
                    L\le D(Q,(i,j))\le I\cap J .
\]
We first find a support group $H\le J\cap G_X$ containing
$D(Q,(i,j))$ with $H\not\le I$.

If $i\preceq j$, take $H=J$. Indeed $J$ fixes $j$ and
permutes the bounded set of classes of points $y\preceq j$
by \secref{sec:rankclasses}. The lift $L$ fixes each
class by \lemref{lem:supportindex}. It normally generates
$J$ by \lemref{lem:release} and $J=D_J$, so $J$ fixes
$X$. Otherwise take $H=D(Q,(X,j))$. It contains the
specified support group since that group already fixes
$X,j$, has projection $S_Q$ and is contained in the
largest support group there. Also $H\le J$. By
\lemref{lem:rankclass}, $r(i\mid X,j)>0$, so
\propref{prop:zerorank} shows that $H$ does not fix $i$.
Thus $H\not\le I$.

Now $M=\angles{I,H}\le G_X$ is a support group strictly
above $I$. Use \eqref{eq:classaction} at $X$ and set
\[
                     N=(U\cap B_X^0)'\triangleleft G_X .
\]
The image of $B_X^0$ on the group names is abelian, so
$N\le U_i$. We may use just group names as in the last
paragraph of \secref{sec:classkernel}. Bases are fixed
by $K$. By \eqref{eq:classinclusions}, $M\cap U\le B_X^0$,
and thus
\begin{equation}\label{eq:unitdifference}
 \begin{aligned}
  T_i&\le M\cap U,& (M\cap U)'&\le M\cap N,\\
  (M\cap U)''&\le[M,N]=[I,N][H,N],&
                        [L,N]&\le[I,N]\le W_i .
 \end{aligned}
\end{equation}
For the product equality the two factors are normal in
$N$. On the cosets of their product in $N$, every
generator from $I$ or $H$ preserves each coset since
its action differences lie in the product. The last
inclusion uses $N\le N_U(I)$.

Project by $\eta:N\to N/[I,N]$. Apply \lemref{lem:commheight}
to $H,N,L$ with witness $(Q,(i,j))$ and $b=r(i,j)$.
Using $\eta([L,N])=1$ we get
\[
         \eta(T_i^{(2+b)})\le\eta([H,N]^{(b)})
                                  \le\eta(H\cap N).
\]
This uses no action of $H$ on $N/[I,N]$.
Consequently $T_i^{(2+b)}\le W_i(H\cap N)$. Since
$H\cap N\le W_j\cap U_i$, applying $\psi_i$ proves
the one-position bound. We have $b\le2R$.

\subsection{Combining the single-position choices}
\label{sec:unitchains}

The subgroups $U_i\cap W_j$ need not be normal in $U_i$.
A short chain of normal inclusions suffices.

\begin{lemma}\label{lem:unitchain}
For a support group $J$ and any $V\le U$, the subgroup
$V\cap J$ is subnormal in $V$ with defect at most
$2r(J)+1$.
\end{lemma}
\begin{proof}
Put $T=T(J)$ and choose a maximal chain of support groups
\[
                   J=C_0<C_1<\cdots<C_t=D_{G_T}.
\]
The top is a support group by maximality of the least
normal lift in this setting. All projections are the
same and all groups have the witness of $J$. Thus
$t\le r(J)$ by \thmref{thm:countsupports} and strict
decrease of rank at fixed projection.

For adjacent $C<B$ put $A=B\cap K$. Then $B=AC=D_B$.
The support group $D_{A'C}$ contains $C$. If it were
$B$, we would have $B=A'C$ and $A=(A\cap C)A'$.
By \lemref{lem:commcriterion} this would force $A\le C$.
Thus $D_{A'C}=C$ by adjacency and $A'\le N_K(C)$.
With $W_l=U\cap C_l$ we obtain
\begin{equation}\label{eq:unitchain}
    W_l\triangleleft W_l(W_{l+1})'\triangleleft W_{l+1},
                        \qquad W_t\triangleleft U .
\end{equation}
The middle group contains the derived group of $W_{l+1}$.
At the top $K\le G_T$ normalizes $D_{G_T}$. Intersect
each term with $V$ to get the assertion.
\end{proof}

\begin{proof}[Proof of \thmref{thm:units}]
By \lemref{lem:unitchain} the subgroups $U_i\cap W_{j_l}$
are subnormal in the common group $U_i$, all with defect
at most $D_0=2R+1$. Each has image under $\psi_i$ containing
$R(i)^{(2+2R)}$ by the preceding one-position proof.

For two such subnormal subgroups $B,C$ whose images
contain $P$, take ascending normal chains $B_a,C_b$,
$0\le a,b\le D_0$, padding both at the top with $U_i$.
Then
\begin{equation}\label{eq:unitgrid}
                 [B_a\cap C_{b+1},B_{a+1}\cap C_b]
                        \le B_a\cap C_b .
\end{equation}
At the top boundary in either coordinate the image of
the intersection contains $P$. At interior positions
use \eqref{eq:unitgrid} and lift the two arguments of
each commutator separately. Descending induction gives
a required derived depth at most $2D_0-1-a-b$ for $a,b<D_0$.
In particular $\psi_i(B\cap C)\ge P^{(2D_0-1)}$.
Intersections preserve the same defect bound by taking
termwise intersections of the two chains.

Combine the $s$ groups in a balanced tree, using at most
$\ceil{\log s}$ levels. This gives \eqref{eq:units}.
For the coarser bound use $\ceil{\log s}\le s-1$ and
$4(s-1)\le s^2$. The dimension threshold is independent
of $s$ since we used only the individual chains and
two-position calls. No rank ordering of the list is
required.
\end{proof}

The normal chains handle the part of a local value deep
in a derived series. In the next part we treat the
abelian values that remain. They can impose relations on
more than two coordinates, as in \hyperref[ex:threevalues]{the
three-functional example}.

\ptitle{Relations with abelian coefficients}{part:abelian}{%
An integral relation among columns of small support can involve
every coordinate of the ambient space. We decompose such a
relation into relations of bounded support, first for columns
fixed by the least normal lifts and then for columns moved by the
kernel. The last step treats prescribed right hand sides.}

\section{The fixed-support problem}\label{sec:fixedsupport}

Continue to work with a single projection
$\pi:G\onto S=\SL_n(k)$, kernel $K$, $k=\FF_q$ of
characteristic $p$. For $T=(T_+,T_-)$ write
$\|T\|=d_+(T)+d_-(T)$, so $\|P\|=2|P|$ for a nondegenerate
support. Put $G_T=\pi^{-1}S_T$, $D_T=D^\pi(G_T)$ and
$N_T=D_T\cap K$. These groups have no additional
prescribed points in their definition.

\begin{theorem}[Relations on fixed supports]\label{thm:fixedsupport}
Let $C,B$ be finite direct sums of finitely generated
abelian groups indexed by column and row names,
respectively. The action of $G$ permutes names and
gives isomorphisms on the corresponding groups. Let
$f:C\to B$ be an equivariant homomorphism. Say a column
touches a row if that component map is nonzero.

Suppose for each column there is a support $T$ of size
$\|T\|\le b$ such that $D_T$ fixes the column, every
row it touches and the corresponding coefficient groups
pointwise. For fixed $k,b$ and all sufficiently large $n$,
$\ker f$ is generated by relations each having a support
of size at most $h_q(b)$ fixing all its nonzero columns,
all rows they touch and all those coefficient groups in
the same sense. The support may be enlarged to a
nondegenerate support of width at most $h_q(b)$.
\end{theorem}

There is no dependence on the number of columns, the
number of rows touched by one column, the orders of the
groups or the coefficients. We give $h_q$ in
\eqref{eq:fixedbound}.

The first of two ideas is to regard a pair of coordinate
columns, one from vectors and one from functionals, as
a letter. Replacing $p+1$ equal letters by a single
one preserves the contribution to every pairing in
characteristic $p$. The problem is making this operation
compatible with projections to all smaller supports.
Two letters can become equal after projection, so a
rule that simply chooses a repeated letter in each word
can be inconsistent. We allow a shorter word to change
letters at other positions as well. It must use the same
alphabet of occurring letters and preserve their counts
modulo $p$. Copying one letter $p+1$ times and taking
an \emph{integral linear combination} recovers the input
in a way natural for every map of alphabets. The second idea, in
\secref{sec:manyroots}, reduces the number of coordinates
on which the kernel action can depend.

\reading{The proof of the word identity occupies the next
two sections. Readers interested first in its use can
read \thmref{thm:repetition} and go directly to
\secref{sec:roottransport}.}

\section{Repeating letters in an integral linear combination}
\label{sec:repetition}

For an alphabet $X$ write $\ZZ[X^n]$ for the free abelian
group on words of length $n$. For $e\subseteq[n]$ of
size $p+1$, write $[n]/e$ for the positions after replacing
$e$ by one position $*$. On basis words $\Delta_e$
copies the letter at $*$ to every position of $e$.

\begin{theorem}[Word identity]\label{thm:repetition}
For $s\ge1$ and a prime $p$ there exists $N=N(s,p)$
such that for each $n\ge N$ there are integer linear maps
simultaneously for every alphabet $X$ of size at most $s$,
\begin{equation}\label{eq:wordidentity}
 L_X^e:\ZZ[X^n]\to\ZZ[X^{[n]/e}],\qquad
                   \sum_{|e|=p+1}\Delta_e L_X^e=1 .
\end{equation}
They commute with all letterwise maps. A letter may also
be sent to zero, sending each word containing it to
the zero vector. Each word with nonzero coefficient in
the output uses exactly the letters of the input and
has the same multiplicity of each modulo $p$. Equivariance
under permutations of positions is not required.
\end{theorem}

We explain the proof strategy before introducing the
arrays. Induct on the alphabet size. Each identification
of letters gives a prescription from a smaller alphabet.
Lifting those prescriptions back independently would lose
information about where a particular letter came from.
We therefore carry a bounded number of marked occurrences
along with the word. Forgetting any one mark is required
to give exactly the array for the other marks. The first
step is to learn how to remove a position even when a mark
can sit there. The second is to fit the prescriptions
together to high enough accuracy. Here accuracy is measured
by the number of distinct tensor positions occupied by
letter differences. The final correction is an exact
identity over the integers.

\subsection{Forgetting one mark}\label{sec:marks}

Work over $R=\ZZ[\zeta]$ for a primitive $p$th root of
unity $\zeta$, with $\mu=\angles{\zeta}$, $\varpi=1-\zeta$
and $V=R^t$, $1\le t\le s$. Letters are basis vectors.
The ring $R$ has integral basis $1,\zeta,\ldots,\zeta^{p-2}$
since $1+T+\cdots+T^{p-1}$ satisfies Eisenstein's criterion
after translation by one.

Let $A$ be a set of sources with letters $x_i$ and let
$B$ be the ordinary output positions. There may be one
additional position $*$ that cannot be marked. Fix a
mark budget $r\ge1$. An array in $\calD$ has components
indexed by
\[
                  J\subseteq A,\quad |J|\le r,\qquad m:J\into B .
\]
A component is a tensor of $V$ at all unmarked positions,
including $*$ if present. The mark at $m(i)$ has default
letter $x_i$. Restoring the default letters gives a
\emph{complete word}. The error space $\calE$ has components
of the same form, with $|J|<r$ and an additional name
$i\in A\setminus J$. Put
\begin{equation}\label{eq:forgetmark}
 (CW)_{J,m,i}=W_{J,m}
       -\sum_{z\in B\setminus mJ}\operatorname{ins}_z(x_i)
                               W_{J+i,m\cup(i\mapsto z)} .
\end{equation}
Call an array consistent when $CW=0$. The second term
forgets one mark without changing the complete word.
Group the components for a fixed $J$ together and denote
this forgetting map by $F_i$. Thus maps $S_J$ satisfying
$F_i' S_{J+i}=S_JF_i$ give
\[
           (C'SW)_{J;i}=S_J(W_J-F_iW_{J+i})
\]
when we use the same $S_J$ on errors, independently of
the pending name $i$. In particular they preserve kernels
and send images to images. In what follows $\calF$ means
$\calD$ or $\calE$, and $\calM$ is the full space,
$\ker C$ in the first case, or $\im C$ in the second,
as appropriate.

Ordinary insertion $\iota_z(v)$ adds a position containing
$v$ at which no mark is allowed. It commutes with
forgetting. For $U\le V$ write $I_U^a\calF$ for the
span of tensors with $U$ inserted at $a$ distinct
ordinary unmarked positions in each component. For
$a\le0$ this is the whole space. For $\calM$ the
expression $I_U^a\calM$ means the sum of the images
obtained by actually inserting $a$ times in shorter
arrays belonging to $\calM$. Products of insertion
operators always use distinct positions. In general
membership in $\calM\cap I_U^a\calF$ does not by
definition give a decomposition in $I_U^a\calM$.

\subsection{Moving marks while preserving their restrictions}
\label{sec:weights}

Put $\ell_u=u(u+1)/2$. For any number of sources with
the same letter and $\ell_r$ targets of that letter,
we can put integer weights on injections of each source
subset of size at most $r$ into the targets. The weights
sum to one and restricting injections by forgetting any
source gives the previous weights by summation. Use
weight one for the empty set. For a set of size $u$,
proper subsets have used only the first $\ell_{u-1}$
targets. Assign distinct fresh targets to the $u$ sources.
For each proper subset $J$ use its old weights on $J$
and the new assignment on the complement, with sign
$(-1)^{u-|J|+1}$. On deleting one source the terms with
and without it cancel in pairs, leaving just the old
weights for the set missing that source. This also
proves the total weight assertion.

There are two different uses of these injections.
One frees an unspecified group of equal letters. The
other frees a \emph{specified} position using a reserve
of letters elsewhere. Set
\[
             \rho=(r+1)\ell_r,\qquad B_m=t(r+1)(m+\ell_r).
\]

\begin{lemma}[Freeing equal letters]\label{lem:freeletters}
Within any $B_m$ ordinary positions, for $m\ge1$, there
is an integer decomposition
\begin{equation}\label{eq:freeletters}
         1=\sum_\nu \iota_{E_\nu}(e_{a_\nu}^{\otimes m})T_\nu ,
                      \qquad |E_\nu|=m .
\end{equation}
Each $T_\nu$ outputs an array shorter by $E_\nu$, commutes
with forgetting and with arbitrary ordinary insertions
outside the selected positions, and preserves the complete
word after reinsertion.
\end{lemma}
\begin{proof}
Project first onto a fixed complete word on the selected
positions. Partition them into $r+1$ blocks of size
$t(m+\ell_r)$. In each choose $m+\ell_r$ places carrying
the same letter. Move all marks in these places to their
last $\ell_r$ positions by the injection weights. Call
the operator on a block $Q_j$. It fixes the other marks
and commutes with forgetting. It is the identity on a
basis term with no marks in its block. Hence
$\prod_j(1-Q_j)=0$, since some block has no mark and
the others cannot introduce a mark there.

Expand this equation to express the identity by products
with at least one $Q_j$. For the last $Q_j$ applied, the
first $m$ of its chosen letters are free of marks and
can be deleted and reinserted. Sum over the original
complete words. All choices depended only on those words
in the selected positions, giving the commutation assertions.
\end{proof}

When the input has no $*$ take $m=p+1$ and replace the
deleted letters by an unmarkable $*$ with their common
letter. Grouping by $E_\nu=e$ gives operators $T_e$
for $|B|\ge M_0=B_{p+1}$ satisfying
\begin{equation}\label{eq:repetitionlocal}
   \sum_e\Delta_e T_e=1,\quad T_e(\ker C)\subseteq\ker C',
   \quad
   T_e(I_U^{a+M_0}\calD)\subseteq I_U^a\calD'
                    \quad\text{for all }U .
\end{equation}
Primes here indicate the shortened output. Replication
permits no marks on $e$. The last assertion holds because
only the original $M_0$ positions were touched. These
operators suffice for a single alphabet. We still have
to ensure consistency across alphabets.

\begin{lemma}[Freeing a specified position]\label{lem:freeone}
Fix a complete word on a reserve of ordinary positions. Suppose
that each allowed letter at an outside ordinary position
$z$ occurs at least $\rho$ times in the reserve.
There are maps $D_{z,a}$ deleting $z$, commuting with
forgetting and with ordinary insertions at other outside
positions, such that
\begin{equation}\label{eq:freeone}
                  D_{z,a}\iota_z(v)=v_a\,1
\end{equation}
for vectors on the allowed alphabet. The identity is on
short arrays with that same reserve word.
\end{lemma}
\begin{proof}
Project to the complete letter $a$ at $z$. Choose
$r+1$ disjoint groups of $\ell_r$ occurrences of $a$
in the reserve. Let $Q'_j$ move the marks of $z$ and
group $j$ into group $j$ by the injection weights and
leave all other marks in place. Put
\[
                      P_z=1-(1-Q'_{r+1})\cdots(1-Q'_1).
\]
In the expansion every term uses at least one $Q'_j$,
so avoids $z$. On a basis element with $z$ unmarked
there is an unused group. Before its factor is applied,
the other groups cannot introduce a mark there or at
$z$, so the product vanishes. Thus $P_z$ projects onto
the terms avoiding $z$. Apply it and delete $z$. This
is $D_{z,a}$ and proves \eqref{eq:freeone}.

Keep the same reserve, groups, ordering and weights
when comparing different lengths. All operations commute
with forgetting and need no information from the other
outside positions. If the reserve word is selected from
an unrestricted array, precompose the right side of
\eqref{eq:freeone} with that same projection.
\end{proof}

Different $P_z$ can change the same reserved marks.
We will apply them in a specified order without commuting
them past one another.

\subsection{Two measures of accuracy}\label{sec:twoaccuracy}

Consider a nonempty list $U_1,\ldots,U_d$ of submodules
of $V$, each generated by differences $e_x-\alpha e_y$
with $\alpha\in\mu$. Repetitions are allowed. Put
$U=\sum_i U_i$. Use the connected components $D$ of
the graph on letters supplied by all these relations.
In each component choose a root $o$ and a tree. Set
$\lambda(e_o)=1$ and choose the other values of the
functional $\lambda$ in $\mu$ so that the tree edges
lie in its kernel. These edges generate that kernel
in $V_D=R[D]$. The other relations have values zero
or associates of $\varpi$, since $1-\zeta^j$ and
$1-\zeta$ divide each other for $p\nmid j$. Thus
\begin{equation}\label{eq:phasegraph}
              U\cap V_D=\ker\lambda
                  \quad\text{or}\quad\lambda^{-1}(\varpi R).
\end{equation}
Call the first case consistent phases. If all components
have consistent phases, this remains true on dropping
any conditions.

For $a\ge0$ put
\[
  J_{i,a}^0=I_{U_i}^a\calF,\qquad
  J_{i,a}^1=\sum_{v=0}^a\varpi^v I_{U_i}^{a-v}\calF,\qquad
  H_a^\epsilon=\calM\cap\bigcap_i J_{i,a}^\epsilon .
\]
The second measure allows one factor $\varpi$ to replace
one specified tensor position. Set $L=t B_{t\rho}$ and
$l=L+1$. A hat over a condition means it is omitted.
Write $I_{U_i}H$ for the sum of actual single insertions
into the shorter arrays in $H$.

\begin{lemma}[One contraction]\label{lem:onecontraction}
For $a\ge l$,
\begin{equation}\label{eq:onecontraction}
\begin{aligned}
   \varpi H_a^0&\subseteq\sum_i I_{U_i} H_{a-l}^0(\widehat i),\\
           H_a^1&\subseteq\sum_i I_{U_i} H_{a-l}^1(\widehat i)
                                          +\varpi^{a-L}\calF .
\end{aligned}
\end{equation}
If all components have consistent phases, the first
line holds without $\varpi$ on the left.
\end{lemma}
\begin{proof}
First project according to the component $D$ of the
complete letter at each ordinary position. This preserves
$\calM$ and both measures of accuracy since both terms
of each relation belong to one component. For each $D$
reserve $B_{t\rho}$ positions, or all available positions
if fewer. At most $L$ are reserved. At least $a-L$
units of accuracy remain when only outside ordinary
insertions are counted.

For each component with any outside positions, use
\eqref{eq:freeletters} to free $t\rho$ places in its
reserve. Change those ordinary letters, one at a time,
to give each letter of the component at least $\rho$
copies, using
\[
 e_x=\lambda(e_x)\lambda(e_y)^{-1}e_y+
             \big(e_x-\lambda(e_x)\lambda(e_y)^{-1}e_y\big).
\]
Stop each summand at the first parenthesized term.
That term belongs to $U\cap V_D=\sum_i(U_i\cap V_D)$.
Split it among those submodules. The remaining shorter
array belongs to $\calM$ and retains all outside accuracy,
so this gives terms on the right of \eqref{eq:onecontraction}.
For the first line multiply the insertion by $\varpi$
if needed. In the continuing summands project by complete
reserve words. We can now use \lemref{lem:freeone} at
every outside position.

For an outside position $z$ in component $D$ take
$P=e_o\lambda$ in the second line. For the first line use
the same $P$ except put $P=0$ for inconsistent phases.
Define
\[
               R_z=1-\sum_{x\in D}\iota_z((1-P)e_x)D_{z,x}.
\]
Then $R_z\iota_z(v)=\iota_z(Pv)$. In the first line
$P(U_i\cap V_D)=0$ and $\varpi(1-P)V_D\subseteq U$,
without $\varpi$ for consistent phases. In the second
line $P(U_i\cap V_D)\subseteq\varpi V_D$ and
$(1-P)V_D\subseteq U$.

Order the outside positions arbitrarily. Telescope
the identity as the final product plus the sum of the
successive differences $(1-R_z)R_{z-1}\cdots R_1$.
The complete reserve word is preserved even when its
marks move. For the final product use any one of the
remaining conditions and expand the input according
to it. Every specified outside insertion is killed in the
first calculation or produces a further factor $\varpi$
in the second. Previous factors are preserved. Thus the
final term vanishes in the first line and lies in
$\varpi^{a-L}\calF$ in the second.

In each difference split $(1-P)e_x$ or
$\varpi(1-P)e_x$ among the $U_i$ as appropriate. For
each of the other conditions separately, the shorter
array retains accuracy $a-L-1$. Indeed an earlier $R_y$
at a specified insertion gave zero or paid for it with
a factor $\varpi$. Other insertions are preserved by
the commutation in \lemref{lem:freeone}, and the final
$D_{z,x}$ can lose at most the one position $z$.
All these operations commute with forgetting, so the
shorter array is in $\calM$. This proves both inclusions.
\end{proof}

\subsection{Combining prescriptions over the original ring}
\label{sec:gluemarks}

Write $\calI=I_{U_1}\cdots I_{U_d}\calM$ for actual
insertions in distinct positions of shorter arrays, and
take $\calI=\calM$ for the empty list. Iteration of
\eqref{eq:onecontraction} gives for $h\ge1$
\begin{equation}\label{eq:iteratecontraction}
       \varpi^d H_{dl}^0\subseteq \calI,\qquad
       H_{dl+h}^1\subseteq\calI+\varpi^h\calF .
\end{equation}
In the second calculation each step starts with accuracy
at least $l+h$. In the first the factor $\varpi^d$
can be removed when all phases are consistent. Take $u$
copies of the same condition $U_0$ with consistent phases,
and $\calM=\im C$. The first inclusion implies
\begin{equation}\label{eq:correcterror}
 Cw\in I_{U_0}^{ul}\calE\quad\Longrightarrow\quad
 \exists w'\in I_{U_0}^{u}\calD,\qquad Cw=Cw' .
\end{equation}
Indeed take preimages of the shorter error arrays under
$C$ before inserting back.

\begin{lemma}\label{lem:integralcontraction}
For $\calM=\ker C$, put $A_0=dl+d$ and
$D(d)=d A_0 l+d$. Then
\begin{equation}\label{eq:integralcontraction}
                        H_{D(d)}^0\subseteq\calI .
\end{equation}
\end{lemma}
\begin{proof}
For $d=0$ this is immediate. Otherwise repeat each
condition $A_0$ times. For $v$ on the left use the
second inclusion of \eqref{eq:iteratecontraction} on
the repeated list with $h=d$. We get
$v=v_1+\varpi^d w$ with $v_1$ in the product of
insertions for the repeated list. In particular
$v_1\in\calI$ and $v_1$ has at least $A_0$ ordinary
insertions for each original condition. The error space
is torsion-free, so $C(v-v_1)=0$ implies $Cw=0$.

For a single condition,
\[
    \varpi^d w\in I_{U_i}^{A_0}\calF
             \quad\Longrightarrow\quad w\in I_{U_i}^{A_0-d}\calF .
\]
To check this choose the tree differences and root
vector in each component of this one $U_i$ as basis.
In these coordinates its coefficient ideals are only
$R,0,\varpi R$ by \eqref{eq:phasegraph}. If a basis
tensor has fewer than $A_0$ usable positions its
coefficient must be zero. Otherwise, writing $c$ for
the number of ordinary unmarked positions with full
ideal $R$, divisibility by
$\varpi^{\max(0,A_0-c)}$ is necessary and sufficient.
Canceling $d$ factors proves the implication. Hence
$w\in H_{dl}^0$, and the first inclusion in
\eqref{eq:iteratecontraction} gives $\varpi^d w\in\calI$.
We have used torsion-freeness only in the full error
space, with no saturation assumption on $\im C$.
\end{proof}

\begin{lemma}[Combining consistent arrays]\label{lem:gluemarks}
For at most $j\ge1$ conditions and target accuracy
$u\ge1$, put $P(x)=\max(x,D(2jx))$ and
$b_0=P^{\circ j}(u)$. If $w_i\in\ker C$ satisfy
$w_i-w_k\in I_{U_i+U_k}^{b_0}\calD$ for every pair,
there exists $w\in\ker C$ with
\begin{equation}\label{eq:gluemarks}
                       w-w_i\in I_{U_i}^u\calD\qquad\text{for all }i.
\end{equation}
\end{lemma}
\begin{proof}
Keep the same upper bound $j$ when defining $P$ throughout.
Use induction on the number $k$ of conditions, allowing
$k$ iterations for a list of length $k$. Zero conditions
allow zero and one allows $w=w_1$. For $k\ge2$ first
combine all but the last to accuracy $P(u)$, using one
fewer iteration, obtaining $w'$. The difference $w'-w_k$
has accuracy $P(u)$ on each $U_i+U_k$, $i<k$. Take
$2u$ copies of each such sum. By
$D(2u(k-1))\le P(u)$ and \lemref{lem:integralcontraction}
we can insert all these conditions simultaneously.
Expand each inserted vector in the two summands.
If fewer than $u$ copies of $U_k$ occur, every earlier
$U_i$ occurs at least $u$ times. Thus $w'-w_k$ is the
sum of two consistent arrays, one meeting all earlier
conditions and one meeting the last condition to accuracy
$u$. Subtract the first from $w'$.
\end{proof}

\section{Making the word identity natural in the alphabet}
\label{sec:naturalwords}

In the preceding section the letters were fixed. We
now build the maps for all alphabets together. Recall
that $\Delta_e$ duplicates a position and the new
positions remain unmarked. In particular it commutes
with forgetting marks.

\subsection{What we require from smaller alphabets}
\label{sec:smallalphabet}

Take $A=[n]$ and an input word $x=(x_i)\in[t]^n$,
where some letters may be absent. For each $e$ use
ordinary positions $B=[n]\setminus e$ and the position
$*$. On the full set of $n$ positions let $\mathbf x$
be the array which at $(J,m)$ is the input word with
$J$ removed if $m(i)=i$ for $i\in J$, and zero otherwise.
Seek integer arrays $W_t^e(x)$ with
\begin{equation}\label{eq:wordinduction}
             CW_t^e=0,\qquad \sum_e\Delta_e W_t^e=\mathbf x.
\end{equation}
In every component, require the unmarked multiplicities
of every output word to agree modulo $p$ with those
of the input after deleting $J$, counting $*$ once.

Call a surjection $f:[t]\to[u]$ a compression if ordered
by first preimages. Its section $\sigma_f$ takes those
first preimages, so $\sigma_{gf}=\sigma_f\sigma_g$.
Linearize both maps on the letter modules, write
$K_f=\ker f$ and put
\[
                y_i=fx_i,\qquad z_i=x_i-\sigma_f y_i .
\]
For $u<t$ and $b\ge1$ form a prediction $P_{f,b}^e$
from the smaller table $W_u^e(y)$. In component $(J,m)$
sum over
\[
 H\subseteq[n]\setminus J,\quad |H|<b,\qquad
                 m':J\cup H\into B\quad\text{extending }m .
\]
Take component $(J\cup H,m')$ of the smaller table,
lift its letters by $\sigma_f$ and insert $z_i$ at
$m'(i)$ for $i\in H$. Keep the original marks in place.
Let $I_{U,+}^a$ allow the unmarkable position $*$ to
count among the specified insertions. The additional
induction requirement, at a prescribed accuracy $a$, is
\begin{equation}\label{eq:wordpredict}
              W_t^e-P_{f,a}^e\in I_{K_f,+}^a
                              \qquad(f:[t]\onto[u],\ u<t).
\end{equation}
Here and below the compressions have the specified
order. We can lower accuracy by truncating since each
additional inserted difference lies in $K_f$.
The top alphabet uses $r=a=1$. We will choose the
budgets downward and construct the tables upward, using
one table per size and input at the same length $n$.

\begin{lemma}\label{lem:wordprediction}
Assume the smaller tables have mark budgets at least
$r+2b$ and accuracy at least $b$. Then
\begin{equation}\label{eq:wordprediction}
\begin{aligned}
                   CP_{f,b}^e&\in I_{K_f,+}^b ,\\
               \sum_e\Delta_e P_{f,b}^e-\mathbf x&\in I_{K_f}^b ,\\
                       P_{f,b}^e-P_{gf,b}^e&\in I_{K_{gf},+}^b
\end{aligned}
\end{equation}
for proper compressions at each step.
\end{lemma}
\begin{proof}
For the first line divide the terms according to whether
the source $i$ being forgotten belongs to $H$. If absent,
use \eqref{eq:forgetmark} in the smaller table to insert
$\sigma_f y_i$. If present it contributes $z_i$. They add
to $x_i$. Only terms reaching $b$ differences are lost
at truncation.

For the second line first sum over $e$ for fixed $H,m'$,
taking zero when a mark falls in $e$. The section sends
letters to letters and hence commutes with replication.
By \eqref{eq:wordinduction} in the smaller table only
marks at their original positions remain. Expand
$\bigotimes_{i\notin J}(\sigma_f y_i+z_i)$.

For the last line use \eqref{eq:wordpredict} in the smaller
table for $g$. The error lies in the stated module since
$\sigma_f K_g\le K_{gf}$. The two new sets of marks are
disjoint. For fixed union and injection, summing over
the ways to divide it into the two sets gives in each
new position
\[
             z_i+\sigma_f(fx_i-\sigma_g gf x_i)
                         =x_i-\sigma_{gf}gf x_i .
\]
Terms with at least $b$ new marks already meet the
error condition. We used at most $r+2b$ marks.
\end{proof}

\subsection{Comparing different identifications of letters}
\label{sec:wordphases}

For $\theta\in\mu^t$ put $Z_\theta e_j=\theta_j e_j$
and denote the phase of $x_i$ by $\theta(x_i)$. Define
\begin{equation}\label{eq:wordphases}
     (P_{f,b}^{e,\theta})_{J,m}
        =\left(\prod_{i\notin J}\theta(x_i)\right)
               (Z_\theta^{-1})^{\otimes}(P_{f,b}^e)_{J,m},
              \qquad U_{f,\theta}=Z_\theta^{-1}K_f .
\end{equation}
The tensor action includes every unmarked position.
The first two lines of \eqref{eq:wordprediction} hold
with $U_{f,\theta}$ in place of $K_f$. Inserting $x_i$
when forgetting a mark cancels its phase, and
$\theta_j^{p+1}=\theta_j$ under replication. The last
line holds with a common phase. Multiplying $\theta$ by
phases constant on each fiber of $f$ changes neither
$P_{f,b}^{e,\theta}$ nor $U_{f,\theta}$. Indeed both
outputs at each new mark have the same coarse letter,
and elsewhere the smaller table satisfies the multiplicity
condition.

\begin{lemma}\label{lem:wordphases}
Assume the mark budgets and accuracy of \lemref{lem:wordprediction}.
For any two proper compressions and phases, with
$U=U_{f,\theta}+U_{g,\eta}$,
\begin{equation}\label{eq:comparephases}
               P_{f,b}^{e,\theta}-P_{g,b}^{e,\eta}\in I_{U,+}^b .
\end{equation}
\end{lemma}
\begin{proof}
Let $h$ have the connected components generated by
the two fiber partitions as its fibers, ordered by first
preimages. Since $\sigma_f,\sigma_g$ are increasing,
the induced maps from the two smaller alphabets to
the image of $h$ are also ordered by first preimages.

Inside each component first take a tree within each
$f$-fiber, then join the trees by $g$-edges. Give the
first representative phase one and assign phases
$\alpha$ along this tree so that each letter minus its
phase times the first representative belongs to $U$.
Each edge gives the required relation in one of the two
submodules. Thus $\alpha$ is $\theta$ times a fiberwise
constant for $f$ and $U_{h,\alpha}\le U$. Starting with
$g$ instead gives $\beta$. By the last line of
\eqref{eq:wordprediction} it remains to compare just
the two phases for $h$. If $h=f$ or $h=g$ that side
already agrees. We do not assume that the trees assign
the same phases.

Write $u_i=\sigma_h h x_i$, $\alpha_i=\alpha(x_i)$ and
$\beta_i=\beta(x_i)$. At a new mark in the $\alpha$
version expand
\[
       x_i-\alpha_i u_i=(x_i-\beta_i u_i)+(\beta_i-\alpha_i)u_i .
\]
Both summands on the right belong to $U$. Each remaining
unmarked input contributes the scalar $\alpha_i$ since
the first representatives have phase one. Fix the $k<b$
new marks for which the first summand is chosen, say
$A_1$, and their positions. Put
$S_0=[n]\setminus(J\cup A_1)$. Sum over the positions
of the second kind of marks. Repeated forgetting by
\eqref{eq:forgetmark} in the smaller table replaces
each such mark by a scalar $\beta_i-\alpha_i$.

More precisely, for each $D\subseteq S_0$ of second
marks forget them in one fixed order. Each extended
injection occurs along its unique chain of restrictions.
The resulting scalar is
\[
      \sum_{\substack{D\subseteq S_0\\ |D|<b-k}}
             \prod_{i\in D}(\beta_i-\alpha_i)
             \prod_{i\in S_0\setminus D}\alpha_i .
\]
This is a truncated expansion of $\prod_{i\in S_0}\beta_i$.
Complete that expansion in any order, stopping each
term as soon as it has $b-k$ differences and retaining
the remaining factors as $\beta_i$. In each stopped
term use \eqref{eq:forgetmark} in reverse to insert
those $b-k$ marks. Each scalar difference is now
multiplied by its $u_i$ in a distinct position avoiding
the $k$ earlier ones. Thus each stopped term has $b$
insertions in $U$. This proves \eqref{eq:comparephases}
using only $|J|+b$ marks at this step.
\end{proof}

\subsection{Correction and return to integers}
\label{sec:integercorrection}

We now specify all budgets. Use $s$ as the upper bound
for $t$ in each threshold. There are at most $j=(sp)^s$
pairs of proper compressions and phases at one level.
The ordering convention makes the compression determined
by a map into $[s]$. Start at $r=a=1$ and at each of
$s$ levels recompute $B_m,l,D,P$ for the current $r$
as above. Set
\begin{equation}\label{eq:repetitionthreshold}
 \begin{aligned}
       M_0&=B_{p+1},& u&=a+M_0,& b_0&=P^{\circ j}(u),\\
       b&=l b_0+1,& (r,a)&\longleftarrow(r+2b,b).
 \end{aligned}
\end{equation}
Take $N(s,p)$ equal to the maximum of $p+1$ and all
the $M_0$ encountered. These choices are made from
larger to smaller alphabets. The requirements from any
earlier level are dominated by the later budgets.

\begin{proof}[Proof of \thmref{thm:repetition}]
Construct the tables in increasing order of alphabet
size. At $t=1$ there is no proper compression, so use
\eqref{eq:repetitionlocal} directly on $\mathbf x$.
For $t>1$, fix $e$. By the first line of
\eqref{eq:wordprediction} with phases, after discounting
$*$ the error of each $P_{f,b}^{e,\theta}$ still has
$l b_0$ ordinary insertions in $U_{f,\theta}$. Every
component of this one submodule has consistent phases.
By \eqref{eq:correcterror} subtract an array with $b_0$
such insertions to make the array consistent.
By \eqref{eq:comparephases} each pair of corrected
arrays still agrees to ordinary accuracy $b_0$ for the
corresponding sum. Apply \lemref{lem:gluemarks} to
obtain $P^e\in\ker C$ agreeing with every original
prediction to ordinary accuracy $u$.

The residual $\mathbf x-\sum_e\Delta_e P^e$ is consistent.
It lies in $I_{U_{f,\theta}}^u$ for all $f,\theta$ by
the second line of \eqref{eq:wordprediction}, since
replication retains ordinary insertions. Apply
\eqref{eq:repetitionlocal} to the residual and add the
shorter arrays to the corresponding $P^e$. We now have
$W^e$ satisfying \eqref{eq:wordinduction} and, for all
phases,
\begin{equation}\label{eq:wordcorrected}
          W^e-P_{f,a}^{e,\theta}\in I_{U_{f,\theta},+}^a .
\end{equation}

In each component retain only words whose unmarked
multiplicities are correct modulo $p$. Forgetting adds
the same letter on both sides, and replication adds
$p$ copies of one letter, so \eqref{eq:wordinduction}
is preserved. Over the fraction field this deletion
equals averaging
\[
           \left(\prod_{i\notin J}\theta(x_i)^{-1}\right)
                         Z_\theta^{\otimes}W^e_{J,m}
\]
over $\mu^t$. By \eqref{eq:wordcorrected} each summand
agrees with the untwisted $P_{f,a}^e$ modulo
$I_{K_f,+}^a$. The average itself lies in $R$ since
it only deletes words. Moreover
$V=K_f\oplus\im\sigma_f$ splits each tensor position
and $I_{K_f,+}^a$ is a sum of the resulting direct
summands. Hence the congruence holds in $R$ itself.
The splitting is defined over $\ZZ$ and all smaller
tables already have integer coefficients. Take the
coefficient of one in the integral basis of $R$ for
each entry. This preserves \eqref{eq:wordinduction},
\eqref{eq:wordpredict} and the multiplicity requirement.
No division by $p$ in the integers was used.

Finally for each input word order just the letters
actually present by first occurrence. Take component
$J=\varnothing$ in that table and restore the letter
names. This defines $L_X^e$ on a basis and gives
\eqref{eq:wordidentity}. After merging letters, ordering
by first occurrence gives precisely the ordered
compression used above. Apply $f$ letterwise to
\eqref{eq:wordpredict} at accuracy one to obtain
naturality. By \eqref{eq:forgetmark} one can reinsert
a mark for any input occurrence, so each nonzero output
word contains the letter of that occurrence. No absent
letter was introduced. Naturality therefore also holds
when certain letters are sent to zero. The module of
positive-length words on the empty alphabet is zero.
\end{proof}

\section{From words to relations on supports}\label{sec:roottransport}

We now prove \thmref{thm:fixedsupport}. In the same
extension $G\onto S$ we have, by \propref{prop:twokernels},
\begin{equation}\label{eq:fixedintersections}
       D_{T\cap U}=\angles{D_T,D_U},\qquad
                        N_{T\cap U}=N_TN_U .
\end{equation}
In particular if some $D_T$ fixes an object with
$\|T\|\le b$, there is a smallest such support in the
bounded range. Repeatedly intersect inside one witness,
with at most $b$ strict decreases, then check against
any competing support by intersection. This also works
for fixing every entry of an arbitrarily long list.
Fixing a coordinate group always means fixing it
pointwise.

Remove untouched rows. Give each row its smallest support
and each column the smallest one fixing it together with
all the rows it touches. The assignments are equivariant
by \eqref{eq:fixedintersections} and row supports lie
in the corresponding column supports. Group equal supports
into one coefficient group. Any auxiliary readings to be
retained can be included among the data required to be
fixed, provided the same bounded-support hypothesis holds
equivariantly. If a vector has several witnesses we may
also give each witness a separate source coordinate and
add the copies back at the end.

\subsection{A smaller support for the action of the kernel}

We consider a more general system
\[
      C=\bigoplus_{\|T\|\le b} C_T,\qquad
      B=\bigoplus_{S_0\subseteq Y,\ \|Y\|\le b} B_{Y,S_0}.
\]
Here $S_0$ denotes a support. The group moves the indices
by its quotient action. We may include decorations such
as ordered bases carried by this action. We require
$D_T$ to fix $C_T$, $D_Y$ to fix $B_{Y,S_0}$ and
$N_{S_0}$ to fix $B_{Y,S_0}$. Call $S_0$ the \emph{root}
of the component. Initially take $S_0=Y$. Write $B(U)$
for the sum on $Y\subseteq U$, $B[S_0](U)$ for the part
also having root $S_0$ and $C(U)$ similarly. A map is
local here if equivariant with $f(C_T)\subseteq B(T)$.

For roots of size at most $j$ we seek a bound $f_j(b)$
such that the kernel is generated by its elements in
$C(U)$ with $\|U\|\le f_j(b)$. We use nondecreasing
majorants at least as large as the input.

\lead{Passing through a filtration}
Suppose the target has an equivariant componentwise
filtration of length at most $c$, with a uniform bound
$F(b)$ for maps of this kind to each layer. We can use
$F^{\circ c}(b)$. First project to the top layer. The
kernel of this projection of the map is generated by
its kernels on the small $U$. Use each entire local
kernel as a new source coefficient group indexed by
$U$. All its elements are fixed by $D_U$ and its map
to the remaining layers is still local. Lift each element
of the original kernel to a relation on these new groups.
Decompose it there and substitute back without enlarging
supports. All kernels and quotients are still finitely
generated. We can assign new roots to components at
each layer.

\subsection{One fixed root}\label{sec:oneroot}

First suppose every source and target support contains
one fixed root $S_0$, and $N_{S_0}$ fixes all coefficients.
Here we only require equivariance under $D_{S_0}$.
Every isomorphism $T\to T'$ of the two subspaces preserving
the pairing and fixing $S_0$ pointwise induces a unique
transport of coefficients.

Indeed, extend the isomorphism to a matrix in $S_{S_0}$.
Reduce the pairing matrices to an identity block and
zero blocks. Supply partners for the unpaired vectors
and functionals on both sides, then extend between
the resulting nondegenerate supports of equal dimension
and adjust the determinant on an unused direction.
Lift this matrix in $D_{S_0}$. Independence of choices
follows from
\begin{equation}\label{eq:uniquetransport}
                         D_{S_0}\cap G_T=N_{S_0}D_T
                                  \qquad(S_0\subseteq T),
\end{equation}
since $D_T\le D_{S_0}$ projects onto $S_T$.
For $S_0\subseteq Y\subseteq T$, lifts $g_T,g_Y$ of an
isomorphism and its restriction satisfy
$g_Y^{-1}g_T\in N_{S_0}D_Y$. Both factors fix the
coefficients at $Y$. This proves compatibility with
restriction as well as composition.

Enclose $S_0$ in a nondegenerate support of width at
most $b$ and hold its coordinates fixed. Choose dual
bases on the complement. For ordered bases of the two
sides of a source or target support, write the readings
at complementary coordinate pair $i$ as two columns
$(a_i,b_i)$. Their lengths sum to at most $b$. Regard
each pair of columns as a letter, using the uniform
alphabet bound $q^{2b}$.

Apply \thmref{thm:repetition}. For each nonzero output
term the set of letters stays the same. Thus the left
kernels of the two reading matrices are unchanged,
and with the fixed readings we retain every linear
relation on each side, including independence of the
basis. The full pairing matrix on the complementary
coordinates is
\[
                             \sum_i a_i\otimes b_i .
\]
It is unchanged because each multiplicity is preserved
modulo $p$. Every vector or functional of $S_0$ has
zero complementary readings. The linear combination
expressing it in the basis vanishes on each original
letter and hence on every output letter. Thus the
output support is indeed isomorphic to the original
one by a map fixing $S_0$ pointwise.

Replicate the shortened word on $e$ to full length.
Its support lies in a common smaller ambient pair with
the diagonal coordinate on $e$ and the other coordinates
unchanged. This pair is nondegenerate since $p+1=1$
in $k$. Transport coefficients by \eqref{eq:uniquetransport}
to each resulting support, multiply by the integer
coefficient and sum. This commutes with changes of basis
and with passing to a subsupport. Each operation on the
complement is a letterwise linear map on each side, and
\eqref{eq:wordidentity} is natural for these maps.
Projection to $(0,0)$ leaves an ordinary letter in
place. It does not kill the word.

In particular if two outputs coalesce on a smaller
support, they give the same ordered basis readings
there. Together with the fixed coordinates this gives
the same map on every basis vector and functional and
hence the same coefficient transport. Equality just
of image subspaces would be insufficient. For example,
for $q>2$ and $Y=ke_1$, the pointwise stabilizer fixes
$\ZZ[Y\setminus\{0\}]$ pointwise. The matrix
$\diag(\lambda,\lambda^{-1},1,\ldots,1)$ for
$1\ne\lambda\in k^\times$ preserves $Y$ but permutes
this free group's basis nontrivially.

It follows that for each $e$ we have operators on
source and target commuting with $f$. Their sum is
the identity by \eqref{eq:wordidentity}, with the
identity transport for the original word. Each relation
is therefore a sum of relations in smaller ambient
pairs. Repeat inside each such nondegenerate pair,
keeping the original enclosure of $S_0$ fixed. All
uses of \eqref{eq:uniquetransport} remain in the original
group. The complementary dimension decreases by $p$
at each repetition until it is below $N(q^{2b},p)$.
Thus a bound for the total size in the fixed-root case is
\begin{equation}\label{eq:onefixedbound}
                           l(b)=2b+2N(q^{2b},p).
\end{equation}

\subsection{Many roots at once}\label{sec:manyroots}

\begin{proof}[Completion of the proof of \thmref{thm:fixedsupport}]
Replace $C_T$ by $A_T=f(C_T)\le B(T)$. After decomposing
relations on these images, lift separately at each $T$.
Any discrepancy is a sum of kernels inside the original
single source groups. If all roots are empty then
$N_\varnothing$ fixes every $A_T$, so
$f_0(b)=l(b)$ suffices. Assume $f_{j-1}$ is available
and first take all roots of size exactly $j>0$.

For each $T$ include ordered bases on the two sides.
Copy $A_T$ for every such choice and sum the copies
back later. The sum map is onto separately at each
support, so every original relation lifts. Now $T$
on the source side includes this decoration. Write
\[
    E_{T,S_0}=\operatorname{pr}_{S_0} A_T,\qquad
    P_{T,S_0}=A_T\cap B[S_0](T),\qquad
    M_{T,S_0}=E_{T,S_0}/P_{T,S_0}.
\]
Projection takes all components of root $S_0$ together.
The pure group $P_{T,S_0}$ uses only contributions
obtainable within this \emph{same} $T$. Put
$M=\bigoplus_{T,S_0}M_{T,S_0}$ and use
$a:\bigoplus_T A_T\to M$ for the simultaneous projection
followed by quotient by the pure groups. For a support
$U$ let $j_U$ add at each root:
\begin{equation}\label{eq:rootaddition}
 j_U:M(U)\longrightarrow
  \bigoplus_{S_0}\left(B[S_0](U)\Big/\sum_{T\subseteq U}P_{T,S_0}\right).
\end{equation}
Write $j_*$ for the full ambient version.

For fixed $S_0$ the corresponding part of $\ker j_*$
is the image in $M$ of the kernel of
\[
             \bigoplus_{T\supseteq S_0} E_{T,S_0}
            \ \oplus\ \bigoplus_{T\supseteq S_0} P_{T,S_0}
               \longrightarrow B[S_0],\qquad
                         (e,p)\mapsto\sum_T(e_T-p_T).
\]
The same holds locally. Both kinds of source groups are
fixed pointwise by $N_{S_0}$ since the target on this
root is. The system is equivariant under $D_{S_0}$.
The fixed-root argument yields
\begin{equation}\label{eq:sumrootkernels}
                   \ker j_*=\sum_{\|U\|\le l(b)}\ker j_U .
\end{equation}
It also shows that all relations among pure contributions
under summation are generated by relations in this size
range. Both statements concern relations among actual
vectors.

\lead{Lowering the root size}
For fixed $T,S_0$ use the bases of $T$ to order all
other supports $R_1,\ldots,R_m$ of size $j$ within $T$,
including those with no component. Use the same ordering
rule on coordinate subspaces for every copy. Form
\begin{equation}\label{eq:lowerroot}
         M^0=M_{T,S_0},\qquad
         M^i=\sum_{g\in N_{R_i}}(g-1)M^{i-1}\quad(1\le i\le m).
\end{equation}
Each $N_{R_i}$ is normal in $K$, so this is a descending
$K$-invariant chain, transported to the corresponding
chain by $G$. For $g_i\in N_{R_i}$ the product
$(g_m-1)\cdots(g_1-1)$ sends $A_T$ into $P_{T,S_0}$.
Each step preserves $A_T$ and kills the components of
root $R_i$, which stay zero thereafter. Since $K$ acts
trivially on the underlying supports, projection to
$S_0$ commutes with the product. Consequently $M^m=0$.
For $m=0$ we already have $E_{T,S_0}=P_{T,S_0}$.

On $M^{i-1}/M^i$ both $N_{R_i}$ and $N_{S_0}$ act trivially.
By \eqref{eq:fixedintersections}, $N_{S_0\cap R_i}$ acts
trivially too. Assign this layer root $S_0\cap R_i$,
strictly smaller than $j$. We used one common action
of $G$ on the coefficients. No two of the chosen $g_i$
had to commute. Pad chains by zero layers to a common
length $c(b)=q^{2b^2}+1$. Each subspace on either side
can be listed as the row space of a $b$ by $b$ matrix.

\lead{Returning to the original relation}
Use the new local map
\begin{equation}\label{eq:rootreturn}
 \bigoplus_T A_T\ \oplus\!
      \bigoplus_{\|U\|\le l(b)}\ker j_U
          \longrightarrow M,\qquad
                         (x,z)\mapsto ax-\sum_U z_U .
\end{equation}
Indeed $D_U$ fixes $M(U)$ pointwise. By
\eqref{eq:sumrootkernels} an original relation lifts
to a kernel element here. Use \eqref{eq:lowerroot}
and the filtration rule to split it into kernel
elements each on a $W$ of size at most
$f_{j-1}^{\circ c(b)}(l(b))$. For each such element
$j_W(ax)=0$, since every pure correction from $U\subseteq W$
is still available in $W$. By \eqref{eq:rootaddition}
we can complete $x$ within $W$ by pure terms to an
actual original relation. The sum of the compensations
is itself a relation among pure terms, so decompose
it by the observation after \eqref{eq:sumrootkernels}.
Sum the source copies and lift back.

If smaller roots are present, first handle the target of
size-$j$ roots and then use $f_{j-1}$ once for the remaining
part. A sufficient recurrence is therefore
\begin{equation}\label{eq:fixedbound}
         f_0(b)=l(b),\qquad
         f_j(b)=f_{j-1}^{\circ(c(b)+1)}(l(b)),\qquad
                         h_q(b)=f_b(b).
\end{equation}
Only bounded supports enter the intersections and
extensions of \eqref{eq:fixedintersections} and
\eqref{eq:uniquetransport}. Choose all bounds first,
then take $n$ sufficiently large.
\end{proof}

\subsection{One rank class and a prescribed value}
\label{sec:classrelations}

Let $Y$ be a finite $G$-set of uniformly admissible
points. Work with pairs $(P,F)$ of a nondegenerate
support and a fixed set $F=Y^L$ over it as in
\secref{sec:fixedsets}. Order pairs by inclusion in both
entries. We write $z\subset F$ if every term of a list
$z$ belongs to $F$. Including the underlying vectors
and functionals as positions makes $F$ contain exactly
those from the two subspaces of $P$ on these additional
sets.

Each row $y$ comes with an equivariant bounded list $z_y$
of actual points. Require
\begin{equation}\label{eq:rowfixed}
       D(Q,z_y)\text{ fixes the row and its group pointwise}
\end{equation}
for every bounded nondegenerate $Q$ supporting the orbit
of $z_y$. The row is available in $(P,F)$ if $z_y\subset F$.
Take ranks and classes on the lists $z_y$, and write $B[X]$
for all rows in class $X$. A row can just name a point.
If it also carries a frame for $P_y$ and a list $z$ with
orbit supported by $P_y$, and is fixed with its group
by $D(P_y,z)$, include the frame and the list in the
readings. Fixing the frame forces $P_y\subseteq Q$,
so the nesting following \lemref{lem:listnormal} gives
\eqref{eq:rowfixed}. Adding underlying coordinates does
not change the kernel ranks.

For two lists $x,z$ of the same class in the same fixed
set, \eqref{eq:twopointtest} gives
\begin{equation}\label{eq:sameclasslift}
                           D(P,x)=D(P,z).
\end{equation}
The lift defining the fixed set fixes both lists and
hence $P$ supports the joint orbit. Thus $D(P,x)$
fixes arbitrarily many available rows of that class,
including their coefficients.

\begin{lemma}\label{lem:classrelations}
Let $f:C\to B$ be a $G$-equivariant homomorphism of
finite direct sums of finitely generated abelian groups,
with the actions on names and coefficients of
\thmref{thm:fixedsupport} and the row readings above.
Each column writes only to rows of one class $X$,
which may depend on the column, possibly in several
named copies of that class. Its name gives
equivariantly a frame $a_T$ of bounded width and a
short list $x$ in $X$. Suppose a fixed set over $T$
contains $x$ and makes all touched rows available.
Require $D(T,x)$ to fix the column name and its coefficient
group. Any extra readings to be retained must be equivariant
entries of the name in this fixed set, or separately proved
fixed by $D(T,x)$ and then attached with all their translates.
There may be arbitrarily many touched rows. For both
assertions fix a class $X$ and any representative
$x_0\in X$ of uniformly bounded length. Use the columns
assigned to that class and their map to $B[X]$.

\begin{enumerate}
\item The kernel is generated by relations each having
a bounded nondegenerate $Q$ supporting the orbit of $x_0$,
such that $D(Q,x_0)$ fixes its columns, rows, coefficients
and readings. All column frames lie in $Q$ and the readings
and $x_0$ lie in one fixed set over $Q$.
\item Given $(P,F)$ with $x_0\subset F$ and $b\in B[X]$
using only available rows, suppose $b$ is in the image
of the columns. In \emph{any} sufficiently wide enlargement
$(Q,F')\ge(P,F)$ there is an expression for $b$ whose
column frames are in $Q$ and whose recorded readings
and touched rows are available in $F'$.
\end{enumerate}
In (ii) a lower bound on $|Q|-|P|$ depends only on the
input bounds and starting width bound. Fix any bounded
working range and then take $n$ sufficiently large for it.
For a common starting pair $(P,F)$, any number of requests
in disjoint unknowns with the same uniform input bounds
can use the same prescribed enlargement.
\end{lemma}

\begin{proof}
For (i) choose $P_0$ supporting the orbit of $x_0$
and work in
\[
                H=G_{P_0}\cap G_{x_0}\onto S_{P_0}.
\]
This group fixes $X$. For each column choose bounded
$W\supseteq P_0,T$ supporting the joint orbit of $(x_0,x)$
by \lemref{lem:admissibleclosure}. Then
\[
              D(W,x_0)=D(W,x)\le D(T,x)
\]
by \eqref{eq:twopointtest} and nesting. This is exactly
the least normal lift for $H$ on the support obtained
from $W$ after removing $P_0$. By \eqref{eq:sameclasslift}
at the original column and the hypotheses it fixes the
column, all touched rows and the extra data. Apply
\thmref{thm:fixedsupport}, with the dimension threshold
checked at $n-|P_0|$. Enlarge each resulting support in
the complement to a bounded nondegenerate one and combine
with $P_0$ to form $Q$. The group $D(Q,x_0)$ still fixes
all required data. Its projection $S_Q$ fixes the ordered
frames, so they lie in $Q$. An original strongly compatible
lift at $Q$ fixing $x_0$ lies inside $D(Q,x_0)$ by
\eqref{eq:listnormal} and gives a common fixed set.

For (ii) take $P_0=P$ and use $H_0=D(P,x_0)$.
It fixes every component of $b$. For $W\supseteq P$,
\[
                  D^\pi(H_0\cap G_W)=D(W,x_0).
\]
Indeed the right side is contained in $H_0$, normal in
the ambient group on the left and projects onto $S_W$.
It has no proper normal lift in itself. So the proof
in (i) applies again. Add one fixed integer column
writing $-b$. There is a relation with coefficient one
on this new column. Decompose it by
\thmref{thm:fixedsupport}. The coefficients on the
new column still sum to one.

Transport each resulting small relation independently
by an element $g$ of $H_0$ carrying its small complementary
support into the complement specified by $Q$. Neither
$b$ nor the added integer coefficient changes. For the
old support $W$ we now have
\[
        D(Q,x_0)\le D(gW,x_0)={}^{g}D(W,x_0).
\]
Hence $D(Q,x_0)$ fixes the required readings for every
transported relation. The lift giving the specified
$F'$ fixes $x_0$, so lies in $D(Q,x_0)$ by
\eqref{eq:listnormal}. All the readings are already in
$F'$. Sum the small relations to obtain the expression.
\end{proof}

The support in (i) may depend on the relation. For
$G=\SL_n(k)$ with trivial kernel, take the zero map on
the set of all ordered width-one frames. They all have
rank zero. One support covering the columns of an entire
generating family would contain every nonzero vector.
In (ii) several equations on shared unknowns must be
treated together.

\section{Taking differences without losing conditional rank}
\label{sec:preserverank}

We now make it possible to move a column while preserving
several conditional ranks at once. We will use the
intersection probabilities of \eqref{eq:rankevents}
only on a bounded selection of points. In particular
there is no probability space on the entire orbit in
the hypotheses below.

\subsection{Selecting a pair by four moments}

Let $r$ be a nonnegative integral, monotone, submodular
rank on sublists, with $r(\varnothing)=0$, insensitive
to order and repetitions. A position may itself be a
list. As before $r(x\mid y)=r(x,y)-r(y)$.

\begin{lemma}\label{lem:rankmoments}
Fix integers $q\ge2,d\ge1,s\ge0$. Put
\[
          u=d+1,\qquad k_0=2d+2,\qquad
          M=k_0+64q^{4d}+2sd+2.
\]
There exists $m=m(q,d,s)$ with the following property.
Given $m+1$ points $w_i$ and $s$ readings $z_{il}$
per point, suppose $r(w_i)\le d$ and $r(z_{il}\mid w_i)=0$.
The rank need only be consistently defined on lists
using at most $M$ indices. For each $l$ and any choice
of $M$ indices suppose there are events $A_i$ in one
finite probability space with
\begin{equation}\label{eq:rankmomentinput}
     \Pr\left(\bigcap_{i\in T} A_i\right)
                          =q^{-r((z_{il})_{i\in T})}
                       \quad(|T|\le k_0).
\end{equation}
The space can depend on $l$ and the chosen indices.
Then there are distinct $i,j$ with, for every $l$,
\begin{equation}\label{eq:rankmomentout}
\begin{aligned}
     r(w_i\mid z_{il},z_{jl})&=r(w_i\mid z_{il}),\\
     r(w_j\mid z_{jl},z_{il})&=r(w_j\mid z_{jl}).
\end{aligned}
\end{equation}
\end{lemma}
\begin{proof}
\lead{Making the small ranks uniform}
For $t$-subsets in $c$ colors let $R_t(b,c)$ be a
sufficient size for $b\ge t$ homogeneous points. Use
$R_1(b,c)=c(b-1)+1$. For $t\ge2$ put $h=R_{t-1}(b,c)$
and work backward from $a_h=1$ by
\[
       a_{j-1}=1+c^{\binom{j-1}{t-2}}a_j
                       \quad(j=h,\ldots,1),\qquad R_t(b,c)=a_0.
\]
At step $j$ take one point. For every chosen $(t-1)$-set
containing that point, divide the remaining points by the
color obtained on adjoining them and retain a largest
class, successively. At least $a_j$ points remain.
Each $(t-1)$-set among the first $h$ points gets one
color with any later point. The final spare point
provides a color even for the last set. Induction
now selects $b$ points.

Set $b_{k_0}=M$ and
\[
             b_{t-1}=R_t(b_t,(td+1)^s)
               \quad (t=k_0,\ldots,1),\qquad m=b_0-1 .
\]
Successively for $t=1,\ldots,k_0$ color $t$-sets by
the vector of joint reading ranks for all $l$. Each
entry is at most $td$. We obtain $M$ indices where for
each $l$ the rank of any $j\le k_0$ readings depends
only on $j$.

\lead{Propagating equal increments back to the second one}
Fix $l$ and suppress it. Denote these ranks by $\rho_j$
with $\rho_0=0$, and let $\delta_j=\rho_j-\rho_{j-1}$.
Submodularity applied to two $j$-sets meeting in $j-1$
indices gives
\[
              d\ge\delta_1\ge\cdots\ge\delta_{k_0}\ge0 .
\]
This uses the rank pulled back to indices, so readings
may repeat. The $d+2$ integers from $u$ to $k_0$ include
two successive equal ones, say
$\delta_{a+1}=\delta_{a+2}=c$ with $a+1\ge u$.

If $a\ge2$ we claim $\delta_a=c$. Condition in
\eqref{eq:rankmomentinput} on the first $a-2$ events,
an event of positive probability. Let $X$ be the average
of the remaining $h'=M-a+2$ indicators. Write
\[
        p_1=q^{-\delta_{a-1}},\qquad p_2=q^{-\delta_a},
                          \qquad \lambda=q^{-c}.
\]
For one through four distinct remaining indices the
conditional intersection probabilities are respectively
$p_1,p_1p_2,p_1p_2\lambda,p_1p_2\lambda^2$. This uses
at most $a+2\le k_0$ indices. The conditional moment
$\mathbb E X^j$ differs from its corresponding probability
by at most $\binom j2/h'$, since only repeated indices
can contribute a discrepancy. Consequently
\begin{align*}
   \mathbb E[X^2(X-\lambda)^2]&\le(6+2\cdot3+1)/h',\\
   |p_1p_2-\lambda p_1|&\le 1/h'+\sqrt{13/h'}<q^{-2d}.
\end{align*}
The second line uses Cauchy--Schwarz and $h'\ge64q^{4d}$.
Its left side is an integer multiple of $q^{-2d}$,
so $p_2=\lambda$. Decrease $a$ until the equal increments
reach the second one. If $a=1$ they already do. It
follows, for $b=\rho_1$, that
\[
               \rho_j=b+(j-1)c\quad(1\le j\le u),\qquad b\ge c .
\]

\lead{Bounding the number of interfering readings}
For $j\ne i$ we have $r(z_j\mid z_i)=c$. Also
\[
 r(w_i\mid z_i)-r(w_i\mid z_i,z_j)
                    =r(z_j\mid z_i)-r(z_j\mid w_i)
\]
because $r(z_i\mid w_i)=0$ even with further conditioning.
If $u$ peers gave a positive left side, take their
index set $T$. Integrality and submodularity imply
\[
    uc\le r((z_j)_{j\in T})\le r(w_i)+\sum_{j\in T}r(z_j\mid w_i)
                      \le d+u(c-1)<uc .
\]
Thus for each $l$ there are at most $d$ such peers.
Draw $i\to j$ when the first equality of
\eqref{eq:rankmomentout} fails for some $l$. There are
at most $Msd<\binom M2$ directed edges, leaving a pair
with no edge either way.
\end{proof}

The intersection condition adds actual information.
Take rank equal to the number of distinct elements
capped at two, let the $z_i$ be distinct singletons and
let $w_i$ consist of $z_i$ and one common extra element.
The rank axioms hold, yet for every $i\ne j$,
$r(w_i\mid z_i,z_j)=0<1=r(w_i\mid z_i)$.

\subsection{Generators that preserve a finite list of ranks}
\label{sec:rankgenerators}

\begin{corollary}\label{cor:rankgenerators}
Return to $G\onto S$, and let $w$ be admissible, with
$s$ equivariant readings $z_l$ on $Gw$. Use total rank.
Let $D\le G$ with $\pi D=S_P$ for a bounded nondegenerate
$P$ and $D=D^\pi(D)$. Suppose $F\le D_w$ projects onto
$S_P$ and put $N=D\cap K$. Call $g\in D$ admissible
for this move if
\begin{equation}\label{eq:preservedreadings}
      r(w\mid z_l,vz_l)=r(w\mid z_l)
                \qquad(1\le l\le s,\ v=g,g^{-1}).
\end{equation}
For fixed field, support and admissibility bounds and
$s$, in sufficiently large dimension we have
\begin{equation}\label{eq:rankgenerators}
            D=\angles{F,\ g\in N:g\text{ is admissible for this move}}.
\end{equation}
\end{corollary}
\begin{proof}
Choose $d\ge\max(1,r(w))$ by \eqref{eq:rankpoint},
then $m,M$ by \lemref{lem:rankmoments}. Each reading
is an equivariant image, hence admissible without
increasing rank on appending it to $w$. Allow $n$ large
enough for all lists on $M(s+1)$ such points to satisfy
\lemref{lem:admissibleclosure}, \eqref{eq:rankpoint}
and \eqref{eq:rankevents}. The ranks used in coloring
are intrinsic and remain unchanged on the final selection.
The product of the two spaces in \eqref{eq:rankevents}
for that selection supplies \eqref{eq:rankmomentinput}.
These lifts can lie outside $D$.

On $Dw$ join $xw,yw$ if $x^{-1}y$ satisfies
\eqref{eq:preservedreadings}, allowing loops.
Equivariance of the readings and invariance of rank
identify the test with \eqref{eq:rankmomentout} at the
two endpoints. The graph has a transitive $D$-action
and every $m+1$ distinct vertices contain an edge.
Hence it has at most $m$ connected components. Take
$q^{n-|P|-1}-1>m$. A minimal lift inside $D$ fixes all
components by \lemref{lem:supportindex}. The kernel
on components is normal and projects onto $S_P$, hence
equals $D$. Transitivity implies connectivity.

The elements passing the test include $D_w$ and are
closed under left and right multiplication by $D_w$.
Following a path and taking differences of successive
representatives shows they generate $D$. Right multiplication
by an element of $F$ can bring each into $N$ while
retaining the test. This gives \eqref{eq:rankgenerators}.
\end{proof}

The large finite selection just used affects only the
dimension threshold. A later use of a difference will
place $w,gw$ in a new fixed set. The other points used
to prove connectivity need not be placed there.

\section{A kernel theorem for moving columns}
\label{sec:movingkernel}

We can now let columns move under an arbitrary kernel.
There are two difficulties. A single local column may
touch an unbounded number of rows. Moreover a value
specified modulo earlier rows may be fixed without
having any fixed representative. The proof will separate
the name of such a value from the actual witness used
to realize it.

\subsection{Local values and filtrations}\label{sec:localvalues}

Use $G\onto S$ and the pairs $(P,F)$ of
\secref{sec:classrelations}. We may adjoin uniformly
admissible positions. Restrict a new fixed set by
intersection with the old positions. Every old fixed
set extends using the same lift, and the old and
corresponding enlarged rank classes determine one
another equivariantly.

\begin{definition}\label{def:localvalues}
A finitely generated abelian group $A$ with $G$-action
has \emph{local values} if we specify equivariant subgroups
$A(P,F)$, monotone under inclusion of pairs, fixed
pointwise by the lift giving $F$. Equivalently,
\begin{equation}\label{eq:localfixed}
                    D(P,F)\text{ fixes }A(P,F)\text{ pointwise},
\end{equation}
where $F$ in $D(P,F)$ is listed point by point.
\end{definition}
Indeed $G_P\cap G_{(F)}$ preserves the local subgroup.
A single lift fixing it lies in the kernel of this
action, a normal subgroup projecting onto $S_P$.
The converse is \eqref{eq:listnormal}. Use intersections
for subgroups, images for quotients and direct sums
componentwise.

\begin{definition}\label{def:boundedfiltration}
A \emph{filtration with bounded supports} is a $G$-invariant
filtration $0=A^0\le\cdots\le A^\ell=A$ of bounded
length in which each successive quotient is generated
by classes with representatives satisfying
\begin{equation}\label{eq:boundedfiltration}
         v\in A^i\cap A(P,F),\qquad z\subset F,\qquad
                  (D(P,z)-1)v\subseteq A^{i-1}.
\end{equation}
The width $|P|$ and the length of the actual list $z$
are uniformly bounded. The last requirement means
$(g-1)v\in A^{i-1}$ for every $g\in D(P,z)$.
\end{definition}

The representative must be an actual local value.
Only its class needs to be fixed. We do not require
each local subgroup to be generated by the chosen
representatives inside it. Finite generating tables
with all translates suffice since $G$ is finite and
subquotients of finitely generated abelian groups are
finitely generated.

A surjective equivariant homomorphism $f:A\to A'$
with $f(A(P,F))\le A'(P,F)$ carries such a filtration
to its image. Indeed use $f(v)$ and
$(g-1)f(v)=f((g-1)v)$ for the same $g\in D(P,z)$.
No local surjectivity at unchanged width is required.
If a subgroup has a filtration and the generators of
a quotient filtration lift to local representatives,
append the preimages of the quotient filtration to
the subgroup filtration. Bounded enlargement is allowed
in lifting since $D(Q,z)\le D(P,z)$ for $Q\supseteq P$.
For a direct sum of uniformly bounded filtrations
pad the shorter ones by zero layers.

\begin{theorem}[Kernel with moving columns]\label{thm:movingkernel}
Let $A$ have a filtration with bounded supports and let
$B$ be a finite direct sum of finitely generated abelian
row groups satisfying \eqref{eq:rowfixed}. As in
\thmref{thm:fixedsupport}, each $g\in G$ sends $B_y$
isomorphically onto $B_{gy}$. The local
values of $B$ are the sums on available rows. If an
equivariant homomorphism $f:A\to B$ sends local values
to local values, then $\ker f$, with the induced local
values $\ker f\cap A(P,F)$, has a filtration with bounded
supports. Uniformly admissible auxiliary positions may
be added.
\end{theorem}

Fix the field, admissibility bounds, lengths of the
lists and filtration, and the witness widths first.
There are bounds for the output and the required working
widths independent of the kernel, number of coordinates,
column lengths, coefficients and group orders. Take $n$
sufficiently large for those bounds. The local hypotheses
need only hold throughout the required working range.
Every row has the short list and pointwise condition of
\eqref{eq:rowfixed}. In particular $B$ itself has a
one-step filtration, since each row is available in
some bounded fixed set by \lemref{lem:admissibleclosure}.

We prove the theorem in three steps. First we solve
the problem when all image generators have actual lifts
supported on one class in the quotient. Next we reduce
the other generators to names of lower rank. The
induction in \secref{sec:reversefiltration} then takes
kernels in reverse order through the original filtration.
Only rows of strictly lower rank enter the recursion.

\subsection{Moving a representative to a specified fixed set}
\label{sec:movefixed}

We will use the following two inclusions whenever the
indicated supports support the corresponding joint
orbits:
\begin{equation}\label{eq:restrictlist}
 \begin{aligned}
   D(Q,w)&\le D(P,z) &&(Q\supseteq P,\ z\text{ a sublist of }w),\\
   D(P,z)&=D(P,(z,c))\le D(P,c) &&(D(P,z)\text{ fixes }c).
 \end{aligned}
\end{equation}
For the first take a strongly compatible lift over $Q$
fixing $w$. It lies in $D(Q,z)\le D(P,z)$ by
\eqref{eq:listnormal}. The intersection of the latter
group with $G_Q\cap G_w$ is a normal lift there.
For the second, the fixed point condition gives the
required support and the group $D(P,z)$ has no proper
normal lift in itself. These arguments require only
individual admissibility when the joint orbit already
has the support. If just $z$ is a short admissible tuple
and $c$ is an additional fixed position, use
\propref{prop:zerorank} first.

\begin{lemma}\label{lem:movefixed}
For two pairs $(P,F),(Q,F')$ with $P\subseteq Q$ and
$z\subset F\cap F'$, there is
\begin{equation}\label{eq:movefixed}
                         u\in K\cap D(Q,z),\qquad uF\subseteq F'.
\end{equation}
\end{lemma}
\begin{proof}
Inside a strongly compatible lift giving $F$ take a
minimal lift $L_1$ for $S_Q$, and take $L_2$ giving
$F'$. Both lie in $D(Q,z)$. List all points of $F$
as $w$, and put $N=K\cap D(Q,z)$. Since $L_1$ fixes
$w$ and two lifts of the same matrix differ by an
element of $N$, the orbit $Nw$ is preserved by $L_2$.
After specifying a fixed prefix, possible next values
form an orbit of the prefix stabilizer in $N$ preserved
by $L_2$. Apply \lemref{lem:suborbit} to the individual
coordinate to choose a fixed value. The result for the
whole list gives \eqref{eq:movefixed}.
\end{proof}

By \eqref{eq:restrictlist} we can replace $v$ in
\eqref{eq:boundedfiltration} by $uv$ without changing
its class. Inclusion $F\subseteq F'$ was not required.

This also preserves prescribed pairs when extending
the position set. Given old $F\subseteq F'$, first
choose an extension of the upper one. Apply
\eqref{eq:movefixed} to any extension of the lower one,
using the entire old $F$ as $z$. The move fixes the
old $F$ pointwise and the moved extension restricts
to exactly $F$. Several lower sets may be treated
independently for one upper set. This gives no simultaneous
section for a diagram with several upper sets.

\subsection{Moving one coordinate pair at a time}
\label{sec:adjacentfixed}

\begin{lemma}\label{lem:axisgeneration}
Let $L$ be a strongly compatible lift of $S_P$. Take
dual bases on the complementary block and let $U_i$
be the nondegenerate pair spanned by the $i$th basis
vector and its dual. Inside $L$ take a minimal lift
$L_i$ for each $S_{P+U_i}$. If $A\le K$ is normalized
by $L$ and $w$ is any finite list of uniformly admissible
points fixed by $L$, then
\begin{equation}\label{eq:axisgeneration}
                 A=\angles{b\in A:\ \exists i,\ bw\in (Gw)^{L_i}} .
\end{equation}
\end{lemma}
\begin{proof}
Fix the entries of $w$ successively. In the subgroup
already fixing the prefix use a maximal partition chain
for $G_P$ on the original kernel orbit of the next point
$x$. Denote the current subgroup by $A_0$. At a parent
$Y$ on the path of $x$, with child $c$ containing $x$,
it suffices to find allowed elements in $(A_0)_Y$
generating a transitive action on $(A_0)_Y c$. Indeed
one can then use orbit-stabilizer back up the chain and
back through the list. The final subgroup fixing $w$
pointwise already lies on the right.

At an equal-image layer every child is fixed by $L$.
In $(A_0)_Y w$, prescribe any attainable child of $x$.
This fiber of \emph{whole lists} is an orbit of the
stabilizer of that child and is preserved by $L$.
Choose an $L$-fixed list in it by successive uses of
\lemref{lem:suborbit} as in \lemref{lem:movefixed}.
This gives the required elements for all children.

At an affine layer take $c$ as origin. The argument with
action differences in \lemref{lem:conditionalrank} applies
to $(A_0)_Y$. Its child orbit is a submodule for the
full $S_P$, and the subgroup $A_1$ acting by pure
translations is already transitive there and normalized
by $L$. Its translation image is a direct sum of natural
or dual modules on the complement. It is generated
additively by its fixed spaces under the $S_{P+U_i}$.
For each such generating vector $v$ prescribe child
$v$ in $A_1w$. The fiber is an orbit of $(A_1)_v$,
preserved by $L_i$ since that group fixes the original
list and the target child and normalizes $A_1$. Again
find a whole fixed list, this time for $L_i$. These
pure translations can be added, giving transitivity.
The argument has used no joint density bound on $w$.
\end{proof}

\begin{corollary}\label{cor:adjacentfixed}
For $z\subset F$ and $u\in K\cap D(P,z)$ there is a
sequence $1=u_0,\ldots,u_m=u$ in this group such that
$u_iF,u_{i+1}F$ lie together in a fixed set over a
nondegenerate enlargement of $P$ by one coordinate pair.
The enlargement may depend on the edge.
\end{corollary}
\begin{proof}
Use a strongly compatible $L$ giving $F$, put
$A=K\cap D(P,z)$ and list all of $F$ as $w$. We have
$L\le D(P,z)$, so $L$ normalizes $A$. For each generator
$b$ in \eqref{eq:axisgeneration}, both $F$ and $bF$
are contained in $Y^{L_i}$. Carry these edges along
a word giving $u$, reversing and translating an edge
for the inverse of a generator.
\end{proof}

\begin{example}[The list must be inside the fixed set]
Let $Y=V^2\oplus(V^*)^2$ with points written as pairs
$(u_i,v_i)$ for $i=1,2$. Generate $K$ by all translations
and the simultaneous shears
$(u_i,v_i)\mapsto(u_i,v_i+C u_i)$ for alternating
forms $C$, where $(Cu)(w)=C(u,w)$. Take
$G=K\rtimes\SL(V)$. The orbit has size $q^{4n}$.
For the empty support the standard lift gives $F=\{0\}$.
Take $z$ with $u_i=e_i,v_i=0$. Its kernel orbit has
empty support, and
\[
    K\cap D(0,z)=K_z=\{b_C:(u_i,v_i)\mapsto
                         (u_i,v_i+C(u_i-e_i))\}.
\]
At zero the standard special linear group belongs to
the least normal lift since the kernel there is abelian.
Its differences generate all alternating forms. A shear
can add any multiple of $e_i^*$ to the first factor
of $e_j^*\wedge e_l^*$ for distinct $i,j,l$. Conjugate
by a translation to obtain the displayed identity.

If $b_CF,b_{C'}F$ lie in a common width-one fixed set,
the two points have equal first coordinates. The
difference on each second coordinate therefore transforms
by the pure dual action, regardless of shears or
translations in the lifts. Both $(C-C')e_1$ and
$(C-C')e_2$ lie in one fixed dual line. If
$(C-C')(e_1,e_2)\ne0$ their restrictions to the indicated
plane are already independent. Thus every such step
preserves $C(e_1,e_2)$. From the identity one cannot
reach a $b_C$ with this value nonzero. The hypothesis
$z\subset F$ in \corref{cor:adjacentfixed} is essential.
\end{example}

\subsection{Corrections confined to one class in the quotient}
\label{sec:classcorrection}

Again group rows as $B[X]$ according to their rank
classes. Let $B_X^-\le B[X]$ move equivariantly and be
generated by vectors each available in some bounded
fixed set. Consider an equivariant homomorphism
\begin{equation}\label{eq:classcorrection}
                   f_*:A\to\bigoplus_X B[X]/B_X^- .
\end{equation}
Assume that the image of a local value has an actual
row representative in the same fixed set.

\begin{lemma}\label{lem:classcorrection}
Suppose $A$ and a $G$-invariant subgroup
$C\le\ker f_*$ have filtrations with bounded supports,
using induced local values for $C$. Suppose also that
$f_*(A)$ is generated by images of elements $u$ with
the following properties for uniformly bounded widths
and list lengths:
\begin{enumerate}
\item $u\in A(P,F)$ and $x,z\subset F$ with $[x]=X$
and $(D(P,z)-1)u\subseteq C$.
\item $f_*(u)$ is supported only at $X$ and equals
$b+B_X^-$ there, where $b\in B[X]$ is available in $F$.
\end{enumerate}
Then $\ker f_*$ has a filtration with bounded supports
of length at most $\ell_C+2+\ell_A$.
\end{lemma}
\begin{proof}
Take finite generating selections for $f_*(A)$ and
the $B_X^-$, with all translates. Omit zero images.
Name a correction by
\begin{equation}\label{eq:correctionname}
                           t=(a_P,x,b,D(P,x)u),
\end{equation}
where the last entry is an orbit as a set. The group
$D(P,x)$ fixes the name and all actual readings of
$b$ by \eqref{eq:sameclasslift}. Let $R$ be generated
by $C$ and all elements of the displayed orbits. Set
$J=R\cap\ker f_*$ and let $J_0$ be generated by $C$
and the differences within each orbit. All entries
of one orbit have the same image, so $J_0\le J$ and
$f_*(R)=f_*(A)$.

\lead{Differences within one orbit}
The lift giving $F$ lies in $D(P,x)$ and fixes $u$.
Thus $K\cap D(P,x)$ gives the whole orbit. By
\corref{cor:adjacentfixed} its internal differences
are generated by $k_1u-k_2u$ with $k_1F,k_2F\subseteq F'$
over an enlargement $Q$ by one coordinate pair.
The difference belongs to $A(Q,F')$. Modulo $C$ it
is fixed by $D(Q,(k_1z,k_2z))$ by applying
\eqref{eq:restrictlist} to both terms. This gives one
layer for $J_0/C$, regardless of path lengths.

\lead{Relations between orbits}
Use each $t$ as an integer column with value $b+B_X^-$.
Its column relations map onto $J/J_0$. Choose any one
representative from each orbit and sum with the specified
coefficients. Different choices differ in $J_0$ and
$C\le J_0$.

Within a class $X$, write the actual $b$ columns alongside
actual generating columns for $B_X^-$. For each nonzero
generator $b^-$ name its column $(a_P,x,b^-)$ using a
frame where it is available and the list $x$ of a nonzero
row. These satisfy \lemref{lem:classrelations} by
\eqref{eq:sameclasslift}. Relations on actual rows
project onto precisely the required quotient relations.
By \lemref{lem:classrelations}(i) each generating relation
has a bounded common support $Q$, a common fixed set
$F'$ and a group $D(Q,x_0)$ fixing each column name.
For every $t$ used, apply \eqref{eq:movefixed} with
the designated list $x$ to bring the original representative
into $A(Q,F')$. This keeps it inside the orbit in
\eqref{eq:correctionname} by \eqref{eq:restrictlist}.
The resulting sum belongs to $J\cap A(Q,F')$ and is
fixed modulo $J_0$ by $D(Q,x_0)$, since that group
preserves each orbit in the sum. This gives one layer
for $J/J_0$.

\lead{The remaining quotient}
Use the equivariant isomorphism $\ker f_*/J\simeq A/R$.
For $v$ from the filtration of $A$ take an actual local
representative of $f_*(v)$. For each nonzero class
component $X$ take $x_X$ from a nonzero actual row.
By \lemref{lem:classrelations}(ii) express this actual
component using the $b$ columns and the actual generators
of $B_X^-$ in one specified bounded enlargement $(Q,F')$.
All $X$ may use that enlargement since the unknowns are
disjoint. Move each correction as in \eqref{eq:movefixed}
to get $w\in R\cap A(Q,F')$ with $f_*(w)=f_*(v)$.
Then $v-w$ lifts the image of the generator in $A/R$,
and for its original list $z$ we have
\[
            (D(Q,z)-1)(v-w)\subseteq\ker f_*\cap(A^{i-1}+R).
\]
Append the preimages of this image filtration to that
of $J$. The length bound follows.
\end{proof}

\subsection{Projecting one layer of a long column}
\label{sec:projectlayer}

First suppose every row has rank $d$. Fix a pair
$A^-\le A^+$ of adjacent terms in the original filtration
of $A$. Write
\begin{equation}\label{eq:layervalues}
   U_X^\pm=\operatorname{pr}_X f(A^\pm),\qquad
       \bar B=\bigoplus_X B[X]/U_X^-,\qquad
       \bar f:A^+\to\bar B .
\end{equation}
Each $U_X^\pm$ is generated by actual vectors available
in bounded fixed sets, using projections of the images
of the corresponding original generators. For generators
$v,P,F,z$ in this layer bound $r(z)$ by $R$ and put
$h=G_q(R)$. Our aim is a family of equivariant chains
\begin{equation}\label{eq:layerchain}
        U_X^-\le P_X=V_X^0\le V_X^1\le\cdots\le V_X^h=U_X^+ .
\end{equation}
The first quotient $P_X/U_X^-$ will have actual
one-class corrections as in \lemref{lem:classcorrection},
fixed modulo $A^-$. Higher layers will have names of
lower rank, with actual witnesses kept separately.

\lead{Grouping only in the quotient}
Write $b_X=\operatorname{pr}_X f(v)$ and use bars for
the values in \eqref{eq:layervalues}. The group $D=D(P,z)$
fixes $\bar f(v)$ and preserves the set of its nonzero
classes. The lift $L$ giving $F$ fixes every such class,
since each has a nonzero actual row with list in $F$.
As $L\le D$ by \eqref{eq:listnormal}, the kernel of
this class action is normal in $D$ and projects onto
$S_P$, hence equals $D$. Thus
\begin{equation}\label{eq:classquotientfixed}
                    D\text{ fixes each }X,\bar b_X
                                      \quad(\bar b_X\ne0).
\end{equation}

For each nonzero term take an actual row list $x\subset F$
of class $X$. If $x\preceq z$ retain this class separately.
For the other terms introduce
\[
                            c=(a_P,X,\bar b_X)
\]
as a position with all its translates. Both $D(P,z)$ and
$D(P,x)$ fix it by \eqref{eq:classquotientfixed} and
\eqref{eq:sameclasslift}, the latter even fixing $b_X$.
By \propref{prop:zerorank}, $c$ is admissible and
$c\preceq z,c\preceq x$. If $r(c)=d$ then
$x\preceq c\preceq z$, a contradiction. Thus $r(c)<d$.
The same $L$ extends the fixed set to include all these
positions. The name does not include the entire fixed
set witnessing it.

For taking differences only, group the second collection
by $[c]$. For $c$ in the same class, $D(P,c)$ is the
same by \eqref{eq:sameclasslift} and fixes every quotient
term in that group. Each representative $x$ retained
in the first collection satisfies $x\preceq z$ and has
rank $d$. Each $c$ in the second satisfies $c\preceq z$
and has rank less than $d$. Thus no class occurs in both
collections, irrespective of the ranks of the class names
themselves. There are at most $G_q(r(z))\le h$ classes
by \secref{sec:rankclasses}.
For any target $X$ from the first collection we obtain
\begin{equation}\label{eq:groupedterms}
 \begin{gathered}
        \bar f(v)=\bar b_X+\sum_{i=1}^s b_i',\qquad
            (b_i')_X=0,\qquad s\le h,\\
        D(P,z_i)\text{ fixes } b_i',\qquad r(x\mid z_i)>0 .
 \end{gathered}
\end{equation}
For another term of the first collection take its actual
row list, of equal rank and different class. For a grouped
term take any one of its $c$'s, of strictly lower rank.
The original quotient coordinates remain separate.

\lead{Giving one-class values actual representatives}
Use all chosen generators for this layer with their
translates, allowing repetitions. Let $P_X/U_X^-$ be
generated by the $X$-values of signed sums $u_0$ of at
most $2^h$ of them for which $\bar f(u_0)$ is supported
only at $X$. This is equivariant and $P_X\le U_X^+$.

For each nonzero such image concatenate the original
lists $z_j$ of the summands. By \lemref{lem:admissibleclosure}
take a common bounded nondegenerate $Q$ containing the
original supports and supporting the joint orbit of
the lists. Take a fixed set $F'$ over $Q$ containing
all $z_j$. Use \eqref{eq:movefixed} separately with
each $z_j$ to move its representative into $A(Q,F')$
without changing its class modulo $A^-$. The sum $u$
satisfies
\begin{equation}\label{eq:liftedsum}
   u\in A^+\cap A(Q,F'),\qquad u-u_0\in A^-,
                 \qquad (D(Q,(z_j)_j)-1)u\subseteq A^- .
\end{equation}
The last assertion uses \eqref{eq:restrictlist} since
the moving element belongs to the corresponding
original normal lift. All actual rows are available in
one fixed set. At $X$ choose the list $x\subset F'$ of
a nonzero actual row. This gives the correction needed
in \lemref{lem:classcorrection} and, together with
$U_X^-$, actual generators for $P_X$. Other actual
components can be nonzero, but they vanish in
\eqref{eq:layervalues}. For $d=0$ all rows lie in a
single class and $P_X=U_X^+$ already.

\subsection{Eliminating other terms by successive differences}
\label{sec:successivedifferences}

Suppose $d>0$. Starting with \eqref{eq:groupedterms}
we maintain the following data over a current pair $(Q,F')$.

\begin{itemize}
\item The target class remains $X$, with a value in $\bar B$
represented by $b\in U_X^+$ on actual available rows.
Keep $x\subset F'$ with $[x]=X$, even if its original
row later cancels.
\item The other $s$ terms satisfy \eqref{eq:groupedterms}
with $Q$ in place of $P$ and $z_i\subset F'$. These
terms are used only as quotient values.
\item After $a$ differences the whole sum is the $\bar f$-image
of a signed sum of at most $2^a$ original generators
with translates, and $a+s\le h$.
\end{itemize}

For $s\ge1$ choose an index $j$ among the other terms
and put
\[
              D_1=D(Q,(X,z_j)),\qquad N_1=K\cap D_1,\qquad
                           w=(x,X,z_1,\ldots,z_s).
\]
Here $D_1$ is a local group. Choose a strongly compatible
lift $L'$ giving the current fixed set. It fixes $w$,
as $X$ is an equivariant image of $x$, and lies in
$D_1$ by \eqref{eq:listnormal}. Apply
\corref{cor:rankgenerators} to $D_1,N_1,L'$ and the
sublists $z_i$ for $i\ne j$.

For each resulting $g\in N_1$ passing
\eqref{eq:preservedreadings}, take $g-1$ of the entire
sum. Term $j$ disappears since $D_1\le D(Q,z_j)$.
The element $g$ fixes $X$, so all other terms still
vanish there. The new list for term $i$ is $(z_i,gz_i)$
and satisfies
\[
                       r(x\mid z_i,gz_i)=r(x\mid z_i)>0 .
\]
Indeed separate $x$ first in the conditional rank of
$w$. Both resulting conditional increments can only
decrease and their sum is unchanged.

Choose $Q'\supseteq Q$ supporting the joint orbit of
$w,gw$ and a fixed set containing both. By
\eqref{eq:restrictlist} the new group for each list
lies in the intersection of the old one and its
$g$-conjugate. It fixes the new quotient term. The new
target is $gb-b\in U_X^+$. The new lift lies in both
$D(Q,x)$ and $D(Q,gx)$. By \eqref{eq:sameclasslift}
and its conjugate the old actual target readings and
their translates are fixed individually, hence available
in the new fixed set. Here $g\in K$ fixes $Q$. The
number of summands at most doubles and the $j$th term
is deleted. Other terms that have become zero can
retain their lists.

Every branch has at most $h$ steps. If $b_*$ bounds
the initial lengths of the $z_i$, a sufficient bound
on the length of $w$ is $|x|+1+h2^h b_*$. In each
application of \corref{cor:rankgenerators} the rank
bound is for this whole $w$, which can be larger than
the individual row rank $d$. The new support width
is provided separately by \lemref{lem:admissibleclosure}.

\subsection{The new names have lower rank}\label{sec:smallnames}

Set $V_X^0=P_X$. At a leaf with $s=0$ the target already
belongs to $P_X$ by its signed-sum definition. In
increasing order of $s\ge1$ add the actual targets of
all states with $s$ other terms to layer $s$. Include
the individual original projections of the second
collection in layer one. Take the generated groups
together with the preceding layer and all $G$-translates.
All data are finite for each input. At each internal
state include successors for \emph{all} $g\in N_1$
satisfying \eqref{eq:preservedreadings}.

Let $\beta=b+V_X^{s-1}$. The difference targets lie
in the preceding layer and $L'$ fixes $b$. By
\eqref{eq:rankgenerators}, $D_1$ fixes $\beta$.
Also $D(Q,x)$ fixes $X,b$. Thus both groups fix
\begin{equation}\label{eq:smallname}
                           c=(a_Q,X,\beta).
\end{equation}
The value $\beta$ is first formed in the named quotient
$U_X^+/V_X^{s-1}$, which uses only the previously
constructed layer. By \propref{prop:zerorank}, $c$ is
admissible and $c\preceq x,c\preceq(X,z_j)$. If $r(c)=d$,
then $r(x\mid X,z_j)=0$. By \lemref{lem:rankclass}
this would imply $r(x\mid z_j)=0$, which is impossible.
Thus $r(c)\le d-1$. Being fixed by $D_1$ alone would
not imply $c\preceq z_j$. For the extra projections in
layer one use the two original fixing groups of
\secref{sec:projectlayer}, passing from the quotient
by $U_X^-$ to that by $P_X$. The same rank bound holds.

Use \eqref{eq:smallname} itself as the row name and
as its single controlling position. It is available
in the extended fixed set and $D(Q,x)\le D(Q,c)$ by
\eqref{eq:restrictlist}. After generating the layer,
$\beta$ belongs to the natural subgroup $V_X^s/V_X^{s-1}$
of the larger quotient. For the actual witness
$(a_Q,x,b,c)$ the entire column name and the required
actual rows are fixed by $D(Q,x)$. The lower-rank
row name contains only $c$. The witness is kept
separately, so $D(Q,c)$ is never required to fix $b$.
The admissibility bounds of the name follow from those
of $x$ and the width, independently of the quotient
size. Together with preceding generators this gives
actual generators for $V_X^s$. Every original projection
has now been included, proving \eqref{eq:layerchain}.

\begin{example}[Why the list changes after a difference]
Take three named copies of $V^2$. Use independent
translation groups on the first two copies and on the
third use the group of maps
\[
        (u,v)\longmapsto (u+a,v+b+Cu),\qquad
                      a,b\in V,\quad C\in\End_k V .
\]
Let $K$ be the product of these groups and let
$G=K\rtimes\SL(V)$ act by the simultaneous natural action.
The kernel is nilpotent, since in the third group the
commutators are central translations of the second
component. Use free integer rows on the points and send
each free column indexed by a triple to the sum of the
corresponding three basis vectors. Locally use columns
whose points are all in the fixed set. This gives a
one-step filtration with the triple as list.

Call the three origins $x,z_j,z_i$. Each has rank two
and ranks add across copies by independence of the kernel
actions. In the third copy two points have joint rank
two if their first coordinates agree, and three otherwise.
Indeed for a fixed nonzero first difference $v_0$ one
may prescribe both coordinates of the first point and
the second coordinate of the other freely, since $Cv_0$
is arbitrary. For first difference zero the second
difference is fixed too. Enclose the fixed differences
in a support and use the standard complementary lift
on the free vectors in \eqref{eq:rankpoint}. The first
copy has one class $X=[x]$, fixed by $G$.

For the empty support take $g$ translating only the first
coordinate of the third copy by $e_2$. We have
$g\in K\cap D(0,(X,z_j))$. The standard special linear
group lies in that normal lift, since the kernel is
nilpotent and the group perfect. Its action differences
with the third copy's first translations generate all of
them. For $w=(x,X,z_j,z_i)$ we have
\[
             r(w\mid z_i,gz_i)=7-3=4=6-2=r(w\mid z_i),
\]
and likewise for $g^{-1}$. Suppose the second step kept
only the original $z_i$. One could then take $h$ with
only $C=E_{12}$ on the third copy. It lies in
$K\cap D(0,(X,z_i))$, since conjugation by $1+E_{13}$
on $C'=E_{32}$ gives difference $E_{12}$ and both fix
the third origin. But applying $(h-1)(g-1)$ to the
sum of the three origin rows leaves
\[
                              e_{(e_2,e_1)}-e_{(e_2,0)}\ne0
\]
on the third copy. This persists after enlarging to
$Q'=(ke_2,ke_2^*)$. The complementary lift fixes $w,gw$,
and $1+E_{13}\in S_{Q'}$ gives the same commutator
inside $D(Q',(X,z_i))$. Replacing $z_i$ by $(z_i,gz_i)$
as above excludes this $h$.
\end{example}

\subsection{Descending the original filtration in reverse}
\label{sec:reversefiltration}

\begin{proof}[Proof of \thmref{thm:movingkernel}]
If there are no rows, keep the original filtration.
Otherwise induct on the maximum row rank $d$. First let all rows
have rank $d$. For the original filtration of $A$ put
\begin{equation}\label{eq:reversefiltration}
             U_X^i=\operatorname{pr}_X f(A^i),\qquad
             H_i=f^{-1}\left(\bigoplus_X U_X^i\right).
\end{equation}
Then $H_\ell=A$, $H_0=\ker f$ and $A^i\le H_i$.
Given a filtration for $H_i$, use the \emph{original}
pair $A^-=A^{i-1}$ and $A^+=A^i$ to construct
\eqref{eq:layerchain}. We give a filtration for $H_{i-1}$
in two steps.

\lead{Only the second coordinate recurses}
For $d>0$ start at $H_i$ and proceed with $s=h,\ldots,1$.
Suppose $H=f^{-1}(\bigoplus_X V_X^s)$ already has a
filtration. Skip this step if $V_X^s=V_X^{s-1}$ for all
$X$. To force its image down one layer, write
$\delta$ for $f|_H$ modulo the preceding groups.
Use the set $Y_s$ of lower-rank names \eqref{eq:smallname}
and form
\begin{equation}\label{eq:secondcoordinate}
 \begin{aligned}
 \lambda:\ZZ[Y_s]&\onto\bigoplus_X V_X^s/V_X^{s-1},\\
 \widehat H&=\{(v,w)\in H\oplus\ZZ[Y_s]:\delta v=\lambda w\}.
 \end{aligned}
\end{equation}
Use disjoint copies of $Y_s$ for distinct steps and
the induced local values from the direct sum. First
we prove directly that $\widehat H$ has a filtration.

For each $X$ take columns indexed by names with actual
witnesses. Write the actual vector $b$ in $B[X]$ and
record a second output, the corresponding basis vector
in $\ZZ[Y_s]$. Several witnesses of one name give
different source columns but the same second output.
Include actual generators of $V_X^{s-1}$ named
$(a_Q,x,b^-)$ as in \secref{sec:classcorrection}, with
second output zero. The frame, representative, actual
rows and additional output of each column are fixed by
the corresponding $D(Q,x)$ and available in one fixed
set by \secref{sec:smallnames}.

Relations on just the actual rows have second outputs
exactly $\ker\lambda$. Indeed for any
$\sum_c n_c e_c\in\ker\lambda$ choose a witness $b_c$
for each nonzero coefficient. In each $X$ we have
$\sum_{c:X(c)=X} n_c b_c\in V_X^{s-1}$ and can cancel
it with the second group of columns. Apply
\lemref{lem:classrelations}(i) to the actual rows,
retaining the additional outputs as readings. Every
generating relation has a bounded common support $Q'$,
a list $x_0$ and a common fixed set. Its output is
available there and fixed by $D(Q',x_0)$. Thus $\ker\lambda$
has a one-step filtration. The list $x_0$ may have
rank $d$ because it is used only on the source side.

For a generator $v$ from the filtration of $H$, all
actual components of $f(v)$ are available in its fixed
set. In each nonzero component take a class representative
from an actual row. Using the same witness columns and
preceding-layer columns, apply \lemref{lem:classrelations}(ii)
to express all components in a common bounded enlargement.
Let $w$ be the sum of the second outputs. Then $(v,w)$
lies in the local value of $\widehat H$ there. To see why
this suffices, let $\rho:\widehat H\onto H$ be the first
projection. If $v$ represents a generator at level $j$ of
$H^\bullet$ with witness $(P,z)$, the enlarged support
$Q\supseteq P$ satisfies $D(Q,z)\le D(P,z)$. Consequently
\[
  \rho\big((g-1)(v,w)\big)=(g-1)v\in H^{j-1}
                                      \qquad(g\in D(Q,z)).
\]
Thus $(v,w)$ is fixed modulo $\rho^{-1}(H^{j-1})$. The
ambiguity in choosing $w$ lies in $\rho^{-1}(0)=0\oplus
\ker\lambda$. Starting with this kernel and adjoining the
preimages of $H^\bullet$ gives the required filtration
without an equivariant choice of lifts.

Now recurse on the second projection
$\widehat H\to\ZZ[Y_s]$. It preserves local values.
Each row is controlled by its own position
\eqref{eq:smallname}, of rank at most $d-1$. The kernel
consists of $(v,0)$ with induced local values precisely
those of $\ker\delta$ inside $H$. Induction gives the
next filtration. At the end $H_*=f^{-1}(\bigoplus_X P_X)$
has a filtration. For $d=0$ we already have $H_*=H_i$.

\lead{Returning to the previous original term}
On $H_*$ apply \lemref{lem:classcorrection} with
$B_X^-=U_X^{i-1}$, the map induced by $f$ modulo
these groups, and $C=A^{i-1}$. This $C$ lies in $H_*$
and has the original initial filtration. Each $u$ from
\eqref{eq:liftedsum} belongs to $H_*$ because the other
components lie in their respective $U_Y^{i-1}$ and the
designated one lies in $P_X$. These corrections have
the required fixed condition and their images generate
$\bigoplus_X P_X/U_X^{i-1}$, hence the entire image.
The original values of $f$ give actual local representatives.
The resulting kernel is exactly $H_{i-1}$. Descending
to zero proves the equal-rank case.

For mixed ranks first project to the highest rank and
take its kernel, then project the resulting group to
the remaining rows and use the lower-rank conclusion.
At rank zero we used only $\ell$ applications of
\lemref{lem:classcorrection}. At positive rank, choose
$h$ uniformly from the original data. There are at most
$\ell h$ uses of \eqref{eq:secondcoordinate}, each giving
just one task of maximum row rank at most $d-1$, and
one further task for mixed ranks. A longer filtration
returned by recursion affects only the inputs of later
lower-rank calls. It never changes the number of terms
in \eqref{eq:reversefiltration}.

The number of differences is fixed by the original $R$.
Reserve lengths for $2^h$ original generators and the
successive common supports. In this finite tree fix
all working widths, admissibility bounds, batch lengths
for \eqref{eq:rankevents} and additional index thresholds
in \corref{cor:rankgenerators}. Only then take the final
dimension threshold. This proves uniformity.
\end{proof}

\section{Prescribing a value in a given larger fixed set}
\label{sec:thickening}

In this section we convert the theorem on homogeneous
relations into two assertions with prescribed values.
We will never need an additive choice of preimages.

\subsection{Changing the group over a complementary block}
\label{sec:commonlift}

Fix a bounded nondegenerate $P_0$. Let $H\le G_{P_0}$
project onto $S_{P_0}$ with kernel $K_H=K\cap H$.
Use the complementary block as the new space. Denote
a support on this block together with $P_0$ by its
total support $P$.

\begin{definition}\label{def:commonlift}
We say that \emph{common lifts are available} if we
can start with a minimal lift in $H$ over $S_{P_0}$
and, given any next bounded nondegenerate enlargement,
continue inside the already chosen lift with a minimal
lift over its pointwise stabilizer. Each chosen lift
must be weakly compatible with both $K$ and $K_H$.
This is required for the prescribed bounded widths
and numbers of steps.
\end{definition}
A whole family of choices is allowed. A single weakly
compatible lift with no condition on its sublifts would
be inadequate, as shown at the end of \secref{sec:fixedsets}.

\begin{lemma}\label{lem:commonlift}
Under \defref{def:commonlift}, admissible points remain
uniformly admissible in the restricted action. On the
original position set restricted to $H$, every fixed
set for $H$ is a fixed set for $G$ over the total
support. For a short list $z$ of original points, if
the complementary support in $P$ supports $K_H z$, then
$P$ supports $Kz$ and
\begin{equation}\label{eq:commonsubgroup}
                            D_H(P,z)\le D_G(P,z).
\end{equation}
Using the original local values at the total support
and same fixed set preserves \eqref{eq:rowfixed},
\eqref{eq:localfixed} and local-value preservation by
a homomorphism. A filtration with bounded supports
restricts to one of the same length.
\end{lemma}
\begin{proof}
Include the original support for the orbit of a given
point. Continue inside the lift to fix that point by
the enlargement argument of \lemref{lem:suborbit}.
The lift preserves its $K_H$-orbit. Apply
\eqref{eq:suborbit} in the original action to obtain
a density witness for the new orbit. Recompute constants
in dimension $n-|P_0|$. A common lift now gives the
same fixed set for both groups. Every other fixed set
for $H$ at that support comes from this one by
$K_H$-conjugation, which preserves both compatibilities.

For $z$ use fixed extension in the restricted action
and conjugation by $K_H$ to make a common lift fix $z$.
It belongs to $D_G(P,z)$ by \eqref{eq:listnormal}.
Thus $P$ supports the original orbit and the intersection
of $D_G(P,z)$ with $H\cap G_P\cap G_z$ is normal there
and projects onto $S_P$. This gives
\eqref{eq:commonsubgroup}. The assertions on rows and
local values follow from the inclusion and the common
lift.

For an original witness $v,P_1,F_1,z$ of
\eqref{eq:boundedfiltration} take a bounded complementary
support in $H$ supporting the new orbit of $z$ and enlarge
it so that $P\supseteq P_1$. Choose a fixed set $F$ for
$H$ containing $z$. By \eqref{eq:movefixed} we can use
an element of $K\cap D_G(P_1,z)$ to move $v$ into
$A(P,F)$ without changing it modulo the preceding term.
The moving element is allowed to lie outside $H$.
By \eqref{eq:commonsubgroup} and \eqref{eq:restrictlist}
the new fixing group lies inside the original one.
Use these representatives for all original generators
and take their $H$-translates.
\end{proof}

For $G=S\times S$ projected to the first factor, $H$
the diagonal and $z$ a constant point, the inclusion
\eqref{eq:commonsubgroup} already fails at the empty
support without the common lift hypothesis.

\subsection{A prescribed preimage}\label{sec:preimage}

\begin{theorem}\label{thm:preimage}
Under the hypotheses of \thmref{thm:movingkernel}, fix
a bound on the initial width. There exists $b_0$ such
that for every fixed working bound $D$ and all sufficiently
large $n$, every $(P,F)$ within the initial bound and
every $(Q,F')\ge(P,F)$ with $|Q|\le D$ and
$|Q|-|P|\ge b_0$ satisfy
\begin{equation}\label{eq:preimage}
                     f(A)\cap B(P,F)\subseteq f(A(Q,F')) .
\end{equation}
The increment $b_0$ is chosen before $D$ and is independent
of the value and of the numbers of rows and columns.
Here $D$ bounds the upper supports in the conclusion.
The proof may need the local hypotheses over a larger
auxiliary range. Choose that range after $b_0$ and $D$,
then the dimension threshold.
\end{theorem}
\begin{proof}
Take $H=D(P,F)$ using only the given input positions
when listing $F$. By \eqref{eq:listnormal} and
\secref{sec:fixedsets} we have common lifts. Start with
a strongly compatible lift giving $F$ and use sublifts
over nondegenerate enlargements. Every upper fixed set
containing $F$ can be given by a lift in $H$ strongly
compatible with both kernels. All fixed sets for $H$
contain $F$ and $H$ fixes $B(P,F)$ pointwise by
\eqref{eq:localfixed}.

For $y\in f(A)\cap B(P,F)$ take the $H$-map
\[
                   A\oplus\ZZ\to B,\qquad
                           (v,t)\mapsto f(v)-ty .
\]
The integer column is trivial and available everywhere.
The map preserves local values. By \lemref{lem:commonlift}
and \thmref{thm:movingkernel} its kernel is generated
by relations each available in some fixed set of bounded
complementary width. Decompose a relation with $t=1$
into these relations, absorbing coefficients into the
individual terms. Take $b_0$ at least the resulting
complementary width bound.

By surjectivity of $H$, transport the small complementary
support of each relation independently inside the
complement specified by $Q$. Extend the transported
fixed set to $Q$, then move it by $K_H$ to the specified
$F'$. If the kernel construction added auxiliary positions,
first extend the upper fixed set in $H$ using the common
strong lift giving $F'$, then perform the same alignment.
The new positions need no action of the original $G$.
These moves preserve $t$ and $y$. The sum still has
$t=1$ and now lies in the required local value.
\end{proof}

In general a positive increment is necessary. Map the
free integer group on nonzero vectors to a trivial integer
row by summing coefficients. The image contains one,
but a fixed set at the empty support contains no nonzero
vector.

\subsection{Arbitrary offsets on different supports}
\label{sec:alloffsets}

Suppose $G$ moves finite abelian groups $V_i$ by group
isomorphisms on a finite set of uniformly admissible
indices $i$. At
each bounded nondegenerate $Q$ supporting $Ki$ require
$D_G(Q,i)$ to fix $V_i$ pointwise. Take a finite $G$-invariant
family of bounded nondegenerate supports $P$ each with an
index set $I(P)$ and a subgroup
\[
                       Z_P\le\prod_{i\in I(P)}V_i
\]
transported equivariantly. Several kinds of such
supports are allowed, each kind fixed by $G$.
Use $V_i^\vee=\Hom(V_i,\QQ/\ZZ)$,
with action by inverse precomposition. In the corresponding
direct sum write $M_P=Z_P^\perp$ for the annihilator.
Assume that in the action $G_P\onto S_P$, $M_P$ has a
uniform filtration with bounded supports for the usual
coordinate local values. This is a hypothesis only on
the homogeneous subgroups.

\begin{theorem}[Simultaneous abelian corrections]\label{thm:alloffsets}
There is a bounded $b_{\rm a}$ such that for each fixed
$b'\ge b_{\rm a}$ and sufficiently large $n$, for
\emph{arbitrary} offsets $a_P$ the following are equivalent.
\begin{enumerate}
\item There is $x\in\prod_i V_i$ with $x|_{I(P)}\in a_P+Z_P$
for every $P$.
\item For every nondegenerate $Q$ of width $b'$ there is
one $x_Q$ meeting all the conditions with $P\subseteq Q$.
\end{enumerate}
The bound $b_{\rm a}$ depends only on the field,
admissibility, input widths and filtration bounds.
The offsets need not be equivariant. Choices in distinct
$Q$ can be different.
\end{theorem}
\begin{proof}
Give each $P$ a copy for every ordered frame $e_P$.
Consider extension by zero followed by summation:
\begin{equation}\label{eq:sumannihilators}
           \Psi:\bigoplus_{(P,e_P)} M_P\longrightarrow
               \bigoplus_i V_i^\vee,\qquad
                 \Psi(u)=\sum_{(P,e_P)}\iota_P u_{P,e_P}.
\end{equation}
A local value on the left requires the frame and all
nonzero row indices of each used copy to be available.
This makes $\Psi$ preserve local values, fixed pointwise
by the lift giving the fixed set.

We check the filtration of the source. The frame
stabilizer is $G_P$, so take the given filtration at
one representative of each frame orbit and transport
it by $G$. For an auxiliary $G_P$-set $X$ use
$G\times_{G_P} X$, identifying $(gh,x)$ with $(g,hx)$.
In the original fiber $K[1,x]=[1,Kx]$. A supporting
complementary pair $T$ at $G_P$ combines with $P$ to
give $Q$. A minimal lift on the complement is minimal
for the same matrix group in $G$. Its density witness
therefore makes the induced positions uniformly admissible.

In a witness of \eqref{eq:boundedfiltration} read the
frame and the old list, replacing each auxiliary $x$
by $[1,x]$ and keeping actual rows with their original
names. Write $\tilde z$ for the changed list. We have
\[
      (G_P)_T=G_Q,\qquad
      (G_P)_T\cap(G_P)_{(z)}=G_Q\cap G_{(e_P,\tilde z)} .
\]
Both sides of the first equality have kernel $K$ and
both sides of the second have kernel $K_{(z)}$. Thus
the same least normal lift works. By \lemref{lem:fixedsets}
choose a strongly compatible lift giving the old fixed
set. It acts on the same kernel $K$ in both descriptions,
so by \lemref{lem:nonabelianrecords} it remains strongly
compatible. It fixes the frame and the old witness in
the fiber over that frame. Take direct sums of the layers
over the copies, using the maximum length. We have
avoided requiring any one filtration to be invariant
under the entire unframed setwise stabilizer.

By \thmref{thm:movingkernel} the kernel of $\Psi$ is
generated by relations each available in one fixed set
of bounded width. Every support $P$ used in such a relation
lies inside the underlying support of that fixed set,
since its ordered frame is fixed pointwise. Choose
$b_{\rm a}$ at least this width and enlarge to $b'$
when needed.

If there were no global solution, map all common values
to the product of the window quotients modulo $Z_P$,
including the frame copies. The offset class is outside
the image. In the quotient by that image choose a
character nonzero on this class, using the cyclic
decomposition of a finite abelian group. Pulling it
back gives $u\in\ker\Psi$ with
\[
                \sum_{(P,e_P)}\langle u_{P,e_P},a_P\rangle\ne0 .
\]
For each generating relation $v$ above, replace the
relevant offsets by the restrictions of one common
$x_{Q_v}$ from (ii). The character sum becomes
$\langle\Psi(v),x_{Q_v}\rangle=0$. Additivity makes it
zero on $u$ too, a contradiction. A global solution
immediately gives (ii).
\end{proof}

The application to permutations needs two separate facts.
Theorem~\ref{thm:visible}(iii) will supply the filtrations
of the annihilators of the homogeneous groups. For (ii) we
need a single solution on each larger support $Q$. In
\secref{sec:intersectconditions} we intersect the conditions
inside $Q$ before projecting. A preimage in that intersection
then supplies the common solution in \secref{sec:correctiongroup}.

\ptitle{Eliminating hidden coordinates}{part:hidden}{%
A visible permutation can have many realizations on a
larger set. A restriction on the visible part is therefore
an existence statement about an entire fiber. We need
to compare two visible values while allowing the hidden
choices to change, and we need those choices to work
for all colors at once.}

We first explain how to use the same linear lifts in
several actions. We then project a chain of color
stabilizers through a quotient with abelian kernel,
using integer counts on cyclic groups. Later we will
construct the required quotients by grouping coordinates
of equal rank. The end of this part returns to the
source condition of \defref{def:source}.

\section{Common lifts in semidirect products}\label{sec:semidirect}

Keep $\pi:G\onto S=\SL_n(k)$ with arbitrary kernel $K$.
A finite group $A$ carries an action of $G$ by automorphisms.
For $G$-invariant $R\le A$, and for equivariant group
quotients, write
\[
           \widehat G_R=R\rtimes G\to S,\qquad
           \widehat K_R=R\rtimes K .
\]
We refer to $G$ as the external group and to $R$ as
the internal group. We always retain the entire external
group. Every equivariant quotient of groups here uses
a surjective group homomorphism. Embeddings of groups
also preserve multiplication. An equivariant map of
sets of positions only has to preserve the action.

Even the most familiar external action can create a
problem with lifts. Take $G=A=S$ with conjugation.
Then $(a,g)\mapsto(ag,g)$ identifies the semidirect
product with a direct product. The external group is
the diagonal. Its action on the first factor is nontrivial
and the external lift over the empty support fails weak
compatibility with the new kernel. Passing to the quotient
by that factor hides the problem. We give a way to check
compatibility on the individual coordinates instead.

\subsection{A condition on the coordinate groups}

Suppose $A$ has a $G$-invariant series of subgroups
normal in $A$. Each layer is solvable or an equivariant
group quotient of a $G$-invariant subgroup of a product
$\prod_i C_i$ of finite groups. A $G$-equivariant
group embedding of the layer into such a quotient
is also allowed by taking the preimage.
The group $G$ carries the coordinates by group
isomorphisms, their names $i$ are uniformly admissible
and at every bounded nondegenerate $P$ supporting $Ki$,
\begin{equation}\label{eq:fibertrivial}
                    D_G(P,i)\text{ fixes }C_i\text{ pointwise}.
\end{equation}
Allow the extra widths for fixing one coordinate.
There is no bound on the length of the series, number
of coordinates or group orders.

\begin{theorem}\label{thm:allowed}
For every bounded support $T$, every external strongly
compatible lift $L$ over $S_T$ is weakly compatible
with $\widehat K_R$ in every $\widehat G_R$, including
the indicated equivariant quotients. Call these lifts
and all their conjugates in the corresponding semidirect
product \emph{allowed lifts}.
\end{theorem}
\begin{proof}
For a given $i$ take a bounded nondegenerate enlargement
of $T$ containing a support for $Ki$. Take a minimal
lift inside $L$ over its complement. Enlarge further
as in \lemref{lem:suborbit} and take $L_i\le L$ over
$S_{Q_i}$ fixing $i$. It is still strongly compatible
with the original kernel, so
$L_i\le D_G(Q_i,i)$ by \eqref{eq:listnormal}. It fixes
$C_i$ pointwise. By \lemref{lem:release} and minimality
of $L$,
\begin{equation}\label{eq:normalallowed}
                            \angles{L_i^L}=L .
\end{equation}
We have used an enlargement for just one coordinate
at a time.

Let $B\le\prod_i C_i$ be $L$-invariant. For a surjective
homomorphism $f:B\onto T_0$ with $L$-invariant kernel
and $T_0$ nonabelian simple, put
$N_i=\ker(\operatorname{pr}_i|_B)$. If every $f(N_i)=T_0$
then successive intersections also map onto $T_0$,
since commutators of normal subgroups mapping onto a
perfect group still map onto it. The full intersection
is trivial. Hence some $N_i\le\ker f$, and $f$ factors
through the image of that coordinate. Its $L_i$-action
is trivial by \eqref{eq:fibertrivial}. By
\eqref{eq:normalallowed} the entire $L$-action is trivial.
The same argument applies to invariant sections of the
product by taking preimages and composing homomorphisms.

Intersect the original series with $R$, then take images
if passing to a quotient. The new layers are invariant
sections of the old ones. Refine the series of the
internal group as far as possible with terms invariant
under conjugation by the new kernel and $L$. A nonabelian
layer is a product of simple groups. When $L$ preserves
one factor, projection to it has $L$-invariant kernel.
The preceding argument gives pointwise trivial action.
Solvable layers contribute no such factor. Above this
series append the inverse images of the original series
inside $K$. Apply \eqref{eq:records} to obtain weak
compatibility with the new kernel. Minimality of the
external lift is unchanged. Conjugate the series along
with the lift for the last assertion.
\end{proof}

Inside an allowed lift we can continue to larger supports,
even degenerate ones. Undoing the conjugation gives a
subgroup of a strongly compatible external lift. For
nondegenerate supports this family gives all fixed sets
by \lemref{lem:fixedsets}. In particular the following
two operations are justified.

\begin{enumerate}
\item For $G$-invariant $T\le R$, each allowed lift
in $\widehat G_T$ is allowed in $\widehat G_R$. Thus
\defref{def:commonlift} holds and \lemref{lem:commonlift}
applies.
\item If $\lambda:R\onto\bar R$ is an equivariant group
homomorphism then
$\lambda(r\,{}^g s)=\lambda(r)\,{}^g\lambda(s)$.
Hence $(r,g)\mapsto(\lambda(r),g)$ is a surjective
group homomorphism over $S$, also denoted by $\lambda$.
It maps the allowed family onto the allowed family.
Keep the external lift and lift its conjugating element.
With $U=\ker\lambda$ and a bounded support for the
joint orbit of $z$, we have
\begin{equation}\label{eq:projectnormal}
           \lambda D_{\widehat G_R}(P,z)
                   =D_{\widehat G_{\bar R}}(P,Uz).
\end{equation}
Here $Uz$ is one orbit of the whole list. Correct any
preimage of an orbit stabilizer by one element of $U$
to fix $z$ entry by entry, then apply
\lemref{lem:leastnormal}. Preserving the separate
single-entry orbits would not justify this correction.
To pass a whole filtration we also need a quotient
action and compatible local values.
\end{enumerate}

\subsection{Values in a large fiber}\label{sec:largefiber}

Temporarily use $G\onto S$ for the entire projection
under consideration, possibly one of the semidirect
products. Suppose $x$ is admissible and a lift over
$S_P$ for a bounded support $P$ fixes $x$ and every
element of a fiber over
$x$. Then for every bounded nondegenerate support $Q$
for $Kx$, $D(Q,x)$ fixes the fiber pointwise. Indeed
let $J\triangleleft G_x$ be the kernel on the fiber.
Its projection contains $S_P$. For a common enlargement
$B$, the normal subgroup $\pi(J\cap G_Q)$ of $S_Q$
contains $S_B$, so equals $S_Q$ by normal generation.
Thus $D(Q,x)\le J$. By \propref{prop:zerorank} all
names with attached values are admissible.

If every allowed lift fixes the fibers over its fixed
names, choose the required lift by a fixed representative
and kernel conjugation. In a semidirect product one
may check this first for external strongly compatible
lifts, then conjugate lift, name and fiber together.
The names must themselves be admissible under the new
kernel. For instance if the internal group fixes the
names, the kernel orbits on names have not changed,
and an external lift supplies the same witness. The
internal action on values can be by left multiplication
or conjugation if compatible with external transport.
Left multiplication supplies a position action. To use
\eqref{eq:fibertrivial} one must separately have transport
by group isomorphisms.

\begin{lemma}\label{lem:largefiber}
For an equivariant projection $y\mapsto x$ of finite sets
suppose $x$ is admissible. If a strongly compatible lift
$L$ over a bounded nondegenerate $P$ fixes $x$ and
\begin{equation}\label{eq:smallfiberorbits}
          |Ly'|\le M=2^{Cn}\quad(y'\in Gy\text{ over }x),
\end{equation}
then $y$ is admissible. Its bounds depend only on those
for $x$, the width bound for $P$, $C$ and the field.
\end{lemma}
\begin{proof}
Put $H=G_P\cap G_x=K_xL$. In $H$ the orbit of the name
$K_xy$ has length at most $M$. Apply \thmref{thm:smallindex}
in $S_P$ to take a bounded $Q\supseteq P$ whose
pointwise stabilizer preserves this name. Take a minimal
lift $L_Q\le L$ of $S_Q$. Each $L_Q$-orbit in $K_xy$
has size at most $M$.

The kernel of $L_Q\to S_Q$ is nilpotent. For one point
per orbit the small-orbit assertion of
\lemref{lem:admissibleclosure} gives uniformly bounded
supports on the complementary block. Enlarge $Q$ to
one $B$ with this much extra width. Take a minimal lift
$L_B\le L_Q$ over $S_B$. For each orbit independently
use $L_Q$ to move the chosen point's support into $B$.
Now $L_B$ is automatically strongly compatible with
the nilpotent kernel, so \eqref{eq:rankpoint} gives a
fixed representative in every orbit. Hence
\begin{equation}\label{eq:largefiberfraction}
                        |(K_xy)^{L_B}|/|K_xy|\ge M^{-1}.
\end{equation}
This proves admissibility for $H$ with support $B$ in
total coordinates, since $L_B$ preserves $K_xy$.

For $k_0\in K$ with $k_0x$ fixed by $L_B$, the lift
$k_0^{-1}L_B k_0$ is still strongly compatible with
the original kernel and fixes $x$. It and $L_B$ are
strongly compatible with $K_x$ by \eqref{eq:pathrecords}.
By \eqref{eq:rankpoint} in $H$ they have equal fixed
fractions on $K_xy$. Thus the fraction on $Ky$ is at
least the fraction on $Kx$ divided by $M$, proving the
required density. This uses no upper bound on the
whole fiber.
\end{proof}

Here is the application to characters. If $U\triangleleft G$
is abelian with $U\le K$ and $\omega$ is admissible, take
a strongly compatible lift $L$ fixing $\omega$. Apply
\eqref{eq:suborbit} on $U\omega$ to obtain
\[
             [U/U_\omega:(U/U_\omega)^L]\le2^{O(n)}.
\]
Every translate by $L$ of a character has the same
restriction to the fixed subgroup. Its orbit size is
therefore at most this index. By \lemref{lem:largefiber}
all $(\omega,\chi)$ with $\chi\in(U/U_\omega)^\vee$
are admissible, and so are their equivariant images
$(U\omega,\chi)$. We view $\chi$ also as a character
of $U$. The subgroup $U_\omega$ is constant on that
orbit because $U$ is abelian.

\section{Projecting a sequence of color tests}\label{sec:endpoints}

The next construction addresses a quantifier problem.
Even with an abelian kernel, correcting one orbit at
a time need not give a common correction. We will
encode the choices simultaneously and require agreement
on a single word of group elements.

\subsection{Tests on two fixed endpoints}\label{sec:endpointtest}

Throughout the endpoint tests use bounded nondegenerate
supports and the hypotheses of \thmref{thm:allowed}. On a family
of uniformly admissible $\widehat G_A$-positions let
each pair $(P,F)$ have a subgroup $B_F\le A$ of elements
that read as the identity there. We include the support
in the notation $F$ when no confusion is possible.
The subgroups move equivariantly and decrease under
enlargement of the pair. The internal action on subgroups
is conjugation. Normality of $B_F$ is not required.
Under restriction to $\widehat G_R$ or addition of
auxiliary positions, read the original positions using
the same lift and take $R\cap B_F$. The symbol $B_F$
itself continues to denote the subgroup in $A$. Take fixed
sets on a common union of the relevant position sets
for the group in use. For a quotient include the pullback
of its positions and denote its fixed set by $\bar F$.

For $G$-invariant $R\le A$ take a uniformly admissible
$\widehat G_R$-set $\Omega$ and an externally equivariant
coloring $c:\Omega\to C$ with $C$ a $G$-set. The next
subgroup is
\begin{equation}\label{eq:endpointstep}
               T=\{r\in R:c(r\omega)=c(\omega)\ \forall\omega\}.
\end{equation}
This subgroup is $G$-invariant. Call this an
\emph{endpoint test} if, from a fixed starting width
onward, for every allowed lift $L$ with fixed set $F$,
\begin{equation}\label{eq:endpointtest}
               b\in R\cap B_F,\quad \omega,b\omega\in\Omega^L
                             \quad\Longrightarrow\quad b\omega=\omega .
\end{equation}
We also use the condition on an uncolored set. A chain
of these tests starts at $A$. The internal group always
compares equal colors in \eqref{eq:endpointstep}, even
when the external group moves colors. The condition and
admissibility pass to invariant subgroups by
\thmref{thm:allowed} and \lemref{lem:commonlift}. To
pull back a test along an equivariant group surjection
use the induced semidirect product homomorphism and
require the identity subgroups to map into the corresponding
ones downstairs.

\subsection{What a projection has to preserve}\label{sec:projectionneeds}

Let $\lambda:A\onto\bar A$ be an equivariant homomorphism
with abelian kernel $V$. Write $\bar B_{\bar F}$ for
the identity subgroup in the quotient. We specify
three hypotheses on the projection.

\begin{enumerate}
\item There is an injective $\widehat G_A$-module map
\[
            V\into\calV=\prod_i V_i ,
\]
where the action on $V$ is conjugation, the $V_i$ are
finite abelian and the action transports them by
isomorphisms. Identify $V$ with its image. Coordinate
names are uniformly admissible,
$D_{\widehat G_A}(P,i)$ fixes the value group $V_i$
pointwise whenever $P$ supports the orbit of $i$, and
$V^\perp\le\calV^\vee$ has a filtration with bounded
supports for ordinary coordinate support. Here and
below the dual has values in $\QQ/\ZZ$ and acts by
inverse precomposition, and $[F]$ on a coordinate
group denotes support on its fixed names.
\item For nested pairs over $P\subseteq P'$ with
$|P|=m\ge t_A$ and $|P'|\ge m+d(m)$,
\begin{equation}\label{eq:oneway}
                           \bar B_{\bar F'}\le \lambda B_F .
\end{equation}
The fixed sets are read using the same allowed lifts
and their images. Equality on each individual fixed
set suffices by monotonicity.
\item With $I(F)$ the fixed coordinate names put
\begin{equation}\label{eq:identityread}
              Z_F=\{v\in V:v|_{I(F)}=0\},\qquad E_F=Z_F B_F .
\end{equation}
Assume $V$ normalizes $B_F$, and $V\cap B_F\le Z_F$.
Then $B_F\triangleleft E_F$, $V\cap E_F=Z_F$,
$[E_F,V]\le Z_F$ and $E_F/B_F$ is abelian. Indeed
$[B_F,V]\le V\cap B_F$. For \emph{each} allowed lift
$L$ giving $F$ assume
\begin{equation}\label{eq:everysection}
     (D_1/D_0)^L=0\qquad
       \text{for all $L$-invariant }D_0\le D_1\le E_F/B_F .
\end{equation}
\end{enumerate}

Checking only the full module in \eqref{eq:everysection}
would be too weak. For $L=\SL_n(k)$ let $X$ consist of
ordered independent vector pairs, and $p=\operatorname{char} k$.
On $\FF_p^X/\angles{\mathbf 1}$ a fixed class has a
representative whose translates differ from it by
constants. This defines a homomorphism $L\to\FF_p$,
zero by perfectness. Transitivity makes the representative
constant. Yet $p$ divides $|X|$, so coordinate sum gives
a nonzero trivial quotient.

\begin{theorem}[Projection of color tests]\label{thm:projection}
For every prefix ending at $R$ of a bounded chain
of endpoint tests starting at $A$ the following hold.
\begin{enumerate}
\item $\lambda R$ is obtained from $\bar A$ by a bounded
chain of endpoint tests.
\item $M_R=(R\cap V)^\perp\le\calV^\vee$ has a filtration
with bounded supports on $\widehat G_R$, with ordinary
coordinate support.
\item In $\widehat G_R$, for nested pairs of inner width
$m\ge t_R$ and outer width at least $m+\delta_R(m)$,
\begin{equation}\label{eq:endpointlift}
 \begin{aligned}
 \lambda R\cap\bar B_{\bar F'}&\le\lambda(R\cap E_F),\\
 (\lambda R\cap\bar B_{\bar F'})'&\le\lambda(R\cap B_F).
 \end{aligned}
\end{equation}
The prime denotes the derived subgroup.
\end{enumerate}
Fix the field, the uniform bounds in the hypotheses
and the original chain length first. The new bounds,
including the starting widths and the increments for
each inner width, are independent of the chosen final
working width. For each bounded working width take
$n$ sufficiently large.
\end{theorem}

The theorem concerns existence. None of its character
tables, whose sizes may depend on the whole internal
group, will be computed by the graph algorithm.

\subsection{Two uses of fixed representatives}\label{sec:fixedrepresentatives}

Temporarily write $K$ for the entire kernel of the
projection in use. Fix a weakly compatible lift $L$
over a bounded nondegenerate support $P$.
Let $B\triangleleft E\le K$ be $L$-invariant with abelian
quotient satisfying \eqref{eq:everysection}. The endpoint
condition with identity subgroup $B$ on admissible
positions is equivalent to
\begin{equation}\label{eq:cosetfixed}
 C\cap B\cap K_{(w)}\ne\varnothing
\end{equation}
for every $L$-invariant nonempty subgroup coset $C\subseteq E$
and every finite list $w$ of fixed positions.

Indeed the image of $C$ in $E/B$ is a stable coset.
Modulo its difference subgroup its class is fixed,
hence zero by \eqref{eq:everysection}. Write
$C\cap B=Db$ with $D$ invariant. In $Dbw$ choose fixed
entries successively. Once a fixed prefix has been
chosen, the next possible entries form one orbit
of the stabilizer in $D$ of that prefix. This orbit is
invariant under $L$, and the original kernel orbit is
supported since the original entry of $w$ is fixed.
Apply \lemref{lem:suborbit} for a fixed next entry.
A single $db$ now sends every listed entry to a fixed
one, so \eqref{eq:endpointtest} makes it fix the list.
Conversely, use a one-entry list and the coset of
all elements of $B$ sending the entry to a prescribed
fixed target.

Take $B=R\cap B_F$, $E=R\cap E_F$. The quotient embeds
in $E_F/B_F$ and the lift is allowed in the original
group. Another useful case is $E=B$, where no condition
on sections is needed. The list can include several
families satisfying the same endpoint condition.

\lead{Compressing a short list}
Given a short admissible list $z\subset F'$ over $Q$,
we can place it in $F\subseteq F'$ over $P\subseteq Q$
of bounded width independent of $|Q|$. We can ask that
$P$ contain a prescribed bounded nondegenerate support
in $Q$ and attain a fixed starting width, for $Q$
sufficiently wide. Take a bounded support $P_1$ for
the joint orbit. By \eqref{eq:supportgen},
$S_{P_1\cap Q}$ preserves that orbit. Inside $Q$, add
the prescribed support to the intersection, pair the
radicals on both sides with partners and enlarge to
the required width. The sum of the two dimensions
before completion plus the requested width bounds
the result. Take a fixed set containing $z$ there and
use \lemref{lem:movefixed} to move it into $F'$ fixing
$z$. Intermediate pairs exist by \lemref{lem:fixedsets}.
On adding auxiliary positions one may retain the upper
lift and use the whole old lower fixed set as the
specified list in \lemref{lem:movefixed}. Inclusion of
the fixed sets does not require nested lifts.

\section{Integer counts on cyclic quotients}\label{sec:cyclic}

We prove \thmref{thm:projection} by induction on the
original tests. At $R=A$ use the given filtration and
\eqref{eq:oneway}, with $\delta_A=d$. Assume the claims
at $R$ and take the next test $R\to T$ of
\eqref{eq:endpointstep}. Put $U=R\cap V$.

\subsection{Recovering a coloring from differences}
\label{sec:countcolors}

For the moment we do not need supports. Use one position
for each orbit and each character on that orbit:
\[
 \alpha=U\omega,\qquad U_\alpha^0=U_\omega,\qquad
 \calB=\{(\alpha,\chi):\chi\in U^\vee,\ \chi(U_\alpha^0)=0\}.
\]
Since $U$ is abelian its stabilizer is constant on
$\alpha$. The action on $\calB$ descends to
$\widehat G_{\lambda R}$. A lift $g$ takes $\alpha$
to $g\alpha$ and $\chi$ to $\chi\circ\operatorname{Ad}_{g^{-1}}$.
The choice of lift is immaterial since $U$ fixes the
table pointwise. For $\beta=(\alpha,\chi)$, the cyclic
group $C_\beta=\im\chi\le\QQ/\ZZ$ and its order
$o_\beta$ are preserved on transport.

For a chosen origin $\omega$ in $\alpha$ count the
colors in each fiber of $\chi$:
\begin{equation}\label{eq:cycliccounts}
     m_{\beta,\omega}(t)=
      \sum_{\substack{u\in U/U_\alpha^0\\\chi(u)=t}}
                          e_{c(u\omega)}\qquad(t\in C_\beta).
\end{equation}
The $e_z$ are basis vectors of the free abelian group
on colors. Set $\tau_b m(t)=m(t+b)$. Changing $\omega$
to $u\omega$ translates the function by $\chi(u)$.
Give $\beta$ the set of translates as its new color,
with the external action moving only the basis vectors.
Let $\lambda R_1$ be the stabilizer of these colors
in $\lambda R$ and $R_1$ its full preimage in $R$.
A change of variable in \eqref{eq:cycliccounts} gives
$U,T\le R_1$.

Write $\calB_*$ for the $\widehat G_{R_1}$-invariant
subset whose functions have no nonzero period. It
includes the trivial characters. For $\beta\in\calB_*$
and $r\in R_1$ define the unique difference
\begin{equation}\label{eq:cyclicdifference}
         m_{r\beta,r\omega}=\tau_{d_\beta(r)}m_{\beta,\omega},
                   \qquad d_\beta(r)\in C_\beta .
\end{equation}
It is independent of the origin since
$\chi_{r\beta}({}^r u)=\chi_\beta(u)$. Composing
translations gives
\begin{equation}\label{eq:cyclicrule}
 \begin{aligned}
             d_\beta(rs)&=d_{s\beta}(r)+d_\beta(s),\\
             d_\beta(u)&=\chi_\beta(u) &&(u\in U),\\
         d_{g\beta}({}^g r)&=d_\beta(r) &&(g\in G).
 \end{aligned}
\end{equation}

\begin{lemma}\label{lem:recovercolors}
An element $r\in R_1$ belongs to $T$ exactly when
$d_\beta(r)=0$ for all $\beta\in\calB_*$. In particular
\begin{equation}\label{eq:recovercolors}
             T\cap V=\bigcap_{\beta\in\calB_*}
                        \ker(\chi_\beta:U\to C_\beta)
\end{equation}
with empty intersection $U$.
\end{lemma}
\begin{proof}
Necessity follows by conjugating the summation variable.
For sufficiency first recover the counts with nontrivial
periods. Let $P$ be the period subgroup of one function,
$d=|P|$. Its image function under $r$ has the same
period subgroup. Multiplication by $d$ on $C_\beta$
has kernel $P$. Thus
\[
               m_{(\alpha,d\chi),\omega}(dt)=d\,m_{\beta,\omega}(t).
\]
The left side has no nonzero period on its domain.
A lift of any period would be a period of the original
function by torsion freeness. The zero differences
therefore recover all counts at the specified origins.

Now put $D=U/U_\alpha^0$ and
$M_H=\sum_{u\in H}e_{c(u\omega)}$ for $H\le D$.
For cyclic $D/H$ this is a count at zero. Otherwise
choose a prime $\ell$ for which the Sylow $\ell$-subgroup
of $D/H$ is noncyclic. It contains an elementary abelian
subgroup $J/H$ of order $\ell^2$. Counting the lines
through each vector gives
\begin{equation}\label{eq:linesum}
                  \ell M_H=\sum_{H<B<J} M_B-M_J .
\end{equation}
Every nonzero vector is on one line and zero is on
$\ell+1$. At $r\omega$ use the conjugate subgroups.
Induction on $[D:H]$ and integer cancellation give
equality of the two sums for every $H$, including
$H=0$. This recovers $e_{c(\omega)}$. Apply
\eqref{eq:cyclicrule} on $U$ for the last assertion.
\end{proof}

The point of using integers in both steps is that the
period size and the characteristic of an elementary
abelian section need not be units in a coefficient
ring chosen in advance.

\subsection{When a projected test is an endpoint test}
\label{sec:endpointcounts}

Restore the supports. The points of $\calB$ are uniformly
admissible by \secref{sec:largefiber} and remain so on
the quotient by \lemref{lem:admissibleclosure}. Use
\thmref{thm:allowed} and \lemref{lem:commonlift} whenever
restricting them to invariant subgroups.

Let $L$ be allowed in $\widehat G_R$ with fixed set $F$,
at the starting width of the original test or above.
By \eqref{eq:cosetfixed}, every stable nonempty coset
inside $R\cap E_F$ contains an element of $R\cap B_F$
fixing any prescribed finite list from $\Omega^L$.
Here the endpoint condition is used only for the
original positions in $\Omega$.

\lead{Fixed cyclic quotients}
Suppose $\beta=(\alpha,\chi)$ is fixed by $L$. The map
$\omega\mapsto U\omega$ is equivariant. Since $\alpha$
is one stable $U$-orbit, \lemref{lem:suborbit} gives
a fixed origin $\omega$ therein. Each attained character
value on $U\cap Z_F$ has an invariant coset as its fiber.
By \eqref{eq:cosetfixed} this fiber contains an element
fixing $\omega$. Hence $\chi$ kills $U\cap Z_F$, giving
\begin{equation}\label{eq:fixedcharacter}
   \exists\,\eta\in\calV^\vee[F]\ \text{with }\eta|_U=\chi,
             \qquad R\cap E_F\text{ fixes }\chi .
\end{equation}
First define the character on the projection of $U$
to the fixed coordinates and extend to their product.
A character extends over a finite abelian group one
element at a time by divisibility of $\QQ/\ZZ$. The
second claim follows from $[R\cap E_F,U]\le U\cap Z_F$.

The subgroup of $R\cap E_F$ preserving $\alpha$ now
acts by translations on the orbit set of $\ker\chi$
in $\alpha$. The lift $L$ fixes this orbit set pointwise
since it fixes the character and an origin. Thus the
fiber of each attained translation is an invariant
coset. By \eqref{eq:cosetfixed} it contains an element
fixing $\omega$, so the translation is zero. In particular
\begin{equation}\label{eq:killcyclic}
 \begin{gathered}
 r\in R\cap E_F,\quad r\alpha=\alpha,\quad\beta\in\calB^L\\
 \Longrightarrow\quad r\beta=\beta,\quad
 d_\beta(r)=0\ \text{if }r\in R_1,\ \beta\in\calB_* .
 \end{gathered}
\end{equation}
For the last formula write $r\omega=u\omega$ with
$\chi(u)=0$ in \eqref{eq:cycliccounts}. No pointwise
assertion on all of $\alpha$ is used.

\lead{Comparison in the quotient}
Take an allowed lift $\bar L'$ in $\widehat G_{\lambda R}$
over a sufficiently wide support. Choose an allowed lift
$L'$ mapping onto it and giving $F'$. One cannot use the
entire preimage as lift. For example a nontrivial kernel
of translations has no fixed point on a regular orbit.
Let $a\in\lambda R\cap\bar B_{\bar F'}$ connect two
fixed positions $\beta,\beta'=a\beta$. Choose $L'$-fixed
origins in $\alpha,\alpha'$. Compress the two origins
and two positions into $F\subseteq F'$ by
\secref{sec:fixedrepresentatives}, meeting the two
starting widths for \eqref{eq:endpointtest} and
\eqref{eq:endpointlift}. The inner width has an independent
bound, so we can require enough room for
\eqref{eq:endpointlift} at $R$.

Take $r\in R\cap E_F$ over $a$. The coset of all elements
in $R\cap E_F$ taking $\alpha$ to $\alpha'$ is nonempty
and stable under the inner lift. By \eqref{eq:cosetfixed}
some member fixes the chosen source origin. This gives
$\alpha=\alpha'$, and \eqref{eq:fixedcharacter} yields
$\beta=\beta'$. Thus $\lambda R\to\lambda R_1$ is an
endpoint test. An important consequence is
\begin{equation}\label{eq:toplist}
 \begin{gathered}
 \text{every $\bar L'$-invariant nonempty coset in }
                 \lambda R\cap\bar B_{\bar F'}\\
 \text{contains an element fixing any specified finite list
               of $\bar L'$-fixed $\beta$'s.}
 \end{gathered}
\end{equation}
This is \eqref{eq:cosetfixed} with $E=B$ downstairs.

\subsection{Two projections of the same relation group}
\label{sec:twoprojections}

Work in $\widehat G_{R_1}$. Form
\begin{equation}\label{eq:cyclicrelation}
 \begin{aligned}
 D&=\bigoplus_{\beta\in\calB_*}\ZZ/o_\beta,\\
 \calP&=\{(l,\eta)\in D\oplus\calV^\vee:
                    \eta|_U=\textstyle\sum_\beta l_\beta\chi_\beta\},\\
 \calN&=\{l:(l,0)\in\calP\}.
 \end{aligned}
\end{equation}
Transport the first coordinates by their indices,
leaving their scalar values unchanged. Both sides of
the defining equation are equivariant additive maps
to $U^\vee$. Thus $\calP$ is an invariant subgroup,
and both projections are equivariant homomorphisms.
For ordinary coordinate support the projections preserve
local values, since they only delete coordinates.

The first projection is onto $D$, with kernel $M_R$.
Restrict its known filtration by \lemref{lem:commonlift}.
For each unit vector of $D$ take a bounded support
and fixed set containing its $\beta$ and attaining the
width of \eqref{eq:fixedcharacter}. That equation gives
a local lift of the unit vector. With $\beta$ as control
list the lift is fixed modulo the kernel as required
in \eqref{eq:boundedfiltration}. Thus $\calP$ needs
just one additional layer.

Project now into the \emph{whole} group $\calV^\vee$.
By \eqref{eq:recovercolors} the image is $M_T$.
Indeed the characters of $U$ killing $T\cap V$ are
generated by the indicated $\chi_\beta$, by finite
abelian duality. This gives a filtration on $M_T$,
which restricts to $\widehat G_T$. The kernel is
$\calN$ and has a filtration by \thmref{thm:movingkernel}.
The row condition for the target is the coordinate
hypothesis restricted by \lemref{lem:commonlift}.
Both arguments use $\widehat G_{R_1}$, which preserves
$T\cap V$ by \eqref{eq:recovercolors}. We have made
no normality assumption on $T$ in $R_1$.

\subsection{Lifting identity values for the new prefix}
\label{sec:newprefix}

For nested pairs $F\subseteq F'$ in $\widehat G_T$
insert $F_1$ at width $m+c(m)$ where $m$ is the
inner width and $c(m)$ suffices for \thmref{thm:preimage}
on the second projection in \eqref{eq:cyclicrelation}.
To do so, restrict the positions of that projection
and $\calB$ to $\widehat G_T$. Keep the upper lift
and move an extension of the lower fixed set into
the upper one before inserting $F_1$. All three lifts
$L,L_1,L'$ are also allowed in $\widehat G_{R_1}$ and
$\widehat G_R$. Forget positions defined only for
the smaller group when using the pairs in the larger.
It follows that
\begin{equation}\label{eq:onemiddle}
 \forall\,\eta\in M_T\cap\calV^\vee[F]\quad
             \exists\,l\in D[F_1]\quad (l,\eta)\in\calP .
\end{equation}
The same $F_1$ works for every $\eta$.

Fix such an $\eta$. For $a\in J=\lambda T\cap\bar B_{\bar F'}$
take $t\in T$ above $a$. With outer width at least
$|P_1|+d(|P_1|)$, \eqref{eq:oneway} gives
$t=v b$ with $v\in V$ and $b\in B_{F_1}\le A$. We
do not require $b\in T$. Define
\begin{equation}\label{eq:characteronJ}
                                e_\eta(a)=\eta(v).
\end{equation}
Changing $t$ changes the lift by $T\cap V$. Changing
$b$ for a fixed $t$ changes the correction by
$V\cap B_{F_1}\le Z_{F_1}$. Both are killed by
$\eta$. Since $V$ normalizes $B_{F_1}$, we have
$v b v'b'=vv'({}^{(v')^{-1}}\!b)b'$, so
\eqref{eq:characteronJ} is a homomorphism.
It is invariant under $\bar L'$. In fact $L'$ fixes
the support and values of $\eta$, normalizes $T$ and
normalizes $B_{F_1}$ by equivariance, since it fixes
the inner support and each point in $F_1$.

Each nonempty fiber of this homomorphism is a stable
coset in $\lambda R\cap\bar B_{\bar F'}$. Use
\eqref{eq:toplist} to choose $a$ in the fiber fixing
all names $\beta$ of nonzero coefficients of $l$ in
\eqref{eq:onemiddle}. These names are fixed at the
top. Apply \eqref{eq:endpointlift} for the \emph{old}
prefix $R$ on $F_1\subseteq F'$ to get one
$r\in R\cap E_{F_1}$ above $a$. Then $r\in R_1$ since
$a\in\lambda T$. By \eqref{eq:killcyclic}, $d_\beta(r)=0$
at every used name. Write $t=v b$ for this $a$ and
put $u=t r^{-1}\in U$. By \eqref{eq:cyclicrule},
\[
           0=d_\beta(t)=\chi_{r\beta}(u)+d_\beta(r)=\chi_\beta(u).
\]
Also $v^{-1}u=b r^{-1}\in E_{F_1}\cap V=Z_{F_1}$.
Consequently
\[
              e_\eta(a)=\eta(v)=\eta(u)
                         =\sum_\beta l_\beta\chi_\beta(u)=0 .
\]
We were allowed to change $a$ separately for each
$\eta$ because its value throughout the fiber was fixed.
Thus $e_\eta$ vanishes identically.

Return to the initially prescribed $a,t,v,b$. Every
$\eta\in M_T\cap\calV^\vee[F]$ kills $v$.
Character separation in the quotient of the product
on $I(F)$ by the projection of $T\cap V$ now gives
\emph{one} $u_0\in T\cap V$ agreeing with $v$ on all
those coordinates. Hence $u_0^{-1}t\in T\cap E_F$
lifts the original $a$. This proves the first inclusion
in \eqref{eq:endpointlift} at $T$. Take derived
subgroups and use commutativity of $E_F/B_F$ for
the second.

\subsection{One correction for all the colors}\label{sec:onecorrection}

We still need the chain of endpoint tests in the
quotient. For $a=\lambda r\in\lambda R_1$ and $l\in\calN$
put
\begin{equation}\label{eq:cyclicdefect}
 \begin{aligned}
      h_l(a)&=\sum_\beta l_\beta d_\beta(r),\\
      h_l(ab)&=h_{b l}(a)+h_l(b),&
      h_{g l}({}^g a)&=h_l(a)\qquad(g\in G).
 \end{aligned}
\end{equation}
Changing $r$ to $ru$ for $u\in U$ leaves the sum
unchanged by \eqref{eq:cyclicrule} and the definition
of $\calN$. Each coefficient modulo $o_\beta$ suffices.
The identities follow from \eqref{eq:cyclicrule}.

Vanishing for all $l\in\calN$ means exactly that some
$u\in U$ has $d_\beta(r)=\chi_\beta(u)$ for every
$\beta\in\calB_*$. Indeed the differences give a
character of $D$. If it kills $\calN$ it descends to
$D/\calN\le U^\vee$. Extend to $U^\vee$ and use the
double dual. Then $ru^{-1}$ has all differences zero.
Conversely one can take a lift in $T$ if one exists.
Thus \lemref{lem:recovercolors} gives
\begin{equation}\label{eq:cycliczeros}
       \lambda T=\{a\in\lambda R_1:h_l(a)=0\text{ for all }l\in\calN\}.
\end{equation}
Individual $h_l$ need not be homomorphisms.

Take the filtration $0=\calN^0\le\cdots\le\calN^s=\calN$
from \secref{sec:twoprojections}. The action on it
factors through $\widehat G_{\lambda R_1}$ because
$U$ fixes all $\beta$. Let $H_j$ be the right side of
\eqref{eq:cycliczeros} restricted to $l\in\calN^j$.
By \eqref{eq:cyclicdefect} these are $G$-invariant
subgroups with $H_0=\lambda R_1$ and $H_s=\lambda T$.

For $j>0$ take generating classes $z=l+\calN^{j-1}$
from \eqref{eq:boundedfiltration} and their translates.
Take a finite cyclic subgroup $C\le\QQ/\ZZ$ containing
all differences. Use $t\in C$ as color on the positions
\begin{equation}\label{eq:defectaction}
      (a,g)(z,t)=(ag z,\ t+h_{g l}(a))
                      \qquad ((a,g)\in H_{j-1}\rtimes G).
\end{equation}
The definition of $H_{j-1}$ makes this independent
of the representative. Equation \eqref{eq:cyclicdefect}
makes it an action. By additivity in $l$ the color
stabilizer is $H_j$. In $\widehat G_{R_1}$ the class
$z$ is admissible by \eqref{eq:boundedfiltration}
and \propref{prop:zerorank} applied to the short
control list. Descend to the quotient and restrict
to $\widehat G_{H_{j-1}}$ by \thmref{thm:allowed}.
There $D(P,z)$ acts by translations on the fiber and
is perfect, so fixes the fiber pointwise. Another
application of \propref{prop:zerorank} gives admissibility
of the positions with values.

\lead{Placing a whole relation on a bounded support}
Suppose a sufficiently wide allowed lift $\bar L'$
in $\widehat G_{H_{j-1}}$ fixes $(z,t)$. Take its
allowed lift $L'$ in the semidirect product using the
full preimage of $H_{j-1}$ in $R_1$. Read $L'$ in
$\widehat G_{R_1}$ over $Q$, giving $F'$. Here use
the class $z$, the table and auxiliary positions,
without $t$. There exist a fixed set $F_0\subseteq F'$
over a support of bounded width $m_0$, an allowed lift
$L_0$ giving this set and a representative $l$ such that
\begin{equation}\label{eq:wholecyclic}
                  l+\calN^{j-1}=z,\qquad
                         \supp l\subseteq\calB_*^{L_0}.
\end{equation}
The width $m_0$ can be chosen from the witness bound
and a prescribed starting width.

Take a witness $l,P,F,w$ from \eqref{eq:boundedfiltration},
with $w$ the control list. Enlarge $P$ to the chosen
$m_0$ and extend $F$ inside a strongly compatible lift.
Use \eqref{eq:restrictlist} to keep the witness.
The groups $D(P,w)$ and $L'$ both fix $z$. By
\eqref{eq:supportgen} the projection of its stabilizer
contains $S_{P\cap Q}$. Inside that group move $P$
into $Q$ fixing the intersection on both sides.
Indeed complete the radicals of the intersection with
partners on both sides in $Q$, then extend to a copy
of the paired bases of $P$. The required width is at
most $|P|$. Extend the isometry of the two pairings
to the ambient space and adjust the determinant
outside the support. Lift this move in the stabilizer
of $z$ and transport the entire witness.

Now $P\subseteq Q$. Write $K_1$ for the kernel in
$\widehat G_{R_1}$. For each element of $L'$ choose
one in $D(P,w)$ above the same matrix. Their quotient
belongs to $(K_1)_z$, and the latter choice fixes $w$.
Thus $(K_1)_z w$ is $L'$-invariant and $Q$ supports
the joint orbit of $(z,w)$. By fixed extension in
\lemref{lem:admissibleclosure}(ii), move $w$ into $F'$
by $(K_1)_z$, again transporting its witness. Finally
use \eqref{eq:movefixed} to move $F$ into $F'$ by
an element of
\[
                 K_1\cap D(Q,w)\le K_1\cap D(P,w).
\]
This element fixes $z$. The resulting fixed set can
be given by an allowed lift $L_0$. This proves
\eqref{eq:wholecyclic} using only one short control
list. The possibly long list of nonzero coordinates
of $l$ need not be jointly admissible.

\lead{Checking the endpoints}
If $a_0\in J=H_{j-1}\cap\bar B_{\bar F'}$ connects
two fixed positions of \eqref{eq:defectaction}, the
coset $a_0J_{(z,t)}$ is stable under $\bar L'$ and
contained in $\lambda R\cap\bar B_{\bar F'}$.
Use \eqref{eq:toplist} to choose $a$ therein fixing
all $\beta$ of \eqref{eq:wholecyclic}. Apply
\eqref{eq:endpointlift} at $R$ on $F_0\subseteq F'$
to obtain a single $r\in R\cap E_{F_0}$ above $a$.
It belongs to $R_1$. By \eqref{eq:killcyclic} all
the differences used are zero. Hence $a l=l$ and
$h_l(a)=0$, so $a$ fixes $(z,t)$. The specified target
of $a_0$ equals its source, as required.

\lead{Order of the bounds}
Put $t=\max\{t_R,\text{starting width of the original test}\}$.
First bound admissibility of $\calB$ by
\secref{sec:largefiber}. Take $b\ge t$ sufficient
for the four-position compression. With monotone
majorants we can use $b+\delta_R(b)$ as the starting
width in \eqref{eq:toplist}. Use the filtration of
$M_R$ and \eqref{eq:fixedcharacter} for \eqref{eq:cyclicrelation}.
Then use \thmref{thm:movingkernel} for the new kernel
and \thmref{thm:preimage} for $c(m)$. We may take
$t_T=t$ and
\[
 \delta_T(m)=\max\big\{
      c(m)+\max\{\delta_R(m+c(m)),d(m+c(m))\},
      b+\delta_R(b)\big\}.
\]
Choose $m_0\ge t$ for the new witnesses. Require
$\max\{m_0+\delta_R(m_0),b+\delta_R(b)\}$ and the
short-list extension widths for \eqref{eq:defectaction}.
The projected chain gains $1+s$ tests. The next induction
step uses the next \emph{original} test from $T$.
This completes the proof of \thmref{thm:projection}.

When the initial support may be arbitrarily narrow,
put $u=\max\{t_R,m\}$. Insert the pair of width $u$,
apply \eqref{eq:endpointlift} from there and use the
decreasing property of $E_F,B_F$. An increment
$u-m+\delta_R(u)$ suffices.

\subsection{Quotient by a kernel already in the answer}
\label{sec:lossless}

Here $\lambda$ can have a nonabelian kernel $J$.
Assume $J$ is contained in the final subgroup and
$\lambda B_F=\bar B_{\bar F}$ for each pair. The
entire chain descends one test at a time. Every prefix
and its successor contain $J$, so each color is constant
on $J$-orbits and the quotient color stabilizer is
the image of the successor. Admissibility passes to
the orbit positions. Given two fixed orbit positions,
take an allowed lift of the quotient lift and choose
fixed origins in the two orbits. A quotient identity
element connecting them lifts to an identity element
in the prefix, since the prefix contains $J$. The coset
of all such elements carrying the source orbit to the
target orbit is stable. Use \eqref{eq:cosetfixed} with
$E=B$ to fix the source origin. The orbits agree,
which proves the endpoint condition in the quotient.

\section{From arrow values to block bijections}\label{sec:arrowblocks}

Next we build the groups to which the projection
theorem will be applied. The apparent choice of a
permutation in each new block can involve a perfect
group. Once we preserve what the lower levels have
already chosen, the remaining freedom in each block
is elementary abelian.

\subsection{Ordering the coordinates}\label{sec:lowernames}

Return to $U\triangleleft G$, $U\le K$, as in
\secref{sec:units}. Let $\calI$ be a finite invariant
set of distinct support groups $J_i$ with uniformly
bounded witnesses. Use one name per group, without
attached bases. Write $T(i)=T(J_i)$ and use
$U_i,W_i,T_i,R(i)$ from \eqref{eq:unitdata}. Require
the table to include all support groups containing
any of its members. Write
\[
                              j<i\quad\text{if }J_j>J_i .
\]
We call $j<i$ a predecessor. All predecessors have
the same available witness as $i$. For $D=D_G(P,z)$
on a short admissible list with a bounded nondegenerate
support for its joint orbit, \eqref{eq:supportname}
and \thmref{thm:countsupports} give
\begin{equation}\label{eq:lowernames}
       I_D=\{i:D\le J_i\}=\calI^D,\qquad
                     |I_D|\le G_q(2|P|+r(z)).
\end{equation}
An external strongly compatible lift $L$ fixes $i$
exactly when $L\le J_i$. For degenerate support take
a minimal lift inside $L$ over a nondegenerate enlargement
$Q$. If $L$ fixes $i$ this smaller lift lies in $J_i$
by \secref{sec:actualsupports}. Then
$L\cap J_i\triangleleft L$ projects onto a group
containing $S_Q$. Apply normal generation in
\lemref{lem:release} and minimality. Thus fixed names
are closed under predecessors.

The number of predecessors is bounded, $W_i\le W_j$
for $j<i$, and $U_i$ permutes the predecessors by
conjugation. Hence $T_i\triangleleft U_i$,
$W_i\le T_i$ and $R(i)=T_i/W_i$. The group $T_i$
and the support $T(i)$ have different roles.

The static names form a downward closed set. Indeed
$J_i$ normally generates each $J_j$ for $j<i$ by
the witness argument after \eqref{eq:supportgroup}.
If $U$ normalizes $J_i$, normality of $U$ makes it
normalize all these conjugates and hence $J_j$.
Place the static names first in levels ordered by
the height of the partial order. We may first separate
off any invariant downward closed set of static names,
ordering each part by height. For the other names
order by the lexicographic pair
\[
                       (r(i),d_+(T(i))+d_-(T(i))).
\]
Rank zero implies staticity. By \thmref{thm:countsupports}
all predecessors are at strictly lower levels. There
are boundedly many levels, and every initial segment
of levels keeps the same data.

We allow an abelian output $\calV_0=\prod_\delta C_\delta$
with an equivariant homomorphism $v:U\to\calV_0$.
The external $G$ transports the groups by isomorphisms,
the names are uniformly admissible and satisfy
\eqref{eq:fibertrivial} for their values. The external
$U$ acts trivially on the names and values. The product
may be empty.

\subsection{The freedom left by a predecessor}\label{sec:blockfreedom}

Let $\calM$ be the top level and $\calI^-$ the earlier
levels. When the top level is nonstatic, group its points
into blocks as follows:
\begin{equation}\label{eq:arrowblocks}
 \begin{aligned}
       X&=[i],& U_X&=U\cap G_X,& b&=U_X i=Ui\cap X,\\
       J_{c(b)}&=D_{G_{T(i)}\cap G_X}, &&
          V_b&=\im(W_{c(b)}\to\Sym b).
 \end{aligned}
\end{equation}
Here $[i]$ is the rank class of \secref{sec:rankclasses}.
The equality $U_X i=Ui\cap X$ follows since rank classes
are permuted by $U$. The support $T(i)$ is constant
on $Ui$. Hence the definition depends only on $b$
and is equivariant. The group $J_i$ lies in
$G_{T(i)}\cap G_X$ and projects onto $S_{T(i)}$.
The maximality after \eqref{eq:supportgroup} shows
that $J_{c(b)}$ is a support group containing $J_i$.
For a nondegenerate enlargement $P$ of $T(i)$ we have
$D_G(P,X)\le J_{c(b)}$. By \propref{prop:zerorank}
and \lemref{lem:rankclass},
\[
                           r(c(b))\le r(X)<r(i).
\]
In particular $c(b)<i$ and its arrow is already
present on the lower levels. Also $W_{c(b)}\le U_X$,
and \eqref{eq:classinclusions} puts it in $B_X^0$.
By \thmref{thm:classaction},
\begin{equation}\label{eq:blockfreedom}
     V_b\text{ is elementary abelian of characteristic }p,
             \qquad\log|V_b|=O(n).
\end{equation}
Its action on $b$ is semiregular since $b$ lies in
one $K_X$-orbit. This conclusion only concerns the
remaining choices given $c(b)$.

\subsection{Groups of choices}\label{sec:choicegroups}

A point arrow at $i$ consists of its target $u_i i$
and the coset $u_iW_i$, for $u_i\in U$. To compose,
apply the right arrow first, then multiply on the left
by the representative at its target. Let $A(\varnothing)=\calV_0$.
Inductively, starting with an element of $A^-=A(\calI^-)$,
make two sets of choices.
\begin{enumerate}
\item At a nonstatic top level, independently for
each block $b$ choose the actual bijection
\begin{equation}\label{eq:blockchoice}
        b\longrightarrow u_{c(b)} b,\qquad
                 (u_{c(b)}w_b)|_b,\qquad w_b\in W_{c(b)} .
\end{equation}
At a static top level every target is its source and
there is no block choice. This gives $A_g$.
\item For each top name $i$ choose any point arrow
with the specified target. This gives $A=A(\calI)$.
\end{enumerate}
The output is composed by its original group operation.
We have equivariant group surjections
\begin{equation}\label{eq:choicegroups}
     A\xrightarrow{\ \ker=\prod_{i\in\calM} U_i/W_i\ }
           A_g\xrightarrow{\ \ker=\prod_b V_b\ } A^- .
\end{equation}

Indeed, on all blocks over the same $c$ the representative
$u_c$ maps them bijectively onto the blocks over $u_c c$.
Each $W_c$ preserves every block over it, so the target
block and the available choices are independent of the
representative. On a subsequent step the correction
at the target belongs to $u_cW_c u_c^{-1}$. This gives
closure under composition and inversion. The point
arrows use $W_{u_i i}=u_i W_i u_i^{-1}$. Each choice
lifts and over the identity all kernel entries are
independent. The external action transports names and
conjugates representatives. Taking the same element
$u$ everywhere with output $v(u)$ gives a diagonal
homomorphism $\Delta:U\to A$ and its projections.
It need not be injective.

All these groups satisfy \thmref{thm:allowed}. Pull
back the lower normal series, use the abelian block
kernel and use the point kernel with
$D_G(P,i)\le J_i$ and $[J_i,U_i]\le W_i$.
Within the point kernel at each stage, products of
coordinate normal subgroups invariant under external
transport and arrow conjugations are normal in that
stage's ambient group.

Call a choice in $A$ \emph{compatible} if
\begin{equation}\label{eq:arrowcompatibility}
                      u_iW_j=u_jW_j\qquad(j<i).
\end{equation}
This is well defined by $W_i\le W_j$. It transports
all predecessors of $i$ by the same $u_i$, so is
closed under composition and inversion. All $\Delta u$
are compatible. A single value of $R(i)$ at a top
$i$, identity everywhere else including the output,
is also compatible. In this definition we retain the
requirement \eqref{eq:blockchoice}.

\subsection{Values forced to be identities}\label{sec:whichidentities}

In $A$ and $A^-$ require identity arrows at all fixed
target names and zero values at all fixed output names.
In $A_g$ require the lower identities and the \emph{whole}
bijection on each fixed block to be the identity. Read
the fixed sets under the respective semidirect products.
These conditions are equivariant by conjugation and
become stronger as the fixed set grows.

To see that point identities give block identities,
first take an external strongly compatible lift $L$
over a nondegenerate support. If $b=U_X i$ is fixed,
so are $X,c=c(b)$ and $L\le J_c$. The lift normalizes
$U_X,W_c$ and the support supports $Ki$, since
$Li\subseteq Ui\subseteq Ki$. Choose $y\in b^L$ by
\lemref{lem:suborbit}. An element with point identities
has identity lower arrow at $c$, so on $b$ it belongs
to $V_b$ by \eqref{eq:blockchoice}. It fixes $y$.
Semiregularity makes it trivial on $b$. Conjugate
the whole argument for an allowed lift. Only the
forward implication has been shown so far.

For a target $i$, the internal group moves it inside
$Ui$, so the full kernel orbit is $Ki$. The original
admissibility witness works by \thmref{thm:allowed}.
Source names have trivial internal action. The maps
from a target to its block and from a block to $c(b)$
are equivariant, the latter by \eqref{eq:blockchoice}.
This gives admissibility of block names. Output names
and values are admissible by \secref{sec:largefiber},
with internal action by translation on values.

Where point arrows are retained, use positions
\begin{equation}\label{eq:sourcedarrow}
                 (j,i,aW_j),\qquad a\in U,\quad aj=i .
\end{equation}
The internal action postcomposes, sending these positions
to $(j,u_i i,u_i aW_j)$. This is well defined since
$W_i=aW_j a^{-1}$. The external action moves both ends
and conjugates the representative. The two ends form
an admissible pair. An external strongly compatible
lift $L$ fixing both ends lies in $J_i\cap J_j$. For
$\ell\in L$,
\[
                \ell a\ell^{-1}a^{-1}\in U\cap J_i=W_i .
\]
Thus the lift fixes the entire fiber. The same holds
after conjugation. By \secref{sec:largefiber} the
positions \eqref{eq:sourcedarrow} are admissible.
In $A_g$ use them only on the lower levels. The same
argument for conjugation on a top coordinate $U_i/W_i$
fixes its elements over a fixed $i$. It passes to
allowed lifts in any quotient retaining this coordinate
or a quotient thereof, by \thmref{thm:allowed}. Hence
the pointwise condition of \secref{sec:projectionneeds}
holds at every supporting nondegenerate pair.

\subsection{Projecting a compatible subgroup}\label{sec:projectcompatible}

Let $R\le A$ be an invariant subgroup of compatible
choices containing $\Delta U$ and given by a bounded
chain of endpoint tests. At the top define
\begin{equation}\label{eq:puretop}
               Q_j=\prod_{i\in\calM}R(i)^{(j)}\qquad(j\ge0),
\end{equation}
with all other coordinates and the output trivial.
Each $Q_j$ is normal in $A$ and invariant under $G$
by the conjugation rule and the definition of $T_i$.
Write $R\angles F$ for intersection with the identity
subgroup at $F$ in the appropriate ambient group.

\begin{lemma}\label{lem:projectcompatible}
Suppose $Q_w\le R$ for a bounded $w$. The images
$R_g,R^-$ in $A_g,A^-$ have bounded chains of endpoint
tests. For nested pairs from external strongly compatible
lifts, with bounded inner support width and sufficient
enlargement,
\begin{equation}\label{eq:projectcompatible}
 \begin{aligned}
        R_g\angles{F'}&\le\im(R\angles F\to R_g),\\
           (R^-\angles{F'})'&\le\im(R_g\angles F\to R^-).
 \end{aligned}
\end{equation}
Without blocks the second inclusion holds without
taking the derived subgroup. The image $R^-$ is
compatible and contains the corresponding diagonal.
The bounds use only the fixed table parameters, the
input chain bounds, $w$ and the initial width bound.
\end{lemma}

\begin{proof}
First keep all targets and pass to $A/Q_w$. For each
$A/Q_j$ only the top point arrows are reduced modulo
$R(i)^{(j)}$. Keep lower arrows, block actions and
output. At fixed points require the remaining arrows
to be identities, and retain the output condition.
Each quotient identity subgroup is exactly the image
of the previous one. Lift and correct the loops at
the fixed top points independently, leaving the entire
block bijection unchanged. The possibly nonabelian
kernel $Q_w$ is in the answer, so \secref{sec:lossless}
applies to the first projection.

\lead{Removing the point coordinates}
For $j=w,\ldots,1$ the projection $A/Q_j\to A/Q_{j-1}$
has abelian kernel
\[
                \prod_{i\in\calM} R(i)^{(j-1)}/R(i)^{(j)} .
\]
Use its own coordinates. They satisfy the pointwise
condition just proved, and the initial annihilator
is zero. The kernel preserves all names, hence normalizes
the identity subgroup. Within the kernel the identity
condition is precisely vanishing on the fixed coordinates.
Thus $E_F=B_F$ and \eqref{eq:everysection} is automatic.
Apply \thmref{thm:projection} at each step. Its first
inclusion in \eqref{eq:endpointlift} gives full lifting
of identity values. Write $\bar A=A/Q_0$ and let
$\bar R$ be the image.

For this composition, restrict the actual positions
of the successive tests to the external $G$ by
\thmref{thm:allowed}. The original pairs include the
names deciding the point, block and output identities.
Add the auxiliary positions by keeping the top lift
and moving an enlargement of the lower fixed set into
the upper one fixing the old lower entries. Insert
the intermediate pairs by \lemref{lem:fixedsets}.
Use successive widths $m_{j+1}=m_j+\delta(m_j)$ for
a monotone majorant of the finitely many increments,
including the narrow starting case after the proof
of \thmref{thm:projection}. There is no need for a
chain between two prescribed lifts.

\lead{Recovering compatibility from the remaining data}
Let $C\le A_g$ be the image of the compatible choices
of $A$. We first test $C$ inside $A_g$.

For lower names $j<i$ use pairs of arrows
\eqref{eq:sourcedarrow}. Record the source list and
whether $a_iW_j=a_jW_j$ for their representatives.
When they agree, $a_i$ can represent both. Postcomposition
by compatible choices at the targets preserves agreement.
Use the inverse for the converse. Testing identity
arrows imposes exactly \eqref{eq:arrowcompatibility}
on the lower levels.

For each top $i$ use its source name, a target $i'\in Ui$
and an ordered list of arrows for \emph{all} predecessors
$j<i$. Include every ordering. Record the source list
and whether a single
$u\in U$ takes $i$ to $i'$ and realizes all these arrows.
The internal action moves $i'$ and postcomposes the
lower arrows. If such a $u$ exists, the predecessors
of $i'$ are precisely those transported by $u$ from
$i$. Compatible choices preserve realizability in
both directions. Conversely, preservation of colors
on the identity data lets us choose a compatible arrow
for every top point without changing the given block
bijections. These two tables therefore test exactly $C$.

By \eqref{eq:lowernames}, \eqref{eq:sourcedarrow} and
bounded tuple closure the positions are admissible.
A fixed tuple has fixed lower targets, and a fixed top
target belongs to a fixed block, or is static. The
identity conditions fix the tuple pointwise. This
gives an endpoint test. In $A$ itself the first table
on all levels tests compatibility in a single step.

The kernel on compatible choices is $Q_0$. Indeed two
realizations $a,a'$ at top $i$ differ by
\[
                  a^{-1}a'\in U_i\cap\bigcap_{j<i} W_j=T_i ,
\]
and conversely this difference leaves the data unchanged.
Thus the compatible image in $\bar A$ maps isomorphically
to $C$. Write $\sigma:C\into\bar A$ for the inverse
homomorphism, equivariant under $G$.

An allowed lift in $\widehat G_C$ fixing $i$ preserves
its predecessor set by the common representative
property. The set has bounded size, so
\lemref{lem:supportindex} fixes it pointwise. A block
identity value in $C$ gives $i$ its own target and
identity arrows at the predecessors. The corresponding
representative lies in $T_i$ and is read as identity
in $\bar A$. The lower and output conditions remain.
Thus $\sigma$ maps block identity values into the
point identity subgroup. Pull the chain for $\bar R$
back along $\sigma$, first restricting each prefix
to its intersection with $\sigma C$, then transporting
by the isomorphism. By \thmref{thm:allowed} this
preserves admissibility and \eqref{eq:endpointtest}.
The endpoint is exactly $R_g$. Full lifting through
the previous projections and composition with
$\bar A\to A_g$ give the first line of
\eqref{eq:projectcompatible}.

\lead{Removing the block bijections}
The kernel of $A_g\to A^-$ is $V=\prod_b V_b$.
At each fixed block $c(b)$ is fixed. If its lower
arrow is identity we may choose the identity bijection
on $b$ independently, even for blocks sharing the same
$c(b)$. Thus \eqref{eq:oneway} holds with equality
at unchanged width. The kernel fixes the block names
and normalizes the block identity subgroup.

Embed each $V_b$ into the product of the scalar images
of all its additive characters by evaluation. The names
$(b,\chi)$ are admissible by \eqref{eq:blockfreedom}
and the small fiber bound of \lemref{lem:admissibleclosure}.
Transport fixes scalars pointwise. The initial annihilator
is generated by the relations expressing
\[
                       x_\chi+x_{\chi'}=x_{\chi+\chi'} .
\]
Indeed their common solutions are precisely the
double dual. Apply annihilation again. Each relation
uses at most three names as a control list with unchanged
coefficients, giving a one-step filtration.

Within the kernel, identity values vanish on fixed
blocks, so $V\cap B_F\le Z_F$. For every allowed lift
$L$ over a nondegenerate support we have
\begin{equation}\label{eq:blockannihilator}
 E_F/B_F\simeq Z_F/(V\cap B_F)\ \into\
           \prod_{b\text{ fixed by }L}
                       \bigcap_{\chi\in(V_b^\vee)^L}\ker\chi .
\end{equation}
For an external lift, $V_b$ is an invariant section
of the elementary abelian action in \thmref{thm:classaction}.
By \corref{cor:classmodules}, the fixed characters
separate its trivial part and vanish on the natural
and dual summands. Only the latter remain on the right
of \eqref{eq:blockannihilator}. Conjugating carries
this decomposition to the other allowed lifts. Hence
every invariant subquotient has no trivial composition
factor, proving \eqref{eq:everysection}. Apply
\thmref{thm:projection} to give the chain for $R^-$
and the second inclusion of \eqref{eq:projectcompatible}.
If there are no blocks this projection is the identity.
Compatibility and the diagonal pass to the lower levels.
\end{proof}

\section{Obtaining the independent coordinate choices}
\label{sec:obtainpure}

There is a possible circularity in \lemref{lem:projectcompatible}.
To forget a level we need enough independent choices
there. To prove those choices remain possible after
a test we will have to understand the projections to
earlier levels. We resolve this by inducting on the
number of levels, with a second induction on the
original tests at the current level.

\subsection{A single group throughout the restrictions}
\label{sec:onegroup}

Let $R$ be an invariant compatible subgroup, $R_s$ its
image on the first $s$ levels for $0\le s\le h$, with
$R_h=R$. Retain the abelian output at every stage.
Assume for now that
\begin{equation}\label{eq:allpure}
                 \prod_{i\in\calM_s} R(i)^{(w_s)}
                       \le R_s\qquad(1\le s\le h)
\end{equation}
as pure coordinates on level $\calM_s$. This is a
condition inside each $R_s$. A lift to $R$ may have
other nontrivial entries at higher levels.

We need only $D=D_G(P,z)$ for a bounded nondegenerate
support of the orbit of a short admissible list. Set
\[
 X_s=\{r\in R_s:\text{the point arrow at every }i\in I_D
                         \text{ in the first $s$ levels is identity}\}.
\]
Here $I_D$ is from \eqref{eq:lowernames}. We impose
no output condition, so $X_0=R_0$. Write $X=X_h$.

Let $p_s:R_s\to R_{s-1}$ be projection and put
\[
 v_s=1+w_s,\qquad
 P_s^*=\prod_{i\in\calM_s\setminus I_D}R(i)^{(w_s)},
 \qquad E_s=\ker(p_s|_{X_s}).
\]
We claim
\begin{equation}\label{eq:twopure}
 \begin{aligned}
          X_{s-1}^{(v_s)}&\le p_s X_s\le X_{s-1},\\
              E_s^{(v_s)}&\le P_s^*\le E_s .
 \end{aligned}
\end{equation}
Take the full preimage $Y$ of $X_{s-1}$ in $R_s$.
If a nonstatic $i\in\calM_s$ is fixed by $D$, then
so are its block $b$ and predecessor $c(b)$. Thus $Y$
acts on $b$ through the abelian $V_b$. Static targets
are already fixed. Consequently $Y'$ fixes all these
$i$. The loop arrow there lies in $R(i)$ since all
predecessors have identity values and
\eqref{eq:arrowcompatibility} applies. On a fixed target
that value is a homomorphism. The corresponding values
of $Y^{(v_s)}$ therefore lie in $R(i)^{(w_s)}$. Cancel
all of them by a single product in \eqref{eq:allpure},
without affecting the lower levels or output. This
gives the first line. For $E_s$ all earlier levels are
identity. The same argument on the entire level puts
$E_s'$ in the product of the $R(i)$ with identities
on $I_D$. Take another $w_s$ derived steps and use
\eqref{eq:allpure} in the reverse direction for the
second line.

Let $B_s$ be the image of the \emph{same} $X$ at
level $s$. Put $k_h=0$, $k_{s-1}=k_s+v_s$. By
\eqref{eq:twopure}, $X_s^{(k_s)}\le B_s\le X_s$.
Hence $F_s=\ker(B_s\to B_{s-1})=B_s\cap E_s$ satisfies
\begin{equation}\label{eq:onegroup}
 F_s^{(v_s+k_s)}\le(P_s^*)^{(k_s)}\le F_s .
\end{equation}
The right inclusion uses $(P_s^*)^{(k_s)}\le
X_s^{(k_s)}\cap E_s$. The successive kernels of
$X\to B_s$, in increasing order and followed by $X$,
give a normal series with sections $F_h,\ldots,F_1,B_0$,
all invariant under $D$. Its last section is abelian.

\subsection{What a fixed position can see}\label{sec:fixedsees}

For $a\ge0$ define
\begin{equation}\label{eq:puredepth}
 \lambda(a)=1+\sum_{s=1}^h(v_s+k_s+a+1),\qquad
 a_0=0,\qquad a_{j+1}=a_j+\lambda(a_j)+1 .
\end{equation}
Here $\lambda$ is a numerical function.

\begin{lemma}\label{lem:fixedsees}
Let $\Omega$ be a uniformly admissible $\widehat G_R$-set
and let $r_\Omega$ bound the sum of the two ranks of
its positions in this action. Under \eqref{eq:allpure},
\begin{equation}\label{eq:fixedsees}
            X^{(a_{r_\Omega}+\lambda(a_{r_\Omega}))}
                                      \le R_{(\Omega^D)} .
\end{equation}
The external group $D$ acts by its given embedding.
No chain of endpoint tests on $\Omega$ is required.
\end{lemma}
\begin{proof}
First, a homomorphism $\psi:X^{(a)}\to C$ satisfying
$\psi({}^d x)=\psi(x)$ for $d\in D$ has image of
derived length at most $\lambda(a)$. Intersect the
series above with $X^{(a)}$. At a section $F_s$ write
$P_*=(P_s^*)^{(k_s)}$ and $u=v_s+k_s$. The intersection
section is a subgroup $T$ in $F_s$ containing $F_s^{(a)}$,
by taking derived groups of the upper term. Thus
\[
                           T^{(u+a)}\le P_*^{(a)}\le T .
\]
The map to the corresponding section of the image
series is an invariant surjection. Every pure factor
of $P_*^{(a)}$ can be moved by $D$ to another factor,
by the definition of $I_D$. They commute and have the
same image. Hence the pure factor has abelian image,
as does their product. This section costs at most
$u+a+1$ derived steps. Add one for the last section
and sum.

\lead{Following one position}
Choose an external strongly compatible lift $L$ over
$S_P$ fixing $z$ by fixed extension and conjugation.
It lies in $D$ by \eqref{eq:listnormal} and normally
generates $D$ since $D=D^\pi(D)$. Take $\omega\in\Omega^D$,
put $\widehat K=\ker(\widehat G_R\to S)$ and use
\[
           \widetilde G=(\widehat G_R)_P
                \xrightarrow{\ \widetilde\pi\ } S_P
                     \simeq\SL_{n-|P|}(k)
\]
on $\widehat K\omega$. Indeed $\widetilde G=\widehat K D$
as $D$ projects onto $S_P$. The lift $L$ remains minimal
and is weakly compatible with $\widehat K$ by
\thmref{thm:allowed}. Since $D$ fixes $\omega$ and
projects onto $S_P$, the support $P$ supports the
original kernel orbit $\widehat K\omega$. In the
original semidirect product \eqref{eq:rankpoint} gives
fixed fraction $q^{-(n-|P|)r(\omega)}$ for $L$ on
this orbit. Use this fraction as a density witness
in dimension $n-|P|$ and apply the
partition argument of \thmref{thm:ranks} to this
projection on the complement. In a maximal
$\widetilde G$-invariant chain, the affine layers of
\thmref{thm:primitivelayer} have total multiplicity
$r(\omega)$. In particular there are at most $r_\Omega$
such layers.

Each parent on the path of $\omega$ is preserved by
$D$. After $j$ affine layers suppose that $X^{(a_j)}$
preserves the current parent $A$, as it does at the
root. Combine all consecutive equal-image layers down
to just before the next affine layer or a singleton.
The lift $L$ fixes every descendant block under $A$
throughout this stretch, by the fixed-parent conclusion
in \thmref{thm:ranks}. Since it normally generates $D$,
the whole of $D$ fixes the family $\calB$ of terminal
blocks of the stretch pointwise.

If there is a next affine layer, record the permutation
of $\calB$ and the linear parts on the children of
\emph{all} $B\in\calB$. Take affine coordinates at
a representative $B_0$ by \eqref{eq:primitivelayer}
and transport by $k_B\in\widehat K$ taking $B_0$ to
$B$, with $k_{B_0}=1$. Such elements exist by transitivity.
For $g\in\widetilde G_A$,
\[
 \begin{aligned}
  z(g,B)&=k_{gB}^{-1}gk_B\in\widetilde G_{B_0},\\
  z(gh,B)&=z(g,hB)z(h,B),\qquad
  \widetilde\pi z(g,B)=\widetilde\pi g .
 \end{aligned}
\]
Thus recording the permutation and the maps
$c(z(g,B))r(\widetilde\pi g)$ defines a homomorphism
$\psi$ on the entire parent stabilizer. For $\ell\in L$
each map $\ell\mapsto c(k_B^{-1}\ell k_B)$ is a
homomorphism into a bounded multiplicity group and
is trivial by \lemref{lem:supportindex}. The same
$r(\widetilde\pi\ell)$ remains everywhere. It commutes
with $\psi(X^{(a_j)})$, which has only permutations
and multiplicity actions since $X\le\widehat K$.
The transported origins need not all be fixed by $L$.

The kernel in $D$ of the conjugation action on
$\psi(X^{(a_j)})$ is normal and contains $L$, so is
$D$. This is the invariance required at the start of
the proof. After $\lambda(a_j)$ further derived steps
only translations remain. One more fixes all children
and in particular preserves the next parent of $\omega$.
The same reasoning applies to an empty stretch with
$\calB=\{A\}$. For a final stretch without an affine
layer just use the permutation on its terminal blocks
and $\lambda(a_j)$ steps. Monotonicity and $j\le r_\Omega$
give \eqref{eq:fixedsees} for all $\omega$ at once.
\end{proof}

\subsection{Induction through the original tests}
\label{sec:derivepure}

\begin{theorem}\label{thm:derivepure}
Suppose a $G$-invariant subgroup $R$ of compatible
choices contains $\Delta U$ and is the endpoint of
a bounded chain of endpoint tests from $A$. Then
\eqref{eq:allpure} holds with uniformly bounded depths
and all the initial level projections have bounded
chains of endpoint tests.
\end{theorem}
\begin{proof}
Induct on the number $h$ of levels. There is nothing
to prove at $h=0$. First impose compatibility by the
single test in \secref{sec:projectcompatible}, and
intersect all original prefixes with this group.
Restriction is valid by \thmref{thm:allowed}. All
prefixes now contain $\Delta U$ and the final answer
is unchanged. For the compatible group itself we can
take $w_h=0$ by \eqref{eq:arrowcompatibility}.

Suppose the current prefix, temporarily called $R$,
has a top depth $w_h$. Project to $h-1$ levels by
\lemref{lem:projectcompatible}. The induction hypothesis
on fewer levels supplies all the lower $w_s$ and the
projected chains for this particular prefix. Thus
\lemref{lem:fixedsees} is available. If this is the end
we are done.

For the next color test on $\Omega$, fix $\omega$.
Restrict to external $G$ using \thmref{thm:allowed}.
Take a bounded nondegenerate support $P$ for its
external orbit under $K$ and set $D=D_G(P,\omega)$.
By \eqref{eq:lowernames},
\[
                  |I_D|\le G_q(2|P|+r_G(\omega)).
\]
Here we use the external rank. The bound $b_*$ in
\eqref{eq:fixedsees} uses the semidirect product rank.
It gives $X^{(b_*)}\le R_\omega$.

Fix a top name $i$. If $i\notin I_D$ then the pure
factor $R(i)^{(w_h)}$ belongs to $X$, so its $b_*$-th
derived subgroup fixes $\omega$. If $i\in I_D$,
no other $j\in I_D$ has $J_j\le J_i$, since $i$ is
at the top and all names are distinct. Use the depth
$e$ of \thmref{thm:units} for the other names. For
$u\in R(i)^{(w_h+e)}$ obtain $k_u\in U_i$ realizing
$u$ at $i$ and identities at the remaining names of
$I_D$. Then
\begin{equation}\label{eq:diagonalpair}
                  \Delta k_u=\iota_i(u)a_u,\qquad a_u\in X ,
\end{equation}
where $\iota_i$ is the pure coordinate embedding in
the current prefix. The output of $\Delta k_u$ may
be nonzero.

The group $X$ centralizes this pure factor since its
arrow at $i$ is identity and no other point is sent
to $i$. Form the subgroup of the external direct product
generated by the pairs on the right of
\eqref{eq:diagonalpair}. Its product image is in
$\Delta U$. After $b_*$ derived steps the first projection
is $\iota_i(R(i)^{(w_h+e+b_*)})$ and the second fixes
$\omega$. Thus for any first component $v$ we can take
a second component $a$ giving
\[
                   c(v\omega)=c(va\omega)=c(\omega)
\]
since the next prefix contains $\Delta U$.
The auxiliary $a$ may depend on $\omega$. The depth
$e$ has a uniform upper bound by \eqref{eq:lowernames}.
Therefore $w_h+e+b_*$ suffices for the new prefix at
every top coordinate. Iterate over the original tests
and project the endpoint once more. A possibly longer
projected chain is used only at strictly fewer levels.
\end{proof}

\section{Reading a static product through quotients}
\label{sec:staticproduct}

If the internal group preserves each coordinate name,
we can work directly with group values. The groups
need not be abelian. The key issue is that passing to
a quotient at one coordinate can discard information
needed at some other coordinate.

\subsection{Testing the original coordinates}\label{sec:staticoriginal}

Take $B=\prod_{i\in I}B_i$ with uniformly admissible
names, transported by $G$ through isomorphisms satisfying
\eqref{eq:fibertrivial}. In $\widehat G_R$ for $R\le B$
invariant, use trivial internal action on names, left
multiplication on positions with values and conjugation
on the coordinate groups and their normal sections.
Identity values are required on all fixed names. An
allowed lift fixes every fiber over its fixed names
pointwise for both actions. First use \eqref{eq:fibertrivial}
for an external lift, then conjugate. Thus positions
with values are admissible.

Let $Z\le B$ be obtained by a bounded chain of endpoint
tests starting at the whole of $B$. There is a bounded
$a$ such that
\begin{equation}\label{eq:staticoriginal}
 b\in Z\ \Longleftrightarrow\
        b|_{I^L}\in Z|_{I^L}\text{ for every external strongly
          compatible lift $L$ of width at most $a$}.
\end{equation}
In this section supports for lifts are nondegenerate.

To prove sufficiency suppose $b$ is in the current
prefix $R$. For each position $\omega$ of the next
test, restrict to the external group and choose an
external strongly compatible lift $L$ fixing both
$\omega,b\omega$, meeting the starting width. Bounded
tuple closure, fixed extension and kernel conjugation
give a uniform bound on the width. Use the maximum
over the steps for $a$. By hypothesis
\[
                   C=\{z\in Z:z|_{I^L}=b|_{I^L}\}
\]
is a nonempty coset. It is invariant since $L$ fixes
the read value groups pointwise. Now $C\omega$ is an
invariant orbit of the reading kernel in $Z$ and the
original kernel orbit is supported. By
\lemref{lem:suborbit} choose $z\in C$ with $z\omega$
fixed. The element $zb^{-1}\in R$ has identity values
on the read names. By \eqref{eq:endpointtest},
$b\omega=z\omega$ and therefore has the color of
$\omega$. This proves the induction.

The starting group matters. For $\SL_n(2)$ acting
on the nonzero vectors, give each vector a bit and
start instead at the subgroup of even total bit sum.
A constant color test satisfies the endpoint condition.
Every bounded support still misses some vectors, so
every string of odd sum would pass the projection tests.

\subsection{Quotienting one level}\label{sec:staticone}

For an invariant $M\subseteq I$ let each $i\in M$
have a bounded set $D_i\subseteq I\setminus M$,
homomorphisms $\rho_{ij}:B_i\to B_j$ for $j\in D_i$
and $N_i\triangleleft B_i$, all equivariantly transported.
Suppose $z_j=\rho_{ij}(z_i)$ for $z\in Z$ and
\begin{equation}\label{eq:staticone}
      T_i=N_i\cap\bigcap_{j\in D_i}\ker\rho_{ij},\qquad
                    \prod_{i\in M}T_i^{(u)}\le Z
\end{equation}
as pure coordinates for bounded $u$. Replace $B_i$
by $B_i/N_i$ on $M$. We claim that the image of $Z$
again has a bounded chain of endpoint tests.

First quotient by $T_i$ on $M$. Remove the product in
\eqref{eq:staticone} by \secref{sec:lossless}. Then
for $s=u,\ldots,1$ remove the product of
$T_i^{(s-1)}/T_i^{(s)}$ by \thmref{thm:projection}.
The identity subgroups lift coordinatewise, each abelian
kernel uses its own coordinates with initial annihilator
zero, and $E_F=B_F$. Call the resulting image $Z_T$.

In the desired product, test whether each tuple
$(b_iN_i,(b_j)_{j\in D_i})$ belongs to the joint image
of $B_i$. Take all orderings of this list with their
values, with internal action by left multiplication.
Color by membership in that image. These are admissible
bounded tuples. Identity values fix every fixed tuple.
Testing at the identity tuple gives necessity, and
the joint image is a subgroup, giving sufficiency.
The resulting group $C$ embeds equivariantly by a
homomorphism $\sigma$ in the product with $B_i/T_i$
on $M$. Recover $b_iT_i$ from the tuple, since the
kernel of the joint homomorphism is $T_i$. Other
coordinates stay unchanged and projection returns
the element of $C$. The desired image is $\sigma^{-1}Z_T$.
Every lift fixing $i$ fixes $D_i$ pointwise by
\lemref{lem:supportindex}, so $\sigma$ sends identity
values to identity values. Restrict the chain to
$\sigma C$ and pull back by the isomorphism.

\subsection{Information inherited from higher levels}
\label{sec:inherited}

Keep $B$ and the bounded chain of endpoint tests from
the whole of $B$ to $Z$ in \secref{sec:staticoriginal}.
Now give $I$ an invariant partial order and $m$
invariant levels $\ell(i)$, with $j<i$ always at a
strictly lower level. Each $i$ has at most $c$
predecessors. Use equivariant \emph{surjective group
homomorphisms} $\rho_{ij}:B_i\onto B_j$ for $j\le i$,
composing along chains with $\rho_{ii}=\id_{B_i}$.
Assume the relations $z_j=\rho_{ij}(z_i)$ on $Z$
and, for its projections $Z_t$ to the first $t$ levels,
\begin{equation}\label{eq:staticpure}
           R_i=\bigcap_{j<i}\ker\rho_{ij},\qquad
           \prod_{\ell(i)=t}R_i^{(w)}\le Z_t
\end{equation}
as pure coordinates. The numbers $m,c,w$ are bounded.

Given equivariant output kernels $P_i\triangleleft B_i$,
define in descending order
\begin{equation}\label{eq:inherited}
          N_j=P_j\cap\bigcap_{i>j}\rho_{ij}(N_i),
                     \qquad Q_j=B_j/N_j .
\end{equation}
Each $N_j$ is normal by surjectivity. Write $\widetilde Z$
for the image of $Z$ in $\prod_j Q_j$. We will show
that it has a bounded chain of endpoint tests.

Put $A_t=Z_t\cap\prod_{\ell(j)\le t}N_j$ and
$a_0=w+\max(0,c-1)$. Then
\begin{equation}\label{eq:staticlift}
                      A_{t-1}^{(a_0)}\le\operatorname{pr}_{<t} A_t .
\end{equation}
Indeed take the preimage $Y$ of $A_{t-1}$ in $Z_t$,
and let $Y_i$ be its projection at level $t$.
For $j<i$,
$\rho_{ij}(Y_i)\le N_j\le\rho_{ij}(N_i)$.
Thus in $Q_i$ the image of $Y_i$ lies in the intersection
of the images of the $\ker\rho_{ij}$. For two normal
subgroups the derived subgroup of the intersection
of their images lies in the image of their intersection.
Lift the two inputs to a commutator in the two respective
groups. Merge at most $\max(0,c-1)$ times and take
another $w$ derived steps. This gives
$Y_i^{(a_0)}\le N_iR_i^{(w)}$, also valid for an empty
intersection. Cancel all $R_i^{(w)}$ parts independently
by \eqref{eq:staticpure}. Projection of $Y^{(a_0)}$
covers $A_{t-1}^{(a_0)}$, proving \eqref{eq:staticlift}.

Apply \secref{sec:staticone} at levels $m,\ldots,1$.
At level $t$ use all predecessors as $D_i$. None has
yet been quotiented. With $T_i=N_i\cap R_i$,
\[
    \prod_{\ell(i)=t} T_i^{(w+(m-t)a_0)}
          \le A_t^{((m-t)a_0)}\le\operatorname{pr}_{\le t} A_m .
\]
The first inclusion follows from \eqref{eq:staticpure}
with $T_i^{(w)}$ in place of $R_i^{(w)}$, the second
by iterating \eqref{eq:staticlift}. Thus each element
of the left side has a lift in $Z$ giving identities
at all higher, already quotiented levels. This is exactly
\eqref{eq:staticone} in the current group. It proves
the assertion for $\widetilde Z$ without bounding the
number of names above any one name.

\subsection{Passing back to the requested outputs}
\label{sec:statictest}

\begin{theorem}\label{thm:statictest}
In \secref{sec:inherited}, suppose $I$ names distinct
support groups $J_i$ of uniformly bounded witnesses
ordered by reverse inclusion. Here the table may be
partial. Suppose $J_i$ fixes $B_i$ pointwise. Let $W$
be the image of $Z$ in $\prod_i B_i/P_i$. There exists
a bounded $d$ such that for every fixed $d'\ge d$ and
all sufficiently large $n$,
\begin{equation}\label{eq:statictest}
          v\in W\quad\Longleftrightarrow\quad
          v|_{I^L}\in W|_{I^L}\quad\text{for all external strongly
               compatible lifts $L$ of width $d'$}.
\end{equation}
\end{theorem}
\begin{proof}
By \eqref{eq:supportname} the pointwise assumption
implies \eqref{eq:fibertrivial}. The challenge is to
recover the $Q_j$ values of \eqref{eq:inherited} from
less information. We will compare two local realizations
through a third one.

\lead{Finding another representative}
For $j\in I^L$ and $i>j$, at a sufficiently large fixed
width we can find
\begin{equation}\label{eq:upperrepresentative}
      g\in J_j,\qquad i'=gi\in I^L,\qquad
                 \rho_{i'j}(N_{i'})=\rho_{ij}(N_i).
\end{equation}
Let $P$ be the support of $L$. Then $L\le J_j$ and
$T(j)\subseteq P,T(i)$. Enclose $T(i)$ in a bounded
nondegenerate support. Move that support into $P$
by an element of $S_{T(j)}$. Fix the nondegenerate
part of $T(j)$, pair the radicals on both sides with
partners in each space, complete the paired bases and
adjust the determinant in the complement. Lift the move
in $J_j$. The resulting name $i_0$ has
$J_{i_0}\le J_j$ projecting onto a group containing
$S_P$. Put $M=K\cap J_j$. Each $\ell\in L$ has a
counterpart in $J_{i_0}$ with the same projection,
so $\ell i_0\in Mi_0$. The support $P$ supports $Ki_0$
and $Mi_0$ is a stable suborbit. Choose a fixed point
in it by \lemref{lem:suborbit}. Both moves lie in $J_j$,
which acts trivially on $B_j$, proving
\eqref{eq:upperrepresentative}. Only names and kernels
were moved. The candidate $v$ need have no symmetry.

\lead{A third fixed set}
Choose $d$ to cover the preceding support bound, the
width of \eqref{eq:staticoriginal} for $\widetilde Z$,
and the width required to fix any two names together.
The last bound follows by admissibility of short tuples.
We can extend an external strongly compatible lift to
a wider support by taking a sublift, keeping all its
fixed names.

Suppose $v$ passes the tests in \eqref{eq:statictest}.
For each $L$ of width $d'$ choose $z^L\in Z$ realizing
the specified outputs on $I^L$. By descending induction
we claim
\[
           z_j^L N_j=z_j^{L'}N_j\qquad (j\in I^L\cap I^{L'}).
\]
We already have agreement modulo $P_j$. For each
$i>j$ use \eqref{eq:upperrepresentative} at $L,L'$
to find $i_1,i_2$. Choose a third lift $L''$ of the
same width fixing both and hence $j$. By induction,
compare $L,L''$ at $i_1$, then project to $B_j$.
This gives agreement of $z_j^L,z_j^{L''}$ modulo
$\rho_{ij}(N_i)$. Compare $L',L''$ at $i_2$ for the
other agreement. The third lift may depend on $i$.
Taking the intersection in \eqref{eq:inherited} proves
the claim, even between two choices for the same lift.

Every name occurs. The resulting well-defined $Q_j$
values on each $I^L$ are realized together by $z^L$.
Use \eqref{eq:staticoriginal} for $\widetilde Z$,
extending narrower supports to width $d'$ as needed.
One element of $\widetilde Z$ realizes all values and
projects to $v$. Necessity is immediate.
\end{proof}

Several outputs on one name can be treated by their
joint kernel. The candidate joint value belongs to
the single-coordinate image since the name occurs in
some test. The theorem also applies to a fixed nonempty
coset by removing one global representative. Its local
tests must be projections of the same coset.

\section{Visible values of one hidden group}\label{sec:visible}

We now return to the question that led to the hidden
coordinates. A group acts on points, some of which
we later discard. A visible value may be an entire
group element. We want to decide whether a proposed
table of values belongs to the joint image. We start
with a promise about short lists of tests, analogous
to \eqref{eq:shorttest}. The conclusion will test
only the visible values.

\subsection{The input from short lists}\label{sec:visibleshort}

Let $H\onto S=\SL_n(k)$ act by automorphisms on a
finite group $A$. Put $G=A\rtimes H$ and write
$\rho:G\to H$ for projection. Use the following data.
\begin{itemize}
\item A finite $G$-set $Y$ of uniformly admissible points
for $G\to S$.
\item A finite $H$-set $\calT$ of uniformly admissible
names for $H\to S$, with an invariant visible subset
$\calV$. For each $i\in\calT$ take a finite group $C_i$
and a homomorphism $f_i:A\to C_i$. The group $H$
transports the value groups by isomorphisms and
$f_{g i}({}^g a)={}^g f_i(a)$. The pointwise kernel on
$C_i$ in the name stabilizer projects onto a group
containing $S_P$ for some uniformly bounded nondegenerate
$P$.
\item Put $W=f_{\calV}(A)$. Fix $h\ge2$. For every
$\sigma\in\Sym Y$ and every candidate $c_i\in C_i$
at \emph{all} names require the implication
\begin{equation}\label{eq:visibleshort}
 \begin{gathered}
  \text{on every list of at most $h$ points and names in total,
     some $a\in A$ gives}\\
      ay=\sigma y\text{ at the listed points and }
             f_i(a)=c_i\text{ at the listed names}\\
      \Longrightarrow\qquad c|_{\calV}\in W .
 \end{gathered}
\end{equation}
\end{itemize}
Different lists can use different $a$. The conclusion
requires agreement only on the visible names. In
particular the element realizing the visible values
need not induce the proposed permutation of $Y$.

Write $J(i)=D_{H_{T(i)}\cap H_i}$ for the maximal support
group of the name as in \eqref{eq:groupsupportpoint},
using the minimal support $T(i)$ of the name. It fixes
$C_i$ pointwise. Indeed the kernel on values is normal
in $H_i$. Its intersection with $H_{T(i)}$ has projection
normal in $S_{T(i)}$ containing the group on a bounded
complement. By \lemref{lem:release} it projects onto
$S_{T(i)}$. This gives \eqref{eq:fibertrivial}.
Conversely that condition on one bounded supporting
pair suffices for the input on values.

\begin{theorem}[Visible values]\label{thm:visible}
With the data of \secref{sec:visibleshort} the following
bounds depend only on the given uniform bounds and
the field, with the additional parameter in (ii).
For each fixed working bound take $n$ sufficiently large.
\begin{enumerate}
\item There is a bounded $d$ such that at any fixed
$d'\ge d$,
\begin{equation}\label{eq:visiblemembership}
       v\in W\quad\Longleftrightarrow\quad
        v|_{\calV^L}\in W|_{\calV^L}\text{ for all strongly
        compatible lifts $L$ in $H$ of width $d'$}
\end{equation}
over nondegenerate supports. The test also works on
a fixed nonempty coset.
\item Assign equivariantly to each visible $i$ a support
group $J_i$ fixing $i$ and $C_i$ pointwise, with uniformly
bounded witnesses. For an invariant $\calM\subseteq\calV$
suppose that at each $i\in\calM$ we have $J_i=J(i)$,
minimal by inclusion among all assigned groups, with
at most $c_0$ visible names assigned to that group.
There exists a bounded $w$, allowed to depend on $c_0$,
such that
\begin{equation}\label{eq:visiblepure}
     P_i=\bigcap_{j\in\calV\setminus\{i\}} f_i(\ker f_j),
        \qquad \iota_i(P_i^{(w)})\le W\quad(i\in\calM),
\end{equation}
where $\iota_i$ denotes the pure coordinate and the
empty intersection is $f_i(A)$.
\item If the visible value groups are abelian, then
\begin{equation}\label{eq:visibleabelian}
 W^\perp=\ker\left(\bigoplus_{i\in\calV} C_i^\vee
                \to A^\vee,\quad \chi\mapsto\sum_i\chi_i f_i\right)
\end{equation}
has a filtration with bounded supports in $H$, for
ordinary support on visible names. Here $A^\vee$ is
the group of homomorphisms to $\QQ/\ZZ$. The auxiliary
groups may be nonabelian. No extra hypothesis from (ii)
is required.
\end{enumerate}
\end{theorem}

In proving the theorem we must keep track of which visible
values have a \emph{common} hidden representative. We first
encode this requirement on short lists of arrows. In
\secref{sec:visiblestatic} we eliminate the hidden entries to
prove (i) and (ii). For (iii) we retain the abelian output
throughout the elimination to obtain a filtration of $W^\perp$
with bounded supports (\secref{sec:visibledual}).

\subsection{Lifting the support groups}\label{sec:liftsupport}

For any surjection $\rho:G\to H$ over $S$, denote
the respective projections to $S$ by $\pi$. Define
\begin{equation}\label{eq:liftsupport}
                      J^*=D^\pi(\rho^{-1}J)
\end{equation}
for a support group $J$ in $H$. Pull back a witness
$D_H(P,z)$ of $J$. By \lemref{lem:leastnormal} the
corresponding $D_G(P,z)$ maps onto it. It is contained
in $J^*$ by maximality, so $J^*$ is a support group
and $\rho J^*=J$.

This gives an order isomorphism on the support groups
containing $J$ and those containing $J^*$, respectively.
Inclusion is preserved by maximality and reflected
by taking images. If $B\ge J^*$ is a support group,
then $\rho B$ has the original downstairs witness and
is its own least normal lift. The kernel of $\rho$
normalizes $J^*$ and every $B$-conjugate of $J^*$.
Since these generate $B$, it is normal in
$\rho^{-1}\rho B$. Hence $B=(\rho B)^*$.

For $G=A\rtimes H$ move names through $\rho$. On
values also let $A$ act by conjugation through $f_i$.
If $J\le H$ is a chosen support group fixing $i$
and $C_i$ pointwise, then
\begin{equation}\label{eq:starvalues}
 J^*\le(\ker f_i)\rtimes J,\qquad
             \bar f_{i,J}:A/(A\cap J^*)\to C_i .
\end{equation}
Indeed $(a,j)\mapsto f_i(a)$ is a group homomorphism
on $A\rtimes J$ whose kernel is normal and projects
onto the prescribed base. Thus $f_i$ induces the
displayed homomorphism. These maps are equivariant
for the indicated $G$-action. The $J^*$ and all their
support overgroups are static for $U=A$.

\subsection{Two tests encoding the short lists}\label{sec:visiblearrows}

Use $G=A\rtimes H$ as the \emph{external} group in
\secref{sec:arrowblocks} and $U=A$ for the arrows.
To avoid ambiguity, denote the group of choices there
by $A(\calI)$. For each name take $J(i)$ or its assigned
support and include the corresponding $J^*$. For each
point $y\in Y$ choose a support group $D_G(P,y)$.
Include all translates and all support overgroups,
with one entry for each distinct group. Retain the
chosen incidences with points and names and their
$G$-translates. Adding an overgroup does not attach
the points or names of the original group to it.
We may include
further support groups of uniformly bounded witnesses
under the same closure. The bounds follow from
\eqref{eq:supportname}, \thmref{thm:countsupports}
and \eqref{eq:lowernames}. Initially use no extra
abelian output.

First impose \eqref{eq:arrowcompatibility}. Next require
that every list of at most $h$ point arrows, including
arrows without actual points attached, has a common
representative in $A$. For this take all ordered lists
of \eqref{eq:sourcedarrow} of these lengths. Record
their sources and whether there is a common representative.
If a list is realized by $a$ and the postcomposing
arrows at the targets have a common representative $b$,
then $ba$ realizes the new list. The finite set of true
lists maps into itself, hence onto itself. Conversely
the identity lists force the required property.
The listed positions are admissible and identity values
fix a fixed list entrywise. Both tests are endpoint
tests and retain all of $\Delta A$. Denote their
final group by $R$.

Given $r\in R$, at a point $y$ attached to entry $s$
read $u_s y$, independent of the representative because
$A\cap J_s$ fixes $y$. For a name read the value of
\eqref{eq:starvalues}. A common representative for two
arrows gives agreement at every duplicated attachment
and distinct images of distinct points. Thus the
point readings give a permutation of $Y$. For each
list in \eqref{eq:visibleshort} choose one attachment
per item and use each table entry only once. The common
representative verifies the premise. Therefore the
visible readings lie in $W$. Every $a\in A$ is realized
by $\Delta a$, so the resulting visible image is
exactly $W$.

\subsection{Membership and a change at one coordinate}
\label{sec:visiblestatic}

Place the supports $J_i^*$ of visible names and all
their predecessors at the bottom. Remove the remaining
levels by \thmref{thm:derivepure}. The resulting group
$Z$ lies in a static product with
\[
                 B_s=A/(A\cap J_s).
\]
The group $J_s$ fixes $B_s$ pointwise since
$[J_s,A]\le A\cap J_s$. For a predecessor $t\le s$
we have $A\cap J_s\le A\cap J_t$. The maps
$a(A\cap J_s)\mapsto a(A\cap J_t)$ are surjective
homomorphisms, compose along chains and are transported
equivariantly by conjugation. Compatibility gives the
required relations. For every initial segment,
\eqref{eq:allpure} gives \eqref{eq:staticpure} with
the maximum depth. At each entry use the joint kernel
of all attached visible values from \eqref{eq:starvalues},
or the whole group in the absence of any such value.

\lead{Proof of \thmref{thm:visible}(i)}
The image $L=\rho L_*$ of an external strongly compatible
lift in $G$ is strongly compatible in $H$, by
\lemref{lem:leastnormal} and \lemref{lem:nonabelianrecords}.
If $L_*$ fixes $J_i^*$ then $L_*\le J_i^*$, so $L$
fixes all names attached there. A candidate $v$ passing
\eqref{eq:visiblemembership} therefore has one $a\in A$
realizing every attached visible value read by $L_*$.
Use $\Delta a$ in $Z$. Each entry occurs in a tested
fixed set, so the joint value there belongs to its
joint image. By \thmref{thm:statictest} one element of
$Z$ realizes all these joint values. Its readings
give $v\in W$ by \secref{sec:visiblearrows}. Necessity
and the coset version follow directly. At fixed width
the tested sets form one $H$-orbit by \lemref{lem:fixedsets}
and transitivity on supports of equal width. One can
also include the tests from all minimal lifts, since
necessity still holds.

\lead{Proof of \thmref{thm:visible}(ii)}
Assume $\calM\ne\varnothing$ and use only the assigned
attachment for each visible name. The distinct entries
$J_i^*$ for $i\in\calM$ are maximal in the order on
the retained static table by \eqref{eq:liftsupport}.
Place them in one top level by taking the remaining
downward closed set first. The static ambient product,
compatibility relations, diagonal and endpoint chain
are unchanged. Apply \thmref{thm:derivepure} again to
the retained table in this order and take the common
top depth $w_1$ in \eqref{eq:allpure}.

Fix $i\in\calM$. Each strict support overgroup $B>J_i^*$
has $\rho B>J_i=J(i)$, so by \eqref{eq:fixsupportgroup}
there is $d\in B$ with $j=\rho(d)i\ne i$. For $b\in P_i$
take $a\in A$ with $f_i(a)=b$ and $f_j(a)=1$.
Set $a'={}^{d^{-1}}\!a$. Equivariance including inner
conjugation gives $f_i(a')=1$. Since $A$ normalizes
$B$, we have $a(a')^{-1}\in A\cap B$ realizing $b$
at $i$. Thus $P_i\le f_i(A\cap B)$.

Put
\begin{equation}\label{eq:shortintersection}
  A_i'=\bigcap_{B>J_i^*}(A\cap B)
          \ \cap\!\!\!\bigcap_{\substack{j\in\calV\setminus\{i\}\\J_j=J_i}}
                             \ker f_j .
\end{equation}
The first intersection is over strict support overgroups.
All groups are normal in $A$. Their total number $u_i$
is bounded by \thmref{thm:countsupports} and $c_0$.
Each image under $f_i$ contains $P_i$. By the commutator
argument of \eqref{eq:staticlift},
$P_i^{(w_2)}\le f_i(A_i')$ for
$w_2=\max_{i\in\calM}\max(0,u_i-1)$, taking an empty
intersection in $A$ to be $A$. At the entry $J_i^*$,
the group $A_i'$ gives values in its $R(i)$ of
\eqref{eq:unitdata}, with $i$ here indexing that entry.
Hence the value of every element of $(A_i')^{(w_1)}$
can occur alone there in $Z$. The second intersection
in \eqref{eq:shortintersection} takes care of all other
visible names at that same entry. All other entries
are already identities. Since
$P_i^{(w_1+w_2)}\le f_i((A_i')^{(w_1)})$, this proves
\eqref{eq:visiblepure} with $w=w_1+w_2$. We have avoided merging the possibly
unbounded list of kernels in the definition of $P_i$.

\subsection{Relations on all the visible values}
\label{sec:visibledual}

\lead{Proof of \thmref{thm:visible}(iii)}
In \secref{sec:visiblearrows} include the abelian output
$\calC=\prod_{i\in\calV}C_i$ and $v=f_{\calV}$
from the beginning. On its groups the external action
of $G$ factors through $H$ because inner conjugation is
trivial. The pointwise condition follows from the
surjection on name stabilizers and \lemref{lem:leastnormal}.
The first two tests ignore the output.

A third test requires each output to equal the value
from \eqref{eq:starvalues} at the chosen static entry.
Use its arrow with source and the output position with
value. Postcompose the arrow and translate the output.
Record the incidence and whether the values agree.
Testing the identity arrow and zero output gives the
required equation. It suffices by the homomorphism in
\eqref{eq:starvalues}. These positions are admissible
and identity values fix every fixed position. All three
tests keep $\Delta A$. Use \thmref{thm:derivepure} down
to the empty table. The subgroup left in $\calC$ has
a bounded chain of endpoint tests and is exactly $W$.

Use \thmref{thm:projection} on $\calC\to1$. The kernel
is the whole product with its own coordinates. Its
initial annihilator is zero and $B_F=Z_F=E_F$ imposes
zero at all fixed names. Thus $W^\perp$ has a filtration
with ordinary coordinate supports on $X_0=W\rtimes G$.

It remains to descend this filtration, say $M^\bullet$,
through $\tau:X_0\onto H$. The actions on the names,
the coefficient groups under conjugation and their duals
factor through $H$. The action on the positions with
translated values need not. In a witness of
\eqref{eq:boundedfiltration} replace the short list $z$
by its \emph{joint} orbit $\bar z=(\ker\tau)z$. The tuple
is admissible by \lemref{lem:admissibleclosure}(i), hence so
is its image by \propref{prop:admissible}. By
\lemref{lem:admissibleclosure}(iv) this remains true in $H$.
Any lift of an element of $H_P\cap H_{\bar z}$ takes $z$
to another tuple in its joint orbit. One element of
$\ker\tau$ therefore corrects the lift on every entry.
This proves the first equality below, and
\lemref{lem:leastnormal} gives the second.
\begin{equation}\label{eq:descendfiltration}
 \tau((X_0)_P\cap(X_0)_z)=H_P\cap H_{\bar z},
       \qquad \tau D_{X_0}(P,z)=D_H(P,\bar z).
\end{equation}
By \lemref{lem:fixedsets} choose a strongly compatible lift
giving the original fixed set. Its image is strongly
compatible by \eqref{eq:records}, and fixes $\bar z$ and
all names on which the representative $v\in M^j$ is
nonzero. Hence $v$ is still a local value. Since the action on $M^j$ factors
through $H$, the second equality gives
$(D_H(P,\bar z)-1)v\subseteq M^{j-1}$ with no change of
width or filtration length. This proves \eqref{eq:visibleabelian}
and completes \thmref{thm:visible}.\hfill\qedsymbol

\begin{example}
Consider two copies of $V$ with separate translations
and a common $S=\SL(V)$. Quotient $V^2\rtimes S$ by
diagonal translations. For the list of both origins,
at the empty support the image of its stabilizer is
the standard $S$, the stabilizer of the joint orbit.
The two individual orbits are both the whole spaces.
Their joint stabilizer downstairs is $V\rtimes S$,
whose least normal lift is the whole group since
$[S,V]=V$. Replacing the joint orbit in
\eqref{eq:descendfiltration} by separate orbits would
change the conclusion.
\end{example}

\subsection{Two boundaries of the input condition}
\label{sec:visibleboundaries}

\lead{Nonsplit extensions}
Suppose originally we have a surjection $X\to H$ with
kernel $A$, point admissibility for $X\to S$, and
all names including auxiliary names admissible in
$H\to S$. Let $X$ transport the values compatibly
with the $f_i$, with the pointwise condition in $X$
and \eqref{eq:visibleshort}. Use $X$ as the external
group of \secref{sec:visibleshort} and pull the names
back along the surjection. There are two surjective
homomorphisms
\[
                 A\rtimes X\to X,\qquad
                    (a,x)\mapsto x,\qquad (a,x)\mapsto ax .
\]
Use the first for \eqref{eq:liftsupport} and
\eqref{eq:starvalues} and the second to pull back
the actual point action. Transport a value $c\in C_i$
by $f_{xi}(a)\,{}^x c\, f_{xi}(a)^{-1}$. This need not
factor through the second homomorphism. Point
admissibility is retained and $A$ still acts as before.
The membership test holds on $X$ and therefore on
the name fixed sets of $H$, since strongly compatible
lifts map to strongly compatible lifts. To descend
\eqref{eq:visibleabelian} to $H$ use
\eqref{eq:descendfiltration} when the visible value
action factors through $H$. Trivial conjugation by
a value alone would fail to detect central elements.

\lead{Why the list hypothesis includes the values}
Take $H=\SL_n(2)$ on $\Omega=\FF_2^n\setminus\{0\}$,
$E=\binom{\Omega}{2}$, $A=\FF_2^E$ and
\[
                     f_v(a)=\sum_{e\ni v} a_e \qquad(v\in\Omega).
\]
The image consists of all even-sum strings. Every
bounded support sees a proper subset of the names
and all projected strings occur. Thus both membership
and generation of the annihilator by bounded supports
would fail. Nevertheless on $Y=E\times\{0,1\}$, where
$A$ flips the bits separately for each edge, a permutation
realizable on all single points is globally realizable
on the points. All point and name orbits have size
$2^{O(n)}$. For the identity point permutation and
any odd-sum string, each bounded list can be realized
by joining each listed vertex of value one to a vertex
avoiding the list and all endpoints of listed edges.
This is exactly where \eqref{eq:visibleshort} fails.

There is a useful sufficient condition. Suppose a
short-list test recovers one $a\in A$ realizing the
proposed permutation on all old visible points.
If recovery first gives a member of a larger group,
one must verify all extra conditions defining the
current hidden group $A$. Let each new
value be determined faithfully by its actions on
specified quotients of invariant subsets of those
points. Test the name together with each old point
above a quotient point. The common representative
for that pair forces equality with the recovered
permutation on the quotient point. Joint faithfulness
recovers the entire group value. If only some components
are constrained by the points, the same argument checks
those components. The other components must be retained
as proposed and any remaining constraints checked
separately. We will use this distinction for the edges
of a tree.

\section{Changing the group acting on a source}\label{sec:transfer}

It remains to make the preceding theorem usable after
intersecting several constraints, and after restricting
from a large window to a small one. A restriction map
on the actual choices need not be surjective. This is
why we have kept the external group and the hidden group
separate.

\begin{definition}\label{def:groupsource}
Let $X\onto S$ act on uniformly admissible names and
their groups satisfying \eqref{eq:fibertrivial}. An
invariant subgroup $Z$ of this product has a
\emph{source for its group values} if there is a
surjection $F\onto X$ over $S$ and data of
\secref{sec:visibleshort} with external group $F$,
visible image $Z$ and the prescribed actions on visible
names and groups through $X$. All parameters, including
the list length, are uniformly bounded.
\end{definition}
The base space may already be a complementary block.
We may use $F=X$. For the annihilator filtration use
\eqref{eq:descendfiltration} to descend to $X$.
For \eqref{eq:visiblepure} check supports directly
in $F$.

\subsection{Reading a whole slot at once}\label{sec:readslot}

Consider a uniformly admissible name $j$ in an action
of $X\onto S$ with kernel $K$. It carries a set $B_j$
transported with the name. For a bounded nondegenerate
$P$ supporting $Kj$ put
\[
      M=X_P\cap X_j,\qquad M_0=K\cap X_j,\qquad
                  \psi:M\to\Sym(B_j).
\]
Either of the following conditions implies that
$D_X(P,j)$ fixes the entire slot pointwise:
\begin{enumerate}
\item $|B_j|<q^{n-|P|-1}-1$. A minimal lift inside $M$
fixes the slot pointwise by \lemref{lem:supportindex}.
\item $\psi M=\psi M_0$. In this case $M=M_0\ker\psi$.
\end{enumerate}
In both cases $\ker\psi$ is a normal lift. Hence the
tuple listing $j$ and \emph{all} elements of $B_j$,
in any chosen order, and its translates are admissible
by \propref{prop:zerorank}. Regard the entire ordered
list as one point. Its orbit need not be small.

Slots of type (i) in \defref{def:source} meet the first
bound when $n=\Theta(m)$. For type (ii) suppose $M_0$
still induces the whole inner group. In the current
stabilizer the intertwining condition gives a homomorphism
$\alpha:M\to\Aut T_j$. The separate assumption that
the induced automorphism determines the point action
gives $\ker\alpha\le\ker\psi$. Thus $\psi$ factors
through $\alpha$. Faithfulness and trivial center ensure that
the designated inner actions induce all of $\Inn T_j$.
Thus $\psi M/\psi M_0$ is a section of $\Out T_j$,
solvable by Schreier's theorem \cite[Section~4.7]{DM}.
It is also a quotient of the perfect $S_P$ and hence
trivial. The check that the whole inner action is still
in the actual $M_0$ is essential.

If \eqref{eq:visibleshort} is known with slots and the
individual names and points are admissible, add all
the ordered tuples above and their translates to the
actual points. A candidate passing ordinary lists
agrees on each component by testing the tuple and
that component together, including the name. It thus
passes the original lists with slots. Raise the arity
to at least two. Slots may overlap, but arbitrarily
many slots are not combined into a single item.
When starting only from a permutation source, also
check the value readings against the recovered point
permutation as in \secref{sec:visibleboundaries}.

\subsection{Intersections and coordinate images}
\label{sec:sourceintersection}

Use the data in \defref{def:groupsource} and put
$N=\bigcap_{i\in\calV}\ker f_i$ in the hidden group
$A$, taking only visible names. Start with a strongly
compatible minimal lift in $N\rtimes F$. It and each
successively chosen minimal sublift over a larger
support are weakly compatible with the base kernel
in $A'\rtimes F$ for \emph{every} invariant
$N\le A'\le A$.

Indeed for the current lift, strong compatibility on
$N$ and on $K_F=\ker(F\to S)$ follows from
\eqref{eq:records}. Its image in $F$ is a strongly
compatible minimal lift. The joint homomorphism
$A'/N\into\prod_{i\in\calV} C_i$ is equivariant and
injective. In $(A'/N)\rtimes F$ the current lift has
external image, so \thmref{thm:allowed} gives weak
compatibility there. Use \eqref{eq:records} in
$A'\rtimes K_F$ to combine this quotient with $N$.
The action on $N$ is the same throughout. This gives
common lifts for restriction from $A\rtimes F$ to
$A'\rtimes F$ by taking the same choices also for
$A'=A$. The actual points, including the ordered
slots, remain admissible by \lemref{lem:commonlift}.

\lead{The closure rule}
Take any finite number of individually $X$-invariant
sources with common bounds in \defref{def:groupsource},
including a common bound on the list length. Replace the
external groups $F_j$ by their
fiber product $F$ over $X$, which maps onto each of
them. Write $A_j$ for the hidden groups and $f^j$
for their joint visible maps. Let $B$ be a new product
of coordinate groups whose names and groups satisfy the
same input conditions with uniform bounds. Suppose each output of a map
$\lambda_j$ on $B$ is given by a homomorphism on one
coordinate, with all maps equivariant. Projections
to subfamilies are permitted. The group of all $b$
satisfying $\lambda_j(b)\in f^j(A_j)$ for every $j$
has a source. Use the hidden group
\begin{equation}\label{eq:sourceintersection}
       A_*=\{(b,(a_j)_j)\in B\times\prod_j A_j:
                         \lambda_j(b)=f^j(a_j)\ \forall j\}.
\end{equation}
Keep old values as auxiliary values and read $b$
as output. Take a disjoint union of the old point sets
with fixed copy indices.

The image $A_j'$ of $A_*$ in $A_j$ need not be all
of $A_j$, but contains $\ker f^j$ by inserting a kernel
element by itself. Pull back along $F\onto F_j$,
use the restriction just proved in $A_j'\rtimes F$,
then pull back through the surjection
$A_*\rtimes F\onto A_j'\rtimes F$. This gives
admissibility. A candidate passing the new lists
preserves each copy. By \eqref{eq:visibleshort} in
each old source there is one $a_j$ realizing all
its old visible values. Pairing each new name with
the corresponding old name verifies every equation
in \eqref{eq:sourceintersection}. Together they give
an element of $A_*$. We do not need the $a_j$ to
recover old auxiliary values. Use the maximum of
two and the previous list bounds.

For coordinatewise images under an equivariant family
of group homomorphisms keep the old values as
auxiliary and test corresponding pairs. For an equivariant
family of subgroup constraints of bounded arity we
may use their intersection as hidden group, the
coordinate projections as readings and no actual
points. A list for each constraint verifies membership.
Then intersect with the old group by
\eqref{eq:sourceintersection}. For a restricted output
subgroup first impose the unary condition, then read
the value. Normal quotients are coordinate images.
These operations require the new names and groups to
satisfy \defref{def:groupsource}. Boundedly many rounds
are permitted with arbitrarily many parallel conditions.

\subsection{A map that need not be onto}\label{sec:nonsurjective}

Take surjections $X\xrightarrow{\rho}G\onto S$ and
$N=\ker\rho$, with conjugation by $X$. Suppose we have
an equivariant injective homomorphism
\begin{equation}\label{eq:transferkernel}
                         N\into\prod_{i\in I} B_i .
\end{equation}
The names are uniformly admissible through $G$ and
$X$ transports the groups by isomorphisms. Let $U$
now denote a bounded nondegenerate support. For a
finite group $H$ and a homomorphism $\tau:H\to X$
assume
\begin{equation}\label{eq:transferbase}
         \rho\tau(H)=G_U,\qquad
              D_H(Q,i)\text{ fixes }B_i\text{ pointwise}.
\end{equation}
Use $S_U$ as the base for $H$ and include $U$ in
each support $Q$ for the orbit of $i$ on this complement.
The names remain admissible on restricting to $G_U$
and pulling back along $H\onto G_U$. It suffices to
check the pointwise condition on one such bounded
support per name by \secref{sec:largefiber}.

\begin{theorem}[Change of external group]\label{thm:transfer}
For any surjective homomorphism $\lambda:Y\to X$ put
$Y'=Y\times_X H$ and $Y^\#=\lambda^{-1}(\tau H)$.
The groups $Y^\#\le Y_U$ and $Y$ have common lifts
in the sense of \defref{def:commonlift}. Uniformly
admissible positions of $Y$ remain so along $Y'\to Y$.
For a bounded tuple $z$ of such positions and a bounded
nondegenerate $Q\supseteq U$ supporting its joint
kernel orbit in $Y'$,
\begin{equation}\label{eq:transfernormal}
      \im_Y D_{Y'}(Q,z)=D_{Y^\#}(Q,z)\le D_Y(Q,z).
\end{equation}
In particular a group with a source for its values
on $X$ still has one on $H$ after changing the action
by $\tau$.
\end{theorem}
\begin{proof}
Write $K_X,K_G,K_Y$ for the kernels to $S$. First
take a strongly compatible minimal lift $L$ in $H$
over $S_Q$, allowing $Q=U$. We check weak compatibility
of $\tau L$ with $N$. Inside $L$ enlarge the support
for each $i$ separately to fix that name as in the
proof of \thmref{thm:allowed}. The resulting sublift
fixes the value group by \eqref{eq:listnormal} and
\eqref{eq:transferbase}. It normally generates $L$,
so its image normally generates $\tau L$. The
single-coordinate argument of \thmref{thm:allowed}
applied to \eqref{eq:transferkernel} proves the check.
On $K_X/N=K_G$ the image acts through the surjection
$H\onto G_U$ with strong compatibility. Thus
\eqref{eq:records} gives weak compatibility with $K_X$.

Now take a strongly compatible minimal lift in $Y'$
over $S_U$ and successive minimal sublifts over bounded
nondegenerate enlargements. Each projects to strongly
compatible minimal lifts $L^\#,L$ in $Y^\#,H$ since
both projections are onto. The group $J=\ker\lambda$
lies in the base kernel of $Y^\#$. By \eqref{eq:records},
$L^\#$ is strongly compatible with $J$. Its action on
$K_Y/J=K_X$ is through $\tau L$, weakly compatible
by the preceding paragraph. Apply \eqref{eq:records}
again, using the very same action on $J$, to get weak
compatibility with $K_Y$. This applies at each chosen
sublift. Further choices in the image may be made
upstairs and projected. There is no assumption that
arbitrary subgroups preserve weak compatibility.

Apply \lemref{lem:commonlift} and the surjection
$Y'\onto Y^\#$ to obtain admissibility and
\eqref{eq:transfernormal}. For a source $F\onto X$
use $F'=F\times_X H\onto H$. First put $Y=X$ and
$\lambda=\id$ to retain the visible name and value
conditions on $H$. Next take $Y=F$ for all names and
values, and $Y=A\rtimes F$ for the actual points,
in which case $Y'=A\rtimes F'$. The inclusion in
\eqref{eq:transfernormal} preserves the pointwise
condition. The hidden action of $A$, the homomorphisms
and the implication \eqref{eq:visibleshort} are unchanged.
\end{proof}

For example, take $G=H=S$, $X=Y=S\times S$ projected
onto the first factor and $\tau$ diagonal, with $U$
empty. Use one fixed name with $B_i=S$ acted on by
the second factor by conjugation, and use the identity
embedding of the second factor in \eqref{eq:transferkernel}.
The pointwise condition fails. Even for a constant
position the diagonal is not contained in $S\times1$
as \eqref{eq:transfernormal} would require. For the
left regular action of the second factor a lift originally
has fixed fraction one, whereas on the diagonal no
bounded complement can fix a point.

\subsection{Checking the coordinate hypothesis}
\label{sec:twotransferchecks}

Fix $H\onto G_U$ and take a name $i=J_i$ of a support
group with $T(i)\subseteq U$. Allow arrows over elements
of the base at this coordinate. Arrows preserving the
name form a group, with kernel $B_i$ over the identity
of the base. Transport of values is by conjugation.
Let $\calZ_i$ be a normal subgroup of this arrow group
centralizing $B_i$ pointwise with projection $J_i$.
When restricting the base to $G_U$, intersect $\calZ_i$
with the preimage of $G_U$. Its projection becomes
$J_i\cap G_U$, which contains $D_G(U,i)$. Use
homomorphisms on the stabilizers to read the arrows.

\begin{enumerate}
\item If every $d\in D_G(U,i)$ has a lift in $H$
whose reading lies in $\calZ_i$, then $D_H(U,i)$
reads entirely inside $\calZ_i$. Indeed this requirement
defines a normal subgroup of $H_i$ projecting onto
$S_U$. In particular \eqref{eq:transferbase} holds.
\item Suppose values are quotiented by $V_i\triangleleft B_i$
normalized by the stabilizing arrow group. Keep the
image $\bar{\calZ}_i$ of $\calZ_i$. Suppose $H'\onto H$,
with the composite projection to $G_U$ and pulled-back
name action. The original reading is on $H'$ and its reduction is
the pullback of the quotient reading on $H$. If
$D_H(U,i)$ reads inside $\bar{\calZ}_i$, then
$D_{H'}(U,i)$ reads inside $V_i\calZ_i$ by
\lemref{lem:leastnormal}. When $V_i$ is solvable
the image modulo $\calZ_i$ is perfect and solvable,
hence trivial. Alternatively, if $\ker(H'\to H)$
reads onto $V_i$ there, correct any such element in
$H'_i$ by one kernel element to read inside $\calZ_i$.
The preimage of that condition is normal and projects
onto $S_U$. Minimality gives the conclusion for
$D_{H'}(U,i)$ itself. The correcting element need
not lie in $D_{H'}(U,i)$.
\end{enumerate}

Different coordinates may use different lifts. The
group $H'$ and all its coordinates remain fixed. The
second test uses the image of the original $\calZ_i$,
which could be smaller than the whole centralizer
in the quotient.

\subsection{Local names on the complementary block}
\label{sec:localnames}

Let an invariant table have distinct support groups
$J_i$ of uniformly bounded witnesses. Put
$I(U)=\{i:T(i)\subseteq U\}$. For any $H\onto G_U$
and $i\in I(U)$ the local support group on the
complement satisfies
\begin{equation}\label{eq:localnames}
 \begin{gathered}
     J_i^{\rm loc}=D^\pi(H_i),\qquad
      \im_G J_i^{\rm loc}=D_G(U,i)\le J_i,\\
          r_H(J_i^{\rm loc})=r_H(i)=r_G(i).
 \end{gathered}
\end{equation}
Indeed $U$ supports the orbit of $i$ so the minimal
support on the complement is empty. Use
\eqref{eq:groupsupportpoint}, \lemref{lem:leastnormal}
and \eqref{eq:supportname} for the first line. The
kernel orbit is unchanged. Formula \eqref{eq:rankpoint}
on the complement gives the same rank and pulling back
along a surjection preserves it. Under the equivariant
map $x\mapsto J_H(x)$ on a kernel orbit, a strongly
compatible lift fixing the group name lies in that group
and hence fixes $x$. The reverse follows by equivariance.
Thus the fixed fractions agree, proving the rank
identity. These local names have empty-support witnesses.

For a given local group all original indices with
that group contain its common image in
\eqref{eq:localnames}. Using any such $i$, their count
is at most $G_q(2|U|+r_G(i))$ by \thmref{thm:countsupports}.
This bound may depend on the chosen width $|U|$.
Names of maximum original
rank that belong to $I(U)$ have minimal local groups
under inclusion, since strict inclusion at equal
projection strictly decreases rank. The same applies
to an invariant subfamily using its maximum rank.
For any further cover $F\onto H$ apply the argument
to $F\onto G_U$ directly. This checks the multiplicity
and minimality conditions in \thmref{thm:visible}(ii)
at the places where we will use them.

\ptitle{Extension in a single linear factor}{part:extension}{%
We prove the single-factor assertions used in
\thmref{thm:uniformextension}. In
\eqref{eq:rootswindow} the extensions of a root bijection
to different children can disagree. We seek a single
global bijection preserving the root's restriction to
a prescribed $Z_0\subseteq Y_W$ as in \eqref{eq:retained}.
At an intermediate step we will preserve the entire
root value on a smaller support.}

Sections~\ref{sec:choiceproblem}--\ref{sec:returnchoice}
prove \thmref{thm:commonchoice} for groupoid arrows over
one special linear group. We pass common quotient values
of pairs of coordinates to lower levels, then lift a
solution by finding a single correction for all the
smaller windows. \secref{sec:directions} describes how to
read a point bijection one partition at a time. In
\secref{sec:givenbijection} the bijection is specified,
and we ask whether one lift at the given parameter
realizes it. In Sections~\ref{sec:unknown}--\ref{sec:alltrees}
we use common choice to select the images themselves.
Under the hypotheses of \thmref{thm:onechoice}, fix the
retained width $r$. For each endpoint pair and parameter
$\theta$ we may prescribe any root value in $B_P^d(\theta)$
on one support $P$ of width at most $r$. We obtain a single
tuple of bijections retaining that entire value and
satisfying \eqref{eq:onechoice} on every such support.

\secref{sec:removefactor} applies choice before membership.
We first choose one bijection on the parent domain.
We then test its realization there and, for each child
separately, the existence of a witness agreeing with
that same bijection on the entire intersection.
\secref{sec:allfactors} chooses the widths and depths
in increasing order of the factors. The extensions
proceed in the opposite order. This gives uniform
constants for the algorithm of \partref{part:windows}.
The support groups, groupoids and hidden points are
used only in the proof.

\section{A choice problem at two widths}\label{sec:choiceproblem}

Let $G\onto S=\SL_n(k)$ have arbitrary kernel $K$.
The field $k=\FF_q$ is fixed. Throughout the proof
of \thmref{thm:commonchoice} all support widths are
bounded independently of $n$. We choose the bounds
before requiring $n$ to be sufficiently large.
This convention applies also to the auxiliary
supports used to test stabilizers.
Take an invariant table of distinct support groups
$i=J_i$ of uniformly bounded
witnesses, containing every support overgroup of
each entry. Set
\begin{equation}\label{eq:meetnames}
 T_i=T(J_i),\quad I(P)=\{i:T_i\subseteq P\},\quad
        i\wedge j=v\quad\text{if }J_v=\angles{J_i,J_j}.
\end{equation}
The order is reverse inclusion. By \eqref{eq:supportgen}
and \defref{def:actualsupport}, $T_v=T_i\cap T_j$.
Order levels by $(r(i),d_+(T_i)+d_-(T_i))$ lexicographically.
Each predecessor is at a strictly lower level and the
number of levels is bounded by some $h_0$, by
\thmref{thm:countsupports}. For a name consisting only
of the group, $T(i)=T_i$ and $J(i)=J_i$ as explained
after \eqref{eq:supportname}. A pointwise stabilizer
$S_P$ preserving either of the bounded subspaces in
$T_i$ fixes it pointwise by \lemref{lem:supportindex},
and $J_i$ projects onto $S_{T_i}$.

\subsection{The data and what it means to preserve a root}
\label{sec:choicedata}

We allow one or two endpoints. The base arrows between
them, together with the base groups at the endpoints,
form a groupoid. Use a cross arrow to identify the
base groups and tables, including the supports and
actions. The values at the two ends can still be
different. An arrow over $g$ goes from a specified
source to its transport by $g$. Composition is from
right to left and transports coordinates before
composition there. Every groupoid below includes
identities and inverses and remembers the base. We
call it nonempty if it contains a lift for every
allowed source and base arrow $g$. Thus for a fixed
source and $g$ the lifts form a right torsor under
the group at the source over the identity. Multiplying
any one lift on the right by that group gives each
lift exactly once.

\lead{Coordinate arrows and the smaller width}
For each $i$ there is a nonempty ambient groupoid
$\calA_i(g):i\to gi$. Write $A_i=\calA_i(1)$.
Choose $a\ge1$ at least all $d_+(T_i)+d_-(T_i)$,
with the following two properties.
\begin{enumerate}
\item For each list $e$ of at most three names there
is a nondegenerate support $P_e$ of width $a$ supporting
their joint orbit, so $S_{P_e}\le\pi G_{(e)}$.
\item Inside any nondegenerate support of width at
least $a$, the geometric supports $T_i$ of at most
three names contained there can be enclosed there
in a nondegenerate support of width $a$.
\end{enumerate}
The first property is available by bounded tuple
closure. The second follows by completing paired bases.
It makes no assertion about joint orbits.
All supports specifying widths in what follows are
nondegenerate, although the $T_i$ may be degenerate.

\lead{Large supports and transfer}
Fix $c\ge a$ and take $b\ge4c$. For each $B$ of
width $b$ we are given decreasing nonempty groupoids
$Z_B^u(g)\subseteq\prod_{i\in I(B)}\calA_i(g)$
for $0\le u\le h$ with $h\ge h_0$. For width $a$
take a nonempty groupoid $U_P(g)$ on $I(P)$. Source
supports are transported by the base arrows. Require
\begin{equation}\label{eq:choicetransfer}
 \begin{aligned}
   Z_B^{u+1}(g)|_{I(P)}
        &\subseteq Z_{B'}^u(g)|_{I(P)}
                     &&(P\subseteq B\cap B',\ u<h),\\
           U_P(g)&\subseteq Z_B^h(g)|_{I(P)}
                     &&(P\subseteq B).
 \end{aligned}
\end{equation}
Every projection here takes a whole tuple. Extensions
can depend on the destination support $B'$.

\lead{A lift acting trivially at a specified coordinate}
For each $i$, on at least one width-$a$ support $P$
containing $T_i$, require that every
\begin{equation}\label{eq:trivialreading}
                 d\in E(P,i)=D_G(P,i)=D^\pi(J_i\cap G_P)
\end{equation}
has a lift in $U_P(d)$ acting trivially by conjugation
on $A_i$. The equality follows from
\eqref{eq:fixsupportgroup}. This property transfers
to any other such $P$ by an element of $J_i$ and
conjugation by a lift of it in the small groupoid.

Here and below we use the following transport of
supports. Between two supports of the same width
containing a common pair of subspaces one can fix
that pair pointwise. Take paired bases for its
nondegenerate part and bases of the two radicals.
Add partners for the radicals in each support, then
complete paired bases. Matching them gives the desired
isomorphism. Extend it to the whole space and adjust
the determinant in the complement. Since $J_i$ projects
onto $S_{T_i}$ this works for the common pair $T_i$.

\lead{The windows to satisfy}
For at most three names set
\begin{equation}\label{eq:accurateimages}
       \calR_e(g)=Z_B^0(g)|_e\quad(B\supseteq P_e),\qquad
       \calB_i(g)=\calR_i(g),\qquad B_i=\calB_i(1).
\end{equation}
We verify independence of the choices in
\secref{sec:accurateimages}. For every $P$ with $|P|\le c$
give a nonempty window groupoid satisfying
\begin{equation}\label{eq:choicewindows}
              Z_B^0(g)|_{I(P)}\subseteq\calC(P,g)
                        \subseteq\prod_{i\in I(P)}\calB_i(g)
                               \qquad(B\supseteq P).
\end{equation}
Write $C(P)=\calC(P,1)$. We may prescribe one base
arrow $g$, a support $P_0$ of width $a$ and an entire
$u_0\in U_{P_0}(g)$. For $P\supseteq P_0$ of width
at most $c$ we may also prescribe
\begin{equation}\label{eq:choiceprescribed}
             \calD(P)=x(P)D(P)\subseteq\calC(P,g),
                         \qquad D(P)\triangleleft C(P).
\end{equation}
Require $yD(P)y^{-1}=D(dP)$ for every $d\in G_{P_0}$
and $y\in\calC(P,d)$. For each $B\supseteq P_0$ there
must be \emph{one} $z_B\in Z_B^h(g)$ reading $u_0$ on
$P_0$ and lying in $\calD(P)$ on every relevant $P$
inside $B$. Offsets $x(P)$ need not be equivariant.
For no extra requirements use $\calC(P,g)$ itself.

\lead{The sources}
Use the whole unrestricted window group
\begin{equation}\label{eq:choicefull}
               X(P)=\coprod_{d\in G_P}\calC(P,d)
                                  \onto G_P .
\end{equation}
The groups $C(P)$ and, when applicable, $D(P)$ have
sources for their group values over $X(P)\to S_P$
as in \defref{def:groupsource}, with names $I(P)$
and value groups $B_i$ transported by conjugation
by the actual arrows. The bounds may depend on $c$,
independently of $b,n$.

\begin{theorem}[Common choice]\label{thm:commonchoice}
Fix the field, the table bounds, $a,c,h_0$ and the
source bounds. There is $b_*$ such that for every
fixed $b\ge b_*$ and all sufficiently large $n$ the
data of \secref{sec:choicedata} give, over every $g$,
a tuple
\begin{equation}\label{eq:commonchoice}
            y_i\in\calB_i(g),\qquad
                   y|_{I(P)}\in\calC(P,g)\quad(|P|\le c).
\end{equation}
For the prescribed $g$ one can keep $u_0$ and satisfy
all of \eqref{eq:choiceprescribed} simultaneously.
The unrestricted solutions form a groupoid surjecting
onto the base. For each $d\in J_i$ some unrestricted
solution above $d$ acts trivially on $A_i$ by conjugation
at $i$. One can take $h=h_0$.
\end{theorem}

\lead{Proof of \thmref{thm:commonchoice}}
We induct on the number of levels. The empty table
has the unique empty tuple. Each level will cost one
transfer, so we may truncate any longer decreasing
sequence without losing the witnesses in
\eqref{eq:choicetransfer}. We first determine the images
of $Z_B^0$ on pairs and triples when $B$ contains a
support for their joint orbit. We then remove the top
level and complete the induction in \secref{sec:choicebounds}.

\subsection{Exact images on up to three names}
\label{sec:accurateimages}

Take $D=D_G(P_e,e)$. This support group fixes all
entries and projects onto $S_{P_e}$. By maximality
in \secref{sec:actualsupports} and
\eqref{eq:fixsupportgroup}, $D\le E(P_e,i)$ at each
$i\in e$. Among the small arrows above $D$, the
kernel of conjugation on $A_i$ is normal and projects
onto $D$ by \eqref{eq:trivialreading}. Their intersection
also projects onto $D$ since $D$ is perfect. Thus
each $d\in D$ has a lift acting trivially at all entries
simultaneously.

By support transport, $D$ takes any large support
containing $P_e$ to any other. Extend such a simultaneous
lift to the source large support by \eqref{eq:choicetransfer}.
Conjugation gives equality of the two images of
$Z^0(1)$ on $e$. For a general $g$ the two projected
sets are right torsors for this same group, with a
common reading from $U_{P_e}(g)$. They coincide.
For a change of $P_e$ enclose the two choices in one
large support. This proves \eqref{eq:accurateimages}
is well defined. For a single name every small support
containing $T_i$ works, so every large support containing
$T_i$ gives its exact image. A common large support
also shows that $\calR_e$ projects onto every sublist
image, and the groupoid laws follow by transporting
$P_e$ when composing.

For any $e$ of at most three entries inside $B$ we have
\begin{equation}\label{eq:accuratepositive}
                       Z_B^u(g)|_e\subseteq\calR_e(g)
                                      \qquad(u\ge1).
\end{equation}
Enclose the geometric supports in a width-$a$ support
$P$ inside $B$. Take $B'$ containing $P$ and $P_e$,
and use one transfer. The same inclusion holds for
$U_P(g)$ on any such $e$ inside $P$. We have used
positive depth because $B$ itself need not contain
a joint support for the orbit of $e$.

Inside $\calB_i$ let $\calZ_i$ consist of arrows over
$J_i$ acting trivially by conjugation on $A_i$. This
is a normal subgroup of the single-coordinate stabilizer
arrow group. Its projection is normal in $J_i$ and
contains $E(P,i)$, hence equals $J_i$ by normal generation
after \eqref{eq:supportgroup}. For every $P,g$ the
set $\calC(P,g)$ projects onto $\calB_i(g)$ at each
$i\in I(P)$, by taking one large support. It follows
from \eqref{eq:trivialreading} and the first test in
\secref{sec:twotransferchecks} that $D_{X(P)}(P,i)$
reads inside $\calZ_i$. Here $P$ denotes the empty
additional support on the complement of $P$. In later
normal quotients we keep the \emph{image} of this
$\calZ_i$.

\subsection{Intersect the conditions before projecting}
\label{sec:intersectconditions}

For $|Q|\le b$, let $\calC[Q,g]$ consist of the tuples
on $I(Q)$ that satisfy \eqref{eq:choicewindows} in
all $P\subseteq Q$ of width at most $c$. For $Q\supseteq P_0$
also impose the contained conditions \eqref{eq:choiceprescribed}
and the entire value $u_0$ on $P_0$, writing $\calD[Q]$.
The respective homogeneous groups are $C[Q],D[Q]$,
the latter requiring identities on $P_0$. Nonemptiness
uses one witness on a large $B\supseteq Q$. Unrestricted
intersections still contain the projections of $Z_B^0$
and project onto each single coordinate over each base
arrow. The prescribed intersection is a right torsor
with $D[Q]\triangleleft C[Q]$. Its group is transported
by unrestricted intersection arrows over $G_{P_0}$.
Check these facts on each included condition.

We will need sources only for separately fixed bounded
$|Q|$. Write $X[Q]$ for the unrestricted intersection
group over $G_Q$. For every included $P$, restriction
gives $X[Q]\to X(P)$, since $G_Q$ fixes $Q$ pointwise.
Surjectivity can fail. Apply \thmref{thm:transfer}
with base $G_P\to S_P$, $X=X(P)$, $H=X[Q]$ and
additional support the part from $P$ to $Q$.
Use $C(P)\into\prod_{i\in I(P)} B_i$ for
\eqref{eq:transferkernel}. For $i\in I(P)$ and
$d\in D_G(Q,i)\le J_i$, choose an arrow of $\calZ_i$
above $d$. The projection of $\calC[Q,d]$ onto
$\calB_i(d)$ lets us prescribe this arrow at $i$.
This gives \eqref{eq:transferbase} by the first test
in \secref{sec:twotransferchecks}. The choice may depend on $i$.
Thus all contained window sources pull back to the
same $X[Q]$. Apply \eqref{eq:sourceintersection} in
parallel, including the unary identity tests on
$I(P_0)$ when needed. This gives sources for $C[Q]$
and $D[Q]$ with bounds allowed to depend on this width
but independent of $b$.

Under coordinatewise normal quotients transported by
the single-coordinate arrows, the \emph{image} of the
intersection still has a source. Its unrestricted group
is a surjective image of $X[Q]$ precisely because we
used the image of the intersection. Compose the external
cover with this surjection. Retain old values as auxiliary
and read the quotient values with their induced action.
Use the same unrestricted group for the prescribed
homogeneous group. The image of $\calZ_i$ and
single-coordinate surjectivity give \eqref{eq:fibertrivial}.
Recovering original choices from a quotient solution
will require a separate argument.

\section{Passing common quotients to a lower level}
\label{sec:lowerchoice}

Induct on the actual number of levels. Suppose the table
is nonempty with top level $\calM$. Use the \emph{original}
single and pair groups to define $N_{ij}$ for every
ordered pair $i\ne j$ and $R_i$ for $i\in\calM$ by
\begin{equation}\label{eq:commonquotients}
   N_{ij}=\{x\in B_i:(x,1)\in\calR_{ij}(1)\},\qquad
                     R_i=\bigcap_{j\ne i}N_{ij}.
\end{equation}
An empty intersection is $B_i$. Each pair group projects
onto both factors. This makes these kernels normal in
$B_i$ and transported by conjugation by every arrow
of $\calB_i$. Indeed one can complete the arrow to
a pair arrow.

We use a family of intermediate problems. In version
$[w]$ reduce $\calB_i$ at each top $i$ modulo $R_i^{(w)}$,
keeping the lower levels. The large and small witnesses
are the images of \eqref{eq:choicetransfer}, and the
distinguished groups of trivial representatives are
the images of the original $\calZ_i$. At each version
allow \emph{any} windows with the properties of
\eqref{eq:choicewindows}--\eqref{eq:choicefull} using
that version's groups and witnesses. The original
ambient and joint image data remain available. No
normality of $R_i$ in the larger ambient $A_i$ is
required, and $R_i$ is never recomputed in a quotient.

For a fixed number of levels we prove the assertion
first for $[0]$, then successively for every finite
$[w]$, and finally for the original table. Only the
proof for $[0]$ removes a level and spends one transfer.
It records the missing values of the top names on lower
names. We give this reduction now and prove the lifting
step in \secref{sec:returnchoice}.

\subsection{A consistent identification of quotients}
\label{sec:quotientclass}

For $N\triangleleft B_i$ and $M\triangleleft B_j$ identify
the two quotients if the image of $\calR_{ij}(1)$
in $B_i/N\times B_j/M$ is the graph of an isomorphism.
Include the diagonal graph for repeated indices.
Since each triple image projects onto each pair,
these identifications are transitive and their maps
compose consistently. At one index only equal normal
subgroups can be identified. Indeed for a triple
with first and last index equal, the graph of the
composite is the image of the diagonal, forcing equal
kernels.

Here is how to transport a class, including between the
two endpoints. Send $(i,N)$ to $(gi,xNx^{-1})$ for any
$x\in\calB_i(g)$. Replacing $x$ by $xb$ for $b\in B_i$
preserves this subgroup by normality. Conjugating by
one joint arrow in $\calR_{ij}(g)$ carries the source
graph of the isomorphism to the target graph.
Projecting $\calR_{ij}(g)$ to the two source quotient
torsors gives the graph of a bijection, since it is
a translate of the graph on the groups. The triple
argument gives consistency there too. Composing or
inverting joint representatives now proves that
composition and inversion are independent of the
chosen coordinates.

Write $\mathfrak c$ for an identification class and
$\calL_{\mathfrak c}(g)$ for its torsor. In particular
\[
                 B_i/N_{ij}\simeq B_j/N_{ji}.
\]
For an element in one factor, take a joint lift and
read the other factor modulo its kernel. This gives the
displayed isomorphism by the definition of $N_{ij}$
and $N_{ji}$. Write $\mathfrak c(i,j)$ for its class.

For $i\in\calM$ and $j\ne i$ put $v=i\wedge j$. We
have $v<i$, since a name strictly above $i$ is impossible.
The group $J_v$ fixes $\mathfrak c(i,j)$. Indeed each
element of $J_i$ has a $\calZ_i$ representative, which
preserves every normal subgroup of $B_i$. Apply the
same argument at $j$ and use $J_v=\angles{J_i,J_j}$.

For any support containing $T_v$ of width at least
$a$ we can move $T_i$ into it by $J_v$. First put
$T_i,T_v$ in a support of width $a$, then enclose
$T_v$ inside the destination in one of the same width.
Use the support transport of \secref{sec:choicedata}.
Thus each class in question has a representative
$(k,N)$ in the support with $J_k\le J_v$. Different
classes may use different representatives.

\subsection{The smaller table}\label{sec:smallertable}

Delete the top level. At each remaining $v$ augment
$\calA_v(g)$ by all the $\calL_{\mathfrak c}(g)$
just assigned to $v$, taking each class there only
once and keeping the old ambient coordinate first.
Transport moves both $v$ and the class names.

For large supports only at depths at least one, and
for the small $U_P$, read an added coordinate using
any representative inside the support. Independence
of representatives follows from \eqref{eq:accuratepositive}
applied to their pair. For composition use the transported
representative for the second arrow. Denote this
reading by $\Phi$ and take
\begin{equation}\label{eq:choicePhi}
         Z_B^{\prime u}=\Phi_B Z_B^{u+1}\quad(0\le u<h),
                       \qquad U'_P=\Phi_P U_P .
\end{equation}
All the added entries at names in $I(P)$ have representatives
inside $P$. A transfer of the entire old tuple therefore
transfers all these entries at once. The new strength
is $h-1$. The maps factor through version $[0]$.
For the original representative $i$ this follows from
$R_i\le N_{ij}$. For any other top representative
$(k,N)$ of the same class, the graph description gives
$R_k\le N_{ki}\le N$. No lower coordinate was quotiented.

\lead{Restoring the pointwise condition}
Consider the group of arrows of $U_P$ over $E(P,v)$.
At the old coordinate $v$ the kernel of conjugation
on the ambient group maps onto $E(P,v)$. For any
added class take the representative $k$ inside $P$
chosen above. We have $E(P,k)\le E(P,v)$ by maximality
and $J_k\le J_v$. The base $E(P,v)\le J_v$ fixes
each added class, so the conjugation kernel on its
factor is normal. Its projection contains $E(P,k)$
by \eqref{eq:trivialreading} and hence projects onto
$S_P$. The group $E(P,v)$ has no proper normal lift,
so the projection equals $E(P,v)$. Because the latter
group is perfect the intersection of all these kernels
also maps onto it. Passing through \eqref{eq:choicePhi}
gives \eqref{eq:trivialreading} for the full new
ambient group, including every additional factor.
Define the new single-coordinate ranges afresh by
\secref{sec:accurateimages} in this smaller table.

\subsection{Recovering the first version from the smaller table}
\label{sec:versionzero}

For each top index there is an injection
\begin{equation}\label{eq:deltachoice}
 \begin{aligned}
   \delta_i:\calB_i(g)/R_i&\into
                \prod_{j\ne i}\calL_{\mathfrak c(i,j)}(g),\\
      xR_i&\longmapsto(xN_{ij})_{j\ne i}.
 \end{aligned}
\end{equation}
Take the right difference and use \eqref{eq:commonquotients}.
This also covers an empty product. If $i\in I(P)$,
read the components on the right at the lower names
$v=i\wedge j$. This is possible even when $j\notin I(P)$
since $T_v\subseteq T_i$. Require this tuple to lie
in the image of \eqref{eq:deltachoice} and recover
the unique old value modulo $R_i$. For the lower names
take the first entry. Recoverable tuples form a
subgroupoid and recovery respects composition since
the base arrow transports both the classes and $j$.

Inside the product of the new single-coordinate ranges
at $I(P)\setminus\calM$, require recovery at all top
$i$ in $I(P)$ and impose the version $[0]$ window
conditions on the recovered tuple. Take preimages
also for prescribed cosets. This preserves the groupoid
laws and normal transport. On $Z_B^{\prime0}$, use
$i$ itself in $B$ to represent every component in
\eqref{eq:deltachoice}. Thus the recovered value is
the original reading modulo $R_i$, giving
\eqref{eq:choicewindows}. Take $\Phi_{P_0}$ of the
prescribed root. For $B\supseteq P_0$ take a whole
preimage of the prescribed version-$[0]$ witness in
the original $Z_B^h(g)$. Since \eqref{eq:choicePhi}
factors through that version, the image has the
required root and satisfies every prescribed window
condition inside $B$.

\lead{Sources for the recovered conditions}
Let $X'(P)$ be the unrestricted window group on the
new table before any further quotient. Let $X(P)$
be the old unrestricted group in version $[0]$.
Recovery gives a homomorphism $\tau:X'(P)\to X(P)$
over $G_P$. For every lower $v$, $D_{X'(P)}(P,v)$ acts
trivially by conjugation on the whole new ambient
kernel at $v$, by the pointwise property just proved
and \secref{sec:accurateimages}. In particular the
old lower entries satisfy \eqref{eq:transferbase}.

For a deleted top $i\in I(P)$ retain the old name
through $G_P$ in the action of $X'(P)$. It is still
admissible. The group $D=D_{X'(P)}(P,i)$ maps onto
$E(P,i)\le J_i\le J_v$ for $v=i\wedge j$, so fixes
$v$. In particular
\[
                         D\le D_{X'(P)}(P,v)
\]
by the maximality in \secref{sec:actualsupports},
with empty additional support. For $d\in D$ its
base $s\in J_i$ may move $j$. However $N_{i,sj}=N_{ij}$
by transporting with a $\calZ_i$ representative of
$s$. Thus $s$ fixes $v$ and this class, while $d$
acts trivially by conjugation on the full added factor
there. Let $\tau_i(d)$ denote the recovered arrow at
$i$. For every $t\in B_i/R_i$ we obtain
\begin{equation}\label{eq:recoverconjugation}
        \delta_i({}^{\tau_i(d)}t)_{sj}
                           =\delta_i(t)_j=\delta_i(t)_{sj}.
\end{equation}
The first equality uses the fact that the component
of $\tau_i(d)$ is the added reading of $d$. The second
uses equality of the quotient kernels. This works even
for $t$ that do not occur as a recovered value of a
new window element. Injectivity now gives
\eqref{eq:transferbase} for the deleted names.

Apply \thmref{thm:transfer} over $G_P$ with empty
additional support to pull the old sources back to
$X'(P)$. Beside the new values keep the old readings.
Require each old lower reading to equal the corresponding
first entry, and each component of \eqref{eq:deltachoice}
at the old top to equal its added reading. These
are binary subgroup conditions even if $j\notin I(P)$.
Here $j$ indexes the equation. Its two inputs are the old
value at $i$ and the augmented value at $i\wedge j$. Both
names lie in $I(P)$ since $T_{i\wedge j}=T_i\cap T_j$. To see
equivariance, suppose
$y\in X'(P)$ lies over $s$ and $p_{v,\mathfrak c}$
is the projection to $\mathfrak c=\mathfrak c(i,j)$
at $v=i\wedge j$. Recovery gives
\[
          \delta_{si}({}^{\tau_i(y)}t)_{sj}
                   ={}^{p_{v,\mathfrak c}(y_v)}\delta_i(t)_j .
\]
Intersect by \eqref{eq:sourceintersection} and project
to the new values. This gives a source for the new
window group and likewise for the preimage of the
prescribed homogeneous group, always using the
unrestricted $X'(P)$. The new values satisfy the
pointwise requirement by \secref{sec:accurateimages}.

The smaller table remains closed under support overgroups
and has one fewer level. Apply the outer induction.
The resulting solution allows recovery at every name,
since every name occurs on a small support. All windows
use the same lower readings. This gives a version-$[0]$
solution preserving the full prescription. It remains
to restore the information in the kernels $R_i$.

\section{Lifting one solution through the quotients}
\label{sec:returnchoice}

We give one lifting argument for a step between consecutive
derived groups and for the final, possibly nonabelian,
kernel. In particular we will never traverse the entire
derived series of an arbitrary group.

\subsection{Unrestricted arrows from prescribed existence}
\label{sec:unrestrictedsolution}

In the original problem or in any version, suppose we
can solve \eqref{eq:commonchoice} with every legal
prescription. Then the unrestricted global groupoid
projects onto the base. For each $g$ prescribe any
$U_P(g)$ value or its image, without extra conditions.
Equation \eqref{eq:choicetransfer} supplies a witness
on every relevant large support. Composition and inversion
are valid window by window.

Next, for each element of $E(P,i)$ prescribe a representative
given by \eqref{eq:trivialreading}, or its image. The
subgroup of global solutions reading in $\calZ_i$ at
$i$ has projection normal in $J_i$ by base surjectivity
and normality of $\calZ_i$ in the stabilizer arrow group.
Its projection contains $E(P,i)$ and therefore is $J_i$.
In a quotient this statement uses the image of the
\emph{original} $\calZ_i$. The required global lifts
can be chosen separately for different coordinates.

\subsection{The abelian correction left by a quotient}
\label{sec:correctiongroup}

In this section $B_i,\calZ_i$ refer to the current
version, including the original if applicable. Let
$\lambda$ be a coordinatewise quotient with kernels
$T'_i\triangleleft B_i$ transported by all single-coordinate
arrows. Fix a prescription $g,P_0,u_0,\calD$. First
form the intersections of \secref{sec:intersectconditions}.
Put $c'=4c$. It suffices to satisfy the prescribed
intersections $\calD[P]$ for
\[
                            P\supseteq P_0,\qquad |P|=c' .
\]
Each original window together with $P_0$ fits in one
of these supports, by completing paired bases. This
also retains the entire $u_0$. Require $b\ge4c'$.
For each $i$ take any such $P$ containing $T_i$ and set
\begin{equation}\label{eq:singleprescribed}
             B_i^0=\operatorname{pr}_i D[P],\qquad
             \calE_i=\operatorname{pr}_i\calD[P].
\end{equation}

These sets are independent of $P$. Take a matrix fixing
$P_0+T_i$ pointwise and moving one choice of support
to the other, using the paired bases of
\secref{sec:choicedata}. Lift it by $d\in J_i\cap G_{P_0}$.
Single-coordinate surjectivity gives an arrow in
$\calC[P,d]$ with reading in $\calZ_i$ at $i$. It
transports the two $D[P]$ groups and fixes $B_i$
pointwise by conjugation. Thus $B_i^0$ is the same.
A large support enclosing both choices supplies a
common element of the two right torsors by the prescribed
witness $z_B$. Thus the torsors agree. Also
$B_i^0\triangleleft B_i$ by $D[P]\triangleleft C[P]$
and single-coordinate surjectivity. For $d\in G_{P_0}$
any $x\in\calB_i(d)$ extends to an unrestricted
intersection arrow on a suitable $P$. Hence
$xB_i^0x^{-1}=B_{di}^0$. Only arrows of the actual
single-coordinate range need such extensions.

We use either of two hypotheses on the kernel.
\begin{enumerate}
\item All $T'_i$ are abelian. Set $W_i=1$.
\item For every $P$ as above, $\prod_{i\in I(P)}T'_i\le C[P]$.
Set $W_i=[B_i^0,T'_i]$.
\end{enumerate}
In both cases
\begin{equation}\label{eq:correctiongroup}
 \begin{gathered}
    W_i\triangleleft B_i,\qquad W_i\le B_i^0\cap T'_i,\qquad
                            \prod_{i\in I(P)}W_i\le D[P],\\
             V_i=(B_i^0\cap T'_i)/W_i\quad\text{is abelian,
                 with trivial conjugation by } T'_i .
 \end{gathered}
\end{equation}
In (ii) take a commutator of a member of $D[P]$ and
a member of $C[P]$ supported only at $i$ with value
in $T'_i$. Normality gives precisely the required
pure factors. The other assertions follow from the
definitions and $W_i$ is transported by the allowed
arrows over $G_{P_0}$.

For an integer $d_1\ge c'$ to be chosen, the conditions
on the quotient will be
\begin{equation}\label{eq:quotientwindows}
 \begin{array}{ll}
    \lambda\calC[Q,d] & |Q|\le d_1,\ \text{all base arrows }d,\\
    \lambda\calD[Q]   & Q\supseteq P_0,\ |Q|\le d_1 .
 \end{array}
\end{equation}
Prescribe $\lambda u_0$. Assume momentarily that there
is a quotient solution $\bar y$ and that the unrestricted
conclusion of \secref{sec:unrestrictedsolution} holds
for the first line. For each $i$ choose $b_i\in\calE_i$
with $\lambda b_i=\bar y_i$ using one $c'$-support.
We correct $b_i$ on the right by elements of $B_i^0\cap T'_i$.
Modulo $W_i$ the allowed corrections on $I(P)$ form
a coset of
\begin{equation}\label{eq:correctionoffset}
       Z_P=\left(D[P]\Big/\prod_{i\in I(P)}W_i\right)
                       \cap\prod_{i\in I(P)}V_i ,
\end{equation}
inside $\prod_{i\in I(P)}(B_i/W_i)$. Indeed the second
line of \eqref{eq:quotientwindows} gives a solution
with the required quotient readings. It differs from
the $b_i$ by elements of $B_i^0\cap T'_i$. All other
solutions differ by the homogeneous intersection.
Every lift of an allowed correction works by
\eqref{eq:correctiongroup}. At names in $I(P_0)$ we
have $B_i^0=1$ and $\calE_i=\{u_{0,i}\}$, so the
prescribed root cannot change.

For every $Q\supseteq P_0$ of width at most $d_1$,
\emph{one} correction works for all such $P\subseteq Q$.
Choose a common preimage $y^Q$ of $\bar y|_{I(Q)}$ in
$\calD[Q]$ by \eqref{eq:quotientwindows}. At every
coordinate of a contained $P$, use $b_i^{-1}y_i^Q$
modulo $W_i$, since $y_i^Q\in\calE_i$ there. Set all
other corrections to zero.

\begin{example}[Why the order of operations matters]
In $D_8\times C_2$, with $D_8$ the dihedral group of
order eight, let $z$ be the nonidentity element of its
derived group and $c_0$ generate the second factor.
The two central subgroups $\angles{c_0}$ and
$\angles{c_0 z}$ have trivial intersection. Their images
modulo the derived group both contain the nonidentity
$\bar c_0$. Even between adjacent derived levels,
projecting the conditions separately can give a value
with no common preimage.
\end{example}

\subsection{One action for all the homogeneous conditions}
\label{sec:actioncorrection}

Let $H$ be the preimage of the source group $G_{P_0}$
in the unrestricted global solution group of the first
line of \eqref{eq:quotientwindows}. It projects onto
$G_{P_0}$ by \secref{sec:unrestrictedsolution}. We do
not require it to stabilize $\bar y$. For transport
of $V_i$ use conjugation by any single-coordinate
preimage of the quotient reading. This is independent
of the choice and respects composition by
\eqref{eq:singleprescribed} and \eqref{eq:correctiongroup}.
On every width-$c'$ support under consideration the
readings of an element of $H$ lift simultaneously in
$\calC[P,d]$ by the first line of \eqref{eq:quotientwindows}.
Hence $H$ transports the whole family of subgroups
\eqref{eq:correctionoffset}. The offsets can move
arbitrarily.

The indices are admissible for $H\to S_{P_0}$ by
restriction to $G_{P_0}$ and pullback. For a bounded
nondegenerate total support $Q\supseteq P_0$ put
$H[Q]=\operatorname{pr}^{-1}(G_Q)$ in $H$, where
$\operatorname{pr}:H\onto G_{P_0}$. If $Q$ supports
the orbit of $i$, then $T_i\subseteq Q$. In this case
$D_H(Q,i)=D^\pi(H[Q]_i)$, with projection to $S_Q$,
has image $D_G(Q,i)\le J_i$ in $G$. The unrestricted
conclusion on the quotient lifts every member of this
image to a reading in $\lambda\calZ_i$ at $i$.
The first test in \secref{sec:twotransferchecks} over
$G_Q$ shows that all of $D_H(Q,i)$ reads in
$\lambda\calZ_i$. Consequently it acts trivially on $V_i$.

For a width-$c'$ support $P\supseteq P_0$ form
\begin{equation}\label{eq:correctionpullback}
 H'=\{(a,h)\in X[P]\times H[P]:
       \text{their images in $G_P$ agree},\quad
                       \lambda a=h|_{I(P)}\}.
\end{equation}
Projection to $H[P]$ is onto by \eqref{eq:quotientwindows}.
Projection to $X[P]$ may fail to be onto. For each
$i\in I(P)$ the group $D_{H[P]}(P,i)$ reads in
$\lambda\calZ_i$. In case (i), $T'_i$ is abelian.
In case (ii), the kernel of $H'\to H[P]$ is the whole
product $\prod_{i\in I(P)}T'_i$. Thus the two alternatives
of the second test in \secref{sec:twotransferchecks}
apply respectively. The equality in
\eqref{eq:correctionpullback} ensures the required
compatibility of original and quotient readings.
We get that $D_{H'}(P,i)$ reads in $\calZ_i$.

Apply \thmref{thm:transfer} to pull the source of
$D[P]$ on $X[P]$ back to $H'$. Use the base $G_P$,
empty additional support and the coordinate embedding
of $C[P]$. By \eqref{eq:sourceintersection} restrict
the outputs to $B_i^0\cap T'_i$, then quotient by $W_i$.
Indeed, writing $L_P=\prod_{i\in I(P)}(B_i^0\cap T'_i)$
and $W_P=\prod_{i\in I(P)}W_i$, we have
$W_P\le D[P]\cap L_P$ by \eqref{eq:correctiongroup}. Hence
\[
   (D[P]/W_P)\cap (L_P/W_P)=(D[P]\cap L_P)/W_P=Z_P .
\]
This identifies the resulting image with the homogeneous
correction group in \eqref{eq:correctionoffset}. The value groups $V_i$
have action through $H[P]$, so compose the external
cover with $H'\onto H[P]$. Theorem~\ref{thm:visible}(iii)
and \eqref{eq:descendfiltration} give uniform filtrations
with bounded supports for $Z_P^\perp$ over $H[P]$.

Now apply \thmref{thm:alloffsets} to $H\to S_{P_0}$.
On the complement of $P_0$ our $P$ have width $c'-a$
and $H[P]$ is precisely the frame stabilizer. Use
\begin{equation}\label{eq:widthd1}
                        d_1\ge\max\{c',a+b_{\rm a}\}
\end{equation}
where $b_{\rm a}$ is from that theorem. By the end of
\secref{sec:correctiongroup}, each support of complementary
width $d_1-a$ has one correction for all conditions
inside it. The theorem gives one correction for all
cosets of \eqref{eq:correctionoffset}. Lift its entries
arbitrarily by \eqref{eq:correctiongroup} to satisfy
the prescribed intersections everywhere. This proves
the desired lift.

\lead{Why the choice of $d_1$ is legitimate}
We need no particular solution group to choose this
bound. The homogeneous argument works for every group
$H$ of source-end tuples of single-coordinate quotient
arrows with the following properties.
\begin{enumerate}
\item $H$ projects onto $G_{P_0}$.
\item For each $i$ and each $s\in J_i\cap G_{P_0}$,
some lift of $s$ in $H$ reads in $\lambda\calZ_i$ at $i$.
The lift may depend on $i$.
\item For each $h\in H$ over $d$ and each width-$c'$
support $P\supseteq P_0$, the whole tuple
$h|_{I(P)}$ lifts to a single member of $\calC[P,d]$.
That member may depend on $P$.
\end{enumerate}
The bounds use only the field, table bounds
and source bounds at the current $c'$. They do not
use $\bar y$ or sources for larger supports. Thus
we first fix a uniform bound in \eqref{eq:widthd1}.
Only then do we invoke the quotient problem with
\eqref{eq:quotientwindows} to get the actual group
and solution.

\subsection{Closing the two inductions}\label{sec:choicebounds}

For the current number of levels prove the result
for each fixed version $[w]$, allowing all the legal
windows of that version, with variable width and
source bounds. Version $[0]$ with prescriptions was
proved in \secref{sec:versionzero} by induction on
strictly fewer levels. Apply \secref{sec:unrestrictedsolution}
to get its unrestricted conclusion as well.

In going from $[w+1]$ to $[w]$ the kernels are abelian,
being adjacent derived quotients or trivial. Apply
case (i) of \secref{sec:correctiongroup}. Choose
\eqref{eq:widthd1} first, then use
\eqref{eq:quotientwindows} as windows for $[w]$.
Section~\ref{sec:intersectconditions} provides sources
for these images of intersections, now with bounds
depending on the chosen $d_1$. The images of
\eqref{eq:choicetransfer} are unchanged, and the same
$z_B$ satisfies all the contained prescribed intersections.
Take its image. By induction on $w$ we have the prescribed
solution and the unrestricted conclusion on the quotient.
The lifting argument gives the prescribed solution for
$[w+1]$, after which \secref{sec:unrestrictedsolution}
gives its unrestricted conclusion.

\lead{Returning to the original table}
For an original $P$ take the source from
\eqref{eq:choicefull} with its external cover and
apply \eqref{eq:localnames} to $I(P)$. Its local support
groups are the maximal ones fixing the names. They
fix the values pointwise by \eqref{eq:fibertrivial}
on the empty additional support. Those belonging to
the top level are minimal by inclusion among these
groups, and each has uniformly bounded multiplicity.
Thus \thmref{thm:visible}(ii) applies.

Indeed $C(P)$ projects onto each single group. For
distinct $i,j\in I(P)$ its pair projection contains
$\calR_{ij}(1)$ by taking a large support containing
both $P$ and $P_{(i,j)}$ in \eqref{eq:choicewindows}.
For $x\in R_i$ and each $j\ne i$ in $I(P)$ we can therefore
choose $a_j$ in the hidden group with $f_i(a_j)=x$ and
$f_j(a_j)=1$. These witnesses may depend on $j$. This proves
$R_i\le P_i$ in \eqref{eq:visiblepure}, also when there is no
such $j$, by surjectivity at $i$. It is the derived subgroup
conclusion of \thmref{thm:visible}(ii) that supplies values
supported at $i$ alone. For a uniformly bounded $w$ we obtain
\begin{equation}\label{eq:finalpure}
             \iota_i R_i^{(w)}\le C(P)
                         \qquad(i\in I(P)\cap\calM).
\end{equation}
On any window missing $i$ a pure value at $i$ restricts
to identity. Therefore every unrestricted intersection
$C[Q]$ still contains the product of all corresponding
pure factors. The quotient from the original table
to $[w]$ meets case (ii) of \secref{sec:correctiongroup}.
Choose \eqref{eq:widthd1} from the original width-$c'$
bounds, apply the proved version $[w]$ with
\eqref{eq:quotientwindows}, then lift and use
\secref{sec:unrestrictedsolution}.

To summarize the quantifiers, at each unquotiented
table first choose $w$ by \eqref{eq:finalpure}. The
first lift requires version $[w]$. Each lift between
adjacent derived levels chooses $c',d_1$ using the
current bounds, obtains the intersection and quotient
source bounds, and then calls for a smaller index.
Only at $[0]$ does \eqref{eq:choicePhi} remove a level
and spend one transfer. The remaining table has no
new indices and $a$ is unchanged. Only now can $w$
be chosen anew. This gives a finite dependency tree.
Take $b_*$ at least four times the largest $a,c,c',d_1$
encountered. Fix $b\ge b_*$ and finally take $n$
sufficiently large. No bound on the derived length of an
arbitrary kernel, the number of actual coordinates or the
order of a global solution group has been used. This proves
\thmref{thm:commonchoice}.\hfill\qedsymbol

\section{Reading a bijection in a bounded number of steps}
\label{sec:directions}

We turn from the abstract choice theorem to the points
in a window. On a single orbit a choice of a bijection
may specify far too much for an individual coordinate
of \thmref{thm:commonchoice}. We will read the bijection
one partition at a time. An affine layer of a partition
is read in all linear directions together.

Keep $S=\SL_n(k)$. In this section $C_P$ denotes the
natural complement of a nondegenerate support $P$.
A frame includes ordered dual bases on the two sides.
When writing inclusion we refer only to subspaces.

\subsection{When pairs force a trivial action}\label{sec:equalpairs}

If $\pi:X\onto S_P$ and $D=D^\pi(X)$ then
\begin{equation}\label{eq:middleleast}
            D^\pi(M)=D\qquad(D\le M\le X).
\end{equation}
Indeed $D$ is normal in $M$ and has no proper normal
lift of its own. Normality in $X$ was used here.

In \eqref{eq:pairin} the algorithm only checks pairs
in the same kernel orbit. On projecting to a direction
this gives a relation $E$ on the quotient. We first
isolate the two properties that suffice for such a
relation. No invariance or transitivity of $E$ is needed.

\begin{lemma}\label{lem:equalpairs}
Suppose the orbits of $X$ on a finite set $Z$ have
size at most $2^{Cn}$ and put $N=\ker\pi$. Suppose
there is a relation $E\subseteq Z^2$ such that
for every $g\in X$,
\begin{equation}\label{eq:equalpairs}
 \begin{aligned}
  &\forall u\in Z\ \exists b\in N:
       &&bu=gu,\qquad (z,b^{-1}gz)\in E\quad\text{for all }z\in Z,\\
  &\forall (u,v)\in E\ \exists b\in N:
       &&(bu,bv)=(gu,gv).
 \end{aligned}
\end{equation}
Then $D$ acts trivially on $Z$. Equivalently
the kernel of the action maps onto $S_P$. Here $|P|$
is bounded, $k,C$ are fixed and $n$ is sufficiently large.
\end{lemma}
\begin{proof}
The first line gives $Nu=Xu$ for every $u$. On
each orbit take a maximal chain of invariant
partitions down to singletons. At a parent $v$, the
stabilizer $X_v$ maps onto $S_P$, since a move can
be corrected by $N$, and $N_v$ is transitive inside
$v$. The child action is primitive, since an intermediate
partition could be transported to all parents and
inserted in the chain. The number of children is at
most $2^{Cn}$. Take a minimal lift inside the stabilizer
of one child and apply \thmref{thm:primitivelayer}
on the complement, using $2C$ for $n\ge2|P|$.

Suppose the children form an affine layer on $U\otimes k^j$,
where $U=C_P$ or $C_P^*$ and $j$ is bounded. If a pair
in $E\cap v^2$ meets distinct children, then every
$s\in S_P$ has a lift $x$ fixing both points by the
second line of \eqref{eq:equalpairs}. This lift preserves
$v$ and fixes both children. Their difference $w\ne0$
satisfies
\[
                         (r(s)\otimes c(x))w=w .
\]
Regard $w$ as a map $(k^j)^*\to U$. Its image is
invariant under every $r(s)$ and has dimension between
one and $j<\dim U$. This contradicts irreducibility.
The pair in $E$ need not give a pure tensor.

Otherwise fix $u\in v$. For any $s$ lift it to $g$
and take $b$ from the first line of \eqref{eq:equalpairs}.
Then $b^{-1}g$ fixes $u$, hence stabilizes $v$. Every
$z\in v$ is sent to its own child since the pair is
in $E\cap v^2$. Thus $b^{-1}g$ fixes all children.
The tensor product of two invertible maps can be
identity only when both are scalar, as is seen on
pure tensors. Choosing $s$ noncentral contradicts
\eqref{eq:primitivelayer}.

Thus on the children of each parent the action kernel
in $X_v$ maps onto $S_P$. Starting at the whole orbit,
if $D$ fixes a parent then $D\le X_v$, and
\eqref{eq:middleleast} makes $D$ act trivially on its
children. Descend to the singletons.
\end{proof}

\begin{example}[Why the same correction must work everywhere]
Use two copies of $k^n$, independent translations,
a common $S$ and an interchange of the copies. Project
to $S$. Take $E$ to consist of the diagonal and all
pairs from different copies. The kernel is transitive
and realizes every prescribed group move of a pair
in $E$, using the two translations independently.
For any $g$ one can also choose $b$ in the kernel so
that $b^{-1}g$ interchanges the copies. This puts
every $(z,b^{-1}gz)$ in $E$, but cannot fix $u$.
The action is faithful. Allowing two different
corrections in the first line would make the lemma false.
\end{example}

\subsection{The direction quotients}\label{sec:directionquotients}

Fix an ordered frame $U$ and $X\onto S_U$ with kernel
$K$ transitive on $O$, $1\le |O|\le2^{Cn}$. Use a
maximal chain as above. Parents on one level are
transported by $K$, so choose the coordinates of
\thmref{thm:primitivelayer} at one parent and transport
them to the others. Each affine layer has at least
$q^{n-|U|}$ children per parent. The child counts multiply
to $|O|$. Combine each stretch of equal-image layers
with the following affine layer into one step, and use
one last step for any remaining equal-image layers.
For $n\ge2|U|$ the number of steps is at most
\begin{equation}\label{eq:directionsteps}
                          J=1+\ceil{2C/\log q}.
\end{equation}
Pad by repeated singleton partitions.

In an old cell $a$ of one step with final affine layer,
take every functional $\phi$ on the first factor of
\eqref{eq:primitivelayer}, including zero. That factor
is $C_U$ or $C_U^*$. Thus the direction $\phi$ is a
functional or a vector on the corresponding complement.
At each parent $v\subseteq a$ of the final layer group
its children by
\begin{equation}\label{eq:directionrelation}
                      (\phi\otimes 1)(y-y')=0 .
\end{equation}
Never merge groups from different parents. Denote the
set of all resulting groups in $a$ by $Z_{a,\phi}$.
There is a surjection $a\to Z_{a,\phi}$ and each parent
contributes at most $q^u$ groups for multiplicity $u$.
For a step with no affine layer use one fixed symbol
as direction and read the new cells directly. In one
old cell the common fibers of all these maps are
\emph{exactly} the new cells, since functionals separate
vectors.

An arrow in $X$ over $s$ carries the relation for
$\phi$ to the one for $s\phi$. Transport both parents
back to the representative using $K$. Formula
\eqref{eq:primitivelayer} there cancels translations
in a difference and acts by an invertible multiplicity
matrix. This preserves the zero test. For a family
of copies permuted by the base, choose the chain and
coordinates on one representative and transport to
other copies by arrows, identifying the natural or
dual factors by their base maps. This is consistent
when the difference of two transports at the representative
belongs to the group $X$ just used. We will check
that condition in each application.

\begin{lemma}\label{lem:onedirection}
Let $V\supseteq U$ be a bounded nondegenerate support
such that $S_V$ fixes $\phi$. Put $M=X_V\cap X_a$
and let $\rho$ be its action on $Z_{a,\phi}$. Then
$M$ projects onto $S_V$ and
\begin{equation}\label{eq:onedirection}
                    \rho D^\pi(M)=1,\qquad \rho M=\rho K_a .
\end{equation}
\end{lemma}
\begin{proof}
Surjectivity follows by transitivity of $K$. The group
$D^\pi(M)$ preserves $a$. Once it fixes all current
parents $v\subseteq a$, it is the least normal lift
in each $M_v$ by \eqref{eq:middleleast}. At an equal-image
layer the child action kernel in $X_v$ projects onto
$S_U$. Its intersection with $M_v$ projects onto $S_V$
since fixing $v$ fixes its ancestor $a$. Thus $D^\pi(M)$
fixes the next children. At a final affine layer $M_v$
acts on the groups at that parent since $S_V$ fixes
$\phi$. Their number is at most $q^u$, bounded independently
of $n$. By \lemref{lem:supportindex} a minimal lift
in $M_v$ is trivial on them. Again the action kernel
is a normal lift, so $D^\pi(M)$ fixes all the groups
at once. This proves the first equality even for
arbitrarily many parents. Use $M=K_a D^\pi(M)$ for
the second.
\end{proof}

\section{Checking a specified bijection}\label{sec:givenbijection}

Take surjections $\Gamma\onto\Theta\xrightarrow{e}S$
and write
\[
                A=\ker(\Gamma\to\Theta),\qquad
                K=\ker(\Gamma\to S).
\]
If there is a cover take it as $\Gamma$. Each orbit
on a finite $\Gamma$-set $Y$ has size at most $2^{Cn}$.
Let $C_*\subseteq Y$ be invariant and $f:C_*\to\Omega$
an equivariant map to an $S$-set. Write
\[
                      C_P=f^{-1}(\Omega^{S_P}).
\]
Here $C_P$ is a point set. Write $\Gamma(\theta)$
for the fiber at $\theta$.

Assume the short-list implication of \defref{def:source}
for $A$ with conclusion on $C_*$. Slots of the two
kinds there are allowed. The first kind has size
$n^{O(1)}$. For each family of the second kind, require
the full inner actions from a normal $I\triangleleft\Gamma$
in $A$ fixing the slot names individually and $C_*$
pointwise. The orbit bound includes the names and
individual points of every slot. There is no bound
on the total number of points.

\begin{theorem}[Membership for one factor]\label{thm:onemembership}
There is $b$ depending only on the field, orbit bound,
list and slot bounds such that for all sufficiently
large $n$, every $\theta\in\Theta$ and every bijection
$u:C_*\to C_*$ with $f(ux)=e(\theta)f(x)$ satisfy
\begin{equation}\label{eq:onemembership}
     u\in\Gamma(\theta)|_{C_*}\quad\Longleftrightarrow\quad
       u|_{C_P}\in\Gamma(\theta)|_{C_P}\quad\text{for all }|P|\le b .
\end{equation}
\end{theorem}

\lead{Proof of \thmref{thm:onemembership}}
Necessity follows by restriction. For sufficiency, remove a
fixed lift of the parameter on the left to reduce to $A$.
For a comparison between
endpoints this requires an actual arrow at that parameter.
Testing only in $K$ could lose the prescribed $\theta$.

\subsection{Allowing additional fixed cells}\label{sec:fixedcells}

For every visible $K$-orbit $\Delta$ take copies
$\beta=(\Delta,U)$ with all ordered frames $U$ up to
width $t_1$ for which $S_U$ preserves $\Delta$.
Orbit names form an $S$-set with orbit sizes at most
$2^{Cn}$. By \thmref{thm:smallindex} choose $t_1$
uniformly so each $\Delta$ has a copy. Its stabilizer
is precisely $\Gamma_U$ and the orbit of a copy has
size at most $q^{2t_1n}$, since the frame determines
the transport of $\Delta$ within this orbit. The map
$f$ is constant on $\Delta$, so $U\subseteq P$ implies
$\Delta\subseteq C_P$. Write
\[
                        I(P)=\{\beta:U\subseteq P\}.
\]
On $\Gamma_U\to S_U$ take the $J$ steps of
\secref{sec:directionquotients}. Use direction names
$t=(\beta,a,\phi)$ and $Z_t=Z_{a,\phi}$ at each step.
Transport by $\Gamma$ is consistent since the right
difference of two transports of one copy lies in its
stabilizer.

Fix a nondegenerate support $Z$. Let $A'\le A$ impose
that on some copies at some steps every cell is
preserved individually, with this collection of
conditions stable under $\Gamma_Z$. Then
$A'\triangleleft\Gamma_Z$. Let $A'[j]$ be the joint
image on the cells through step $j$ on all copies.
A candidate $y$ gives bijections on all these levels
within each copy preserving inclusion. Step zero
has one cell per copy.

For each $j\le J$ and each predetermined bound $z$,
we claim there exists $b_j(z)$ such that for all
$|Z|\le z$ and all such $A'$,
\begin{equation}\label{eq:inductmembership}
 \left.
  \begin{gathered}
     y|_{I(P)}\in A'[j]|_{I(P)}\\
               (Z\subseteq P,\ |P|\le b_j(z))
  \end{gathered}
 \right\}\quad\Longrightarrow\quad y\in A'[j].
\end{equation}
Take $b_0(z)=2(z+t_1)$ so every copy fits with $Z$.
Let $b_j(z)\ge b_{j-1}(z)$. By induction realize the
old cell correspondences simultaneously in $A'$,
then divide on the left by that element. This retains
the local hypotheses and reduces to $y$ fixing all
old cells. Let $A_0$ be the subgroup of $A'$ fixing
the old cells on \emph{all} copies.

\subsection{The joint image of the directions}
\label{sec:jointdirections}

Take $H=\Gamma_Z\to S_Z$ as external group and $A_0$
as hidden group. Use the points $Y$ with $A_0\rtimes H$
acting through multiplication. At each direction name
$t$ take $\Sym(Z_t)$ and the action homomorphism from
$A_0$. This is equivariant under $H$ by
\eqref{eq:directionrelation}. Check the hypotheses of
\thmref{thm:visible}.
\begin{itemize}
\item The orbit size of a name is at most
$q^{2t_1n}2^{Cn}(1+q^n)$, using the number of copies,
cells in a copy and directions. The actual points
retain their orbit bound. In complementary dimension
the exponential constants at most double for sufficiently
large $n$. Apply \lemref{lem:admissibleclosure}.
\item Enclose $Z,U$ and the direction in a bounded
nondegenerate support $V$. Apply \eqref{eq:onedirection}
in $\Gamma_U$ to $\Gamma_V\cap\Gamma_a$. A subgroup
projecting onto $S_V$ fixes $Z_t$ pointwise, so acts
trivially on its symmetric group by conjugation.
\item Given a point permutation and values passing
the lists, first recover one element of $A$ giving
the point permutation on $C_*$ by the original source.
Single-point tests force it to preserve all cells
defining $A'$ and $A_0$. Pair each name with every
point in its old cell in turn. The surjection
$a\to Z_t$ forces the recovered element to give the
entire proposed permutation on $Z_t$. Thus
\eqref{eq:visibleshort} holds with the maximum of the
original arity and two. For type (ii) slots $I$ remains
in $A_0$ because it fixes $C_*$ pointwise, so
\secref{sec:readslot} expands the slots.
\end{itemize}

By \eqref{eq:visiblemembership} some uniform
$c(z)\ge2(z+t_1)$ suffices to determine this joint
image from its projections to
\begin{equation}\label{eq:directionprojection}
       \{t:\beta\in I(P)\}\qquad
                     (Z\subseteq P,\ |P|\le c(z)).
\end{equation}
Indeed add $Z$ back to each complementary support.
A lift fixing $t$ fixes the ordered frame $U$ pointwise,
so $U\subseteq P$. Testing on a superset of each
required index set suffices. No bound is placed on
the number of points inside a support.

\subsection{Correcting a local representative backwards}
\label{sec:backwards}

Take
\begin{equation}\label{eq:membershipwidth}
           b_j(z)\ge\max\{b_{j-1}(z),c(z),
                              \max_{s\le c(z)} b_{j-1}(s)\}.
\end{equation}
Each copy occurs in a local test in \eqref{eq:inductmembership}.
On that copy its local representative fixes each old
cell, sends the new cells as required and respects
the direction partitions by \eqref{eq:directionrelation}.
The induced permutation of $Z_t$ is determined by $y$
alone, since the map $a\to Z_t$ is onto and constant
on each new cell. Use these readings as a candidate
joint tuple.

For $P$ in \eqref{eq:directionprojection} choose
$g\in A'$ realizing $y$ on $I(P)$. We need a
representative in $A_0$. Let $A''\le A'$ also fix all
cells through step $j$ individually on $I(P)$.
The new requirements are invariant under $\Gamma_P$,
so induction is available with $P$ in place of $Z$.
For every $Q\supseteq P$ of width at most $b_{j-1}(|P|)$
take $g_Q\in A'$ realizing $y$ on $I(Q)$. Then
\[
     g^{-1}g_Q\in A'',\qquad
     (g^{-1}g_Q)|_{I(Q),\,\mathrm{old}}
                         =g^{-1}|_{I(Q),\,\mathrm{old}} .
\]
Apply \eqref{eq:inductmembership} for $P,A'',j-1$
to obtain $h\in A''$ agreeing with $g^{-1}$ on all
old cells. Consequently $gh\in A_0$ and it still
realizes $y$ on $I(P)$. This verifies each joint
projection of \eqref{eq:directionprojection}. We
obtain a single element of $A_0$ giving all direction
readings. It realizes $y$ since the directions together
separate the new cells. This proves the induction.

Finally take $Z$ empty, $A'=A$ and $b=b_J(0)$.
The local point hypothesis makes the proposed bijection
preserve each orbit and respect the partitions on
each copy. All copies in $I(P)$ involve only points
in $C_P$, so \eqref{eq:onemembership} supplies the
premise of \eqref{eq:inductmembership}. The last step
gives point correspondences and every orbit has a copy.
This proves \thmref{thm:onemembership}.\hfill\qedsymbol

\section{Choosing an unknown bijection}\label{sec:unknown}

The membership proof started from the proposed images
of all cells. To choose these images, we keep a common
prefix of the cell maps and require that every node
of a witness tree respect it. The next step will add
all the directions of one further level to this prefix.

\subsection{A tree with a labeled overlap on each edge}
\label{sec:prefixtree}

Let $\Theta$ be a finite parameter groupoid, allowing
one or two endpoints. There are arrows between every
pair of endpoints. The maps $e$ from each self-group
onto $S=\SL_n(k)$ are surjective homomorphisms, and
the base maps respect composition and inverse. Use
a cross arrow to identify the bases, keeping the point
sets at the endpoints separate.

Each label $\alpha$ consists of an ordered frame
$U_\alpha$ of width at most $t$ and a fixed kind.
The base moves the frame, so the label stabilizer is
$S_{U_\alpha}$. At each endpoint take point sets
$Y_\alpha$ of sizes between $1$ and $2^{Cn}$, as
a labeled disjoint union. For each nondegenerate
support $P$ of width at most $w$ the visible domain is
\[
                       Y(P)=\coprod_{U_\alpha\subseteq P}Y_\alpha .
\]
The allowed arrows $\calR_P(\theta)$ are tuples of
bijections $Y_\alpha\to Y_{e(\theta)\alpha}$ for the
visible labels, retaining $P$, the parameter and endpoints.
They form a groupoid with support transport
$P\to e(\theta)P$. Restrictions to subsupports are
allowed.

For each endpoint, the self-group of all arrows
\begin{equation}\label{eq:nodesource}
         \coprod_{\theta:\, e(\theta)\in S_P}\calR_P(\theta)
\end{equation}
has a permutation source for the projection to the
self-parameters $e^{-1}(S_P)$ at that endpoint.
The visible set is $Y(P)$, while the cover may act
on a larger set. Use orbit bound $2^{C_1 n}$. The
short lists concern the kernel to the \emph{parameter}.
Slots of both kinds in \defref{def:source} are permitted
with scale $n$. For type (ii), the subgroup giving
the inner actions must lie in the kernel of the cover
to the visible group with parameter. We are given
$C_1$, list and slot bounds as functions of $|P|$.
The nonemptiness hypothesis below supplies surjectivity
onto $e^{-1}(S_P)$ by truncation.

Use a rooted tree with a frame on the root support.
At each node $P$ with positive remaining depth take
all children
\begin{equation}\label{eq:treeedges}
                 (X,Q),\qquad X\subseteq P,\quad X\subseteq Q,
                                      \quad |Q|\le w .
\end{equation}
Both $X$ and $Q$ are nondegenerate and may be empty.
Include all ordered frames on the edge label $X$ and
child support $Q$. A witness chooses one arrow of
$\calR_A(\theta)$ at each node $A$, using one parameter
throughout. Across an edge the arrows must agree on
all of $Y(X)$. Write $B_P^d(\theta)$ for the possible
root values at depth $d$. This tree has a specified
overlap per edge. It is distinct from the tree on
whole window intersections in \eqref{eq:rootswindow}.

Transport the frames, edges and paths by the base
to compose and invert witnesses. One can truncate
the depth, decrease the width bound or restrict the
root to a smaller support, because its children in
\eqref{eq:treeedges} were already allowed at the
original root. Changing only the root frame leaves
the root values unchanged.

\begin{theorem}[Choice for one factor]\label{thm:onechoice}
For fixed $r\ge t$ there are $w\ge r,d$ depending
only on $k,C,t,r$ and the given source bound functions
such that the following holds for sufficiently large
$n$. Suppose all root sets $B_P^d(\theta)$ are
nonempty for $|P|\le w$, all ordered endpoint pairs
and all their parameters. Suppose further that for
every self-comparison and every label $\alpha$ with
$U=U_\alpha$,
\begin{equation}\label{eq:prefixpairs}
          \calR_U(1_\Theta)z=B_U^d(1_\Theta)z
       \quad\bigl(z=(u,v),\ u\in Y_\alpha,\
                        v\in\calR_U(1_\Theta)u\bigr).
\end{equation}
Pairs may have repeated entries. Then for each endpoint
pair and each $\theta$ there is one tuple of bijections
$y$ on all labels with
\begin{equation}\label{eq:onechoice}
                  y|_{Y(P)}\in\calR_P(\theta)\qquad (|P|\le r).
\end{equation}
On any one specified such support one can retain any
entire root value in $B_P^d(\theta)$.
\end{theorem}

\lead{Proof of \thmref{thm:onechoice}}
We choose the bijection one partition at a time. Suppose
the images of the coarser cells have already been chosen.
We must refine them so that a cell receives the same image
in every target tree at this step. We first describe
the choices at a single step. In \secref{sec:alltrees} we
apply \thmref{thm:commonchoice} to make these choices
simultaneously while retaining the prescribed root.

\subsection{Copies of the orbits}\label{sec:prefixcopies}

For a self-comparison put $\Theta_0=\ker e$ and
\[
 K_\alpha=\coprod_{\theta\in\Theta_0}\calR_{U_\alpha}(\theta),
       \qquad
 L_\alpha=\coprod_{\theta\in\Theta_0}B_{U_\alpha}^d(\theta).
\]
For any pair allowed in \eqref{eq:prefixpairs}, each
$x\in K_\alpha$ agrees on the pair with some
$l\in L_\alpha$ at the \emph{same parameter}.
Indeed for $x\in\calR_U(\theta)$ over
$\Theta_0$ choose $\tilde x\in B_U^d(\theta)$. The
difference $\tilde x^{-1}x$ belongs to $\calR_U(1_\Theta)$.
On a prescribed pair realize this difference by a deep
root at parameter one using \eqref{eq:prefixpairs},
then compose with $\tilde x$.

For every $K_\alpha$-orbit $O$ in $Y_\alpha$ take copies
$\beta=(\alpha,O,U)$, using all ordered frames $U$
of width at most $t_1$ containing $U_\alpha$ for which
$S_U$ preserves $O$. For a fixed ordered pair of
endpoints and source label, transport of the orbit
name depends only on the base. Two arrows $x,x'$ with
the same base have $x^{-1}x'\in K_\alpha$. Since
there are arrows over every base element, the orbit
names form an $S$-set under the endpoint identification.
Each orbit of names has size at most $q^{2tn}2^{Cn}$.
By \thmref{thm:smallindex} and enclosing supports
choose $t_1$ so every orbit has a copy.

On that copy use
\[
                 X_\beta=\coprod_{\theta:\,e(\theta)\in S_U}
                                     \calR_{U_\alpha}(\theta).
\]
It projects onto $S_U$ with kernel $K_\alpha$. Use
the $J$ steps of \eqref{eq:directionsteps} on $O$.
Transport between copies through $\calR_{U_\alpha}$.
For two transports with the same source and target
copies and endpoints the right difference lies in
$X_\beta$, as required after \eqref{eq:directionrelation}.
Every arrow at a support containing $U$ transports
these partitions and directions by restriction.

\subsection{One prefix shared by the whole tree}\label{sec:prefix}

A prefix through step $j$ consists of $\theta$ and
bijections of cells through step $j$ at all copies,
preserving inclusion. The copies themselves move by
$e(\theta)$. We keep a groupoid $\Gamma\onto\Theta$
of such prefixes. Initially $\Gamma=\Theta$ since
step zero specifies only the transport of orbit names.

For $\gamma\in\Gamma(\theta)$ on a tree of width $z$
require that the arrow at every node $A$ realize this
prefix on every copy with $U\subseteq A$. Denote the
depth-$s$ set of visible root arrows by $M_P^s(\gamma)$,
a subset of $\calR_P(\theta)$. Every edge still compares
the actual points of the original labels. When forming
a group of roots use the disjoint union over $\gamma$,
whose elements are pairs $(\gamma,m)$ with
$m\in M_P^s(\gamma)$. Both this group and the group of
whole witnesses remember the \emph{entire} prefix,
even the part invisible at that root.

At the current step maintain
\begin{equation}\label{eq:prefixinvariant}
 \begin{gathered}
    M_P^s(\gamma)\ne\varnothing\quad(\text{every }\gamma),\qquad
    B_P^\ell(\theta)\subseteq
       \bigcup_{\gamma\in\Gamma(\theta)}M_P^s(\gamma)
                   \qquad (|P|\le z).
 \end{gathered}
\end{equation}
Here $B$ uses the original width $w$. In the second
assertion the prefix may depend on the desired root
value. For another step require $\ell+1\le d$.

The restrictions of \secref{sec:prefixtree} still
work for a fixed prefix. We can also keep a value at
a specified node $A$ of a target tree of width at
most $z$ and depth $d'$ with $2d'\le s$. Start from
any value of $M_A^s(\gamma)$. Every node is within
distance $2d'$ of the specified one, and each step
of \eqref{eq:treeedges} is legal along the same edge
label in either direction. Traverse the target tree
outwards from $A$, copying branches independently.
This use of a different root depends only on symmetry
of the edge equality.

\subsection{Names of the next directions}\label{sec:directionnames}

For the next step use $t'=(\beta,a',\phi)$ where $a'$
is an old cell and $a'\onto Z_{t'}=Z_{a',\phi}$ is
the direction quotient. The complete prefix transports
$t'$, with orbit size at most $q^{2t_1n}2^{Cn}(1+q^n)$.
Write $K_\Gamma=\ker(\Gamma\to S)$ at an endpoint.
Take all copies
\begin{equation}\label{eq:directioncopies}
 \xi=(t',Q),\quad Q\supseteq U,\quad |Q|\le t_2,\qquad
          S_Q\phi=\phi,\qquad S_Q(K_\Gamma t')=K_\Gamma t'.
\end{equation}
Use ordered frames on $Q$. Apply \thmref{thm:smallindex}
to the orbit name and enclose $U$ and the direction
to choose $t_2$ so every $t'$ has a copy. The orbit
of $\xi$ has size at most $q^{2t_2n}2^{Cn}$. Indeed
after fixing the target frame, the right difference
of two base transports fixes the source frame pointwise
and hence fixes $\beta$ and $\phi$. Only the choice of
old cell remains, bounded by the size of the label's
point set. An occurrence in a tree will in addition
record a path.

Put
\begin{equation}\label{eq:directiongroup}
                        J(\xi)=D_\Gamma(Q,t').
\end{equation}
By the small orbit condition and \defref{def:actualsupport}
this is a support group. Its base support is $Q$ and
it fixes $t'$ and the frame on $Q$. Take all these
groups and all their support overgroups as the table of
\thmref{thm:commonchoice}, one entry per distinct
group. The bound $h_0$ on levels comes from
\thmref{thm:countsupports}. The table bounds use only
$k,C,t,t_1,t_2$. At each $i$ attach all $\xi$ with
$J(\xi)=J_i$. Its ambient arrows over $\gamma$ are
the product of all sets of bijections
$Z_{t'}\to Z_{\gamma t'}$ for these $\xi$, allowing
an empty product. The sizes agree by realizing the
prefix at a node containing $U$ using
\eqref{eq:prefixinvariant}. We will use $z\ge t_2$.
When $P\supseteq Q$ and $J_i=J(\xi)$,
\begin{equation}\label{eq:directionnormal}
             E(P,i)=D^\pi(J(\xi)\cap\Gamma_P)=D_\Gamma(P,t').
\end{equation}
Indeed $J(\xi)\cap\Gamma_P$ is normal in
$\Gamma_P\cap\Gamma_{t'}$ and projects onto $S_P$.
It therefore contains the least normal lift there.
Apply \eqref{eq:middleleast}.

\subsection{One reading on two kinds of witnesses}
\label{sec:twowitnesses}

Take $\Gamma_0=\Gamma_V\cap\Gamma_{t'}$ for $V\supseteq Q$.
It maps onto $S_V$ by \eqref{eq:directioncopies}.
Consider a witness group $\Xi$ above $\Gamma_0$ and
its permutation reading $\psi$ on $Z_{t'}$ at one
specified node. Put $\Xi_0=\ker(\Xi\to S_V)$. We use
two choices.
\begin{enumerate}
\item At a small support $P\supseteq Q$ take $V=P$
and use all root arrows $M_P^s$ with prefix over
$\Gamma_0$ and tree width $z$. The specified node is
the root.
\item For a target tree $\calT$ of width $a$ and depth
$d'$ take an \emph{occurrence} $o=(\eta,\xi)$, where
the support $A_\eta$ at the node contains $U$. It
need not contain $Q$. Remember the entire path from
the root, including the frames of the edge labels.
Take $V$ enclosing all the path frames and $Q$, with
\[
                         |V|\le4(1+d')(1+a+t_2).
\]
Use all full tree witnesses over $\Gamma_0$ and take
$\eta$ as the specified node. The base fixes this path
and $Q$ pointwise, and the prefix fixes $t'$, so the
occurrence is fixed.
\end{enumerate}
In both cases take $z\ge\max\{|V|,a\}$ and $2d'\le s$.
The map $\Xi\onto\Gamma_0$ is onto by
\eqref{eq:prefixinvariant}, with truncation in (ii).
Let $\rho$ denote the action on $Z_{t'}$ in $X_\beta$
of the subgroup with base in $S_V$ preserving $a'$.
Then
\begin{equation}\label{eq:pairchain}
 \rho((L_\alpha)_{a'})\le\psi\Xi_0
         \triangleleft\psi\Xi
         \le\rho((X_\beta)_V\cap(X_\beta)_{a'})
                                =\rho((K_\alpha)_{a'}).
\end{equation}
The right inclusion follows by restricting the node
arrow to $U_\alpha$. The equality is \eqref{eq:onedirection}.

For the left inclusion take an arrow of $L_\alpha$
preserving $a'$. From its original depth-$d$ root
at $U_\alpha$ follow the edge labeled $X=U_\alpha$
to the support $A$ of the specified node. This gives
a root value in $B_A^{d-1}(\theta)\subseteq B_A^\ell(\theta)$
with the same reading on the original label. By
\eqref{eq:prefixinvariant} choose a prefix and an
$M_A^s$ witness. In case (ii) keep this value at $\eta$
by the change of root in \secref{sec:prefix}. Its base
is identity and the old cell is preserved, so the prefix
fixes $t'$ and we have an element of $\Xi_0$. This
choice verifies one projection. It places no prescription
on the later solution.

Write $\sigma:a'\onto Z_{t'}$ for the direction
map. Use the relation
\begin{equation}\label{eq:pairreading}
 E=\{(\sigma u,\sigma v):u,v\in a',\
                           v\in\calR_{U_\alpha}(1_\Theta)u\}.
\end{equation}
The support here is the original $U_\alpha$, even
when the orbit copy uses a larger frame $U$.
For $g\in\Xi$ take $p\in(K_\alpha)_{a'}$ giving its
reading by \eqref{eq:pairchain}. On a pair of preimages
as in \eqref{eq:pairreading}, \secref{sec:prefixcopies}
gives $l\in L_\alpha$ at the same parameter agreeing
with $p$ on both points. It stabilizes $a'$ since it
preserves the partition and one point and its image
are in this cell. By \eqref{eq:pairchain} take
$b\in\Xi_0$ giving the reading of $l$. This proves
the second line of \eqref{eq:equalpairs}.

For the first line take any preimage $u$ of the
specified point and use the repeated pair $(u,u)$.
With this \emph{one} choice of $l,b$, the arrow
$l^{-1}p$ preserves $a'$ and has parameter $1_\Theta$.
For every $y\in a'$ we therefore have
\[
  (\sigma y,\psi(b^{-1}g)\sigma y)
          =(\sigma y,\sigma(l^{-1}p y))\in E.
\]
Equality only of the base matrices would not imply
this membership. Apply \lemref{lem:equalpairs} to
$\Xi\onto S_V$ on the set of size $|Z_{t'}|\le2^{Cn}$
to obtain
\begin{equation}\label{eq:readingsurject}
                       \ker\psi\onto S_V .
\end{equation}
Its image in $\Gamma_0$ is a normal lift and therefore
contains $D_\Gamma(V,t')$.

In case (i), for all $\xi$ attached to one $i$ use
\eqref{eq:directionnormal}. Restrict each permutation
kernel to the same group
$\coprod_{\gamma\in E(P,i)}M_P^s(\gamma)$. These
normal subgroups all map onto the perfect $E(P,i)$
and so does their intersection. Thus every element
of $E(P,i)$ has a root arrow acting identically on
all readings at this entry. At an empty entry this
is automatic. This verifies \eqref{eq:trivialreading}.
In case (ii) we need only the weaker
\eqref{eq:readingsurject} in the occurrence stabilizer.

\section{One choice shared by all witness trees}\label{sec:alltrees}

The direction names are now defined independently
of a particular occurrence in a tree. We have to
justify using one and the same value wherever the
same name occurs. We first let a single tree make
all its choices independently at different nodes.
We then impose equality of readings in its tests by
referring to a common tuple of unknowns. The final
step checks the source for that joint constraint.

\subsection{Projecting the image of one tree}\label{sec:onetreeread}

Fix a target tree $\calT$ of width $a$ and depth $d'$
with root frame $P_*$. For $\gamma\in\Gamma$ write
$\calW_\calT(\gamma)$ for the set of readings of whole
witnesses of that prefix at \emph{all} occurrences
$o=(\eta,\xi)$. Recall that $U\subseteq A_\eta$ suffices.
Each reading is a bijection $Z_{t'}\to Z_{\gamma t'}$.
For now two occurrences of the same $\xi$ need not
have equal values. If an actual root arrow $m_*$ can
be realized in this tree, write
$\calW_\calT(\gamma;m_*)$ for the readings keeping
this arrow.

These sets are right torsors for the homogeneous groups
$W,W^0$, respectively. In $W$ the prefix is identity,
and in $W^0$ additionally the actual visible arrow
at the root is identity. Take right differences node
by node. Also $W^0\triangleleft W$ since every tree
arrow conjugates the root identity condition to itself
at the target root.

\lead{A cover of all node witnesses}
At one endpoint take the whole group of tree witnesses
above $\Gamma_{P_*}$. It projects onto $\Gamma_{P_*}$
by \eqref{eq:prefixinvariant} and truncation. Add
independent original covers at the nodes to obtain
$\widehat\Xi_\calT$. Here is the construction.

For each $\Gamma_{P_*}$-orbit of nodes choose one
representative $\eta_0$. For each node $\eta$ in that
orbit choose a base transport from the representative
to the node, a parameter $\theta_\eta$ above it and
a lift $r_\eta\in\calR_{A_{\eta_0}}(\theta_\eta)$.
Use identities at the representative. Given a witness
whose node arrow $m_\eta$ takes $\eta$ to $\eta'$,
the arrow and parameter
\begin{equation}\label{eq:treeconjugate}
               r_{\eta'}^{-1}m_\eta r_\eta,\qquad
                    \theta_{\eta'}^{-1}\theta\theta_\eta
\end{equation}
have base fixing the representative frame pointwise.
Thus we may choose any preimage in the cover of
\eqref{eq:nodesource} at the representative. Record
one such preimage per node. In composition multiply
the preimages at the matching intermediate node.
The identifications in \eqref{eq:treeconjugate} cancel.
This gives a finite group mapping onto the witness
group. Copy the representative's actual point set at
each node and identify the visible part using $r_\eta$.
The normal subgroups
\[
 \begin{aligned}
       B_\calT&=\ker(\widehat\Xi_\calT\to\Gamma_{P_*}),\\
       B_\calT^0&=\{b\in B_\calT:\text{the original visible
                              root arrow is identity}\}
 \end{aligned}
\]
have images $W,W^0$ in the occurrence permutations.

\lead{Applying the visible values theorem}
Take $B^\dagger=B_\calT$ or $B_\calT^0$, use
$H=\widehat\Xi_\calT\to S_{P_*}$ as external group
and $B^\dagger$ as hidden group. Its semidirect product
with $H$ acts on actual points by multiplication. Use
the occurrences as names, each with its symmetric
group as values and with $H$ transporting them by
conjugation by witness readings. We check the three
inputs of \thmref{thm:visible}.

\begin{enumerate}
\item Each point orbit increases over the original
bound by at most the number of nodes. Counting the
frames along a path bounds this number by
\begin{equation}\label{eq:nodecount}
                    \left(1+\sum_{u\le a}q^{2un}\right)^{2d'+1}.
\end{equation}
The same bound works for slot names. For occurrences
multiply the node bound by the orbit bound after
\eqref{eq:directioncopies}, still $2^{O(n)}$. This
gives admissibility. The type (ii) inner action subgroup
at each node may be inserted independently because
its image in the original visible group with parameter
is identity. It belongs to $B_\calT^0$. The product
over a node orbit is normal by original normality and
\eqref{eq:treeconjugate}. Thus both types of slots can
be expanded by \secref{sec:readslot}.
\item Use \eqref{eq:readingsurject} in case (ii) for
an occurrence. The tree witnesses fixing $Z_{t'}$
pointwise there project onto $S_V$ for a bounded
support containing the path and $Q$. Taking preimages
in the cover does not change this reading. Thus the
pointwise kernel on the entire symmetric group in the
name stabilizer has the required projection.
\item In $B^\dagger$ every node is fixed and $\theta=1_\Theta$,
so the representative parameter in \eqref{eq:treeconjugate}
is identity. A permutation passing the lists preserves
node copies by single-point tests. Apply the original
source at each node to recover one visible arrow with
identity parameter there. Single-point tests force
each old cell to be preserved and, for $B_\calT^0$,
every original root point to be fixed. Test the two
copies of each original point at the two ends of an
edge. These pairs force agreement on all of $Y(X)$.
The recovered node arrows therefore give a whole tree
witness in the required kernel after choosing preimages.
Pair each occurrence with each original point of its
old cell in the same node. The surjection $a'\to Z_{t'}$
forces the proposed value to be exactly the permutation
induced by this witness. The action on other hidden
points need not be recovered. The maximum of the
original list bound and two suffices.
\end{enumerate}

By \eqref{eq:visiblemembership} take a uniform $c\ge a$
such that each of the nonempty torsors above is
determined by its projections to all the sets
\begin{equation}\label{eq:occurrenceprojection}
 \begin{aligned}
  \calO_\calT(P)=\{(\eta,\xi):\ &P\text{ contains }Q
           \text{ and all node and edge frames}\\
                   &\text{on the path to }\eta\},
                \quad P\supseteq P_*,\quad |P|\le c .
 \end{aligned}
\end{equation}
Indeed take a support on the complement of the root
and add the root back. A lift fixing an occurrence
must fix all those ordered frames, so they lie in
$P$ on both sides. Testing the possibly larger projection
suffices. Remove one witness for the coset statement.
Take $c$ at least $a$ plus the maximum of the visible
widths for the two kinds of torsors and all root widths
up to $a$. These widths use only the original sources
up to width $a$, the target tree width and depth,
$t_1,t_2,C$ and the field. In particular the bound
works uniformly over the larger trees used below.

\subsection{Using the same unknown at all occurrences}
\label{sec:sameunknown}

Apply \thmref{thm:commonchoice} with base groupoid
$\Gamma$, small width $a$ and large width $b$. On
the table from \eqref{eq:directiongroup} take
\begin{equation}\label{eq:treetransfer}
 \begin{aligned}
      Z_D^u(\gamma)&=\im_{I(D)} M_D^{d'+u}(\gamma)
                           &&(0\le u\le h_0,\ |D|=b),\\
      U_P(\gamma)&=\im_{I(P)} M_P^s(\gamma)&&(|P|=a).
 \end{aligned}
\end{equation}
These images read the permutations of every $\xi$
attached to each indicated entry. When $J(\xi)\in I(P)$
its $Q$ is contained in $P$, so the root can read it.
Use trees of width $z$ for these $M$ with
\begin{equation}\label{eq:treewidths}
 \begin{aligned}
        z&\ge\max\{b,4(1+d')(1+a+t_2)\},\\
        s&\ge\max\{d'+h_0+1,2d'\}.
 \end{aligned}
\end{equation}
One edge with $X=P$ for a common small $P$ transfers
the readings from $D$ to $D'$ or from $P$ to any
containing large support. This gives
\eqref{eq:choicetransfer}. Case (i) of
\secref{sec:twowitnesses} supplies \eqref{eq:trivialreading}.
Now obtain the single-coordinate ranges $\calB_i(\gamma)$
and their identity groups $B_i$ by
\secref{sec:accurateimages}.

For $|P|\le c$ choose $v_i\in\calB_i(\gamma)$ at
$i\in I(P)$. For each target tree rooted at a frame
$P_*\subseteq P$ require
\begin{equation}\label{eq:alloccurrences}
       \big((v_{J(\xi)})_\xi\big)_{o=(\eta,\xi)\in\calO_\calT(P)}
                  \in\calW_\calT(\gamma)|_{\calO_\calT(P)} .
\end{equation}
The subscript $\xi$ selects its component at the entry
$J(\xi)$. The same $\xi$ uses the same value at all
nodes. The resulting set is $\calC(P,\gamma)$.
For a designated width-$a$ root frame $P_0$ and
$m_0\in M_{P_0}^s(\gamma)$, in each $P\supseteq P_0$
add the test with $\calW_\calT(\gamma;m_0)$ on the
right at the tree with that specified root. This gives
$\calD(P)$. Take the entire reading of $m_0$ as $u_0$.

\lead{Checking containment}
Take an $M_D^{d'}$ root value for $D\supseteq P$.
At every node whose entire path is inside $P$ use
the restriction of that same root value. When a path
first leaves $P$, its edge label $X$ is still inside
$P$. We can follow this edge from $D$ directly to
the required child support, obtaining a subtree of
depth at least $d'-1$. Copy branches separately.
Even if the path later returns to $P$, its occurrences
are no longer tested by \eqref{eq:occurrenceprojection}.
This proves the left inclusion of \eqref{eq:choicewindows}.

With a prescription, follow the edge $X=P_0$ from
$m_0$ to each large $D\supseteq P_0$. By
\eqref{eq:treewidths} we get one $M_D^{d'+h_0}$ root
value keeping the entire $m_0$ on $Y(P_0)$. Use this
same root value in the preceding construction for
every $P\subseteq D$. This gives the required common
witness on $D$.

\lead{Checking transport}
The unrestricted window arrows form a groupoid by
composing and inverting the tree witnesses in
\eqref{eq:alloccurrences} node by node. For the
prescribed homogeneous group replace $W$ by $W^0$
on the designated tree. An unrestricted allowed arrow
has an actual tree witness on the tested occurrences,
so conjugation transports the root identity condition.
A prefix in $\Gamma_{P_0}$ fixes the root frame pointwise
even if it moves $P$. This gives normality and transport
in \eqref{eq:choiceprescribed}, without needing the
offsets to be transported.

\subsection{One source for the joint constraint}
\label{sec:treesource}

Use the unrestricted $X(P)\to\Gamma_P$ of
\eqref{eq:choicefull}. Its indices $i\in I(P)$ are
admissible by \eqref{eq:localnames}. By
\secref{sec:accurateimages}, $\calZ_i$ projects onto
$J_i$. Single-coordinate surjectivity and the first
test of \secref{sec:twotransferchecks} give the pointwise
condition on $B_i$. Each target tree with root frame
$P_*\subseteq P$ is preserved separately by $X(P)$.
Call this family $\calL$.

Take the group $F$ of all tuples
\begin{equation}\label{eq:treecover}
           (h,(x_\calT)_{\calT\in\calL})
             \in X(P)\times\prod_{\calT\in\calL}\widehat\Xi_\calT
\end{equation}
such that $x_\calT$ and $h$ have the same prefix and
the same readings on $\calO_\calT(P)$ for every $\calT$.
Here $h$ uses the left side of \eqref{eq:alloccurrences}
and the tree uses its actual node readings.
For each $h$ take witnesses and cover preimages separately
using \eqref{eq:alloccurrences}. Thus $F\onto X(P)$.
The equalities are preserved by composition and
inverse because the base transports the tested
occurrences. Use this same unrestricted $F$ even
for the prescribed homogeneous group.

To obtain $C(P)$ use $B_\calT^\dagger=B_\calT$ everywhere.
For $D(P)$ use $B_\calT^0$ at the designated root tree
only. With one tuple $v$ for all trees, take the hidden
group of all
\begin{equation}\label{eq:treehidden}
 \begin{gathered}
      (v,(b_\calT)_{\calT\in\calL})\in
        \prod_{i\in I(P)}B_i\times
                  \prod_{\calT\in\calL} B_\calT^\dagger,\\
        (v_{J(\xi)})_\xi=\rho_o(b_\calT)
        \quad(\calT\in\calL,\quad o=(\eta,\xi)\in\calO_\calT(P)),
 \end{gathered}
\end{equation}
where $\rho_o$ is the permutation reading there.
Call this group $A$. The visible homomorphisms read
$v_i$, with image precisely the desired homogeneous
group. The group $F$ acts by conjugation on the
components. Its defining equalities in \eqref{eq:treecover}
preserve \eqref{eq:treehidden} and the action on the
visible groups factors through $X(P)$.

The actual points are the labeled disjoint union of
all node cover points of all trees. The action of
$A\rtimes F$ on the copy for $\calT$ uses $b_\calT x_\calT$.
The orbit bound of \secref{sec:onetreeread} remains
valid because tree names are fixed. The type (ii)
inner action subgroup of each node can be included
in \eqref{eq:treehidden} with $v=1$ and all other
nodes identity, since its original visible action
is trivial. Take products over the node orbits in
\eqref{eq:treeconjugate}. These kernel elements remain
available even if $A\to B_\calT^\dagger$ is not onto.

For \eqref{eq:visibleshort}, single-point tests first
preserve every tree and node copy. In each tree use
the original sources and the edge tests as in
\secref{sec:onetreeread} to recover $b_\calT$ giving
the proposed permutation on the original points at
the nodes. Each proposed $v_i$ already belongs to
$B_i$. For every tested occurrence pair the name
of $v_{J(\xi)}$ with one original point of its old
cell in the indicated node, for each such point.
Surjectivity onto $Z_{t'}$ forces every required
equation of \eqref{eq:treehidden}. Components without
an equation retain their proposed values. Thus the
recovered $b_\calT$ together with the same $v$ give
an element of $A$. Again the maximum of the original
arity and two suffices. Expand slots afresh under
$A\rtimes F$ using \secref{sec:readslot}.

This proves the source requirement for each homogeneous
group in \eqref{eq:choicefull}. Parallel products have
increased neither the list bound nor the orbit bounds
for points, slot names and occurrences. The newly
expanded ordered tuples need only be admissible.
All source bounds use just the target width and depth,
$c$, the table parameters and the original bounds
already given. The orders of $B_i$, the hidden groups
and the choices $b,z,s$ do not enter.

\subsection{Extending the prefix and returning to points}
\label{sec:prefixfinish}

Suppose the next step needs width $z_1$ and depth $s_1$.
First choose $a\ge\max\{1,z_1,t_2\}$ satisfying both
small-support requirements of \secref{sec:choicedata}
and take $d'\ge\max\{1,s_1\}$. Next choose $c$ by
\eqref{eq:occurrenceprojection}. The preceding source
bounds let \thmref{thm:commonchoice} choose $b$. Only
then choose $z,s$ by \eqref{eq:treewidths}. We need
the original source bounds only at widths at most $a$,
which has already been fixed when those bounds are used.

Fix $\gamma$ and choose one tuple $v$ by \thmref{thm:commonchoice}.
In each target tree $\calT$ repeat the same $v$ as on the
left of \eqref{eq:alloccurrences}. The repeated tuple passes
every projection in \eqref{eq:occurrenceprojection}. Hence
there is a witness for $\calT$ realizing \emph{all} occurrences
simultaneously. The witness may depend on $\calT$, whereas
$v$ is common to all trees. On a designated tree the witness
retains the entire original arrow $m_0$. For each
$t'$ every node containing $U$ reads all its $Q$-copies
at once. Their permutations are therefore identical.
Such nodes exist since $a\ge t_2$. Within an old cell
all directions separate the new cells jointly and
are realized by a single node arrow. Hence they determine
a bijection of the new cells, realized at every node
containing that copy.

Let $\Gamma'$ consist of all extensions of the prefix
by new cell maps that are realizable in \emph{every}
target tree. Composition and inversion work by
transporting trees. We have proved $\Gamma'\onto\Gamma$,
retaining $m_0$ when prescribed. Restricting width
and depth gives the first assertion in
\eqref{eq:prefixinvariant} for the next step.

For the other assertion let $|P|\le z_1$ and
$m\in B_P^{\ell+1}(\theta)$. Enclose $P$ in a support
$P_0$ of width $a$. Follow the edge $X=P$ to $P_0$
to get $m_0\in B_{P_0}^\ell(\theta)$ preserving $m$.
The second assertion of \eqref{eq:prefixinvariant}
chooses $\gamma$ with $m_0\in M_{P_0}^s(\gamma)$.
Use the prescribed construction for the tree rooted
at $P_0$. Restrict the resulting root to $P$ and
truncate to $z_1,s_1$. This proves the next second
assertion with $\ell$ increased by one.

\lead{The complete width and depth choice}
Set $z_J=4(r+t_1+1)$ and $s_J=1$. Work backwards $J$
times by the preceding rule, taking each width and
depth at least as large as its successor. Set
\begin{equation}\label{eq:prefixbounds}
             w=z_0,\qquad d=s_0+J,\qquad
                \ell_j=s_0+j\quad(0\le j\le J).
\end{equation}
The initial prefix through step zero is determined
by the base and is respected on every tree, so
\eqref{eq:prefixinvariant} follows from nonemptiness
and truncation. At every subsequent step $\ell_j+1\le d$
for both \eqref{eq:pairchain} and the prescribed
construction. Each uses one edge in the original
tree. They are separate choices and need not use
the same subtree. At the end $\ell_J=d$.

Fix $\theta$ and choose a \emph{single} final prefix
$\gamma_*$. For a prescribed $B_P^d(\theta)$ root
value use the second assertion of \eqref{eq:prefixinvariant}
to choose one realizing that value. All copies now
give point maps. Two copies of one orbit fit together
in width at most $4t_1$. By the first assertion they
are realized by the same original point arrow and
hence agree. Orbit destinations are permuted by the
base, giving the bijections $y$ on all labels.

Finally, for $|P|\le r$ take one $M_P^1(\gamma_*)$
root value, using the prescribed one where applicable.
For each original orbit in $Y(P)$ separately enclose
one frame copy with $P$, at width at most $2(r+t_1)$.
From the \emph{same} root value follow the edge $X=P$
to that support. The final prefix on this orbit must
agree with the root value. Thus one root arrow agrees
with $y$ on the whole of $Y(P)$. This proves
\eqref{eq:onechoice} and the prescription in
\thmref{thm:onechoice}.\hfill\qedsymbol

\section{Removing a single factor}\label{sec:removefactor}

We can now return to the tree of \eqref{eq:rootswindow},
where each edge tests a whole intersection. We will
pass from many small domains to larger ones. Two
questions arise at each passage.
\begin{itemize}
\item Can we choose maps on the small domains that
specify one bijection on a larger domain?
\item Once this bijection has been specified, is it
the restriction of a single allowed group element,
and can we attach a witness at every child?
\end{itemize}
Theorems~\ref{thm:onechoice} and~\ref{thm:onemembership}
answer these questions in that order. The second
question also determines how much agreement we must
ask for in the first.

\subsection{The two domain families}\label{sec:twofamilies}

Keep the data $\pi:G\onto H$, $K=\ker\pi$, $Y$ and
the source of \secref{sec:source}. Take $S=\SL_n(k)$,
\[
  \vartheta:\Theta\longrightarrow H,\qquad e:\Theta\onto S
\]
with both maps homomorphisms. No injectivity or
surjectivity is required of $\vartheta$. Assume
$G\times_H\Theta$ preserves every member of a finite
family $\calD$ of subsets of $Y$. Let $f:Y\onto\Omega$
satisfy
\[
         f(gy)=e(\theta)f(y)
                    \quad\text{whenever }\pi g=\vartheta(\theta)
\]
for an $S$-set $\Omega$. In particular $f$ is constant
on every $K$-orbit. For nondegenerate supports put
\begin{equation}\label{eq:finefamily}
 L_P=f^{-1}(\Omega^{S_P}),\qquad D_P=D\cap L_P,\qquad
 \calE(w)=\{D_P:D\in\calD,\ |P|\le w\}.
\end{equation}
These are families with labels, so two equal subsets
can be kept separately. All are $K$-invariant. Write
$U_D^i$ for \eqref{eq:rootswindow} on $\calD$ and
$M_{D_P}^i$ for the same construction on $\calE(w)$.
Writing $\theta$ as parameter means evaluating at
$\vartheta(\theta)$ and keeping $\theta$ as part of
the data.

\begin{lemma}\label{lem:removefactor}
Fix $k$, the exponential bound on $|Y|$ in dimension
$n$, the source bounds in that dimension, the arity
bound $c_0\ge2$, an output depth $s\ge0$ and a width
$r_*$ to retain. There are constants $w\ge r_*,d$
such that for every sufficiently large $n$,
$\calP_{\rm in}(\calE(w),d)$ implies
$\calP_{\rm in}(\calD,s)$ and
\begin{equation}\label{eq:keepcoarse}
       M_{D_P}^d(h)\subseteq U_D^s(h)|_{D_P}
      \qquad(D\in\calD,\ |P|\le r_*,\ h\in H)
\end{equation}
at all endpoint pairs and independent transports.
The constants are independent of the numbers of
domains, tables and indices.
\end{lemma}

\lead{Proof of \lemref{lem:removefactor}}
We induct on the depth required on the larger domains.
The induction must preserve a specified restriction at
the root. To see how large that restriction must be, we
first determine how to test agreement with a child on
the entire intersection.

\subsection{Testing an entire intersection}\label{sec:testingintersection}

Fix transported endpoints. Suppose at stage $a>0$
all $U_E^{a-1}(\theta)$ are nonempty at all ordered
endpoint pairs and parameters. Put $C=D\cap E$.
For a bijection $v:C\to C$ moving the fibers according
to $e(\theta)$ we have, for a fixed $b$,
\begin{equation}\label{eq:testintersection}
 v\in U_E^{a-1}(\theta)|_C
    \quad\Longleftrightarrow\quad
 v|_{C\cap L_P}\in U_E^{a-1}(\theta)|_{C\cap L_P}
                                        \quad(|P|\le b).
\end{equation}
There is a second version with $C=D$ and all actual
lifts of $\vartheta(\theta)$ in place of $U_E^{a-1}(\theta)$,
with no table tests.

To prove the first version use a whole depth-$(a-1)$
tree rooted at $E$. Give every node an independent copy
of the cover $\widehat G$ and its point set, including
hidden points. In a self-comparison take the group
of witnesses with a common $\theta$, retaining the
lift at each node. The group maps onto $\Theta$ by
nonemptiness. Each node domain is preserved, so
multiplication at corresponding nodes preserves the
edge equations. Read $C$ at the root. The same
construction works for arrows between the endpoints.
One such arrow at the required parameter identifies
the question with membership at identity by left
division. Its restriction on $C$ is a bijection since
$C$ is invariant under the paired action.

We check the source for \thmref{thm:onemembership}.
In the kernel to $\Theta$, every node uses an element
over $K$. Suppose a permutation passes the short
tests of length at most
\begin{equation}\label{eq:jointlist}
                         h'=\max\{h_{\rm src},c_0,2\},
\end{equation}
where $h_{\rm src}$ is the given list bound. A one-point
test keeps each copy in place. The original source
supplies one element of $K$ per node realizing all
its actual point images. Each individual table entry
is preserved by testing its at most $c_0$ arguments,
since its index is fixed at identity. Each equality
on an edge requires just a pair of point images.
Consequently these elements, with arbitrary lifts,
witness the given images on $C$. Invisible inner
actions on slots remain available independently at
each node. Every node is fixed as a label, so the
orbit bound is unchanged however many nodes are used.

Now \eqref{eq:onemembership} gives \eqref{eq:testintersection}.
For its second version take the original cover pulled
back to $\Theta$ and read $D$. We take $b$ large
enough for both versions and all $1\le a\le s$.
When $s=0$ only the second version is needed.

\subsection{Choosing the widths backwards}\label{sec:backwidths}

Let $t$ bound a nondegenerate support for each $\omega$
by \thmref{thm:smallindex}, since $|\Omega|\le |Y|$.
Set $r_s=\max\{b,r_*,2t,1\}$. In order $a=s,\ldots,0$ set
\begin{equation}\label{eq:backwidths}
     t_a=\max\{t,r_a\},\qquad r'_a=r_a+2c_0t_a .
\end{equation}
Use \thmref{thm:onechoice} with label width $t_a$
and requested width $r'_a$ to get $w_a,d_a$. For
$a>0$ set $r_{a-1}=\max\{r_s,w_a\}$. The source bounds
for this use are the original orbit and slot bounds
and \eqref{eq:jointlist}, as verified below. Set
\begin{equation}\label{eq:backdepths}
        w=\max_a w_a,\quad \ell_{-1}=-1,\quad
         \ell_a=\ell_{a-1}+1+d_a,\quad
         d=\ell_s=s+\sum_{a=0}^s d_a .
\end{equation}

Assume $\calP_{\rm in}(\calE(w),d)$. We prove in
increasing order $0\le a\le s$ that
\begin{equation}\label{eq:upward}
          M_{D_P}^{\ell_a}(\theta)\subseteq U_D^a(\theta)|_{D_P}
                                  \qquad (|P|\le r_a)
\end{equation}
simultaneously for all $D$, transports, endpoints and
$\theta$. The left side is nonempty by truncation.
In particular after stage $a-1$ the hypotheses needed
in \eqref{eq:testintersection} are available.

\subsection{Constructing the local arrows}\label{sec:constructlocal}

At stage $a$ fix $D$. For every $\omega\in f(D)$
take every ordered frame $F$ of width at most $t_a$
with $S_F$ fixing $\omega$. Use labels and copies
\[
             \alpha=(\omega,F),\qquad
                  Y_\alpha=D\cap f^{-1}(\omega).
\]
The kind in \secref{sec:prefixtree} is the $S$-orbit
of this label. Indeed the kind and $F$ determine
$\omega$, since the stabilizer of the ordered frame
fixes $\omega$. On the two transported endpoints
use the same point sets, as separate copies. For the
parameter groupoid put a copy of $\Theta$ between
each ordered pair of endpoints.

For each $|P|\le w_a$ start with an $x\in R_{D_P}(\theta)$.
When $a>0$ also require
\begin{equation}\label{eq:coarseedges}
 \forall E\in\calD\quad\exists u_E\in U_E^{a-1}(\theta):
               \quad x|_{D_P\cap E}=u_E|_{D_P\cap E}.
\end{equation}
For $a=0$ omit this condition. Project the allowed $x$
to all copies with $F\subseteq P$, and use precisely
these projections as $\calR_P(\theta)$. For $|P|\le r_a$
we read all of $D_P$, because each name fixed by
$S_P$ can use a frame of $P$ itself. At a larger
support we still test the full $D_P$ before projection.

The resulting arrows compose and invert. Indeed they
send $D_P$ to $D_{e(\theta)P}$ and preserve each
$E$. Compose witnesses in \eqref{eq:coarseedges}
separately for each $E$, matching the entire intersection
at the intermediate endpoint. Restrictions to $P'\subseteq P$
are allowed since $D_{P'}\subseteq D_P$ and the equality
test only becomes weaker.

For \eqref{eq:nodesource} use one covered node for
$x$, one independent covered tree per $E$ when $a>0$,
and duplicate the visible copies by point equalities
with the first node. Over $S_P$ every visible label
is fixed. Every node of every coarse tree is fixed
as well. The group of these witnesses surjects onto
the self-arrows by construction. The argument of
\secref{sec:testingintersection}, including the new
two-point equalities, gives the bounds used in
\eqref{eq:backwidths}. Each old invisible normal
subgroup acts trivially on the projected arrows with
parameter. In particular $w_a$ does not feed back into
the choice of $t_a$.

\subsection{Passing just the required pairs}\label{sec:passingpairs}

Every fine root of depth $\ell_{a-1}+1$ at $D_P$,
$|P|\le w_a$, satisfies the defining conditions above.
For $a=0$ this is the depth-zero definition. For
$a>0$ take an edge to $E_P$. Its child extends by
the previous \eqref{eq:upward} since $w_a\le r_{a-1}$.
Now $D_P\cap E_P=D_P\cap E$, proving
\eqref{eq:coarseedges}. With the remaining $d_a$ levels
use just the domains $D_Q$ for this $D$. For each
edge $(X,Q)$ of \eqref{eq:treeedges}, equality on
$D_P\cap D_Q$ gives equality on every copy visible
in $X$. Copy subtrees if several labels require the
same child. We have proved that
\begin{equation}\label{eq:projectB}
 M_{D_P}^{\ell_a}(\theta)
         \ \text{projects into}\ B_P^{d_a}(\theta)
                          \qquad (|P|\le w_a).
\end{equation}
Thus all the required root sets are nonempty.

Fix a self-comparison and a label with $U=U_\alpha$.
Take a pair $z=(u,v)$ allowed by \eqref{eq:prefixpairs}.
Its underlying two points lie in a \emph{single}
$K$-orbit $\Delta$, because every $\calR_U(1_\Theta)$
arrow is read on this copy from one element of $K$.
The domain $D_U$ contains all of $\Delta$. Identifying
the copy with its underlying points just for this
calculation, we have
\begin{equation}\label{eq:paircycle}
 \begin{aligned}
 \calR_U(1_\Theta)z
       &\subseteq R_\Delta(1)z
        \subseteq M_{D_U}^{d}(1)z
        \subseteq M_{D_U}^{\ell_a}(1)z\\
       &\subseteq B_U^{d_a}(1_\Theta)z
        \subseteq\calR_U(1_\Theta)z .
 \end{aligned}
\end{equation}
The first inclusion is by restriction with \emph{all}
current tables, the second is the fine-family
\eqref{eq:pairin}, and the next two use truncation
and \eqref{eq:projectB}. This proves \eqref{eq:prefixpairs}.
Using arbitrary pairs from the same copy would have
left the second inclusion unjustified.

\subsection{Returning to the actual points}\label{sec:actualpoints}

Take any root on the left of \eqref{eq:upward}.
Prescribe its entire visible projection by
\eqref{eq:projectB} and apply \thmref{thm:onechoice}.
This yields one tuple on the labels which is allowed
on each support of width at most $r'_a$. Two frames
of the same fiber fit together in width at most
$4t_a\le r'_a$. Their readings must agree since on
that support both are projections of the same actual
map. Thus the tuple defines a bijection $v:D\to D$
moving fibers according to $e(\theta)$. It retains
the specified root on all of $D_P$.

For every $|Q|\le b$, the restriction to $D_Q$ is read
in full from an actual arrow. The version of
\eqref{eq:testintersection} without tables shows that
$v$ comes from one actual lift. For a table entry,
enclose supporting frames for its at most $c_0$
points in width at most $2c_0t_a$. A single arrow
on that support verifies the entry, including transport
of the index by $\vartheta(\theta)$. Therefore $v$
is in $R_D(\theta)$. This lift preserves every member
of $\calD$, so $v(D\cap E)=D\cap E$ for every $E$.
For $a>0$, apply \eqref{eq:coarseedges} at all $|Q|\le b$, then
\eqref{eq:testintersection} separately for each $E$.
This gives one $u_E$ agreeing on \emph{all} of
$D\cap E$. Hence $v\in U_D^a(\theta)$, proving
\eqref{eq:upward}.

\lead{All parameters and the next family}
For arbitrary $h\in H$ take a lift $g_h$ and replace
the target by $g_h^{-1}X'$. Left multiplication by
$g_h$ at each node bijects the roots for parameter
one on the new endpoints with those for $h$ on the
old endpoints. The domains of the source tree stay
in place. This works for both families. Apply
\eqref{eq:upward} with $a=s,\theta=1_\Theta$ and
transport back to prove \eqref{eq:keepcoarse} and
nonemptiness, even if $h$ is outside $\vartheta(\Theta)$.

Finally, for $\Delta\subseteq D$ take one support
$P$ of width at most $t$ for the single name $f(\Delta)$.
Then $\Delta\subseteq D_P$. For $z\in\Delta^2$ the
fine-family condition and \eqref{eq:upward} give
\[
                  R_\Delta(1)z\subseteq M_{D_P}^{d}(1)z
                                        \subseteq U_D^s(1)z .
\]
This is the coarse-family condition. The argument
works for all required transports and completes the
proof of \lemref{lem:removefactor}.\hfill\qedsymbol

\section{Uniform parameters for several factors}\label{sec:allfactors}

We justify the simultaneous choices of constants in the proof of
\thmref{thm:uniformextension} and the membership argument in (ii).
Recall \eqref{eq:windowdata} and \eqref{eq:windowfixed}.
Here $m$ is the common scale and $n_j$ is the dimension
of factor $j$.

\subsection{Choosing constants before the input}\label{sec:scaling}

An orbit bound $2^{Cm}$ costs $2^{(C/\alpha)n_j}$ in
factor $j$ since $n_j\ge\alpha m$. Make this conversion
for each bound, including those of the source. If a
fixed support width $u$ is then removed, require
$n_j\ge2u$ and at most double the exponent constant
on the complement. A fixed power of $m$ bounding
the size of a slot of type (i) becomes another fixed
power of the local dimension. Convert all the resulting
dimension thresholds back to a single $m_0$ at the end.

\begin{example}[The scale in the count of steps]
Take $m=4n$, $V=\FF_2^n$ and the affine group
$V^4\rtimes\SL(V)$ acting on $V^4$, the same linear
part on each coordinate. Here $|Y|=2^m$ and differences
of pairs test the translation kernel. The chain
revealing the coordinates in order has four primitive
affine layers. At any fixed prefix, translations
can compensate arbitrary moves of the prefix while
allowing every affine map of the next coordinate.
Using $C=1$ in \eqref{eq:directionsteps} would allow
only three steps. The bound in dimension $n$ uses
$C=4$.
\end{example}

Regard $\iota_j$ as taking values in $T$ by using
identity in the other coordinates. Put
\begin{equation}\label{eq:factorpullback}
 \Theta_j=H_*\times_T S_j
       =\{(h,s):\tau(h)=\iota_j(s)\},\qquad
 L_{j,A}=f^{-1}\bigl(\Omega^{\iota_j(S_{j,A})}\bigr).
\end{equation}
The second projection is onto by surjectivity of
$\tau$. Use the first projection as the map to $H$.
For any chosen widths $w_j$ form the families
\begin{equation}\label{eq:factorchain}
 \calD_0=\{Y\},\qquad
 \calD_j=\{D\cap L_{j,A}: D\in\calD_{j-1},\ |A|\le w_j\}.
\end{equation}
Before cutting at $j$, every domain in $\calD_{j-1}$
is invariant under $G\times_H\Theta_j$. Indeed each
earlier fixed set is preserved because the images of
different factors commute in $T$ on $\Omega$. This
is the only commutation needed. Also $f$ is equivariant
for the action via the second projection.

Choose $t$ uniformly for all $j$ so every name in
$\Omega$ is supported in each factor in width at most
$t$, using \thmref{thm:smallindex} and $|\Omega|\le |Y|$.
Increase the required retained width to
$r_*=\max\{r_0,t\}$. Start at $d_0=0$. In increasing
order of $j=1,\ldots,l$ apply \lemref{lem:removefactor}
with output depth $d_{j-1}$ and retained width $r_*$
to obtain $w_j,d_j$. Independently let $b_j$ be the
width from \thmref{thm:onemembership} for the original
source pulled back to $\Theta_j$ and any invariant
subset as visible points. Then take
\begin{equation}\label{eq:finalwidths}
                u_*=\max_j\{w_j,b_j,r_*\},\qquad d_*=d_l .
\end{equation}
One may take maxima over the bounded number of
factor counts and the finite set of fields, increasing
the threshold $m_0$ correspondingly. If a larger
common depth is used, the truncation in the proof of
\thmref{thm:uniformextension} is to the depth for the actual field list.

All the selections are finite. In particular
\eqref{eq:backwidths} and \eqref{eq:backdepths} ask
for an output before choosing the corresponding
input width and depth. Each use of \eqref{eq:prefixbounds}
has a bounded number of steps by \eqref{eq:directionsteps}.
The common choice theorem in each step uses the
bounds fixed in \secref{sec:prefixfinish}. None of
these selections depends on the number or size of
the actual windows, or on the number of iterations
until their pair table stabilizes.

\subsection{Membership of a specified bijection}\label{sec:factorcheck}

\begin{proof}[Proof of \thmref{thm:uniformextension}(ii)]
Given the specified bijection $v$, take a lift $g_h$ of $h$.
Then $v_0=g_h^{-1}v$ preserves each part and hence $f$.
Suppose the window tests pass. On each window $v_0$ is
realized by an element of $K$. With widths $b_j$ in
\eqref{eq:factorchain}, every final domain is contained
in a window. Thus the same assertion holds on each final domain.

At the $j$th reverse step use
\[
             \widehat G\times_H\Theta_j\onto\Theta_j\onto S_j
\]
on a domain $D\in\calD_{j-1}$. The kernel of the
first map is the original preimage of $K$ paired
with identity. The short-list condition therefore
holds with the original bound, hiding unused points.
Invisible inner actions are paired with identity as
well. Restrict $f$ to $D$ and its image. Since $v_0$
preserves every fiber, \eqref{eq:onemembership} at
the identity parameter applies. Its hypotheses are
precisely the statements on $D\cap L_{j,A}$ already
obtained at the next level. Empty domains require
nothing. In the end $v_0$ is realized by one $k\in K$
on $Y$, and $g_h k$ realizes $v$. Restricting a
global realization to each window proves necessity.
\end{proof}

The families in \eqref{eq:factorchain} serve only to prove
\thmref{thm:uniformextension}. For the running time,
\secref{sec:partcost} counts the actual window orbits and
witness trees with the widths and depths fixed for each call.

\clearpage
\pagestyle{plain}
\phantomsection
\label{sec:bib}
\pdfbookmark[0]{References}{bibliography}

\end{document}